\documentclass[11pt]{article}
\usepackage[T1]{fontenc}
\usepackage{bm}
\usepackage{lmodern,microtype}
\usepackage{braket}
\usepackage[letterpaper,margin=1.04in,top=.94in,bottom=.96in]{geometry}
\usepackage{amsmath,amssymb,mathtools,booktabs,array}
\usepackage{enumitem,caption}
\usepackage{multicol}
\usepackage{longtable}
\usepackage[dvipsnames]{xcolor}
\usepackage[colorlinks=true,linkcolor=MidnightBlue,citecolor=MidnightBlue,urlcolor=MidnightBlue,
  pdftitle={The Landscape of Rational Conformal Field Theories II: Constructing VOAs},
  pdfauthor={Yu-Ping Wang, Yu-tin Huang, Sungjay Lee}]{hyperref}
\numberwithin{equation}{section}
\newcommand{\e}{\mathrm{e}}
\newcommand{\Z}{\mathbb Z}
\newcommand{\C}{\mathbb C}
\newcommand{\tr}{\operatorname{Tr}}

\newcommand{\Com}{\operatorname{Com}}
\newcommand{\id}{\mathbf 1}

\newcommand{\Hom}{\mathrm{Hom}}

\usepackage{float}
\usepackage{tikz}
\newcommand{\R}{\mathbb R}
\newcommand{\Q}{\mathbb Q}

\newcommand{\atlasid}[1]{\texttt{#1}}

\newtheorem{thm}{Theorem}
\newtheorem{lem}[thm]{Lemma}

\newtheorem{prop}{Proposition}[section]
\newtheorem{hyp}{Hypothesis}

\newcommand{\qed}{\newline\phantom{a}\hfill$\blacksquare$}
\renewcommand{\[}{\begin{equation}}
\renewcommand{\]}{\end{equation}}

\expandafter\def\csname voaname@1\endcsname{F_{4,1}}
\expandafter\def\csname voaname@2\endcsname{G_{2,1}}
\expandafter\def\csname voaname@3\endcsname{E_{7,1}}
\expandafter\def\csname voaname@4\endcsname{A_{2,1}}
\expandafter\def\csname voaname@5\endcsname{E_{6,1}}
\expandafter\def\csname voaname@6\endcsname{\mathrm{Ex}_{\mathbb{Z}_{3}}(E_{6,1} \otimes \mathcal{M}(7,6)_D)}
\expandafter\def\csname voaname@7\endcsname{B_{2,1}}
\expandafter\def\csname voaname@8\endcsname{A_{1,2}}
\expandafter\def\csname voaname@9\endcsname{B_{6,1}}
\expandafter\def\csname voaname@10\endcsname{B_{5,1}}
\expandafter\def\csname voaname@11\endcsname{B_{3,1}}
\expandafter\def\csname voaname@12\endcsname{B_{7,1}}
\expandafter\def\csname voaname@13\endcsname{B_{4,1}}
\expandafter\def\csname voaname@14\endcsname{\mathrm{Ex}_{\mathbb{Z}_{2}}(A_{1,1} \otimes A_{1,7})}
\expandafter\def\csname voaname@15\endcsname{G_{2,2}}
\expandafter\def\csname voaname@16\endcsname{D_{4,1}}
\expandafter\def\csname voaname@17\endcsname{D_{8,1}}
\expandafter\def\csname voaname@18\endcsname{A_{1,1} \otimes G_{2,1}}
\expandafter\def\csname voaname@19\endcsname{A_{1,1} \otimes F_{4,1}}
\expandafter\def\csname voaname@20\endcsname{A_{1,3}}
\expandafter\def\csname voaname@21\endcsname{C_{3,1}}
\expandafter\def\csname voaname@22\endcsname{D_{6,1}}
\expandafter\def\csname voaname@23\endcsname{A_{1,1}^{\otimes 2}}
\expandafter\def\csname voaname@24\endcsname{A_{1,1} \otimes E_{7,1}}
\expandafter\def\csname voaname@25\endcsname{\mathrm{Ex}_{\mathbb{Z}_{2}}(A_{1,8})}
\expandafter\def\csname voaname@26\endcsname{G_{2,1}^{\otimes 2}}
\expandafter\def\csname voaname@27\endcsname{F_{4,1} \otimes G_{2,1}}
\expandafter\def\csname voaname@28\endcsname{D_{5,1}}
\expandafter\def\csname voaname@29\endcsname{D_{7,1}}
\expandafter\def\csname voaname@30\endcsname{A_{3,1}}
\expandafter\def\csname voaname@31\endcsname{C_{4,1}}
\expandafter\def\csname voaname@32\endcsname{A_{1,4}}
\expandafter\def\csname voaname@33\endcsname{V_{E_6}^{\mathbb{Z}_{2}}}
\expandafter\def\csname voaname@34\endcsname{\mathrm{Ex}_{\mathbb{Z}_{2}}(A_{1,12})}
\expandafter\def\csname voaname@35\endcsname{\mathrm{Com}(\mathrm{Ex}_{\mathbb{Z}_{2}}(A_{1,12}), V_{E_8})}
\expandafter\def\csname voaname@36\endcsname{\mathrm{Ex}_{\mathbb{Z}_{2}}(E_{7,1} \otimes V_{\sqrt{10}\mathbb{Z}})}
\expandafter\def\csname voaname@37\endcsname{A_{4,1}}
\expandafter\def\csname voaname@38\endcsname{\mathrm{Ex}_{\mathbb{Z}_{3}}(\mathrm{PF}_{9})}
\expandafter\def\csname voaname@39\endcsname{\mathrm{Com}(F_{4,2}, V_{E_8}^{\otimes 2})}
\expandafter\def\csname voaname@40\endcsname{\mathrm{Ex}_{\mathbb{Z}_{8}}(A_{1,1} \otimes \mathrm{PF}_{16})}
\expandafter\def\csname voaname@41\endcsname{\mathrm{Ex}_{\mathbb{Z}_{2}}(A_{1,16})}
\expandafter\def\csname voaname@42\endcsname{\mathrm{Ex}_{\mathbb{Z}_{3}}(A_{2,6})}
\expandafter\def\csname voaname@43\endcsname{B_{2,2}}
\expandafter\def\csname voaname@44\endcsname{V_{\Lambda_{44}}^{\mathbb{Z}_{2}}}
\expandafter\def\csname voaname@45\endcsname{\mathrm{Ex}_{\mathbb{Z}_{2}}(A_{1,3} \otimes A_{1,5})}
\expandafter\def\csname voaname@46\endcsname{\mathrm{Ex}_{\mathbb{Z}_{2}}(A_{1,5} \otimes C_{3,1})}
\expandafter\def\csname voaname@47\endcsname{\mathrm{Ex}_{\mathbb{Z}_{3}}(\mathcal{M}(6,5)_D \otimes \mathcal{M}(7,6)_D)}
\expandafter\def\csname voaname@48\endcsname{\mathrm{Ex}_{\mathbb{Z}_{3}}(A_{2,2} \otimes \mathcal{M}(7,6)_D)}
\expandafter\def\csname voaname@49\endcsname{A_{2,2}}
\expandafter\def\csname voaname@50\endcsname{A_{2,1} \otimes F_{4,1}}
\expandafter\def\csname voaname@51\endcsname{A_{2,1} \otimes G_{2,1}}
\expandafter\def\csname voaname@52\endcsname{C_{5,1}}
\expandafter\def\csname voaname@53\endcsname{A_{1,1} \otimes \mathrm{Ex}_{\mathbb{Z}_{3}}(E_{6,1} \otimes \mathcal{M}(7,6)_D)}
\expandafter\def\csname voaname@54\endcsname{A_{1,5}}
\expandafter\def\csname voaname@55\endcsname{\mathrm{Ex}_{\mathbb{Z}_{3}}(A_{5,1} \otimes \mathcal{M}(7,6)_D)}
\expandafter\def\csname voaname@56\endcsname{V_{\Lambda_{56}}^+}
\expandafter\def\csname voaname@57\endcsname{B_{3,1} \otimes G_{2,1}}
\expandafter\def\csname voaname@58\endcsname{\mathrm{Ex}_{\mathbb{Z}_{2}}(D_{4,1} \otimes \mathcal{M}(5,4))}
\expandafter\def\csname voaname@59\endcsname{B_{4,1} \otimes G_{2,1}}
\expandafter\def\csname voaname@60\endcsname{\mathrm{Ex}_{\mathbb{Z}_{2}}(D_{5,1} \otimes \mathcal{M}(5,4))}
\expandafter\def\csname voaname@61\endcsname{F_{4,1} \otimes \mathcal{M}(4,3)}
\expandafter\def\csname voaname@62\endcsname{G_{2,1} \otimes \mathcal{M}(4,3)}
\expandafter\def\csname voaname@63\endcsname{\mathrm{Ex}_{\mathbb{Z}_{2}}(\mathcal{M}(5,4) \otimes V_{\sqrt{4}\mathbb{Z}})}
\expandafter\def\csname voaname@64\endcsname{B_{2,1} \otimes G_{2,1}}
\expandafter\def\csname voaname@65\endcsname{\mathrm{Ex}_{\mathbb{Z}_{2}}(A_{3,1} \otimes \mathcal{M}(5,4))}
\expandafter\def\csname voaname@66\endcsname{A_{1,2} \otimes F_{4,1}}
\expandafter\def\csname voaname@67\endcsname{\mathrm{Ex}_{\mathbb{Z}_{2}}(D_{6,1} \otimes \mathcal{M}(5,4))}
\expandafter\def\csname voaname@68\endcsname{B_{2,1} \otimes F_{4,1}}
\expandafter\def\csname voaname@69\endcsname{\mathrm{Ex}_{\mathbb{Z}_{2}}(D_{7,1} \otimes \mathcal{M}(5,4))}
\expandafter\def\csname voaname@70\endcsname{A_{1,2} \otimes G_{2,1}}
\expandafter\def\csname voaname@71\endcsname{\mathrm{Ex}_{\mathbb{Z}_{2}}(A_{1,1}^{\otimes 2} \otimes \mathcal{M}(5,4))}
\expandafter\def\csname voaname@72\endcsname{A_{5,1}}
\expandafter\def\csname voaname@73\endcsname{A_{1,1} \otimes E_{6,1}}
\expandafter\def\csname voaname@74\endcsname{A_{1,1} \otimes A_{2,1}}
\expandafter\def\csname voaname@75\endcsname{\mathrm{Com}(\mathrm{Ex}_{\mathbb{Z}_{2}}(A_{1,1} \otimes A_{1,11}), V_{E_8})}
\expandafter\def\csname voaname@76\endcsname{\mathrm{Ex}_{\mathbb{Z}_{2}}(A_{1,1} \otimes A_{1,11})}
\expandafter\def\csname voaname@77\endcsname{G_{2,3}}
\expandafter\def\csname voaname@78\endcsname{G_{2,3}/\!/\mathbb{Z}_{3}}
\expandafter\def\csname voaname@79\endcsname{A_{1,1} \otimes B_{5,1}}
\expandafter\def\csname voaname@80\endcsname{A_{1,1} \otimes B_{4,1}}
\expandafter\def\csname voaname@81\endcsname{A_{1,1} \otimes A_{1,2}}
\expandafter\def\csname voaname@82\endcsname{A_{1,1} \otimes \mathcal{M}(4,3)}
\expandafter\def\csname voaname@83\endcsname{A_{1,1} \otimes B_{2,1}}
\expandafter\def\csname voaname@84\endcsname{A_{1,1} \otimes B_{6,1}}
\expandafter\def\csname voaname@85\endcsname{E_{7,1} \otimes \mathcal{M}(4,3)}
\expandafter\def\csname voaname@86\endcsname{A_{1,1} \otimes B_{3,1}}
\expandafter\def\csname voaname@87\endcsname{A_{6,1}}
\expandafter\def\csname voaname@88\endcsname{V_{\left(\begin{smallmatrix}2&1\\1&4\end{smallmatrix}\right)}}
\expandafter\def\csname voaname@89\endcsname{\mathrm{Com}(\mathrm{Ex}_{\mathbb{Z}_{2}}(A_{1,20}), V_{E_8})}
\expandafter\def\csname voaname@90\endcsname{\mathrm{Ex}_{\mathbb{Z}_{2}}(A_{1,20})}
\expandafter\def\csname voaname@91\endcsname{B_{3,2}}
\expandafter\def\csname voaname@92\endcsname{V_{\left(\begin{smallmatrix}2&-1\\-1&4\end{smallmatrix}\right)}^+}
\expandafter\def\csname voaname@93\endcsname{\mathrm{Ex}_{\mathbb{Z}_{3}}(A_{2,1} \otimes A_{2,5})}
\expandafter\def\csname voaname@94\endcsname{\mathrm{Ex}_{\mathbb{Z}_{2}}(A_{1,6} \otimes B_{2,1})}
\expandafter\def\csname voaname@95\endcsname{\mathrm{Ex}_{\mathbb{Z}_{2}}(A_{1,6} \otimes D_{5,1})}
\expandafter\def\csname voaname@96\endcsname{\mathrm{Ex}_{\mathbb{Z}_{3}}(E_{6,1} \otimes \mathrm{PF}_{6})}
\expandafter\def\csname voaname@97\endcsname{\mathrm{Ex}_{\mathbb{Z}_{2}}(A_{1,6} \otimes V_{\sqrt{4}\mathbb{Z}})}
\expandafter\def\csname voaname@98\endcsname{\mathrm{Ex}_{\mathbb{Z}_{2}}(A_{1,6} \otimes A_{3,1})}
\expandafter\def\csname voaname@99\endcsname{\mathrm{Ex}_{\mathbb{Z}_{2}}(A_{1,6} \otimes B_{4,1})}
\expandafter\def\csname voaname@100\endcsname{\mathrm{Ex}_{\mathbb{Z}_{2}}(A_{1,6} \otimes \mathcal{M}(4,3))}
\expandafter\def\csname voaname@101\endcsname{\mathrm{Ex}_{\mathbb{Z}_{2}}(A_{1,6} \otimes D_{4,1})}
\expandafter\def\csname voaname@102\endcsname{\mathrm{Ex}_{\mathbb{Z}_{2}}(A_{1,6} \otimes B_{3,1})}
\expandafter\def\csname voaname@103\endcsname{A_{1,6}}
\expandafter\def\csname voaname@104\endcsname{\mathrm{Ex}_{\mathbb{Z}_{2}}(A_{1,2} \otimes A_{1,6})}
\expandafter\def\csname voaname@105\endcsname{\mathrm{Ex}_{\mathbb{Z}_{2}}(A_{1,6} \otimes B_{5,1})}
\expandafter\def\csname voaname@106\endcsname{\mathrm{Ex}_{\mathbb{Z}_{6}}(E_{6,1} \otimes \mathcal{M}(4,3) \otimes \mathrm{PF}_{6})}
\expandafter\def\csname voaname@107\endcsname{\mathrm{Ex}_{\mathbb{Z}_{2}}(A_{1,1}^{\otimes 2} \otimes A_{1,6})}
\expandafter\def\csname voaname@108\endcsname{\mathrm{Com}(\mathrm{Ex}_{\mathbb{Z}_{2}}(A_{1,13} \otimes E_{7,1}), V_{E_8}^{\otimes 2})}
\expandafter\def\csname voaname@109\endcsname{A_{1,1}^{\otimes 2} \otimes G_{2,1}}
\expandafter\def\csname voaname@110\endcsname{A_{1,1}^{\otimes 2} \otimes F_{4,1}}
\expandafter\def\csname voaname@111\endcsname{\mathrm{Ex}_{\mathbb{Z}_{2}}(B_{6,1} \otimes \mathcal{M}(5,4))}
\expandafter\def\csname voaname@112\endcsname{\mathrm{Ex}_{\mathbb{Z}_{2}}(B_{2,1} \otimes \mathcal{M}(5,4))}
\expandafter\def\csname voaname@113\endcsname{A_{1,1} \otimes A_{1,3}}
\expandafter\def\csname voaname@114\endcsname{A_{1,1} \otimes C_{3,1}}
\expandafter\def\csname voaname@115\endcsname{\mathrm{Ex}_{\mathbb{Z}_{2}}(B_{4,1} \otimes \mathcal{M}(5,4))}
\expandafter\def\csname voaname@116\endcsname{\mathrm{Ex}_{\mathbb{Z}_{2}}(\mathcal{M}(4,3) \otimes \mathcal{M}(5,4))}
\expandafter\def\csname voaname@117\endcsname{D_{4,1} \otimes G_{2,1}}
\expandafter\def\csname voaname@118\endcsname{\mathrm{Ex}_{\mathbb{Z}_{2}}(B_{3,1} \otimes \mathcal{M}(5,4))}
\expandafter\def\csname voaname@119\endcsname{D_{5,1} \otimes G_{2,1}}
\expandafter\def\csname voaname@120\endcsname{\mathrm{Ex}_{\mathbb{Z}_{2}}(A_{1,2} \otimes \mathcal{M}(5,4))}
\expandafter\def\csname voaname@121\endcsname{A_{3,1} \otimes G_{2,1}}
\expandafter\def\csname voaname@122\endcsname{G_{2,1} \otimes V_{\sqrt{4}\mathbb{Z}}}
\expandafter\def\csname voaname@123\endcsname{F_{4,1} \otimes V_{\sqrt{4}\mathbb{Z}}}
\expandafter\def\csname voaname@124\endcsname{\mathrm{Ex}_{\mathbb{Z}_{2}}(B_{5,1} \otimes \mathcal{M}(5,4))}
\expandafter\def\csname voaname@125\endcsname{A_{7,1}}
\expandafter\def\csname voaname@126\endcsname{\mathrm{Ex}_{\mathbb{Z}_{3}}(E_{6,1} \otimes V_{\sqrt{24}\mathbb{Z}})}
\expandafter\def\csname voaname@127\endcsname{B_{4,2}}
\expandafter\def\csname voaname@128\endcsname{V_{\Lambda_{128}}^+}
\expandafter\def\csname voaname@129\endcsname{V_{\Lambda_{129}}^+}
\expandafter\def\csname voaname@130\endcsname{A_{1,1} \otimes D_{4,1}}
\expandafter\def\csname voaname@131\endcsname{A_{1,1}^{\otimes 3}}
\expandafter\def\csname voaname@132\endcsname{A_{1,1} \otimes D_{6,1}}
\expandafter\def\csname voaname@133\endcsname{\mathrm{Com}(\mathrm{Ex}_{\mathbb{Z}_{2}}(A_{1,1} \otimes A_{1,15}), V_{E_8})}
\expandafter\def\csname voaname@134\endcsname{\mathrm{Ex}(\mathrm{Ex}_{\mathbb{Z}_{2}}(A_{1,16}) \otimes \mathcal{M}(18,17)_D)}
\expandafter\def\csname voaname@135\endcsname{\mathrm{Ex}_{\mathbb{Z}_{30}}(A_{1,1} \otimes V_{\sqrt{30}\mathbb{Z}} \otimes \mathrm{PF}_{15})}
\expandafter\def\csname voaname@136\endcsname{\mathrm{Ex}_{\mathbb{Z}_{2}}(A_{1,1} \otimes A_{1,15})}
\expandafter\def\csname voaname@137\endcsname{A_{1,1} \otimes A_{3,1}}
\expandafter\def\csname voaname@138\endcsname{A_{1,1} \otimes D_{7,1}}
\expandafter\def\csname voaname@139\endcsname{E_{7,1} \otimes V_{\sqrt{4}\mathbb{Z}}}
\expandafter\def\csname voaname@140\endcsname{A_{1,1} \otimes D_{5,1}}
\expandafter\def\csname voaname@141\endcsname{A_{1,1} \otimes V_{\sqrt{4}\mathbb{Z}}}
\expandafter\def\csname voaname@142\endcsname{V_{E_8}^{S_{3}}}
\expandafter\def\csname voaname@143\endcsname{V_{E_8}^{S_{3}}}
\expandafter\def\csname voaname@144\endcsname{G_{2,1} \otimes \mathrm{Ex}_{\mathbb{Z}_{2}}(A_{1,1} \otimes A_{1,7})}
\expandafter\def\csname voaname@145\endcsname{\mathrm{Com}(F_{4,1} \otimes G_{2,2}, V_{E_8}^{\otimes 2})}
\expandafter\def\csname voaname@146\endcsname{G_{2,1} \otimes G_{2,2}}
\expandafter\def\csname voaname@147\endcsname{(G_{2,1} \otimes G_{2,2})/\!/\mathbb{Z}_{3}}
\expandafter\def\csname voaname@148\endcsname{\mathrm{Com}(F_{4,1} \otimes \mathrm{Ex}_{\mathbb{Z}_{2}}(A_{1,1} \otimes A_{1,7}), V_{E_8}^{\otimes 2})}
\expandafter\def\csname voaname@149\endcsname{A_{1,1} \otimes \mathrm{Ex}_{\mathbb{Z}_{2}}(A_{1,1} \otimes A_{1,7})}
\expandafter\def\csname voaname@150\endcsname{A_{1,1} \otimes G_{2,2}}
\expandafter\def\csname voaname@151\endcsname{A_{1,7}}
\expandafter\def\csname voaname@152\endcsname{\mathrm{Ex}_{\mathbb{Z}_{2}}(A_{1,4}^{\otimes 2})}
\expandafter\def\csname voaname@153\endcsname{\mathrm{Ex}_{\mathbb{Z}_{2}}(A_{1,4} \otimes C_{4,1})}
\expandafter\def\csname voaname@154\endcsname{A_{1,3} \otimes G_{2,1}}
\expandafter\def\csname voaname@155\endcsname{A_{1,1} \otimes \mathrm{Ex}_{\mathbb{Z}_{2}}(A_{1,8})}
\expandafter\def\csname voaname@156\endcsname{A_{1,1} \otimes G_{2,1}^{\otimes 2}}
\expandafter\def\csname voaname@157\endcsname{C_{3,1} \otimes G_{2,1}}
\expandafter\def\csname voaname@158\endcsname{A_{1,3} \otimes F_{4,1}}
\expandafter\def\csname voaname@159\endcsname{\mathrm{Com}(\mathrm{Ex}_{\mathbb{Z}_{2}}(A_{1,24}), V_{E_8})}
\expandafter\def\csname voaname@160\endcsname{\mathrm{Ex}_{\mathbb{Z}_{2}}(A_{1,24})/\!/(\mathbb{Z}_{2}\times\mathbb{Z}_{2})}
\expandafter\def\csname voaname@161\endcsname{\mathrm{Ex}_{\mathbb{Z}_{24}}(V_{\sqrt{12}\mathbb{Z}} \otimes \mathrm{PF}_{24})}
\expandafter\def\csname voaname@162\endcsname{\mathrm{Ex}_{\mathbb{Z}_{2}}(A_{1,24})}
\expandafter\def\csname voaname@163\endcsname{\mathrm{Ex}_{\mathbb{Z}_{2}}(E_{7,1} \otimes V_{\sqrt{10}\mathbb{Z}})\langle \mathrm{Ex}_{\mathbb{Z}_{2}}(D_{4,1} \otimes V_{\sqrt{12}\mathbb{Z}})\rangle}
\expandafter\def\csname voaname@164\endcsname{V_{E_8}^{S_{3}}}
\expandafter\def\csname voaname@165\endcsname{G_{2,1} \otimes \mathrm{Ex}_{\mathbb{Z}_{2}}(A_{1,8})}
\expandafter\def\csname voaname@166\endcsname{F_{4,1} \otimes \mathrm{Ex}_{\mathbb{Z}_{2}}(A_{1,8})}
\expandafter\def\csname voaname@167\endcsname{\mathrm{Com}(G_{2,1}^{\otimes 3}, V_{D_{16}^+})}
\expandafter\def\csname voaname@168\endcsname{\mathrm{Ex}_{\mathbb{Z}_{2}}(B_{2,1} \otimes V_{\sqrt{12}\mathbb{Z}})}
\expandafter\def\csname voaname@169\endcsname{A_{1,2} \otimes A_{2,1}}
\expandafter\def\csname voaname@170\endcsname{\mathrm{Ex}_{\mathbb{Z}_{2}}(B_{6,1} \otimes V_{\sqrt{12}\mathbb{Z}})}
\expandafter\def\csname voaname@171\endcsname{A_{1,2} \otimes E_{6,1}}
\expandafter\def\csname voaname@172\endcsname{\mathrm{Ex}_{\mathbb{Z}_{2}}(B_{3,1} \otimes V_{\sqrt{12}\mathbb{Z}})}
\expandafter\def\csname voaname@173\endcsname{A_{2,1} \otimes B_{5,1}}
\expandafter\def\csname voaname@174\endcsname{A_{2,1} \otimes B_{2,1}}
\expandafter\def\csname voaname@175\endcsname{A_{2,1} \otimes B_{4,1}}
\expandafter\def\csname voaname@176\endcsname{\mathrm{Ex}_{\mathbb{Z}_{2}}(B_{4,1} \otimes V_{\sqrt{12}\mathbb{Z}})}
\expandafter\def\csname voaname@177\endcsname{\mathrm{Ex}_{\mathbb{Z}_{2}}(A_{1,2} \otimes V_{\sqrt{12}\mathbb{Z}})}
\expandafter\def\csname voaname@178\endcsname{A_{2,1} \otimes B_{3,1}}
\expandafter\def\csname voaname@179\endcsname{A_{2,1} \otimes \mathcal{M}(4,3)}
\expandafter\def\csname voaname@180\endcsname{\mathrm{Ex}_{\mathbb{Z}_{2}}(\mathcal{M}(4,3) \otimes V_{\sqrt{12}\mathbb{Z}})}
\expandafter\def\csname voaname@181\endcsname{\mathrm{Ex}_{\mathbb{Z}_{2}}(B_{5,1} \otimes V_{\sqrt{12}\mathbb{Z}})}
\expandafter\def\csname voaname@182\endcsname{E_{6,1} \otimes \mathcal{M}(4,3)}
\expandafter\def\csname voaname@183\endcsname{\mathrm{Ex}_{\mathbb{Z}_{2}}(B_{2,4})}
\expandafter\def\csname voaname@184\endcsname{\mathrm{Ex}_{\mathbb{Z}_{3}\times\mathbb{Z}_{3}}(A_{2,1}^{\otimes 2} \otimes \mathcal{M}(7,6)_D^{\otimes 2})}
\expandafter\def\csname voaname@185\endcsname{\mathrm{Ex}_{\mathbb{Z}_{5}}(\mathrm{PF}_{5}^{\otimes 2})}
\expandafter\def\csname voaname@186\endcsname{V_{\left(\begin{smallmatrix}2&-1\\-1&6\end{smallmatrix}\right)}^+}
\expandafter\def\csname voaname@187\endcsname{V_{\Lambda_{187}}^+}
\expandafter\def\csname voaname@188\endcsname{V_{\Lambda_{188}}^{\mathbb{Z}_{2}}}
\expandafter\def\csname voaname@189\endcsname{\mathrm{Ex}_{\mathbb{Z}_{3}}(A_{2,1}^{\otimes 2} \otimes \mathcal{M}(7,6)_D)}
\expandafter\def\csname voaname@190\endcsname{\mathrm{Ex}_{\mathbb{Z}_{2}}(A_{1,5} \otimes A_{5,1})}
\expandafter\def\csname voaname@191\endcsname{\mathrm{Ex}_{\mathbb{Z}_{2}}(A_{1,5} \otimes V_{\sqrt{6}\mathbb{Z}})}
\expandafter\def\csname voaname@192\endcsname{B_{2,1} \otimes B_{4,1}}
\expandafter\def\csname voaname@193\endcsname{B_{6,1} \otimes \mathcal{M}(4,3)}
\expandafter\def\csname voaname@194\endcsname{A_{1,2} \otimes B_{3,1}}
\expandafter\def\csname voaname@195\endcsname{B_{2,1} \otimes \mathcal{M}(4,3)}
\expandafter\def\csname voaname@197\endcsname{G_{2,4}/\!/\mathbb{Z}_{3}}
\expandafter\def\csname voaname@198\endcsname{G_{2,4}/\!/\mathbb{Z}_{2}}
\expandafter\def\csname voaname@200\endcsname{G_{2,4}}
\expandafter\def\csname voaname@201\endcsname{A_{1,2} \otimes \mathcal{M}(4,3)}
\expandafter\def\csname voaname@202\endcsname{B_{2,1} \otimes B_{3,1}}
\expandafter\def\csname voaname@203\endcsname{A_{1,2} \otimes B_{4,1}}
\expandafter\def\csname voaname@204\endcsname{B_{5,1} \otimes \mathcal{M}(4,3)}
\expandafter\def\csname voaname@205\endcsname{\mathrm{Com}(\mathrm{Ex}_{\mathbb{Z}_{2}}(A_{1,17} \otimes E_{7,1}), V_{E_8}^{\otimes 2})}
\expandafter\def\csname voaname@206\endcsname{A_{1,2} \otimes B_{2,1}}
\expandafter\def\csname voaname@207\endcsname{B_{3,1} \otimes \mathcal{M}(4,3)}
\expandafter\def\csname voaname@208\endcsname{B_{2,1} \otimes B_{5,1}}
\expandafter\def\csname voaname@209\endcsname{A_{1,2} \otimes B_{6,1}}
\expandafter\def\csname voaname@210\endcsname{B_{3,1} \otimes B_{4,1}}
\expandafter\def\csname voaname@211\endcsname{B_{7,1} \otimes \mathcal{M}(4,3)}
\expandafter\def\csname voaname@212\endcsname{A_{8,1}}
\expandafter\def\csname voaname@213\endcsname{\mathrm{Ex}_{\mathbb{Z}_{2}}(E_{7,1} \otimes V_{\sqrt{18}\mathbb{Z}})}
\expandafter\def\csname voaname@214\endcsname{\mathrm{Ex}_{\mathbb{Z}_{4}}(D_{7,1} \otimes V_{\sqrt{36}\mathbb{Z}})}
\expandafter\def\csname voaname@215\endcsname{A_{2,1}^{\otimes 2}}
\expandafter\def\csname voaname@216\endcsname{A_{2,1} \otimes E_{6,1}}
\expandafter\def\csname voaname@217\endcsname{\mathrm{Ex}_{\mathbb{Z}_{3}}(A_{2,9})/\!/\mathbb{Z}_{3}}
\expandafter\def\csname voaname@218\endcsname{\mathrm{Ex}_{\mathbb{Z}_{3}}(A_{2,9})}
\expandafter\def\csname voaname@219\endcsname{\mathrm{Ex}_{\mathbb{Z}_{2}}(A_{1,28})}
\expandafter\def\csname voaname@221\endcsname{\mathrm{Ex}_{\mathbb{Z}_{5}}(A_{4,2} \otimes \mathrm{PF}_{5})}
\expandafter\def\csname voaname@222\endcsname{\mathrm{Ex}_{\mathbb{Z}_{6}}(A_{1,5} \otimes A_{5,1} \otimes \mathcal{M}(7,6)_D)}
\expandafter\def\csname voaname@223\endcsname{\mathrm{Ex}_{\mathbb{Z}_{6}}(A_{1,2} \otimes \mathcal{M}(7,6)_D \otimes V_{\sqrt{12}\mathbb{Z}})}
\expandafter\def\csname voaname@224\endcsname{\mathrm{Ex}_{\mathbb{Z}_{6}}(B_{4,1} \otimes \mathcal{M}(7,6)_D \otimes V_{\sqrt{12}\mathbb{Z}})}
\expandafter\def\csname voaname@225\endcsname{\mathrm{Com}(\mathrm{Ex}_{\mathbb{Z}_{2}\times\mathbb{Z}_{2}}(A_{1,1} \otimes A_{1,2} \otimes A_{1,5} \otimes D_{5,1}), V_{E_8}^{\otimes 2})}
\expandafter\def\csname voaname@226\endcsname{\mathrm{Ex}_{\mathbb{Z}_{2}}(A_{1,1} \otimes A_{1,5} \otimes B_{2,1})}
\expandafter\def\csname voaname@227\endcsname{\mathrm{Com}(\mathrm{Ex}_{\mathbb{Z}_{2}\times\mathbb{Z}_{2}}(A_{1,1} \otimes A_{1,2} \otimes A_{1,5} \otimes D_{4,1}), V_{E_8}^{\otimes 2})}
\expandafter\def\csname voaname@228\endcsname{\mathrm{Ex}_{\mathbb{Z}_{6}}(B_{5,1} \otimes \mathcal{M}(7,6)_D \otimes V_{\sqrt{12}\mathbb{Z}})}
\expandafter\def\csname voaname@229\endcsname{\mathcal{M}(4,3) \otimes \mathrm{Ex}_{\mathbb{Z}_{3}}(E_{6,1} \otimes \mathcal{M}(7,6)_D)}
\expandafter\def\csname voaname@230\endcsname{\mathrm{Ex}_{\mathbb{Z}_{6}}(\mathcal{M}(4,3) \otimes \mathcal{M}(7,6)_D \otimes V_{\sqrt{12}\mathbb{Z}})}
\expandafter\def\csname voaname@231\endcsname{\mathrm{Ex}_{\mathbb{Z}_{2}}(A_{1,1} \otimes A_{1,2} \otimes A_{1,5})}
\expandafter\def\csname voaname@232\endcsname{\mathrm{Ex}_{\mathbb{Z}_{2}}(A_{1,1} \otimes A_{1,5} \otimes B_{4,1})}
\expandafter\def\csname voaname@233\endcsname{\mathrm{Ex}_{\mathbb{Z}_{6}}(B_{2,1} \otimes \mathcal{M}(7,6)_D \otimes V_{\sqrt{12}\mathbb{Z}})}
\expandafter\def\csname voaname@234\endcsname{\mathrm{Ex}_{\mathbb{Z}_{2}}(A_{1,1} \otimes A_{1,5} \otimes \mathcal{M}(4,3))}
\expandafter\def\csname voaname@235\endcsname{\mathrm{Ex}_{\mathbb{Z}_{2}}(A_{1,1} \otimes A_{1,5} \otimes B_{3,1})}
\expandafter\def\csname voaname@236\endcsname{\mathrm{Ex}_{\mathbb{Z}_{6}}(B_{3,1} \otimes \mathcal{M}(7,6)_D \otimes V_{\sqrt{12}\mathbb{Z}})}
\expandafter\def\csname voaname@237\endcsname{(G_{2,1}^{\otimes 2})^{\mathbb{Z}_{2}}}
\expandafter\def\csname voaname@238\endcsname{\mathrm{Ex}_{\mathbb{Z}_{8}}(V_{\sqrt{16}\mathbb{Z}} \otimes \mathrm{PF}_{8})}
\expandafter\def\csname voaname@239\endcsname{A_{1,8}}
\expandafter\def\csname voaname@240\endcsname{A_{1,2} \otimes B_{5,1}}
\expandafter\def\csname voaname@241\endcsname{B_{4,1} \otimes \mathcal{M}(4,3)}
\expandafter\def\csname voaname@242\endcsname{A_{1,2}^{\otimes 2}}
\expandafter\def\csname voaname@243\endcsname{B_{2,1}^{\otimes 2}}
\expandafter\def\csname voaname@244\endcsname{B_{3,1}^{\otimes 2}}
\expandafter\def\csname voaname@245\endcsname{\mathrm{Com}(A_{1,9}, V_{E_8})}
\expandafter\def\csname voaname@246\endcsname{A_{1,1} \otimes \mathrm{Ex}_{\mathbb{Z}_{3}}(\mathrm{PF}_{9})}
\expandafter\def\csname voaname@247\endcsname{A_{1,9}}
\expandafter\def\csname voaname@248\endcsname{A_{1,1} \otimes \mathrm{Com}(F_{4,2}, V_{E_8}^{\otimes 2})}
\expandafter\def\csname voaname@249\endcsname{\mathrm{Ex}_{\mathbb{Z}_{3}}(\mathrm{Com}(V_{\sqrt{18}\mathbb{Z}}, C_{3,3}))}
\expandafter\def\csname voaname@250\endcsname{\mathrm{Com}(\mathrm{Ex}_{\mathbb{Z}_{2}}(C_{3,3} \otimes E_{7,1}), V(D_{10,1}E_{7,1}^{2}))}
\expandafter\def\csname voaname@251\endcsname{V_{\Lambda_{251}}^+}
\expandafter\def\csname voaname@252\endcsname{V_{\Lambda_{252}}^{\mathbb{Z}_{2}}}
\expandafter\def\csname voaname@253\endcsname{V_{\Lambda_{253}}^{\mathbb{Z}_{2}}}
\expandafter\def\csname voaname@254\endcsname{\mathrm{Ex}(A_{1,4} \otimes B_{4,1} \otimes \mathcal{M}(5,4))}
\expandafter\def\csname voaname@255\endcsname{A_{1,4} \otimes F_{4,1}}
\expandafter\def\csname voaname@256\endcsname{A_{1,4} \otimes G_{2,1}}
\expandafter\def\csname voaname@257\endcsname{\mathrm{Ex}_{\mathbb{Z}_{2}}(A_{1,1} \otimes A_{1,3} \otimes A_{1,4})}
\expandafter\def\csname voaname@258\endcsname{\mathrm{Ex}_{\mathbb{Z}_{2}}(A_{1,1} \otimes A_{1,4} \otimes C_{3,1})}
\expandafter\def\csname voaname@259\endcsname{\mathrm{Ex}(\mathrm{Ex}_{\mathbb{Z}_{2}}(A_{1,8}) \otimes \mathcal{M}(6,5))}
\expandafter\def\csname voaname@260\endcsname{\mathrm{Ex}_{\mathbb{Z}_{2}}(A_{1,1}^{\otimes 2} \otimes B_{2,3})}
\expandafter\def\csname voaname@261\endcsname{\mathrm{Com}(\mathrm{Ex}_{\mathbb{Z}_{2}\times\mathbb{Z}_{2}}(A_{1,2} \otimes A_{1,10} \otimes D_{5,1}), V_{E_8}^{\otimes 2})}
\expandafter\def\csname voaname@262\endcsname{\mathrm{Ex}_{\mathbb{Z}_{2}}(A_{1,10} \otimes B_{2,1})}
\expandafter\def\csname voaname@263\endcsname{\mathrm{Ex}_{\mathbb{Z}_{2}}(A_{1,2} \otimes A_{1,10})}
\expandafter\def\csname voaname@264\endcsname{\mathrm{Ex}_{\mathbb{Z}_{2}}(C_{3,2} \otimes V_{\sqrt{4}\mathbb{Z}})}
\expandafter\def\csname voaname@265\endcsname{\mathrm{Ex}_{\mathbb{Z}_{10}}(A_{4,1} \otimes B_{2,1} \otimes \mathrm{PF}_{10})}
\expandafter\def\csname voaname@266\endcsname{\mathrm{Ex}_{\mathbb{Z}_{2}}(A_{1,10} \otimes B_{5,1})}
\expandafter\def\csname voaname@267\endcsname{\mathrm{Ex}_{\mathbb{Z}_{2}}(A_{3,1} \otimes B_{2,3})}
\expandafter\def\csname voaname@268\endcsname{\mathrm{Ex}_{\mathbb{Z}_{2}}(A_{3,1} \otimes B_{2,3})/\!/\mathbb{Z}_{2}}
\expandafter\def\csname voaname@269\endcsname{(A_{1,1} \otimes E_{7,1})\langle \mathrm{Ex}_{\mathbb{Z}_{3}}(A_{2,1} \otimes V_{\left(\begin{smallmatrix}10&5\\5&10\end{smallmatrix}\right)})\rangle}
\expandafter\def\csname voaname@270\endcsname{C_{3,2}}
\expandafter\def\csname voaname@271\endcsname{\mathrm{Ex}_{\mathbb{Z}_{10}}(A_{1,2} \otimes A_{4,1} \otimes \mathrm{PF}_{10})}
\expandafter\def\csname voaname@272\endcsname{\mathrm{Ex}_{\mathbb{Z}_{2}}(A_{1,10} \otimes B_{4,1})}
\expandafter\def\csname voaname@273\endcsname{B_{2,3}}
\expandafter\def\csname voaname@274\endcsname{\mathrm{Ex}_{\mathbb{Z}_{2}}(A_{1,10} \otimes \mathcal{M}(4,3))}
\expandafter\def\csname voaname@275\endcsname{\mathrm{Ex}_{\mathbb{Z}_{2}}(B_{2,3} \otimes V_{\sqrt{4}\mathbb{Z}})}
\expandafter\def\csname voaname@276\endcsname{A_{1,1} \otimes C_{4,1}}
\expandafter\def\csname voaname@277\endcsname{\mathrm{Com}(A_{1,4} \otimes E_{7,1}, V_{E_8}^{\otimes 2})}
\expandafter\def\csname voaname@278\endcsname{A_{1,1} \otimes A_{1,4}}
\expandafter\def\csname voaname@279\endcsname{\mathrm{Com}(A_{1,1} \otimes A_{1,4}, V_{E_8})}
\expandafter\def\csname voaname@280\endcsname{\mathrm{Ex}_{\mathbb{Z}_{10}}(A_{4,1} \otimes \mathcal{M}(4,3) \otimes \mathrm{PF}_{10})}
\expandafter\def\csname voaname@281\endcsname{\mathrm{Ex}_{\mathbb{Z}_{2}}(A_{1,10} \otimes B_{3,1})}
\expandafter\def\csname voaname@282\endcsname{A_{4,1} \otimes G_{2,1}}
\expandafter\def\csname voaname@283\endcsname{\mathrm{Com}(A_{1,1} \otimes \mathrm{Ex}_{\mathbb{Z}_{2}}(A_{1,12}), V_{E_8})}
\expandafter\def\csname voaname@284\endcsname{A_{1,1} \otimes \mathrm{Ex}_{\mathbb{Z}_{2}}(A_{1,12})}
\expandafter\def\csname voaname@285\endcsname{\mathrm{Ex}_{\mathbb{Z}_{6}}(A_{2,1} \otimes \mathrm{PF}_{12})}
\expandafter\def\csname voaname@286\endcsname{\mathrm{Com}(E_{7,1} \otimes \mathrm{Ex}_{\mathbb{Z}_{2}}(A_{1,12}), V_{E_8}^{\otimes 2})}
\expandafter\def\csname voaname@287\endcsname{\mathrm{Ex}_{\mathbb{Z}_{3}}(A_{2,2} \otimes A_{2,4})}
\expandafter\def\csname voaname@288\endcsname{\mathrm{Ex}_{\mathbb{Z}_{12}}(A_{2,1} \otimes C_{3,1} \otimes \mathrm{PF}_{12})}
\expandafter\def\csname voaname@289\endcsname{F_{4,1} \otimes \mathrm{Ex}_{\mathbb{Z}_{2}}(A_{1,12})}
\expandafter\def\csname voaname@290\endcsname{\mathrm{Com}(G_{2,1} \otimes \mathrm{Ex}_{\mathbb{Z}_{2}}(A_{1,12}), V_{E_8})}
\expandafter\def\csname voaname@291\endcsname{\mathrm{Ex}_{\mathbb{Z}_{3}}(A_{2,4} \otimes \mathcal{M}(6,5)_D)}
\expandafter\def\csname voaname@292\endcsname{\mathrm{Ex}_{\mathbb{Z}_{12}}(A_{1,3} \otimes A_{2,1} \otimes \mathrm{PF}_{12})}
\expandafter\def\csname voaname@293\endcsname{G_{2,1} \otimes \mathrm{Ex}_{\mathbb{Z}_{2}}(A_{1,12})}
\expandafter\def\csname voaname@294\endcsname{\mathrm{Ex}_{\mathbb{Z}_{2}}(D_{6,1} \otimes V_{\sqrt{10}\mathbb{Z}})}
\expandafter\def\csname voaname@295\endcsname{A_{1,1} \otimes A_{4,1}}
\expandafter\def\csname voaname@296\endcsname{\mathrm{Ex}_{\mathbb{Z}_{3}}(A_{2,1} \otimes V_{\sqrt{30}\mathbb{Z}})}
\expandafter\def\csname voaname@297\endcsname{A_{6,1}\langle A_{1,56}\rangle}
\expandafter\def\csname voaname@298\endcsname{A_{6,1}\langle G_{2,2}\rangle}
\expandafter\def\csname voaname@299\endcsname{\mathrm{Ex}_{\mathbb{Z}_{2}}(A_{1,3} \otimes V_{\sqrt{10}\mathbb{Z}})}
\expandafter\def\csname voaname@300\endcsname{\mathrm{Ex}_{\mathbb{Z}_{2}}(C_{3,1} \otimes V_{\sqrt{10}\mathbb{Z}})}
\expandafter\def\csname voaname@301\endcsname{\mathrm{Ex}_{\mathbb{Z}_{2}}(A_{1,1} \otimes A_{1,19})}
\expandafter\def\csname voaname@302\endcsname{\mathrm{Com}(A_{2,3}, V_{E_8})}
\expandafter\def\csname voaname@303\endcsname{A_{2,3}}
\expandafter\def\csname voaname@304\endcsname{\mathrm{Ex}_{\mathbb{Z}_{2}}(A_{1,9} \otimes C_{3,1})}
\expandafter\def\csname voaname@305\endcsname{\mathrm{Ex}(\mathrm{Ex}_{\mathbb{Z}_{2}}(D_{5,1} \otimes \mathcal{M}(5,4)) \otimes \mathcal{M}(12,11)_{E_6})}
\expandafter\def\csname voaname@306\endcsname{F_{4,1} \otimes \mathrm{Ex}_{\mathbb{Z}_{3}}(\mathrm{PF}_{9})}
\expandafter\def\csname voaname@307\endcsname{\mathrm{Com}(\mathrm{Ex}_{\mathbb{Z}_{2}}(A_{1,3} \otimes A_{1,9}), V_{E_8})}
\expandafter\def\csname voaname@308\endcsname{\mathrm{Ex}_{\mathbb{Z}_{2}}(A_{1,3} \otimes A_{1,9})}
\expandafter\def\csname voaname@309\endcsname{G_{2,1} \otimes \mathrm{Ex}_{\mathbb{Z}_{3}}(\mathrm{PF}_{9})}
\expandafter\def\csname voaname@310\endcsname{\mathrm{Ex}_{\mathbb{Z}_{2}}(A_{1,32})/\!/(\mathbb{Z}_{2}\times\mathbb{Z}_{2})}
\expandafter\def\csname voaname@311\endcsname{\mathrm{Ex}_{\mathbb{Z}_{48}}(V_{\sqrt{36}\mathbb{Z}} \otimes \mathrm{PF}_{32})}
\expandafter\def\csname voaname@312\endcsname{\mathrm{Ex}_{\mathbb{Z}_{2}}(A_{1,32})}
\expandafter\def\csname voaname@313\endcsname{\mathrm{Com}(\mathrm{Ex}_{\mathbb{Z}_{2}}(A_{1,32}), V_{E_8})}
\expandafter\def\csname voaname@314\endcsname{V_{\Lambda_{314}}^+}
\expandafter\def\csname voaname@315\endcsname{V_{\Lambda_{315}}^+}
\expandafter\def\csname voaname@316\endcsname{\mathrm{Ex}_{\mathbb{Z}_{2}}(A_{1,4} \otimes V_{\sqrt{8}\mathbb{Z}})}
\expandafter\def\csname voaname@317\endcsname{A_{3,2}}
\expandafter\def\csname voaname@318\endcsname{\mathrm{Ex}_{\mathbb{Z}_{2}}(C_{4,1} \otimes V_{\sqrt{8}\mathbb{Z}})}
\expandafter\def\csname voaname@319\endcsname{(A_{1,1} \otimes E_{6,1})^{\mathbb{Z}_{2}}}
\expandafter\def\csname voaname@320\endcsname{\mathrm{Ex}_{\mathbb{Z}_{10}}(A_{4,1} \otimes V_{\sqrt{4}\mathbb{Z}} \otimes \mathrm{PF}_{10})}
\expandafter\def\csname voaname@321\endcsname{\mathrm{Ex}_{\mathbb{Z}_{2}}(A_{1,10} \otimes D_{4,1})}
\expandafter\def\csname voaname@322\endcsname{\mathrm{Ex}_{\mathbb{Z}_{2}}(B_{2,3} \otimes \mathcal{M}(4,3))}
\expandafter\def\csname voaname@323\endcsname{A_{1,10}}
\expandafter\def\csname voaname@324\endcsname{\mathrm{Ex}_{\mathbb{Z}_{2}}(B_{2,1} \otimes B_{2,3})}
\expandafter\def\csname voaname@325\endcsname{\mathrm{Com}(\mathrm{Ex}_{\mathbb{Z}_{2}\times\mathbb{Z}_{2}}(A_{1,1}^{\otimes 2} \otimes A_{1,10} \otimes D_{4,1}), V_{E_8}^{\otimes 2})}
\expandafter\def\csname voaname@326\endcsname{\mathrm{Ex}_{\mathbb{Z}_{2}}(A_{1,1}^{\otimes 2} \otimes A_{1,10})}
\expandafter\def\csname voaname@327\endcsname{\mathrm{Com}(\mathrm{Ex}_{\mathbb{Z}_{2}}(A_{1,36}), V_{E_8})}
\expandafter\def\csname voaname@328\endcsname{\mathrm{Ex}_{\mathbb{Z}_{12}}(A_{1,1} \otimes \mathrm{PF}_{36})}
\expandafter\def\csname voaname@329\endcsname{\mathrm{Ex}_{\mathbb{Z}_{2}}(A_{1,36})}
\expandafter\def\csname voaname@330\endcsname{\mathrm{Ex}_{\mathbb{Z}_{2}}(A_{1,1} \otimes V_{\sqrt{22}\mathbb{Z}})}
\expandafter\def\csname voaname@331\endcsname{\mathrm{Ex}_{\mathbb{Z}_{4}}(D_{5,1} \otimes V_{\sqrt{44}\mathbb{Z}})}
\expandafter\def\csname voaname@332\endcsname{\mathrm{Com}(\mathrm{Ex}_{\mathbb{Z}_{2}}(A_{1,21} \otimes E_{7,1}), V_{E_8}^{\otimes 2})}
\expandafter\def\csname voaname@333\endcsname{A_{5,1}\langle 15\,\mathcal{M}(4,3)\rangle}
\expandafter\def\csname voaname@334\endcsname{\mathrm{Ex}_{\mathbb{Z}_{2}}(A_{1,10} \otimes V_{\sqrt{4}\mathbb{Z}})}
\expandafter\def\csname voaname@335\endcsname{\mathrm{Ex}_{\mathbb{Z}_{2}}(C_{3,2} \otimes \mathcal{M}(4,3))}
\expandafter\def\csname voaname@336\endcsname{\mathrm{Ex}_{\mathbb{Z}_{2}}(C_{3,2} \otimes \mathcal{M}(4,3))/\!/\mathbb{Z}_{2}}
\expandafter\def\csname voaname@337\endcsname{\mathrm{Ex}_{\mathbb{Z}_{2}}(A_{1,10} \otimes D_{5,1})}
\expandafter\def\csname voaname@338\endcsname{\mathrm{Ex}_{\mathbb{Z}_{2}}(A_{1,2} \otimes B_{2,3})}
\expandafter\def\csname voaname@339\endcsname{\mathrm{Ex}_{\mathbb{Z}_{2}}(A_{1,10} \otimes A_{3,1})}
\expandafter\def\csname voaname@340\endcsname{\mathrm{Ex}_{\mathbb{Z}_{5}}(A_{4,1} \otimes \mathrm{PF}_{10})}
\expandafter\def\csname voaname@341\endcsname{\mathrm{Com}(\mathrm{Vir}_{48/5}, V_{E_8}^{\otimes 2})}
\expandafter\def\csname voaname@342\endcsname{V_{\Lambda_{342}}^+}
\expandafter\def\csname voaname@343\endcsname{V_{\left(\begin{smallmatrix}2&-1\\-1&8\end{smallmatrix}\right)}^+}
\expandafter\def\csname voaname@344\endcsname{V_{\left(\begin{smallmatrix}4&-1\\-1&4\end{smallmatrix}\right)}^+}
\expandafter\def\csname voaname@345\endcsname{\mathrm{Ex}_{\mathbb{Z}_{2}}(A_{1,4} \otimes B_{2,2})}
\expandafter\def\csname voaname@346\endcsname{V_{\Lambda_{346}}^{\mathbb{Z}_{2}}}
\expandafter\def\csname voaname@347\endcsname{D_{4,2}}
\expandafter\def\csname voaname@348\endcsname{V_{\Lambda_{348}}^+}
\expandafter\def\csname voaname@349\endcsname{A_{1,1} \otimes \mathcal{M}(6,5)_D}
\expandafter\def\csname voaname@350\endcsname{A_{1,3} \otimes A_{2,1}}
\expandafter\def\csname voaname@351\endcsname{G_{2,1} \otimes V_{\sqrt{6}\mathbb{Z}}}
\expandafter\def\csname voaname@352\endcsname{A_{1,1} \otimes A_{2,2}}
\expandafter\def\csname voaname@353\endcsname{A_{2,1} \otimes C_{3,1}}
\expandafter\def\csname voaname@354\endcsname{F_{4,1} \otimes V_{\sqrt{6}\mathbb{Z}}}
\expandafter\def\csname voaname@355\endcsname{A_{5,1} \otimes G_{2,1}}
\expandafter\def\csname voaname@356\endcsname{A_{1,3} \otimes E_{6,1}}
\expandafter\def\csname voaname@357\endcsname{E_{7,1} \otimes \mathcal{M}(6,5)_D}
\expandafter\def\csname voaname@358\endcsname{A_{1,1} \otimes A_{2,1} \otimes G_{2,1}}
\expandafter\def\csname voaname@359\endcsname{\mathrm{Com}(V_{E_8}^{\otimes 2}\langle B_{4,1} \otimes V_{\sqrt{12}\mathbb{Z}}\rangle, V_{E_8}^{\otimes 2})}
\expandafter\def\csname voaname@360\endcsname{\mathrm{Com}(\mathrm{Com}(V_{E_8}^{\otimes 2}\langle B_{4,1} \otimes V_{\sqrt{12}\mathbb{Z}}\rangle, V_{E_8}^{\otimes 2}), V_{E_8}^{\otimes 2})}
\expandafter\def\csname voaname@361\endcsname{V_{\Lambda_{361}}^{\mathbb{Z}_{2}}}
\expandafter\def\csname voaname@362\endcsname{V_{\Lambda_{362}}^{\mathbb{Z}_{2}}}
\expandafter\def\csname voaname@363\endcsname{V_{\Lambda_{363}}^+}
\expandafter\def\csname voaname@364A\endcsname{\mathrm{Com}(\mathrm{Ex}_{\mathbb{Z}_{6}}(A_{1,1} \otimes A_{2,7} \otimes A_{5,1}), V_{E_8}^{\otimes 2})}
\expandafter\def\csname voaname@364B\endcsname{\mathrm{Com}(\mathrm{Ex}_{\mathbb{Z}_{6}}(A_{1,1} \otimes A_{2,7} \otimes A_{5,1}), V_{E_8}^{\otimes 2})}
\expandafter\def\csname voaname@365\endcsname{\mathrm{Ex}_{\mathbb{Z}_{7}}(\mathrm{PF}(A_{2,7}))}
\expandafter\def\csname voaname@366A\endcsname{(E_{6,1} \otimes A_{2,1})\langle A_{1,1} \otimes A_{1,39}\rangle}
\expandafter\def\csname voaname@366B\endcsname{(E_{6,1} \otimes A_{2,1})\langle A_{1,3} \otimes A_{1,13}\rangle}
\expandafter\def\csname voaname@368\endcsname{\mathrm{Ex}_{\mathbb{Z}_{2}}(A_{1,1} \otimes A_{1,23})/\!/(\mathbb{Z}_{2}\times\mathbb{Z}_{2})}
\expandafter\def\csname voaname@369\endcsname{\mathrm{Ex}_{\mathbb{Z}_{138}}(V_{\sqrt{6}\mathbb{Z}} \otimes V_{\sqrt{138}\mathbb{Z}} \otimes \mathrm{PF}_{23})}
\expandafter\def\csname voaname@370\endcsname{\mathrm{Ex}_{\mathbb{Z}_{2}}(A_{1,1} \otimes A_{1,23})}
\expandafter\def\csname voaname@371\endcsname{A_{1,1} \otimes G_{2,3}}
\expandafter\def\csname voaname@372\endcsname{(A_{1,1} \otimes G_{2,3})/\!/\mathbb{Z}_{2}}
\expandafter\def\csname voaname@374\endcsname{(A_{1,1} \otimes G_{2,3})/\!/S_3}
\expandafter\def\csname voaname@375\endcsname{A_{1,1} \otimes (G_{2,3}/\!/\mathbb{Z}_{3})}
\expandafter\def\csname voaname@376\endcsname{\mathrm{Com}(A_{1,1}, G_{2,3}/\!/\mathbb{Z}_{3})}
\expandafter\def\csname voaname@377\endcsname{A_{2,1} \otimes G_{2,2}}
\expandafter\def\csname voaname@378\endcsname{\mathrm{Com}(E_{6,1} \otimes \mathrm{Ex}_{\mathbb{Z}_{2}}(A_{1,1} \otimes A_{1,7}), V_{E_8}^{\otimes 2})}
\expandafter\def\csname voaname@379\endcsname{A_{1,1} \otimes V_{\sqrt{6}\mathbb{Z}}}
\expandafter\def\csname voaname@380\endcsname{A_{1,1} \otimes A_{5,1}}
\expandafter\def\csname voaname@381\endcsname{A_{1,1}^{\otimes 2} \otimes A_{2,1}}
\expandafter\def\csname voaname@382\endcsname{A_{1,1}^{\otimes 2} \otimes E_{6,1}}
\expandafter\def\csname voaname@383\endcsname{\mathrm{Ex}_{\mathbb{Z}_{2}}(D_{7,1} \otimes V_{\sqrt{12}\mathbb{Z}})}
\expandafter\def\csname voaname@384\endcsname{A_{2,1} \otimes D_{6,1}}
\expandafter\def\csname voaname@385\endcsname{E_{7,1} \otimes V_{\sqrt{6}\mathbb{Z}}}
\expandafter\def\csname voaname@386\endcsname{\mathrm{Ex}_{\mathbb{Z}_{2}}(A_{3,1} \otimes V_{\sqrt{12}\mathbb{Z}})}
\expandafter\def\csname voaname@387\endcsname{B_{2,1} \otimes D_{4,1}}
\expandafter\def\csname voaname@388\endcsname{A_{1,2} \otimes D_{4,1}}
\expandafter\def\csname voaname@389\endcsname{B_{3,1} \otimes D_{4,1}}
\expandafter\def\csname voaname@390\endcsname{D_{4,1} \otimes \mathcal{M}(4,3)}
\expandafter\def\csname voaname@391\endcsname{A_{1,1} \otimes B_{2,2}}
\expandafter\def\csname voaname@392\endcsname{V_{\Lambda_{392}}^{\mathbb{Z}_{2}}}
\expandafter\def\csname voaname@394\endcsname{G_{2,5}/\!/\mathbb{Z}_{3}}
\expandafter\def\csname voaname@396\endcsname{G_{2,5}}
\expandafter\def\csname voaname@398\endcsname{\mathrm{Ex}(A_{5,1} \otimes \mathrm{Com}(A_{2,5}, G_{2,5}))}
\expandafter\def\csname voaname@399\endcsname{\mathrm{Ex}_{\mathbb{Z}_{4}}(D_{7,1} \otimes V_{\sqrt{36}\mathbb{Z}})\langle A_{1,4} \otimes A_{1,3} \otimes A_{1,1}\rangle}
\expandafter\def\csname voaname@400\endcsname{\mathrm{Ex}(\mathrm{Ex}_{\mathbb{Z}_{4}}(D_{7,1} \otimes V_{\sqrt{36}\mathbb{Z}})\langle A_{1,4} \otimes A_{1,3} \otimes A_{1,1}\rangle^{\mathbb{Z}_{2}})}
\expandafter\def\csname voaname@401\endcsname{A_{8,1}\langle A_{1,120}\rangle}
\expandafter\def\csname voaname@403\endcsname{A_{2,1} \otimes \mathrm{Ex}_{\mathbb{Z}_{2}}(A_{1,1} \otimes A_{1,7})}
\expandafter\def\csname voaname@404\endcsname{\mathrm{Ex}_{\mathbb{Z}_{2}}(D_{5,1} \otimes V_{\sqrt{12}\mathbb{Z}})}
\expandafter\def\csname voaname@405\endcsname{A_{2,1} \otimes D_{4,1}}
\expandafter\def\csname voaname@406\endcsname{\mathrm{Ex}_{\mathbb{Z}_{2}}(V_{\sqrt{4}\mathbb{Z}} \otimes V_{\sqrt{12}\mathbb{Z}})}
\expandafter\def\csname voaname@407\endcsname{B_{2,2} \otimes G_{2,1}}
\expandafter\def\csname voaname@408\endcsname{A_{3,1} \otimes B_{2,1}}
\expandafter\def\csname voaname@409\endcsname{A_{1,2} \otimes D_{5,1}}
\expandafter\def\csname voaname@410\endcsname{B_{5,1} \otimes V_{\sqrt{4}\mathbb{Z}}}
\expandafter\def\csname voaname@411\endcsname{A_{1,2} \otimes V_{\sqrt{4}\mathbb{Z}}}
\expandafter\def\csname voaname@412\endcsname{B_{3,1} \otimes V_{\sqrt{4}\mathbb{Z}}}
\expandafter\def\csname voaname@413\endcsname{A_{3,1} \otimes B_{4,1}}
\expandafter\def\csname voaname@414\endcsname{D_{7,1} \otimes \mathcal{M}(4,3)}
\expandafter\def\csname voaname@415\endcsname{A_{3,1} \otimes \mathcal{M}(4,3)}
\expandafter\def\csname voaname@416\endcsname{\mathrm{Com}(A_{1,5} \otimes E_{7,1}, V_{E_8}^{\otimes 2})}
\expandafter\def\csname voaname@417\endcsname{A_{1,1} \otimes \mathrm{Ex}_{\mathbb{Z}_{3}}(A_{5,1} \otimes \mathcal{M}(7,6)_D)}
\expandafter\def\csname voaname@418\endcsname{A_{1,1} \otimes A_{1,5}}
\expandafter\def\csname voaname@419\endcsname{\mathrm{Ex}_{\mathbb{Z}_{6}}(A_{3,1} \otimes \mathcal{M}(7,6)_D \otimes V_{\sqrt{12}\mathbb{Z}})}
\expandafter\def\csname voaname@420\endcsname{\mathrm{Ex}_{\mathbb{Z}_{2}}(A_{1,1} \otimes A_{1,5} \otimes D_{4,1})}
\expandafter\def\csname voaname@421\endcsname{A_{1,1} \otimes \mathrm{Ex}_{\mathbb{Z}_{2}}(\mathcal{M}(5,4) \otimes V_{\sqrt{4}\mathbb{Z}})}
\expandafter\def\csname voaname@422\endcsname{A_{1,3} \otimes B_{2,1}}
\expandafter\def\csname voaname@423\endcsname{A_{1,1} \otimes G_{2,1} \otimes \mathcal{M}(4,3)}
\expandafter\def\csname voaname@424\endcsname{B_{3,1} \otimes C_{3,1}}
\expandafter\def\csname voaname@425\endcsname{A_{1,1} \otimes A_{1,2} \otimes F_{4,1}}
\expandafter\def\csname voaname@426\endcsname{A_{1,1} \otimes \mathrm{Ex}_{\mathbb{Z}_{2}}(D_{6,1} \otimes \mathcal{M}(5,4))}
\expandafter\def\csname voaname@427\endcsname{E_{7,1} \otimes \mathcal{M}(5,4)}
\expandafter\def\csname voaname@428\endcsname{B_{2,1} \otimes C_{3,1}}
\expandafter\def\csname voaname@429\endcsname{A_{1,1} \otimes \mathrm{Ex}_{\mathbb{Z}_{2}}(D_{5,1} \otimes \mathcal{M}(5,4))}
\expandafter\def\csname voaname@430\endcsname{A_{1,1} \otimes F_{4,1} \otimes \mathcal{M}(4,3)}
\expandafter\def\csname voaname@431\endcsname{A_{1,1} \otimes \mathrm{Ex}_{\mathbb{Z}_{2}}(A_{1,1}^{\otimes 2} \otimes \mathcal{M}(5,4))}
\expandafter\def\csname voaname@432\endcsname{A_{1,1} \otimes A_{1,2} \otimes G_{2,1}}
\expandafter\def\csname voaname@433\endcsname{A_{1,3} \otimes B_{3,1}}
\expandafter\def\csname voaname@434\endcsname{A_{1,1} \otimes \mathcal{M}(5,4)}
\expandafter\def\csname voaname@435\endcsname{A_{1,2} \otimes A_{1,3}}
\expandafter\def\csname voaname@436\endcsname{A_{1,3} \otimes \mathcal{M}(4,3)}
\expandafter\def\csname voaname@437\endcsname{A_{1,2} \otimes C_{3,1}}
\expandafter\def\csname voaname@438\endcsname{A_{1,1} \otimes \mathrm{Ex}_{\mathbb{Z}_{2}}(D_{4,1} \otimes \mathcal{M}(5,4))}
\expandafter\def\csname voaname@439\endcsname{A_{1,1} \otimes B_{3,1} \otimes G_{2,1}}
\expandafter\def\csname voaname@440\endcsname{A_{1,3} \otimes B_{5,1}}
\expandafter\def\csname voaname@441\endcsname{A_{1,1} \otimes \mathrm{Ex}_{\mathbb{Z}_{2}}(A_{3,1} \otimes \mathcal{M}(5,4))}
\expandafter\def\csname voaname@442\endcsname{C_{3,1} \otimes \mathcal{M}(4,3)}
\expandafter\def\csname voaname@443\endcsname{A_{1,1} \otimes B_{2,1} \otimes G_{2,1}}
\expandafter\def\csname voaname@444\endcsname{A_{1,3} \otimes B_{4,1}}
\expandafter\def\csname voaname@445\endcsname{A_{1,1} \otimes \mathrm{Ex}_{\mathbb{Z}_{3}}(A_{2,6})}
\expandafter\def\csname voaname@446\endcsname{A_{1,1} \otimes \mathrm{Ex}_{\mathbb{Z}_{8}}(A_{1,1} \otimes \mathrm{PF}_{16})}
\expandafter\def\csname voaname@447\endcsname{A_{1,1} \otimes \mathrm{Ex}_{\mathbb{Z}_{2}}(A_{1,16})}
\expandafter\def\csname voaname@448\endcsname{\mathrm{Ex}_{\mathbb{Z}_{4}}(\mathrm{PF}_{16})}
\expandafter\def\csname voaname@449\endcsname{V_{\Lambda_{449}}^+}
\expandafter\def\csname voaname@450\endcsname{V_{\Lambda_{450}}^+}
\expandafter\def\csname voaname@451\endcsname{V_{\Lambda_{451}}^+}
\expandafter\def\csname voaname@452\endcsname{G_{2,1} \otimes \mathrm{Ex}_{\mathbb{Z}_{3}}(\mathcal{M}(6,5)_D \otimes \mathcal{M}(7,6)_D)}
\expandafter\def\csname voaname@453\endcsname{G_{2,1} \otimes \mathrm{Ex}_{\mathbb{Z}_{2}}(A_{1,3} \otimes A_{1,5})}
\expandafter\def\csname voaname@454\endcsname{\mathrm{Com}(A_{1,8}, \mathrm{Ex}_{\mathbb{Z}_{2}}(A_{1,5} \otimes E_{7,1}))}
\expandafter\def\csname voaname@455\endcsname{G_{2,1} \otimes \mathrm{Ex}_{\mathbb{Z}_{3}}(A_{2,2} \otimes \mathcal{M}(7,6)_D)}
\expandafter\def\csname voaname@456\endcsname{\mathrm{Com}(F_{4,1} \otimes \mathrm{Ex}_{\mathbb{Z}_{2}}(A_{1,3} \otimes A_{1,5}), V_{E_8}^{\otimes 2})}
\expandafter\def\csname voaname@457\endcsname{F_{4,1} \otimes \mathrm{Ex}_{\mathbb{Z}_{3}}(\mathcal{M}(6,5)_D \otimes \mathcal{M}(7,6)_D)}
\expandafter\def\csname voaname@458\endcsname{\mathrm{Com}(A_{1,11}, V_{E_8})}
\expandafter\def\csname voaname@459\endcsname{\mathrm{Ex}_{\mathbb{Z}_{33}}(A_{2,1} \otimes V_{\sqrt{66}\mathbb{Z}} \otimes \mathrm{PF}_{11})}
\expandafter\def\csname voaname@460\endcsname{A_{1,1} \otimes \mathrm{Ex}_{\mathbb{Z}_{2}}(A_{1,1} \otimes A_{1,11})}
\expandafter\def\csname voaname@461\endcsname{\mathrm{Com}(A_{1,1} \otimes \mathrm{Ex}_{\mathbb{Z}_{2}}(A_{1,1} \otimes A_{1,11}), V_{E_8})}
\expandafter\def\csname voaname@462\endcsname{A_{1,11}}
\expandafter\def\csname voaname@463\endcsname{A_{1,1}^{\otimes 2} \otimes A_{1,2}}
\expandafter\def\csname voaname@464\endcsname{A_{1,1}^{\otimes 2} \otimes B_{2,1}}
\expandafter\def\csname voaname@465\endcsname{A_{1,1}^{\otimes 2} \otimes B_{5,1}}
\expandafter\def\csname voaname@466\endcsname{A_{1,2} \otimes D_{6,1}}
\expandafter\def\csname voaname@467\endcsname{A_{1,1}^{\otimes 2} \otimes B_{3,1}}
\expandafter\def\csname voaname@468\endcsname{A_{1,1}^{\otimes 2} \otimes B_{4,1}}
\expandafter\def\csname voaname@469\endcsname{D_{6,1} \otimes \mathcal{M}(4,3)}
\expandafter\def\csname voaname@470\endcsname{A_{1,1}^{\otimes 2} \otimes \mathcal{M}(4,3)}
\expandafter\def\csname voaname@471\endcsname{A_{2,1} \otimes D_{5,1}}
\expandafter\def\csname voaname@472\endcsname{\mathrm{Ex}_{\mathbb{Z}_{2}}(D_{6,1} \otimes V_{\sqrt{12}\mathbb{Z}})}
\expandafter\def\csname voaname@473\endcsname{E_{6,1} \otimes V_{\sqrt{4}\mathbb{Z}}}
\expandafter\def\csname voaname@474\endcsname{A_{2,1} \otimes A_{3,1}}
\expandafter\def\csname voaname@475\endcsname{\mathrm{Ex}_{\mathbb{Z}_{2}}(D_{4,1} \otimes V_{\sqrt{12}\mathbb{Z}})}
\expandafter\def\csname voaname@476\endcsname{A_{2,1} \otimes V_{\sqrt{4}\mathbb{Z}}}
\expandafter\def\csname voaname@477\endcsname{\mathrm{Ex}_{\mathbb{Z}_{2}}(A_{1,1}^{\otimes 2} \otimes V_{\sqrt{12}\mathbb{Z}})}
\expandafter\def\csname voaname@478\endcsname{\mathrm{Ex}_{\mathbb{Z}_{2}}(A_{1,1} \otimes A_{1,3} \otimes B_{2,2})}
\expandafter\def\csname voaname@479\endcsname{\mathrm{Com}(\mathrm{Ex}_{\mathbb{Z}_{2}}(A_{1,1} \otimes A_{1,5} \otimes D_{5,1}), V_{E_8}^{\otimes 2})}
\expandafter\def\csname voaname@480\endcsname{\mathrm{Ex}_{\mathbb{Z}_{6}}(D_{6,1} \otimes \mathcal{M}(7,6)_D \otimes V_{\sqrt{12}\mathbb{Z}})}
\expandafter\def\csname voaname@481\endcsname{\mathrm{Ex}_{\mathbb{Z}_{3}}(E_{6,1} \otimes \mathcal{M}(7,6)_D) \otimes \mathrm{Ex}_{\mathbb{Z}_{2}}(V_{\sqrt{16}\mathbb{Z}})}
\expandafter\def\csname voaname@482\endcsname{\mathrm{Ex}_{\mathbb{Z}_{2}}(A_{1,1} \otimes A_{1,5} \otimes A_{3,1})}
\expandafter\def\csname voaname@483\endcsname{\mathrm{Ex}_{\mathbb{Z}_{6}}(D_{4,1} \otimes \mathcal{M}(7,6)_D \otimes V_{\sqrt{12}\mathbb{Z}})}
\expandafter\def\csname voaname@484\endcsname{\mathrm{Ex}_{\mathbb{Z}_{2}}(A_{1,1} \otimes A_{1,5} \otimes V_{\sqrt{4}\mathbb{Z}})}
\expandafter\def\csname voaname@485\endcsname{\mathrm{Ex}_{\mathbb{Z}_{6}}(A_{1,1}^{\otimes 2} \otimes \mathcal{M}(7,6)_D \otimes V_{\sqrt{12}\mathbb{Z}})}
\expandafter\def\csname voaname@486\endcsname{\mathrm{Ex}_{\mathbb{Z}_{3}}(\mathcal{M}(7,6)_D \otimes V_{\sqrt{12}\mathbb{Z}})}
\expandafter\def\csname voaname@487\endcsname{\mathrm{Ex}_{\mathbb{Z}_{2}}(A_{1,40})/\!/(\mathbb{Z}_{2}\times\mathbb{Z}_{2})}
\expandafter\def\csname voaname@488\endcsname{\mathrm{Ex}_{\mathbb{Z}_{40}}(V_{\sqrt{20}\mathbb{Z}} \otimes \mathrm{PF}_{40})}
\expandafter\def\csname voaname@490\endcsname{\mathrm{Ex}_{\mathbb{Z}_{2}}(A_{1,40})}
\expandafter\def\csname voaname@491\endcsname{\mathrm{Com}(\mathrm{Ex}_{\mathbb{Z}_{2}}(A_{1,40}), V_{E_8})}
\expandafter\def\csname voaname@492\endcsname{\mathrm{Ex}_{\mathbb{Z}_{2}}(C_{3,1} \otimes V_{\sqrt{10}\mathbb{Z}})^{\mathbb{Z}_{2}}}
\expandafter\def\csname voaname@493\endcsname{\mathrm{Ex}_{\mathbb{Z}_{2}}(A_{1,3} \otimes V_{\sqrt{10}\mathbb{Z}})^{\mathbb{Z}_{2}}}
\expandafter\def\csname voaname@494\endcsname{D_{4,1}^{S_{3}}}
\expandafter\def\csname voaname@495\endcsname{D_{4,1}^{S_{3}}}
\expandafter\def\csname voaname@496\endcsname{D_{4,1}^{S_{3}}}
\expandafter\def\csname voaname@497\endcsname{\mathrm{Com}(\mathrm{Ex}_{\mathbb{Z}_{2}}(A_{1,7} \otimes C_{5,1}), V_{D_{16}^+})}
\expandafter\def\csname voaname@498\endcsname{\mathrm{Ex}_{\mathbb{Z}_{2}}(A_{1,5} \otimes A_{1,7})}
\expandafter\def\csname voaname@499\endcsname{\mathrm{Ex}_{\mathbb{Z}_{14}}(A_{1,2} \otimes V_{\sqrt{28}\mathbb{Z}} \otimes \mathrm{PF}_{7})}
\expandafter\def\csname voaname@500\endcsname{\mathcal{M}(4,3) \otimes \mathrm{Ex}_{\mathbb{Z}_{2}}(A_{1,1} \otimes A_{1,7})}
\expandafter\def\csname voaname@501\endcsname{\mathrm{Ex}_{\mathbb{Z}_{14}}(\mathcal{M}(4,3) \otimes V_{\sqrt{28}\mathbb{Z}} \otimes \mathrm{PF}_{7})}
\expandafter\def\csname voaname@502\endcsname{B_{4,1} \otimes \mathrm{Ex}_{\mathbb{Z}_{2}}(A_{1,1} \otimes A_{1,7})}
\expandafter\def\csname voaname@503\endcsname{(B_{4,1} \otimes \mathrm{Ex}_{\mathbb{Z}_{2}}(A_{1,1} \otimes A_{1,7}))/\!/\mathbb{Z}_{2}}
\expandafter\def\csname voaname@504\endcsname{\mathrm{Ex}(V_{\sqrt{4}\mathbb{Z}} \otimes \mathrm{Com}(B_{4,1} \otimes G_{2,2}, V_{E_8}^{\otimes 2}))}
\expandafter\def\csname voaname@505\endcsname{\mathrm{Ex}_{\mathbb{Z}_{14}}(B_{5,1} \otimes V_{\sqrt{28}\mathbb{Z}} \otimes \mathrm{PF}_{7})}
\expandafter\def\csname voaname@506\endcsname{\mathrm{Com}(\mathrm{Ex}_{\mathbb{Z}_{2}}(A_{1,2} \otimes A_{1,7} \otimes E_{7,1}), V_{E_8}^{\otimes 2})}
\expandafter\def\csname voaname@507\endcsname{G_{2,2} \otimes \mathcal{M}(4,3)}
\expandafter\def\csname voaname@508\endcsname{B_{3,1} \otimes \mathrm{Ex}_{\mathbb{Z}_{2}}(A_{1,1} \otimes A_{1,7})}
\expandafter\def\csname voaname@509\endcsname{\mathrm{Ex}_{\mathbb{Z}_{14}}(B_{4,1} \otimes V_{\sqrt{28}\mathbb{Z}} \otimes \mathrm{PF}_{7})}
\expandafter\def\csname voaname@510\endcsname{\mathrm{Com}(B_{4,1} \otimes G_{2,2}, V_{E_8}^{\otimes 2})}
\expandafter\def\csname voaname@511\endcsname{\mathrm{Ex}(V_{\sqrt{4}\mathbb{Z}} \otimes \mathrm{Com}(A_{1,2} \otimes \mathrm{Ex}_{\mathbb{Z}_{2}}(A_{1,1} \otimes A_{1,7}), V_{E_8}))}
\expandafter\def\csname voaname@512\endcsname{A_{1,2} \otimes G_{2,2}}
\expandafter\def\csname voaname@513\endcsname{\mathrm{Ex}(A_{3,1} \otimes \mathrm{Com}(A_{1,2} \otimes \mathrm{Ex}_{\mathbb{Z}_{2}}(A_{1,1} \otimes A_{1,7}), V_{E_8}))}
\expandafter\def\csname voaname@514\endcsname{B_{2,1} \otimes \mathrm{Ex}_{\mathbb{Z}_{2}}(A_{1,1} \otimes A_{1,7})}
\expandafter\def\csname voaname@515\endcsname{\mathrm{Ex}_{\mathbb{Z}_{14}}(B_{3,1} \otimes V_{\sqrt{28}\mathbb{Z}} \otimes \mathrm{PF}_{7})}
\expandafter\def\csname voaname@516\endcsname{\mathrm{Com}(A_{1,2} \otimes \mathrm{Ex}_{\mathbb{Z}_{2}}(A_{1,1} \otimes A_{1,7}), V_{E_8})}
\expandafter\def\csname voaname@517\endcsname{A_{1,2} \otimes \mathrm{Ex}_{\mathbb{Z}_{2}}(A_{1,1} \otimes A_{1,7})}
\expandafter\def\csname voaname@518\endcsname{\mathrm{Ex}_{\mathbb{Z}_{14}}(B_{2,1} \otimes V_{\sqrt{28}\mathbb{Z}} \otimes \mathrm{PF}_{7})}
\expandafter\def\csname voaname@519\endcsname{B_{2,1} \otimes G_{2,2}}
\expandafter\def\csname voaname@520\endcsname{\mathrm{Ex}(D_{4,1} \otimes \mathrm{Com}(A_{1,2} \otimes \mathrm{Ex}_{\mathbb{Z}_{2}}(A_{1,1} \otimes A_{1,7}), V_{E_8}))}
\expandafter\def\csname voaname@521\endcsname{A_{1,2} \otimes \mathrm{Ex}_{\mathbb{Z}_{2}}(A_{1,8})}
\expandafter\def\csname voaname@522\endcsname{\mathrm{Ex}_{\mathbb{Z}_{4}}(B_{2,1} \otimes \mathrm{PF}_{8})}
\expandafter\def\csname voaname@523\endcsname{\mathrm{Ex}_{\mathbb{Z}_{2}}(A_{1,3}^{\otimes 2} \otimes \mathcal{M}(4,3))}
\expandafter\def\csname voaname@524\endcsname{B_{2,1} \otimes \mathrm{Ex}_{\mathbb{Z}_{2}}(A_{1,8})}
\expandafter\def\csname voaname@525\endcsname{\mathrm{Ex}_{\mathbb{Z}_{4}}(B_{3,1} \otimes \mathrm{PF}_{8})}
\expandafter\def\csname voaname@526\endcsname{\mathrm{Ex}_{\mathbb{Z}_{2}}(A_{1,3}^{\otimes 2} \otimes B_{3,1})}
\expandafter\def\csname voaname@527\endcsname{A_{1,2} \otimes G_{2,1}^{\otimes 2}}
\expandafter\def\csname voaname@528\endcsname{\mathrm{Ex}_{\mathbb{Z}_{8}}(A_{1,2} \otimes D_{5,1} \otimes \mathrm{PF}_{8})}
\expandafter\def\csname voaname@529\endcsname{B_{5,1} \otimes \mathrm{Ex}_{\mathbb{Z}_{2}}(A_{1,8})}
\expandafter\def\csname voaname@530\endcsname{F_{4,1} \otimes \mathrm{Ex}_{\mathbb{Z}_{2}}(A_{1,1}^{\otimes 2} \otimes \mathcal{M}(5,4))}
\expandafter\def\csname voaname@531\endcsname{\mathrm{Ex}_{\mathbb{Z}_{4}}(B_{6,1} \otimes \mathrm{PF}_{8})}
\expandafter\def\csname voaname@532\endcsname{\mathrm{Ex}_{\mathbb{Z}_{2}}(A_{1,2} \otimes A_{1,3}^{\otimes 2})}
\expandafter\def\csname voaname@533\endcsname{B_{3,1} \otimes \mathrm{Ex}_{\mathbb{Z}_{2}}(A_{1,8})}
\expandafter\def\csname voaname@534\endcsname{\mathrm{Ex}_{\mathbb{Z}_{4}}(B_{4,1} \otimes \mathrm{PF}_{8})}
\expandafter\def\csname voaname@535\endcsname{F_{4,1} \otimes \mathcal{M}(5,4)}
\expandafter\def\csname voaname@536\endcsname{\mathrm{Ex}_{\mathbb{Z}_{2}}(A_{1,3}^{\otimes 2} \otimes B_{2,1})}
\expandafter\def\csname voaname@537\endcsname{G_{2,1}^{\otimes 2} \otimes \mathcal{M}(4,3)}
\expandafter\def\csname voaname@538\endcsname{B_{4,1} \otimes \mathrm{Ex}_{\mathbb{Z}_{2}}(A_{1,8})}
\expandafter\def\csname voaname@539\endcsname{\mathrm{Ex}_{\mathbb{Z}_{8}}(D_{5,1} \otimes \mathcal{M}(4,3) \otimes \mathrm{PF}_{8})}
\expandafter\def\csname voaname@540\endcsname{F_{4,1} \otimes \mathrm{Ex}_{\mathbb{Z}_{2}}(\mathcal{M}(5,4) \otimes V_{\sqrt{4}\mathbb{Z}})}
\expandafter\def\csname voaname@541\endcsname{\mathrm{Ex}_{\mathbb{Z}_{4}}(B_{5,1} \otimes \mathrm{PF}_{8})}
\expandafter\def\csname voaname@542\endcsname{\mathrm{Ex}_{\mathbb{Z}_{4}}(\mathcal{M}(4,3) \otimes \mathrm{PF}_{8})}
\expandafter\def\csname voaname@543\endcsname{\mathrm{Ex}_{\mathbb{Z}_{4}}(A_{1,2} \otimes \mathrm{PF}_{8})}
\expandafter\def\csname voaname@544\endcsname{\mathcal{M}(4,3) \otimes \mathrm{Ex}_{\mathbb{Z}_{2}}(A_{1,8})}
\expandafter\def\csname voaname@545\endcsname{G_{2,1} \otimes \mathcal{M}(6,5)_D}
\expandafter\def\csname voaname@546\endcsname{A_{2,1} \otimes G_{2,1}^{\otimes 2}}
\expandafter\def\csname voaname@547\endcsname{\mathrm{Ex}_{\mathbb{Z}_{3}}(E_{6,1} \otimes \mathcal{M}(6,5)_D^{\otimes 2})}
\expandafter\def\csname voaname@548\endcsname{A_{2,1} \otimes \mathrm{Ex}_{\mathbb{Z}_{2}}(A_{1,8})}
\expandafter\def\csname voaname@549\endcsname{\mathrm{Com}(G_{2,1}, G_{2,3}/\!/\mathbb{Z}_{3})}
\expandafter\def\csname voaname@550A\endcsname{\mathrm{Com}(G_{2,1} \otimes G_{2,3}, V_{E_8}^{\otimes 2})}
\expandafter\def\csname voaname@550B\endcsname{\mathrm{Com}(G_{2,1} \otimes G_{2,3}, V_{D_{16}^+})}
\expandafter\def\csname voaname@551\endcsname{\mathrm{Com}(F_{4,1} \otimes G_{2,3}, V_{E_8}^{\otimes 2})}
\expandafter\def\csname voaname@552\endcsname{A_{2,2} \otimes G_{2,1}}
\expandafter\def\csname voaname@553\endcsname{F_{4,1} \otimes \mathcal{M}(6,5)_D}
\expandafter\def\csname voaname@554\endcsname{\mathrm{Ex}_{\mathbb{Z}_{2}}(A_{1,3} \otimes C_{3,1} \otimes \mathcal{M}(4,3))}
\expandafter\def\csname voaname@555\endcsname{G_{2,1} \otimes \mathrm{Ex}_{\mathbb{Z}_{2}}(A_{3,1} \otimes \mathcal{M}(5,4))}
\expandafter\def\csname voaname@556\endcsname{G_{2,1} \otimes \mathrm{Ex}_{\mathbb{Z}_{2}}(A_{1,1}^{\otimes 2} \otimes \mathcal{M}(5,4))}
\expandafter\def\csname voaname@557\endcsname{\mathrm{Ex}_{\mathbb{Z}_{2}}(A_{1,2} \otimes A_{1,3} \otimes C_{3,1})}
\expandafter\def\csname voaname@558\endcsname{G_{2,1} \otimes \mathrm{Ex}_{\mathbb{Z}_{2}}(D_{4,1} \otimes \mathcal{M}(5,4))}
\expandafter\def\csname voaname@559\endcsname{G_{2,1} \otimes \mathcal{M}(5,4)}
\expandafter\def\csname voaname@560\endcsname{G_{2,1} \otimes \mathrm{Ex}_{\mathbb{Z}_{2}}(\mathcal{M}(5,4) \otimes V_{\sqrt{4}\mathbb{Z}})}
\expandafter\def\csname voaname@561\endcsname{A_{1,1} \otimes \mathrm{Ex}_{\mathbb{Z}_{3}}(A_{2,2} \otimes \mathcal{M}(7,6)_D)}
\expandafter\def\csname voaname@562\endcsname{\mathrm{Ex}(A_{1,5} \otimes B_{2,1} \otimes \mathcal{M}(5,4))}
\expandafter\def\csname voaname@563\endcsname{A_{1,1} \otimes \mathrm{Ex}_{\mathbb{Z}_{2}}(A_{1,3} \otimes A_{1,5})}
\expandafter\def\csname voaname@564\endcsname{A_{1,5} \otimes G_{2,1}}
\expandafter\def\csname voaname@565\endcsname{A_{1,1} \otimes \mathrm{Ex}_{\mathbb{Z}_{3}}(\mathcal{M}(6,5)_D \otimes \mathcal{M}(7,6)_D)}
\expandafter\def\csname voaname@566\endcsname{A_{1,1} \otimes \mathrm{Ex}_{\mathbb{Z}_{2}}(A_{1,5} \otimes C_{3,1})}
\expandafter\def\csname voaname@567\endcsname{A_{1,5} \otimes F_{4,1}}
\expandafter\def\csname voaname@568\endcsname{G_{2,1} \otimes \mathrm{Ex}_{\mathbb{Z}_{8}}(A_{1,1} \otimes \mathrm{PF}_{16})}
\expandafter\def\csname voaname@569\endcsname{G_{2,1} \otimes \mathrm{Ex}_{\mathbb{Z}_{2}}(A_{1,16})}
\expandafter\def\csname voaname@570\endcsname{\mathrm{Com}(\mathrm{Ex}_{\mathbb{Z}_{2}}(A_{1,1} \otimes A_{1,3}) \otimes \mathrm{Ex}_{\mathbb{Z}_{3}}(A_{2,6}), V_{E_8}^{\otimes 2})}
\expandafter\def\csname voaname@571\endcsname{(F_{4,1} \otimes \mathrm{Ex}_{\mathbb{Z}_{2}}(A_{1,16}))/\!/\mathbb{Z}_{3}}
\expandafter\def\csname voaname@572\endcsname{F_{4,1} \otimes \mathrm{Ex}_{\mathbb{Z}_{8}}(A_{1,1} \otimes \mathrm{PF}_{16})}
\expandafter\def\csname voaname@573\endcsname{F_{4,1} \otimes \mathrm{Ex}_{\mathbb{Z}_{2}}(A_{1,16})}
\expandafter\def\csname voaname@574\endcsname{\mathrm{Ex}_{\mathbb{Z}_{6}}(D_{5,1} \otimes \mathcal{M}(7,6)_D \otimes V_{\sqrt{12}\mathbb{Z}})}
\expandafter\def\csname voaname@575\endcsname{\mathrm{Com}(\mathrm{Ex}_{\mathbb{Z}_{2}}(A_{1,1} \otimes A_{1,5} \otimes D_{6,1}), V_{E_8}^{\otimes 2})}
\expandafter\def\csname voaname@576\endcsname{\mathrm{Ex}_{\mathbb{Z}_{6}}(\mathcal{M}(7,6)_D \otimes V_{\sqrt{4}\mathbb{Z}} \otimes V_{\sqrt{12}\mathbb{Z}})}
\expandafter\def\csname voaname@577\endcsname{\mathrm{Ex}_{\mathbb{Z}_{2}}(A_{1,1}^{\otimes 3} \otimes A_{1,5})}
\expandafter\def\csname voaname@578\endcsname{\mathrm{Ex}(A_{2,4} \otimes \mathcal{M}(6,5)_D \otimes \mathcal{M}(14,13)_D)}
\expandafter\def\csname voaname@579\endcsname{\mathrm{Ex}_{\mathbb{Z}_{66}}(A_{1,3} \otimes A_{2,1} \otimes V_{\sqrt{66}\mathbb{Z}} \otimes \mathrm{PF}_{11})}
\expandafter\def\csname voaname@580\endcsname{G_{2,1} \otimes \mathrm{Ex}_{\mathbb{Z}_{2}}(A_{1,1} \otimes A_{1,11})}
\expandafter\def\csname voaname@581\endcsname{\mathrm{Com}(F_{4,1} \otimes \mathrm{Ex}_{\mathbb{Z}_{2}}(A_{1,1} \otimes A_{1,11}), V_{E_8}^{\otimes 2})}
\expandafter\def\csname voaname@582\endcsname{\mathrm{Com}(F_{4,1} \otimes \mathrm{Ex}_{\mathbb{Z}_{2}}(A_{1,1} \otimes A_{1,11}), V_{E_8}^{\otimes 2})}
\expandafter\def\csname voaname@583\endcsname{G_{2,1} \otimes \mathrm{Com}(\mathrm{Ex}_{\mathbb{Z}_{2}}(A_{1,1} \otimes A_{1,11}), V_{E_8})}
\expandafter\def\csname voaname@584\endcsname{\mathrm{Ex}(\mathcal{M}(5,4) \otimes \mathcal{M}(13,12)_{E_6})}
\expandafter\def\csname voaname@585\endcsname{\mathcal{M}(4,3) \otimes V_{\sqrt{4}\mathbb{Z}}}
\expandafter\def\csname voaname@586\endcsname{A_{3,1} \otimes B_{3,1}}
\expandafter\def\csname voaname@587\endcsname{B_{4,1} \otimes V_{\sqrt{4}\mathbb{Z}}}
\expandafter\def\csname voaname@588\endcsname{D_{5,1} \otimes \mathcal{M}(4,3)}
\expandafter\def\csname voaname@589\endcsname{B_{2,1} \otimes V_{\sqrt{4}\mathbb{Z}}}
\expandafter\def\csname voaname@590\endcsname{B_{2,1} \otimes D_{5,1}}
\expandafter\def\csname voaname@591\endcsname{B_{6,1} \otimes V_{\sqrt{4}\mathbb{Z}}}
\expandafter\def\csname voaname@592\endcsname{A_{1,2} \otimes A_{3,1}}
\expandafter\def\csname voaname@593\endcsname{V_{\Lambda_{593}}^{\mathbb{Z}_{2}}}
\expandafter\def\csname voaname@594\endcsname{V_{\Lambda_{594}}^+}
\expandafter\def\csname voaname@595\endcsname{V_{\Lambda_{595}}^+}
\expandafter\def\csname voaname@596\endcsname{\mathrm{Ex}_{\mathbb{Z}_{2}}(B_{2,2} \otimes V_{\sqrt{8}\mathbb{Z}})}
\DeclareRobustCommand{\voaname}[1]{\ifcsname voaname@#1\endcsname$\csname voaname@#1\endcsname$\else\PackageError{paper}{no name for candidate #1}{}\fi}
\DeclareRobustCommand{\nr}[1]{\hyperlink{cand:#1}{#1}}
\DeclareRobustCommand{\No}{No.}
\DeclareRobustCommand{\Nos}{Nos.}
\DeclareRobustCommand{\voa}[1]{\voaname{#1} (No.~\nr{#1})}
\DeclareRobustCommand{\cand}[1]{candidate \No~\nr{#1}}
\DeclareRobustCommand{\Cand}[1]{Candidate \No~\nr{#1}}

\newcommand{\papertitle}{The Landscape of Rational Conformal Field Theories II: Constructing VOAs}
\newcommand{\paperauthors}{Yu-Ping Wang$^{1}$, Yu-tin Huang$^{2,3,4}$, and Sungjay Lee$^{5}$}
\title{\papertitle}
\author{\paperauthors}
\date{}

\begin{document}

\begin{center}
	{\LARGE\bfseries\papertitle\par}
	\vspace{0.85em}
	{\large\paperauthors\par}
	\vspace{0.65em}
	{\small\itshape
		$^{1}$String Theory Group, National Taiwan University, Taipei 106, Taiwan\\
		$^{2}$Department of Physics and Center for Theoretical Physics, National Taiwan University,\\
		Taipei 10617, Taiwan\\
		$^{3}$Physics Division, National Center for Theoretical Sciences, Taipei 10617, Taiwan\\
		$^{4}$Max Planck-IAS-NTU Center for Particle Physics, Cosmology and Geometry,\\
		Taipei 10617, Taiwan\\
		$^{5}$School of Physics, Korea Institute for Advanced Study, Seoul 02455, Korea\par}
\end{center}

\begin{abstract}
	The chiral algebra of a rational conformal field theory is described by a vertex operator algebra (VOA). To map the landscape of these theories, we therefore ask which unitary rational VOAs exist when the central charge $c$ and the number $r$ of irreducible modules are small. In Part~I we listed the possible characters of such VOAs, using modular invariance and the fact that characters count states. For $1<c\le8$ and $2\le r\le12$ this gave $596$ candidates. We exclude ten candidates and establish $468$ realizations without additional hypotheses. {For the remaining $118$, our constructions rely on additional hypotheses to establish rationality or identify the characters. The main hypothesis is the completeness of the Anyon Atlas.} We count character vectors, allowing distinct VOAs to realize the same vector.

	For $574$ of the candidates we obtain the VOA from affine, lattice and Virasoro VOAs by well-known constructions: tensor products, extensions, orbifolds and commutants. For the remaining twelve we found no such construction, and we call their VOAs exotic. Several have the modular data of categories related to the Haagerup subfactor. We use fusion to establish unitarity even for modules that do not occur in the ambient lattice theory. Nine of the twelve are subalgebras of lattice VOAs with the same central charge. One of these nine, which realizes the Drinfeld center of the Haagerup category itself, was found recently by other authors. We construct the other eight, seven from explicit generators and one as an orbifold. The last three do not lie in any lattice VOA with the same central charge, and we construct them as commutants in the lattice VOA of $E_8\oplus E_8$. The accompanying website, \mbox{\url{https://voawiki.org}}, {will catalogue} the modular data, the characters and the identified VOAs.
\end{abstract}

\tableofcontents

\section{Introduction}\label{sec:intro}

A \emph{rational conformal field theory} (RCFT) is a two-dimensional conformal field theory whose states form finitely many irreducible representations of its symmetry algebra. RCFTs describe critical points of two-dimensional systems \cite{BelavinPolyakovZamolodchikov:1984} and the worldsheets of strings. The symmetry algebra has two parts, the fields that depend only on $z$ and those that depend only on $\bar z$. Each part is closed under operator products and is called a \emph{chiral algebra}. Once the two chiral algebras are known, it only remains to choose how their representations are combined. So to map the landscape of RCFTs, we first have to find out which chiral algebras exist. This is the aim of our two papers.

The precise mathematical description of a chiral algebra is a \emph{vertex operator algebra} (VOA) \cite{Borcherds:1986,FrenkelLepowskyMeurman:1988}. It consists of a vector space $V$ of states and a field $a(z)$ for every state $a$, which creates $a$ from the vacuum. One of the fields is the stress tensor. Its modes form a Virasoro algebra with central charge $c$, and they assign to every state a conformal weight. We build on three families. A Virasoro VOA is generated by the stress tensor alone. A \emph{lattice VOA} $V_L$ describes free bosons with momenta in a lattice $L$. An \emph{affine VOA} $X_{n,k}$ is generated by fields of weight one, called \emph{currents}, that form the simple Lie algebra $X_n$. The integer $k>0$, the \emph{level}, fixes the most singular term in their operator products. For $X=A,D,E$, $X_{n,1}$ is also the VOA of the root lattice, as in $E_{8,1}=V_{E_8}$.

The representations of the chiral algebra are the \emph{modules} of $V$, and $V$ is one of them. We consider VOAs that are \emph{unitary}, so that all norms in $V$ and its modules are positive, and \emph{rational}, so that there are finitely many irreducible modules and all others are sums of them. We write $r$ for the number of irreducible modules. The rules for multiplying (fusion) and exchanging (braiding) them form a \emph{modular tensor category} \cite{Huang:2008}.

A natural goal is to classify these VOAs by $c$ and $r$. For $c<1$, Kawahigashi and Longo classified the conformal nets, a description of chiral algebras by operator algebras \cite{KawahigashiLongo:2004}, and Dong and Lin the unitary VOAs \cite{DongLin:2015}. For $c=1$ the classification was completed by Gannon and Rayhaun \cite{GannonRayhaun:2026} and, assuming that one orbifold is rational, by Carpi, Gaudio and Giorgetti \cite{CarpiGaudioGiorgetti:2026}. For $r=1$ the central charge is a multiple of $8$. Dong and Mason treated $c=8$ and $c=16$ \cite{DongMason:holomorphic}. For $c=24$ Schellekens found the $71$ possible Lie algebras of the currents \cite{Schellekens:1993}, which van Ekeren, M\"oller and Scheithauer proved rigorously \cite{vanEkerenMoellerScheithauer:2020}. If there are currents, each of these Lie algebras belongs to exactly one VOA, by the work of many authors \cite{vanEkerenLamMoellerShimakura:2021}. Mukhi and Rayhaun classified all VOAs with $r=2$ and $c<25$ \cite{Mukhi:2022bte}, and Rayhaun those with $r=3$ and $c<\frac{120}7$ and with $r=4$ and $c<\frac{62}3$ \cite{Rayhaun:2023}.
This paper studies the range $1<c\le8$ and $2\le r\le12$, where the classification is open from $r=5$ on.

The two papers approach the classification through the \emph{characters} of the modules, the power series that count their states of each weight. Under modular transformations, the $r$ characters of a VOA turn into linear combinations of each other \cite{Zhu:1996}. The coefficients of these are determined by $c$ and the \emph{modular datum}, a set of numbers that describes fusion and braiding. This suggests two steps. The first is to list all sets of $r$ functions that transform like this and have non-negative integer coefficients \cite{MathurMukhiSen:1988,KaidiLinParraMartinez:2021}. The second is to decide which of them come from a VOA \cite{GaberdielHampapuraMukhi:2016,DasGowdigereMukhi:2022}.

Part~I \cite{CharacterBootstrap:2026} carries out the first step for $2\le r\le12$ and $1<c<24$. It takes the modular data from a database, the Anyon Atlas \cite{AnyonAtlas}, and shows that non-negative coefficients leave only finitely many possibilities. For $1<c\le8$ only $596$ of them pass all tests of Part~I. We call these the \emph{candidates}, numbered from $1$ to $596$. This paper carries out the second step.

\begin{thm}\label{thm:main}
Ten of the $596$ candidates are not the characters of any unitary rational VOA. {Of the remaining $586$ candidates, we realize $468$ without additional hypotheses. Our proofs for the other $118$ use one or more of the three hypotheses listed below.}
\end{thm}

\begin{table}[ht]\centering\small\renewcommand{\arraystretch}{1.12}
\setlength{\tabcolsep}{5pt}
\begin{tabular}{@{}l l r r l@{}}\toprule
 & & Candidates & No Hyp. & Section \\\midrule
Excluded & & $10$ & $10$ & \ref{sec:candidates} \\\midrule
Standard & tensor products of affine, lattice and Virasoro VOAs & $214$ & $214$ & \ref{sec:tensor} \\
 & extensions and gluings & $250$ & $199$ & \ref{sec:tensor} \\
 & fixed points of lattice VOAs & $36$ & $0$ & \ref{sec:fixed} \\
 & inner orbifolds & $16$ & $14$ & \ref{sec:inner} \\
 & commutants in lattice VOAs with $r=1$ & $45$ & $33$ & \ref{sec:commutants} \\
 & variants of the above, and their tensor products & $13$ & $7$ & \ref{sec:special} \\\midrule
Exotic & subalgebras of lattice VOAs with the same $c$ & $9$ & $1$ & \ref{sec:ex-where}--\ref{sec:ex-modules} \\
 & commutants in $V_{E_8}\otimes V_{E_8}$ & $3$ & $0$ & \ref{sec:ex-343}, \ref{sec:ex-pair} \\\midrule
Total & & $596$ & $478$ & \\\bottomrule
\end{tabular}
\caption{The result for the $596$ candidates. ``No Hyp.'' {counts the candidates settled without invoking Hypotheses~\ref{hyp:atlas}--\ref{hyp:kernels}, including the ten exclusions.} The rows sort the VOAs by the construction that we found. This choice is not unique: the same VOA can have other constructions, also of another type.}
\label{tab:main}
\end{table}

\noindent We call $574$ of the VOAs \emph{standard}, because they are obtained from known VOAs by well-known constructions (Table~\ref{tab:main}). An \emph{extension} enlarges a VOA by some of its own modules, and a \emph{gluing} joins two VOAs into a larger one in this way. The \emph{fixed points} are the states that are invariant under a symmetry. An \emph{orbifold} contains them and additional states, on which the fields are periodic only up to the symmetry. It is \emph{inner} if the symmetry is generated by currents. The \emph{commutant} of a VOA $W$ in a larger VOA consists of all states whose fields commute with those of $W$. We do not ask whether a VOA is the only one with its characters; for \Nos~\nr{364}, \nr{366} and \nr{550} we know two.

For the other twelve VOAs we found no such construction, and we call them \emph{exotic} (Table~\ref{tab:introexotic}). For most of them the modular tensor category was known before, but no VOA (Section~\ref{sec:ex-where}). The category and the characters show in which larger VOAs we can search. For nine of the twelve this is a lattice VOA with the same central charge. For seven of the nine we find a few states whose operator products close, for one we take an orbifold of an exotic VOA, and one was found recently by other authors \cite{Huang:Haagerup,Riesen:2026,Jiao:Haagerup}. For the last three no such lattice VOA exists. They are commutants in $V_{E_8}\otimes V_{E_8}$, but unlike in the standard cases, the VOA $W$ has to be found first.

\begin{table}[ht]\centering\small\renewcommand{\arraystretch}{1.12}\setlength{\tabcolsep}{4.5pt}
\begin{tabular}{@{}r c r l r r l l@{}}\toprule
\No & $c$ & $r$ & Currents & $\dim V_1$ & $\dim V_2$ & Constructed In & Hyp. \\\midrule
\nr{297} & $6$ & $10$ & $A_{1,56}$ & $3$ & $54$ & $A_{6,1}$ & \ref{hyp:atlas} \\
\nr{298} & $6$ & $10$ & $G_{2,2}$ & $14$ & $120$ & $A_{6,1}$ & \ref{hyp:atlas} \\
\nr{163} & $8$ & $8$ & $D_{4,1}\oplus\mathfrak u(1)$ & $29$ & $268$ & $\mathrm{Ex}_{\Z_2}(E_{7,1}\otimes V_{\sqrt{10}\Z})$ & \ref{hyp:atlas} \\
\nr{399} & $8$ & $12$ & $A_{1,1}\oplus A_{1,3}\oplus A_{1,4}$ & $9$ & $144$ & $\mathrm{Ex}_{\Z_4}(D_{7,1}\otimes V_{\sqrt{36}\Z})$ & \ref{hyp:atlas} \\
\nr{400} & $8$ & $12$ & $A_{2,1}\oplus G_{2,1}$ & $22$ & $222$ & orbifold of \No~\nr{399} & \ref{hyp:atlas} \\
\nr{401} & $8$ & $12$ & $A_{1,120}$ & $3$ & $123$ & $A_{8,1}$ & \ref{hyp:atlas} \\
\nr{269} & $8$ & $10$ & $A_{2,1}\oplus\mathfrak u(1)^2$ & $10$ & $123$ & $E_{7,1}\otimes A_{1,1}$ & \ref{hyp:atlas} \\
\nr{333} & $5$ & $11$ & none & $0$ & $20$ & $A_{5,1}$ & \ref{hyp:atlas} \\
\nr{366} & $8$ & $12$ & $A_{1,1}\oplus A_{1,39}$ or $A_{1,3}\oplus A_{1,13}$ & $6$ & $120$ & $E_{6,1}\otimes A_{2,1}$ \cite{Huang:Haagerup,Riesen:2026,Jiao:Haagerup} & ---{\textsuperscript{$\dagger$}} \\\midrule
\nr{341} & $\frac{32}5$ & $11$ & $D_{4,1}$ & $28$ & $160$ & $V_{E_8}\otimes V_{E_8}$ & \ref{hyp:atlas} \\
\nr{359} & $8$ & $12$ & $A_{3,1}\oplus\mathfrak u(1)$ & $16$ & $89$ & $V_{E_8}\otimes V_{E_8}$ & \ref{hyp:atlas}, \ref{hyp:kernels} \\
\nr{360} & $8$ & $12$ & $B_{4,1}\oplus\mathfrak u(1)$ & $37$ & $284$ & $V_{E_8}\otimes V_{E_8}$ & \ref{hyp:atlas}, \ref{hyp:commutant}, \ref{hyp:kernels} \\\bottomrule
\end{tabular}
\caption{The twelve exotic VOAs. ``Currents'' gives their Lie algebra with its levels. $V_1$ and $V_2$ are the spaces of states of weight one and two. {\textsuperscript{$\dagger$}The two realizations of \No~\nr{366} count once. Their complete unitarity follows from Arhancet~\cite[Theorems~6.1 and~7.13]{Arhancet:HaagerupCenterIII}.} $\mathrm{Ex}_G$ is an extension by modules that multiply like the group $G$, and $\sqrt N\Z$ is spanned by a vector of length $\sqrt N$.}
\label{tab:introexotic}
\end{table}

The realizations use three hypotheses, which we state precisely where we need them.
\begin{itemize}[itemsep=1pt,topsep=2pt,parsep=0pt]
	\item \emph{Hypothesis~\ref{hyp:atlas}:} the Anyon Atlas is complete, so that it contains the modular datum of every unitary rational VOA with $2\le r\le12$. Then we can find the modular datum of a VOA, and so its characters, by comparison ($96$ standard candidates and all exotic ones except \No~\nr{366}).
	\item \emph{Hypothesis~\ref{hyp:commutant}:} certain commutants are $C_2$-cofinite, and therefore rational (twelve standard candidates and \No~\nr{360}).

	\item \emph{Hypothesis~\ref{hyp:kernels}:} we found all states of small weight in \No~\nr{359}. They solve linear systems that are too large for us to solve rigorously. \No~\nr{360} also depends on this.
\end{itemize}

For the lattice constructions, unitarity of the vacuum representation alone does not settle unitarity of the other modules. {The proofs for the nine lattice cases rely on two recent preprints by Arhancet, both unrefereed at the time of writing. In seven cases we use Proposition~5.2 of~\cite{Arhancet:HaagerupNetsII} to obtain invariant inner products on the remaining modules by fusion (Appendix~\ref{app:moduleunitarity}).} For \Nos~\nr{163} and~\nr{269} the proof uses Hypothesis~\ref{hyp:atlas} to determine the decomposition of the ambient lattice VOA. {The inner orbifold of \No~\nr{399} gives the result for \No~\nr{400}. For \No~\nr{366} we use Arhancet's computer-assisted proof~\cite{Arhancet:HaagerupCenterIII}.}

{Under Hypothesis~\ref{hyp:atlas}, every unitary rational VOA with $1<c\le8$ and $2\le r\le12$ has the characters of one of the $586$ remaining candidates. Conversely, under Hypotheses~\ref{hyp:atlas}--\ref{hyp:kernels}, we realize all $586$.}

\begin{figure}[H]
\centering
\begin{tikzpicture}[
  x=1cm,y=1cm,font=\small,align=center,
  panel/.style={rounded corners=2pt,line width=.55pt,inner sep=4pt,
    draw=MidnightBlue!65,fill=MidnightBlue!4},
  stage/.style={panel,minimum width=13.3cm,minimum height=1.02cm},
  exotic/.style={panel,draw=TealBlue!85!black,fill=TealBlue!6},
  result/.style={panel,minimum width=7.6cm,minimum height=1.00cm,
    draw=ForestGreen!60!black,fill=ForestGreen!6},
  link/.style={draw=MidnightBlue!85!black,line width=.65pt,rounded corners=2pt},
  flow/.style={link,->,>=stealth}]
\tikzset{titlepanel/.style={fill=MidnightBlue,text=white}}
\node[panel,titlepanel,minimum width=13.3cm,minimum height=.72cm] (input) at (0,0)
  {\textbf{Part~II\quad$\vert$\quad $596$ candidate character vectors from Part~I\quad $1<c\le8$}};
\node[stage] (test) at (0,-1.28)
  {Test the candidates against necessary conditions (\S\ref{sec:candidates})\\
   \textbf{$10$ excluded \qquad $586$ remaining}};
\draw[flow] (input) -- (test);
\node[panel,minimum width=4.48cm,minimum height=3.99cm] (std) at (-5.53,-4.325)
  {\textbf{$574$ standard VOAs}\\[2pt]
   \S\ref{sec:standard}\\[6pt]
   Start from known VOAs.\\
   Take tensor products,\\
   extensions, fixed points,\\
   orbifolds or commutants.};
\node[exotic,minimum width=10.70cm,minimum height=.78cm] (ex) at (2.42,-2.72)
  {\textbf{$12$ exotic VOAs}\quad (\S\ref{sec:exotic})};
\draw[link] (test.south) -- (0,-2.05);
\foreach \side in {std,ex}
  \draw[flow] (0,-2.05) -| (\side.north);
\node[exotic,minimum width=5.85cm,minimum height=2.75cm] (lat) at (-.005,-4.945)
  {\textbf{$9$ lattice embeddings}\\[2pt]
   Use condensable algebras to\\
   predict the ambient lattice VOA.\\
   Construct seven from generators\\
   and one by orbifolding. Use the\\
   known realization of No.~366.};
\node[exotic,minimum width=4.52cm,minimum height=2.75cm] (cos) at (5.51,-4.945)
  {\textbf{$3$ commutants}\\[2pt]
   Find a subalgebra in\\
   $V_{E_8}\otimes V_{E_8}$ and take\\
   its commutant.\\
   Nos.~341, 359 and 360};
\draw[link] (ex.south) -- (2.42,-3.39);
\foreach \side in {lat,cos}
  \draw[flow] (2.42,-3.39) -| (\side.north);
\node[stage,draw=RawSienna!85!black,fill=RawSienna!6] (proof) at (0,-7.29)
  {Verify rationality of the VOA and unitarity of all modules.\\
   Determine the modular datum and match the characters to the candidate.};
\foreach \side in {std,lat,cos}
  \draw[flow] (\side.south) -- (\side.south |- proof.north);
\node[result] (free) at (-3.98,-8.85)
  {\textbf{$468$ realizations}\\without additional hypotheses};
\node[result] (cond) at (3.98,-8.85)
  {\textbf{$118$ realizations}\\using one or more of Hypotheses~\ref{hyp:atlas}--\ref{hyp:kernels}};
\draw[link] (proof.south) -- (0,-8.07);
\foreach \side in {free,cond}
  \draw[flow] (0,-8.07) -| (\side.north);
\end{tikzpicture}
\caption{From characters to VOAs. For the exotic lattice cases, the candidate data suggest where to look. We then verify the construction independently of that prediction. Each character vector counts once, even when several VOAs realize it.}
\label{fig:voa-construction}
\end{figure}
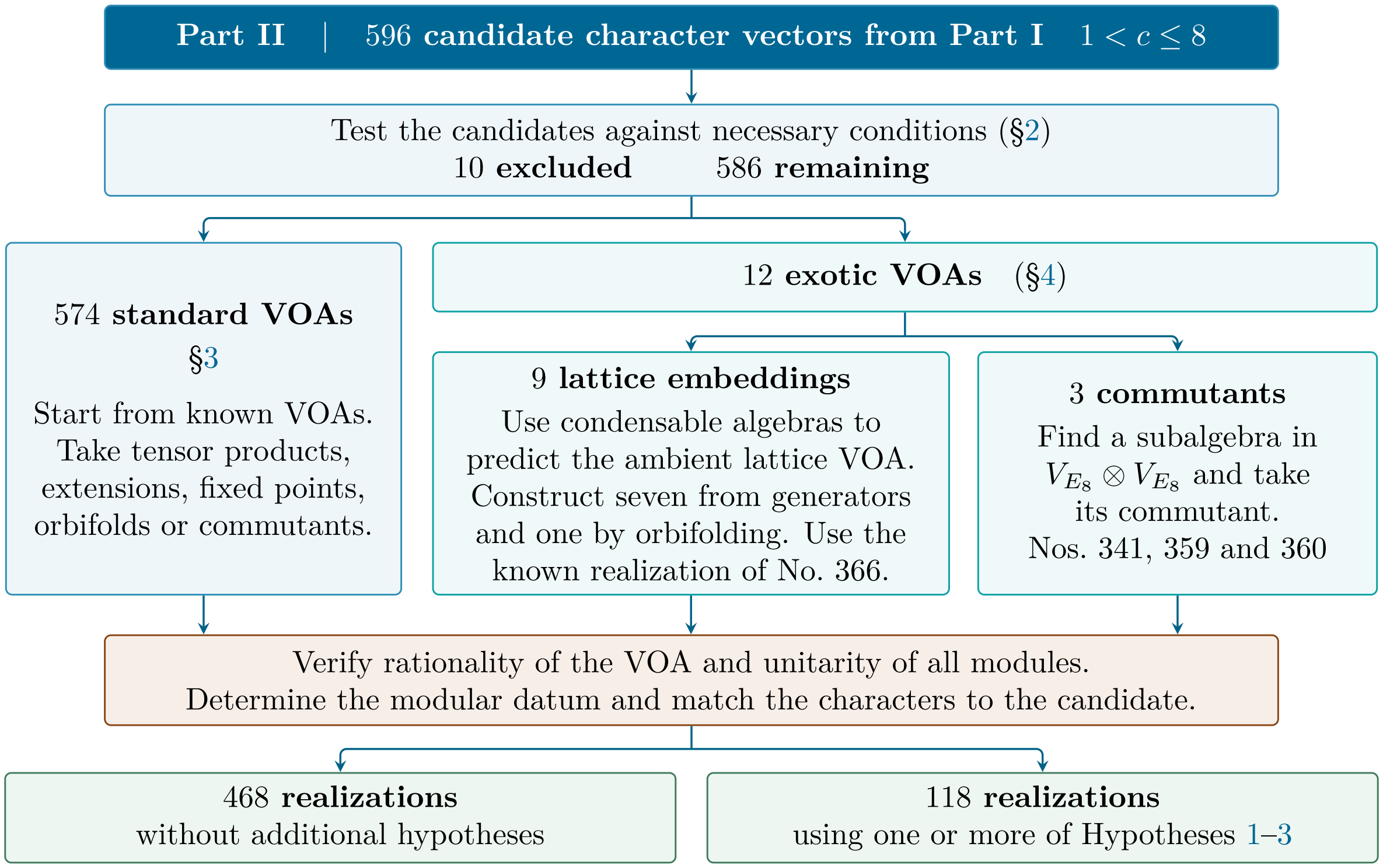

Figure~\ref{fig:voa-construction} shows how we pass from characters to VOAs. The rest of this section summarizes how Part~I obtains the candidates. Section~\ref{sec:candidates} excludes ten of them, Section~\ref{sec:standard} treats the standard VOAs and Section~\ref{sec:exotic} the exotic ones. Appendices~\ref{app:candidates} and~\ref{app:identifications} list the characters and standard VOAs; the others contain proofs. The accompanying website, \mbox{\url{https://voawiki.org}}, will catalogue all identified VOAs and the viable candidates of both papers, and it will be updated over time.

\subsection{Character Bootstrap}\label{sec:bootstrap}

The characters of the modules of a rational VOA transform into each other under modular transformations. Together with the fact that they count states, this restricts them so strongly that all possibilities can be listed when the central charge and the number of modules are small. The present paper starts from such a list for central charge $1<c\le8$ and at most twelve irreducible modules, and asks which of its entries come from an actual VOA. We now explain how the list is obtained; for details see our previous paper \cite{CharacterBootstrap:2026}.

We consider VOAs $V$ that are unitary and rational. Unitary means that $V$ and its modules have positive-definite inner products. Rational means that there are finitely many irreducible modules $M_0=V,M_1,\dots,M_{r-1}$ and that every module is a direct sum of them.\footnote{We also require the usual technical condition of $C_2$-cofiniteness, which guarantees that the characters converge and have the modular properties used below.} The number $r$ is called the \emph{rank}. Let $h_i$ be the lowest weight in $M_i$, so that $h_0=0$, and $h_i>0$ for the other modules. The character of $M_i$ counts its states by weight,
\begin{equation}
	\chi_i(\tau)=q^{h_i-c/24}\sum_{n\ge0}a_{i,n}\,q^n,\qquad q=\e^{2\pi i\tau},
	\label{eq:characters}
\end{equation}
where $a_{i,n}$ is the number of linearly independent states of weight $h_i+n$. We collect the characters of all irreducible modules into one \emph{character vector} $(\chi_0,\dots,\chi_{r-1})$.

Under $\tau\mapsto-1/\tau$ the characters turn into linear combinations of each other, with coefficients given by a constant matrix $S$ \cite{Zhu:1996}. Under $\tau\mapsto\tau+1$ each character is multiplied by the phase $\e^{2\pi i(h_i-c/24)}$. The matrix $S$ and the phases $\e^{2\pi ih_i}$ form the \emph{modular datum} of $V$. It determines each $h_i$ modulo $1$ and $c$ modulo $8$. The possible modular data of small rank have been listed without reference to VOAs. We can therefore fix a modular datum and ask which character vectors are compatible with it.

We take the modular data from the Anyon Atlas \cite{AnyonAtlas}, a database of modular data. It contains $614$ of them with $r\le12$ and with positive ratios $S_{0i}/S_{00}$, as unitarity requires. For each we choose the value of $c$ with $0<c\le8$. In $72$ cases $r=1$ or $c\le1$, and all VOAs are already known \cite{DongMason:holomorphic,DongLin:2015,KawahigashiLongo:2004,GannonRayhaun:2026,CarpiGaudioGiorgetti:2026}. For $r\le4$ the VOAs with $c\le8$ are also classified \cite{Mukhi:2022bte,Rayhaun:2023}, but we keep these cases in our list. The $542$ modular data with $r\ge2$ and $c>1$ are the subject of this paper. For each of them, the character vectors are found in three steps.
\begin{enumerate}[label=\textbf{Step \arabic*.},wide,labelindent=0pt,itemsep=4pt,topsep=4pt]
\item We use the modular transformations to reduce the infinitely many unknown coefficients $a_{i,n}$ to a few. The reason is that a character vector is determined by its terms with non-positive powers of $q$ \cite{BantayGannon:2007}. Indeed, if two vectors with the same transformation law agree in these terms, their difference contains only positive powers of $q$. It vanishes as $\tau\to i\infty$, and the transformation law then forces it to vanish everywhere. By \eqref{eq:characters}, these terms come from the states of weight at most $\frac c{24}$. Since $c\le8$, this is at most $\frac13$. One of these states is the vacuum, which appears exactly once. The numbers of the others are the only unknowns that remain. All other coefficients follow from them by the Riemann--Hilbert construction of \cite{CharacterBootstrap:2026}, which is based on the work of Bantay and Gannon \cite{BantayGannon:2007,Gannon:2013jua}. For each modular datum it gives a square matrix $\Xi(\tau)$, the \emph{fundamental matrix}. Each column of $\Xi$ is a vector of $q$-series that transforms in the same way as a character vector, and every character vector is a combination of the columns with constant coefficients,
\begin{equation}
	\chi(\tau)=\Xi(\tau)\,P,\qquad \chi=(\chi_0,\dots,\chi_{r-1})^{\mathsf T}.
	\label{eq:XiP}
\end{equation}
The constant vector $P$ contains the number $1$ for the vacuum, the unknown numbers of states, and zeros for the modules that have no state of weight at most $\frac c{24}$. The matrix $\Xi$ solves a linear differential equation, and it is fixed by the way its solutions must transform under $\tau\mapsto-1/\tau$ and $\tau\mapsto\tau+1$. Finding an equation whose solutions have prescribed transformations is known as a Riemann--Hilbert problem. The $q$-series in $\Xi$ turn out to have rational coefficients. By \eqref{eq:XiP}, the number of states at each weight in each module is therefore a linear function of the unknowns, up to a constant that comes from the vacuum. This also settles the lowest weights: the modular datum gives $h_i$ modulo $1$, and $h_i$ is the lowest of the allowed weights at which the number of states is not zero.

\item We impose that numbers of states are non-negative integers. A stronger statement holds: each $M_i$ is a direct sum of irreducible modules of the Virasoro algebra, and the multiplicity of each of these, the number of times that it occurs, is a non-negative integer. The multiplicities are again linear functions of the few unknowns, up to constants. Requiring them to be non-negative gives inequalities that bound every unknown from above and below. We compute these bounds by semidefinite programming, as in the modular bootstrap \cite{FriedanKeller:2013,CollierLinYin:2016,Bae:2017kcl}, and certify them in exact arithmetic \cite{CharacterBootstrap:2026}. We go through the finitely many integer values within the bounds and keep those for which the multiplicities are non-negative integers at every order in $q$. On $96$ of the $542$ modular data nothing is left, so no VOA has such a modular datum with this value of $c$. On the other $446$ we find $734$ character vectors. We count two character vectors as one if they differ only by a relabeling of the modules that preserves the modular datum. Counted one by one there are $971$. These are the admissible characters of \cite{CharacterBootstrap:2026}.

\item We test the states of weight one, called \emph{currents}. They form a Lie algebra $V_1$, which is a direct sum of simple and abelian Lie algebras. The character of $V$ tells us its dimension, $\dim V_1=a_{0,1}$. The currents generate an affine Lie algebra, in which each simple summand of $V_1$ has a level, a positive integer. If there are no currents, there is nothing to test and we keep the character vector. Otherwise we go through all Lie algebras of this dimension with all possible levels, and keep those that satisfy four conditions:
\begin{itemize}[itemsep=2pt,topsep=4pt]
	\item \emph{Central charge.} The currents account for a part of the central charge $c$, given by the Sugawara construction. The remaining part must be a value that a unitary theory can have, that is, zero, one of the values $\frac12,\frac7{10},\dots$ of the unitary minimal models, or at least $1$.
	\item
	\emph{Vacuum module.} The currents generate states of higher weight in $V$, and so does the stress tensor that belongs to the remaining part of $c$. At no weight can there be more of these states than the coefficient $a_{0,n}$ allows.
	\item \emph{Other modules.} The lowest states of $M_i$ form a representation of $V_1$. It must be a sum of representations that are allowed at the given levels, and the energy that the currents give to these states must not exceed $h_i$. If a simple summand of $V_1$ acts trivially on the lowest states, its currents create new states from them one weight higher, and $a_{i,1}$ must be large enough for these.
	\item \emph{Charges.} Fix one current. Its charges are the eigenvalues of its zero mode on the states of a module. For each module, the sums of the squares of the charges over the states of each conformal weight are the coefficients of a series in $q$. Up to a known correction, these series transform into each other as the characters do, but as modular forms of weight two \cite{KrauelMason:2015}. As in the first step, the coefficients at the lowest weights, here those of conformal weight at most $\frac c{24}+\frac16$, therefore determine all others. On the other hand, the sums cannot be arbitrary. The charges of a state give a lower bound for its energy, so each sum has an upper bound. If we take the current from the $\mathfrak{sl}_2$ of a long root, the states of each weight also form multiplets of this $\mathfrak{sl}_2$. In a suitable normalization, a multiplet of dimension $m$ contributes $\frac16m(m^2-1)$, so the sums are integers. All coefficients must satisfy these conditions, for every simple summand of $V_1$.
\end{itemize}
If no Lie algebra satisfies all four conditions, no VOA has this character vector, and we discard it. This leaves $597$ of the $734$ vectors, each with a short list of possible Lie algebras for $V_1$ if there are currents.
\end{enumerate}

 In \cite{CharacterBootstrap:2026} these $597$ character vectors are called candidates. They are also compared with known VOAs. Suppose that $V$ has one of these character vectors, and that $W$ is a VOA with central charge $24-c$ whose modular datum is the complex conjugate of that of $V$. Then the modules of $V$ and $W$ can be combined into a VOA of central charge $24$ whose only irreducible module is itself, and the numbers of currents of such VOAs are known \cite{Schellekens:1993}. Every known $W$ therefore gives a condition on the character vector of $V$. In general, this comparison assumes that the modular datum determines how the modules of $V$ and $W$ combine. One of the $597$ vectors violates such a condition, and for this vector we prove the assumption in Section~\ref{sec:excl-gluing}. The other $596$ are called viable candidates in \cite{CharacterBootstrap:2026}. They are the starting point of this paper. We number them from $1$ to $596$ and simply call them the \emph{candidates}. The numbers at each stage are
\begin{equation}
	\begin{array}{rcl}
		542\text{ modular data}&\xrightarrow{\ \text{steps 1 and 2}\ }&734\text{ character vectors}\\[3pt]
		&\xrightarrow{\ \text{step 3}\ }&\;597\text{ character vectors}\\[3pt]
		&\xrightarrow{\ \text{known VOAs}\ }&\;596\text{ candidates, on }435\text{ of the modular data.}
	\end{array}
	\label{eq:roadmap}
\end{equation}
Appendix~\ref{app:candidates} lists all candidates with their first coefficients.

{For each of the $542$ modular data at the prescribed central charge, our list contains every character vector that can arise from a VOA. Part~I also constructs the matrix $\Xi$ in a second, exact way and verifies that the two results agree in all $542$ cases. Certified bounds then reduce the enumeration to an exhaustive search over finitely many integer points~\cite[Appendix~C]{CharacterBootstrap:2026}. The subsequent exclusions use necessary conditions, including the gluing argument of Section~\ref{sec:excl-gluing}.} Conversely, a candidate need not come from a VOA. In Section~\ref{sec:candidates} we show that $10$ of the candidates do not; by convention, these stay on the list. The other $586$ do, some of them under hypotheses that we will state, and in Sections~\ref{sec:standard} and~\ref{sec:exotic} we give a VOA for each. We do not ask whether it is the only one with these characters.

\section{Character Candidates}\label{sec:candidates}

A candidate has passed the tests of Section~\ref{sec:bootstrap}, but these tests do not see everything. They compare numbers of states and charges with the possible Lie algebras $V_1$. Apart from the lowest states, they do not ask whether the modules of the VOA can be assembled from modules of the affine algebra that $V_1$ generates. In this section we ask this question and obtain the following result.

\begin{prop}\label{prop:excluded}
The $10$ candidates in Table~\ref{tab:excluded} are not the character vectors of any VOA. The same holds for the character vector that fails the comparison with a known VOA in Section~\ref{sec:bootstrap}, which is therefore not on the list of candidates.
\end{prop}

The proof uses no unproved hypothesis. For the candidates in Table~\ref{tab:excluded} all arguments have the same form. The remaining character vector is treated in Section~\ref{sec:excl-gluing}. For each candidate, the third step of Section~\ref{sec:bootstrap} leaves a short list of Lie algebras, with levels, that $V_1$ can be. We show that none of them is possible. It is enough to refute one simple summand, or a few, of each Lie algebra on the list. We write $G_{2,4}$ for the affine VOA of $\mathfrak g_2$ at level $4$, and also for the Lie algebra $\mathfrak g_2$ with this level. The irreducible modules of an affine VOA are denoted by $L(\lambda)$, where $\lambda$ is the highest weight of the space of lowest weight $h_\lambda$, which we call the lowest space.

\begin{table}[ht]\centering\small
\begin{tabular}{@{}l l l@{}}\toprule
Candidates & Refuted Subalgebra & Argument \\\midrule
\nr{196} & $\mathfrak u(1)^7$ & rank of $V_1$, Section~\ref{sec:short} \\
\nr{489} & $\mathfrak u(1)^2$ & determinant of a lattice, Section~\ref{sec:short} \\\midrule
\nr{393} & $A_{1,8}$ & fourth moments, Section~\ref{sec:fourth} \\
\nr{395} & $A_{1,6}$;\; $A_{2,5}$ & fourth moments \\
\midrule
\nr{199} & $A_{2,1}$;\; $B_{2,1}$ & commutant, Section~\ref{sec:residue} \\
\nr{220} & $A_{1,1}\otimes A_{1,1}$ & commutant \\
\nr{373} & $A_{4,1}$;\; $B_{3,1}$ & commutant \\
\nr{397} & $C_{3,1}$ & commutant \\
\midrule
\nr{367} & $A_{1,5}$;\; $A_{1,6}$;\; $A_{2,2}$;\; $B_{2,2}$ & fourth moments \\
 & $A_{3,1}$;\; $A_{1,2}\otimes B_{2,1}$;\; $A_{1,2}\otimes G_{2,1}$ & commutant \\
 & $A_{2,1}\otimes A_{2,1}$;\; $A_{2,1}\otimes B_{2,1}$ & \\
\nr{402} & $A_{2,2}$;\; $B_{2,2}$ & fourth moments \\
 & $A_{1,1}\otimes A_{1,1}$;\; $A_{3,2}$;\; $G_{2,2}$ & commutant \\\bottomrule
\end{tabular}
\caption{The $10$ excluded candidates. Every Lie algebra that is possible for $V_1$ contains one of the algebras in the second column. For \Nos~\nr{196} and \nr{489} the algebra shown is the only possibility. For the others the complete lists are in Table~\ref{tab:options}.}
\label{tab:excluded}
\end{table}

\subsection{Short Arguments}\label{sec:short}

 Two candidates can be excluded with a few numbers.

For \cand{196}, with $c=7$, the only possibility is $V_1=\mathfrak u(1)^7$. Its rank is equal to $c$, and a VOA with this property is a lattice VOA \cite{DongMason:reductive}. All irreducible modules of a lattice VOA are simple currents, that is, they have quantum dimension $S_{0i}/S_{00}=1$. The modular datum of the candidate, that of \voa{200}, contains larger quantum dimensions. This is a contradiction.

For \cand{489}, with $c=\frac{20}7$, the only possibility is $V_1=\mathfrak u(1)^2$. The currents then belong to a lattice VOA $V_L\subset V$ for an even lattice $L$ of rank two \cite{Mason:lattice}, and the states that commute with $V_L$ form a unitary VOA $B$ of central charge $\frac{20}7-2=\frac67$. There are two such VOAs, the Virasoro minimal model $\mathcal M(7,6)$ and its extension by a field of weight $5$ \cite{DongLin:2015}. Now $V$ is an extension of $V_L\otimes B$ by a group $G$ of simple currents \cite{CreutzigKanadeMcRae:gluing}. The order $|G|$ divides the number of simple currents of $B$, which is $2$ for the minimal model and $3$ for its extension. The sum of the squares of the quantum dimensions, written $\mathcal D^2$, is multiplicative for tensor products, equals $\det L$ for $V_L$, and is divided by $|G|^2$ in the extension \cite{KirillovOstrik:2002}. Hence
\begin{equation}
	\det L=\frac{\mathcal D^2(V)}{\mathcal D^2(B)}\,|G|^2=
	\begin{cases}
		8.427\ldots\cdot|G|^2,\quad |G|=1,2,&\text{for the minimal model},\\
		33.709\ldots\cdot|G|^2,\quad |G|=1,3,&\text{for its extension}.
	\end{cases}
	\label{eq:detL}
\end{equation}
None of the four values is an integer, but the determinant of an even lattice is one.

\subsection{Fourth Moments of the Charges}\label{sec:fourth}

The third step of Section~\ref{sec:bootstrap} uses the sums of the squares of the charges under a current. The sums of the fourth powers are also governed by modular forms, and the two together say much more about the representations that occur. Take a simple summand of $V_1$ of level $k$, and in it a subalgebra $\mathfrak{sl}_2$ that belongs to a long root. Let $J$ be its diagonal generator, normalized to have eigenvalues $\pm1$ on a doublet, and let $J_0$ be the zero mode. The sums of the $m$-th powers of the charges are the coefficients of the series
\begin{equation}
	P_{m,i}(\tau)=\operatorname{Tr}_{M_i}J_0^m\,q^{L_0-c/24}.
\end{equation}
The traces of $\e^{xJ_0}q^{L_0-c/24}$ have a known transformation law \cite{KrauelMason:2015}. Expanding it in $x$, one finds that the two combinations
\begin{equation}
	F_2=P_2-\frac k6E_2\,\chi,\qquad
	F_4=P_4-k\,E_2P_2+\frac{k^2}{12}E_2^2\,\chi
	\label{eq:F4}
\end{equation}
transform like the character vector $\chi$, but with modular weights two and four. Here \begin{equation}
	E_2(\tau)=1-24\sum_{n\ge1}\frac{n\,q^n}{1-q^n}=1-24\,q-72\,q^2-96\,q^3-\cdots
	\label{eq:E2}
\end{equation}
is the Eisenstein series of weight two. As for the characters, the coefficients at the lowest weights determine all others. Here these are the coefficients of conformal weight $h\le\frac c{24}+\frac16$ for $F_2$ and $h\le\frac c{24}+\frac13$ for $F_4$, because a form of modular weight two or four is determined by its powers $q^e$ with $e\le\frac16$ or $e\le\frac13$, respectively. They determine all sums of squares and of fourth powers.

On the other hand, these sums come from representations. The states of a given weight $h$ in a module form a representation of $\mathfrak{sl}_2$ of known dimension, and unitarity bounds its highest weights $w$ by $w(w+2)\le4(k+2)h$ and $w^2\le4kh$. Moreover, the representations at higher weights are partly determined by those at lower weights, because the modules of the affine algebra $A_{1,k}$ continue upwards. At each weight we subtract what the modules found so far contribute. What remains consists of lowest spaces of new modules $L(\lambda)$, and its dimension and its two sums must be those of such a collection. We search through all possibilities, weight by weight. If none is left, the summand cannot occur in $V_1$. The computation is exact, as explained in Appendix~\ref{app:moments}.

This test excludes the candidates \Nos~\nr{393} and \nr{395}, which both have the modular datum of \voa{396} and $c=\frac{70}9$. For candidates \Nos~\nr{367} and \nr{402} it refutes eight of the fifteen and four of the eight Lie algebras in Table~\ref{tab:options}. The others are refuted by the test that we describe next.

\subsection{Characters of a Commutant}\label{sec:residue}

Let $U\subset V$ be the affine VOA generated by some simple summands of $V_1$. The states of $V$ that commute with $U$ form its \emph{commutant}, or coset. If $V$ exists, this commutant has characters with good modular properties, and we can often show that no such characters exist. We decompose the modules of $V$ under $U$ and count how often each module $L(\lambda)$ of $U$ occurs. For the characters this gives
\begin{equation}
	\chi_i(\tau)=\sum_\lambda\chi^U_\lambda(\tau)\,X_{i,\lambda}(\tau),
	\label{eq:branching}
\end{equation}
where $\chi^U_\lambda$ is the character of $L(\lambda)$, and $X_{i,\lambda}$ counts the copies of $L(\lambda)$ in $M_i$ by their energy. The functions $X_{i,\lambda}$ transform linearly into each other, with the matrices of $V$ multiplied by the complex conjugates of those of $U$ \cite{KacWakimoto:1988,KacPeterson:1984}. They have non-negative integer coefficients, and their powers of $q$ are $q^{m-c'/24}$ with $m\ge0$ and $m\equiv h_i-h_\lambda$ modulo $1$, where $c'$ is the central charge of $V$ minus that of $U$. By the argument of Section~\ref{sec:bootstrap}, the functions are therefore determined by the few coefficients with $m\le\frac{c'}{24}$.

 To find these coefficients, or to show that they do not exist, we proceed as follows.
\begin{enumerate}[itemsep=2pt,topsep=4pt]
	\item Let $g_{i,\lambda}$ be modular forms of weight two that transform with the inverse transposed matrices and are regular at $\tau\to i\infty$. Then $\sum_{i,\lambda}g_{i,\lambda}X_{i,\lambda}\,d\tau$ is a modular invariant differential whose only pole is at $\tau\to i\infty$. By the residue theorem its residue vanishes. The residue contains only the coefficients of $X$ with $m\le\frac{c'}{24}$, so each $g$ gives one linear equation for them.
	\item The copies of $L(\lambda)$ counted by these coefficients must fit into the modules of $V$. This bounds the coefficients, and only finitely many solutions of the linear equations remain.
	\item For each solution we compute further coefficients of the $X_{i,\lambda}$. It is discarded if one of them is not a non-negative integer, or if \eqref{eq:branching} fails.
\end{enumerate}
\Cand{373} shows how this leads to a contradiction. It has $c=7$ and $24$ currents, and one possibility for $V_1$ is $A_{4,1}$, with central charge $4$. So $c'=3$ and $\frac{c'}{24}=\frac18$. The five modules of $A_{4,1}$ have $h_\lambda=0,\frac25,\frac25,\frac35,\frac35$, where the modules of equal weight are dual to each other. The twelve modules of $V$ have
\begin{equation*}
	h_i=0,\ \tfrac17,\ \tfrac14,\ \tfrac14,\ \tfrac27,\ \tfrac{11}{28},\ \tfrac{15}{28},\ \tfrac47,\ \tfrac23,\ \tfrac{23}{28},\ \tfrac{11}{12},\ 1 .
\end{equation*}
A coefficient with $m\le\frac18$ needs a pair with $h_i-h_\lambda$ between $0$ and $\frac18$ modulo $1$. There are three possibilities. For $h_i=h_\lambda=0$ the coefficient is that of the vacuum, which is $1$. For $h_i=1$ and $h_\lambda=0$ it is the number $x$ of states of weight $0$ in the module $M$ of lowest weight $1$. For $h_i=\frac23$ and $h_\lambda=\frac35$, with $m=\frac1{15}$, it is an unknown number $y$, the same for the two dual modules $L(\lambda)$. The residue theorem gives two linear equations, and their only solution is
\begin{equation*}
	x=1,\qquad y=1 .
\end{equation*}
But $M$ has no state of weight $0$, so $x=0$. This contradiction shows that $V_1$ is not $A_{4,1}$. The only other possibility, $B_{3,1}\oplus\mathfrak u(1)^3$, is refuted in the same way with $U=B_{3,1}$.

 For the other candidates in Table~\ref{tab:excluded} that are treated with a commutant, no solution survives either. In many cases the linear equations already contradict the bounds. The numbers of equations and solutions are listed in Appendix~\ref{app:residue}. We make no assumption on which modules of $U$ occur in $V$, so the argument also covers the case that $V$ contains an extension of $U$.

\subsection{An Exclusion by Gluing}\label{sec:excl-gluing}

 It remains to exclude the character vector that fails the comparison with a known VOA in Section~\ref{sec:bootstrap}. It has no currents, so the arguments above do not apply. Its modular datum, \atlasid{B10-00303} in the Anyon Atlas, has rank ten and $c=\frac{48}{17}$, and its two modules of weight $\frac2{17}$ have $1$ and $2$ lowest states. Suppose that a VOA $V$ has this character vector. We combine it with a second VOA $W$ to a VOA whose only irreducible module is itself, called \emph{holomorphic}, and show that this holomorphic VOA cannot exist.

We take for $W$ the extension of the affine VOA $D_{8,3}$ by its simple current of weight $3$. It has $c=\frac{360}{17}$. It is the commutant of $A_{1,32}$ in the lattice VOA of $D_{24}^+$, the even unimodular lattice of rank $24$ with root system $D_{24}$, and its modular datum is the complex conjugate of that of $V$. This modular datum determines the category of modules. Indeed, the module of $V$ that corresponds to the spin-one module of $A_{1,32}$ generates a category that is fixed by its fusion rules and Frobenius--Schur indicators \cite{MorrisonPetersSnyder:2017}, and the phases $\e^{2\pi ih_i}$ select one of its two possible braidings \cite{Nikshych:2019}. The categories of $V$ and $W$ are therefore equivalent up to the reversal of the braiding. In this situation
\begin{equation}
	H=\bigoplus_iM_i\otimes M_i'
\end{equation}
is a holomorphic VOA of central charge $\frac{48}{17}+\frac{360}{17}=24$, where $M_i'$ is the module of $W$ that corresponds to $M_i$ \cite{CreutzigKanadeMcRae:gluing,MoellerRayhaun:genus}.

We now count the currents of $H$. The currents of $W$ contribute $\dim\mathfrak{so}(16)=120$, and $V$ has none. The module of $V$ with lowest weight $\frac3{17}$ has two lowest states and is paired with a module of $W$ of lowest weight $\frac{14}{17}$ and lowest dimension $120$. One of the two modules of weight $\frac2{17}$, with one or two lowest states, is paired with a module of lowest weight $\frac{15}{17}$ and lowest dimension $128$. For all other pairs the lowest weights add up to at least $2$. Hence
\begin{equation}
	\dim H_1=120+2\cdot120+128=488\qquad\text{or}\qquad\dim H_1=120+2\cdot120+2\cdot128=616.
\end{equation}
In a holomorphic VOA of central charge $24$ with this number of currents, $H_1$ is semisimple, and the dual Coxeter number $h^\vee$ and the level $k$ of every simple summand satisfy $\frac{h^\vee}k=\frac{\dim H_1-24}{24}$ \cite{Schellekens:1993,DongMason:holomorphic}. This ratio is $\frac{58}3$ or $\frac{74}3$. Since $h^\vee$ is an integer, $k$ is a multiple of $3$ and $h^\vee\ge58$. But the smallest simple Lie algebra with $h^\vee\ge58$ is $\mathfrak{so}(60)$, of dimension $1770>\dim H_1$. This contradiction completes the proof of Proposition~\ref{prop:excluded}.

\section{Standard VOAs}\label{sec:standard}

\subsection{Proving an Identification}\label{sec:identify}

Of the $586$ candidates that are not excluded, $574$ come from VOAs that can be built with well-known constructions. We call these VOAs \emph{standard}. The following subsections describe the constructions, and Appendix~\ref{app:candidates} names the VOA found for each candidate. Appendix~\ref{app:identifications} lists these VOAs together with the hypotheses that their identification uses. Once a VOA $V$ is constructed, we still have to prove that it has exactly the character vector of a given candidate. We call this proof an \emph{identification} of the candidate, and this subsection explains how it is done.

\Cand{18} is a simple example. It has $c=\frac{19}5$ and four modules, and its vacuum character begins with $1,17,88$ states. The affine VOA \voa{18} has central charge $1+\frac{14}5=\frac{19}5$, four irreducible modules and $3+14=17$ currents, so it looks like the right VOA. To prove that it is, we would have to compare infinitely many coefficients in four characters. Fortunately, a character vector is determined by its modular transformations and its terms with non-positive powers of $q$ (Section~\ref{sec:bootstrap}). These terms only count states of weight at most $\frac c{24}\le\frac13$, and there are few of them. The difficult part is to show that $V$ transforms in the right way, that is, that it has the modular datum of the candidate: the matrix $S$ and the phases $\e^{2\pi ih_i}$.

There are two ways to show this, depending on how much we know about $V$. If we can compute the matrix $S$ of $V$, we compare it with that of the candidate. We call this the first route. For many constructions we cannot compute $S$, but we still know the central charge, the number of modules and their lowest weights modulo $1$. The second route recognizes the modular datum from this information alone, by comparing it with the list of all known modular data. It is therefore only as good as the list. Except in $65$ cases, where the modular datum can be computed in another way, its results depend on the hypothesis that the list is complete. Table~\ref{tab:routes} shows how many candidates are identified in each way. Both hypotheses in the table are stated below.

\begin{table}[ht]\centering\small\renewcommand{\arraystretch}{1.25}
\begin{tabular}{@{}l >{\raggedright\arraybackslash}p{0.47\textwidth} r l@{}}\toprule
Route & Constructions & Candidates & Hypotheses \\\midrule
First & tensor products and most simple-current extensions & $413$ & none \\
Second & constructions whose modular datum is computed & $54$ & none \\
 & other constructions & $95$ & \ref{hyp:atlas} \\
 & commutants not known to be rational, datum computed & $11$ & \ref{hyp:commutant} \\
 & commutant not known to be rational, other & $1$ & \ref{hyp:atlas} and \ref{hyp:commutant} \\\midrule
Total & & $574$ & \\\bottomrule
\end{tabular}
\caption{The two routes to an identification, and the hypotheses that they use. The constructions are explained in Sections~\ref{sec:tensor}--\ref{sec:special}.}
\label{tab:routes}
\end{table}

The first route applies when $V$ is built from affine, lattice and Virasoro VOAs and a few others whose matrix $S$ is known. For a tensor product such as \voa{18}, the matrix $S$ is the tensor product of the matrices of the factors. It is also known for most extensions of such products by simple currents, as we explain in Section~\ref{sec:tensor}.

We then have to show that $S$ is equal to the matrix of the candidate. Its entries are irrational in general, and we evaluate them numerically, so comparing them directly would not prove equality. We compare integers instead. Two modules $M_i$ and $M_j$ have a fusion product, which is a direct sum of irreducible modules, and the \emph{fusion coefficient} $N_{ij}^k$ is the number of times that $M_k$ occurs in it. The Verlinde formula \cite{Verlinde:1988,Huang:2008} expresses these integers by $S$,
\begin{equation}
	N_{ij}^k=\sum_l\frac{S_{il}\,S_{jl}\,\overline{S_{kl}}}{S_{0l}}.
	\label{eq:verlinde}
\end{equation}
We evaluate the right-hand side with rigorous error bounds. Each error interval contains exactly one integer, so we know the fusion coefficients exactly and can compare them with those of the candidate.

Nothing is lost in this step, because the fusion coefficients and the phases $\e^{2\pi ih_i}$ determine $S$. First, the quantum dimensions $d_i=S_{0i}/S_{00}$ are the only positive solution of $d_id_j=\sum_kN_{ij}^kd_k$. Then all entries follow from
\begin{equation}
	S_{ij}=S_{00}\sum_kN_{i^*j}^k\,\e^{2\pi i(h_k-h_i-h_j)}\,d_k,\qquad S_{00}=\Bigl(\sum_id_i^2\Bigr)^{-1/2},
	\label{eq:balancing}
\end{equation}
where $M_{i^*}$ is the dual module of $M_i$, the one whose fusion product with $M_i$ contains $V$ \cite{Huang:2008}. If the fusion coefficients and the weights of $V$ are those of the candidate, then so is its modular datum.

For each of the $413$ candidates of the first route we find a one-to-one map between the modules of $V$ and those of the candidate that preserves the fusion coefficients and the lowest weights. The central charges agree as well, so $V$ has the modular datum of the candidate. The map also preserves the first $16$ coefficients of every character. These include all terms with non-positive powers of $q$, so the two character vectors are equal, and the candidate is identified. For \cand{18} the only such term is that of the vacuum.

The second route is for the remaining $161$ candidates. Their VOAs are obtained, for example, as the states of a known VOA that are invariant under a symmetry, or as the commutant of a subalgebra. In these cases general theorems still tell us the number of modules and their lowest weights modulo $1$, but often not the matrix $S$. What helps is that there are so few modular data. No two of the $542$ modular data of Section~\ref{sec:bootstrap} have the same rank $r$, the same central charge and the same collection of phases $\e^{2\pi ih_i}$. So if the modular datum of $V$ is one of the $542$, these numbers tell us which one it is.

We only have to exclude that $V$ has a modular datum that is missing from the list. The list was taken from the Anyon Atlas, whose completeness has not been proved, so we state it as a hypothesis. To say which modular data are meant, we need one notion: the irreducible modules of a VOA, with their fusion products and the phases that arise when modules are moved around each other, form an algebraic structure called a \emph{modular tensor category} \cite{Huang:2008}. Every such structure has a modular datum, whether or not it comes from a VOA.

\begin{hyp}\label{hyp:atlas}
The Anyon Atlas contains the modular data of all modular tensor categories of rank $r\le12$ with positive quantum dimensions.
\end{hyp}

There is good evidence for the hypothesis, although the Atlas is the result of a search and does not claim to be complete. The independent classification up to rank $12$, with a few possible exceptions at rank $12$, in \cite{NgRowellWen2025} contains only three modular data with positive quantum dimensions that are not in the Atlas, and these are known not to belong to a modular tensor category \cite{CharacterBootstrap:2026,NgSchauenburg:2007}. {The eight additional entries in the Atlas all have rank $12$~\cite{CharacterBootstrap:2026}. For a particular construction it suffices to know completeness in the range allowed by its rank and twists. We record the hypotheses used by the proofs given here, even when a classification at lower rank may suffice.} We also know of no VOA with at most twelve irreducible modules whose modular datum is missing from the Atlas.

For $65$ of the $161$ candidates we do not need the hypothesis, because the construction itself tells us the fusion products and the phases. For $15$ of them the VOAs come from orbifolds of a VOA of the first route: we keep only the states that are invariant under a symmetry, and then add the invariant states of integer weight from its twisted sectors, where the fields are periodic only up to the symmetry. In Section~\ref{sec:inner} we show that for the symmetries used there the result has the same modular datum as the original VOA.\footnote{These are the candidates \Nos~\nr{78}, \nr{147}, \nr{160}, \nr{197}, \nr{198}, \nr{268}, \nr{310}, \nr{368}, \nr{372}, \nr{374}, \nr{394}, \nr{487}, \nr{503} and \nr{571}, and \cand{375}, which is realized by the tensor product of $A_{1,1}$ with \voa{78}.} For the other $50$ we know them from other VOAs, whose modular data we know from the first route. In most cases $V$ is the commutant of such a VOA $W$ in a holomorphic lattice VOA, or the tensor product of such a commutant with an affine VOA. The modules of the commutant correspond to those of $W$, with the same fusion coefficients and with the complex conjugate phases (Section~\ref{sec:commutants}). In the remaining five cases $V$ is built from two or more such VOAs, and its fusion coefficients and phases follow from theirs (Sections~\ref{sec:tensor} and~\ref{sec:special}). As in the first route, we obtain the fusion coefficients from \eqref{eq:verlinde} with rigorous error bounds, and we find a one-to-one map from the modules of $V$ to those of the candidate that preserves the fusion coefficients and the phases. By \eqref{eq:balancing} $V$ then has the modular datum of the candidate.\footnote{These are all commutants of Section~\ref{sec:commutants} except \Nos~\nr{261} and \nr{570}, together with \Nos~\nr{248} and \nr{583}, the candidates \Nos~\nr{376}, \nr{398}, \nr{454} and \nr{549} of Section~\ref{sec:special}, and the gluing \No~\nr{584} of Section~\ref{sec:tensor}.} We count all $65$ in the second route because the rest of the argument, to which we now turn, is the same.

Once the modular datum of $V$ is known, it remains to find the character vector. {Here we use completeness at fixed modular datum and central charge (Section~\ref{sec:bootstrap} and Part~I~\cite[Appendix~C]{CharacterBootstrap:2026}).} The character vector of $V$ must be one of the few candidates with this modular datum, and a few numbers of states are enough to tell them apart. Table~\ref{tab:separation} shows which numbers we need. In most cases we need nothing more than the number of currents, $\dim V_1$, which can be read off from the construction.

\begin{table}[ht]\centering\small\renewcommand{\arraystretch}{1.25}\setlength{\tabcolsep}{5pt}
\begin{tabular}{@{}r l l@{}}\toprule
Candidates & Numbers Needed & Which Candidates \\\midrule
$75$ & none, only one candidate has the modular datum & \\
$73$ & $\dim V_1$ & \\
$4$ & $\dim V_1$ and $\dim V_2$ & \nr{328}, \nr{372}, \nr{374}, \nr{543} \\
$9$ & states of lowest possible weight in other modules & \nr{40}, \nr{167}, \nr{198}, \nr{217}, \nr{218}, \nr{280}, \nr{446}, \nr{568}, \nr{572} \\\bottomrule
\end{tabular}
\caption{The numbers of states that single out a candidate among those with the same modular datum, for the $161$ candidates of the second route. Here $V_n$ is the space of states of weight $n$ in $V$.}
\label{tab:separation}
\end{table}

For the nine candidates in the last row we have to look at modules other than $V$. \Cand{40} shows why. It has to be distinguished from \cand{41}, which is identified by the first route. They have the same modular datum, and the vacuum character is the same in both, $q^{-1/9}(1+3q+9q^2+\cdots)$. They differ only in the three modules with $h_i\equiv\frac19$ modulo $1$. In \cand{40} each of them has one state of weight $\frac19$. In \cand{41} one of them has three such states and the other two have none. We often do not know which of these modules of $V$ corresponds to which module of the candidate. But this does not matter: it is enough to know that the three numbers are $1,1,1$ in some order, and not $3,0,0$.

So far we have assumed that $V$ is unitary, rational and $C_2$-cofinite. The last property is the technical condition of Section~\ref{sec:bootstrap} which guarantees that the characters converge and transform into each other. Without it neither route can start. For almost all constructions the three properties follow from theorems that we state where we use them. The exception is the case that $V$ is a commutant. If $W$ is a VOA contained in a larger VOA $H$, the states of $H$ that commute with $W$ form a VOA again, the commutant $\mathrm{Com}(W,H)$. It is unitary, because it inherits the inner product of $H$. One expects that it is rational and $C_2$-cofinite whenever $W$ and $H$ are, but this is not known in general. We can prove it if we find a known rational and $C_2$-cofinite VOA inside the commutant that has the same stress tensor. For twelve standard candidates and one exotic candidate of Section~\ref{sec:exotic} we have not found one, and we rely on the following hypothesis.

\begin{hyp}\label{hyp:commutant}
Let $H$ be a unitary, rational and $C_2$-cofinite VOA, and let $W\subset H$ be a VOA with the same properties, whose inner product is that of $H$. Suppose that $W$ contains all states of $H$ that commute with $\mathrm{Com}(W,H)$, so that each of the two is the commutant of the other. Then $\mathrm{Com}(W,H)$ is $C_2$-cofinite.
\end{hyp}

Rationality then follows from a theorem of McRae \cite{McRae:2021rat}. The same kind of commutant is assumed to be rational in the classification of VOAs with two irreducible modules \cite{Mukhi:2022bte}. We use the hypothesis for the candidates \Nos~\nr{89}, \nr{133}, \nr{159}, \nr{250}, \nr{327}, \nr{332}, \nr{491}, \nr{550}, \nr{551}, \nr{570} and \nr{582} in Section~\ref{sec:commutants}, where $H$ is a lattice VOA, and for \cand{398} in Section~\ref{sec:special}, where $H$ is \voa{396}, and for \cand{360} in Section~\ref{sec:ex-pair}, where $H$ is again a lattice VOA.

\subsection{Tensor Products, Extensions and Gluings}\label{sec:tensor}

To find VOAs for several hundred candidates, we start from VOAs that are completely known and combine them into new ones. In this subsection we describe three ways to do this: tensor products, extensions by simple currents, and gluings. Each of them reaches VOAs that the previous ones do not, and together they realize $464$ of the $574$ standard candidates. The irreducible modules of the new VOA and their lowest weights can be computed from those of the old ones, which is what the second route of Section~\ref{sec:identify} requires. In most cases we can also compute the matrix $S$ and follow the first route. We explain the ideas by examples. The precise definitions, the theorems and the proofs are in Appendix~\ref{app:standard}, and the construction used for each candidate is listed in Appendix~\ref{app:candidates}.

The starting point is formed by the affine VOAs, the lattice VOAs, and the unitary minimal models $\mathcal M(m+1,m)$, which are the unitary Virasoro VOAs with $c<1$. For all of them the modules, the characters and the matrix $S$ are given by classical formulas. The simplest way to combine them is the tensor product. Its irreducible modules are the products of those of the factors, so their lowest weights add and their characters multiply, and $S$ is the tensor product of the matrices of the factors. We can therefore follow the first route, as we did for \voa{18}. This identifies $214$ candidates.

A tensor product only puts the factors side by side. To get something new, we add states to a VOA $A$. The added states must form modules of $A$. Their weights must be integers, since the fields of a VOA are single-valued. And the operator products of the new fields must close, which is a condition on the fusion products of the added modules. This condition is simplest for \emph{simple currents}. These are the modules whose fusion product with every irreducible module is again a single irreducible module. The fusion product of two simple currents is a simple current, so they form a group under fusion. If $G$ is a finite group of simple currents of $A$ with integer lowest weights, then the sum of these modules is again a VOA. It is called the \emph{simple-current extension} $\mathrm{Ex}_G(A)$.

For example, the irreducible modules of $A_{1,16}$ are $L(\lambda)$ with $\lambda=0,\dots,16$, where $\lambda$ is twice the spin of the lowest states. Their lowest weights are $\frac{\lambda(\lambda+2)}{72}$. The module $L(16)$ is a simple current of weight $4$, and fusion with it turns $L(\lambda)$ into $L(16-\lambda)$. Adding it to $A_{1,16}=L(0)$ gives \voa{41},
\begin{equation}
	\mathrm{Ex}_{\Z_2}(A_{1,16})=L(0)\oplus L(16).
	\label{eq:exa116}
\end{equation}
The modules of the extension are found as follows. The new fields, those of the states in $L(16)$, map $L(\lambda)$ to $L(16-\lambda)$. They are single-valued only if the lowest weights of these two modules differ by an integer, which is the case when $\lambda$ is even. The other modules are lost. For $\lambda=0,2,4,6$ the modules $L(\lambda)$ and $L(16-\lambda)$ combine into one module of the extension, of lowest weight $0,\frac19,\frac13,\frac23$. For $\lambda=8$ they are the same module, and we say that $L(8)$ is \emph{fixed} by the simple current. The new fields then map $L(8)$ to itself. If we change the sign of their action, we obtain a second module of the extension with the same states. So $L(8)$ gives two modules, both of lowest weight $\frac{10}9$, and \voa{41} has six modules in total. The same three things happen for every extension: some modules are lost, others combine, and fixed ones give several modules (Theorem~\ref{thm:sce}).

Extensions also help us to change a known VOA slightly. In Section~\ref{sec:identify} we met \cand{40}, which has the same modular datum and the same vacuum character as \cand{41}, but other characters for the three modules with $h_i\equiv\frac19$ modulo $1$. To realize it, we take \voa{41} apart and exchange one of its parts. The current of the Cartan subalgebra of $A_{1,k}$ belongs to a lattice VOA $V_{\sqrt{2k}\Z}\subset A_{1,k}$, where $\sqrt{2k}\Z$ is the lattice generated by one vector of norm $2k$. The states of $A_{1,k}$ that commute with this lattice VOA form its commutant, the \emph{parafermion} VOA $\mathrm{PF}_k$. It has central charge $\frac{3k}{k+2}-1$ and no currents, and $A_{1,k}$ is a simple-current extension of $V_{\sqrt{2k}\Z}\otimes\mathrm{PF}_k$. For $k=16$ we now replace $V_{\sqrt{32}\Z}$ by the lattice VOA $V_{\sqrt2\Z}$, which is $A_{1,1}$ and has the same central charge. The product $A_{1,1}\otimes\mathrm{PF}_{16}$ has a group $\Z_8$ of simple currents with integer weights, and the extension by it is \voa{40}. Its three currents are now those of $A_{1,1}$. Its modules have the same lowest weights as those of \voa{41}, with one exception: the two modules that come from the fixed module start at $\frac19$ instead of $\frac{10}9$, with one state each. The third module with $h_i\equiv\frac19$, that of $\lambda=2$, keeps only one of its three lowest states, the one without charge under the removed current. The numbers of states of weight $\frac19$ are thus $1,1,1$, as \cand{40} requires.

To identify an extension by the first route, we need its matrix $S$. If no module is fixed, $S$ is $|G|$ times the matrix of $A$, restricted to one module from each set of modules that combine. Fixed modules make this harder. The two modules that come from $L(8)$, for example, have the same character, so the characters of $A_{1,16}$ do not tell us how each of them transforms. But when $G$ has order two and only one module is fixed, just one number is missing, and we can find it from the relation $(ST)^3=S^2$ of the modular group. Here $T$ is the diagonal matrix of the phases $\e^{2\pi i(h_i-c/24)}$. In Appendix~\ref{app:smatrices} we carry this out. We also derive $S$ for the parafermion VOAs and for $\mathcal M(6,5)_D$ and $\mathcal M(7,6)_D$, the extensions of two minimal models by a simple current of order two. With these matrices, the first route identifies $198$ candidates. For $41$ further candidates there are fixed modules, but more than one of them or a larger group $G$, and we do not compute $S$. We still know the number of modules and their characters, so we can follow the second route.

Simple-current extensions have two limitations. The VOA $A$ may have no suitable module of integer weight, and we cannot add modules that are not simple currents. The third construction, \emph{gluing}, avoids both with the help of a second VOA $B$. We add products $X\otimes\widetilde X$ of a module $X$ of $A$ and a module $\widetilde X$ of $B$. Only the sum of their weights has to be an integer. In general, suppose that a set of modules $X_i$ of $A$, which contains $A$ and is closed under fusion, matches a set of modules $\widetilde X_i$ of $B$. By this we mean that the two sets have the same fusion rules, and that moving two modules around each other has opposite effects in $A$ and in $B$. The effects cancel in the products, and
\begin{equation}
	V=\bigoplus_iX_i\otimes\widetilde X_i
	\label{eq:gluing}
\end{equation}
is again a VOA \cite{CreutzigKanadeMcRae:gluing}. In Section~\ref{sec:excl-gluing} we used all modules of two VOAs, and the result was holomorphic. Here some modules are not used. The modules of $V$ then come from the pairs of a module of $A$ and a module of $B$ that are each unaffected when moved around the glued ones.

As an example we realize \cand{254}. We take $A=A_{1,4}\otimes B_{4,1}$ and $B=\mathcal M(5,4)$, the tricritical Ising model, and glue three modules of each. The first is the VOA itself, and the other two are
\begin{equation}
	\begin{array}{lll}
		\text{for }A\text{:}&L(0)\otimes L(\omega_1)\text{ of weight }\tfrac12,\qquad&L(4)\otimes L(\omega_4)\text{ of weight }1+\tfrac9{16},\\[3pt]
		\text{for }B\text{:}&\varepsilon''\text{ of weight }\tfrac32,&\sigma'\text{ of weight }\tfrac7{16}.
	\end{array}
	\label{eq:glue256}
\end{equation}
Here $L(\omega_1)$ and $L(\omega_4)$ are the vector and the spinor module of $B_{4,1}$, and $\varepsilon''$ and $\sigma'$ are the usual names of two modules of $\mathcal M(5,4)$. In both VOAs the three modules have the fusion rules of the vacuum, the fermion and the spin field of the Ising model. The modules of weights $1+\frac9{16}$ and $\frac7{16}$ are not simple currents, because the fusion product of the spin field with itself is the sum of the vacuum and the fermion. In both pairs of \eqref{eq:glue256} the weights add up to $2$. For fusion rules as simple as these, it is enough to know that the sums are integers: the two sets then match (Lemma~\ref{lem:small}). The glued VOA is \voa{254}. Five modules of $A$ and two of $B$ are unaffected by the glued ones, so it has ten modules (Appendix~\ref{app:gluings}). The added states have weight at least $2$, so its currents are the $3+36=39$ currents of $A$. If we use $L(0)\otimes L(\omega_4)$ instead of $L(4)\otimes L(\omega_4)$, the weights of the last pair add up to $1$. This gives $16$ more currents, and the result is \voa{255}, which has the same modular datum.

\begin{table}[ht]\centering\small\renewcommand{\arraystretch}{1.2}
\begin{tabular}{@{}l l l l@{}}\toprule
Candidate & Glued VOAs & Glued Modules & Why They Match \\\midrule
\nr{254} & $A_{1,4}\otimes B_{4,1}$ and $\mathcal M(5,4)$ & three, Ising fusion rules & Lemma~\ref{lem:small} \\
\nr{562} & $A_{1,5}\otimes B_{2,1}$ and $\mathcal M(5,4)$ & three, Ising fusion rules & Lemma~\ref{lem:small} \\
\nr{305} & $\mathrm{Ex}_{\Z_2}(D_{5,1}\otimes\mathcal M(5,4))$ and $\mathcal M(12,11)_{E_6}$ & three, Ising fusion rules & Lemma~\ref{lem:small} \\
\nr{584} & $\mathcal M(5,4)$ and $\mathcal M(13,12)_{E_6}$ & three, Ising fusion rules & Lemma~\ref{lem:small} \\
\nr{259} & $\mathrm{Ex}_{\Z_2}(A_{1,8})$ and $\mathcal M(6,5)$ & two, $X\boxtimes X=\id\oplus X$ & Lemma~\ref{lem:small} \\
\nr{134} & $\mathrm{Ex}_{\Z_2}(A_{1,16})$ and $\mathcal M(18,17)_D$ & six & Lemma~\ref{lem:autd10} \\
\nr{578} & $A_{2,4}$ and $\mathcal M(14,13)_D$ & five & Lemma~\ref{lem:levelrank} \\\bottomrule
\end{tabular}
\caption{The seven gluings. The subscripts $D$ and $E_6$ denote extensions of minimal models by one module (Appendix~\ref{app:blocks}), $\boxtimes$ is the fusion product, and $\id$ is the VOA itself as a module. For \cand{578} the glued VOA is multiplied by $\mathcal M(6,5)_D$ and then extended by a group $\Z_3$ of simple currents.}
\label{tab:gluings}
\end{table}

Table~\ref{tab:gluings} lists all seven gluings. In the last two we glue more modules, and then fusion rules and weights do not prove that the two sets match. Instead we use known VOAs that contain two VOAs, each the commutant of the other, because the modules of such a pair always match. For \cand{578} we combine several pairs of this kind (Appendix~\ref{app:larger}). For \cand{134} one is enough: $A$ and $B$ are the commutants of each other in \voa{136}. Gluing them in the way in which they occur there would only give this VOA back, which has six currents instead of three. But $A$ is \voa{41}, and its three modules with $h_i\equiv\frac19$ modulo $1$ can be permuted without changing the fusion rules or the effects of moving modules around each other. We exchange two of them before gluing. This changes the weights of the products, the three additional currents are absent, and we obtain the VOA that we need.

Table~\ref{tab:standard} summarizes the results. The four VOAs in its last row are constructed in Section~\ref{sec:commutants}. The one remaining candidate of the first route in Table~\ref{tab:routes}, \cand{369}, follows in Section~\ref{sec:special}.

\begin{table}[ht]\centering\small\renewcommand{\arraystretch}{1.2}
\begin{tabular}{@{}l r l@{}}\toprule
Construction & Candidates & Route \\\midrule
Affine, lattice and minimal-model VOAs and their tensor products & $214$ & first \\
Simple-current extensions for which we compute $S$ & $198$ & first \\
Other simple-current extensions & $41$ & second \\
Gluings & $7$ & second \\
Simple-current extensions of a product that contains a commutant & $4$ & second \\\midrule
Total & $464$ & \\\bottomrule
\end{tabular}
\caption{The candidates realized by the constructions of this subsection, with the routes of Table~\ref{tab:routes}. The second route uses Hypothesis~\ref{hyp:atlas} in all these cases except for \cand{584}.}
\label{tab:standard}
\end{table}

\subsection{Fixed Points of Lattice VOAs}\label{sec:fixed}

The constructions of Section~\ref{sec:tensor} combine VOAs or add states to them. For some candidates it is easier to go in the opposite direction. \Cand{33}, for example, has $c=6$ and $52$ currents. The affine VOA $E_{6,1}$ has the right central charge, but it has $78$ currents, which is too many. We therefore look for a way to remove states from a known VOA without changing its central charge. A symmetry of the VOA does this. If $G$ is a finite group of symmetries of a VOA $V$, we keep only the states that are invariant under $G$. Products of invariant fields are invariant, so these states form a VOA again. It is denoted by $V^G$ and called the \emph{fixed points} of $G$. The stress tensor is invariant, so $V^G$ has the same central charge as $V$. For the groups that we use, $V^G$ is also unitary, rational and $C_2$-cofinite (Theorem~\ref{thm:fixed}).

The best place to look for symmetries is among the lattice VOAs. Every linear map of a lattice $L$ onto itself that preserves the inner product gives a symmetry of $V_L$, and the central charge of $V_L$ is the dimension of $L$. In this way we realize $36$ candidates, all with integer $c$. \Cand{33} is one of them. The VOA $E_{6,1}$ is the lattice VOA $V_{E_6}$ of the root lattice of $E_6$. The Dynkin diagram of $E_6$ has a reflection symmetry, which permutes the simple roots. This gives a symmetry $g$ of order two of the lattice and of $V_{E_6}$. The invariant currents form the Lie algebra $F_4$, which has the required dimension $52$. We use this example to explain how the modules of fixed points are found. The second route then identifies the candidate.

The modules of $V$ are the first source of modules. Let $g$ be a symmetry of order two. If we let $g$ act on every field before the field acts on a module $M$, we obtain another module of $V$. When it is different from $M$, we say that $g$ exchanges the two. The invariant fields cannot tell them apart, so they become one and the same module of $V^G$. When we obtain $M$ again, we say that $M$ is preserved. Then $g$ also acts on the states of $M$, and $M$ splits into two modules of $V^G$, the states with $g=1$ and the states with $g=-1$. The VOA $V_{E_6}$ has three irreducible modules: itself, and two of lowest weight $\frac23$, whose lowest states form the representations $\mathbf{27}$ and $\overline{\mathbf{27}}$. The reflection preserves the first and exchanges the two others. So we obtain three modules of the fixed points. Their lowest weights are $0$ and $1$, from $V_{E_6}$, and $\frac23$.

These cannot be all modules, because their characters do not transform into each other. To see this, note that the character of $V^G$ is half the sum of the character of $V$ and of the trace of $g\,q^{L_0-c/24}$ over $V$. This trace is a torus partition function in which the fields are multiplied by $g$ when they go once around the time direction. The transformation $\tau\mapsto-1/\tau$ exchanges time and space, so it leads to states on a circle around which the fields are periodic only up to $g$. Such a space of states is called a \emph{$g$-twisted module} of $V$, or a twisted sector. The fields with $g=-1$ change their sign when they are carried once around the origin, but the invariant fields are single-valued. A twisted module is therefore an ordinary module of $V^G$, and this is the second source of modules. It splits into two modules with $g=\pm1$ again, and for the symmetries used here their lowest weights differ by $\frac12$ modulo $1$. There are as many irreducible $g$-twisted modules as there are irreducible modules of $V$ preserved by $g$ \cite{DongLiMason:2000}. The two sources together give all irreducible modules of $V^G$.

For \cand{33} only one module is preserved, so there is one twisted module. Its lowest weight follows from the free bosons of $V_L$, one for each direction of the lattice. The reflection of the Dynkin diagram exchanges two pairs of simple roots, so it reverses two of the six directions and fixes the others. A boson that changes its sign around the origin has half-integer modes, and this raises the energy of its lowest state by $\frac1{16}$. The lowest weight of the twisted module is thus $\frac2{16}=\frac18$, and the five modules are
\begin{equation}
	\renewcommand{\arraystretch}{1.3}
	\begin{array}{lccccc}
		\toprule
		\text{Origin}&\multicolumn{2}{c}{V_{E_6}\text{ (preserved)}}&\mathbf{27},\overline{\mathbf{27}}\text{ (exchanged)}&\multicolumn{2}{c}{\text{twisted module}}\\\midrule
		\text{Lowest weight}&0&1&\frac23&\frac18&\frac58\\\bottomrule
	\end{array}
	\label{eq:e6fixed}
\end{equation}
{Under Hypothesis~\ref{hyp:atlas}, the rank, central charge and weights in \eqref{eq:e6fixed} identify the modular datum as \atlasid{B05-00007}. Its only candidate at $c=6$ is \cand{33}, so \voa{33} realizes it.}\footnote{{An independent check is available at rank five. The odd part of $V_{E_6}$ is a simple current of order two. Of the four fusion rings in \cite[Theorem~4.1]{BruillardEtAl:RankFive}, only that of $\mathrm{SU}(2)_4$ has such a current. It exchanges the two objects of dimension $\sqrt3$. Their weights differ by $\frac12$ modulo $1$. The only such pair in \eqref{eq:e6fixed} consists of the two summands of the twisted module, of weights $\frac18$ and $\frac58$. The fusion rules and twists then determine $S$ by \eqref{eq:balancing}. Our count records the comparison used in the main text.}}

The other symmetries of order two work in the same way. The simplest is $x\mapsto-x$, which every lattice has. Its fixed points are denoted by $V_L^+$. It reverses all $c$ directions, so the twisted modules give the weights $\frac c{16}$ and $\frac c{16}+\frac12$. With suitable lattices we realize $19$ candidates. If $g$ reverses only $m$ of the directions, the lowest states of a twisted module can have a momentum $\nu$ along the other directions, as in any theory of free bosons. The momentum adds the energy $\frac12|\nu|^2$, and the lowest weight becomes
\begin{equation}
	\frac m{16}+\frac12|\nu|^2.
	\label{eq:twistweight}
\end{equation}
In the example above the smallest momentum is zero. In general the momenta depend on one more choice. A map of the lattice tells us how $g$ acts on the free bosons, but a state of momentum $\alpha$ in $V_L$ can still be multiplied by a phase $\e^{2\pi i(\beta,\alpha)}$, where $\beta$ is a vector fixed by the map, chosen such that $g$ has order two. Different phases can give different fixed points, and they shift the momenta in the twisted modules by $\beta$. To see this, take a state whose momentum $\alpha$ is fixed by the map. When its field acts on a state of momentum $\nu$, it depends on the position as $z^{(\alpha,\nu)}$, up to integer powers of $z$. Carried once around the origin it receives the phase $\e^{2\pi i(\alpha,\nu)}$, and in a twisted module this must be the phase by which $g$ multiplies the field. This condition determines the possible $\nu$, and $\beta$ is added to them. For example, the candidates \Nos~\nr{392} and \nr{593} come from the same lattice and the same map with different phases, and they have $36$ and $46$ currents. In total we realize $11$ candidates by symmetries that reverse only some of the directions.

The last $6$ candidates need a larger group. The weights of \cand{142}, which has $c=8$ and eight modules, show which one. They are $0,1,1$, then $\frac14,\frac34$, which differ by $\frac12$, and $\frac19,\frac49,\frac79$, which differ by multiples of $\frac13$. This suggests twisted modules of a symmetry $\rho$ of order two and of a symmetry $\theta$ of order three. We use the permutation group $S_3$, which is generated by such elements with $\rho\theta\rho=\theta^{-1}$. Elements of $G$ that are conjugate to each other give the same modules of $V^G$, because $G$ maps the twisted modules of one to those of the other. In $S_3$ the three elements of order two are conjugate, and so are $\theta$ and $\theta^{-1}$. So we need the ordinary, the $\rho$-twisted and the $\theta$-twisted modules. Each of them splits into one part for each irreducible representation of the subgroup that preserves it, formed by the copies of this representation. For \cand{142} we take $V=V_{E_8}$, which has no irreducible module except itself, so there is one module of each kind:
\begin{equation}
	\renewcommand{\arraystretch}{1.3}
	\begin{array}{lccc}
		\toprule
		\text{Module}&V_{E_8}&\rho\text{-twisted}&\theta\text{-twisted}\\
		\text{Preserved by}&S_3&1,\rho&1,\theta,\theta^{-1}\\\midrule
		\text{Lowest weights}&0,\,1,\,1&\frac14,\,\frac34&\frac19,\,\frac49,\,\frac79\\\bottomrule
	\end{array}
	\label{eq:s3example}
\end{equation}
The three weights in the first column belong to the three irreducible representations of $S_3$. The symmetry $\rho$ reverses four directions of the lattice, which gives $\frac4{16}=\frac14$. The symmetry $\theta$ reverses none. It only multiplies the states of momentum $\alpha$ by the phases $\e^{2\pi i(\beta,\alpha)}$ with $\beta=\frac13v$, where $v$ is a vector of $E_8$ with norm $2$, so it has order three. This shifts all momenta by $\frac13v$, and the lowest weight is $\frac12\bigl|\frac13v\bigr|^2=\frac19$. The other momenta give weights that differ from it by multiples of $\frac13$. If $v$ has norm $4$ or $6$ instead, we obtain the candidates \Nos~\nr{143} and \nr{164}. The candidates \Nos~\nr{494}, \nr{495} and \nr{496} come from $V_{D_4}=D_{4,1}$, where $\theta$ is triality, the symmetry of order three of the Dynkin diagram of $D_4$. They differ in the phases of $\theta$ and in the choice of $\rho$.

One point needs care. If there are several twisted modules, the general theory (Appendix~\ref{app:fixed}) tells us which momenta are possible, but not which of them belong to which module. We therefore try all assignments. For $32$ of the $36$ candidates they all lead to the same weights modulo $1$. For the other four, the candidates \Nos~\nr{392}, \nr{494}, \nr{495} and \nr{496}, there are two modules twisted by a symmetry of order two. Each of them gives a pair of weights $w$ and $w+\frac12$, and the possible momenta allow two values of $w$. If both modules have the same value, the result does not belong to any known modular datum, and Hypothesis~\ref{hyp:atlas}, on which the second route relies here anyway, excludes this. So the two values are different, and the result agrees with the candidate.

So in all $36$ cases the weights agree with those of the candidate, and the second route gives the modular datum. For $26$ of the candidates, no other candidate has the same modular datum. For the other ten, the number of currents tells the candidates apart. Table~\ref{tab:fixed} lists the results, and the proofs are in Appendix~\ref{app:fixed}.

The table is read as follows. Each row belongs to one lattice $L$, and the first column says which. A root system stands for its root lattice. The symbol $R[i;N]$ stands for the lattice that is generated by the simple roots $\alpha_1,\alpha_2,\dots$ of the root system $R$ and one more vector $\gamma$ of norm $N$, where $(\gamma,\alpha_i)=-1$ and $\gamma$ is orthogonal to the other simple roots. For example, the Gram matrices of $A_1[1;4]$ and $A_2[1;4]$ are
\begin{equation}
	\begin{pmatrix}2&-1\\-1&4\end{pmatrix}\qquad\text{and}\qquad\begin{pmatrix}2&-1&-1\\-1&2&0\\-1&0&4\end{pmatrix},
	\label{eq:gramexample}
\end{equation}
where the last row and column belong to $\gamma$. If $R$ consists of two root systems, the symbol contains two numbers, and $\gamma$ has the inner product $-1$ with one simple root of each. All Gram matrices are written out in \eqref{eq:grams}, which also shows how the simple roots are numbered.

The other columns give the symmetries of $V_L$ and the candidates that they realize. The number in the column $x\mapsto-x$ is the candidate realized by $V_L^+$. If another symmetry of the same lattice realizes a candidate as well, the last two columns give this symmetry and the candidate. We describe the symmetry by its action on the roots and on the vector $u$, which spans the one direction of $L$ that is orthogonal to all roots. The reflection $r_u$ reverses $u$ and fixes all roots. The symbol $\varphi$ denotes the reflection of the Dynkin diagram, and $\varphi\,r_u$ means that both act together. If the states are also multiplied by the phases $\e^{2\pi i(\beta,\alpha)}$, the vector $\beta$ is given in terms of the fundamental weights $\omega_i$ of $R$. The last two rows belong to the group $S_3$. They give the symmetry $\theta$ of order three, and $\rho$ is given in Appendix~\ref{app:fixed}.

As an example, consider the row of $E_7[7;4]$. The lattice is generated by the simple roots of $E_7$ and a vector $\gamma$ of norm $4$ with $(\gamma,\alpha_7)=-1$. The symmetry $x\mapsto-x$ gives \cand{56}. The reflection $r_u$ reverses only the direction orthogonal to $E_7$. It is combined with the phases for $\beta=\frac12\omega_7$, which are signs. They leave $72$ of the $126$ roots of $E_7$ invariant and reverse the sign of the states for the other $54$. Together with the seven directions that are not reversed, this gives $72+7=79$ currents, as \cand{44} requires.

\begin{table}[H]\centering\small\renewcommand{\arraystretch}{1.2}
\begin{tabular}{@{}l c c c l l@{}}\toprule
Lattice $L$ & $c$ & $\det L$ & $x\mapsto-x$ & Other Symmetry & Candidate \\\midrule
$A_1[1;4]$ & 2 & 7 & \nr{92} & & \\
$A_1[1;6]$ & 2 & 11 & \nr{186} & & \\
$A_1[1;8]$ & 2 & 15 & \nr{343} & & \\
$\left(\begin{smallmatrix}4&-1\\-1&4\end{smallmatrix}\right)$, no roots & 2 & 15 & \nr{344} & & \\
$A_2[1;4]$ & 3 & 10 & \nr{595} & & \\
$A_3[1;4]$ & 4 & 13 & \nr{251} & & \\
$A_1A_2[1,1;4]$ & 4 & 17 & \nr{363} & & \\
$A_5[3;4]$ & 6 & 15 & \nr{342} & & \\
$A_7[3;4]$ & 8 & 17 & \nr{449} & & \\
$D_7[7;4]$ & 8 & 9 & \nr{129} & & \\
$E_7[7;6]$ & 8 & 9 & \nr{128} & & \\
\midrule
$E_6$ & 6 & 3 & -- & $\varphi$ & \nr{33} \\
$A_1\oplus E_6$ & 7 & 6 & -- & $\varphi$ on $E_6$, $-1$ on $A_1$ & \nr{319} \\
$D_5[5;4]$ & 6 & 11 & \nr{187} & $\varphi\,r_u$ & \nr{188} \\
$E_6[1;4]$ & 7 & 8 & \nr{348} & $\varphi\,r_u$ & \nr{346} \\
$A_1E_6[1,1;4]$ & 8 & 13 & \nr{314} & $\varphi\,r_u$ on $E_6$ and $u$, $-1$ on $A_1$ & \nr{252} \\
$D_7[7;6]$ & 8 & 17 & \nr{450} & $r_u$, and $-1$ on three coordinates of $D_7$ & \nr{361} \\
$D_6[6;4]$ & 7 & 10 & \nr{594} & $r_u$ with $\beta=\frac12\omega_6$ & \nr{392} \\
 & & & & $r_u$ with $\beta=\frac12\omega_1$ & \nr{593} \\
$E_7[7;4]$ & 8 & 5 & \nr{56} & $r_u$ with $\beta=\frac12\omega_7$ & \nr{44} \\
$E_7[7;8]$ & 8 & 13 & \nr{315} & $r_u$ with $\beta=\frac12\omega_7$ & \nr{253} \\
$E_7[7;10]$ & 8 & 17 & \nr{451} & $r_u$ with $\beta=\frac12\omega_7$ & \nr{362} \\
\midrule
$E_8$ & 8 & 1 & -- & $S_3$, where $\theta$ has $\beta=\frac13v$ with $(v,v)=2,4,6$ & \nr{142}, \nr{143}, \nr{164} \\
$D_4$ & 4 & 4 & -- & $S_3$, where $\theta$ is triality & \nr{494}, \nr{495}, \nr{496} \\\bottomrule
\end{tabular}
\caption{The $36$ candidates realized by fixed points of lattice VOAs: $19$ with $x\mapsto-x$ (fourth column), $11$ with another symmetry of order two (middle part) and $6$ with the group $S_3$ (lower part). The symbols are explained in the text. All candidates are identified by the second route with Hypothesis~\ref{hyp:atlas}.}
\label{tab:fixed}
\end{table}

\subsection{Inner Orbifolds}\label{sec:inner}

Some candidates share their modular datum but have different characters. The candidates \Nos~\nr{77} and \nr{78} are an example. Both have $c=6$ and the same six modules as far as the modular datum is concerned, but the first has $14$ currents and the second has $28$. The first is realized by the affine VOA $G_{2,3}$. To reach the second from there, we need a construction that changes the characters and keeps the modular datum. Fixed points alone cannot do this, because they remove states and add modules. The remedy is known from string theory \cite{Dixon:1985jw,Dixon:1986jc}. After we have kept only the invariant states of a VOA $V$, we add invariant states of integer weight from the twisted modules. The result is called the \emph{orbifold} of $V$ by the group $G$ and is denoted by $V/\!/G$ \cite{Dijkgraaf:1989hb}. We use symmetries that are generated by currents, which are called \emph{inner}. For these we show that the orbifold has the same modular datum as $V$ if two simple conditions hold. In this way we realize $16$ candidates.

The advantage of inner symmetries is that their twisted modules are known. Let $x$ be a current in a Cartan subalgebra of the Lie algebra of currents of $V$. Its zero mode $x_{(0)}$ measures a charge $t$ of the states, and $g=\e^{2\pi ix_{(0)}}$ multiplies a state of charge $t$ by $\e^{2\pi it}$. This is a symmetry of $V$, because charges add in operator products. Its order is the smallest $n$ for which all charges are multiples of $\frac1n$. We met such symmetries in Section~\ref{sec:fixed}, where the states of momentum $\alpha$ in a lattice VOA were multiplied by $\e^{2\pi i(\beta,\alpha)}$. In the twisted module all momenta were shifted by $\beta$, and the weight became $\frac12|\alpha+\beta|^2=\frac12|\alpha|^2+(\beta,\alpha)+\frac12|\beta|^2$. Here $(\beta,\alpha)$ is the charge, and the same formula holds in general \cite{Li:1997}. The space $V$ becomes a $g$-twisted module if the weight $w$ of a state of charge $t$ is replaced by
\begin{equation}
	w+t+\frac\kappa2,
	\label{eq:innerweight}
\end{equation}
where $\kappa$ is defined by the operator product $x(z)\,x(0)\sim\kappa/z^2$. For an affine VOA it is the level times the norm $(x,x)$, and for tensor products these numbers add up. For the symmetry $g^j$ we replace $x$ by $jx$, so $t$ becomes $jt$ and $\kappa$ becomes $j^2\kappa$. We build the orbifold from these twisted modules, one for each power of $g$.

We now construct \cand{78} from $V=G_{2,3}$. The Lie algebra $G_2$ has a short simple root $\alpha_1$ and a long simple root $\alpha_2$. We choose $x$ such that the currents of these two roots have the charges $\frac13$ and $0$. Then all charges are multiples of $\frac13$, and $g$ has order three. If the long roots have norm $2$, we have $(x,x)=\frac23$ and $\kappa=3\cdot\frac23=2$. The new weights are $w+t+1$ in the $g$-twisted module and $w-t+1$ in the $g^{-1}$-twisted one. So the states that we keep are those with integer $t$ in all three modules, and we count the currents among them. In $V$ itself these are the two currents of the Cartan subalgebra and those of the six long roots, which together form $\mathfrak{sl}_3$. In the $g$-twisted module, currents are the states with $t=-w$. States are created from the vacuum by modes of the currents, and each mode raises the weight by at least one and lowers the charge by at most one. So we can only use the modes $-1$ of the two currents of charge $-1$. They create $w+1$ states of weight $w$, and at level three these states vanish for $w>3$ (Appendix~\ref{app:inner}). This gives $1+2+3+4=10$ currents. The $g^{-1}$-twisted module gives ten more, with the opposite charges. The total is
\begin{equation}
	8+10+10=28,
	\label{eq:count78}
\end{equation}
as \cand{78} requires. The other modules of $G_{2,3}$ are treated in the same way. Of the six lowest weights $0,\frac87,\frac27,\frac47,\frac23,1$ only the second one changes. It becomes $\frac17$, so all weights stay the same modulo $1$.

The modular datum is preserved because charges and twists play symmetric roles. To see this, we decompose everything into modules of the fixed points $V^G$, where $G$ is generated by $g$. There are $n$ twisted modules, one for each power $g^j$, where $j=0$ is $V$ itself, and each of them splits into $n$ parts according to the charge. We label the parts by $\ell=0,\dots,n-1$ such that $t+\frac{j\kappa}2=\frac\ell n$ modulo $1$. By \eqref{eq:innerweight}, the weight in the part $(j,\ell)$, where $w$ is an integer, is $w+j\bigl(t+\frac{j\kappa}2\bigr)=\frac{j\ell}n$ modulo $1$. For $n=3$ the weights modulo $1$ are
\begin{equation}
	\renewcommand{\arraystretch}{1.2}
	\begin{array}{l|ccc}
		&j=0&j=1&j=2\\\hline
		\ell=0&0&0&0\\
		\ell=1&0&\frac13&\frac23\\
		\ell=2&0&\frac23&\frac13
	\end{array}
	\label{eq:jlweights}
\end{equation}
The first column is $V$, and the first row is the orbifold. Both are extensions of $V^G$ by simple currents of integer weight, and the table does not change if rows and columns are exchanged. It remains to compare the modules of the two extensions. Every module of $V^G$ is the fusion product of one of the $n^2$ parts with a module $X$ that receives no phase when it is moved around any of the parts (Appendix~\ref{app:inner}). As in Section~\ref{sec:tensor}, only those modules survive in an extension that receive no phase from the simple currents that are added. For the first column these are the products of the $X$ with the parts in the first column itself, and they combine into one module for each $X$. For the first row the same is true with rows and columns exchanged. So in both cases the modules have the weights modulo $1$ and the fusion products of the $X$, and by \eqref{eq:balancing}, which expresses $S$ by these data, the two modular data are equal.

This argument needs two conditions. First, the labels exist only if $\frac\kappa2$ is a multiple of $\frac1n$, so $\frac{n\kappa}2$ must be an integer. Otherwise the $g$-twisted module contains no states of integer weight. Second, $j$ and $j+n$ must mean the same, so the shift by $nx$ must turn $V$ into itself.

The $16$ candidates come from three kinds of groups, and Table~\ref{tab:inner} lists them in this order. Eleven come from a cyclic group $\Z_2$ or $\Z_3$, which is generated by one current as above, four from $\Z_2\times\Z_2$, and one from $S_3$. In all cases the orbifold has the modular datum of $V$, and the numbers of states in Table~\ref{tab:separation} single out the candidate.

\begin{table}[H]\centering\small\renewcommand{\arraystretch}{1.1}
\begin{tabular}{@{}r l l l c c@{}}\toprule
Candidate & VOA $V$ & Group & Charges of the Simple Roots & $\kappa$ & Currents \\\midrule
\nr{78} & $G_{2,3}$ & $\Z_3$ & $(\frac13,0)$ & $2$ & $28$ \\
\nr{147} & $G_{2,1}\otimes G_{2,2}$ & $\Z_3$ & $(\frac13,0)$, $(\frac13,0)$ & $2$ & $52$ \\
\nr{197} & $G_{2,4}$ & $\Z_3$ & $(\frac13,0)$ & $\frac83$ & $8$ \\
\nr{198} & $G_{2,4}$ & $\Z_2$ & $(0,\frac12)$ & $2$ & $11$ \\
\nr{217} & $\mathrm{Ex}_{\Z_3}(A_{2,9})$ & $\Z_3$ & $(\frac13,\frac13)$ & $2$ & $8$ \\
\nr{268} & $\mathrm{Ex}_{\Z_2}(A_{3,1}\otimes B_{2,3})$ & $\Z_2$ & $(\frac12,0,\frac12)$, $(0,\frac12)$ & $2$ & $29$ \\
\nr{336} & $\mathrm{Ex}_{\Z_2}(C_{3,2}\otimes\mathcal M(4,3))$ & $\Z_2$ & $(0,\frac12,0)$ & $2$ & $30$ \\
\nr{372} & $A_{1,1}\otimes G_{2,3}$ & $\Z_2$ & $(1)$, $(0,\frac12)$ & $2$ & $17$ \\
\nr{394} & $G_{2,5}$ & $\Z_3$ & $(\frac13,0)$ & $\frac{10}3$ & $8$ \\
\nr{503} & $B_{4,1}\otimes\mathrm{Ex}_{\Z_2}(A_{1,1}\otimes A_{1,7})$ & $\Z_2$ & $(0,0,0,\frac12)$, $(\frac12)$, $(\frac12)$ & $2$ & $46$ \\
\nr{571} & $F_{4,1}\otimes\mathrm{Ex}_{\Z_2}(A_{1,16})$ & $\Z_3$ & $(\frac13,0,0,\frac13)$, $(\frac13)$ & $2$ & $37$ \\\midrule
\nr{160} & $\mathrm{Ex}_{\Z_2}(A_{1,24})$ & $\Z_2\times\Z_2$ & $(\frac12)$ & $3$ & $0$ \\
\nr{310} & $\mathrm{Ex}_{\Z_2}(A_{1,32})$ & $\Z_2\times\Z_2$ & $(\frac12)$ & $4$ & $0$ \\
\nr{368} & $\mathrm{Ex}_{\Z_2}(A_{1,1}\otimes A_{1,23})$ & $\Z_2\times\Z_2$ & $(\frac12)$, $(\frac12)$ & $3$ & $0$ \\
\nr{487} & $\mathrm{Ex}_{\Z_2}(A_{1,40})$ & $\Z_2\times\Z_2$ & $(\frac12)$ & $5$ & $0$ \\\midrule
\nr{374} & $A_{1,1}\otimes G_{2,3}$ & $S_3$ & $\theta$: $(0)$, $(\frac13,0)$ & $2$ & $24$ \\
 & & & $\rho$: $(1)$, $(0,\frac12)$ & $2$ & \\\bottomrule
\end{tabular}
\caption{The $16$ inner orbifolds $V/\!/G$. The fourth column gives the generating current by the charges of the simple roots of each affine factor, in the numbering of Bourbaki. In the middle part it describes each of the three rotations, and in the lower part the generators $\theta$ and $\rho$ of $S_3$. The last column counts the currents of the orbifold.}
\label{tab:inner}
\end{table}

The cyclic groups in the upper part of the table work like \cand{78} and satisfy the two conditions. We only note that for \cand{372} the current $x$ gives integer charges to the factor $A_{1,1}$, so $g$ does not act on it. This component is still necessary, because without it $\kappa$ would be $\frac32$ and violate the first condition.

The five other candidates need a group whose elements are generated by different currents. Each element still has a twisted module that comes from $V$, and the orbifold consists of the states in all these modules that are invariant under the whole group. Theorem~\ref{thm:inner} in Appendix~\ref{app:inner} shows that it is unitary and has the modular datum of $V$ again. As before, $\frac{n\kappa}2$ must be an integer for each element, where $n$ is its order, and the table shows that this is the case. In addition, the twisted modules must multiply like the elements of the group, and this multiplication must be associative, which we check in Appendix~\ref{app:inner}.

The group $\Z_2\times\Z_2$ is needed for the four candidates without currents. One current $x$ cannot lead to them, because $g$ leaves $x$ itself invariant. The VOAs $V$ in this part of the table have the currents of $\mathfrak{sl}_2$, or two copies of them on which we let the group act in the same way. The three currents of $\mathfrak{sl}_2$ form a vector under rotations. The rotations by $\pi$ around the three coordinate axes, together with the identity, form the group $\Z_2\times\Z_2$. Each of them fixes one current and reverses the two others, so no current of $V$ is invariant under all three. The twisted modules do not contribute currents either, because their weights are at least $\frac\kappa2\ge\frac32$ (Appendix~\ref{app:inner}). So the orbifold has no currents, and in each case only one candidate with the modular datum of $V$ has this property.

The group $S_3$ is needed for \cand{374}, which has $24$ currents and the modular datum of $V=A_{1,1}\otimes G_{2,3}$. We already know two symmetries of this VOA. The symmetry $\theta$ of order three that we used for \cand{78} acts on $G_{2,3}$ and leads to \voa{375}, with $31$ currents. The symmetry $\rho$ of order two in the table leads to \cand{372}, with $17$ currents. Neither number is $24$, so we combine the two. They can be chosen such that $\rho\theta\rho=\theta^{-1}$, and then they generate $S_3$. To count the currents, we need one twisted module from each conjugacy class, because the group maps the others to it. The classes are represented by $1$, $\rho$ and $\theta$. The contributions of $\rho$ and $\theta$ follow from the two smaller orbifolds, if we subtract the currents of $V$ that $\rho$ or $\theta$ leaves invariant, which are $9$ and $11$:
\begin{equation}
	\renewcommand{\arraystretch}{1.3}
	\begin{array}{lcccc}
		\toprule
		\text{Origin}&V&\rho\text{-twisted}&\theta\text{-twisted}&\text{total}\\\midrule
		\text{Currents}&6&17-9=8&\frac12(31-11)=10&24\\\bottomrule
	\end{array}
	\label{eq:count376}
\end{equation}
The factor $\frac12$ appears because the orbifold by $\theta$ also contains the $\theta^{-1}$-twisted module. The $6$ invariant currents of $V$ are the three of $A_{1,1}$ and three of $G_{2,3}$. The same count at weight two gives $211$ states (Appendix~\ref{app:inner}), and the numbers $24$ and $211$ single out \cand{374}.

So all $16$ candidates are realized. For $14$ of them no hypothesis is needed, because the modular datum of $V$ is known from the first route. The exceptions are \Nos~\nr{217} and \nr{336}, where $V$ was itself identified with Hypothesis~\ref{hyp:atlas}.

\subsection{Commutants}\label{sec:commutants}

Some VOAs are easiest to find as the part of a larger VOA that is left when a known part is removed. \Cand{35} is an example. It has $c=\frac{38}7$, and its modular datum is the complex conjugate of that of the VOA $\mathrm{Ex}_{\Z_2}(A_{1,12})=L(0)\oplus L(12)$, which has $c=\frac{18}7$. The two central charges add up to $8$, the central charge of the lattice VOA $V_{E_8}$. This VOA is \emph{holomorphic}: its only irreducible module is itself. As we saw in Section~\ref{sec:excl-gluing}, two VOAs with complex conjugate modular data can combine to a holomorphic one. Such pairs were studied for cosets of holomorphic theories in \cite{GaberdielHampapuraMukhi:2016}, and for commutants in the moonshine module in \cite{Bae:2018qfh,BaeHarveyLeeLeeRayhaun:2021}. So if $V_{E_8}$ contains $\mathrm{Ex}_{\Z_2}(A_{1,12})$, we expect that the rest of it is the VOA that we want. In this subsection we find $45$ candidates in this way, as commutants in the holomorphic VOAs of even unimodular lattices. The commutant is always a unitary VOA, and its currents are easy to find. The difficult question is whether it is rational. We can prove this for $34$ of the $45$ candidates, and for the other $11$ we rely on Hypothesis~\ref{hyp:commutant}.

We first have to find $A_{1,12}$ in $V_{E_8}$. The currents of $V_{E_8}$ form the Lie algebra $\mathfrak e_8$, so we need an $\mathfrak{sl}_2$ in $\mathfrak e_8$ whose currents have level $12$. We use $\mathfrak{so}(8)\oplus\mathfrak{so}(8)\subset\mathfrak{so}(16)\subset\mathfrak e_8$ and let $\mathfrak{sl}_2$ act on the vector representation of the second $\mathfrak{so}(8)$ as $\mathbf5\oplus\mathbf3$. The level is one quarter of the sum of the squares of the eigenvalues of the Cartan generator. These are $4,2,0,-2,-4$ on the $\mathbf5$ and $2,0,-2$ on the $\mathbf3$, so the level is $\frac14(40+8)=12$. Under this $\mathfrak{sl}_2$ the currents of $V_{E_8}$ split as
\begin{equation}
	\mathbf{248}=28\cdot\mathbf1\oplus27\cdot\mathbf3\oplus25\cdot\mathbf5\oplus2\cdot\mathbf7.
	\label{eq:248}
\end{equation}

Let $V=\mathrm{Com}(A_{1,12},V_{E_8})$. Its central charge is $8-\frac{18}7=\frac{38}7$, and its currents are the $28$ singlets in \eqref{eq:248}, which form the first $\mathfrak{so}(8)$. The modules of $V$ are found from those of its partner $W=\mathrm{Com}(V,V_{E_8})$, which consists of all states that commute with $V$. It contains $A_{1,12}$, but it can be larger. A module $L(\lambda)$ of $A_{1,12}$ can only belong to $W$ if its lowest weight $\frac{\lambda(\lambda+2)}{56}$ is an integer, and besides $L(0)$ this is only true for $L(12)$, with the weight $3$. The lattice VOA indeed contains a highest-weight state of charge $12$ and weight $3$. This state commutes with $V$, because $A_{1,12}$ already accounts for its whole weight. So $W=\mathrm{Ex}_{\Z_2}(A_{1,12})$, as we wanted. By the rules for simple-current extensions it has five modules. The $L(\lambda)$ with $\lambda=0,2,4$ each give one, together with $L(12-\lambda)$, and $L(6)$ gives two.

If $V$ is rational, its modules can now be read off from $V_{E_8}$. We decompose $V_{E_8}$ into products of a module of $W$ and a module of $V$. Because $V_{E_8}$ is holomorphic, each module of $W$ is paired with exactly one module of $V$, and all modules of $V$ appear. The weights in $V_{E_8}$ are integers, so the lowest weights of the two add up to an integer. This gives five modules of $V$:
\begin{equation}
	\renewcommand{\arraystretch}{1.3}
	\begin{array}{lcccc}
		\toprule
		\text{Module of }W,\ \lambda&0&2&4&6\ \text{(two modules)}\\
		\text{Lowest weight }\frac{\lambda(\lambda+2)}{56}&0&\frac17&\frac37&\frac67\\\midrule
		\text{Weight in the module of }V&1&\frac67&\frac47&\frac17\\
		\text{Number of states}&28&27-1=26&25&2\text{ in total}\\\bottomrule
	\end{array}
	\label{eq:modules35}
\end{equation}
The last two rows describe the states that combine with the lowest states of $L(\lambda)$ to currents of $V_{E_8}$. Their numbers are the multiplicities in \eqref{eq:248}, except that one $\mathbf3$ consists of the currents of $A_{1,12}$ itself. All weights and all numbers agree with those of \cand{35}, whose two modules of weight $\frac17$ have two lowest states together.

It remains to prove that $V$ is rational. As explained in Section~\ref{sec:identify}, it is enough to find a known rational and $C_2$-cofinite VOA in $V$ with the same stress tensor, that is, with the full central charge $\frac{38}7$. The currents of $V$ form $D_{4,1}$, with $c=4$, so a part with $c=\frac{10}7$ is missing. We find it by looking at how $A_{1,12}$ is embedded. The currents that act only on the $\mathbf5$ form $A_{1,10}$, those that act only on the $\mathbf3$ form $A_{1,2}$, and $A_{1,12}$ is generated by their sums. We say that it is the \emph{diagonal} of the two. The states of $A_{1,2}\otimes A_{1,10}$ that commute with the diagonal also belong to $V$. They form a \emph{diagonal coset}, which we write as
\begin{equation}
	\mathcal C(k,l)=\mathrm{Com}(A_{1,k+l},A_{1,k}\otimes A_{1,l}).
	\label{eq:diagcoset}
\end{equation}
So $V$ contains $D_{4,1}\otimes\mathcal C(2,10)$. The coset has the central charge $\frac32+\frac52-\frac{18}7=\frac{10}7$, which is just the missing part. It is known to be rational and $C_2$-cofinite \cite{CreutzigFeiginLinshaw:2019}, so $V$ is rational.

All other commutants are found in the same way. We start from a product of affine VOAs in $V_L$ that has the full central charge, such as $D_{4,1}\otimes A_{1,2}\otimes A_{1,10}$ in $V_{E_8}$. In some cases the product also contains a lattice or a minimal-model VOA. Then we go down to a smaller affine VOA $A$ in several steps. Each step replaces two factors by their diagonal, or one factor by smaller affine VOAs. The commutant $V=\mathrm{Com}(A,V_L)$ contains the factors that are left over and one coset for each step, and together they have the central charge of $V$. So $V$ is rational if every one of these cosets is known to be rational and $C_2$-cofinite. The lattice $L$ is $E_8$, $E_8\oplus E_8$, the lattice $D_{16}^+$ for \Nos~\nr{167} and \nr{497}, or the lattice of rank $24$ with the root system $D_{10}E_7^2$ for \cand{250}. Appendix~\ref{app:commutants} gives $A$ and the steps for each candidate.

\begin{table}[ht]\centering\small\renewcommand{\arraystretch}{1.25}
\begin{tabular}{@{}l >{\raggedright\arraybackslash}p{3.6cm} >{\raggedright\arraybackslash}p{5.7cm} r@{}}\toprule
Rationality & Cosets in $V$ & Candidates & Number \\\midrule
Proved & all with $c<1$ & \nr{39}, \nr{75}, \nr{145}, \nr{167}, \nr{205}, \nr{245}, \nr{248}$^*$, \nr{277}, \nr{279}, \nr{307}, \nr{416}, \nr{458}, \nr{461}, \nr{506}, \nr{510}, \nr{516}, \nr{583}$^*$ & $15+2^*$ \\
Proved & some with $c\ge1$, all known to be rational & \nr{35}, \nr{108}, \nr{148}, \nr{225}, \nr{227}, \nr{261}, \nr{283}, \nr{286}, \nr{290}, \nr{302}, \nr{313}, \nr{325}, \nr{364}, \nr{378}, \nr{456}, \nr{479}, \nr{497}, \nr{575}, \nr{581} & $19$ \\\midrule
Hypothesis~\ref{hyp:commutant} & one not known to be rational & \nr{89}, \nr{133}, \nr{159}, \nr{250}, \nr{327}, \nr{332}, \nr{491}, \nr{550}, \nr{551}, \nr{570}, \nr{582} & $11$ \\\bottomrule
\end{tabular}
\caption{The commutants in lattice VOAs, and how we know that they are rational. The two candidates with a star are tensor products of an affine VOA and the commutant of \No~\nr{39} or \nr{75}. They are not counted among the $45$ candidates of this subsection.}
\label{tab:commutants}
\end{table}

Table~\ref{tab:commutants} shows for which candidates this proves that $V$ is rational. In the first two rows it does, without any hypothesis. If a coset has $c<1$, its stress tensor generates a unitary minimal model, which is rational \cite{Wang:1993}. For $c\ge1$ we need results on particular cosets. Those that occur here are the cosets $\mathcal C(k,l)$ in which one level is $2$ or $4$, and the diagonal cosets of $\mathfrak{sl}_3$ in which one level is $1$. They are known to be rational and $C_2$-cofinite \cite{CreutzigFeiginLinshaw:2019,Lin:2021,ArakawaCreutzigLinshaw:2019}.

For the $11$ candidates in the last row the argument is incomplete, because the rationality of one coset has not been proved. \voa{89} is the simplest case. Here we use $\mathfrak{sl}_5\oplus\mathfrak{sl}_5\subset\mathfrak e_8$, and $A=A_{1,20}$, with $W=\mathrm{Ex}_{\Z_2}(A_{1,20})$, comes from the $\mathfrak{sl}_2$ that acts irreducibly on the five-dimensional representation of the first $\mathfrak{sl}_5$. So $V$ contains $A_{4,1}$ from the second $\mathfrak{sl}_5$ and the coset $\mathrm{Com}(A_{1,20},A_{4,1})$ from the first. This coset has $c=4-\frac{30}{11}=\frac{14}{11}$, and we do not know a rational VOA with its stress tensor. Hypothesis~\ref{hyp:commutant} replaces the missing proof. It says that $V$ is $C_2$-cofinite, and then $V$ is rational by a theorem of McRae (Section~\ref{sec:identify}). The hypothesis is used for nothing else: also in these $11$ cases it is proved that $V$ is a unitary VOA with the right central charge and the right number of currents.

Once $V$ is rational, its partner $W$ gives us the number of its modules and their lowest weights modulo $1$, as in \eqref{eq:modules35}, and the second route gives the modular datum. For $43$ of the $45$ candidates this step does not use Hypothesis~\ref{hyp:atlas}, that the list of modular data is complete. The correspondence between the modules of $W$ and $V$ also preserves the fusion coefficients (Theorem~\ref{thm:commutant}). We compute those of $W$ from its matrix $S$, and they and the weights agree with those of the candidate. For \Nos~\nr{261} and \nr{570} we have not computed the matrix $S$ of $W$, and we use the hypothesis. The number of currents then singles out the candidate, except for \cand{167}. Both candidates with its modular datum have $55$ currents, so we also need the numbers of states of weight $\frac15$ and $\frac35$ in the modules, which we find as in \eqref{eq:modules35}.

Finally, we use two of these commutants to construct the four VOAs in the last row of Table~\ref{tab:standard}. Both \voa{510} and \voa{516} are rational without Hypothesis~\ref{hyp:commutant}, and both have a simple current of order two whose weight is $\frac12$ modulo $1$. We multiply it by a simple current of weight $\frac12$ of $V_{\sqrt4\Z}$, $A_{3,1}$ or $D_{4,1}$. The product has integer weight, so we can extend by it:
\begin{equation}
	\renewcommand{\arraystretch}{1.3}
	\begin{array}{lcccc}
		\toprule
		\text{Candidate}&\nr{504}&\nr{511}&\nr{513}&\nr{520}\\\midrule
		\text{Factors}&V_{\sqrt4\Z},\ \text{\No~\nr{510}}&V_{\sqrt4\Z},\ \text{\No~\nr{516}}&A_{3,1},\ \text{\No~\nr{516}}&D_{4,1},\ \text{\No~\nr{516}}\\
		\text{Currents}&1+52=53&1+3=4&15+3=18&28+3=31\\\bottomrule
	\end{array}
	\label{eq:commext}
\end{equation}
The extensions contain no further currents (Appendix~\ref{app:commutants}), and the second route identifies all four.

\paragraph{Characters with two VOAs} The characters do not always determine the VOA. For candidates \Nos~\nr{364} and \nr{550} there is a second commutant whose modules have the same characters. Our numbers label characters, so we tell the two VOAs apart by a letter, as in \No~\nr{364A} and \No~\nr{364B}. The characters count the currents but do not see their levels, and it is the levels that differ:
\begin{equation}
	\renewcommand{\arraystretch}{1.2}
	\begin{array}{llll}
		\toprule
		\text{VOA} & \text{Lattice VOA} & \text{Affine VOA of the currents} & \text{Rationality}\\
		\midrule
		\text{\No~\nr{364A}} & V_{E_8}^{\otimes2} & A_{1,1} & \text{Proved}\\
		\text{\No~\nr{364B}} & V_{E_8}^{\otimes2} & A_{1,16} & \text{Proved}\\
		\midrule
		\text{\No~\nr{550A}} & V_{E_8}^{\otimes2} & A_{1,1}\otimes A_{1,7}\otimes A_{1,8} & \text{Hypothesis~\ref{hyp:commutant}}\\
		\text{\No~\nr{550B}} & V_{D_{16}^+} & A_{1,1}\otimes A_{1,1}\otimes A_{1,14} & \text{Hypothesis~\ref{hyp:commutant}}\\
		\bottomrule
	\end{array}
	\label{eq:twovoas}
\end{equation}
The two VOAs of each pair are commutants of the same $W$, embedded in two different ways. So they have the same modular datum, and they also have the same number of currents. Take \No~\nr{550B}, where $W=G_{2,1}\otimes G_{2,3}$. The currents of $V_{D_{16}^+}$ form $\mathfrak{so}(32)$, and we embed $\mathfrak g_2\oplus\mathfrak g_2$ such that the vector representation is $3\cdot\mathbf7$ of one $\mathfrak g_2$, one $\mathbf7$ of the other, and four singlets. The currents that commute with both form $\mathfrak{so}(3)\oplus\mathfrak{so}(4)$. The $\mathfrak{so}(3)$ rotates the three copies of $\mathbf7$, so its vector representation occurs seven times and its level is $7\cdot2=14$. The $\mathfrak{so}(4)$ rotates the singlets and gives the two factors $A_{1,1}$. The part of $V$ that is not known to be rational is the coset $\mathrm{Com}(G_{2,3},B_{3,3})$ with $c=\frac{15}8$. Appendix~\ref{app:commutants} treats \No~\nr{364B}.

\subsection{Special Constructions}\label{sec:special}

Ten standard candidates are left.\footnote{The candidates \Nos~\nr{248}, \nr{375} and \nr{583} are tensor products of an affine VOA with a VOA of Section~\ref{sec:inner} or~\ref{sec:commutants}, so we do not count them here.} For each of them a small change to one of the previous constructions is enough, and there are three such changes. In Section~\ref{sec:commutants} we took commutants in holomorphic VOAs, and now the large VOA has several irreducible modules. In Section~\ref{sec:fixed} we took fixed points of lattice VOAs, and now the symmetry acts on another VOA. In Section~\ref{sec:tensor} we extended VOAs by simple currents, and now we first remove some currents, which creates many new simple currents. Table~\ref{tab:special} lists the VOAs.

\begin{table}[ht]\centering\small\renewcommand{\arraystretch}{1.25}
\begin{tabular}{@{}r l c r r l@{}}\toprule
Candidate & VOA & $c$ & Modules & Currents & Hypotheses \\\midrule
\multicolumn{6}{@{}l}{\emph{Commutants}} \\
\nr{376} & \voaname{376} & $5$ & $12$ & $9$ & none \\
\nr{549} & \voaname{549} & $\frac{16}5$ & $12$ & $0$ & none \\
\nr{454} & \voaname{454} & $\frac{236}{35}$ & $12$ & $52$ & none \\
\nr{398} & \voaname{398} & $\frac{70}9$ & $12$ & $35$ & \ref{hyp:commutant} \\\midrule
\multicolumn{6}{@{}l}{\emph{Fixed points}} \\
\nr{237} & \voaname{237} & $\frac{28}5$ & $9$ & $14$ & \ref{hyp:atlas} \\
\nr{492} & \voaname{492} & $\frac{26}5$ & $12$ & $9$ & \ref{hyp:atlas} \\
\nr{493} & \voaname{493} & $\frac{14}5$ & $12$ & $1$ & \ref{hyp:atlas} \\\midrule
\multicolumn{6}{@{}l}{\emph{Extensions after removing currents}} \\
\nr{365} & \voaname{365} & $\frac{18}5$ & $12$ & $0$ & \ref{hyp:atlas} \\
\nr{249} & \voaname{249} & $8$ & $10$ & $8$ & \ref{hyp:atlas} \\
\nr{369} & \voaname{369} & $\frac{94}{25}$ & $12$ & $2$ & none \\\bottomrule
\end{tabular}
\caption{The ten candidates of this subsection. \Cand{369} is identified by the first route and the others by the second.}
\label{tab:special}
\end{table}

As before, the second route needs the central charge, the number of modules and their lowest weights modulo $1$. These determine the modular datum. For \Nos~\nr{249}, \nr{398} and \nr{454} we also need the number of currents, and for the other six no other candidate has the same modular datum. For the four commutants in the table we also know the fusion coefficients, so they do not need Hypothesis~\ref{hyp:atlas}. We explain each change with one example. The proofs and the other cases are in Appendix~\ref{app:special}.

\subsubsection*{Commutants in VOAs with Several Modules}

\Cand{376} has $c=5$ and twelve modules. Let $H$ be \voa{78}, which has $c=6$ and six modules. Its $28$ currents form $\mathfrak{so}(8)$ at level one. Any root of $\mathfrak{so}(8)$ gives an $A_{1,1}$ in $H$, with $c=1$ and two modules. So we try $V=\mathrm{Com}(A_{1,1},H)$, which has the right central charge.

In a holomorphic VOA, each module of $V$ belongs to one module of its partner $W$. If $H$ has several modules, we have to decompose each of them. An irreducible module $N$ of $H$ is a sum of products of a module $M$ of $W$ and a module of $V$, and we write $(M,N)$ for the second factor. If every irreducible module of $W$ already occurs in $H$ itself, then the $(M,N)$ are all the irreducible modules of $V$, one for each pair, and they are different from each other (Theorem~\ref{thm:pairs}). The weights of the two factors add up to a weight of $N$, so the lowest weight of $(M,N)$ is $h_N-h_M$ modulo $1$. For a holomorphic $H$ this is the rule of Section~\ref{sec:commutants}. The fusion coefficients of $V$ are products of those of $W$ and of $H$.

In the example $W=A_{1,1}$, because its other module $L(1)$ has weight $\frac14$ and cannot be added. This module occurs in $H$: under the $\mathfrak{sl}_2$ of one root, the $28$ currents of $\mathfrak{so}(8)$ split into $9\cdot\mathbf1\oplus8\cdot\mathbf2\oplus\mathbf3$. So $V$ has $2\cdot6=12$ modules, with the weights modulo $1$
\begin{equation}
	\renewcommand{\arraystretch}{1.3}
	\begin{array}{lcccccc}
		\toprule
		h_N&0&\frac17&\frac27&\frac47&\frac23&1\\\midrule
		M=L(0),\ h_M=0&0&\frac17&\frac27&\frac47&\frac23&0\\
		M=L(1),\ h_M=\frac14&\frac34&\frac{25}{28}&\frac1{28}&\frac9{28}&\frac5{12}&\frac34\\\bottomrule
	\end{array}
	\label{eq:pairs378}
\end{equation}
These are the weights of \cand{376}. The nine singlets are the currents of $V$. Rationality is easy here, because $A_{1,1}$ is the lattice VOA $V_{\sqrt2\Z}$, and the commutant of a lattice VOA in a rational VOA is rational (Lemma~\ref{lem:remove}).

The candidates \Nos~\nr{549} and \nr{454} work in the same way. For \cand{549} we remove a $G_{2,1}$ from the same $H$. Its two modules again give twelve pairs. For \cand{454}, $H$ is the simple-current extension of $A_{1,5}\otimes E_{7,1}$, which has three modules. The $52$ currents of the candidate point to $F_4$, which is the part of $E_7$ that commutes with an $\mathfrak{sl}_2$ of level three. The diagonal of this $\mathfrak{sl}_2$ and the one of $A_{1,5}$ has level eight, and we take $V=\mathrm{Com}(A_{1,8},H)$. Its partner is $W=\mathrm{Ex}_{\Z_2}(A_{1,8})$ with four modules, so there are $4\cdot3=12$ pairs. In both cases $V$ contains a product of known rational VOAs with the full central charge, so Hypothesis~\ref{hyp:commutant} is not needed.

\Cand{398} is the only one of the ten that uses Hypothesis~\ref{hyp:commutant}. It has the same modular datum as \voa{396}, but $35$ currents instead of $14$. This is the dimension of $\mathfrak{sl}_6$, and there is a natural way to obtain an $\mathfrak{sl}_6$. The long roots of $G_2$ form an $\mathfrak{sl}_3$, so $G_{2,5}$ contains $A_{2,5}$, and $\mathfrak{sl}_3$ acts on the symmetric tensors in $\C^3\otimes\C^3$, which form a $\C^6$. This gives $A_{2,5}\subset A_{5,1}$, where both have $c=5$. We replace $A_{2,5}$ in $G_{2,5}$ by $A_{5,1}$. To do this, let $C=\mathrm{Com}(A_{2,5},G_{2,5})$ and write
\begin{equation}
	G_{2,5}=\bigoplus_\lambda L(\lambda)\otimes C_\lambda,\qquad V=\bigoplus_{i=0}^5L(\omega_i)\otimes\Bigl(\bigoplus_{\lambda\in I_i}C_\lambda\Bigr).
	\label{eq:mirror405}
\end{equation}
Here $L(\lambda)$ are the modules of $A_{2,5}$ and $C_\lambda$ those of $C$. The $L(\omega_i)$ with $\omega_0=0$ are the six modules of $A_{5,1}$, and $I_i$ is the set of all $\lambda$ for which $L(\omega_i)$ contains $L(\lambda)$. If $C$ is rational, $V$ is a VOA whose modules have the weights of those of $G_{2,5}$ modulo $1$ and the same fusion coefficients (Appendix~\ref{app:special}). It contains the $35$ currents of $\mathfrak{sl}_6$, and no other candidate with this modular datum has $35$ or more. The gap is that the rationality of $C$, which has $c=\frac{70}9-5=\frac{25}9$, has not been proved. Here we need Hypothesis~\ref{hyp:commutant}.

\subsubsection*{Fixed Points of Other VOAs}

A product of a VOA with itself has an obvious symmetry of order two, the exchange $\sigma$ of the two factors. \Cand{237} suggests using it for $G_{2,1}\otimes G_{2,1}$. It has $c=\frac{28}5$, twice the central charge of $G_{2,1}$, and $14$ currents, as many as there are sums of a current of $G_{2,1}$ and its copy. So we take the fixed points $V=(G_{2,1}\otimes G_{2,1})^{\Z_2}$.

The modules follow from the rules of Section~\ref{sec:fixed}. The VOA $G_{2,1}$ has the modules $L(0)$ and $L(\omega_1)$, of weights $0$ and $\frac25$. A product of two different modules is exchanged with the product in the other order, and the two give one module of $V$. A product $M\otimes M$ is preserved, and it splits into its symmetric and its antisymmetric part. What is new are the $\sigma$-twisted modules, where a field turns into its copy when it is carried once around the origin. It comes back to itself only after two turns. So the two copies together are one field on a circle of twice the length, and there is one twisted module for each $M$. On the longer circle all energies of one copy are divided by two, including its ground-state energy $-\frac c{24}$ with $c=\frac{14}5$ \cite{BarronDongMason:2002}. If $w$ is a weight in $M$, the weight $w'$ in the twisted module satisfies
\begin{equation}
	w'-\frac{2c}{24}=\frac12\Bigl(w-\frac c{24}\Bigr),\qquad\text{so}\qquad w'=\frac w2+\frac c{16}.
	\label{eq:permweight}
\end{equation}
Each twisted module splits into two, whose weights differ by $\frac12$ modulo $1$. In total we find nine modules:
\begin{equation}
	\renewcommand{\arraystretch}{1.3}
	\begin{array}{lccccc}
		\toprule
		\text{Origin}&L(0)\otimes L(\omega_1)&L(0)^{\otimes2}&L(\omega_1)^{\otimes2}&\text{twisted},\,L(0)&\text{twisted},\,L(\omega_1)\\\midrule
		\text{Lowest weights}&\frac25&0,\,1&\frac45,\,\frac45&\frac7{40},\,\frac{27}{40}&\frac38,\,\frac78\\\bottomrule
	\end{array}
	\label{eq:modules239}
\end{equation}
These are the weights of \cand{237}.

The central charges of \Nos~\nr{492} and \nr{493} are larger by one than those of $A=C_{3,1}$ and $A=A_{1,3}$. So we add one free boson and take $U=\mathrm{Ex}_{\Z_2}(A\otimes V_{\sqrt{10}\Z})$, where the simple current has the weight $\frac34+\frac54=2$. The candidates have only $9$ and $1$ currents, so we need a symmetry that removes the others. It reverses the free boson, as in Section~\ref{sec:fixed}, and it is generated by a current on $A$, as in Section~\ref{sec:inner}. Of the ten modules of $U$, two are preserved and eight are exchanged in pairs. With the twisted modules this gives $4+4+4=12$. This symmetry exists on all of $U$ and has order two, because $U$ is contained in the lattice VOA that we used for \cand{392}, and the symmetry is the same (Appendix~\ref{app:special}).

\subsubsection*{Extensions after Removing Currents}

\Cand{365} has $c=\frac{18}5$, twelve modules and no currents. The affine VOA $A_{2,7}$ has $c=\frac{28}5$, which is larger by two. If we remove the two currents of its Cartan subalgebra, we obtain the parafermion VOA $\mathrm{PF}(A_{2,7})$ \cite{Gepner:1987sm} with the right central charge. It has no currents, but it has $588$ modules, far too many. However, many of them differ only by fusion with a simple current, and we can use these simple currents to extend.

To see where the simple currents come from, we decompose $A_{2,7}$ by the charges under the two Cartan currents. The states with charge $\alpha$ lie in a product of a module of a lattice VOA, which carries the charge, and a module $C_\alpha$ of $\mathrm{PF}(A_{2,7})$. Charges add in operator products, so the fusion products are $C_\alpha\boxtimes C_{\alpha'}=C_{\alpha+\alpha'}$, and all $C_\alpha$ are simple currents. The charges $\alpha$ lie in the root lattice $Q$ of $\mathfrak{sl}_3$, and those in $7Q$ are carried by the lattice VOA alone (Appendix~\ref{app:special}). This leaves $49$ simple currents. The charge accounts for the weight $\frac{(\alpha,\alpha)}{14}$, so the weight of $C_\alpha$ is $-\frac{(\alpha,\alpha)}{14}$ modulo $1$. For $\alpha=\alpha_1+3\alpha_2$ we have $(\alpha,\alpha)=2+18-6=14$, and the multiples of $\alpha$ form a group $\Z_7$ of simple currents with integer weight. We extend by this group. No module is fixed, so an extension by $n$ simple currents divides the number of modules by $n^2$: one factor $n$ comes from the condition that the simple currents produce no phase, and the other because the remaining modules combine in sets of $n$. So $\frac{588}{7^2}=12$ modules are left, and their weights are those of \cand{365}.

For the other two candidates we remove one current, for \cand{249} from $C_{3,3}$ with $c=9$:
\begin{equation}
	\renewcommand{\arraystretch}{1.3}
	\begin{array}{lcccc}
		\toprule
		\text{Candidate}&\text{Affine VOA}&\text{Modules after removal}&\text{Group}&\text{Modules after extension}\\\midrule
		\nr{365}&A_{2,7}&588&\Z_7&588/7^2=12\\
		\nr{249}&C_{3,3}&90&\Z_3&90/3^2=10\\
		\nr{369}&A_{1,23}&276&\Z_{138}&276\cdot6\cdot138/138^2=12\\\bottomrule
	\end{array}
	\label{eq:removed}
\end{equation}
\Cand{369} has two currents, and its central charge is larger by two than that of the parafermion VOA $\mathrm{PF}_{23}$. So before we extend, we multiply $\mathrm{PF}_{23}$ by two lattice VOAs of rank one, $V_{\sqrt6\Z}$ and $V_{\sqrt{138}\Z}$, which have $6$ and $138$ modules. All three factors have known matrices $S$, so this candidate takes the first route and needs no hypothesis.

With this, all $574$ standard candidates are realized. Section~\ref{sec:exotic} treats the $12$ exotic ones.

\section{Exotic VOAs}\label{sec:exotic}

\subsection{Exotic Candidates and Condensable Algebras}\label{sec:ex-where}

For twelve candidates the constructions of Section~\ref{sec:standard} do not lead us to a VOA, and we call them \emph{exotic}. They are the nine candidates in Table~\ref{tab:exotic} and \Nos~\nr{341}, \nr{359} and \nr{360}. Still, every candidate comes with a modular datum, and for most of the twelve a modular tensor category with this datum is known. In this subsection we show how the category tells us where to look for the VOA: for nine of the candidates inside a certain lattice VOA with the same central charge, and for the other three inside a VOA of larger central charge.

We first describe the categories. For eight candidates the category is constructed from a \emph{fusion category}, a simpler structure that need not come from a VOA. Like the modules of a VOA, the objects of a fusion category can be multiplied, and there are finitely many irreducible ones, but there need not be a rule for moving one object around another. We obtain such a rule if we take the objects of a fusion category together with all consistent ways to move them past the others. The result is a modular tensor category, the \emph{Drinfeld center}. Three kinds of fusion categories appear here:
\begin{itemize}[itemsep=2pt,topsep=4pt]
	\item \emph{Near-group categories}, whose irreducible objects are the elements of a finite group and one more object \cite{EvansGannon:2014,Izumi:2015}. In our cases the group is $\Z_5$, $\Z_7$ or $\Z_9$, and the product of the additional object with itself contains each group element once and the object itself as many times as the group has elements. The Drinfeld center is a product of two modular tensor categories. In one of them all irreducible objects are simple currents, and we need the other one.
	\item The \emph{Haagerup category}, which has six irreducible objects and was discovered in the study of operator algebras, and two variants of it, called \emph{twisted} \cite{EvansGannon:Haagerup}. The Drinfeld centers of the two variants also arise from near-group categories with the group $\Z_9$, in the way just described \cite{Izumi:2015}.
	\item A category known as $2D2$, which was also found in the study of operator algebras \cite{EdieMichellIzumiPenneys:2021}.
\end{itemize}
Four candidates remain. For \cand{333} we know of no earlier construction of a category with its modular datum. Ng, Rowell and Wen suggested that one could arise by condensation from the Drinfeld center of a near-group category with the group $\Z_{12}$ \cite{NgRowellWen2025}. The VOA that we construct provides such a category. For the last three, \Nos~\nr{341}, \nr{359} and \nr{360}, categories have been found by solving the consistency equations for the fusion and the exchange of modules directly \cite{AnyonAtlas,BereanDutcher:2026}. All of this concerns only the categories, and it does not provide a VOA.

To pass from the category to a VOA, we look for a larger VOA that contains $V$ and has the same stress tensor. If the larger VOA is one that we know, we can search for $V$ inside it. This reverses Section~\ref{sec:tensor}, where we knew the smaller VOA and enlarged it. In both cases the larger VOA is a sum of irreducible modules of $V$ that contains $V$ itself once. For the extensions by simple currents, that is, by modules of quantum dimension $1$, it was enough that the added modules form a group and have integer weights. Below the added modules are not simple currents. Then integer weights are not sufficient, because the operator products of the added fields must also be consistent with each other. Whether this is possible can be decided in the modular tensor category of $V$, which contains the associativity of the fusion products and the exchange of modules, and not just the fusion rules and the modular datum \cite{HuangKirillovLepowsky:2015}. A sum of modules for which it is possible is called a \emph{condensable algebra}. So the category tells us which larger VOAs are possible, even before $V$ is known.

We explain this with \cand{297}, our main example. It has $c=6$ and ten irreducible modules, and one of them, which we call $N$, has lowest weight $1$. The characters begin with
\begin{equation}
	\chi_0=q^{-1/4}\,(1+3q+54q^2+277q^3+\cdots),\qquad \chi_N=q^{-1/4}\,(45q+435q^2+2565q^3+\cdots).
	\label{eq:char299}
\end{equation}
We assume for the moment that a VOA $V$ with these characters exists, and that its category is the known one, which comes from a near-group category. The second point is an assumption too, because a modular datum need not determine the category. The module $N$ is not a simple current, since its quantum dimension $d_N=S_{0N}/S_{00}=\frac{9+\sqrt{77}}2$ is larger than $1$. But $V\oplus N$ is a condensable algebra in this category (Appendix~\ref{app:ambient}). Hence there is a larger VOA $V\oplus N$, and it has $3+45=48$ currents.

To recognize this larger VOA, we determine its modules. Each of them is a sum of modules of $V$, and the matrix $S$ shows which ones occur. The vacuum character of the larger VOA is $\chi_0+\chi_N$, and the matrix $S$ of the candidate gives
\begin{equation}
	(\chi_0+\chi_N)(-1/\tau)=\tfrac1{\sqrt7}\left(\chi_0+\chi_N+2\chi_{3/7}+2\chi_{5/7}+2\chi_{6/7}\right)(\tau),
	\label{eq:S299}
\end{equation}
where $\chi_{3/7}$, $\chi_{5/7}$ and $\chi_{6/7}$ belong to the modules of $V$ with these lowest weights. The other five modules drop out.

We now show that these terms belong to seven modules of quantum dimension $1$. The right-hand side of \eqref{eq:S299} must be a sum over the irreducible modules of the larger VOA, in which each character is multiplied by its quantum dimension times a common factor. The vacuum occurs only in $V\oplus N$ itself, which has quantum dimension $1$, so the factor is $\frac1{\sqrt7}$. With this, $V\oplus N$ already accounts for $\chi_0+\chi_N$. All weights in one irreducible module agree modulo $1$, but $\frac37$, $\frac57$ and $\frac67$ do not, so each of the others consists of $m$ copies of one of the three remaining modules. Its quantum dimension for the larger VOA is the one for $V$ divided by $1+d_N$, because quantum dimensions are measured relative to the vacuum module, which is now $V\oplus N$. Each of the three modules has quantum dimension exactly $1+d_N$ for $V$, so the result is $m$. The module therefore contributes $m\cdot m$ to one of the coefficients $2$ in \eqref{eq:S299}, and $2=1+1$ is the only way to write $2$ as a sum of squares. Hence there are two modules for each of the three weights, all with $m=1$. The two contain the same states, and only the action of the fields in $N$ is different. Together with $V\oplus N$ the larger VOA has seven irreducible modules, and all of them are simple currents, although $N$ is not.

This is what we expect of a lattice VOA. All irreducible modules of a lattice VOA $V_\Lambda$ are simple currents, their number is the determinant of $\Lambda$, and $c$ is the rank of $\Lambda$. We therefore look for a lattice of rank $6$ and determinant $7$ whose lattice VOA has $48$ currents. The root lattice $A_6$ has these properties, since $\dim\mathfrak{sl}_7=48$. Besides the vacuum module, the lattice VOA $V_{A_6}=A_{6,1}$ has six modules, with lowest weights $\frac37$, $\frac57$ and $\frac67$ and with $7$, $21$ and $35$ lowest states, each of them twice. The modules of \cand{297} with these lowest weights have the same numbers of lowest states. We conclude that its VOA should be a part of $A_{6,1}$, and that $A_{6,1}=V\oplus N$.

\begin{table}[!t]\centering\small\renewcommand{\arraystretch}{1.3}\setlength{\tabcolsep}{3.5pt}
\begin{tabular}{@{}r c l l l c c@{}}\toprule
\No & $c$ & Currents of $V$ & Origin & Lattice VOA & Its Currents & Its Modules \\\midrule
\nr{297} & $6$ & $A_{1,56}$ & near-group, $\Z_7$ & $A_{6,1}$ & $3+45=48$ & $7$ \\
\nr{298} & $6$ & $G_{2,2}$ & near-group, $\Z_7$ & $A_{6,1}$ & $14+34=48$ & $7$ \\
\nr{163} & $8$ & $D_{4,1}\oplus\mathfrak u(1)$ & near-group, $\Z_5$ & $\mathrm{Ex}_{\Z_2}(E_{7,1}\otimes V_{\sqrt{10}\Z})$ & $29+105=134$ & $5$ \\
\nr{399} & $8$ & $A_{1,1}\oplus A_{1,3}\oplus A_{1,4}$ & twisted Haagerup & $\mathrm{Ex}_{\Z_4}(D_{7,1}\otimes V_{\sqrt{36}\Z})$ & $9+83=92$ & $9$ \\
\nr{400} & $8$ & $A_{2,1}\oplus G_{2,1}$ & twisted Haagerup & $\mathrm{Ex}_{\Z_4}(D_{7,1}\otimes V_{\sqrt{36}\Z})$ & $22+70=92$ & $9$ \\
\nr{401} & $8$ & $A_{1,120}$ & twisted Haagerup & $A_{8,1}$ & $3+77=80$ & $9$ \\
\nr{269} & $8$ & $A_{2,1}\oplus\mathfrak u(1)^2$ & $2D2$ & $E_{7,1}\otimes A_{1,1}$ & $10+126=136$ & $4$ \\
\nr{333} & $5$ & none & see text & $A_{5,1}$ & $0+35=35$ & $6$ \\\midrule
\nr{366} & $8$ & $A_{1,1}\oplus A_{1,39}$ or $A_{1,3}\oplus A_{1,13}$ & Haagerup & $E_{6,1}\otimes A_{2,1}$ & $6+80=86$ & $9$ \\\bottomrule
\end{tabular}
\caption{The nine exotic candidates that lead to a lattice VOA. The fourth column gives the fusion category from which the modular tensor category of the candidate is obtained. The currents of $V$ are those of the VOAs constructed below or, for \No~\nr{366}, in the literature. The last two columns describe the lattice VOA $V\oplus N$. Its currents are those of $V$ and the states of weight one in $N$, and the number of its modules is given by \eqref{eq:localcount}. The candidates \Nos~\nr{399} and \nr{400} belong to one of the twisted Haagerup categories, and \cand{401} to the other.}
\label{tab:exotic}
\end{table}

That the larger VOA is a lattice VOA is not an accident of this example. In Appendix~\ref{app:ambient} we prove it for every VOA with $c\le8$ and every condensable algebra in its category for which all modules of the larger VOA are simple currents and form a group with few generators, as in all our cases (Theorem~\ref{thm:ambient}). This leads to a lattice VOA for nine of the twelve candidates, which are listed in Table~\ref{tab:exotic}. In each case we take $V\oplus N$ for one module $N$ of lowest weight $1$. For \Nos~\nr{269} and \nr{333} it is not known from the literature that this is a condensable algebra. It is a guess, which the constructed VOA will confirm. The guess is supported by the characters. The vacuum character of the lattice VOA must be $\chi_0+\chi_N$, and in all nine cases the first five coefficients agree.

None of this proves that a VOA exists, because we assumed $V$ and its category from the beginning. What we have gained is a place to search. In Sections~\ref{sec:ex-build}--\ref{sec:ex-modules} we therefore start again from the lattice VOA $V_\Lambda$. We construct a subalgebra of it explicitly, show that it is rational, and identify its characters with those of the candidate with the help of Hypothesis~\ref{hyp:atlas}. These proofs assume neither that $V$ exists nor anything about its category.

The subalgebra inherits the inner product of $V_\Lambda$, as do all its irreducible modules that occur in lattice modules. For \cand{297} this accounts for only five of the ten modules. The other five occur in the fusion square of the complement of the vacuum representation in $V_\Lambda$. {The positivity theorem of Arhancet~\cite[Proposition~5.2]{Arhancet:HaagerupNetsII}} gives an invariant inner product on this fusion product. Appendix~\ref{app:moduleunitarity} develops this argument and a second criterion using the branching matrix. We treat the orbifold \No~\nr{400} in Appendix~\ref{app:ex407}.

\Cand{366} is the only one of the nine that we do not construct ourselves. Evans and Gannon showed that its modular datum has only two possible character vectors at $c=8$, those of \Nos~\nr{366} and~\nr{367}, and they suggested to look for the VOA in $E_{6,1}\otimes A_{2,1}$ \cite{EvansGannon:Haagerup}. Two VOAs with its characters are described in recent papers. The first, \No~\nr{366A}, has the currents $A_{1,1}\oplus A_{1,39}$ and was announced independently in \cite{Huang:Haagerup} and \cite{Riesen:2026}. The second, \No~\nr{366B}, has the currents $A_{1,3}\oplus A_{1,13}$ \cite{Jiao:Haagerup}. {Arhancet proves that an algebra isomorphic to \No~\nr{366B} is completely unitary and that its representation category is braided equivalent to the Haagerup center~\cite[Section~2.4 and Theorem~6.1]{Arhancet:HaagerupCenterIII}. The proof does not use the results of \cite{Arhancet:HaagerupNetsII} that assume this equivalence. Since this algebra has six currents and \No~\nr{367} has nineteen, \No~\nr{366B} alone suffices to realize \No~\nr{366}. Using the comparison of Dong, Jiao and Xu~\cite{DongJiaoXu:2026}, Arhancet also identifies \No~\nr{366A} with the twin of \No~\nr{366B} and proves its complete unitarity~\cite[Theorems~7.9 and~7.13 and Section~8.2]{Arhancet:HaagerupCenterIII}.}

The last three candidates, \Nos~\nr{341}, \nr{359} and \nr{360}, are of a different kind: their categories have no condensable algebra except $V$ itself. The matrix $S$ excludes all others (Appendix~\ref{app:ambient}). In particular these categories are not Drinfeld centers, which always contain a condensable algebra larger than $V$ \cite{DavydovMuegerNikshychOstrik:2013}. A VOA with such a category is not contained in any larger one with the same stress tensor, so we search in a VOA of larger central charge. We use $V_{E_8}\otimes V_{E_8}$, with $c=16$, and construct these three VOAs as commutants in Sections~\ref{sec:ex-343} and~\ref{sec:ex-pair}. In contrast to Section~\ref{sec:commutants}, the part that we remove is not a known rational VOA, and most of the work is to find it and to prove rationality. Since $V_{E_8}\otimes V_{E_8}$ is holomorphic, all irreducible modules of these commutants occur in it, as in Section~\ref{sec:commutants}. Their inner products are inherited from the holomorphic VOA.

\subsection{Constructing the VOA}\label{sec:ex-build}

Section~\ref{sec:ex-where} told us in which lattice VOA $V_\Lambda$ to search. We now construct a VOA $U\subset V_\Lambda$ explicitly and show that it has exactly as many states of small weight as the candidate requires. This covers all of Table~\ref{tab:exotic} except \No~\nr{366}, without any hypothesis. Our example is \cand{297}, with $V_\Lambda=A_{6,1}$. If $U_w$ denotes the space of states of weight $w$ in $U$, the vacuum character in \eqref{eq:char299} requires $\dim U_1=3$, $\dim U_2=54$ and $\dim U_3=277$. Since a $C_2$-cofinite VOA is generated by finitely many states, we look for generators, beginning with the smallest weights.

At weight one we need a Lie algebra $\mathfrak g$ of three currents. The tests of Section~\ref{sec:bootstrap} leave only $A_{1,56}$ and $\mathfrak u(1)^3$ for this candidate. We try $A_{1,56}$, because the currents $\mathfrak{sl}_7$ of $A_{6,1}$ contain it in a natural way, as the $\mathfrak{sl}_2$ that acts irreducibly on $\C^7$. Let $\eta_1,\dots,\eta_7$ be the weights of $\C^7$, so that $\alpha_i=\eta_i-\eta_{i+1}$ are the simple roots of $\mathfrak{sl}_7$. This $\mathfrak{sl}_2$ is spanned by
\begin{equation}
	h=\operatorname{diag}(6,4,2,0,-2,-4,-6),\qquad x^+=\sum_{i=1}^6\e^{\alpha_i},\qquad x^-=-\sum_{i=1}^6i(7-i)\,\e^{-\alpha_i},
	\label{eq:principal}
\end{equation}
with the signs of Appendix~\ref{app:subalgebra} for the operator products of the $\e^\alpha$. In $A_{6,1}$ the operator product of $h$ with itself is $h(z)h(0)\sim\operatorname{tr}(h^2)/z^2=112/z^2$, and in $A_{1,k}$ it is $2k/z^2$. So the level is indeed $k=56$.

At weight two we write $a_{(n)}$ for the modes of the field of a state $a$, defined by $a(z)=\sum_na_{(n)}z^{-n-1}$. If $a$ has weight $w_a$, the mode $a_{(n)}$ changes the weight by $w_a-n-1$. The currents provide the space $\mathcal S=\operatorname{span}\{a_{(-1)}b,\,a_{(-2)}\id:a,b\in\mathfrak g\}$ of dimension $6+3=9$, where $\id$ is the vacuum. So $U_2=\mathcal S\oplus Y$ with a space $Y$ of $54-9=45$ further states. We choose $Y$ orthogonal to $\mathcal S$. Here we use the invariant bilinear form $(u,v)$ of $A_{6,1}$. It is non-degenerate at each weight, and also on $\mathfrak g$ and $\mathcal S$. If $L_1a=0$, the adjoint of $a_{(n)}$ is $\pm a_{(2w_a-2-n)}$, so modes that raise the weight and modes that lower it are exchanged (Appendix~\ref{app:subalgebra}). For $a,b\in\mathfrak g$ the states $a_{(1)}y$ and $L_1y$ are then orthogonal to $b$, because the adjoints of $a_{(1)}$ and $L_1$ are $-a_{(-1)}$ and $L_{-1}$. But they have weight one and must lie in $U_1=\mathfrak g$, so they vanish. In the same way $a_{(2)}y=0$, and altogether
\begin{equation}
	a_{(n)}y=0\quad(a\in\mathfrak g,\ n\ge1),\qquad L_1y=0\qquad\text{for all }y\in Y .
	\label{eq:primary}
\end{equation}
The zero modes $a_{(0)}$ map $Y$ to itself, so $Y$ is a representation of $\mathfrak{sl}_2$. The method of Section~\ref{sec:fourth}, applied to $A_{1,56}$ and the characters of the candidate, gives $\operatorname{Tr}_{U_2}h_{(0)}^2=2688$ and $\operatorname{Tr}_{U_2}h_{(0)}^4=365952$. Among the states of $A_{6,1}$ that satisfy \eqref{eq:primary} there are $264$ possible representations $Y$ of dimension $45$, up to isomorphism. Together with $\mathcal S$, two of them give the first sum, and only one also gives the second. So we look for
\begin{equation}
	Y\cong\mathbf 1\oplus\mathbf 5\oplus\mathbf 9\oplus\mathbf{13}\oplus\mathbf{17}.
	\label{eq:shape}
\end{equation}
This only guides the search, and the final proof does not use it. The operator products decide where these five representations lie in $A_{6,1}$. For $y,y'\in Y$ we have
\begin{equation}
	y(z)\,y'(0)\sim\frac{y_{(3)}y'}{z^4}+\frac{y_{(2)}y'}{z^3}+\frac{y_{(1)}y'}{z^2}+\frac{y_{(0)}y'}{z},
	\label{eq:yope}
\end{equation}
and the four numerators have the weights $0,1,2,3$. All of them belong to $U$, and the first is a multiple of $\id$. Since $U$ must not contain more states of weight at most two than those chosen above, we need
\begin{equation}
	y_{(2)}y'\in\mathfrak g,\qquad y_{(1)}y'\in\mathcal S\oplus Y\qquad\text{for all }y,y'\in Y .
	\label{eq:closure}
\end{equation}
We now write \eqref{eq:closure} in coordinates. The representation $\mathbf 1$ in $Y$ is known. It is spanned by the stress tensor of $A_{6,1}$ minus that of $A_{1,56}$, because $U$ and $A_{6,1}$ have the same stress tensor. Its products with $Y$ satisfy \eqref{eq:closure} automatically. Each of the other four is determined by its state $y_{\mathbf d}$ of highest charge, where $\mathbf d$ is $\mathbf 5$, $\mathbf 9$, $\mathbf{13}$ or $\mathbf{17}$. The states with \eqref{eq:primary} contain these representations $4$, $5$, $4$ and $3$ times. So
\begin{equation}
	y_{\mathbf d}=\sum_{i=1}^{m_{\mathbf d}}c^{\mathbf d}_i\,v^{\mathbf d}_i,\qquad (m_{\mathbf 5},m_{\mathbf 9},m_{\mathbf{13}},m_{\mathbf{17}})=(4,5,4,3),
	\label{eq:unknowns}
\end{equation}
where $v^{\mathbf d}_1,\dots,v^{\mathbf d}_{m_{\mathbf d}}$ is a basis of the states of weight two in $A_{6,1}$ that satisfy \eqref{eq:primary}, have charge $\dim\mathbf d-1$ under $h_{(0)}$ and are annihilated by $x^+_{(0)}$. These states are known, and the numbers $c^{\mathbf d}_i$ are unknown. Up to normalization there are $3+4+3+2=12$ unknowns. We split the products $y_{(n)}y'$ into representations of $\mathfrak{sl}_2$ and expand each part in a fixed basis of states of $A_{6,1}$, which contains the $v^{\mathbf d}_i$. The conditions \eqref{eq:closure} then give two types of equations:
\begin{equation}
	\sum_{i,j}P_{ij}\,c^{\mathbf d}_i\,c^{\mathbf d'}_j=0,\qquad
	\sum_{i,j}Q^k_{ij}\,c^{\mathbf d}_i\,c^{\mathbf d'}_j=\lambda\,c^{\mathbf d''}_k\quad(k=1,\dots,m_{\mathbf d''}).
	\label{eq:system}
\end{equation}
The first type says that a coefficient must vanish. This concerns $y_{(2)}y'$ along all states outside $\mathfrak g$, and $y_{(1)}y'$ along all basis states except those of $\mathcal S$, of the known $\mathbf 1$, and of the representations generated by the $v^{\mathbf d''}_k$. The second type concerns $y_{(1)}y'$ along the states $v^{\mathbf d''}_k$. There the coefficients must be those of $y_{\mathbf d''}$ up to an unknown factor $\lambda$. Here $P_{ij}$ and $Q^k_{ij}$ are the coefficients of the corresponding basis states in the products of $v^{\mathbf d}_i$ and $v^{\mathbf d'}_j$, projected to one representation in $\mathbf d\otimes\mathbf d'$. They are rational numbers and follow from the operator products of $A_{6,1}$. There is one equation of the first type for each $\mathbf d$, $\mathbf d'$, each mode, each such representation and each basis state that must not occur. The factor $\lambda$ depends on $\mathbf d$, $\mathbf d'$ and $\mathbf d''$.

We solve the equations step by step and begin with $y_{\mathbf{17}}=c_1v_1+c_2v_2+c_3v_3$, where $c_i=c^{\mathbf{17}}_i$ and $v_i=v^{\mathbf{17}}_i$ are
\begin{equation}
	v_1=E^{23}_{67}-E^{14}_{67},\qquad v_2=E^{14}_{67}+E^{13}_{57}+E^{12}_{47},\qquad v_3=E^{12}_{56}-E^{12}_{47},\qquad E^{ab}_{cd}=\e^{\eta_a+\eta_b-\eta_c-\eta_d}.
	\label{eq:basis17}
\end{equation}
The product $y_{(2)}y'$ is a current, and the currents of $A_{6,1}$ form the representation $\mathbf 3\oplus\mathbf 5\oplus\mathbf 7\oplus\mathbf 9\oplus\mathbf{11}\oplus\mathbf{13}$ with $\mathbf 3=\mathfrak g$. For $\mathbf d=\mathbf d'=\mathbf{17}$ it is antisymmetric in $y$ and $y'$, and the antisymmetric part of $\mathbf{17}\otimes\mathbf{17}$ is $\mathbf 3\oplus\mathbf 7\oplus\mathbf{11}\oplus\cdots$. So outside $\mathfrak g$ it only has parts in $\mathbf 7$ and $\mathbf{11}$. Both must vanish, and the two resulting equations are equivalent to
\begin{equation}
	c_1c_3=\tfrac35\,c_2^2,\qquad (c_1+c_3)\,c_2=-\tfrac45\,c_2^2 .
	\label{eq:three17}
\end{equation}
The products $y_{(1)}y'$ add only $c_1^2+c_3^2=-\frac{14}{25}c_2^2$, which excludes $c_2=0$ and otherwise follows. We set $c_2=5$. Then $c_1$ and $c_3$ have the sum $-4$ and the product $15$. Hence $c_1$ and $c_3$ are the two roots of $t^2+4t+15=0$, and
\begin{equation}
	y_{\mathbf{17}}=(-2\mp\sqrt{-11})\,v_1+5\,v_2+(-2\pm\sqrt{-11})\,v_3 .
	\label{eq:y17}
\end{equation}
With $y_{\mathbf{17}}$ known, the equations of the first type with $\mathbf d'=\mathbf{17}$ and $\mathbf d=\mathbf 5,\mathbf 9,\mathbf{13}$ are \emph{linear} in $c^{\mathbf d}_i$. They have rank $3$, $4$ and $3$, so they determine $y_{\mathbf 5}$, $y_{\mathbf 9}$ and $y_{\mathbf{13}}$ up to normalization, with coefficients in $\Q(\sqrt{-11})$. The result satisfies all equations \eqref{eq:system} exactly. So there are two solutions $Y$ of the form \eqref{eq:shape}. They are complex conjugates and give isomorphic VOAs (Lemma~\ref{lem:exunitary}). All coefficients are available in the GitHub repository \url{https://github.com/YPWang0818/rcft-landscape-provenance}.

We can now define $U$ as the VOA generated by $\mathfrak g$ and $Y$:
\begin{equation}
	U=\operatorname{span}\bigl\{a^1_{(n_1)}\cdots a^r_{(n_r)}\id : a^i\in\mathfrak g\cup Y,\ n_i\in\Z\bigr\}\subset A_{6,1}.
	\label{eq:defU}
\end{equation}
This is the VOA that we call \voa{297}. In general, $W\langle A\rangle$ denotes a VOA inside $W$ that contains $A$ and further generators. $U$ is unitary (Lemma~\ref{lem:exunitary}).

We do not know yet how large $U$ is. The conditions \eqref{eq:closure} concern only products of two generators. Longer products could lead to new states of small weight. To exclude this, we bound $U_w$ from below by states created from the vacuum, and from above by states orthogonal to $U$. In Section~\ref{sec:ex-where} these formed the irreducible module $N$ of lowest weight $1$, so the states of weight one in $N$ generate them. Let $\mathfrak g^\perp$ be the space of the $48-3=45$ currents of $A_{6,1}$ that are orthogonal to $\mathfrak g$. At each weight $w$ we define
\begin{equation}
	\begin{aligned}
		\mathcal W_w&=\operatorname{span}\bigl\{a^1_{(n_1)}\cdots a^r_{(n_r)}\id\bigr\},\\
		\mathcal R_w&=\operatorname{span}\bigl\{a^1_{(n_1)}\cdots a^r_{(n_r)}b : b\in\mathfrak g^\perp\bigr\},
	\end{aligned}
	\qquad a^i\in\mathfrak g\cup Y,\ \text{all modes raise the weight}.
	\label{eq:WR}
\end{equation}
We have $\mathcal W_w\subset U_w$, and $\mathcal R_w$ should be the space of states of weight $w$ in $N$. Ranks of matrices modulo a prime give lower bounds for their dimensions (Appendix~\ref{app:subalgebra}):
\begin{equation}
	\renewcommand{\arraystretch}{1.05}
	\begin{array}{lcccc}
		\toprule
		w&1&2&3&4\\\midrule
		\dim\mathcal W_w&3&54&277&1338\\
		\dim\mathcal R_w&45&435&2565&11745\\\midrule
		\dim(A_{6,1})_w&48&489&2842&13083\\\bottomrule
	\end{array}
	\label{eq:twofamilies}
\end{equation}
The second row agrees with $\chi_N$ in \eqref{eq:char299}, and in each column the first two numbers add up to the third. The form is non-degenerate. So if $\mathcal W_w$ and $\mathcal R_w$ are orthogonal, the bounds are the exact dimensions, and each space is the orthogonal complement of the other.

To prove that they are orthogonal, it is enough to consider the finitely many products $u\in\mathcal R_w$ and $v\in\mathcal W_w$ in \eqref{eq:WR} for which the $a^i$ and $b$ are taken from fixed bases. Since $L_1$ annihilates $\mathfrak g$ and $Y$, the modes that we move from $u$ to $v$ become modes that lower the weight. So $(u,v)=\pm(b,v')$, where $v'$ has weight one and is obtained from $v$ by lowering modes. This vanishes if $v'\in\mathfrak g$, because $b$ is orthogonal to $\mathfrak g$. Since $\mathcal W_1=\mathfrak g$, it is enough that the lowering modes map the spaces $\mathcal W_w$ with $w\le4$ into each other. We check this modulo three primes $p_1,p_2,p_3$ slightly below $2^{62}$, where $\sqrt{-11}$ is replaced by each of the two square roots of $-11$ modulo $p_i$. The matrix entries of the modes bound the size of $(u,v)$. After multiplication by a known denominator $\delta$ we have $\delta\,(u,v)=k+l\sqrt{-11}$ with integers $k,l$. Since this vanishes modulo $p_i$ for both roots, $k$ and $l$ are divisible by $p_1p_2p_3$, but
\begin{equation}
	|\delta\,(u,v)|<10^{50.18}<10^{55.99}<p_1p_2p_3 .
	\label{eq:primebound}
\end{equation}
Since $|k|$ and $|l|$ are not larger than $|k+l\sqrt{-11}|$, both are zero, and $(u,v)=0$. So $\mathcal W_w$ is the orthogonal complement of $\mathcal R_w$ for $w\le4$. It follows that the modes of $\mathfrak g$ and $Y$ that lower or preserve the weight map these spaces $\mathcal W_w$ into each other exactly, not only modulo primes (Appendix~\ref{app:subalgebra}).

So far we have computed up to weight four. A product in \eqref{eq:defU} can pass through higher weights and then return, so $U_w$ could still be larger than $\mathcal W_w$. To exclude this, we prove in Appendix~\ref{app:subalgebra} that finitely many states $s^1,s^2,\dots$ in the spaces $\mathcal W_w$ \emph{strongly generate} $U$, which means that negative modes are enough:
\begin{equation}
	U=\operatorname{span}\bigl\{s^{i_1}_{(-n_1)}\cdots s^{i_r}_{(-n_r)}\id : n_j\ge1\bigr\}.
	\label{eq:strong}
\end{equation}
Negative modes always raise the weight. So a state of weight $w\le4$ in \eqref{eq:strong} is reached only through smaller weights. The modes of the $s^i$ are combinations of products of modes of $\mathfrak g$ and $Y$ by \eqref{eq:iterate}, and these map the spaces $\mathcal W_w$ with $w\le4$ into each other. So the state lies in $\mathcal W_w$. The generators in $\mathfrak g$ and $Y$ are not sufficient for this. At weight three they give $3+9+10$ states made from currents only, $3\cdot45$ states $a_{(-1)}y$ and $45$ states $y_{(-2)}\id$. These are $202$ states, and $277-202=75$ are missing. They are products $y_{(0)}y'$, where the mode is not negative. We add them as strong generators, and at weight four at most $7$ more are needed. With them \eqref{eq:strong} holds (Theorem~\ref{thm:size} and Lemma~\ref{lem:nextweight}). Hence $\dim U_w=\dim\mathcal W_w$ for $w\le4$, and also $\dim U_5=5085$, as the candidate requires.

\begin{table}[!t]\centering\small\renewcommand{\arraystretch}{1.15}\setlength{\tabcolsep}{5pt}
\begin{tabular}{@{}r l l l l@{}}\toprule
\No & Currents & Further Generators & Field $K$ & $\dim U_1,\dots,\dim U_5$ \\\midrule
\nr{297} & $A_{1,56}$ & $45$ of weight $2$ & $\Q(\sqrt{-11})$ & $3,54,277,1338,5085$ \\
\nr{401} & $A_{1,120}$ & $114$ of weight $2$ & $\Q(\sqrt{-3})$ & $3,123,959,5998,29524$ \\
\nr{163} & $D_{4,1}\oplus\mathfrak u(1)$ & $104$ of weight $2$ & $\Q(\sqrt{-15})$ & $29,268,2162,12531,61495$ \\
\nr{399} & $A_{1,1}\oplus A_{1,3}\oplus A_{1,4}$ & $95$ of weight $2$ & $\Q(\sqrt{-39})$ & $9,144,1007,6157,29878$ \\
\nr{333} & none & $20$ of weight $2$ & $\Q(i,\sqrt6)$ & $0,20,80,335,1101$ \\
\nr{269} & $A_{2,1}\oplus\mathfrak u(1)^2$ & $85$ of weight $2$ & $\Q(\sqrt5,\sqrt{-3})$ & $10,123,938,5732,27984$ \\
\nr{298} & $G_{2,2}$ & $1$ of weight $2$, $7$ of weight $3$ & $\Q(\sqrt{-11})$ & $14,120,519,2130,7318$ \\\midrule
\nr{400} & $A_{2,1}\oplus G_{2,1}$ & \multicolumn{2}{l}{orbifold of \No~\nr{399}} & $22,222,1358,7392,33726$ \\\bottomrule
\end{tabular}
\caption{The construction of the eight VOAs inside the lattice VOAs of Table~\ref{tab:exotic}. The states in the third column generate the VOA together with the currents, and their coefficients lie in $K$. All dimensions agree with the candidates.}
\label{tab:exbuild}
\end{table}

Table~\ref{tab:exbuild} gives the data for all eight candidates. \Nos~\nr{401}, \nr{163}, \nr{399} and \nr{269} are constructed in the same way, with other currents and another representation $Y$. There we solved \eqref{eq:closure} numerically, recognized the coefficients as numbers in the field $K$, and then verified the equations exactly, which is the proof. We do not claim that these solutions are unique.

For \cand{333} there are no currents, and \eqref{eq:closure} becomes $y_{(1)}y'\in Y$ and $y_{(2)}y'=0$. The solution is built from $15$ states $e_1,\dots,e_{15}$ with
\begin{equation}
	(e_s)_{(1)}e_s=2e_s,\qquad (e_s)_{(3)}e_s=\tfrac14\,\id,\qquad Y=\operatorname{span}\{e_s,\,(e_s)_{(1)}e_t\},\qquad\dim Y=20 .
	\label{eq:ising15}
\end{equation}
The first two equations say that $e_s$ is the stress tensor of an Ising model, with central charge $\frac12$ \cite{Miyamoto:1996}. A symmetry group $S_5$ of $A_{5,1}$ permutes the $15$ states transitively, so one of them determines all others. It is given in the repository, and \eqref{eq:closure} was again verified exactly. This configuration of $15$ Ising vectors is known from the Majorana representations of the alternating group $\mathrm{Alt}_5$ \cite{IvanovSeress:2012}. Its relation to the Monster and to the pairs of groups in \cite{BaeHarveyLeeLeeRayhaun:2021} is discussed in \cite{CharacterBootstrap:2026}.

For \cand{298} the currents $G_{2,2}$ and the stress tensor $\omega$ of $A_{6,1}$ already give all states of weight two, $\dim\mathcal S+1=(105+14)+1=120$. At weight three they give $512$ of the $519$ states. So $7$ states are missing, and they form the representation $\mathbf 7$ of $G_2$. The states of $A_{6,1}$ that satisfy the analogue of \eqref{eq:primary} contain it twice, so one number is unknown. For two of the missing states $u,u'$ the product of weight two is $u_{(3)}u'$, and the condition $u_{(3)}u'\in\mathcal S\oplus\C\,\omega$ leaves exactly two choices, which are again complex conjugates.

\Cand{400} has the same modular datum as \cand{399}, and its VOA is an inner orbifold of \voa{399} of order two (Section~\ref{sec:inner}). Let $h$ now be the diagonal generator of $A_{1,4}$, with eigenvalues $\pm1$ on a doublet, and let $m$ be the charge of a state under $h_{(0)}$. The symmetry is $g=\e^{2\pi ix_{(0)}}$ with $x=\frac h2$, and $x(z)x(0)\sim2/z^2$ at level $4$. So \eqref{eq:innerweight} with $t=\frac m2$ and $\kappa=2$ turns the weight $w$ into $w+\frac m2+1$. The new VOA consists of the states with even $m$, with their old and with their new weights. It has $22$ currents: the $9$ old ones, for which $m$ is even, and the states with $m=-2w$, of which there are $1,1,9,1,1$ for $w=0,1,2,3,4$ and none for $w>4$ (Appendix~\ref{app:ex407}).

For \Nos~\nr{401} and \nr{333} the three steps that we used for \No~\nr{297} also determine the size of $U$: the dimensions of $\mathcal W_w$ and $\mathcal R_w$ add up to that of the full space \eqref{eq:twofamilies}, the two spaces are orthogonal \eqref{eq:primebound}, and finitely many states generate $U$ strongly \eqref{eq:strong}. For the other candidates one of these steps needs a change, or the construction is different:
\begin{itemize}[itemsep=2pt,topsep=4pt]
	\item For \Nos~\nr{163} and \nr{399} the space $\mathcal R_2$ is too small by one dimension. For \No~\nr{163}, for example, $\dim\mathcal W_2+\dim\mathcal R_2=268+1651=1920-1$. We add one state orthogonal to $U$ (Lemma~\ref{lem:extravector}).
	\item For \cand{269} the space $\mathcal R_2$ is too small by two dimensions, $123+1951=2076-2$, and $\mathcal W_3$ by one. One more state of weight three, together with its modes, repairs both. It belongs to $U$, but raising modes do not create it from the vacuum (Appendix~\ref{app:ex271}).
	\item For \cand{298} there are generators of weight three, so products of weight six and seven have to be controlled. The symmetry $G_2$ reduces this to a small part of these large spaces (Appendix~\ref{app:ex300}).
	\item For \cand{400} we have to show that the orbifold is a VOA. The proof uses that \No~\nr{399} is rational, which we show in Section~\ref{sec:ex-finite} (Appendix~\ref{app:ex407}).
\end{itemize}

\subsection{\texorpdfstring{$C_2$}{C2}-Cofiniteness and Rationality}\label{sec:ex-finite}

We now know the states of $U$, but not all of its modules. The lattice VOA $V_\Lambda$ and its modules are direct sums of irreducible modules of $U$ (Lemma~\ref{lem:exunitary}), but $U$ can have others. For \cand{297} the characters lead us to expect ten irreducible modules, and only five of them occur in modules of $A_{6,1}$. To obtain a modular tensor category that we can compare with the candidate, we have to show that their number is finite and that every module is a direct sum of irreducible ones.

Together these two properties are called rationality. The first already follows from $C_2$-cofiniteness \cite{Zhu:1996}, which we also need to prove the second. So far this was only a technical condition. It is a statement about the space
\begin{equation}
	C_2(U)=\operatorname{span}\{a_{(-2)}b:\,a,b\in U\}.
	\label{eq:C2space}
\end{equation}
Since $a_{(-2)}b=(L_{-1}a)_{(-1)}b$, these are the normal-ordered products that contain a derivative. $U$ is called \emph{$C_2$-cofinite} if $U/C_2(U)$ has finite dimension, that is, if $C_2(U)$ contains all states of sufficiently large weight. An example is the Ising model with stress tensor $e$. Products without derivatives are powers of $e$, and the null state of weight $6$ expresses the third power by products with derivatives. So only $\id$, $e$ and $e_{(-1)}e$ remain in the quotient, and all states of weight larger than $4$ lie in $C_2$.

For five of the eight VOAs $C_2$-cofiniteness and rationality follow from one formula. The idea is that $U$ inherits them from rational VOAs $B_1,\dots,B_m$ inside it, if these together account for its whole energy. By this we mean that the stress tensor $\omega$ of $U$ is a combination of the stress tensors $e_i$ of the $B_i$ with positive coefficients,
\begin{equation}
	\omega=\sum_{i=1}^m t_i\,e_i,\qquad t_i>0 .
	\label{eq:positive}
\end{equation}
The $B_i$ need not commute with each other. The following theorem is a special case of a recent result of Dong, Jiao and Xu \cite[Theorem~3.1]{DongJiaoXu:2026}, which extends an argument in \cite{Huang:Haagerup}.

\begin{thm}\label{thm:positive}
Let $U$ be a VOA that is irreducible as a module of itself and has a positive-definite inner product. Suppose that its stress tensor has the form \eqref{eq:positive}, that each $B_i$ is an affine VOA of positive integer level, a lattice VOA or a unitary minimal model with $c<1$, that $L_1e_i=0$, and that the zero mode of $e_i$ is self-adjoint. Then $U$ is $C_2$-cofinite and rational, and every irreducible module of $U$ except $U$ itself has positive lowest weight.
\end{thm}

\noindent Our VOAs satisfy the assumptions on $U$ by Lemma~\ref{lem:exunitary}. The proof uses the zero modes $L_0^{(i)}$ of the $e_i$. By \eqref{eq:positive} they satisfy $L_0=\sum_it_iL_0^{(i)}$. Since $B_i$ is rational, $U$ is a direct sum of irreducible modules of $B_i$, and the eigenvalues of $L_0^{(i)}$ are the weights in these modules.

We begin with $C_2$-cofiniteness. The first step is to transfer the property from $B_i$ to $U$. Let $M\subset U$ be one of the irreducible modules of $B_i$. Because $B_i$ is $C_2$-cofinite, all states of $M$ with a sufficiently large eigenvalue of $L_0^{(i)}$ are combinations of states $a_{(-2)}b$ with $a\in B_i$ and $b\in M$ (Appendix~\ref{app:positive}). But $a$ and $b$ are also states in $U$, so these combinations lie in $C_2(U)$. An eigenstate of $L_0^{(i)}$ in $U$ is a sum of eigenstates in several such modules, with the same eigenvalue. Since $B_i$ has only finitely many irreducible modules up to isomorphism, one bound works for all of them:
\begin{equation}
	L_0^{(i)}v=\mu v\ \text{ with }\ \mu>r_i\quad\text{implies}\quad v\in C_2(U),
	\label{eq:c2bound}
\end{equation}
where the number $r_i$ depends only on $B_i$.

The second step combines these bounds. Suppose first that the $L_0^{(i)}$ commute. Then every state is a combination of common eigenstates, with eigenvalues $\mu_1,\dots,\mu_m$ and weight $w=\sum_it_i\mu_i$. If $w>\sum_it_ir_i$, at least one $\mu_i$ is larger than $r_i$, because all $t_i$ are positive. So the state lies in $C_2(U)$ by \eqref{eq:c2bound}, and $U$ is $C_2$-cofinite.

In general the $L_0^{(i)}$ do not commute, and we replace the eigenvalues $\mu_i$ by expectation values. If $C_2(U)$ does not contain all states of weight $w$, there is a state $v\ne0$ of weight $w$ that is orthogonal to it. We show that $w$ cannot be large. The operators $L_0^{(i)}$ preserve the weight, so we can expand $v$ in eigenstates of a single $L_0^{(i)}$ of the same weight $w$. Since $L_0^{(i)}$ is self-adjoint, eigenstates with different eigenvalues are orthogonal. By \eqref{eq:c2bound} those with $\mu>r_i$ lie in $C_2(U)$, so $v$ is orthogonal to them and they do not occur in the expansion. Hence $\langle v,L_0^{(i)}v\rangle\le r_i\langle v,v\rangle$. This holds for each $i$ separately, and since $t_i>0$ the sum gives
\begin{equation}
	w\,\langle v,v\rangle=\langle v,L_0v\rangle=\sum_it_i\,\langle v,L_0^{(i)}v\rangle\le\Bigl(\sum_it_ir_i\Bigr)\langle v,v\rangle .
	\label{eq:c2sum}
\end{equation}
Hence $w\le\sum_it_ir_i$. So $C_2(U)$ contains all states of larger weight, and $U$ is $C_2$-cofinite.

Next we show that every irreducible module $M$ of $U$ except $U$ has positive lowest weight $h_M$. The same argument will then give rationality. The space $T$ of states of weight $h_M$ in $M$ has finite dimension, because $U$ is $C_2$-cofinite. The operators $L_0^{(i)}$ map $T$ to itself, and their eigenvalues are weights in modules of $B_i$. For the $B_i$ in the theorem these are never negative, so
\begin{equation}
	h_M\dim T=\sum_it_i\operatorname{Tr}_TL_0^{(i)}\ge0 .
	\label{eq:toptrace}
\end{equation}
If $h_M=0$, every term vanishes, so $L_0^{(i)}=0$ on $T$. The only states of weight $0$ in modules of $B_i$ are vacuum states, and these are annihilated by the mode $L_{-1}^{(i)}$ of $e_i$. Hence $L_{-1}=\sum_it_iL_{-1}^{(i)}$ vanishes on $T$. For a non-zero $v\in T$, this alone implies that $v$ has the defining property of the vacuum state,
\begin{equation}
	a_{(n)}v=0\qquad\text{for all }a\in U\text{ and }n\ge0 .
	\label{eq:vacuumlike}
\end{equation}
Indeed, $L_{-1}v=0$ gives $\partial_z\,a(z)v=L_{-1}\,a(z)v$. If $a(z)v$ had a pole at $z=0$, the left-hand side would have a pole of higher order than the right-hand side. By \eqref{eq:vacuumlike} and \eqref{eq:iterate}, $(b_{(n)}a)_{(-1)}v=b_{(n)}a_{(-1)}v$ for all $a,b\in U$, so $a\mapsto a_{(-1)}v$ is a map of modules $U\to M$ \cite{Li:1994}. Since $U$ and $M$ are irreducible, $M\cong U$. This argument does not assume unitarity of $M$.

It remains to show that every module is a direct sum of irreducible ones. For a $C_2$-cofinite $U$ it is enough that $U$ \emph{splits off} from every finitely generated module $E$ with a surjective map $\pi\colon E\to U$, which means that $E$ is the direct sum of the kernel of $\pi$ and a copy of $U$ \cite{DongJiaoXu:2026}. Now let $T$ be the space of all states in $E$ that are annihilated by some power of $L_0$. It has finite dimension, and it contains a state $v$ with $\pi(v)=\id$. The trace of $L_0$ on $T$ is zero, so as in \eqref{eq:toptrace} $L_0^{(i)}=0$ on $T$, and $L_{-1}v=0$ as before. So $a\mapsto a_{(-1)}v$ is a map of modules $U\to E$, and its image is the required copy of $U$.

We now find the formula \eqref{eq:positive} for \cand{297}. The currents generate $B_1=A_{1,56}$, whose stress tensor $\omega_1$ has central charge $\frac{84}{29}$. The rest $\omega-\omega_1$ is the stress tensor of the commutant of $A_{1,56}$ in $U$. Its central charge is $6-\frac{84}{29}=\frac{90}{29}$, so it does not belong to a minimal model, and we do not know whether the commutant is rational. We therefore look for a minimal model in $U$ that does not commute with the currents, for example an Ising model. Its stress tensor $e$ is a state of weight two with
\begin{equation}
	L_1e=0,\qquad e_{(1)}e=2e,\qquad e_{(3)}e=\tfrac14\,\id .
	\label{eq:ising299}
\end{equation}
It turns out to be enough to search among the states in $U_2$ of charge $0$ under the current $h$ in \eqref{eq:principal}. They form a space of dimension $8$, with three states made from the currents and one from each of the five representations in \eqref{eq:shape}. $L_1$ annihilates a subspace of dimension $7$ of this space. In a basis $s_1,\dots,s_7$ of this subspace we write $e=\sum_ax_as_a$ with unknown numbers $x_a$. The products $(s_b)_{(1)}s_c$ are known, and up to derivatives of currents, which are antisymmetric in $b$ and $c$ and cancel in $e_{(1)}e$, they are combinations $\sum_aC^a_{bc}\,s_a$. So the second condition becomes
\begin{equation}
	\sum_{b,c}C^a_{bc}\,x_bx_c=2x_a,\qquad a=1,\dots,7 .
	\label{eq:idempotent}
\end{equation}
One of the solutions satisfies the third condition too. We found it numerically and then verified \eqref{eq:ising299} exactly over $K=\Q(\sqrt{-11})$. We also verified that the zero mode of $e$ is self-adjoint.

The state $e$ is not invariant under the group $SU(2)$ generated by the currents, but $\omega$ and $\omega_1$ are. So we average $e$ over this group and set $\bar e=\int_{SU(2)}g(e)\,dg$, where the group has total volume $1$. The theorem still applies, because each $g(e)$ is the stress tensor of an Ising model in $U$, and $\bar e$ is a finite sum of such states with positive coefficients (Appendix~\ref{app:positive}). The advantage is that only two independent states of weight two in $U$ are invariant under $SU(2)$, $\omega_1$ and $\omega-\omega_1$. They are orthogonal, and $\bar e$ is the orthogonal projection of $e$ to the space that they span. Its exact components give
\begin{equation}
	\bar e=\tfrac1{24}\,\omega_1+\tfrac{11}{90}\,(\omega-\omega_1),\qquad\text{so}\qquad\omega=\tfrac{90}{11}\,\bar e+\tfrac{29}{44}\,\omega_1 .
	\label{eq:formula299}
\end{equation}
The coefficient $\frac{29}{44}=1-\frac{90}{11}\cdot\frac1{24}$ is positive, so by Theorem~\ref{thm:positive} $U$ is $C_2$-cofinite and rational.

\begin{table}[!t]\centering\small\renewcommand{\arraystretch}{1.5}\setlength{\tabcolsep}{6pt}
\begin{tabular}{@{}r l l@{}}\toprule
\No & Minimal Models & Formula for the Stress Tensor \\\midrule
\nr{297} & $\mathcal M(4,3)$, Ising & $\omega=\frac{29}{44}\,\omega_{A_{1,56}}+\frac{90}{11}\,\bar e_{1/2}$ \\
\nr{401} & $\mathcal M(4,3)$, Ising, and $\mathcal M(6,5)$ & $\omega=\frac{61}{117}\,\omega_{A_{1,120}}+\frac{112}{13}\,\bar e_{1/2}+\frac{35}{13}\,\bar e_{4/5}$ \\
\nr{163} & $\mathcal M(5,4)$, tricritical Ising, twice & $\omega=\frac{13}{15}\,\omega_{D_{4,1}}+\frac45\,\omega_{\mathfrak u(1)}+\frac83\,\bar e_{7/10}+\frac83\,\bar f_{7/10}$ \\
\nr{399} & $\mathcal M(10,9)$ and $\mathcal M(31,30)$ & $\omega=\frac{145}{234}\,\omega_{A_{1,4}}+\frac{935}{1404}\,\omega_{A_{1,3}}+\frac{307}{468}\,\omega_{A_{1,1}}+\frac{45}{26}\,\bar e_{14/15}+\frac{775}{234}\,\bar e_{154/155}$ \\
\nr{333} & $\mathcal M(4,3)$, Ising, $15$ times & $\omega=\frac23\sum_{s=1}^{15}e_s$ \\\bottomrule
\end{tabular}
\caption{The stress tensors of five VOAs as positive combinations. $\omega_{\mathfrak a}$ is the stress tensor made from the currents $\mathfrak a$ (for $\mathfrak u(1)$, that of a lattice VOA $V_{\sqrt{12}\Z}\subset U$), and a bar denotes the average over the group generated by all currents. $e_c,f_c\in U$ are stress tensors of minimal models with central charge $c$, which is $\frac12$ for the Ising model, $\frac7{10}$ for the tricritical Ising model and $\frac45$, $\frac{14}{15}$ and $\frac{154}{155}$ for the others. We use both letters for \No~\nr{163}, which needs two states with $c=\frac7{10}$. For \No~\nr{297} $e_{1/2}$ is the state $e$ of the text, and for \No~\nr{333} the $e_s$ are the Ising stress tensors in \eqref{eq:ising15}.}
\label{tab:positive}
\end{table}

The same method works for \Nos~\nr{401}, \nr{163}, \nr{399} and \nr{333}, and Table~\ref{tab:positive} contains the formulas. For \Nos~\nr{401}, \nr{163} and \nr{399} the first minimal model that we find, with stress tensor $e_c$ of central charge $c$, is not enough. There one more state $u$ of weight two with $L_1u=0$ is invariant under the group generated by the currents. It is orthogonal to $\omega$ and to the stress tensors of the currents. The average $\bar e_c$ contains $u$, but $\omega$ does not. So we need a second minimal model whose average contains $u$ with the opposite sign (Appendix~\ref{app:positive}). \Cand{333} has no currents, and no average is needed. Its stress tensor is $\frac23$ times the sum of the fifteen Ising stress tensors in \eqref{eq:ising15}, which was verified exactly, as were the assumptions of Theorem~\ref{thm:positive}.

For the other three VOAs we have no such formula, and the proofs in Appendices~\ref{app:ex271}, \ref{app:ex300} and~\ref{app:ex407} use other methods:
\begin{itemize}[itemsep=2pt,topsep=4pt]
	\item For \cand{298} minimal models with $c<1$ are not sufficient. Let $\omega_C$ be the stress tensor of the commutant of the currents, which has $c=\frac43$. Every state of weight two is of the form $e=a+b\,\omega_C$, where $a$ is made from currents and $b$ is a number, and $e_{(1)}e=2e$ gives $b^2=b$ and $a_{(1)}a=2a$. For $b=1$ the central charge of $e$ is at least $\frac43$. So minimal models with $c<1$ have $b=0$, and $\omega_C$ is missing. Instead, we show that a power of every state charged under the currents lies in $C_2(U)$, which reduces $C_2$-cofiniteness to the commutant. Rationality follows by comparison with $A_{6,1}$.
	\item For \cand{269} the same method reduces $C_2$-cofiniteness to a commutant with $c=4$. For rationality we find all possible lowest weights and show directly that $U$ splits off.
	\item \Cand{400} is an orbifold of \No~\nr{399} and inherits both properties from it.
\end{itemize}

\noindent So all eight VOAs are rational and $C_2$-cofinite, and all their other irreducible modules have positive lowest weight. {For \cand{400}, positivity follows directly from the unitarity of the orbifold modules (Appendix~\ref{app:ex407}).} The proofs rely on the recent results of \cite{DongJiaoXu:2026}, and for \cand{298} on those of \cite{McRae:2026rigidity}. So $U$ has a modular tensor category, and the next step is to determine it together with the characters.

\subsection{Modules and Characters}\label{sec:ex-modules}

We now identify $U$ with its candidate. Since $U$ is rational and $C_2$-cofinite, it has finitely many irreducible modules, and their characters transform with a modular datum. Once we know this datum, a few numbers of states fix all characters (Section~\ref{sec:bootstrap}). So the task is to find the modular datum. The difficulty is that we do not see all modules. \Cand{297} has ten, but only five of them occur in modules of $V_\Lambda$, and we do not construct the others. We therefore determine the datum indirectly. We show that $U$ has at most ten irreducible modules, and we compute the sum of the squares of their quantum dimensions. By Hypothesis~\ref{hyp:atlas} the datum is contained in the Anyon Atlas, and these two properties and $c=6$ leave only one possibility there.

We explain this for \cand{297} in four steps. The proofs are in Appendix~\ref{app:modules}. We write $A=A_{6,1}$ for the lattice VOA and $V^{(g)}$, $g\in\Z_7$, for its seven irreducible modules, where $V^{(0)}=A$ and $V^{(-g)}$ is the dual of $V^{(g)}$.

In the first step we decompose the $V^{(g)}$ into irreducible modules of $U$. The states of lowest weight in each irreducible part are annihilated by all modes of $U$ that lower the weight, so we search for such states. The formula \eqref{eq:formula299} for the stress tensor makes the search finite. Suppose that such a state has weight $h$ and is the state of highest charge $J$ in a representation of the currents $\mathfrak{sl}_2$. The currents alone contribute the weight $h_J=\frac{J(J+2)}{4\cdot58}$, and by unitarity the rest of the stress tensor contributes nothing negative. The other term in \eqref{eq:formula299} is at most $\frac{90}{11}\cdot\frac12$, because the lowest weights of the Ising model are at most $\frac12$. Hence
\begin{equation}
	h_J\le h\le\tfrac{45}{11}+\tfrac{29}{44}\,h_J\le\tfrac{45}{11}+\tfrac{29}{44}\,h,\qquad\text{so}\quad h\le12 .
	\label{eq:searchbound}
\end{equation}
For the finitely many pairs $(h,J)$ that are left we solve the linear equations for these states. The only solutions are the vacuum and the $45$ currents of $A$ orthogonal to those of $U$, and the states of lowest weight in the other $V^{(g)}$. Each of these spaces is irreducible under the zero modes of $U$, and it follows that (Lemma~\ref{lem:split})
\begin{equation}
	A=U\oplus N,\qquad V^{(g)}\ \text{irreducible for }g\ne0 ,
	\label{eq:split299}
\end{equation}
where $N$ is irreducible with lowest weight $1$. This confirms the prediction of Section~\ref{sec:ex-where}.

In the second step we count the irreducible modules $M$ of $U$ that occur in no $V^{(g)}$. We cannot see them directly, but the fusion product $A\boxtimes M$ is closely related to the modules of $A$, which we know. The fields of $A$ act on its first factor. In general they are not single-valued on $A\boxtimes M$, so this is not a module of the VOA $A$, but it is an $A$-module in the wider sense of Appendix~\ref{app:ambient}. The irreducible $A$-modules with single-valued fields are the $V^{(g)}$. We use three general facts:
\begin{itemize}[itemsep=2pt,topsep=4pt]
	\item[(1)] The number of all irreducible $A$-modules, single-valued or not, is the sum of the squares of the multiplicities in \eqref{eq:split299}. This is $2$ from $V^{(0)}=U\oplus N$ and $1$ from each of the other six, so it is $8$. Hence there is exactly one irreducible $A$-module besides the $V^{(g)}$. We call it $\rho$.
	\item[(2)] For an irreducible module $M$ of $U$, $A\boxtimes M$ contains an irreducible $A$-module $X$ exactly as often as $X$, regarded as a module of $U$, contains $M$. This rule is known as Frobenius reciprocity.
	\item[(3)] If quantum dimensions of $A$-modules are measured relative to $A$, that is, divided by $d_A=1+d_N$, then $A\boxtimes M$ has the dimension $d_M$ and each $V^{(g)}$ has the dimension $1$. The squares of these relative dimensions add up to $7d_A$ for all irreducible $A$-modules, while $\sum_Md_M^2=7d_A^2$ for all irreducible modules of $U$.
\end{itemize}
With (1) and (2) we can write down $A\boxtimes M$ for every $M$. There are integers $k$ and $n_M$ with
\begin{equation}
	\begin{aligned}
		A\boxtimes N&\cong A\oplus k\,\rho, &&\\
		A\boxtimes V^{(g)}&\cong V^{(g)}\oplus V^{(-g)}\oplus k\,\rho &&\text{for }g\ne0,\\
		A\boxtimes M&\cong n_M\,\rho &&\text{for all $M$ that occur in no $V^{(g)}$.}
	\end{aligned}
	\label{eq:kmain}
\end{equation}
Here $\rho$ is the irreducible $A$-module of fact (1) that is not one of the $V^{(g)}$. The first line holds because $N$ occurs once in $V^{(0)}=A$ and in no other $V^{(g)}$, and the last one because $M$ occurs in none of them. The second line says that $V^{(g)}$ and $V^{(-g)}$ are equal as modules of $U$. Like the common number $k$ in the first two lines, this follows from a comparison of dimensions (Theorem~\ref{thm:nearN}). Let $d_\rho$ be the relative dimension of $\rho$. The first line and (3) give $d_N=1+k\,d_\rho$ and $7+d_\rho^2=7d_A$, and with $d_A=1+d_N$
\begin{equation}
	d_\rho=\tfrac12\bigl(7k+\sqrt{49k^2+28}\,\bigr),\qquad d_A=2+k\,d_\rho .
	\label{eq:kdims}
\end{equation}
We will see that $k=1$. Then (2), read in the other direction, tells us what $\rho$ consists of: it contains $N$ and each of the three different modules $V^{(1)},V^{(2)},V^{(3)}$ once, and every unknown module $M$ exactly $n_M$ times, but not $U$, because $A\boxtimes U=A$. As modules of $U$, $\rho$ has the quantum dimension $d_A\,d_\rho$, each $V^{(g)}$ has $d_A$, and by \eqref{eq:kmain} $M$ has $n_M\,d_\rho$. So
\begin{equation}
	\underbrace{d_A\,d_\rho}_{77.98\ldots}=\underbrace{d_N}_{8.88\ldots}+\underbrace{3\,d_A}_{29.66\ldots}+\underbrace{d_\rho}_{7.88\ldots}\sum_Mn_M^2,\qquad\text{so}\quad\sum_Mn_M^2=5 .
	\label{eq:fiveunknown}
\end{equation}
So there are at most five unknown modules. Adding $U$, $N$ and $V^{(1)},V^{(2)},V^{(3)}$, we obtain at most $5+2+3=10$ irreducible modules. The seven $V^{(g)}$ and $\rho$ are the objects of a near-group category with the group $\Z_7$, as Section~\ref{sec:ex-where} led us to expect.

In the third step we show that $k=1$. First, $k$ is not zero. Otherwise $A\boxtimes N\cong A$, so $N$ would be a simple current with $N\boxtimes N\cong U$, and the map that is $1$ on $U$ and $-1$ on $N$ would be a symmetry of $A$. Among the currents $\mathfrak{sl}_7$ it would fix only the three in $U$, but every symmetry of $\mathfrak{sl}_7$ of order two fixes at least $21$. For $k\ge1$, \eqref{eq:kdims} gives $d_A=\frac{11+\sqrt{77}}2=9.88\ldots$ if $k=1$ and $d_A\ge30.9$ if $k\ge2$. The numbers of states distinguish the two cases. For $\tau\to0$ the ratio $\chi_A/\chi_U$ tends to $d_A$, because the vacuum appears in $\chi_A(-1/\tau)$ with the coefficient $\frac1{\sqrt7}$ and in $\chi_U(-1/\tau)$ with $S_{00}=\frac1{\sqrt7\,d_A}$. So we expect that $\dim A_w/\dim U_w$ approaches $d_A$ for large $w$. For $w=2,3,4,5$ the ratios are
\begin{equation}
	\tfrac{489}{54}=9.05\ldots,\qquad\tfrac{2842}{277}=10.25\ldots,\qquad\tfrac{13083}{1338}=9.77\ldots,\qquad\tfrac{50520}{5085}=9.93\ldots,
	\label{eq:ratios299}
\end{equation}
in clear agreement with $k=1$. This is not yet a proof, since we do not know $\dim U_w$ for $w>5$. In Appendix~\ref{app:modules} we use the transformation $\tau\mapsto-1/\tau$ near its fixed point $\tau=i$, where states of large weight contribute very little, and derive the rigorous bound
\begin{equation}
	d_A\le18.2,\qquad\text{so}\quad k=1 .
	\label{eq:k1}
\end{equation}
The derivation requires that all irreducible modules except $U$, including the unknown ones, have lowest weight at least $\frac1{29}$, because a module with a lowest weight close to $0$ could not be distinguished from the vacuum. We prove this with the currents and \eqref{eq:formula299}, and without the assumption that the modules are unitary.

{In the fourth step we use Hypothesis~\ref{hyp:atlas} for the first time, to identify the modular datum and hence the characters.} $U$ has at most ten irreducible modules, all quantum dimensions are positive, and $\sum_Md_M^2=7d_A^2=\frac{693+77\sqrt{77}}2$. The Anyon Atlas contains only two modular data with these properties, one with $c=6$ and one with $c=2$ modulo $8$. By Hypothesis~\ref{hyp:atlas} $U$ has the first one, which is that of \cand{297}. It has ten irreducible modules, so the five unknown modules exist and are all different, with lowest weights $\frac1{11}$, $\frac3{11}$, $\frac4{11}$, $\frac5{11}$ and $\frac9{11}$ modulo $1$. By Section~\ref{sec:bootstrap} the characters are now fixed by the numbers of states of weight at most $\frac c{24}=\frac14$. Besides the vacuum these can only be states of weight $\frac1{11}$, since all other lowest weights are positive. If there are $\ell$ of them, all characters are linear functions of $\ell$. \Cand{297} has $\ell=0$ and $3$ currents, and \cand{298}, with the same modular datum, has $\ell=1$ and $14$ currents. Hence
\begin{equation}
	3=\dim U_1=3+11\,\ell,\qquad\text{so}\quad\ell=0 ,
	\label{eq:ell299}
\end{equation}
and $U$ has the characters of \cand{297}. We know the characters of the five unknown modules, although we have not constructed them.

\begin{table}[!t]\centering\small\renewcommand{\arraystretch}{1.3}\setlength{\tabcolsep}{5pt}
\begin{tabular}{@{}r c c c c l@{}}\toprule
\No & Group & In Modules of $V_\Lambda$ & Modules & Data Left & Decided By \\\midrule
\nr{297} & $\Z_7$ & $5$ & $10$ & $2$ & $c=6$; $\dim U_1=3+11\ell$ \\
\nr{298} & $\Z_7$ & $5$ & $10$ & $2$ & $c=6$; $\dim U_1=3+11\ell$ \\
\nr{401} & $\Z_9$ & $6$ & $12$ & $3$ & weights $\frac49,\frac79,\frac19$ of the $V^{(g)}$; $\dim U_1=3+13\ell$ \\
\nr{399} & $\Z_9$ & $6$ & $12$ & $3$ & weights $\frac29,\frac59,\frac89$ of the $V^{(g)}$; $\dim U_1=9+13\ell$ \\
\nr{333} & $\Z_6$ & $6$ & $11$ & $4$ & $c=5$; $\dim U_1=0$ \\
\nr{163} & $\Z_5$ & $4$ & $8$ & $4$ & $\sum_Md_M^2>20$; squares of the $\mathfrak u(1)$ charges \\\bottomrule
\end{tabular}
\caption{How the modular datum and the characters are found. The second column gives the group formed by the modules $V^{(g)}$ of $V_\Lambda$, the third the number of irreducible modules of $U$ that occur in them, and the fourth the number of all irreducible modules. The fifth column counts the modular data that agree with the bound for the number of modules and the sum of $d_M^2$, and the last column contains the information that selects one of them and fixes the characters. For \No~\nr{163} the four data are those with at most eight modules, $c=0$ modulo $8$ and the known weights $\frac15$ and $\frac45$. The weights are given modulo $1$, and $\ell$ is the number of states of weight $\frac1{11}$ or $\frac2{13}$ in the module with this lowest weight modulo $1$.}
\label{tab:exmodules}
\end{table}

The other candidates are treated in the same way, with the changes listed below. The details are in Appendix~\ref{app:modules}. Table~\ref{tab:exmodules} summarizes the results.
\begin{itemize}[itemsep=2pt,topsep=4pt]
	\item For \Nos~\nr{401} and \nr{399} the group is $\Z_9$. The four steps are the same, but three modular data have the right size, all with $c=0$ modulo $8$. The lowest weights of the $V^{(g)}$ decide between them. For \No~\nr{399} the formula for the stress tensor gives no useful bound for the search in the first step. There we compute all possible lowest weights from the zero modes of $U$.
	\item For \cand{298} the first step is harder, because no positive formula is known (Appendix~\ref{app:ex300}). The other steps are those above, and now $\dim U_1=14$ gives $\ell=1$.
	\item For \cand{333} the group is $\Z_6$. The module $V^{(3)}$ of $A_{5,1}$ is the sum of two irreducible modules of $U$, which are dual to each other, and there are two irreducible $A$-modules $\rho_1$ and $\rho_2$ besides the $V^{(g)}$. The facts (1)--(3), the Verlinde formula and the bound for $d_A$ give at most eleven modules. Two modular data with $c=5$ remain. For one of them the characters would require eight currents, but $U$ has none.
	\item For \cand{163} the first step would be too large. We obtain the bound of eight modules from the zero modes, and the known lowest weights of the $V^{(g)}$ and $d_A>2$ select the modular datum. The number of currents is the same for all characters that are then possible, but the squares of the $\mathfrak u(1)$ charges single out those of the candidate.
	\item \Cand{269} is treated like \No~\nr{163}, but there the modular datum already determines the characters (Appendix~\ref{app:ex271}). \Cand{400} is obtained from \No~\nr{399} (Appendix~\ref{app:ex407}).
\end{itemize}
\noindent Under Hypothesis~\ref{hyp:atlas}, this identifies the eight VOAs of Table~\ref{tab:exbuild}. For \Nos~\nr{297}, \nr{298}, \nr{333}, \nr{399} and~\nr{401} we establish module unitarity independently of this identification. For \Nos~\nr{163} and~\nr{269} we use the resulting branching information (Appendix~\ref{app:moduleunitarity}). {The inner orbifold of \No~\nr{399} gives module unitarity for \No~\nr{400} independently of Hypothesis~\ref{hyp:atlas} (Appendix~\ref{app:ex407}).} Together with \No~\nr{366} this accounts for all nine lattice cases. The remaining three require a different construction.

\subsection{\texorpdfstring{\voaname{341}}{No. 341}}\label{sec:ex-343}

\Cand{341} has $c=\frac{32}5$ and eleven irreducible modules, and its vacuum character is
\begin{equation}
	\chi_0=q^{-4/15}\,(1+28q+160q^2+866q^3+3484q^4+\cdots).
	\label{eq:char343}
\end{equation}
In Section~\ref{sec:ex-where} we saw that no larger VOA with the same stress tensor contains it. So we cannot search in a lattice VOA with $c=\frac{32}5$, as we did in the last three subsections. We construct the VOA as a commutant in $H=V_{E_8}\otimes V_{E_8}$ instead. This also gives us its modules, because all of them occur in $H$. The difficult step is $C_2$-cofiniteness: we know no positive formula \eqref{eq:positive} for the stress tensor and need a new argument. This subsection explains the ideas, and Appendix~\ref{app:ex343} the proofs.

We first use the characters to find out what the VOA consists of. The tests of Section~\ref{sec:bootstrap} determine the currents. Only three Lie algebras of dimension $28$ have a central charge of at most $\frac{32}5$. $A_{1,1}\oplus A_{4,1}\oplus\mathfrak u(1)$ would leave the central charge $\frac25$, which no unitary theory has, and $G_{2,1}\oplus G_{2,1}$ would create $280$ states of weight two, more than the $160$ in \eqref{eq:char343}. So the currents are $D_{4,1}$, with $c=4$. The modes of these currents map $U$, the VOA that we look for, to itself, so $U$ is a module of $D_{4,1}$. Since $D_{4,1}$ is rational, $U$ is a direct sum of copies of its four irreducible modules $L(a)$. We collect the copies of each $L(a)$ in a space $C_a$:
\begin{equation}
	U=\bigoplus_{a\in\{0,v,s,c\}}L(a)\otimes C_a,\qquad C=C_0=\Com(D_{4,1},U).
	\label{eq:U343}
\end{equation}
Here $L(0)=D_{4,1}$, and $L(v)$, $L(s)$, $L(c)$ are its other three modules, each with $8$ lowest states of weight $\frac12$. The states $\id\otimes C_0$ are those that all modes $J_n$ of the currents with $n\ge0$ annihilate, so $C_0$ is the commutant $C$ of the currents. The fields of $C$ act only on the second factors, so each $C_a$ is a module of $C$. The unknown part is $C$, with central charge $\frac{32}5-4=\frac{12}5$. The method of Section~\ref{sec:residue} for the characters of a commutant gives the numbers of their states:
\begin{equation}
	\begin{aligned}
		\chi_C&=q^{-1/10}\,(1+2q^2+2q^3+7q^4+9q^5+25q^6+\cdots),\\
		\chi_{C_a}&=q^{-1/10}\,q^{3/2}\,(1+2q+4q^2+8q^3+\cdots)\qquad(a\ne0).
	\end{aligned}
	\label{eq:charC343}
\end{equation}
These numbers suggest what $C$ is made of. Its two states of weight two should be the stress tensors of two commuting parts of $C$, whose central charges add up to $\frac{12}5$. Moreover, suppose that we take one of the $C_a$ together with $C$ and count all products of four fields with the weights $\frac32$, $2$, $2$, $\frac52$ and their derivatives. The result agrees with \eqref{eq:charC343} through weight $5$. An algebra with such fields and $c=\frac{12}5$ is known, and its two commuting parts have the central charges $\frac7{10}$ and $\frac{17}{10}$ \cite{GepnerNoyvert:2001,Naka:2002}. At weight $6$, however, the products give $23$ states and $C$ has $25$. The two additional states of weight $6$ will be the key to $C_2$-cofiniteness.

\subsubsection*{The Construction}

We first determine where $C$ lies in $H$. By the gluing of Section~\ref{sec:excl-gluing}, $U$ and a partner of central charge $16-\frac{32}5=\frac{48}5$ that commutes with it should together fill $H$. For the partner one set of characters passes all our tests, and it has the currents $F_{4,1}\oplus\mathfrak u(1)$. We try to place the currents $D_{4,1}$ of $U$ in the first factor of $H$ and $F_{4,1}$ in the second:
\begin{equation}
	V_{E_8}\supset D_{4,1}\otimes D_{4,1}',\qquad V_{E_8}\supset F_{4,1}\otimes G_{2,1}.
	\label{eq:pieces343}
\end{equation}
In both cases the two subalgebras are each other's commutants. Since $C$ commutes with $D_{4,1}$ and with $F_{4,1}$, it lies in what remains, $D_{4,1}'\otimes G_{2,1}$. It must also commute with the $\mathfrak u(1)$ of the partner, which is generated by a current $\xi$ in $D_{4,1}'\otimes G_{2,1}$ (given in Appendix~\ref{app:ex343}).

Now we can look for the stress tensor $\omega_C$ of $C$. It is a state of weight two in $D_{4,1}'\otimes G_{2,1}$ with
\begin{equation}
	(\omega_C)_{(1)}\omega_C=2\,\omega_C,\qquad(\omega_C)_{(3)}\omega_C=\tfrac65\,\id,\qquad\xi_{(n)}\omega_C=0\quad(n\ge0).
	\label{eq:omegaC343}
\end{equation}
The first two equations say that $\omega_C$ is a stress tensor with $c=\frac{12}5$. The first one is quadratic, like \eqref{eq:idempotent}. The gluing also predicts the eigenvalues of $(\omega_C)_{(1)}$ on the currents of $H$, and with this information we find a solution numerically. It has $132$ non-zero coordinates, which we recognize as numbers in $K=\Q(\sqrt5,i)$, and we verify \eqref{eq:omegaC343} exactly. The coordinates are provided in the GitHub repository.

One state is enough to define $U$. Let $\omega_H$ and $\omega_{D_4}$ be the stress tensors of $H$ and of the currents $D_{4,1}$ in \eqref{eq:pieces343}. The stress tensor of $U$ should be $\omega_{D_4}+\omega_C$, so that of the partner is the remainder $\omega'$. We define $U$ as everything that commutes with it:
\begin{equation}
	U=\Com\bigl(\mathrm{Vir}(\omega'),H\bigr),\qquad\omega'=\omega_H-\omega_{D_4}-\omega_C,
	\label{eq:def343}
\end{equation}
where $\mathrm{Vir}(\omega')$ is the VOA generated by $\omega'$, which is not rational because its central charge is larger than one. In Section~\ref{sec:ex-build} we had to find generators and then to bound the VOA that they generate. Here all states follow from one linear equation. Let $L_n'=\omega'_{(n+1)}$ be the modes of $\omega'$. For a suitable inner product on $H$ the zero mode $L_0'$ is self-adjoint and has no negative eigenvalues. If $L_0'x=0$, then $L_1'x=0$, because this state would have the eigenvalue $-1$, and hence $\|L_{-1}'x\|^2=2\langle x,L_0'x\rangle=0$. This implies that $x$ commutes with $\omega'$, so
\begin{equation}
	U=\{x\in H:\omega'_{(1)}x=0\}.
	\label{eq:kernel343}
\end{equation}
We solve this equation at small weights. The dimensions of $U$ agree with \eqref{eq:char343} through weight $4$, and those of $C$ with \eqref{eq:charC343} through weight $5$. In particular, $U$ has no currents besides $D_{4,1}$. The two states of weight two in $C$ are spanned by commuting stress tensors $e$ and $f$ with
\begin{equation}
	\omega_C=e+f,\qquad c_e=\tfrac7{10},\qquad c_f=\tfrac{17}{10},
	\label{eq:split343}
\end{equation}
as expected.

\subsubsection*{Rationality from the Commutant}

We now show that $U$ is rational if it is $C_2$-cofinite, and that all its modules occur in $H$. In Section~\ref{sec:commutants} the part that we removed was a known rational VOA, and we proved rationality by finding known rational VOAs in the commutant that account for its whole central charge. Here we have neither. About the part that we remove, $U^{\mathrm c}=\Com(U,H)$, we only know that its stress tensor is $\omega'$ and that $U=\Com(U^{\mathrm c},H)$. Instead we use that $H$ has only one irreducible module, $H$ itself, so its character is modular invariant. This character contains the one of $U$, and we want to extract how $\chi_U$ transforms.

For this we separate the states of $U$ from those of $U^{\mathrm c}$. A $C_2$-cofinite VOA has finitely many irreducible modules. By unitarity $H$ is a direct sum of products $M_j\otimes M_j'$, where the $M_j$ are different irreducible modules of $U$, the $M_j'$ are modules of $U^{\mathrm c}$, and $M_0\otimes M_0'=U\otimes U^{\mathrm c}$. We use one variable for the weights of each factor. By a theorem of Krauel and Miyamoto the character of $H$ is still invariant if both variables are transformed together \cite{KrauelMiyamoto:2015}:
\begin{equation}
	\sum_j\chi_{M_j}\bigl(-\tfrac1{\tau_1}\bigr)\,\chi_{M_j'}\bigl(-\tfrac1{\tau_2}\bigr)=\sum_j\chi_{M_j}(\tau_1)\,\chi_{M_j'}(\tau_2).
	\label{eq:twotau343}
\end{equation}
The term with $j=0$ differs from the others. $U^{\mathrm c}$ contains the vacuum, but no other $M_j'$ contains a state of weight $0$, because by \eqref{eq:kernel343} such a state would belong to $U$. So $\chi_{U^{\mathrm c}}$ begins with a power of $q$ that does not occur in the other $\chi_{M_j'}$, and it is linearly independent of them. We can therefore project both sides of \eqref{eq:twotau343}, as functions of $\tau_2$, such that on the left only the term with $\chi_{U^{\mathrm c}}(-1/\tau_2)$ remains. This gives
\begin{equation}
	\chi_U(-1/\tau)=\sum_js_j\,\chi_{M_j}(\tau)
	\label{eq:SU343}
\end{equation}
with numbers $s_j$. For a $C_2$-cofinite VOA that is not rational, the right-hand side could also contain other functions, for example characters multiplied by $\tau$. McRae showed that if they are absent for $\chi_U$, then every irreducible module $M_i$ of $U$, whether it occurs in $H$ or not, satisfies $\chi_{M_i}(-1/\tau)=\sum_js_j\,h_{ij}\,\chi_{M_j}(\tau)$ with the same $s_j$ and with numbers $h_{ij}$ \cite{McRae:2021rat}. So the right-hand side contains only modules that occur in $H$. If $U$ had further irreducible modules, $\tau\mapsto-1/\tau$ would express all characters by fewer ones and could not be inverted. But applying it twice gives back $\tau$. So all irreducible modules of $U$ occur in $H$. In Appendix~\ref{app:ex343} we show that the invertibility also implies that every module is a direct sum of irreducible ones, so $U$ is rational (Theorem~\ref{thm:double}). All modules inherit the inner product of $H$.

\subsubsection*{$C_2$-Cofiniteness}

It remains to show that $U/C_2(U)$ has finite dimension. In this quotient all products that contain a derivative are set to zero. What is left is a commutative algebra with the product $[a][b]=[a_{(-1)}b]$, like the algebra of functions of classical fields that are constant in space. So we can think of a homomorphism $\eta$ from it to $\C$ as a classical configuration: it assigns a number $\eta(a)$ to every state $a$, normal-ordered products become products of numbers, and derivatives become zero. We will see that finitely many states generate the algebra. Then it has finite dimension exactly if the only configuration is the trivial one, in which every state of positive weight has the value $0$.\footnote{If all $\eta$ vanish on a generator, some power of it is zero, and finitely many such generators have only finitely many independent products.} We therefore assume that there is a non-trivial $\eta$ and derive a contradiction.

For the currents and all states that are charged under them, some power is zero in the quotient (Lemma~\ref{lem:charged}). So they have the value $0$, and $\eta$ can be non-trivial only on $C$. The charged states still give useful conditions. If $b$ and $b'$ belong to one of the modules $C_v$, $C_s$, $C_c$, they are parts of charged states, and $b_{(-n)}b'$ is part of a product of two charged states for $n\ge2$ and of a singular term in their operator product for $n=1$. In both cases the value is $0$ too (Appendix~\ref{app:ex343}):
\begin{equation}
	\eta(a_{(-1)}a')=\eta(a)\,\eta(a'),\quad\eta(a_{(-n)}a')=0\ \ (n\ge2),\quad\eta(b_{(-n)}b')=0\ \ (n\ge1),\qquad a,a'\in C .
	\label{eq:eta343}
\end{equation}

We now consider the two parts of $C$ in \eqref{eq:split343}. The first part is harmless, because the tricritical Ising model with $c=\frac7{10}$ is $C_2$-cofinite, so $\eta(e)=0$. The second part has $c=\frac{17}{10}$ and is not a minimal model. Let $\mathcal B$ be the algebra generated by the fields of small weight that commute with $e$. We show that $\mathcal B$ satisfies all relations of an algebra $\widehat{\mathcal B}$ that is made from one free boson and one free fermion (Lemma~\ref{lem:B343}). So we can study these relations in $\widehat{\mathcal B}$, which has irreducible modules with the lowest weights
\begin{equation}
	y=\tfrac12\,\lambda\,(1-15\lambda),
	\label{eq:y343}
\end{equation}
where the zero mode $\lambda$ of the boson is arbitrary. Large values of $\lambda$ correspond to a classical limit, in which the zero mode of a normal-ordered product becomes the product of the zero modes. The basic bosonic fields are $f$ and two fields $W$ and $Z$ of weight $4$ and $6$, normalized as in Appendix~\ref{app:ex343}. If $\eta$ is a configuration, we obtain another one if we multiply the value of every state of weight $w$ by $\kappa^w$ with a number $\kappa\ne0$. For large $\lambda$ the zero modes of $f$, $W$ and $Z$ on the lowest state approach $y$, $-\frac{22725}{244}\,y^2$ and $\frac{516425625}{7442}\,y^3$. We divide out the powers of $y$ by such a rescaling. Hence the relations of $\widehat{\mathcal B}$ allow the non-trivial configuration
\begin{equation}
	\eta(f)=1,\qquad\eta(W)=-\tfrac{22725}{244},\qquad\eta(Z)=\tfrac{516425625}{7442},
	\label{eq:etaW343}
\end{equation}
and we show that every $\eta$ with $\eta(f)\ne0$ takes these values after a rescaling. So something outside $\mathcal B$ must exclude them.

This is the role of the two additional states of weight $6$. They are best described with fermionic fields. The states of $C_v$ have half-integer weights, and $C\oplus C_v$ is a superalgebra in which they are fermionic. We choose the name $v$ such that $C_v$ contains the supercurrent of the tricritical Ising model. Then there are two fermionic states $G_{3/2}$ and $G_{5/2}$, where the index is the weight. $G_{3/2}$ is this supercurrent, and $G_{5/2}$ belongs to $\mathcal B$. The first state in $C\oplus C_v$ that is not created by $e$, $f$, $G_{3/2}$ and $G_{5/2}$ is a fermionic state $\psi_{11/2}$ of weight $\frac{11}2$. Each of the two fermionic fields maps it to a state of weight $6$, and we call these states
\begin{equation}
	t_6=(G_{3/2})_{(0)}\,\psi_{11/2},\qquad z_6=(G_{5/2})_{(1)}\,\psi_{11/2} .
	\label{eq:partners343}
\end{equation}
They are the two additional states. The values \eqref{eq:etaW343} also restrict $\eta$ on these states. For all states that $e$, $f$, $G_{3/2}$ and $G_{5/2}$ create from $\psi_{11/2}$, we show that \eqref{eq:eta343} and \eqref{eq:etaW343} determine $\eta$ up to a single number, $\eta(t_6)$. In particular $\eta(z_6)=0$. The products of $\psi_{11/2}$, $t_6$ and $z_6$ with themselves give conditions for it. By \eqref{eq:eta343},
\begin{equation}
	\eta\bigl((\psi_{11/2})_{(-2)}\psi_{11/2}\bigr)=0,\qquad\eta\bigl((z_6)_{(-1)}z_6\bigr)=\eta(z_6)^2=0,\qquad\eta\bigl((t_6)_{(-1)}t_6\bigr)=\eta(t_6)^2 .
	\label{eq:products343}
\end{equation}
On the other hand, we can expand the three products, all of weight $12$, and evaluate $\eta$ on the result. As in the conformal bootstrap, the associativity of the operator products determines what they contain. There are only three types of states: those that $e$, $f$, $G_{3/2}$ and $G_{5/2}$ create from the vacuum, those that they create from $\psi_{11/2}$, and those that they create from a new state $p_{10}$ of weight $10$. The first have known values by \eqref{eq:etaW343}, and on the third type $\eta$ is again determined up to a single number, $\eta(p_{10})$. For $(t_6)_{(-1)}t_6$ let $T$ and $P$ be the contributions of the second and third type. They are known multiples of $\eta(t_6)$ and $\eta(p_{10})$, so the other two products can also be expressed by $T$ and $P$, and \eqref{eq:products343} becomes
\begin{equation}
	\begin{aligned}
		0.047+P-T&=0,\\
		1-18.8\,P-8.90\,T&=0,\\
		0.047+P+T&=0.714\,T^2 .
	\end{aligned}
	\label{eq:eta123}
\end{equation}
Up to common factors these are the equations for $\psi_{11/2}$, $z_6$ and $t_6$. The first and the third differ in the sign of $T$, because $G_{3/2}$ is moved from one factor to the other. The numbers are rounded here, and the exact ones are rational \eqref{eq:etaexact}. The first two equations are linear and give $T=0.068$. The difference of the first and the third is $2T=0.714\,T^2$, so $T=0$ or $T=2.80$. This is a contradiction, and hence $\eta(f)=0$. The values of $W$, $Z$, $t_6$ and the few remaining generators then vanish too, because we can express powers of them by states on which $\eta$ is zero (Theorem~\ref{thm:finite343}). So $U$ is $C_2$-cofinite, and by the previous part it is rational. No hypothesis is needed for this.

\subsubsection*{Modules and Characters}

To find the modular datum with Hypothesis~\ref{hyp:atlas}, we have to know that $U$ has at most twelve irreducible modules, and we need a few lowest weights. It is easier to count the irreducible modules of the superalgebra $C\oplus C_v$ in which the modes of the fermionic fields change the weight by half-integers. There is exactly one for each irreducible module of $U$ (Appendix~\ref{app:ex343}). For the count we use zero modes in place of classical values, because an irreducible module is determined by the action of the zero modes on its lowest states. Consider a lowest state on which $e$ and $f$ have the weights $h_e$ and $y$. Here $h_e$ is $0$ or $\frac1{10}$, because the other weights of the tricritical Ising model are lowered by $G_{3/2}$ or do not occur in such modules. The zero modes of $W$ and $Z$ are known functions of $y$, except for one special module each at $y=\frac1{10}$ and $y=\frac12$. Those of $t_6$, of $p_{10}$ and of a state of weight $14$, which also occurs in products of $t_6$, act as unknown numbers $x_6$, $x_{10}$ and $x_{14}$, up to normalization.

These numbers are not independent, because by \eqref{eq:zhu} on lowest states a product of two zero modes is again a zero mode. We apply this to the product of the zero mode of $t_6$ with those of $t_6$ itself and of four states created from it. For each $h_e$ this gives five equations
\begin{equation}
	\alpha_i(y)+\beta_i(y)\,x_{10}+\gamma_i(y)\,x_6+\delta_i(y)\,x_{14}=\epsilon_i(y)\,x_6^2,\qquad i=1,\dots,5,
	\label{eq:five343}
\end{equation}
with known coefficients. They are linear in the four quantities $x_{10}$, $x_6$, $x_{14}$ and $x_6^2$. Five linear equations for four unknowns have a solution only if a determinant vanishes, and this happens for finitely many $y$. One more equation, from the product of $z_6$ with itself, excludes some of these solutions and combines others in pairs. In the end the twelve possibilities in Table~\ref{tab:types343} are left, and each belongs to at most one module (Lemma~\ref{lem:twelve343}).

\begin{table}[!t]\centering\small\renewcommand{\arraystretch}{1.3}\setlength{\tabcolsep}{5pt}
\begin{tabular}{@{}l c c c c c c c c c c c c@{}}\toprule
$h_e$ & $0$ & $0$ & $0$ & $0$ & $\frac1{10}$ & $\frac1{10}$ & $\frac1{10}$ & $\frac1{10}$ & $0,\ \frac1{10}$ & $0,\ \frac1{10}$ & $0$ & $\frac1{10}$ \\
$y$ & $0$ & $\frac2{35}$ & $\frac37$ & $\frac{32}{35}$ & $\frac1{35}$ & $\frac4{35}$ & $\frac9{35}$ & $\frac1{10}$ & $\frac15,\ \frac1{10}$ & $\frac12,\ \frac25$ & $\frac1{10}$ & $\frac12$ \\
$h_e+y$ & $0$ & $\frac2{35}$ & $\frac37$ & $\frac{32}{35}$ & $\frac9{70}$ & $\frac3{14}$ & $\frac5{14}$ & $\frac15$ & $\frac15$ & $\frac12$ & $\frac1{10}$ & $\frac35$ \\\midrule
Lowest weight in \nr{341} & $0$ & $\frac2{35}$ & $\frac37$ & $\frac{32}{35}$ & $\frac{22}{35}$ & $\frac57$ & $\frac67$ & $\frac15$ & $\frac15$ & $1$ & $\frac35$ & --- \\
Its lowest states & $1$ & $1$ & $1$ & $1$ & $26$ & $27$ & $26$ & $1$ & $2$ & $51$ & $25$ & \\\bottomrule
\end{tabular}
\caption{The twelve possible irreducible modules of $C\oplus C_v$ and the modules of \cand{341}. The first three rows contain the weights of the lowest states for $e$, for $f$ and in total. In the ninth and tenth column there are two such states. The last two rows list the modules of the candidate, with their lowest weights and the numbers of their lowest states. A state of weight $h$ in a module of $C\oplus C_v$ appears in a module of $U$ either by itself or multiplied by the lowest states of $L(v)$, so the lowest weight for $U$ is $h$ or $h+\frac12$. States multiplied by $L(s)$ and $L(c)$ can have the same weight. The last possibility does not occur (Appendix~\ref{app:ex343}).}
\label{tab:types343}
\end{table}

Two lowest weights can be read off from the currents of $H$. The zero mode of $\omega_C$ has the eigenvalues $\frac2{35}$ and $\frac37$ on some currents of $D_{4,1}'\otimes G_{2,1}$. These currents belong to modules of $U$, and since all lowest weights are non-negative, $\frac2{35}$ and $\frac37$ are lowest weights. The Anyon Atlas contains only one modular datum with positive quantum dimensions, at most twelve irreducible modules, $c=\frac{32}5$ modulo $8$ and these two weights modulo $1$. It is the one of \cand{341}, with eleven modules, and Table~\ref{tab:types343} shows how they match eleven of our twelve possibilities.

The modular datum and the positive lowest weights leave a space of possible characters of dimension at most two, and the first two coefficients of the vacuum character fix an element of it. These are $1$ and $\dim U_1=28$, so $U$ has the characters of \cand{341} under Hypothesis~\ref{hyp:atlas}.

\subsection{\texorpdfstring{\voaname{359} and Its Commutant}{No. 359 and Its Commutant}}\label{sec:ex-pair}

Two candidates are left. \Nos~\nr{359} and \nr{360} both have $c=8$ and twelve irreducible modules, and their vacuum characters are
\begin{equation}
	\begin{aligned}
		\text{\No~\nr{359}:}\quad\chi_0&=q^{-1/3}\,(1+16q+89q^2+640q^3+3549q^4+\cdots),\\
		\text{\No~\nr{360}:}\quad\chi_0&=q^{-1/3}\,(1+37q+284q^2+1780q^3+8358q^4+\cdots).
	\end{aligned}
	\label{eq:char361}
\end{equation}
As for \cand{341}, no larger VOA with the same stress tensor can contain them (Section~\ref{sec:ex-where}), so we look for them as commutants in $H=V_{E_8}\otimes V_{E_8}$. The new feature is that they are each other's partners. Their modular data are complex conjugates and their central charges add up to $16$. By the gluing of Section~\ref{sec:excl-gluing} they should therefore combine to a holomorphic VOA with $c=16$, in which every module of one is multiplied by a module of the other. We can test this by counting currents. In the combined VOA they are the $16$ and $37$ currents of the two VOAs and the products of lowest states of two paired modules whose lowest weights add up to one. The numbers of lowest states in Appendix~\ref{app:candidates} give
\begin{equation}
	16+37+1\cdot56+3\cdot44+2\cdot11+14\cdot1+11\cdot2+44\cdot3+65\cdot1=496=2\cdot248,
	\label{eq:count361}
\end{equation}
and every holomorphic VOA with $c=16$ indeed has $496$ currents. There are only two of them \cite{DongMason:holomorphic}, the lattice VOAs of $E_8\oplus E_8$ and $D_{16}^+$. We try the first one, $H$, and look for two subalgebras $U$ and $U^{\mathrm c}$ of $H$ that are each other's commutants, $U$ for \cand{359} and $U^{\mathrm c}$ for \cand{360}.

The two VOAs play different roles in the argument. The characters of $U^{\mathrm c}$ tell us almost completely what it is made of, so we use $U^{\mathrm c}$ to construct the pair. For $U$ we can prove $C_2$-cofiniteness and rationality and find all modules. For this we have to solve very large systems of linear equations, and in some cases we cannot prove that we found all solutions. This is Hypothesis~\ref{hyp:kernels} below. At the end we return to $U^{\mathrm c}$, whose characters follow from those of $U$. The proofs are in Appendix~\ref{app:ex361}.

\subsubsection*{The Construction}

We first use the characters of \cand{360} to find the states that generate $U^{\mathrm c}$. The tests of Section~\ref{sec:bootstrap} determine its currents, $B_{4,1}\oplus\mathfrak u(1)$, where $B_4=\mathfrak{so}(9)$. Let $J$ be the $\mathfrak u(1)$ current, normalized such that $J_{(1)}J=12\,\id$. Then all charges are integers, and a state of charge $t$ receives the weight $\frac{t^2}{24}$ from $J$. We ask which states of weight two are not made from the currents. The currents create $245$ of the $284$ states, so there are $39$ others. The characters also determine the sum of the squares of their charges, $752$, and the sum of the fourth powers, $24128$. Both are explained by $18$ states of charge $\pm6$, two of charge $\pm4$ and $18$ of charge $\pm2$, where each number includes both signs. The last state is neutral. It is the stress tensor of the commutant $C'$ of the currents in $U^{\mathrm c}$, which has $c=8-\frac92-1=\frac52$. The weights tell us what the charged states are:
\begin{itemize}[itemsep=2pt,topsep=4pt]
	\item Charge $\pm6$: $J$ contributes $\frac{36}{24}=\frac32$. The remaining $\frac12$ is the weight of the vector representation $\mathbf9$ of $\mathfrak{so}(9)$. So these are the $2\cdot9$ states $\mathbf9\otimes\e^{\pm\beta/2}$, where $\beta$ is the momentum of norm $12$ that belongs to $J$.
	\item Charge $\pm4$: $J$ contributes $\frac{16}{24}=\frac23$, and there is one state for each sign, so $\mathfrak{so}(9)$ contributes nothing. We call these states $\Psi_+$ and $\Psi_-$. Their remaining weight $\frac43$ comes from $C'$.
	\item Charge $\pm2$: these states appear in the operator products of the others. Their weight is $\frac4{24}+\frac12+\frac43=2$, from $J$, $\mathbf9$ and $C'$.
\end{itemize}
So the only unknown states of weight two are $\Psi_+$ and $\Psi_-$.

We now find these states in $H$, beginning with the known ones. The first $V_{E_8}$ contains the products of an even number of $16$ free fermions, and we let $\mathfrak{so}(9)$ rotate the first nine. These nine fermions are the states $\mathbf9$. A single fermion does not belong to $V_{E_8}$, so $\e^{\pm\beta/2}$ must contain another one. We take $\e^{\pm\delta}$, two combinations of the other seven fermions with momenta $\pm\delta$ of norm $1$. Since $\frac\beta2$ has norm $3$, we add a root $\alpha$ of the second $E_8$, which has norm $2$:
\begin{equation}
	\tfrac12\beta=\delta+\alpha,\qquad\mathbf9\otimes\e^{\pm\beta/2}=\mathbf9\otimes\e^{\pm\delta}\otimes\e^{\pm\alpha},\qquad\text{with weight }\tfrac12+\tfrac12+1=2 .
	\label{eq:beta361}
\end{equation}
The tests of Section~\ref{sec:bootstrap} also give the currents of $U$, $A_{3,1}\oplus\mathfrak u(1)$, and we choose them among those that commute with $\mathfrak{so}(9)$ and $J$ (Appendix~\ref{app:ex361}).

Now we determine $\Psi_\pm$. They have weight two and charge $\pm4$ and commute with $\mathfrak{so}(9)$ and with the currents of $U$, which leaves a space of dimension $28$ in $H$ for each of them. Their operator products give the missing conditions. The product $(\Psi_-)_{(n)}\Psi_+$ has weight $3-n$, is neutral and commutes with $\mathfrak{so}(9)$. In \cand{360} the only such states of weight one and two are $J$, $J_{(-1)}J$, $J_{(-2)}\id$ and the stress tensor $\omega_{C'}$ of $C'$. There is also no state of weight three and charge $\pm8$ that commutes with $\mathfrak{so}(9)$. With the normalization $(\Psi_-)_{(3)}\Psi_+=\id$ this gives
\begin{equation}
	(\Psi_-)_{(2)}\Psi_+=-\tfrac13J,\quad(\Psi_-)_{(1)}\Psi_+=\tfrac{16}{15}\,\omega_{C'}+\tfrac1{18}\,J_{(-1)}J-\tfrac16\,J_{(-2)}\id,\quad(\Psi_\pm)_{(0)}\Psi_\pm=0 .
	\label{eq:Psi361}
\end{equation}
The terms with $J$ are those of $\e^{-\beta/3}$ and $\e^{\beta/3}$, and $\frac{16}{15}=2h/c$ is the usual coefficient of a stress tensor with $c=\frac52$ in the product of two fields of weight $h=\frac43$. We do not know $\omega_{C'}$, but we can read the second equation as its definition and require that it is a stress tensor. All these conditions are polynomial equations for the coordinates of $\Psi_\pm$. We find a solution numerically, recognize its coordinates as numbers in $K=\Q(\sqrt2,\sqrt7,\sqrt{-3})$, and verify the equations exactly. The coordinates are provided in the GitHub repository.

With these states we define the pair. Let $W\subset H$ be the VOA generated by the states that we have found,
\begin{equation}
	W=\bigl\langle\mathfrak{so}(9),\,J,\,\mathbf9\otimes\e^{\pm\beta/2},\,\Psi_+,\,\Psi_-\bigr\rangle,\qquad U=\Com(W,H),\qquad U^{\mathrm c}=\Com(U,H).
	\label{eq:def361}
\end{equation}
(In the names of the two VOAs $W$ is called $V_{E_8}^{\otimes2}\langle B_{4,1}\otimes V_{\sqrt{12}\Z}\rangle$.) Everything in $W$ commutes with $U$, so $W\subset U^{\mathrm c}$. The two are not equal, because $W$ contains only even charges and $U^{\mathrm c}$ also contains states of charge $\pm1$ and $\pm3$, beginning at weight four. But they have the same stress tensor $\omega^{\mathrm c}$, with $c=\frac92+1+\frac52=8$. That of $U$ is $\omega_U=\omega_H-\omega^{\mathrm c}$, where $\omega_H$ is the stress tensor of $H$. For a suitable inner product on $H$, the states that commute with $W$ are again those on which its stress tensor has the eigenvalue zero, as in \eqref{eq:kernel343}:
\begin{equation}
	U=\{x\in H:\omega^{\mathrm c}_{(1)}x=0\},\qquad U^{\mathrm c}=\{x\in H:(\omega_U)_{(1)}x=0\}.
	\label{eq:kernel361}
\end{equation}
At weight one these are exactly the expected $16$ and $37$ currents.

\subsubsection*{Strong Generators and a Hypothesis}

We now turn to $U$ and show that it is $C_2$-cofinite. As for \cand{341}, rationality then follows from Theorem~\ref{thm:double}. We have to show that $U/C_2(U)$ has finite dimension. This is a commutative algebra, and it is finite-dimensional if it has finitely many generators and some power of each of them vanishes. The generators come from strong generators of $U$, that is, from states whose normal-ordered products, including derivatives, span $U$. For $U$ most of the work is to show that finitely many states are enough.

We can decide this at small weights. We choose generators weight by weight: at each weight we add as many new states as we need to span $U_w$, the space of all states of weight $w$ in $U$, together with the normal-ordered products of the previous ones. At weight six no new states are needed, so we stop at weight five. Suppose now that the singular terms in the operator products of the chosen states contain only normal-ordered products of these states. Then their normal-ordered products span a VOA $Q\subseteq U$, and it contains all states of $U$ up to the weight at which we stop. That $U$ has no other states will follow at the end from the modules of $Q$. We do not have to check all pairs. The generators of weight four and five appear in operator products of those of smaller weight, so by associativity their own products follow from those of the lighter ones (Lemma~\ref{lem:strong}). Hence it is enough that one state of each pair has weight at most $3$. The other one has weight at most $5$, and a singular term has at most the weight $3+5-1=7$. So we only have to know $U_w$ for $w\le6$ and a part of $U_7$.

By \eqref{eq:kernel361}, $U_w$ is the space of solutions of the linear equations $\omega^{\mathrm c}_{(1)}x=0$. We solve them modulo the prime $p=2097097$, where $\sqrt2$, $\sqrt7$ and $\sqrt{-3}$ are replaced by integers with the right squares modulo $p$. (Such a choice is a prime ideal $\mathfrak p$ of $K$.) {The dimension of the kernel modulo $\mathfrak p$ bounds $\dim U_w$ from above. Products of known states of $U$ span a space of the same dimension as the solutions that we find, so the bound is reached if no solution is missing.} We treat each value of the charges under four commuting currents of $U$ separately. The small systems are solved completely by elimination. The large ones we first rewrite as equations in smaller lattice VOAs (Appendix~\ref{app:ex361}). The largest one still has more than $330000$ unknowns, so we use random vectors. {For a system with matrix $N$ we compute a polynomial $r$ with $r(0)\ne0$ and apply $r(N)$ to random vectors $v$. If $N r(N)=0$, then $r(N)$ maps onto $\ker N$, since it acts on the kernel by the non-zero scalar $r(0)$. We check $N r(N)v=0$ for each input used to produce a solution and collect independent solutions until the span appears to stabilize. Two points remain open. The solutions we found may fail to span the kernel, and we checked the signs that enter when we transfer them to $H$ only through weight five. We therefore make the following hypothesis.}

\begin{hyp}\label{hyp:kernels}
Let $N$ be the matrix, modulo $\mathfrak p$, of one of the large systems that are listed in Appendix~\ref{app:ex361} and solved with random vectors. Then the solutions that we found span the space of all solutions of $Nx=0$, and all states of $H$ that we compute from solutions in the smaller lattice VOAs solve $\omega^{\mathrm c}_{(1)}x=0$ modulo $\mathfrak p$.
\end{hyp}

\noindent Unlike the previous hypotheses, this is not a conjecture about VOAs or modular data. It is a statement about finitely many explicit matrices over the field with $p$ elements, which an exact but much longer computation could decide.
\begin{itemize}[itemsep=2pt,topsep=4pt]
	\item \emph{What does not need it.} Everything in the construction above, and $\dim U_w$ for $w\le3$, is proved without it. The results below depend on it.
	\item \emph{What could be wrong.} Some $U_w$ could be larger than we find, and a generator could be missing. Then the proofs below would not be valid.
	\item \emph{Why we believe it.} {For each of the $49$ large systems in the smaller lattice VOAs through weight six, four further tests gave no new direction. For one batch of four independent uniform tests per system, the probability of accepting any incomplete span is at most $49p^{-4}<10^{-15}$ (Appendix~\ref{app:ex361}). This estimate covers only these tests. It gives no bound for the weight-seven systems or the signs in the transfer to $H$.} The dimensions also agree with the character of \cand{359}, which we did not use to find them.
\end{itemize}

\noindent Under Hypothesis~\ref{hyp:kernels} we obtain the following numbers:
\begin{equation}
	\renewcommand{\arraystretch}{1.25}
	\begin{array}{l|cccccc}
		\toprule
		w&1&2&3&4&5&6\\\midrule
		\dim U_w&16&89&640&3549&17342&72999\\
		\text{new generators}&16&21&171&305&25&0\\\bottomrule
	\end{array}
	\label{eq:gens361}
\end{equation}
The operator products close as required, so these $16+21+171+305+25=538$ states strongly generate the VOA $Q$, and $Q_w=U_w$ for $w\le6$.

It remains to show that some power of each generator vanishes in $Q/C_2(Q)$. The four commuting currents belong to a lattice VOA $V_\Gamma\subset Q$, where $\Gamma$ has rank four, and we call a state charged if it has non-zero momentum in $\Gamma\otimes\R$. The $n$-th normal-ordered power of a charged state has a weight proportional to $n$, but its momentum is proportional to $n$ and requires a weight of order $n^2$. So it vanishes for large $n$. Some power of each of the four currents vanishes too, because $V_\Gamma$ is $C_2$-cofinite. What remains is the commutant $C$ of $V_\Gamma$ in $Q$, with $c=8-4=4$ and $\dim C_w=1,0,1,4,14,36,102$ for $w=0,\dots,6$. Here the charged states help once more. The neutral states in the first-order pole and in the regular terms of the operator product of two charged ones also have a vanishing power, so we may set them to zero (Lemma~\ref{lem:c2crit361}). We compute that they and $C_2(C)$ span all of $C$ at the weights $3$, $4$ and $5$, and that at weight two only the stress tensor $\omega_C$ is left. Its square has weight four, so it is zero as well. Since all generators have weight at most five, $Q$ is $C_2$-cofinite, and so is $U$, which is a finite sum of irreducible modules of $Q$. By Theorem~\ref{thm:double} $U$ is then rational, and all its irreducible modules are unitary and occur in $H$.

\subsubsection*{Modules and Characters}

We first bound the number of irreducible modules of $Q$ and then find as many in $H$. For the bound we ask what the lowest states of a module can look like. Their momentum $\lambda$ in the directions of $\Gamma$ lies in the dual lattice $\Gamma^*$ and has the smallest norm in its coset of $\Gamma$, because otherwise the module would contain a state of smaller weight. This leaves $91$ vectors, and for each module we choose the largest $\lambda$ in a fixed order. The zero modes of charged states change $\lambda$, and those that would raise it vanish. So, as for a highest-weight state, the lowest states with this $\lambda$ are governed by the zero modes of $C$ alone. By \eqref{eq:zhu} their products are again zero modes, and we compute the resulting relations for states of weight at most six. For $87$ of the $91$ vectors they contradict each other, so these $\lambda$ do not occur. For the other four, all zero modes are polynomials in that of $\omega_C$, and its eigenvalue $\varepsilon$ can only have $2$, $3$, $5$ and $2$ values. So a module is determined by $\lambda$ and $\varepsilon$, and its lowest weight is $\frac12(\lambda,\lambda)+\varepsilon$. Table~\ref{tab:types361} lists the twelve possibilities.

\begin{table}[!t]\centering\small\renewcommand{\arraystretch}{1.35}\setlength{\tabcolsep}{6pt}
\begin{tabular}{@{}l c c | c c c | c c c c c | c c@{}}\toprule
$\frac12(\lambda,\lambda)$ & \multicolumn{2}{c|}{$0$} & \multicolumn{3}{c|}{$\frac2{21}$} & \multicolumn{5}{c|}{$\frac8{21}$} & \multicolumn{2}{c}{$\frac67$} \\
$\varepsilon$ & $0$ & $\frac29$ & $\frac4{21}$ & $\frac13$ & $\frac{10}{21}$ & $\frac{11}{63}$ & $\frac13$ & $\frac{10}{21}$ & $\frac{32}{63}$ & $\frac{13}{21}$ & $\frac17$ & $\frac27$ \\\midrule
Lowest weight in \nr{359} & $0$ & $\frac29$ & $\frac27$ & $\frac37$ & $\frac47$ & $\frac59$ & $\frac57$ & $\frac67$ & $\frac89$ & $1$ & $1$ & $\frac87$ \\
Lowest weight in \nr{360} & $0$ & $\frac79$ & $\frac57$ & $\frac47$ & $\frac37$ & $\frac49$ & $\frac27$ & $\frac87$ & $\frac19$ & $1$ & $1$ & $\frac67$ \\\bottomrule
\end{tabular}
\caption{The twelve irreducible modules of $U$. The first row contains the weight that the lattice VOA $V_\Gamma$ contributes to the lowest states, and the second the eigenvalue of the zero mode of $\omega_C$. Their sum is the lowest weight in the third row. The last row contains the lowest weight of the module of $U^{\mathrm c}$ that is paired with it in $H$.}
\label{tab:types361}
\end{table}

We find all twelve in $H$. This implies that $Q=U$. Indeed, $U$ is a direct sum of irreducible modules of $Q$, and any of them besides $Q$ would have a lowest weight of at least $7$, because $Q$ contains all states of $U$ up to weight six, and none of the twelve lowest weights is that large. So $U$ has exactly twelve irreducible modules.

The Anyon Atlas contains only one modular datum of rank twelve with positive quantum dimensions, $c=0$ modulo $8$ and the lowest weights of Table~\ref{tab:types361} modulo $1$, that of \cand{359}. Under Hypothesis~\ref{hyp:atlas} it is the modular datum of $U$. The possible characters then form a space of dimension at most two, and $1$ and $\dim U_1=16$ select those of \cand{359}.

\subsubsection*{The Commutant}

All irreducible modules $M_i$ of the rational VOA $U$ occur in $H$, so
\begin{equation}
	H=\bigoplus_{i=0}^{11}M_i\otimes M_i',\qquad M_0=U,\quad M_0'=U^{\mathrm c},
	\label{eq:H361}
\end{equation}
with non-zero modules $M_i'$ of $U^{\mathrm c}$. As in \eqref{eq:twotau343}, $\sum_i\chi_{M_i}(\tau_1)\,\chi_{M_i'}(\tau_2)$ is invariant if we transform both variables by $\tau\mapsto-1/\tau$. The $\chi_{M_i}$ are linearly independent and transform with the unitary matrix $S$ of \cand{359}, so the $\chi_{M_i'}$ must transform with $\overline S$, the matrix of \cand{360}. By \eqref{eq:kernel361}, a state of weight zero in $M_i'$ would give a state of $U$, so for $i\ne0$ all weights in $M_i'$ are positive. The functions with these two properties form a space of dimension at most three, and the first three coefficients of $\chi_{U^{\mathrm c}}$ determine an element of it. They are $1$, $37$ and an unknown $b=\dim U^{\mathrm c}_2$. The numbers of states of weight $\frac17$, $\frac27$ and $\frac19$ (in the modules with these lowest weights modulo $1$) are
\begin{equation}
	\frac{b-284}{28},\qquad3-\frac{b-284}{14},\qquad1-\frac{b-284}{108}.
	\label{eq:b361}
\end{equation}
These are non-negative integers, so the first two give $284\le b\le326$, and the third gives $b=284$. Hence the $M_i'$ have the characters of \cand{360}.

We cannot prove that $U^{\mathrm c}$ is $C_2$-cofinite, but Hypothesis~\ref{hyp:commutant} says so, because $U$ is rational and $C_2$-cofinite. If we accept it, $U^{\mathrm c}$ is rational by Theorem~\ref{thm:double} with irreducible modules $M_i'$, and its modular datum is the complex conjugate of that of $U$ \cite{CreutzigKanadeMcRae:gluing}. So $U$ realizes \cand{359} under Hypotheses~\ref{hyp:atlas} and~\ref{hyp:kernels}, and $U^{\mathrm c}$ realizes \cand{360} under Hypotheses~\ref{hyp:atlas}, \ref{hyp:commutant} and~\ref{hyp:kernels}. With these two, all twelve exotic candidates are realized.

\section*{Acknowledgements}
YPW would like to thank Jin-Cheng Guu for discussions. YTH and YPW are supported by the National Science and Technology Council (NSTC) of Taiwan, Grant Nos. 112-2628-M-002-003-MY3 and 114-2923-M-002-011-MY5.
SL is supported by KIAS Individual Grants PG056502.

\section*{Disclosure of AI use}
In preparing this work we used the large language models of the Claude 5 family (Anthropic) through the tool Claude Code. We used them to work out constructions and proofs, to write and test the code, to run the computations, to compare the numbers in this paper with the results of these computations, and to draft and edit the text. {We also used ChatGPT (OpenAI) to review the arguments and edit the manuscript.} The authors take full responsibility for the content of the paper.

\appendix

\section{Candidate Character Lists}\label{app:candidates}

This appendix lists the $596$ candidates of Section~\ref{sec:candidates}, with the first five coefficients of every character.

\paragraph{The head line of a candidate} gives its number, which is used throughout the paper; the name that the Anyon Atlas \cite{AnyonAtlas} gives to its modular datum, if there is one (a label of the datum, not of an algebra); the central charge $c$; and, at the right margin, the identifier of the datum. The second line names the
algebra that we identify with the candidate, by the construction that we use for it; Appendix~\ref{app:blocks} explains the symbols. If two names are joined by $\approx$, they describe two constructions of the same VOA, and the first one is the construction that we use. If two VOAs have the characters of a candidate, we list both, distinguished by the letters A and B, with the affine VOA of their currents (Sections~\ref{sec:commutants} and~\ref{sec:ex-where}). An excluded candidate is {labeled ``excluded'' in bold}, with the section that contains the argument.

\paragraph{The table below it} has one line for each distinct character: the lowest weight $h$ of the module, the number of modules with this character, and the coefficients $a_0,\dots,a_4$ of $q^{h-c/24}\sum_na_nq^n$. The coefficient $a_n$ is the dimension of the space of weight $h+n$. The first line belongs to the vacuum
module, so its second coefficient is $n_1=\dim V_1$.

\paragraph{Order} The candidates are ordered by the number of irreducible modules, then by the identifier of the datum, then by $n_1$, then by their coefficients.

\begingroup\scriptsize\raggedcolumns
\setlength{\columnsep}{2.5em}\setlength{\columnseprule}{0.4pt}
\begin{multicols*}{2}
\noindent\begin{minipage}{\columnwidth}
\hypertarget{cand:1}{\textbf{1}}\quad {\boldmath$\mathrm{F}_{4,1}$}\quad $c=\tfrac{26}{5}$\hfill{\tiny\color{gray}\texttt{B02-00000}}\\[1pt]
\hspace*{1.5em}\parbox[t]{\dimexpr\columnwidth-1.5em}{\raggedright algebra: \voaname{1}}\\[1pt]
\begin{tabular}{@{\hspace{1.5em}}r@{\hspace{0.8em}}c@{\hspace{0.8em}}l@{}}
$0$ & 1 & $1, 52, 377, 1976, 7852$ \\
$\tfrac{3}{5}$ & 1 & $26, 299, 1702, 7475, 27300$ \\
\end{tabular}
\end{minipage}\par\vspace{2pt}
\noindent\begin{minipage}{\columnwidth}
\hypertarget{cand:2}{\textbf{2}}\quad {\boldmath$\mathrm{G}_{2,1}$}\quad $c=\tfrac{14}{5}$\hfill{\tiny\color{gray}\texttt{B02-00003}}\\[1pt]
\hspace*{1.5em}\parbox[t]{\dimexpr\columnwidth-1.5em}{\raggedright algebra: \voaname{2}}\\[1pt]
\begin{tabular}{@{\hspace{1.5em}}r@{\hspace{0.8em}}c@{\hspace{0.8em}}l@{}}
$0$ & 1 & $1, 14, 42, 140, 350$ \\
$\tfrac{2}{5}$ & 1 & $7, 34, 119, 322, 819$ \\
\end{tabular}
\end{minipage}\par\vspace{2pt}
\noindent\begin{minipage}{\columnwidth}
\hypertarget{cand:3}{\textbf{3}}\quad {\boldmath$\mathrm{E}_{7,1}$}\quad $c=7$\hfill{\tiny\color{gray}\texttt{B02-00006}}\\[1pt]
\hspace*{1.5em}\parbox[t]{\dimexpr\columnwidth-1.5em}{\raggedright algebra: \voaname{3}}\\[1pt]
\begin{tabular}{@{\hspace{1.5em}}r@{\hspace{0.8em}}c@{\hspace{0.8em}}l@{}}
$0$ & 1 & $1, 133, 1673, 11914, 63252$ \\
$\tfrac{3}{4}$ & 1 & $56, 968, 7504, 42616, 194768$ \\
\end{tabular}
\end{minipage}\par\vspace{2pt}
\noindent\begin{minipage}{\columnwidth}
\hypertarget{cand:4}{\textbf{4}}\quad {\boldmath$\mathrm{SU}(3)_{1}$}\quad $c=2$\hfill{\tiny\color{gray}\texttt{B03-00000}}\\[1pt]
\hspace*{1.5em}\parbox[t]{\dimexpr\columnwidth-1.5em}{\raggedright algebra: \voaname{4}}\\[1pt]
\begin{tabular}{@{\hspace{1.5em}}r@{\hspace{0.8em}}c@{\hspace{0.8em}}l@{}}
$0$ & 1 & $1, 8, 17, 46, 98$ \\
$\tfrac{1}{3}$ & 2 & $3, 9, 27, 57, 126$ \\
\end{tabular}
\end{minipage}\par\vspace{2pt}
\noindent\begin{minipage}{\columnwidth}
\hypertarget{cand:5}{\textbf{5}}\quad {\boldmath$\mathrm{E}_{6,1}$}\quad $c=6$\hfill{\tiny\color{gray}\texttt{B03-00001}}\\[1pt]
\hspace*{1.5em}\parbox[t]{\dimexpr\columnwidth-1.5em}{\raggedright algebra: \voaname{5}}\\[1pt]
\begin{tabular}{@{\hspace{1.5em}}r@{\hspace{0.8em}}c@{\hspace{0.8em}}l@{}}
$0$ & 1 & $1, 78, 729, 4382, 19917$ \\
$\tfrac{2}{3}$ & 2 & $27, 378, 2484, 12312, 49896$ \\
\end{tabular}
\end{minipage}\par\vspace{2pt}
\noindent\begin{minipage}{\columnwidth}
\hypertarget{cand:6}{\textbf{6}}\quad {\boldmath$\mathrm{PSp}(10)_{1}$}\quad $c=\tfrac{48}{7}$\hfill{\tiny\color{gray}\texttt{B03-00002}}\\[1pt]
\hspace*{1.5em}\parbox[t]{\dimexpr\columnwidth-1.5em}{\raggedright algebra: \voaname{6} $\approx$ $\mathrm{Com}(\mathrm{Ex}_{\mathbb{Z}_{2}}(A_{1,5} \otimes E_{7,1}), V_{E_8}^{\otimes 2})$}\\[1pt]
\begin{tabular}{@{\hspace{1.5em}}r@{\hspace{0.8em}}c@{\hspace{0.8em}}l@{}}
$0$ & 1 & $1, 78, 784, 5271, 26558$ \\
$\tfrac{1}{7}$ & 1 & $1, 133, 1618, 11024, 56532$ \\
$\tfrac{5}{7}$ & 1 & $55, 890, 6720, 37344, 168077$ \\
\end{tabular}
\end{minipage}\par\vspace{2pt}
\noindent\begin{minipage}{\columnwidth}
\hypertarget{cand:7}{\textbf{7}}\quad {\boldmath$\mathrm{Spin}(5)_{1}$}\quad $c=\tfrac{5}{2}$\hfill{\tiny\color{gray}\texttt{B03-00009}}\\[1pt]
\hspace*{1.5em}\parbox[t]{\dimexpr\columnwidth-1.5em}{\raggedright algebra: \voaname{7}}\\[1pt]
\begin{tabular}{@{\hspace{1.5em}}r@{\hspace{0.8em}}c@{\hspace{0.8em}}l@{}}
$0$ & 1 & $1, 10, 30, 85, 205$ \\
$\tfrac{5}{16}$ & 1 & $4, 20, 60, 160, 380$ \\
$\tfrac{1}{2}$ & 1 & $5, 15, 56, 130, 315$ \\
\end{tabular}
\end{minipage}\par\vspace{2pt}
\noindent\begin{minipage}{\columnwidth}
\hypertarget{cand:8}{\textbf{8}}\quad {\boldmath$\mathrm{SU}(2)_{2}$}\quad $c=\tfrac{3}{2}$\hfill{\tiny\color{gray}\texttt{B03-00010}}\\[1pt]
\hspace*{1.5em}\parbox[t]{\dimexpr\columnwidth-1.5em}{\raggedright algebra: \voaname{8}}\\[1pt]
\begin{tabular}{@{\hspace{1.5em}}r@{\hspace{0.8em}}c@{\hspace{0.8em}}l@{}}
$0$ & 1 & $1, 3, 9, 15, 30$ \\
$\tfrac{3}{16}$ & 1 & $2, 6, 12, 26, 48$ \\
$\tfrac{1}{2}$ & 1 & $3, 4, 12, 21, 43$ \\
\end{tabular}
\end{minipage}\par\vspace{2pt}
\noindent\begin{minipage}{\columnwidth}
\hypertarget{cand:9}{\textbf{9}}\quad {\boldmath$\mathrm{Spin}(13)_{1}$}\quad $c=\tfrac{13}{2}$\hfill{\tiny\color{gray}\texttt{B03-00013}}\\[1pt]
\hspace*{1.5em}\parbox[t]{\dimexpr\columnwidth-1.5em}{\raggedright algebra: \voaname{9}}\\[1pt]
\begin{tabular}{@{\hspace{1.5em}}r@{\hspace{0.8em}}c@{\hspace{0.8em}}l@{}}
$0$ & 1 & $1, 78, 884, 5681, 28158$ \\
$\tfrac{1}{2}$ & 1 & $13, 299, 2314, 13052, 58136$ \\
$\tfrac{13}{16}$ & 1 & $64, 832, 5824, 29952, 127296$ \\
\end{tabular}
\end{minipage}\par\vspace{2pt}
\noindent\begin{minipage}{\columnwidth}
\hypertarget{cand:10}{\textbf{10}}\quad {\boldmath$\mathrm{Spin}(11)_{1}$}\quad $c=\tfrac{11}{2}$\hfill{\tiny\color{gray}\texttt{B03-00014}}\\[1pt]
\hspace*{1.5em}\parbox[t]{\dimexpr\columnwidth-1.5em}{\raggedright algebra: \voaname{10}}\\[1pt]
\begin{tabular}{@{\hspace{1.5em}}r@{\hspace{0.8em}}c@{\hspace{0.8em}}l@{}}
$0$ & 1 & $1, 55, 451, 2453, 10329$ \\
$\tfrac{1}{2}$ & 1 & $11, 176, 1078, 5181, 19954$ \\
$\tfrac{11}{16}$ & 1 & $32, 352, 2112, 9504, 35904$ \\
\end{tabular}
\end{minipage}\par\vspace{2pt}
\noindent\begin{minipage}{\columnwidth}
\hypertarget{cand:11}{\textbf{11}}\quad {\boldmath$\mathrm{Spin}(7)_{1}$}\quad $c=\tfrac{7}{2}$\hfill{\tiny\color{gray}\texttt{B03-00016}}\\[1pt]
\hspace*{1.5em}\parbox[t]{\dimexpr\columnwidth-1.5em}{\raggedright algebra: \voaname{11}}\\[1pt]
\begin{tabular}{@{\hspace{1.5em}}r@{\hspace{0.8em}}c@{\hspace{0.8em}}l@{}}
$0$ & 1 & $1, 21, 84, 322, 931$ \\
$\tfrac{7}{16}$ & 1 & $8, 56, 224, 728, 2072$ \\
$\tfrac{1}{2}$ & 1 & $7, 42, 175, 547, 1561$ \\
\end{tabular}
\end{minipage}\par\vspace{2pt}
\noindent\begin{minipage}{\columnwidth}
\hypertarget{cand:12}{\textbf{12}}\quad {\boldmath$\mathrm{E}_{8,2}$}\quad $c=\tfrac{15}{2}$\hfill{\tiny\color{gray}\texttt{B03-00020}}\\[1pt]
\hspace*{1.5em}\parbox[t]{\dimexpr\columnwidth-1.5em}{\raggedright algebra: \voaname{12}}\\[1pt]
\begin{tabular}{@{\hspace{1.5em}}r@{\hspace{0.8em}}c@{\hspace{0.8em}}l@{}}
$0$ & 1 & $1, 105, 1590, 12160, 69780$ \\
$\tfrac{1}{2}$ & 1 & $15, 470, 4593, 30075, 153750$ \\
$\tfrac{15}{16}$ & 1 & $128, 1920, 15360, 88960, 420480$ \\
\end{tabular}
\end{minipage}\par\vspace{2pt}
\noindent\begin{minipage}{\columnwidth}
\hypertarget{cand:13}{\textbf{13}}\quad {\boldmath$\mathrm{Spin}(9)_{1}$}\quad $c=\tfrac{9}{2}$\hfill{\tiny\color{gray}\texttt{B03-00023}}\\[1pt]
\hspace*{1.5em}\parbox[t]{\dimexpr\columnwidth-1.5em}{\raggedright algebra: \voaname{13}}\\[1pt]
\begin{tabular}{@{\hspace{1.5em}}r@{\hspace{0.8em}}c@{\hspace{0.8em}}l@{}}
$0$ & 1 & $1, 36, 207, 957, 3357$ \\
$\tfrac{1}{2}$ & 1 & $9, 93, 459, 1827, 6061$ \\
$\tfrac{9}{16}$ & 1 & $16, 144, 720, 2784, 9216$ \\
\end{tabular}
\end{minipage}\par\vspace{2pt}
\noindent\begin{minipage}{\columnwidth}
\hypertarget{cand:14}{\textbf{14}}\quad {\boldmath$\overline{\mathrm{G}_{2,2}}$}\quad $c=\tfrac{10}{3}$\hfill{\tiny\color{gray}\texttt{B04-00002}}\\[1pt]
\hspace*{1.5em}\parbox[t]{\dimexpr\columnwidth-1.5em}{\raggedright algebra: \voaname{14}}\\[1pt]
\begin{tabular}{@{\hspace{1.5em}}r@{\hspace{0.8em}}c@{\hspace{0.8em}}l@{}}
$0$ & 1 & $1, 6, 38, 112, 347$ \\
$\tfrac{2}{9}$ & 1 & $3, 30, 114, 384, 1065$ \\
$\tfrac{1}{3}$ & 1 & $4, 23, 102, 319, 886$ \\
$\tfrac{2}{3}$ & 1 & $13, 62, 230, 692, 1874$ \\
\end{tabular}
\end{minipage}\par\vspace{2pt}
\noindent\begin{minipage}{\columnwidth}
\hypertarget{cand:15}{\textbf{15}}\quad {\boldmath$\mathrm{G}_{2,2}$}\quad $c=\tfrac{14}{3}$\hfill{\tiny\color{gray}\texttt{B04-00003}}\\[1pt]
\hspace*{1.5em}\parbox[t]{\dimexpr\columnwidth-1.5em}{\raggedright algebra: \voaname{15}}\\[1pt]
\begin{tabular}{@{\hspace{1.5em}}r@{\hspace{0.8em}}c@{\hspace{0.8em}}l@{}}
$0$ & 1 & $1, 14, 119, 497, 1890$ \\
$\tfrac{1}{3}$ & 1 & $7, 98, 547, 2310, 8057$ \\
$\tfrac{2}{3}$ & 1 & $14, 119, 588, 2331, 7762$ \\
$\tfrac{7}{9}$ & 1 & $27, 189, 945, 3591, 11907$ \\
\end{tabular}
\end{minipage}\par\vspace{2pt}
\noindent\begin{minipage}{\columnwidth}
\hypertarget{cand:16}{\textbf{16}}\quad {\boldmath$\mathrm{Spin}(8)_{1}$}\quad $c=4$\hfill{\tiny\color{gray}\texttt{B04-00007}}\\[1pt]
\hspace*{1.5em}\parbox[t]{\dimexpr\columnwidth-1.5em}{\raggedright algebra: \voaname{16}}\\[1pt]
\begin{tabular}{@{\hspace{1.5em}}r@{\hspace{0.8em}}c@{\hspace{0.8em}}l@{}}
$0$ & 1 & $1, 28, 134, 568, 1809$ \\
$\tfrac{1}{2}$ & 3 & $8, 64, 288, 1024, 3152$ \\
\end{tabular}
\end{minipage}\par\vspace{2pt}
\noindent\begin{minipage}{\columnwidth}
\hypertarget{cand:17}{\textbf{17}}\quad {\boldmath$\mathrm{Spin}(16)_{1}$}\quad $c=8$\hfill{\tiny\color{gray}\texttt{B04-00010}}\\[1pt]
\hspace*{1.5em}\parbox[t]{\dimexpr\columnwidth-1.5em}{\raggedright algebra: \voaname{17}}\\[1pt]
\begin{tabular}{@{\hspace{1.5em}}r@{\hspace{0.8em}}c@{\hspace{0.8em}}l@{}}
$0$ & 1 & $1, 120, 2076, 17344, 106630$ \\
$\tfrac{1}{2}$ & 1 & $16, 576, 6304, 44416, 242480$ \\
$1$ & 2 & $128, 2048, 17408, 106496, 528896$ \\
\end{tabular}
\end{minipage}\par\vspace{2pt}
\noindent\begin{minipage}{\columnwidth}
\hypertarget{cand:18}{\textbf{18}}\quad {\boldmath$\overline{\mathrm{Sp}(6)_{1}}$}\quad $c=\tfrac{19}{5}$\hfill{\tiny\color{gray}\texttt{B04-00019}}\\[1pt]
\hspace*{1.5em}\parbox[t]{\dimexpr\columnwidth-1.5em}{\raggedright algebra: \voaname{18}}\\[1pt]
\begin{tabular}{@{\hspace{1.5em}}r@{\hspace{0.8em}}c@{\hspace{0.8em}}l@{}}
$0$ & 1 & $1, 17, 88, 329, 1049$ \\
$\tfrac{1}{4}$ & 1 & $2, 30, 118, 456, 1358$ \\
$\tfrac{2}{5}$ & 1 & $7, 55, 249, 864, 2590$ \\
$\tfrac{13}{20}$ & 1 & $14, 82, 348, 1142, 3366$ \\
\end{tabular}
\end{minipage}\par\vspace{2pt}
\noindent\begin{minipage}{\columnwidth}
\hypertarget{cand:19}{\textbf{19}}\quad {\boldmath$\overline{\mathrm{SU}(2)_{3}}$}\quad $c=\tfrac{31}{5}$\hfill{\tiny\color{gray}\texttt{B04-00022}}\\[1pt]
\hspace*{1.5em}\parbox[t]{\dimexpr\columnwidth-1.5em}{\raggedright algebra: \voaname{19}}\\[1pt]
\begin{tabular}{@{\hspace{1.5em}}r@{\hspace{0.8em}}c@{\hspace{0.8em}}l@{}}
$0$ & 1 & $1, 55, 537, 3322, 15665$ \\
$\tfrac{1}{4}$ & 1 & $2, 106, 864, 5026, 22348$ \\
$\tfrac{3}{5}$ & 1 & $26, 377, 2703, 13959, 58964$ \\
$\tfrac{17}{20}$ & 1 & $52, 650, 4158, 20356, 82518$ \\
\end{tabular}
\end{minipage}\par\vspace{2pt}
\noindent\begin{minipage}{\columnwidth}
\hypertarget{cand:20}{\textbf{20}}\quad {\boldmath$\mathrm{SU}(2)_{3}$}\quad $c=\tfrac{9}{5}$\hfill{\tiny\color{gray}\texttt{B04-00023}}\\[1pt]
\hspace*{1.5em}\parbox[t]{\dimexpr\columnwidth-1.5em}{\raggedright algebra: \voaname{20}}\\[1pt]
\begin{tabular}{@{\hspace{1.5em}}r@{\hspace{0.8em}}c@{\hspace{0.8em}}l@{}}
$0$ & 1 & $1, 3, 9, 22, 42$ \\
$\tfrac{3}{20}$ & 1 & $2, 6, 18, 36, 78$ \\
$\tfrac{2}{5}$ & 1 & $3, 9, 20, 45, 90$ \\
$\tfrac{3}{4}$ & 1 & $4, 6, 18, 34, 72$ \\
\end{tabular}
\end{minipage}\par\vspace{2pt}
\noindent\begin{minipage}{\columnwidth}
\hypertarget{cand:21}{\textbf{21}}\quad {\boldmath$\mathrm{Sp}(6)_{1}$}\quad $c=\tfrac{21}{5}$\hfill{\tiny\color{gray}\texttt{B04-00026}}\\[1pt]
\hspace*{1.5em}\parbox[t]{\dimexpr\columnwidth-1.5em}{\raggedright algebra: \voaname{21}}\\[1pt]
\begin{tabular}{@{\hspace{1.5em}}r@{\hspace{0.8em}}c@{\hspace{0.8em}}l@{}}
$0$ & 1 & $1, 21, 126, 511, 1743$ \\
$\tfrac{7}{20}$ & 1 & $6, 70, 336, 1302, 4186$ \\
$\tfrac{3}{5}$ & 1 & $14, 105, 483, 1764, 5523$ \\
$\tfrac{3}{4}$ & 1 & $14, 78, 378, 1288, 4032$ \\
\end{tabular}
\end{minipage}\par\vspace{2pt}
\noindent\begin{minipage}{\columnwidth}
\hypertarget{cand:22}{\textbf{22}}\quad {\boldmath$\mathrm{U}(1)\,[\mathbb Z_{2}\times \mathbb Z_{2}]$}\quad $c=6$\hfill{\tiny\color{gray}\texttt{B04-00031}}\\[1pt]
\hspace*{1.5em}\parbox[t]{\dimexpr\columnwidth-1.5em}{\raggedright algebra: \voaname{22}}\\[1pt]
\begin{tabular}{@{\hspace{1.5em}}r@{\hspace{0.8em}}c@{\hspace{0.8em}}l@{}}
$0$ & 1 & $1, 66, 639, 3774, 17283$ \\
$\tfrac{1}{2}$ & 1 & $12, 232, 1596, 8328, 34520$ \\
$\tfrac{3}{4}$ & 2 & $32, 384, 2496, 12032, 48288$ \\
\end{tabular}
\end{minipage}\par\vspace{2pt}
\noindent\begin{minipage}{\columnwidth}
\hypertarget{cand:23}{\textbf{23}}\quad {\boldmath$\mathrm{U}(1)\,[\mathbb Z_{2}\times \mathbb Z_{2}]$}\quad $c=2$\hfill{\tiny\color{gray}\texttt{B04-00032}}\\[1pt]
\hspace*{1.5em}\parbox[t]{\dimexpr\columnwidth-1.5em}{\raggedright algebra: \voaname{23}}\\[1pt]
\begin{tabular}{@{\hspace{1.5em}}r@{\hspace{0.8em}}c@{\hspace{0.8em}}l@{}}
$0$ & 1 & $1, 6, 17, 38, 84$ \\
$\tfrac{1}{4}$ & 2 & $2, 8, 20, 48, 102$ \\
$\tfrac{1}{2}$ & 1 & $4, 8, 28, 56, 124$ \\
\end{tabular}
\end{minipage}\par\vspace{2pt}
\noindent\begin{minipage}{\columnwidth}
\hypertarget{cand:24}{\textbf{24}}\quad {\boldmath$\mathrm{U}(1)\,[\mathbb Z_{2}\times \mathbb Z_{2}]$}\quad $c=8$\hfill{\tiny\color{gray}\texttt{B04-00036}}\\[1pt]
\hspace*{1.5em}\parbox[t]{\dimexpr\columnwidth-1.5em}{\raggedright algebra: \voaname{24}}\\[1pt]
\begin{tabular}{@{\hspace{1.5em}}r@{\hspace{0.8em}}c@{\hspace{0.8em}}l@{}}
$0$ & 1 & $1, 136, 2076, 17472, 106630$ \\
$\tfrac{1}{4}$ & 1 & $2, 268, 3618, 27980, 161448$ \\
$\tfrac{3}{4}$ & 1 & $56, 1136, 10632, 69392, 360136$ \\
$1$ & 1 & $112, 2048, 17280, 106496, 528320$ \\
\end{tabular}
\end{minipage}\par\vspace{2pt}
\noindent\begin{minipage}{\columnwidth}
\hypertarget{cand:25}{\textbf{25}}\quad {\boldmath$\mathrm{F}_{4,1}\times \mathrm{F}_{4,1}$}\quad $c=\tfrac{12}{5}$\hfill{\tiny\color{gray}\texttt{B04-00038}}\\[1pt]
\hspace*{1.5em}\parbox[t]{\dimexpr\columnwidth-1.5em}{\raggedright algebra: \voaname{25}}\\[1pt]
\begin{tabular}{@{\hspace{1.5em}}r@{\hspace{0.8em}}c@{\hspace{0.8em}}l@{}}
$0$ & 1 & $1, 3, 18, 38, 99$ \\
$\tfrac{1}{5}$ & 1 & $3, 16, 48, 129, 294$ \\
$\tfrac{3}{5}$ & 2 & $5, 15, 45, 110, 255$ \\
\end{tabular}
\end{minipage}\par\vspace{2pt}
\noindent\begin{minipage}{\columnwidth}
\hypertarget{cand:26}{\textbf{26}}\quad {\boldmath$\mathrm{G}_{2,1}\times \mathrm{G}_{2,1}$}\quad $c=\tfrac{28}{5}$\hfill{\tiny\color{gray}\texttt{B04-00039}}\\[1pt]
\hspace*{1.5em}\parbox[t]{\dimexpr\columnwidth-1.5em}{\raggedright algebra: \voaname{26}}\\[1pt]
\begin{tabular}{@{\hspace{1.5em}}r@{\hspace{0.8em}}c@{\hspace{0.8em}}l@{}}
$0$ & 1 & $1, 28, 280, 1456, 6384$ \\
$\tfrac{2}{5}$ & 2 & $7, 132, 889, 4396, 17535$ \\
$\tfrac{4}{5}$ & 1 & $49, 476, 2822, 12600, 47523$ \\
\end{tabular}
\end{minipage}\par\vspace{2pt}
\noindent\begin{minipage}{\columnwidth}
\hypertarget{cand:27}{\textbf{27}}\quad {\boldmath$\mathrm{G}_{2,1}\times \mathrm{F}_{4,1}$}\quad $c=8$\hfill{\tiny\color{gray}\texttt{B04-00042}}\\[1pt]
\hspace*{1.5em}\parbox[t]{\dimexpr\columnwidth-1.5em}{\raggedright algebra: \voaname{27}}\\[1pt]
\begin{tabular}{@{\hspace{1.5em}}r@{\hspace{0.8em}}c@{\hspace{0.8em}}l@{}}
$0$ & 1 & $1, 66, 1147, 9578, 58980$ \\
$\tfrac{2}{5}$ & 1 & $7, 398, 4526, 33160, 184574$ \\
$\tfrac{3}{5}$ & 1 & $26, 663, 6980, 47501, 254394$ \\
$1$ & 1 & $182, 2977, 25174, 154146, 765360$ \\
\end{tabular}
\end{minipage}\par\vspace{2pt}
\noindent\begin{minipage}{\columnwidth}
\hypertarget{cand:28}{\textbf{28}}\quad {\boldmath$\mathrm{Spin}(10)_{1}$}\quad $c=5$\hfill{\tiny\color{gray}\texttt{B04-00047}}\\[1pt]
\hspace*{1.5em}\parbox[t]{\dimexpr\columnwidth-1.5em}{\raggedright algebra: \voaname{28}}\\[1pt]
\begin{tabular}{@{\hspace{1.5em}}r@{\hspace{0.8em}}c@{\hspace{0.8em}}l@{}}
$0$ & 1 & $1, 45, 310, 1555, 5990$ \\
$\tfrac{1}{2}$ & 1 & $10, 130, 712, 3130, 11190$ \\
$\tfrac{5}{8}$ & 2 & $16, 160, 880, 3680, 13040$ \\
\end{tabular}
\end{minipage}\par\vspace{2pt}
\noindent\begin{minipage}{\columnwidth}
\hypertarget{cand:29}{\textbf{29}}\quad {\boldmath$\mathrm{Spin}(14)_{1}$}\quad $c=7$\hfill{\tiny\color{gray}\texttt{B04-00048}}\\[1pt]
\hspace*{1.5em}\parbox[t]{\dimexpr\columnwidth-1.5em}{\raggedright algebra: \voaname{29}}\\[1pt]
\begin{tabular}{@{\hspace{1.5em}}r@{\hspace{0.8em}}c@{\hspace{0.8em}}l@{}}
$0$ & 1 & $1, 91, 1197, 8386, 44800$ \\
$\tfrac{1}{2}$ & 1 & $14, 378, 3290, 20008, 95578$ \\
$\tfrac{7}{8}$ & 2 & $64, 896, 6720, 36736, 164864$ \\
\end{tabular}
\end{minipage}\par\vspace{2pt}
\noindent\begin{minipage}{\columnwidth}
\hypertarget{cand:30}{\textbf{30}}\quad {\boldmath$\mathrm{SU}(4)_{1}$}\quad $c=3$\hfill{\tiny\color{gray}\texttt{B04-00050}}\\[1pt]
\hspace*{1.5em}\parbox[t]{\dimexpr\columnwidth-1.5em}{\raggedright algebra: \voaname{30}}\\[1pt]
\begin{tabular}{@{\hspace{1.5em}}r@{\hspace{0.8em}}c@{\hspace{0.8em}}l@{}}
$0$ & 1 & $1, 15, 51, 172, 453$ \\
$\tfrac{3}{8}$ & 2 & $4, 24, 84, 248, 648$ \\
$\tfrac{1}{2}$ & 1 & $6, 26, 102, 276, 728$ \\
\end{tabular}
\end{minipage}\par\vspace{2pt}
\noindent\begin{minipage}{\columnwidth}
\hypertarget{cand:31}{\textbf{31}}\quad {\boldmath$\mathrm{Sp}(8)_{1}$}\quad $c=6$\hfill{\tiny\color{gray}\texttt{B05-00001}}\\[1pt]
\hspace*{1.5em}\parbox[t]{\dimexpr\columnwidth-1.5em}{\raggedright algebra: \voaname{31}}\\[1pt]
\begin{tabular}{@{\hspace{1.5em}}r@{\hspace{0.8em}}c@{\hspace{0.8em}}l@{}}
$0$ & 1 & $1, 36, 372, 2178, 9984$ \\
$\tfrac{3}{8}$ & 1 & $8, 168, 1296, 6840, 29184$ \\
$\tfrac{2}{3}$ & 1 & $27, 378, 2484, 12312, 49896$ \\
$\tfrac{7}{8}$ & 1 & $48, 496, 3072, 14448, 56880$ \\
$1$ & 1 & $42, 357, 2204, 9933, 38688$ \\
\end{tabular}
\end{minipage}\par\vspace{2pt}
\noindent\begin{minipage}{\columnwidth}
\hypertarget{cand:32}{\textbf{32}}\quad {\boldmath$\mathrm{SU}(2)_{4}$}\quad $c=2$\hfill{\tiny\color{gray}\texttt{B05-00002}}\\[1pt]
\hspace*{1.5em}\parbox[t]{\dimexpr\columnwidth-1.5em}{\raggedright algebra: \voaname{32}}\\[1pt]
\begin{tabular}{@{\hspace{1.5em}}r@{\hspace{0.8em}}c@{\hspace{0.8em}}l@{}}
$0$ & 1 & $1, 3, 9, 22, 51$ \\
$\tfrac{1}{8}$ & 1 & $2, 6, 18, 44, 92$ \\
$\tfrac{1}{3}$ & 1 & $3, 9, 27, 57, 126$ \\
$\tfrac{5}{8}$ & 1 & $4, 12, 28, 64, 132$ \\
$1$ & 1 & $5, 8, 24, 47, 101$ \\
\end{tabular}
\end{minipage}\par\vspace{2pt}
\noindent\begin{minipage}{\columnwidth}
\hypertarget{cand:33}{\textbf{33}}\quad $c=6$\hfill{\tiny\color{gray}\texttt{B05-00007}}\\[1pt]
\hspace*{1.5em}\parbox[t]{\dimexpr\columnwidth-1.5em}{\raggedright algebra: \voaname{33} $\approx$ $\mathrm{Ex}(F_{4,1} \otimes \mathcal{M}(6,5))$}\\[1pt]
\begin{tabular}{@{\hspace{1.5em}}r@{\hspace{0.8em}}c@{\hspace{0.8em}}l@{}}
$0$ & 1 & $1, 52, 404, 2354, 10336$ \\
$\tfrac{1}{8}$ & 1 & $1, 79, 755, 4460, 20165$ \\
$\tfrac{5}{8}$ & 1 & $26, 326, 2106, 10284, 41640$ \\
$\tfrac{2}{3}$ & 1 & $27, 378, 2484, 12312, 49896$ \\
$1$ & 1 & $26, 325, 2028, 9581, 37584$ \\
\end{tabular}
\end{minipage}\par\vspace{2pt}
\noindent\begin{minipage}{\columnwidth}
\hypertarget{cand:34}{\textbf{34}}\quad {\boldmath$\mathrm{SO}(3)_{12}$}\quad $c=\tfrac{18}{7}$\hfill{\tiny\color{gray}\texttt{B05-00010}}\\[1pt]
\hspace*{1.5em}\parbox[t]{\dimexpr\columnwidth-1.5em}{\raggedright algebra: \voaname{34}}\\[1pt]
\begin{tabular}{@{\hspace{1.5em}}r@{\hspace{0.8em}}c@{\hspace{0.8em}}l@{}}
$0$ & 1 & $1, 3, 9, 35, 75$ \\
$\tfrac{1}{7}$ & 1 & $3, 9, 38, 99, 252$ \\
$\tfrac{3}{7}$ & 1 & $5, 24, 72, 191, 453$ \\
$\tfrac{6}{7}$ & 2 & $7, 21, 63, 154, 357$ \\
\end{tabular}
\end{minipage}\par\vspace{2pt}
\noindent\begin{minipage}{\columnwidth}
\hypertarget{cand:35}{\textbf{35}}\quad {\boldmath$\mathrm{PSp}(24)_{1}$}\quad $c=\tfrac{38}{7}$\hfill{\tiny\color{gray}\texttt{B05-00011}}\\[1pt]
\hspace*{1.5em}\parbox[t]{\dimexpr\columnwidth-1.5em}{\raggedright algebra: \voaname{35}}\\[1pt]
\begin{tabular}{@{\hspace{1.5em}}r@{\hspace{0.8em}}c@{\hspace{0.8em}}l@{}}
$0$ & 1 & $1, 28, 159, 838, 3324$ \\
$\tfrac{1}{7}$ & 2 & $1, 53, 405, 2135, 8690$ \\
$\tfrac{4}{7}$ & 1 & $25, 272, 1621, 7314, 27707$ \\
$\tfrac{6}{7}$ & 1 & $26, 298, 1675, 7370, 26945$ \\
\end{tabular}
\end{minipage}\par\vspace{2pt}
\noindent\begin{minipage}{\columnwidth}
\hypertarget{cand:36}{\textbf{36}}\quad {\boldmath$\mathrm{U}(1)\,[\mathbb Z_{5}]$}\quad $c=8$\hfill{\tiny\color{gray}\texttt{B05-00014}}\\[1pt]
\hspace*{1.5em}\parbox[t]{\dimexpr\columnwidth-1.5em}{\raggedright algebra: \voaname{36}}\\[1pt]
\begin{tabular}{@{\hspace{1.5em}}r@{\hspace{0.8em}}c@{\hspace{0.8em}}l@{}}
$0$ & 1 & $1, 134, 1920, 15904, 96084$ \\
$\tfrac{1}{5}$ & 2 & $1, 190, 2832, 22497, 132298$ \\
$\tfrac{4}{5}$ & 2 & $57, 1159, 10526, 67888, 348404$ \\
\end{tabular}
\end{minipage}\par\vspace{2pt}
\noindent\begin{minipage}{\columnwidth}
\hypertarget{cand:37}{\textbf{37}}\quad {\boldmath$\mathrm{SU}(5)_{1}$}\quad $c=4$\hfill{\tiny\color{gray}\texttt{B05-00015}}\\[1pt]
\hspace*{1.5em}\parbox[t]{\dimexpr\columnwidth-1.5em}{\raggedright algebra: \voaname{37}}\\[1pt]
\begin{tabular}{@{\hspace{1.5em}}r@{\hspace{0.8em}}c@{\hspace{0.8em}}l@{}}
$0$ & 1 & $1, 24, 124, 500, 1625$ \\
$\tfrac{2}{5}$ & 2 & $5, 50, 220, 820, 2525$ \\
$\tfrac{3}{5}$ & 2 & $10, 65, 300, 1025, 3140$ \\
\end{tabular}
\end{minipage}\par\vspace{2pt}
\noindent\begin{minipage}{\columnwidth}
\hypertarget{cand:38}{\textbf{38}}\quad {\boldmath$\mathrm{F}_{4,2}$}\quad $c=\tfrac{16}{11}$\hfill{\tiny\color{gray}\texttt{B05-00018}}\\[1pt]
\hspace*{1.5em}\parbox[t]{\dimexpr\columnwidth-1.5em}{\raggedright algebra: \voaname{38} $\approx$ $\mathrm{Com}(E_{8,3}, V(E_{8,1}^{3}))$}\\[1pt]
\begin{tabular}{@{\hspace{1.5em}}r@{\hspace{0.8em}}c@{\hspace{0.8em}}l@{}}
$0$ & 1 & $1, 0, 3, 4, 10$ \\
$\tfrac{1}{11}$ & 1 & $2, 3, 8, 17, 32$ \\
$\tfrac{2}{11}$ & 1 & $1, 4, 7, 16, 26$ \\
$\tfrac{6}{11}$ & 1 & $3, 6, 13, 24, 46$ \\
$\tfrac{9}{11}$ & 1 & $2, 5, 8, 16, 28$ \\
\end{tabular}
\end{minipage}\par\vspace{2pt}
\noindent\begin{minipage}{\columnwidth}
\hypertarget{cand:39}{\textbf{39}}\quad {\boldmath$\mathrm{E}_{8,3}$}\quad $c=\tfrac{72}{11}$\hfill{\tiny\color{gray}\texttt{B05-00023}}\\[1pt]
\hspace*{1.5em}\parbox[t]{\dimexpr\columnwidth-1.5em}{\raggedright algebra: \voaname{39}}\\[1pt]
\begin{tabular}{@{\hspace{1.5em}}r@{\hspace{0.8em}}c@{\hspace{0.8em}}l@{}}
$0$ & 1 & $1, 28, 330, 2010, 10090$ \\
$\tfrac{2}{11}$ & 1 & $1, 78, 834, 5176, 24978$ \\
$\tfrac{5}{11}$ & 1 & $14, 327, 2644, 15062, 68226$ \\
$\tfrac{9}{11}$ & 1 & $50, 568, 3984, 20385, 87040$ \\
$\tfrac{10}{11}$ & 1 & $63, 804, 5495, 28020, 118040$ \\
\end{tabular}
\end{minipage}\par\vspace{2pt}
\noindent\begin{minipage}{\columnwidth}
\hypertarget{cand:40}{\textbf{40}}\quad {\boldmath$\mathrm{SO}(3)_{16}$}\quad $c=\tfrac{8}{3}$\hfill{\tiny\color{gray}\texttt{B06-00001}}\\[1pt]
\hspace*{1.5em}\parbox[t]{\dimexpr\columnwidth-1.5em}{\raggedright algebra: \voaname{40}}\\[1pt]
\begin{tabular}{@{\hspace{1.5em}}r@{\hspace{0.8em}}c@{\hspace{0.8em}}l@{}}
$0$ & 1 & $1, 3, 9, 22, 68$ \\
$\tfrac{1}{9}$ & 3 & $1, 9, 27, 81, 198$ \\
$\tfrac{1}{3}$ & 1 & $5, 15, 58, 149, 372$ \\
$\tfrac{2}{3}$ & 1 & $7, 32, 96, 253, 599$ \\
\end{tabular}
\end{minipage}\par\vspace{2pt}
\noindent\begin{minipage}{\columnwidth}
\hypertarget{cand:41}{\textbf{41}}\quad {\boldmath$\mathrm{SO}(3)_{16}$}\quad $c=\tfrac{8}{3}$\hfill{\tiny\color{gray}\texttt{B06-00001}}\\[1pt]
\hspace*{1.5em}\parbox[t]{\dimexpr\columnwidth-1.5em}{\raggedright algebra: \voaname{41}}\\[1pt]
\begin{tabular}{@{\hspace{1.5em}}r@{\hspace{0.8em}}c@{\hspace{0.8em}}l@{}}
$0$ & 1 & $1, 3, 9, 22, 68$ \\
$\tfrac{1}{9}$ & 1 & $3, 9, 27, 81, 198$ \\
$\tfrac{1}{3}$ & 1 & $5, 15, 58, 149, 372$ \\
$\tfrac{2}{3}$ & 1 & $7, 32, 96, 253, 599$ \\
$\tfrac{10}{9}$ & 2 & $9, 27, 81, 198, 459$ \\
\end{tabular}
\end{minipage}\par\vspace{2pt}
\noindent\begin{minipage}{\columnwidth}
\hypertarget{cand:42}{\textbf{42}}\quad {\boldmath$\mathrm{PSU}(3)_{6}$}\quad $c=\tfrac{16}{3}$\hfill{\tiny\color{gray}\texttt{B06-00004}}\\[1pt]
\hspace*{1.5em}\parbox[t]{\dimexpr\columnwidth-1.5em}{\raggedright algebra: \voaname{42}}\\[1pt]
\begin{tabular}{@{\hspace{1.5em}}r@{\hspace{0.8em}}c@{\hspace{0.8em}}l@{}}
$0$ & 1 & $1, 8, 100, 480, 2020$ \\
$\tfrac{1}{3}$ & 1 & $8, 134, 912, 4308, 16784$ \\
$\tfrac{2}{3}$ & 1 & $20, 224, 1267, 5656, 20788$ \\
$\tfrac{8}{9}$ & 3 & $27, 216, 1188, 4968, 17874$ \\
\end{tabular}
\end{minipage}\par\vspace{2pt}
\noindent\begin{minipage}{\columnwidth}
\hypertarget{cand:43}{\textbf{43}}\quad {\boldmath$\mathrm{Spin}(5)_{2}$}\quad $c=4$\hfill{\tiny\color{gray}\texttt{B06-00007}}\\[1pt]
\hspace*{1.5em}\parbox[t]{\dimexpr\columnwidth-1.5em}{\raggedright algebra: \voaname{43}}\\[1pt]
\begin{tabular}{@{\hspace{1.5em}}r@{\hspace{0.8em}}c@{\hspace{0.8em}}l@{}}
$0$ & 1 & $1, 10, 65, 246, 821$ \\
$\tfrac{1}{4}$ & 1 & $4, 40, 204, 760, 2404$ \\
$\tfrac{2}{5}$ & 1 & $5, 50, 220, 820, 2525$ \\
$\tfrac{3}{5}$ & 1 & $10, 65, 300, 1025, 3140$ \\
$\tfrac{3}{4}$ & 1 & $16, 96, 400, 1376, 4096$ \\
$1$ & 1 & $14, 59, 254, 804, 2390$ \\
\end{tabular}
\end{minipage}\par\vspace{2pt}
\noindent\begin{minipage}{\columnwidth}
\hypertarget{cand:44}{\textbf{44}}\quad $c=8$\hfill{\tiny\color{gray}\texttt{B06-00008}}\\[1pt]
\hspace*{1.5em}\parbox[t]{\dimexpr\columnwidth-1.5em}{\raggedright algebra: \voaname{44}}\\[1pt]
\begin{tabular}{@{\hspace{1.5em}}r@{\hspace{0.8em}}c@{\hspace{0.8em}}l@{}}
$0$ & 1 & $1, 79, 974, 8048, 48109$ \\
$\tfrac{1}{5}$ & 1 & $1, 190, 2832, 22497, 132298$ \\
$\tfrac{1}{4}$ & 1 & $2, 268, 3618, 27980, 161448$ \\
$\tfrac{3}{4}$ & 1 & $56, 1136, 10632, 69392, 360136$ \\
$\tfrac{4}{5}$ & 1 & $57, 1159, 10526, 67888, 348404$ \\
$1$ & 1 & $55, 946, 7856, 47975, 237335$ \\
\end{tabular}
\end{minipage}\par\vspace{2pt}
\noindent\begin{minipage}{\columnwidth}
\hypertarget{cand:45}{\textbf{45}}\quad {\boldmath$\mathrm{G}_{2,1}\times \mathrm{SO}(3)_{5}$}\quad $c=\tfrac{138}{35}$\hfill{\tiny\color{gray}\texttt{B06-00016}}\\[1pt]
\hspace*{1.5em}\parbox[t]{\dimexpr\columnwidth-1.5em}{\raggedright algebra: \voaname{45}}\\[1pt]
\begin{tabular}{@{\hspace{1.5em}}r@{\hspace{0.8em}}c@{\hspace{0.8em}}l@{}}
$0$ & 1 & $1, 6, 51, 174, 594$ \\
$\tfrac{9}{35}$ & 1 & $4, 39, 198, 719, 2262$ \\
$\tfrac{2}{7}$ & 1 & $3, 34, 153, 582, 1787$ \\
$\tfrac{2}{5}$ & 1 & $3, 30, 130, 480, 1452$ \\
$\tfrac{24}{35}$ & 1 & $17, 102, 438, 1488, 4443$ \\
$\tfrac{6}{7}$ & 1 & $13, 66, 270, 896, 2631$ \\
\end{tabular}
\end{minipage}\par\vspace{2pt}
\noindent\begin{minipage}{\columnwidth}
\hypertarget{cand:46}{\textbf{46}}\quad {\boldmath$\mathrm{F}_{4,1}\times \mathrm{SO}(3)_{5}$}\quad $c=\tfrac{222}{35}$\hfill{\tiny\color{gray}\texttt{B06-00020}}\\[1pt]
\hspace*{1.5em}\parbox[t]{\dimexpr\columnwidth-1.5em}{\raggedright algebra: \voaname{46}}\\[1pt]
\begin{tabular}{@{\hspace{1.5em}}r@{\hspace{0.8em}}c@{\hspace{0.8em}}l@{}}
$0$ & 1 & $1, 24, 282, 1708, 8391$ \\
$\tfrac{2}{7}$ & 1 & $3, 128, 1074, 6252, 28346$ \\
$\tfrac{16}{35}$ & 1 & $12, 246, 1935, 10638, 46931$ \\
$\tfrac{3}{5}$ & 1 & $14, 183, 1404, 7362, 31818$ \\
$\tfrac{6}{7}$ & 1 & $33, 360, 2457, 12148, 50289$ \\
$\tfrac{31}{35}$ & 1 & $66, 793, 5172, 25626, 105372$ \\
\end{tabular}
\end{minipage}\par\vspace{2pt}
\noindent\begin{minipage}{\columnwidth}
\hypertarget{cand:47}{\textbf{47}}\quad {\boldmath$\mathrm{G}_{2,1}\times \mathrm{PSp}(10)_{1}$}\quad $c=\tfrac{58}{35}$\hfill{\tiny\color{gray}\texttt{B06-00023}}\\[1pt]
\hspace*{1.5em}\parbox[t]{\dimexpr\columnwidth-1.5em}{\raggedright algebra: \voaname{47}}\\[1pt]
\begin{tabular}{@{\hspace{1.5em}}r@{\hspace{0.8em}}c@{\hspace{0.8em}}l@{}}
$0$ & 1 & $1, 0, 4, 7, 16$ \\
$\tfrac{4}{35}$ & 1 & $2, 5, 14, 29, 58$ \\
$\tfrac{1}{7}$ & 1 & $1, 3, 6, 16, 28$ \\
$\tfrac{2}{5}$ & 1 & $1, 4, 7, 17, 29$ \\
$\tfrac{19}{35}$ & 1 & $3, 7, 15, 31, 61$ \\
$\tfrac{5}{7}$ & 1 & $3, 6, 14, 26, 53$ \\
\end{tabular}
\end{minipage}\par\vspace{2pt}
\noindent\begin{minipage}{\columnwidth}
\hypertarget{cand:48}{\textbf{48}}\quad {\boldmath$\mathrm{F}_{4,1}\times \mathrm{PSp}(10)_{1}$}\quad $c=\tfrac{142}{35}$\hfill{\tiny\color{gray}\texttt{B06-00027}}\\[1pt]
\hspace*{1.5em}\parbox[t]{\dimexpr\columnwidth-1.5em}{\raggedright algebra: \voaname{48}}\\[1pt]
\begin{tabular}{@{\hspace{1.5em}}r@{\hspace{0.8em}}c@{\hspace{0.8em}}l@{}}
$0$ & 1 & $1, 8, 57, 197, 688$ \\
$\tfrac{1}{7}$ & 1 & $1, 21, 113, 441, 1422$ \\
$\tfrac{11}{35}$ & 1 & $6, 62, 293, 1104, 3483$ \\
$\tfrac{3}{5}$ & 1 & $8, 43, 198, 689, 2125$ \\
$\tfrac{5}{7}$ & 1 & $13, 70, 321, 1090, 3323$ \\
$\tfrac{26}{35}$ & 1 & $14, 99, 421, 1471, 4419$ \\
\end{tabular}
\end{minipage}\par\vspace{2pt}
\noindent\begin{minipage}{\columnwidth}
\hypertarget{cand:49}{\textbf{49}}\quad {\boldmath$\mathrm{SU}(3)_{2}$}\quad $c=\tfrac{16}{5}$\hfill{\tiny\color{gray}\texttt{B06-00034}}\\[1pt]
\hspace*{1.5em}\parbox[t]{\dimexpr\columnwidth-1.5em}{\raggedright algebra: \voaname{49}}\\[1pt]
\begin{tabular}{@{\hspace{1.5em}}r@{\hspace{0.8em}}c@{\hspace{0.8em}}l@{}}
$0$ & 1 & $1, 8, 44, 128, 376$ \\
$\tfrac{4}{15}$ & 2 & $3, 24, 90, 288, 777$ \\
$\tfrac{3}{5}$ & 1 & $8, 37, 136, 404, 1072$ \\
$\tfrac{2}{3}$ & 2 & $6, 24, 93, 264, 708$ \\
\end{tabular}
\end{minipage}\par\vspace{2pt}
\noindent\begin{minipage}{\columnwidth}
\hypertarget{cand:50}{\textbf{50}}\quad {\boldmath$\mathrm{F}_{4,1}\times \mathrm{SU}(3)_{1}$}\quad $c=\tfrac{36}{5}$\hfill{\tiny\color{gray}\texttt{B06-00039}}\\[1pt]
\hspace*{1.5em}\parbox[t]{\dimexpr\columnwidth-1.5em}{\raggedright algebra: \voaname{50}}\\[1pt]
\begin{tabular}{@{\hspace{1.5em}}r@{\hspace{0.8em}}c@{\hspace{0.8em}}l@{}}
$0$ & 1 & $1, 60, 810, 5922, 32559$ \\
$\tfrac{1}{3}$ & 2 & $3, 165, 1626, 10782, 54609$ \\
$\tfrac{3}{5}$ & 1 & $26, 507, 4536, 27370, 132336$ \\
$\tfrac{14}{15}$ & 2 & $78, 1131, 8499, 47298, 215448$ \\
\end{tabular}
\end{minipage}\par\vspace{2pt}
\noindent\begin{minipage}{\columnwidth}
\hypertarget{cand:51}{\textbf{51}}\quad {\boldmath$\overline{\mathrm{SU}(3)_{2}}$}\quad $c=\tfrac{24}{5}$\hfill{\tiny\color{gray}\texttt{B06-00041}}\\[1pt]
\hspace*{1.5em}\parbox[t]{\dimexpr\columnwidth-1.5em}{\raggedright algebra: \voaname{51}}\\[1pt]
\begin{tabular}{@{\hspace{1.5em}}r@{\hspace{0.8em}}c@{\hspace{0.8em}}l@{}}
$0$ & 1 & $1, 22, 171, 760, 2926$ \\
$\tfrac{1}{3}$ & 2 & $3, 51, 279, 1233, 4368$ \\
$\tfrac{2}{5}$ & 1 & $7, 90, 510, 2174, 7668$ \\
$\tfrac{11}{15}$ & 2 & $21, 165, 852, 3354, 11388$ \\
\end{tabular}
\end{minipage}\par\vspace{2pt}
\noindent\begin{minipage}{\columnwidth}
\hypertarget{cand:52}{\textbf{52}}\quad {\boldmath$\mathrm{Sp}(10)_{1}$}\quad $c=\tfrac{55}{7}$\hfill{\tiny\color{gray}\texttt{B06-00054}}\\[1pt]
\hspace*{1.5em}\parbox[t]{\dimexpr\columnwidth-1.5em}{\raggedright algebra: \voaname{52}}\\[1pt]
\begin{tabular}{@{\hspace{1.5em}}r@{\hspace{0.8em}}c@{\hspace{0.8em}}l@{}}
$0$ & 1 & $1, 55, 880, 7315, 43835$ \\
$\tfrac{11}{28}$ & 1 & $10, 330, 3850, 27412, 150370$ \\
$\tfrac{5}{7}$ & 1 & $44, 990, 9350, 60500, 310970$ \\
$\tfrac{27}{28}$ & 1 & $110, 1838, 15290, 92840, 455620$ \\
$\tfrac{8}{7}$ & 1 & $165, 2211, 17280, 100155, 477565$ \\
$\tfrac{5}{4}$ & 1 & $132, 1540, 11770, 66110, 310750$ \\
\end{tabular}
\end{minipage}\par\vspace{2pt}
\noindent\begin{minipage}{\columnwidth}
\hypertarget{cand:53}{\textbf{53}}\quad {\boldmath$\mathrm{Sp}(10)_{1}$}\quad $c=\tfrac{55}{7}$\hfill{\tiny\color{gray}\texttt{B06-00054}}\\[1pt]
\hspace*{1.5em}\parbox[t]{\dimexpr\columnwidth-1.5em}{\raggedright algebra: \voaname{53}}\\[1pt]
\begin{tabular}{@{\hspace{1.5em}}r@{\hspace{0.8em}}c@{\hspace{0.8em}}l@{}}
$0$ & 1 & $1, 81, 1022, 7942, 46066$ \\
$\tfrac{1}{7}$ & 1 & $1, 136, 2021, 16417, 97020$ \\
$\tfrac{1}{4}$ & 1 & $2, 158, 1730, 12586, 69000$ \\
$\tfrac{11}{28}$ & 1 & $2, 268, 3508, 26090, 145898$ \\
$\tfrac{5}{7}$ & 1 & $55, 1055, 9610, 61449, 313934$ \\
$\tfrac{27}{28}$ & 1 & $110, 1890, 15550, 93908, 459052$ \\
\end{tabular}
\end{minipage}\par\vspace{2pt}
\noindent\begin{minipage}{\columnwidth}
\hypertarget{cand:54}{\textbf{54}}\quad {\boldmath$\mathrm{SU}(2)_{5}$}\quad $c=\tfrac{15}{7}$\hfill{\tiny\color{gray}\texttt{B06-00059}}\\[1pt]
\hspace*{1.5em}\parbox[t]{\dimexpr\columnwidth-1.5em}{\raggedright algebra: \voaname{54}}\\[1pt]
\begin{tabular}{@{\hspace{1.5em}}r@{\hspace{0.8em}}c@{\hspace{0.8em}}l@{}}
$0$ & 1 & $1, 3, 9, 22, 51$ \\
$\tfrac{3}{28}$ & 1 & $2, 6, 18, 44, 102$ \\
$\tfrac{2}{7}$ & 1 & $3, 9, 27, 66, 142$ \\
$\tfrac{15}{28}$ & 1 & $4, 12, 36, 78, 174$ \\
$\tfrac{6}{7}$ & 1 & $5, 15, 36, 83, 174$ \\
$\tfrac{5}{4}$ & 1 & $6, 10, 30, 60, 130$ \\
\end{tabular}
\end{minipage}\par\vspace{2pt}
\noindent\begin{minipage}{\columnwidth}
\hypertarget{cand:55}{\textbf{55}}\quad {\boldmath$\overline{\mathrm{SU}(2)_{5}}$}\quad $c=\tfrac{41}{7}$\hfill{\tiny\color{gray}\texttt{B06-00060}}\\[1pt]
\hspace*{1.5em}\parbox[t]{\dimexpr\columnwidth-1.5em}{\raggedright algebra: \voaname{55}}\\[1pt]
\begin{tabular}{@{\hspace{1.5em}}r@{\hspace{0.8em}}c@{\hspace{0.8em}}l@{}}
$0$ & 1 & $1, 35, 291, 1603, 7079$ \\
$\tfrac{1}{7}$ & 1 & $1, 66, 608, 3425, 15078$ \\
$\tfrac{13}{28}$ & 1 & $12, 212, 1424, 7236, 29552$ \\
$\tfrac{5}{7}$ & 1 & $31, 349, 2205, 10428, 41143$ \\
$\tfrac{3}{4}$ & 1 & $20, 172, 1092, 4936, 19424$ \\
$\tfrac{25}{28}$ & 1 & $32, 372, 2284, 10608, 41052$ \\
\end{tabular}
\end{minipage}\par\vspace{2pt}
\noindent\begin{minipage}{\columnwidth}
\hypertarget{cand:56}{\textbf{56}}\quad $c=8$\hfill{\tiny\color{gray}\texttt{B06-00068}}\\[1pt]
\hspace*{1.5em}\parbox[t]{\dimexpr\columnwidth-1.5em}{\raggedright algebra: \voaname{56}}\\[1pt]
\begin{tabular}{@{\hspace{1.5em}}r@{\hspace{0.8em}}c@{\hspace{0.8em}}l@{}}
$0$ & 1 & $1, 63, 974, 7920, 48109$ \\
$\tfrac{1}{5}$ & 1 & $1, 190, 2832, 22497, 132298$ \\
$\tfrac{1}{2}$ & 1 & $16, 576, 6304, 44416, 242480$ \\
$\tfrac{4}{5}$ & 1 & $57, 1159, 10526, 67888, 348404$ \\
$1$ & 1 & $71, 946, 7984, 47975, 237911$ \\
$1$ & 1 & $128, 2048, 17408, 106496, 528896$ \\
\end{tabular}
\end{minipage}\par\vspace{2pt}
\noindent\begin{minipage}{\columnwidth}
\hypertarget{cand:57}{\textbf{57}}\quad {\boldmath$\mathrm{G}_{2,1}\times \mathrm{Spin}(7)_{1}$}\quad $c=\tfrac{63}{10}$\hfill{\tiny\color{gray}\texttt{B06-00074}}\\[1pt]
\hspace*{1.5em}\parbox[t]{\dimexpr\columnwidth-1.5em}{\raggedright algebra: \voaname{57}}\\[1pt]
\begin{tabular}{@{\hspace{1.5em}}r@{\hspace{0.8em}}c@{\hspace{0.8em}}l@{}}
$0$ & 1 & $1, 35, 420, 2520, 12257$ \\
$\tfrac{2}{5}$ & 1 & $7, 181, 1421, 7931, 35042$ \\
$\tfrac{7}{16}$ & 1 & $8, 168, 1344, 7336, 32312$ \\
$\tfrac{1}{2}$ & 1 & $7, 140, 1057, 5741, 24899$ \\
$\tfrac{67}{80}$ & 1 & $56, 664, 4424, 21952, 90496$ \\
$\tfrac{9}{10}$ & 1 & $49, 532, 3486, 17031, 69607$ \\
\end{tabular}
\end{minipage}\par\vspace{2pt}
\noindent\begin{minipage}{\columnwidth}
\hypertarget{cand:58}{\textbf{58}}\quad {\boldmath$\mathrm{F}_{4,1}\times \mathrm{E}_{8,2}$}\quad $c=\tfrac{47}{10}$\hfill{\tiny\color{gray}\texttt{B06-00077}}\\[1pt]
\hspace*{1.5em}\parbox[t]{\dimexpr\columnwidth-1.5em}{\raggedright algebra: \voaname{58}}\\[1pt]
\begin{tabular}{@{\hspace{1.5em}}r@{\hspace{0.8em}}c@{\hspace{0.8em}}l@{}}
$0$ & 1 & $1, 28, 143, 669, 2341$ \\
$\tfrac{1}{10}$ & 1 & $1, 37, 235, 1100, 4026$ \\
$\tfrac{1}{2}$ & 1 & $8, 65, 325, 1260, 4280$ \\
$\tfrac{43}{80}$ & 1 & $16, 144, 736, 2928, 9952$ \\
$\tfrac{3}{5}$ & 1 & $9, 101, 524, 2152, 7321$ \\
$\tfrac{15}{16}$ & 1 & $16, 144, 720, 2784, 9232$ \\
\end{tabular}
\end{minipage}\par\vspace{2pt}
\noindent\begin{minipage}{\columnwidth}
\hypertarget{cand:59}{\textbf{59}}\quad {\boldmath$\mathrm{G}_{2,1}\times \mathrm{Spin}(9)_{1}$}\quad $c=\tfrac{73}{10}$\hfill{\tiny\color{gray}\texttt{B06-00078}}\\[1pt]
\hspace*{1.5em}\parbox[t]{\dimexpr\columnwidth-1.5em}{\raggedright algebra: \voaname{59}}\\[1pt]
\begin{tabular}{@{\hspace{1.5em}}r@{\hspace{0.8em}}c@{\hspace{0.8em}}l@{}}
$0$ & 1 & $1, 50, 753, 5507, 30839$ \\
$\tfrac{2}{5}$ & 1 & $7, 286, 2792, 18343, 93081$ \\
$\tfrac{1}{2}$ & 1 & $9, 219, 2139, 13419, 67087$ \\
$\tfrac{9}{16}$ & 1 & $16, 368, 3408, 21152, 104192$ \\
$\tfrac{9}{10}$ & 1 & $63, 957, 7446, 42360, 196483$ \\
$\tfrac{77}{80}$ & 1 & $112, 1552, 11840, 66256, 304320$ \\
\end{tabular}
\end{minipage}\par\vspace{2pt}
\noindent\begin{minipage}{\columnwidth}
\hypertarget{cand:60}{\textbf{60}}\quad {\boldmath$\mathrm{F}_{4,1}\times \mathrm{Spin}(17)_{1}$}\quad $c=\tfrac{57}{10}$\hfill{\tiny\color{gray}\texttt{B06-00081}}\\[1pt]
\hspace*{1.5em}\parbox[t]{\dimexpr\columnwidth-1.5em}{\raggedright algebra: \voaname{60}}\\[1pt]
\begin{tabular}{@{\hspace{1.5em}}r@{\hspace{0.8em}}c@{\hspace{0.8em}}l@{}}
$0$ & 1 & $1, 45, 321, 1741, 7209$ \\
$\tfrac{1}{10}$ & 1 & $1, 56, 496, 2774, 12070$ \\
$\tfrac{1}{2}$ & 1 & $10, 131, 768, 3627, 14009$ \\
$\tfrac{3}{5}$ & 1 & $11, 186, 1209, 5949, 23581$ \\
$\tfrac{53}{80}$ & 1 & $32, 352, 2144, 9856, 38048$ \\
$\tfrac{17}{16}$ & 1 & $32, 352, 2112, 9504, 35936$ \\
\end{tabular}
\end{minipage}\par\vspace{2pt}
\noindent\begin{minipage}{\columnwidth}
\hypertarget{cand:61}{\textbf{61}}\quad {\boldmath$\mathrm{F}_{4,1}\times \mathrm{Spin}(17)_{1}$}\quad $c=\tfrac{57}{10}$\hfill{\tiny\color{gray}\texttt{B06-00081}}\\[1pt]
\hspace*{1.5em}\parbox[t]{\dimexpr\columnwidth-1.5em}{\raggedright algebra: \voaname{61}}\\[1pt]
\begin{tabular}{@{\hspace{1.5em}}r@{\hspace{0.8em}}c@{\hspace{0.8em}}l@{}}
$0$ & 1 & $1, 52, 378, 2029, 8283$ \\
$\tfrac{1}{16}$ & 1 & $1, 53, 430, 2407, 10311$ \\
$\tfrac{1}{2}$ & 1 & $1, 53, 430, 2406, 10259$ \\
$\tfrac{3}{5}$ & 1 & $26, 299, 1728, 7800, 29353$ \\
$\tfrac{53}{80}$ & 1 & $26, 325, 2027, 9528, 37127$ \\
$\tfrac{11}{10}$ & 1 & $26, 325, 2027, 9502, 36828$ \\
\end{tabular}
\end{minipage}\par\vspace{2pt}
\noindent\begin{minipage}{\columnwidth}
\hypertarget{cand:62}{\textbf{62}}\quad {\boldmath$\mathrm{G}_{2,1}\times \mathrm{Spin}(17)_{1}$}\quad $c=\tfrac{33}{10}$\hfill{\tiny\color{gray}\texttt{B06-00094}}\\[1pt]
\hspace*{1.5em}\parbox[t]{\dimexpr\columnwidth-1.5em}{\raggedright algebra: \voaname{62}}\\[1pt]
\begin{tabular}{@{\hspace{1.5em}}r@{\hspace{0.8em}}c@{\hspace{0.8em}}l@{}}
$0$ & 1 & $1, 14, 43, 155, 408$ \\
$\tfrac{1}{16}$ & 1 & $1, 15, 57, 198, 562$ \\
$\tfrac{2}{5}$ & 1 & $7, 34, 126, 363, 986$ \\
$\tfrac{37}{80}$ & 1 & $7, 41, 160, 489, 1342$ \\
$\tfrac{1}{2}$ & 1 & $1, 15, 57, 197, 548$ \\
$\tfrac{9}{10}$ & 1 & $7, 41, 160, 482, 1308$ \\
\end{tabular}
\end{minipage}\par\vspace{2pt}
\noindent\begin{minipage}{\columnwidth}
\hypertarget{cand:63}{\textbf{63}}\quad {\boldmath$\mathrm{F}_{4,1}\times \mathrm{Spin}(9)_{1}$}\quad $c=\tfrac{17}{10}$\hfill{\tiny\color{gray}\texttt{B06-00097}}\\[1pt]
\hspace*{1.5em}\parbox[t]{\dimexpr\columnwidth-1.5em}{\raggedright algebra: \voaname{63}}\\[1pt]
\begin{tabular}{@{\hspace{1.5em}}r@{\hspace{0.8em}}c@{\hspace{0.8em}}l@{}}
$0$ & 1 & $1, 1, 7, 11, 26$ \\
$\tfrac{1}{10}$ & 1 & $1, 4, 10, 22, 41$ \\
$\tfrac{13}{80}$ & 1 & $2, 6, 14, 32, 62$ \\
$\tfrac{1}{2}$ & 1 & $2, 3, 8, 17, 35$ \\
$\tfrac{9}{16}$ & 1 & $2, 6, 12, 26, 50$ \\
$\tfrac{3}{5}$ & 1 & $3, 6, 15, 29, 60$ \\
\end{tabular}
\end{minipage}\par\vspace{2pt}
\noindent\begin{minipage}{\columnwidth}
\hypertarget{cand:64}{\textbf{64}}\quad {\boldmath$\mathrm{E}_{7,2}$}\quad $c=\tfrac{53}{10}$\hfill{\tiny\color{gray}\texttt{B06-00102}}\\[1pt]
\hspace*{1.5em}\parbox[t]{\dimexpr\columnwidth-1.5em}{\raggedright algebra: \voaname{64}}\\[1pt]
\begin{tabular}{@{\hspace{1.5em}}r@{\hspace{0.8em}}c@{\hspace{0.8em}}l@{}}
$0$ & 1 & $1, 24, 212, 1065, 4405$ \\
$\tfrac{5}{16}$ & 1 & $4, 76, 508, 2400, 9340$ \\
$\tfrac{2}{5}$ & 1 & $7, 104, 669, 3127, 11934$ \\
$\tfrac{1}{2}$ & 1 & $5, 85, 476, 2244, 8337$ \\
$\tfrac{57}{80}$ & 1 & $28, 276, 1576, 6828, 24956$ \\
$\tfrac{9}{10}$ & 1 & $35, 275, 1497, 6209, 22214$ \\
\end{tabular}
\end{minipage}\par\vspace{2pt}
\noindent\begin{minipage}{\columnwidth}
\hypertarget{cand:65}{\textbf{65}}\quad {\boldmath$\mathrm{F}_{4,1}\times \mathrm{Spin}(13)_{1}$}\quad $c=\tfrac{37}{10}$\hfill{\tiny\color{gray}\texttt{B06-00105}}\\[1pt]
\hspace*{1.5em}\parbox[t]{\dimexpr\columnwidth-1.5em}{\raggedright algebra: \voaname{65}}\\[1pt]
\begin{tabular}{@{\hspace{1.5em}}r@{\hspace{0.8em}}c@{\hspace{0.8em}}l@{}}
$0$ & 1 & $1, 15, 58, 220, 661$ \\
$\tfrac{1}{10}$ & 1 & $1, 22, 99, 380, 1151$ \\
$\tfrac{33}{80}$ & 1 & $8, 56, 232, 784, 2304$ \\
$\tfrac{1}{2}$ & 1 & $6, 27, 124, 376, 1123$ \\
$\tfrac{3}{5}$ & 1 & $7, 48, 202, 671, 1937$ \\
$\tfrac{13}{16}$ & 1 & $8, 56, 224, 728, 2080$ \\
\end{tabular}
\end{minipage}\par\vspace{2pt}
\noindent\begin{minipage}{\columnwidth}
\hypertarget{cand:66}{\textbf{66}}\quad {\boldmath$\mathrm{F}_{4,1}\times \mathrm{SU}(2)_{2}$}\quad $c=\tfrac{67}{10}$\hfill{\tiny\color{gray}\texttt{B06-00117}}\\[1pt]
\hspace*{1.5em}\parbox[t]{\dimexpr\columnwidth-1.5em}{\raggedright algebra: \voaname{66}}\\[1pt]
\begin{tabular}{@{\hspace{1.5em}}r@{\hspace{0.8em}}c@{\hspace{0.8em}}l@{}}
$0$ & 1 & $1, 55, 542, 3590, 17983$ \\
$\tfrac{3}{16}$ & 1 & $2, 110, 1078, 6864, 33484$ \\
$\tfrac{1}{2}$ & 1 & $3, 160, 1351, 8081, 37119$ \\
$\tfrac{3}{5}$ & 1 & $26, 377, 2833, 15662, 70308$ \\
$\tfrac{63}{80}$ & 1 & $52, 754, 5510, 29426, 128896$ \\
$\tfrac{11}{10}$ & 1 & $78, 1001, 6614, 33367, 139621$ \\
\end{tabular}
\end{minipage}\par\vspace{2pt}
\noindent\begin{minipage}{\columnwidth}
\hypertarget{cand:67}{\textbf{67}}\quad {\boldmath$\mathrm{F}_{4,1}\times \mathrm{SU}(2)_{2}$}\quad $c=\tfrac{67}{10}$\hfill{\tiny\color{gray}\texttt{B06-00117}}\\[1pt]
\hspace*{1.5em}\parbox[t]{\dimexpr\columnwidth-1.5em}{\raggedright algebra: \voaname{67}}\\[1pt]
\begin{tabular}{@{\hspace{1.5em}}r@{\hspace{0.8em}}c@{\hspace{0.8em}}l@{}}
$0$ & 1 & $1, 66, 652, 4085, 19842$ \\
$\tfrac{1}{10}$ & 1 & $1, 79, 950, 6333, 32243$ \\
$\tfrac{1}{2}$ & 1 & $12, 233, 1675, 9279, 40919$ \\
$\tfrac{3}{5}$ & 1 & $13, 311, 2547, 14727, 67415$ \\
$\tfrac{63}{80}$ & 1 & $64, 832, 5888, 30784, 133184$ \\
$\tfrac{19}{16}$ & 1 & $64, 832, 5824, 29952, 127360$ \\
\end{tabular}
\end{minipage}\par\vspace{2pt}
\noindent\begin{minipage}{\columnwidth}
\hypertarget{cand:68}{\textbf{68}}\quad {\boldmath$\mathrm{F}_{4,1}\times \mathrm{Spin}(5)_{1}$}\quad $c=\tfrac{77}{10}$\hfill{\tiny\color{gray}\texttt{B06-00121}}\\[1pt]
\hspace*{1.5em}\parbox[t]{\dimexpr\columnwidth-1.5em}{\raggedright algebra: \voaname{68}}\\[1pt]
\begin{tabular}{@{\hspace{1.5em}}r@{\hspace{0.8em}}c@{\hspace{0.8em}}l@{}}
$0$ & 1 & $1, 62, 927, 7391, 43547$ \\
$\tfrac{5}{16}$ & 1 & $4, 228, 2608, 18724, 102248$ \\
$\tfrac{1}{2}$ & 1 & $5, 275, 2721, 18577, 97087$ \\
$\tfrac{3}{5}$ & 1 & $26, 559, 5472, 35675, 183855$ \\
$\tfrac{73}{80}$ & 1 & $104, 1716, 14348, 86040, 418540$ \\
$\tfrac{11}{10}$ & 1 & $130, 1885, 14451, 83029, 390997$ \\
\end{tabular}
\end{minipage}\par\vspace{2pt}
\noindent\begin{minipage}{\columnwidth}
\hypertarget{cand:69}{\textbf{69}}\quad {\boldmath$\mathrm{F}_{4,1}\times \mathrm{Spin}(5)_{1}$}\quad $c=\tfrac{77}{10}$\hfill{\tiny\color{gray}\texttt{B06-00121}}\\[1pt]
\hspace*{1.5em}\parbox[t]{\dimexpr\columnwidth-1.5em}{\raggedright algebra: \voaname{69}}\\[1pt]
\begin{tabular}{@{\hspace{1.5em}}r@{\hspace{0.8em}}c@{\hspace{0.8em}}l@{}}
$0$ & 1 & $1, 91, 1212, 8870, 49786$ \\
$\tfrac{1}{10}$ & 1 & $1, 106, 1681, 13372, 78650$ \\
$\tfrac{1}{2}$ & 1 & $14, 379, 3396, 21690, 109041$ \\
$\tfrac{3}{5}$ & 1 & $15, 484, 4972, 33471, 175440$ \\
$\tfrac{73}{80}$ & 1 & $128, 1920, 15488, 90880, 435968$ \\
$\tfrac{21}{16}$ & 1 & $128, 1920, 15360, 88960, 420608$ \\
\end{tabular}
\end{minipage}\par\vspace{2pt}
\noindent\begin{minipage}{\columnwidth}
\hypertarget{cand:70}{\textbf{70}}\quad {\boldmath$\mathrm{G}_{2,1}\times \mathrm{SU}(2)_{2}$}\quad $c=\tfrac{43}{10}$\hfill{\tiny\color{gray}\texttt{B06-00130}}\\[1pt]
\hspace*{1.5em}\parbox[t]{\dimexpr\columnwidth-1.5em}{\raggedright algebra: \voaname{70}}\\[1pt]
\begin{tabular}{@{\hspace{1.5em}}r@{\hspace{0.8em}}c@{\hspace{0.8em}}l@{}}
$0$ & 1 & $1, 17, 93, 407, 1388$ \\
$\tfrac{3}{16}$ & 1 & $2, 34, 180, 726, 2456$ \\
$\tfrac{2}{5}$ & 1 & $7, 55, 284, 1090, 3576$ \\
$\tfrac{1}{2}$ & 1 & $3, 46, 194, 777, 2451$ \\
$\tfrac{47}{80}$ & 1 & $14, 110, 526, 1948, 6218$ \\
$\tfrac{9}{10}$ & 1 & $21, 130, 577, 1997, 6188$ \\
\end{tabular}
\end{minipage}\par\vspace{2pt}
\noindent\begin{minipage}{\columnwidth}
\hypertarget{cand:71}{\textbf{71}}\quad {\boldmath$\overline{\mathrm{E}_{7,2}}$}\quad $c=\tfrac{27}{10}$\hfill{\tiny\color{gray}\texttt{B06-00133}}\\[1pt]
\hspace*{1.5em}\parbox[t]{\dimexpr\columnwidth-1.5em}{\raggedright algebra: \voaname{71}}\\[1pt]
\begin{tabular}{@{\hspace{1.5em}}r@{\hspace{0.8em}}c@{\hspace{0.8em}}l@{}}
$0$ & 1 & $1, 6, 22, 57, 153$ \\
$\tfrac{1}{10}$ & 1 & $1, 11, 36, 107, 262$ \\
$\tfrac{23}{80}$ & 1 & $4, 20, 64, 180, 444$ \\
$\tfrac{1}{2}$ & 1 & $4, 9, 39, 93, 237$ \\
$\tfrac{3}{5}$ & 1 & $5, 19, 65, 169, 408$ \\
$\tfrac{11}{16}$ & 1 & $4, 20, 60, 160, 384$ \\
\end{tabular}
\end{minipage}\par\vspace{2pt}
\noindent\begin{minipage}{\columnwidth}
\hypertarget{cand:72}{\textbf{72}}\quad {\boldmath$\mathrm{U}(1)\,[\mathbb Z_{6}]$}\quad $c=5$\hfill{\tiny\color{gray}\texttt{B06-00138}}\\[1pt]
\hspace*{1.5em}\parbox[t]{\dimexpr\columnwidth-1.5em}{\raggedright algebra: \voaname{72}}\\[1pt]
\begin{tabular}{@{\hspace{1.5em}}r@{\hspace{0.8em}}c@{\hspace{0.8em}}l@{}}
$0$ & 1 & $1, 35, 260, 1255, 4910$ \\
$\tfrac{5}{12}$ & 2 & $6, 90, 510, 2280, 8250$ \\
$\tfrac{2}{3}$ & 2 & $15, 141, 765, 3180, 11190$ \\
$\tfrac{3}{4}$ & 1 & $20, 160, 880, 3532, 12380$ \\
\end{tabular}
\end{minipage}\par\vspace{2pt}
\noindent\begin{minipage}{\columnwidth}
\hypertarget{cand:73}{\textbf{73}}\quad {\boldmath$\mathrm{U}(1)\,[\mathbb Z_{6}]$}\quad $c=7$\hfill{\tiny\color{gray}\texttt{B06-00140}}\\[1pt]
\hspace*{1.5em}\parbox[t]{\dimexpr\columnwidth-1.5em}{\raggedright algebra: \voaname{73}}\\[1pt]
\begin{tabular}{@{\hspace{1.5em}}r@{\hspace{0.8em}}c@{\hspace{0.8em}}l@{}}
$0$ & 1 & $1, 81, 967, 6888, 36538$ \\
$\tfrac{1}{4}$ & 1 & $2, 158, 1620, 10698, 53610$ \\
$\tfrac{2}{3}$ & 2 & $27, 459, 3726, 21465, 99765$ \\
$\tfrac{11}{12}$ & 2 & $54, 810, 5886, 32076, 142722$ \\
\end{tabular}
\end{minipage}\par\vspace{2pt}
\noindent\begin{minipage}{\columnwidth}
\hypertarget{cand:74}{\textbf{74}}\quad {\boldmath$\mathrm{U}(1)\,[\mathbb Z_{6}]$}\quad $c=3$\hfill{\tiny\color{gray}\texttt{B06-00141}}\\[1pt]
\hspace*{1.5em}\parbox[t]{\dimexpr\columnwidth-1.5em}{\raggedright algebra: \voaname{74}}\\[1pt]
\begin{tabular}{@{\hspace{1.5em}}r@{\hspace{0.8em}}c@{\hspace{0.8em}}l@{}}
$0$ & 1 & $1, 11, 45, 136, 373$ \\
$\tfrac{1}{4}$ & 1 & $2, 18, 56, 182, 468$ \\
$\tfrac{1}{3}$ & 2 & $3, 18, 66, 195, 507$ \\
$\tfrac{7}{12}$ & 2 & $6, 24, 90, 246, 642$ \\
\end{tabular}
\end{minipage}\par\vspace{2pt}
\noindent\begin{minipage}{\columnwidth}
\hypertarget{cand:75}{\textbf{75}}\quad $c=\tfrac{58}{13}$\hfill{\tiny\color{gray}\texttt{B06-00148}}\\[1pt]
\hspace*{1.5em}\parbox[t]{\dimexpr\columnwidth-1.5em}{\raggedright algebra: \voaname{75}}\\[1pt]
\begin{tabular}{@{\hspace{1.5em}}r@{\hspace{0.8em}}c@{\hspace{0.8em}}l@{}}
$0$ & 1 & $1, 21, 85, 352, 1102$ \\
$\tfrac{1}{13}$ & 1 & $1, 37, 228, 1042, 3700$ \\
$\tfrac{6}{13}$ & 1 & $9, 86, 410, 1595, 5225$ \\
$\tfrac{7}{13}$ & 1 & $15, 114, 549, 2031, 6612$ \\
$\tfrac{9}{13}$ & 1 & $7, 57, 289, 1096, 3583$ \\
$\tfrac{11}{13}$ & 1 & $9, 93, 452, 1769, 5751$ \\
\end{tabular}
\end{minipage}\par\vspace{2pt}
\noindent\begin{minipage}{\columnwidth}
\hypertarget{cand:76}{\textbf{76}}\quad $c=\tfrac{46}{13}$\hfill{\tiny\color{gray}\texttt{B06-00151}}\\[1pt]
\hspace*{1.5em}\parbox[t]{\dimexpr\columnwidth-1.5em}{\raggedright algebra: \voaname{76}}\\[1pt]
\begin{tabular}{@{\hspace{1.5em}}r@{\hspace{0.8em}}c@{\hspace{0.8em}}l@{}}
$0$ & 1 & $1, 6, 22, 92, 255$ \\
$\tfrac{2}{13}$ & 1 & $3, 18, 86, 284, 861$ \\
$\tfrac{4}{13}$ & 1 & $4, 16, 71, 242, 703$ \\
$\tfrac{6}{13}$ & 1 & $5, 46, 174, 580, 1639$ \\
$\tfrac{7}{13}$ & 1 & $8, 41, 174, 550, 1564$ \\
$\tfrac{12}{13}$ & 1 & $19, 90, 334, 1004, 2737$ \\
\end{tabular}
\end{minipage}\par\vspace{2pt}
\noindent\begin{minipage}{\columnwidth}
\hypertarget{cand:77}{\textbf{77}}\quad {\boldmath$\mathrm{G}_{2,3}$}\quad $c=6$\hfill{\tiny\color{gray}\texttt{B06-00157}}\\[1pt]
\hspace*{1.5em}\parbox[t]{\dimexpr\columnwidth-1.5em}{\raggedright algebra: \voaname{77}}\\[1pt]
\begin{tabular}{@{\hspace{1.5em}}r@{\hspace{0.8em}}c@{\hspace{0.8em}}l@{}}
$0$ & 1 & $1, 14, 119, 770, 3417$ \\
$\tfrac{2}{7}$ & 1 & $7, 98, 833, 4494, 19537$ \\
$\tfrac{4}{7}$ & 1 & $14, 196, 1393, 6958, 28826$ \\
$\tfrac{2}{3}$ & 1 & $27, 378, 2484, 12312, 49896$ \\
$1$ & 1 & $64, 610, 3612, 16500, 63896$ \\
$\tfrac{8}{7}$ & 1 & $77, 630, 3605, 15974, 60711$ \\
\end{tabular}
\end{minipage}\par\vspace{2pt}
\noindent\begin{minipage}{\columnwidth}
\hypertarget{cand:78}{\textbf{78}}\quad {\boldmath$\mathrm{G}_{2,3}$}\quad $c=6$\hfill{\tiny\color{gray}\texttt{B06-00157}}\\[1pt]
\hspace*{1.5em}\parbox[t]{\dimexpr\columnwidth-1.5em}{\raggedright algebra: \voaname{78}}\\[1pt]
\begin{tabular}{@{\hspace{1.5em}}r@{\hspace{0.8em}}c@{\hspace{0.8em}}l@{}}
$0$ & 1 & $1, 28, 161, 896, 3725$ \\
$\tfrac{1}{7}$ & 1 & $2, 83, 648, 3675, 16124$ \\
$\tfrac{2}{7}$ & 1 & $1, 80, 757, 4296, 19033$ \\
$\tfrac{4}{7}$ & 1 & $24, 244, 1537, 7340, 29732$ \\
$\tfrac{2}{3}$ & 1 & $27, 378, 2484, 12312, 49896$ \\
$1$ & 1 & $50, 568, 3486, 16192, 63182$ \\
\end{tabular}
\end{minipage}\par\vspace{2pt}
\noindent\begin{minipage}{\columnwidth}
\hypertarget{cand:79}{\textbf{79}}\quad {\boldmath$\mathrm{SU}(2)_{1}\times \mathrm{Spin}(11)_{1}$}\quad $c=\tfrac{13}{2}$\hfill{\tiny\color{gray}\texttt{B06-00161}}\\[1pt]
\hspace*{1.5em}\parbox[t]{\dimexpr\columnwidth-1.5em}{\raggedright algebra: \voaname{79}}\\[1pt]
\begin{tabular}{@{\hspace{1.5em}}r@{\hspace{0.8em}}c@{\hspace{0.8em}}l@{}}
$0$ & 1 & $1, 58, 620, 4033, 19890$ \\
$\tfrac{1}{4}$ & 1 & $2, 112, 1018, 6146, 28724$ \\
$\tfrac{1}{2}$ & 1 & $11, 209, 1650, 9196, 41184$ \\
$\tfrac{11}{16}$ & 1 & $32, 448, 3296, 17472, 75744$ \\
$\tfrac{3}{4}$ & 1 & $22, 374, 2574, 13662, 58300$ \\
$\tfrac{15}{16}$ & 1 & $64, 768, 5120, 25600, 106752$ \\
\end{tabular}
\end{minipage}\par\vspace{2pt}
\noindent\begin{minipage}{\columnwidth}
\hypertarget{cand:80}{\textbf{80}}\quad {\boldmath$\mathrm{E}_{7,1}\times \mathrm{Spin}(13)_{1}$}\quad $c=\tfrac{11}{2}$\hfill{\tiny\color{gray}\texttt{B06-00162}}\\[1pt]
\hspace*{1.5em}\parbox[t]{\dimexpr\columnwidth-1.5em}{\raggedright algebra: \voaname{80}}\\[1pt]
\begin{tabular}{@{\hspace{1.5em}}r@{\hspace{0.8em}}c@{\hspace{0.8em}}l@{}}
$0$ & 1 & $1, 39, 319, 1729, 7321$ \\
$\tfrac{1}{4}$ & 1 & $2, 74, 492, 2552, 10172$ \\
$\tfrac{1}{2}$ & 1 & $9, 120, 774, 3639, 14146$ \\
$\tfrac{9}{16}$ & 1 & $16, 192, 1216, 5632, 21664$ \\
$\tfrac{3}{4}$ & 1 & $18, 204, 1158, 5202, 19400$ \\
$\tfrac{13}{16}$ & 1 & $32, 320, 1824, 8000, 29696$ \\
\end{tabular}%
\end{minipage}\par\vspace{2pt}
\noindent\begin{minipage}{\columnwidth}
\hypertarget{cand:550A}{}\hypertarget{cand:550B}{}\hypertarget{cand:550}{\textbf{550}}\quad {\boldmath$\mathrm{F}_{4,1}\times \overline{\mathrm{G}_{2,3}}$}\quad $c=\tfrac{36}{5}$\hfill{\tiny\color{gray}\texttt{B12-01020}}\\[1pt]
\hspace*{1.5em}\parbox[t]{\dimexpr\columnwidth-1.5em}{\raggedright algebra 550A: \voaname{550A}, currents $A_{1,1}\otimes A_{1,7}\otimes A_{1,8}$\\ algebra 550B: \voaname{550B}, currents $A_{1,1}\otimes A_{1,1}\otimes A_{1,14}$}\\[1pt]

\end{minipage}\par\vspace{2pt}
\end{multicols*}
\endgroup

\section{The VOA Identified with Each Candidate}\label{app:identifications}

This appendix answers two questions for each of the $574$ candidates of Section~\ref{sec:standard}: which VOA realizes it, and on which hypotheses the identification rests. The twelve exotic candidates are not in the table. Nine of them are listed in Table~\ref{tab:exotic}, and \Nos~\nr{341}, \nr{359} and \nr{360} are treated in Sections~\ref{sec:ex-343} and~\ref{sec:ex-pair}. The columns have the following meaning.
\begin{itemize}[itemsep=2pt,topsep=4pt]
	\item \emph{\No, Datum, $c$.} The number of the candidate, the identifier of its modular datum in the Anyon Atlas \cite{AnyonAtlas}, and the central charge.
	\item \emph{Family.} The kind of construction: S for tensor products, extensions and gluings (Section~\ref{sec:tensor}), L for fixed points of lattice VOAs (Section~\ref{sec:fixed}), C for commutants (Section~\ref{sec:commutants}), O for inner orbifolds and special constructions (Sections~\ref{sec:inner} and~\ref{sec:special}), and M for the tensor product of an affine VOA with a VOA of another family. The extensions \Nos~\nr{504}, \nr{511}, \nr{513} and \nr{520} belong to S and are constructed in Section~\ref{sec:commutants}.
	\item \emph{VOA.} The name as in Appendix~\ref{app:candidates}, with the symbols of Table~\ref{tab:names}. Two names joined by $\approx$ describe two constructions of the same VOA, and we use the first one. A note follows if the name leaves out a choice, or if it helps to recognize the construction. The Gram matrices of the lattices $\Lambda_n$ are given in \eqref{eq:grams}.
	\item \emph{Hypotheses.} The numbers of the hypotheses that the identification uses. Hypothesis~\ref{hyp:atlas} says that the list of modular data is complete, and Hypothesis~\ref{hyp:commutant} that certain commutants are $C_2$-cofinite. If the column is empty, no hypothesis is needed.
\end{itemize}

{\scriptsize\setlength{\tabcolsep}{3pt}

}

\section{Details of the Exclusions}\label{app:exclusions}

This appendix contains the parts of the proof of Proposition~\ref{prop:excluded} that are done by computer: how the numerical errors are controlled, how the searches for the fourth moments and for the characters of a commutant are organized, and which Lie algebras are treated by which test. {The code for these exclusion tests is in \href{https://github.com/YPWang0818/rcft-landscape-provenance}{\texttt{rcft-landscape-provenance}}. The separate repository \href{https://github.com/YPWang0818/rcft-landscape-classify}{\texttt{rcft-landscape-classify}} contains the programs for the character enumeration and tests of Part~I.}

\subsection{Modular Functions with Error Bounds}\label{app:errors}

All computations use the same method to obtain the coefficients of a vector $F$ of functions with a given modular transformation law. It applies to character vectors, to the functions $F_2$ and $F_4$ of \eqref{eq:F4}, to the $X_{i,\lambda}$ of \eqref{eq:branching}, and to the forms $g_{i,\lambda}$. We cut every $q$-series after a fixed order. At points with $\operatorname{Im}\tau=\frac12$, the transformation law under $\tau\mapsto-1/\tau$ gives linear equations for the coefficients that are kept, up to the terms that are neglected. These terms can be bounded although $F$ is unknown. Let $B$ be the maximum of $|F|$ on the line $\operatorname{Im}\tau=\frac14$. Every coefficient of $q^e$ in $F$ is at most $B\,\e^{\pi e/2}$. The map $\tau\mapsto-1/\tau$ sends the points of this line with $|\operatorname{Re}\tau|\le\frac12$ to points with $\operatorname{Im}\tau\ge\frac45$, where the neglected terms add up to a small multiple of $B$. The transformation law thus bounds $B$, and with it the neglected terms, by the coefficients that are kept.

We solve the linear equations in ball arithmetic, in which every number carries a rigorous error bound. The solution expresses all coefficients that are kept as linear functions of a few of them, with proved errors. In particular it proves that these few coefficients determine the others.

\subsection{Search for the Fourth Moments}\label{app:moments}

For $F_2$ and $F_4$ the linear functions of Appendix~\ref{app:errors} look rational. We replace them by the rational numbers that we recognize, and the following observation makes the result exact.

\begin{lem}\label{lem:integral}
Let $s$ be a coefficient of $P_2$ or $P_4$ in \eqref{eq:F4}, and let $s'$ be the value computed for it from the chosen coefficients $f_1,\dots,f_d$ with the recognized rational numbers. Let $\varepsilon_t$ bound the error of the number that multiplies $f_t$. If $s'$ has a denominator that divides $N$, and $\sum_t|f_t|\,\varepsilon_t<\frac1N$, then $s=s'$.
\end{lem}
\noindent\emph{Proof.} The charges under $J$ are integers, so $s$ is an integer and $s-s'$ is a multiple of $\frac1N$. Its absolute value is smaller than $\frac1N$, so it vanishes.\qed

\noindent The unitarity bounds on the highest weights bound the numbers $f_t$. For the three modular data concerned, \atlasid{B12-00200}, \atlasid{B12-00071} and \atlasid{B12-00282}, we find $N\sum_t|f_t|\,\varepsilon_t<0.05$ for the first ten coefficients of every component. These coefficients of $P_2$ and $P_4$ are therefore known linear functions of finitely many rational parameters, up to constants. The search fixes the parameters step by step. It takes the coefficient with the fewest possible values, tries each of them, and compares every coefficient that becomes fixed with the representations of the affine algebra $A_{1,k}$. When too many values are possible, the unitarity bounds are used as linear inequalities, and an exact dual vector proves that they have no solution.

\subsection{Search for the Characters of a Commutant}\label{app:residue}

The number of modular forms $g_{i,\lambda}$ of weight two follows from a dimension formula \cite{Bantay:2013}. In every case the method of Appendix~\ref{app:errors} finds as many free coefficients as this dimension, so all forms are found and each gives a valid equation. We solve the equations for as many of the unknown coefficients of $X$ as possible and let the others run through all integers that the bounds allow. For every solution in integers within the bounds, the further coefficients of $X$ are enclosed in small intervals. The solution is discarded if one of these intervals contains no non-negative integer, if an interval for one of the coefficients that we started from does not contain it, or if a coefficient of a character $\chi_i$ in \eqref{eq:branching} lies outside the interval computed for it. Table~\ref{tab:residue} lists the numbers of equations and of solutions. No solution passes.

\begin{table}[p]\centering\small\setlength{\tabcolsep}{5pt}
\begin{tabular}{@{}l l l@{}}\toprule
Candidate & Possible Lie Algebra $V_1$ & Refuted Summand \\\midrule
\nr{393} & $A_{1,8}\oplus\mathfrak u(1)^4$,\; $A_{1,8}^{\oplus2}\oplus\mathfrak u(1)$ & $A_{1,8}$ \\
\nr{395} & $A_{1,6}^{\oplus3}$ & $A_{1,6}$ \\
 & $A_{2,5}\oplus\mathfrak u(1)$ & $A_{2,5}$ \\
\nr{367} & $A_{2,2}\oplus B_{2,1}\oplus\mathfrak u(1)$,\; $A_{1,2}\oplus A_{2,1}\oplus A_{2,2}$ & $A_{2,2}$ \\
 & $A_{2,1}\oplus B_{2,2}\oplus\mathfrak u(1)$ & $B_{2,2}$ \\
 & $A_{1,6}\oplus A_{3,1}\oplus\mathfrak u(1)$,\; $A_{1,6}\oplus A_{2,1}^{\oplus2}$ & $A_{1,6}$ \\
 & $A_{1,5}\oplus A_{3,1}\oplus\mathfrak u(1)$,\; $A_{1,5}\oplus G_{2,1}\oplus\mathfrak u(1)^2$,\; $A_{1,5}\oplus A_{2,1}^{\oplus2}$ & $A_{1,5}$ \\
\nr{402} & $A_{2,2}^{\oplus2}$,\; $A_{1,1}^{\oplus2}\oplus A_{2,2}\oplus\mathfrak u(1)^2$ & $A_{2,2}$ \\
 & $A_{1,1}\oplus B_{2,2}\oplus\mathfrak u(1)^3$,\; $A_{1,1}^{\oplus2}\oplus B_{2,2}$ & $B_{2,2}$ \\\midrule
\nr{199} & $A_{2,1}\oplus\mathfrak u(1)^3$ & $A_{2,1}$ \\
 & $B_{2,1}\oplus\mathfrak u(1)$ & $B_{2,1}$ \\
\nr{220} & $A_{1,1}^{\oplus3}\oplus\mathfrak u(1)$ & $A_{1,1}\otimes A_{1,1}$ \\
\nr{373} & $A_{4,1}$ & $A_{4,1}$ \\
 & $B_{3,1}\oplus\mathfrak u(1)^3$ & $B_{3,1}$ \\
\nr{397} & $C_{3,1}$ & $C_{3,1}$ \\
\nr{367} & $A_{3,1}\oplus\mathfrak u(1)^4$,\; $A_{1,2}\oplus A_{3,1}\oplus\mathfrak u(1)$ & $A_{3,1}$ \\
 & $A_{1,2}\oplus G_{2,1}\oplus\mathfrak u(1)^2$ & $A_{1,2}\otimes G_{2,1}$ \\
 & $A_{2,1}\oplus B_{2,1}\oplus\mathfrak u(1)$ & $A_{2,1}\otimes B_{2,1}$ \\
 & $A_{2,1}^{\oplus2}\oplus\mathfrak u(1)^3$,\; $A_{1,2}\oplus A_{2,1}^{\oplus2}$ & $A_{2,1}\otimes A_{2,1}$ \\
 & $A_{1,2}^{\oplus3}\oplus B_{2,1}$ & $A_{1,2}\otimes B_{2,1}$ \\
\nr{402} & $A_{1,1}^{\oplus4}\oplus\mathfrak u(1)^4$,\; $A_{1,1}^{\oplus5}\oplus\mathfrak u(1)$ & $A_{1,1}\otimes A_{1,1}$ \\
 & $A_{3,2}\oplus\mathfrak u(1)$ & $A_{3,2}$ \\
 & $G_{2,2}\oplus\mathfrak u(1)^2$ & $G_{2,2}$ \\\bottomrule
\end{tabular}
\caption{The Lie algebras that are possible for $V_1$ and the summands that are refuted. For this table only the conditions on the central charge, on the vacuum module at weight two and on the sums of squares of the charges are used. The other conditions of Section~\ref{sec:bootstrap} could only shorten the lists. Above the middle line the moments of the charges are used (Section~\ref{sec:fourth}), below it the characters of the commutant (Section~\ref{sec:residue}). The Lie algebras of candidates \Nos~\nr{367} and \nr{402} are divided between the two parts.}
\label{tab:options}
\end{table}

\begin{table}[ht]\centering\small\setlength{\tabcolsep}{5pt}
\begin{tabular}{@{}l l r r r r@{}}\toprule
Candidate & $U$ & Components & Equations & Unknowns & Solutions \\\midrule
\nr{199} & $A_{2,1}$ & $27$ & $1$ & $4$ & $2$ \\
 & $B_{2,1}$ & $27$ & $3$ & $7$ & $1$ \\
\nr{220} & $A_{1,1}\otimes A_{1,1}$ & $36$ & $5$ & $6$ & $1$ \\
\nr{373} & $A_{4,1}$ & $60$ & $2$ & $2$ & $0$ \\
 & $B_{3,1}$ & $36$ & $4$ & $6$ & $0$ \\
\nr{397} & $C_{3,1}$ & $48$ & $3$ & $6$ & $4$ \\
\nr{367} & $A_{3,1}$ & $48$ & $4$ & $10$ & $0$ \\
 & $A_{1,2}\otimes G_{2,1}$ & $72$ & $9$ & $15$ & $0$ \\
 & $A_{2,1}\otimes B_{2,1}$ & $108$ & $4$ & $12$ & $0$ \\
 & $A_{2,1}\otimes A_{2,1}$ & $108$ & $3$ & $12$ & $0$ \\
 & $A_{1,2}\otimes B_{2,1}$ & $108$ & $12$ & $24$ & $1$ \\
\nr{402} & $A_{1,1}\otimes A_{1,1}$ & $48$ & $4$ & $12$ & $11$ \\
 & $A_{3,2}$ & $120$ & $7$ & $15$ & $2$ \\
 & $G_{2,2}$ & $48$ & $4$ & $9$ & $0$ \\\bottomrule
\end{tabular}
\caption{The test of Section~\ref{sec:residue}. The columns give the affine VOA $U$, the number of functions $X_{i,\lambda}$, the number of linear equations from the residue theorem, the number of unknown coefficients with $m\le\frac{c'}{24}$, and the number of solutions within the bounds. Components that differ by replacing both modules by their duals are equal, so they share their unknown coefficients. All solutions are discarded in the third step of the test.}
\label{tab:residue}
\end{table}

\clearpage
\section{Details of the Standard Constructions}\label{app:standard}

Section~\ref{sec:standard} explains the constructions of the standard VOAs by examples. This appendix supplies what the examples leave out: the definitions, the general theorems and the proofs. We first describe the VOAs from which everything else is built, and the notation for them. Then we treat the simple-current extensions, their matrices $S$, and the gluings of Section~\ref{sec:tensor}, the fixed points of Section~\ref{sec:fixed}, the orbifolds of Section~\ref{sec:inner}, the commutants of Section~\ref{sec:commutants}, and finally the special constructions of Section~\ref{sec:special}. Throughout, $S$ and $T$ are the matrices by which the characters of a VOA transform under $\tau\mapsto-1/\tau$ and $\tau\mapsto\tau+1$, so $T$ is diagonal with entries $\e^{2\pi i(h_i-c/24)}$. We write $M\boxtimes M'$ for the fusion product of two modules.

\subsection{Names and Building Blocks}\label{app:blocks}

To follow a construction we have to know which VOAs went into it and what their modules are. Both are collected here. The name of a VOA in Appendix~\ref{app:candidates} describes the construction by which we identify it, and Table~\ref{tab:names} explains the symbols in the names. A name does not record every choice that was made. For example, two VOAs that differ only in the choice of the simple currents have the same name, and only their numbers tell them apart. Conversely, one VOA can have several constructions. For $14$ candidates Appendix~\ref{app:candidates} gives two of them and writes $\approx$ between the names. For example, \cand{33} has the names \voaname{33} ${}\approx\mathrm{Ex}(F_{4,1}\otimes\mathcal M(6,5))$. The first describes the VOA by a symmetry of a lattice, and the second by the affine VOA of its currents. In the text we use only the first name.

\begin{table}[ht]\centering\small\renewcommand{\arraystretch}{1.2}
\begin{tabular}{@{}l p{10.8cm}@{}}\toprule
Symbol & VOA \\\midrule
$X_{n,k}$ & affine VOA of the simple Lie algebra of type $X_n$ at level $k$ \\
$V_L$, $V_{\sqrt N\Z}$, $V_{\Lambda_n}$ & lattice VOA of a lattice $L$; of the lattice generated by one vector of norm $N$; of a lattice $\Lambda_n$ that is used for candidate $n$ (Appendix~\ref{app:fixed}) \\
$\mathcal M(m+1,m)$ & unitary minimal model, the Virasoro VOA with $c=1-\frac6{m(m+1)}$ \\
$\mathcal M(m+1,m)_D$, $\mathcal M(m+1,m)_{E_6}$ & extensions of a minimal model by one module, described below \\
$\mathrm{PF}_k$, $\mathrm{PF}(X_{n,k})$ & parafermion VOA, the commutant in $A_{1,k}$ or $X_{n,k}$ of the currents of a Cartan subalgebra \\
$A\otimes B$, $A^{\otimes n}$ & tensor product, tensor power \\
$\mathrm{Ex}_G(A)$ & extension of $A$ by a group $G$ of simple currents \\
$\mathrm{Ex}(A)$ & another extension of $A$, such as a gluing \\
$\mathrm{Com}(A,B)$ & commutant of $A$ in $B$ \\
$V^G$, $V_L^+$ & states of $V$ invariant under a group $G$; states of $V_L$ invariant under the symmetry that comes from the map $x\mapsto-x$ of the lattice \\
$V/\!/G$ & orbifold, $V^G$ extended by states of the twisted sectors \\
$V_{E_8}$, $V_{D_{16}^+}$ & lattice VOAs of the even unimodular lattices $E_8$ and $D_{16}^+$ \\
$V(\mathfrak g)$ & the VOA with $c=24$ and only one irreducible module whose currents form the Lie algebra $\mathfrak g$ with the given levels \\\bottomrule
\end{tabular}
\caption{The symbols in the names of the standard VOAs.}
\label{tab:names}
\end{table}

For each building block we need the irreducible modules, their lowest weights, the simple currents and the matrix $S$. We begin with the three classical families. The irreducible modules of an affine VOA at positive integer level are the $L(\lambda)$, where $\lambda$ runs over the finitely many highest weights that the level allows \cite{FrenkelZhu:1992}. We write $\omega_i$ for the fundamental weights. For $A_{1,k}$ we use an integer $\lambda$ with $0\le\lambda\le k$ as before, and for $A_{2,k}$ we write $L(a,b)=L(a\omega_1+b\omega_2)$. The characters are given by the Weyl--Kac formula, and $S$ is the Kac--Peterson matrix \cite{Kac:1990,KacPeterson:1984}. For $A_{1,k}$ this means
\begin{equation}
	h_\lambda=\frac{\lambda(\lambda+2)}{4(k+2)},\qquad S^{A_{1,k}}_{\lambda\lambda'}=\sqrt{\tfrac2{k+2}}\,\sin\frac{\pi(\lambda+1)(\lambda'+1)}{k+2},
	\label{eq:sl2}
\end{equation}
and the only simple currents are $L(0)$ and $L(k)$.

For a lattice VOA $V_L$, the irreducible modules $V_{\lambda+L}$ are labeled by the elements $\lambda$ of $L^*/L$, where $L^*$ is the dual lattice \cite{Dong:1993}. Their labels add under fusion, so all of them are simple currents, and $S_{\lambda\mu}=|L^*/L|^{-1/2}\,\e^{-2\pi i(\lambda,\mu)}$. The lowest weight is half the smallest norm of a vector in $\lambda+L$.

The irreducible modules of $\mathcal M(m+1,m)$ are labeled by pairs $(r,s)$ with $1\le r<m$ and $1\le s\le m$, where $(r,s)$ and $(m-r,m+1-s)$ denote the same module \cite{Wang:1993}. The lowest weight is
\begin{equation}
	h_{r,s}=\frac{((m+1)r-ms)^2-1}{4m(m+1)},
	\label{eq:hrs}
\end{equation}
and the matrix $S$ was found by Cardy \cite{Cardy:1986},
\begin{equation}
	S_{(r,s),(r',s')}=(-1)^{1+rs'+sr'}\sqrt{\tfrac8{m(m+1)}}\;\sin\frac{\pi(m+1)rr'}m\,\sin\frac{\pi m\,ss'}{m+1}.
	\label{eq:cardy}
\end{equation}
The module $(m-1,1)$ is a simple current of order two, and fusion with it turns $(r,s)$ into $(m-r,s)$. Two of these models have traditional names for their modules. For the Ising model $\mathcal M(4,3)$ these are $\id,\psi,\sigma$, with the weights $0,\frac12,\frac1{16}$. For the tricritical Ising model $\mathcal M(5,4)$ they are $\id,\varepsilon,\varepsilon',\varepsilon'',\sigma,\sigma'$, with the weights $0,\frac1{10},\frac35,\frac32,\frac3{80},\frac7{16}$.

The other building blocks are obtained from these. The first are the parafermion VOAs $\mathrm{PF}_k$ \cite{Fateev:1985mm}, which remain when the Cartan current of $A_{1,k}$ is removed. They are rational and $C_2$-cofinite \cite{DongRen:2017,ArakawaLamYamada:2014}. We find their modules by decomposing those of $A_{1,k}$. A state of $L(\lambda)$ has a charge $\mu$ under the Cartan current, normalized such that $\mu$ is twice the third component of the spin. The charge is carried by the lattice factor, and the remaining factor defines the irreducible modules $M^{\lambda,\mu}$ of $\mathrm{PF}_k$,
\begin{equation}
	L(\lambda)=\bigoplus_\mu V_{\mu/\sqrt{2k}+\sqrt{2k}\Z}\otimes M^{\lambda,\mu},\qquad M^{\lambda,\mu}\cong M^{k-\lambda,\mu+k}.
	\label{eq:pfsl2}
\end{equation}
Here $\mu$ runs over the integers modulo $2k$ with the same parity as $\lambda$, and the second formula says that each module has two labels. The charge $\mu$ accounts for the weight $\frac{\mu^2}{4k}$. If $|\mu|\le\lambda$, this charge occurs among the lowest states of $L(\lambda)$, so the lowest weight of $M^{\lambda,\mu}$ is $h_\lambda-\frac{\mu^2}{4k}$. Every module has a label of this kind. The modules $M^{0,\mu}$ are simple currents, and fusion with them adds the charges: $M^{0,\mu}\boxtimes M^{\lambda,\nu}=M^{\lambda,\mu+\nu}$ \cite{AiDongJiaoRen:2018}. The lowest weight of $M^{0,2j}\cong M^{k,2j-k}$ is $\frac{j(k-j)}k$ for $0\le j\le k$. The smallest cases are familiar: $\mathrm{PF}_2$ is the Ising model, and $\mathrm{PF}_3$ is the VOA $\mathcal M(6,5)_D$ that we describe next.

The last building blocks are extensions of $A_{1,k}$ and of minimal models by one module. When $k$ is divisible by four, the simple current $L(k)$ has the integer weight $\frac k4$ and gives the extension $\mathrm{Ex}_{\Z_2}(A_{1,k})$. In the same way, the simple current $(m-1,1)$ of $\mathcal M(m+1,m)$ has the weight $\frac{(m-1)(m-2)}4$. This is an integer when $m\equiv1$ or $2$ modulo $4$, and for $m\ge5$ the extension is called $\mathcal M(m+1,m)_D$. For $m=5$ and $m=6$ the added modules have weights $3$ and $5$. Finally, two minimal models can be extended by a module that is not a simple current,
\begin{equation}
	\mathcal M(12,11)_{E_6}=(1,1)\oplus(1,7),\qquad\mathcal M(13,12)_{E_6}=(1,1)\oplus(7,1),
	\label{eq:e6ext}
\end{equation}
where the added modules have weights $8$ and $10$ \cite{KirillovOstrik:2002,KawahigashiLongo:2004,DongLin:2015,HuangKirillovLepowsky:2015}. We use them only in two gluings. Their irreducible modules are also sums of two modules of the minimal model, in which one label takes the two values of a pair $\{1,7\}$, $\{4,8\}$ or $\{5,11\}$. We write
\begin{equation}
	(r,\{a,b\})=(r,a)\oplus(r,b)\ \text{ for }\mathcal M(12,11)_{E_6},\qquad(\{a,b\},s)=(a,s)\oplus(b,s)\ \text{ for }\mathcal M(13,12)_{E_6}.
	\label{eq:e6mod}
\end{equation}
There are $15$ and $18$ of them. To obtain the entry of $S$ for two such modules, we fix one summand of the second module and add up the entries of \eqref{eq:cardy} for the two summands of the first. The result does not depend on the summand that we fix.

\subsection{Simple-Current Extensions}\label{app:sce}

In Section~\ref{sec:tensor} we found the modules of $\mathrm{Ex}_{\Z_2}(A_{1,16})$ by asking which modules survive, which combine and which are fixed. We now state the general rule. Let $G$ be a finite abelian group of simple currents of a VOA $A$, with integer lowest weights. For $J\in G$ and an irreducible module $M$ of $A$, the \emph{monodromy charge}
\begin{equation}
	Q_J(M)=h_J+h_M-h_{J\boxtimes M}\quad\text{modulo }1
	\label{eq:charge}
\end{equation}
tells us whether the fields in $J$ are single-valued when they act on $M$: moving such a field once around the origin gives the phase $\e^{-2\pi iQ_J(M)}$. The \emph{stabilizer} of $M$ is the group of all $J\in G$ with $J\boxtimes M\cong M$, and $M$ is fixed if its stabilizer contains more than the unit element $A$. The \emph{orbit} of $M$ is the set of all modules $J\boxtimes M$ with $J\in G$. A VOA is called \emph{simple} if it is irreducible as a module of itself, which is the case for all VOAs in this paper.

\begin{thm}\label{thm:sce}
\begin{enumerate}[label=(\alph*),itemsep=2pt,topsep=4pt]
	\item The sum $\mathrm{Ex}_G(A)=\bigoplus_{J\in G}J$ has a unique structure of a simple VOA that extends $A$. It is unitary, rational and $C_2$-cofinite \cite{DongLiMason:1996,Carnahan:2020,HuangKirillovLepowsky:2015,Gui:2024,AbeBuhlDong:2004}.
	\item Its irreducible modules come from the orbits of those irreducible $A$-modules $M$ that have $Q_J(M)=0$ for all $J\in G$. An orbit whose stabilizer is cyclic of order $n$ gives $n$ modules. As an $A$-module, each of them is the sum of the modules in the orbit \cite{Yamauchi:2004}.
	\item If none of the modules $M$ in (b) is fixed, the matrix $S$ of $\mathrm{Ex}_G(A)$ is $|G|$ times that of $A$, restricted to one module from each orbit \cite{FuchsSchellekensSchweigert:1996,Huang:2008}.
\end{enumerate}
\end{thm}

\noindent Our definition of a VOA also requires that the modules are unitary. For the extensions this follows from a stronger property of $A$, called complete unitarity: not only the modules of $A$ but also the spaces of maps that describe their fusion have natural positive-definite inner products \cite{Gui:2022,CarpiGaudioGiorgettiHillier:2023}. All building blocks of Appendix~\ref{app:blocks} and their tensor products have this property. {For the inner orbifolds of Appendix~\ref{app:inner}, we construct the invariant forms on the modules directly.}

We illustrate the theorem with \voa{40}, for which Section~\ref{sec:tensor} only stated the result. Here $A=A_{1,1}\otimes\mathrm{PF}_{16}$, and $G$ is generated by $J=L(1)\otimes M^{0,4}$, of weight $\frac14+\frac74=2$. The lowest weights of $J,J^2,\dots,J^7$ are $2,3,4,4,4,3,2$, so all of them are integers, and $J^8=A$. The module $L(a)\otimes M^{\lambda,\mu}$ has the charge $\frac a2+\frac\mu8$ under $J$. It survives if $\mu\equiv4a$ modulo $8$. Fusion with powers of $J$ then leads to a module with $a=\mu=0$, so each orbit contains some $L(0)\otimes M^{\lambda,0}$, where $\lambda$ is even. The labels $\lambda$ and $16-\lambda$ belong to the same orbit, because $J^4=L(0)\otimes M^{0,16}$ turns $M^{\lambda,0}$ into $M^{\lambda,16}\cong M^{16-\lambda,0}$. This leaves the same five cases as for \voa{41}. The orbits of $\lambda=0,2,4,6$ have lowest weights $0,\frac19,\frac13,\frac23$. For $\lambda=8$ the stabilizer consists of $A$ and $J^4$, so there are two modules. The module of lowest weight in this orbit is not $L(0)\otimes M^{8,0}$ but $L(0)\otimes M^{8,8}$, and its weight is $\frac{80}{72}-\frac{64}{64}=\frac19$. This is why these two modules start lower than in \voa{41}. The orbit of $\lambda=2$ contains $M^{2,0}$ but not $M^{2,\pm2}$, so only one of the three lowest states of $L(2)$ is left.

The same procedure works for large groups. For \voa{579} the group has order $66$ and is generated by the simple current
\begin{equation}
	L(3)\otimes L(1,0)\otimes V_{13/\sqrt{66}+\sqrt{66}\Z}\otimes M^{0,18}\qquad\text{of weight}\qquad\tfrac34+\tfrac13+\tfrac{169}{132}+\tfrac{18}{11}=4.
	\label{eq:gen591}
\end{equation}
No module of charge zero is fixed. The extended VOA has $4\cdot3\cdot66\cdot66$ modules, of which a fraction $\frac1{66}$ has charge zero, and these form orbits of length $66$. The extension thus has twelve modules.

For every candidate we compute the group $G$, the charges, the orbits, the stabilizers and the characters exactly. All stabilizers that occur are cyclic, so the theorem applies. Its part (c) and the results of Appendix~\ref{app:smatrices} give $S$ for all but $41$ of the extensions. Table~\ref{tab:fixedext} lists these $41$, which we identify by the second route.

\begin{table}[ht]\centering\small\renewcommand{\arraystretch}{1.2}
\begin{tabular}{@{}p{5.6cm} >{\raggedright\arraybackslash}p{9.2cm}@{}}\toprule
Extended VOA & Candidates \\\midrule
two factors, one of them $\mathcal M(5,4)$ & \nr{111}, \nr{112}, \nr{115}, \nr{116}, \nr{118}, \nr{120}, \nr{124} \\
$B_{2,4}$, or two factors, one of them $B_{2,2}$, $B_{2,3}$ or $C_{3,2}$ & \nr{183}, \nr{322}, \nr{324}, \nr{335}, \nr{338}, \nr{345} \\
$A_{2,6}$ or $A_{2,9}$ & \nr{42}, \nr{218}, \nr{445} \\
$\mathrm{PF}_{16}$, or a product with a factor $\mathrm{PF}_k$, $k\ge6$ & \nr{40}, \nr{106}, \nr{161}, \nr{265}, \nr{271}, \nr{280}, \nr{285}, \nr{288}, \nr{292}, \nr{311}, \nr{328}, \nr{446}, \nr{448}, \nr{488}, \nr{522}, \nr{525}, \nr{528}, \nr{531}, \nr{534}, \nr{539}, \nr{541}, \nr{542}, \nr{543}, \nr{568}, \nr{572} \\\bottomrule
\end{tabular}
\caption{The $41$ simple-current extensions that are identified by the second route. \Cand{445} is realized by the product of $A_{1,1}$ with \voa{42}, and the candidates \Nos~\nr{446}, \nr{568} and \nr{572} by the products of $A_{1,1}$, $G_{2,1}$ and $F_{4,1}$ with \voa{40}.}
\label{tab:fixedext}
\end{table}

\subsection{\texorpdfstring{Matrices $S$ of Parafermions and of Extensions with Fixed Modules}{Matrices S of Parafermions and of Extensions with Fixed Modules}}\label{app:smatrices}

The first route needs the matrix $S$ of the constructed VOA. In three cases neither the classical formulas nor Theorem~\ref{thm:sce}(c) give it: for the parafermion VOAs, for extensions of order two with one fixed module, and for $\mathcal M(6,5)_D$ and $\mathcal M(7,6)_D$, where several modules are fixed. We now derive it in these three cases. The strategy is always to start from a VOA whose matrix is known and to compare how both sides of a decomposition transform.

One difficulty has to be removed first. Different modules can have the same character, so an identity between characters does not determine $S$. We therefore replace the characters by the functions
\begin{equation}
	\tr_M\bigl(o(v)\,q^{L_0-c/24}\bigr),
	\label{eq:trace}
\end{equation}
where $v$ is a state of the VOA and $o(v)$ is the mode of its field that preserves the weights. For the vacuum state this is the character of $M$. For general $v$ these functions transform with the same matrix $S$ as the characters, up to a power of $\tau$ that depends only on $v$ and that we omit \cite{Zhu:1996}. Regarded as functions of both $v$ and $\tau$, those of different irreducible modules are linearly independent. This allows us to compare coefficients. We call the functions \eqref{eq:trace} the trace functions of $M$.

For the parafermion VOA $\mathrm{PF}_k$ we use the decomposition \eqref{eq:pfsl2} of $L(\lambda)$. We know how $L(\lambda)$ and the lattice modules transform, and we solve for the third ingredient. Let $M^{\lambda,\mu}(\tau)$ denote the trace functions of $M^{\lambda,\mu}$. We apply $\tau\mapsto-1/\tau$ to \eqref{eq:pfsl2} and compare the coefficients of the lattice module with the label $\nu$ on both sides. This gives
\begin{equation}
	\frac1{\sqrt{2k}}\sum_\mu\e^{-2\pi i\mu\nu/2k}\,M^{\lambda,\mu}(-1/\tau)=\sum_{\lambda'}S^{A_{1,k}}_{\lambda\lambda'}\,M^{\lambda',\nu}(\tau),
	\label{eq:pffourier}
\end{equation}
where $\lambda'$ has the parity of $\nu$. The left-hand side is a finite Fourier sum over $\mu$, and we invert it by multiplying with $\e^{2\pi i\mu'\nu/2k}$ and summing over $\nu$. Every module appears twice in the resulting sum, because it has two labels. The matrix of $\mathrm{PF}_k$ is therefore
\begin{equation}
	S^{\mathrm{PF}_k}_{(\lambda,\mu),(\lambda',\mu')}=\frac2{\sqrt{2k}}\,S^{A_{1,k}}_{\lambda\lambda'}\,\e^{2\pi i\mu\mu'/2k}.
	\label{eq:pfS}
\end{equation}

Next, let $V=A\oplus J$ be the extension of a VOA $A$ by a simple current $J$ of order two, and suppose that exactly one module $M_f$ of charge zero is fixed. It gives two modules of $V$, which we call $f_+$ and $f_-$. We write $S$ for the matrix of $A$, with the index $f$ for $M_f$, and $S^V$ for the unknown matrix of $V$. The entries of $S$ satisfy
\begin{equation}
	S_{J\boxtimes M,N}=\e^{2\pi iQ_J(N)}\,S_{MN}
	\label{eq:Scharge}
\end{equation}
for all modules $M$ and $N$ of $A$ \cite{Huang:2008}. A module of $V$ that comes from an orbit without a fixed module is $M\oplus(J\boxtimes M)$, and its trace function is the sum of the two. We take the state $v$ in $A$, because we only know how the modules of $A$ transform, and apply $\tau\mapsto-1/\tau$. By \eqref{eq:Scharge} the contributions of the modules $N$ with charge $\frac12$ cancel, and each $N$ with charge zero has the coefficient $2S_{MN}$. The modules $f_+$ and $f_-$ cannot be distinguished by states of $A$, so both have the trace function of $M_f$. In its transform $N$ has the coefficient $S_{fN}$, which vanishes by \eqref{eq:Scharge} if $N$ has the charge $\frac12$. This determines all entries of the symmetric matrix $S^V$ except those between $f_+$ and $f_-$ themselves. For these we only see the sum of the coefficients of $f_+$ and $f_-$, which is $S_{ff}$ in each row. Hence
\begin{equation}
	S^V_{MN}=2S_{MN},\qquad S^V_{M,f_\pm}=S_{Mf},\qquad\begin{pmatrix}S^V_{f_+f_+}&S^V_{f_+f_-}\\[2pt]S^V_{f_-f_+}&S^V_{f_-f_-}\end{pmatrix}=\frac12\begin{pmatrix}S_{ff}+y&S_{ff}-y\\[2pt]S_{ff}-y&S_{ff}+y\end{pmatrix},
	\label{eq:onefixed}
\end{equation}
where $M$ and $N$ are not fixed, and $y$ is the one number that is still unknown.

The modular group determines $y$. Consider the vector that is $1$ at $f_+$, $-1$ at $f_-$ and zero elsewhere. By \eqref{eq:onefixed} it is an eigenvector of $S^V$ with eigenvalue $y$. It is also an eigenvector of $T$, with eigenvalue $t=\e^{2\pi i(h_f-c/24)}$, where $h_f$ is the lowest weight of $M_f$. On this vector the relation $(ST)^3=S^2$ becomes $(yt)^3=y^2$. Since $S^V$ is invertible, $y$ is not zero, and we obtain
\begin{equation}
	y=t^{-3}.
	\label{eq:y}
\end{equation}
This agrees with the general formula of \cite{FuchsSchellekensSchweigert:1996}. For $\mathrm{Ex}_{\Z_2}(A_{1,8})$, for example, $h_f=\frac35$ and $c=\frac{12}5$, so $t=-1$ and $y=-1$.

In $\mathcal M(6,5)_D$ and $\mathcal M(7,6)_D$ more than one module is fixed, and more numbers are missing. Instead of computing them one by one, we show that the matrix is a tensor product of two known ones. To see this we list the modules with their quantum dimensions $S^V_{0i}/S^V_{00}$. The first two equations of \eqref{eq:onefixed} still hold, because their derivation did not use that there is only one fixed module. So an orbit without fixed modules has the quantum dimension of its members, and each of the two modules from a fixed module has half the quantum dimension of that module. The following list has one row for each quantum dimension. The row contains three modules, given by the label $(r,s)$ of a module of the minimal model that they contain and by its lowest weight,
\begin{equation}
	\renewcommand{\arraystretch}{1.3}
	\begin{array}{llll}
		\toprule
		&S^V_{0i}/S^V_{00}&\text{Not From a Fixed Module}&\text{Two, From a Fixed Module}\\\midrule
		\mathcal M(6,5)_D&1&(1,1),\ h=0&(1,3),\ h=\frac23\\
		&\frac{1+\sqrt5}2&(2,1),\ h=\frac25&(2,3),\ h=\frac1{15}\\\midrule
		\mathcal M(7,6)_D&1&(1,1),\ h=0&(3,1),\ h=\frac43\\
		&\sin\frac{2\pi}7/\sin\frac\pi7&(1,2),\ h=\frac17&(3,2),\ h=\frac{10}{21}\\
		&\sin\frac{3\pi}7/\sin\frac\pi7&(1,3),\ h=\frac57&(3,3),\ h=\frac1{21}\\\bottomrule
	\end{array}
	\label{eq:dlist}
\end{equation}
In both VOAs exactly three modules have quantum dimension one. These are the simple currents, so they form a group of order three, with elements $V$, $J$ and $J^2$. (This $J$ is a module of the extension, not the simple current of the minimal model.) Since $J$ and $J^2$ have the same weight, the charge of $J$ under itself is $2h_J-h_{J^2}=h_J$, which is $\frac23$ or $\frac13$ modulo $1$. The entries of $S^V$ between $J^a$ and $J^b$ with $a,b\in\{0,1,2\}$ are therefore proportional to $\e^{2\pi iabh_J}$, and this $3\times3$ matrix is invertible. In this situation all modules of $V$ are products $J^a\boxtimes X$ in a unique way, where $X$ has charge zero under $J$, and $S^V$ is the tensor product of a matrix for the $J^a$ and a matrix for the $X$ \cite{Mueger:2003}.

It remains to find the modules $X$. The modules $X$, $J\boxtimes X$ and $J^2\boxtimes X$ have the same quantum dimension, so they form a row of \eqref{eq:dlist}. Since $X$ has charge zero, the weights of the last two are both $h_X+h_J$ modulo $1$. So $X$ is the module whose weight differs from the other two, and this is always the one from the orbit without fixed modules. For these modules $S^V_{MN}=2S_{MN}$ is known. The first factor of the tensor product is the matrix $\frac1{\sqrt3}\bigl(\e^{2\pi iabh_J}\bigr)$, whose entry for $a=b=0$ is $\frac1{\sqrt3}$. The second factor is therefore $2\sqrt3\,S_{MN}$, where $M$ and $N$ run over one member of each orbit without fixed modules.

\subsection{Gluings}\label{app:gluings}

In Section~\ref{sec:tensor} we glued two VOAs along modules that match. Here we make this notion precise and show how it can be verified. Consider a set of irreducible modules of a VOA that is closed under fusion and contains the dual of each of its members. Together with their direct sums they form a \emph{subcategory} of the category of all modules. The subcategory is \emph{modular} if the matrix $S$, restricted to it, is invertible. Its \emph{centralizer} consists of all modules that do not notice it: moving such a module once around any module of the subcategory has no effect. If a subcategory is modular, every irreducible module of the VOA is a product $X\boxtimes M$ for exactly one irreducible $X$ in the subcategory and one irreducible $M$ in its centralizer \cite{Mueger:2003}. The simple currents $J^a$ and the modules $X$ at the end of Appendix~\ref{app:smatrices} are an example.

Two subcategories match if there is a \emph{braid-reversed equivalence} between them. This is a one-to-one map between their modules that respects the fusion products and their associativity, and that turns the exchange of two modules into the inverse exchange. Moving one module around another amounts to exchanging them twice, so this is the precise form of the statement in Section~\ref{sec:tensor} that the effects in $A$ and $B$ are opposite. In particular the phases $\e^{2\pi ih}$ of corresponding modules are complex conjugates of each other, so their weights add up to integers.

\begin{thm}\label{thm:gluing}
Let $A$ and $B$ be VOAs with modular subcategories $\mathcal C_A$ and $\mathcal C_B$, and let $F$ be a braid-reversed equivalence from $\mathcal C_A$ to $\mathcal C_B$. For an irreducible module $X$ in $\mathcal C_A$ let $\widetilde X$ be the image under $F$ of the dual of $X$.
\begin{enumerate}[label=(\alph*),itemsep=2pt,topsep=4pt]
	\item The sum $V=\bigoplus_XX\otimes\widetilde X$ over the irreducible modules $X$ in $\mathcal C_A$ is a simple, rational and $C_2$-cofinite VOA that extends $A\otimes B$ \cite{CreutzigKanadeMcRae:gluing}. If $A$ and $B$ are completely unitary, $V$ and its modules are unitary \cite{Gui:2022,CarpiGaudioGiorgettiHillier:2023}.
	\item The irreducible modules of $V$ are $\bigoplus_X(X\boxtimes M)\otimes(\widetilde X\boxtimes M')$, one for each pair of irreducible modules $M$ in the centralizer of $\mathcal C_A$ and $M'$ in the centralizer of $\mathcal C_B$. The lowest weight is $h_M+h_{M'}$ modulo $1$ \cite{CreutzigKanadeMcRae:gluing,Mueger:2003}.
\end{enumerate}
\end{thm}

\noindent In short, the glued modules disappear, and the two centralizers remain. All $A$ and $B$ that we use here are completely unitary. To apply the theorem we need a braid-reversed equivalence. For two small types of subcategories, the fusion rules and the weights show that it exists. The \emph{Fibonacci type} has two irreducible modules, the vacuum module $\id$ and a module $X$ with $X\boxtimes X=\id\oplus X$. The \emph{Ising type} has three, with the fusion rules of the Ising model: $\psi\boxtimes\psi=\id$, $\psi\boxtimes\sigma=\sigma$ and $\sigma\boxtimes\sigma=\id\oplus\psi$.

\begin{lem}\label{lem:small}
A subcategory of Fibonacci or Ising type of the modules of a VOA is modular. Two such subcategories of the same type, for which the weights of corresponding modules add up to integers, are braid-reversed equivalent.
\end{lem}
\noindent\emph{Proof.} The modules of a VOA have positive quantum dimensions. A category of one of the two types with this property is modular, and it is determined by its fusion rules and its phases $\e^{2\pi ih}$ \cite{Ostrik:2003}, \cite[App.~B]{DrinfeldGelakiNikshychOstrik:2010}. If we reverse all exchanges in the first subcategory, its fusion rules stay the same and its phases become those of the second. So the two agree after the reversal.\qed

\noindent The lemma applies to the first five gluings in Table~\ref{tab:gluings}. For \voa{254} the glued modules were given in \eqref{eq:glue256}, and we now find the modules of the result from Theorem~\ref{thm:gluing}(b). In $\mathcal M(5,4)$ the glued modules are $\id,\varepsilon'',\sigma'$, and their centralizer consists of $\id$ and $\varepsilon'$. The $15$ modules of $A_{1,4}\otimes B_{4,1}$ are products of the three glued ones with five others, so the centralizer has five modules. No module with a factor $L(\omega_4)$ belongs to it, because this factor notices $L(0)\otimes L(\omega_1)$. The modules must also not notice $L(4)\otimes L(\omega_4)$. Moving $L(4)$ around $L(\lambda)$ gives the sign $(-1)^\lambda$, and moving $L(\omega_4)$ around $L(\omega_1)$ gives $-1$. The centralizer therefore consists of $L(\lambda)\otimes L(0)$ for even $\lambda$ and of $L(\lambda)\otimes L(\omega_1)$ for odd $\lambda$, where the two signs compensate each other. Hence $V$ has $5\cdot2=10$ modules, one for each $\lambda$ and each of $\id,\varepsilon'$. Each of them is a sum of three products, and its lowest weight is the smallest of the three weights. For $\lambda=1$ and $\varepsilon'$, for example, it is $\frac18+0+\frac1{10}=\frac9{40}$, from the summand $L(1)\otimes L(0)\otimes\varepsilon$. The lowest weights are
\begin{equation}
	\renewcommand{\arraystretch}{1.3}
	\begin{array}{lccccc}
		\toprule
		\lambda&0&1&2&3&4\\\midrule
		\id&0&\frac58&\frac13&\frac98&1\\
		\varepsilon'&\frac35&\frac9{40}&\frac{14}{15}&\frac{29}{40}&\frac35\\\bottomrule
	\end{array}
	\label{eq:weights256}
\end{equation}
and these are the lowest weights of \cand{254}.

The other four gluings of this kind work in the same way. For \cand{259} we glue one of the two modules of weight $\frac35$ of $\mathrm{Ex}_{\Z_2}(A_{1,8})$ to the module of weight $\frac75$ of $\mathcal M(6,5)$, along subcategories of Fibonacci type. The centralizers have two and five modules, so the result has ten. Table~\ref{tab:isinggluings} gives the glued modules for the three others.

\begin{table}[ht]\centering\small\renewcommand{\arraystretch}{1.25}\setlength{\tabcolsep}{5pt}
\begin{tabular}{@{}l l l l@{}}\toprule
 & Candidate \nr{562} & Candidate \nr{305} & Candidate \nr{584} \\\midrule
$A$ & $A_{1,5}\otimes B_{2,1}$ & $\mathrm{Ex}_{\Z_2}(D_{5,1}\otimes\mathcal M(5,4))$ & $\mathcal M(5,4)$ \\
$B$ & $\mathcal M(5,4)$ & $\mathcal M(12,11)_{E_6}$ & $\mathcal M(13,12)_{E_6}$ \\\midrule
$\psi$ in $A$, weight & $L(0)\otimes L(\omega_1)$, $\frac12$ & $[L(\omega_1)\otimes\id]$, $\frac12$ & $\varepsilon''$, $\frac32$ \\
$\psi$ in $B$, weight & $\varepsilon''$, $\frac32$ & $(1,\{5,11\})$, $\frac72$ & $(\{5,11\},1)$, $\frac92$ \\
$\sigma$ in $A$, weight & $L(5)\otimes L(\omega_2)$, $\frac{25}{16}$ & $[L(\omega_5)\otimes\sigma']$, $\frac{17}{16}$ & $\sigma'$, $\frac7{16}$ \\
$\sigma$ in $B$, weight & $\sigma'$, $\frac7{16}$ & $(1,\{4,8\})$, $\frac{31}{16}$ & $(\{4,8\},1)$, $\frac{41}{16}$ \\\midrule
Central charge & $\frac{187}{35}$ & $\frac{366}{55}$ & $\frac{108}{65}$ \\
Modules & $12$ & $10$ & $12$ \\
$\dim V_1$ & $13$, from $A$ & $45$, from $A$ & $0$ \\\bottomrule
\end{tabular}
\caption{Three gluings of Ising type. The rows $\psi$ and $\sigma$ give the modules that have the fusion rules of these modules of the Ising model. For \cand{305}, the simple current that is added to $D_{5,1}\otimes\mathcal M(5,4)$ is $L(\omega_1)\otimes\varepsilon''$, and $[M]$ is the module of the extension that contains $M$. The modules of $\mathcal M(12,11)_{E_6}$ and $\mathcal M(13,12)_{E_6}$ are written as in \eqref{eq:e6mod}.}
\label{tab:isinggluings}
\end{table}

For these five candidates we verify the assumptions by computer. We compute the fusion rules of $A$ and $B$ from their matrices $S$ by the Verlinde formula \eqref{eq:verlinde}, with rigorous error bounds. We check that the chosen modules are closed under fusion and of the stated type, that their weights add up to integers, and that all modules of $A$ and $B$ are products of a glued module and one in the centralizer. This proves that the glued VOA exists. To identify it we follow the second route of Section~\ref{sec:identify}. In all five cases the central charge, the number of modules and their lowest weights modulo $1$ are those of the candidate, so under Hypothesis~\ref{hyp:atlas} the modular datum is that of the candidate. For \cand{584} we do not need the hypothesis. The modules of $V$ in Theorem~\ref{thm:gluing}(b) are labeled by a module of each centralizer, and their fusion coefficients are the products of those of the two labels \cite{CreutzigKanadeMcRae:gluing}. We have computed these coefficients, and with the phases they agree with those of the candidate. If the modular datum has several candidates, $\dim V_1$ tells them apart.

\subsection{Two Gluings along Larger Subcategories}\label{app:larger}

For subcategories with more modules, there is no result like Lemma~\ref{lem:small}, and we need another way to obtain a braid-reversed equivalence. We read it off from a known VOA. Suppose that a VOA $U$ contains two rational and $C_2$-cofinite VOAs $A$ and $B$, each of which is the commutant of the other. We call them a \emph{dual pair} in $U$. Then
\begin{equation}
	U=\bigoplus_iM_i\otimes M_i'
	\label{eq:dualpair}
\end{equation}
with different irreducible modules $M_i$ of $A$ and different irreducible modules $M_i'$ of $B$. This looks like a gluing, and it is one: there is a braid-reversed equivalence between the subcategories generated by the $M_i$ and by the $M_i'$, which maps $M_i$ to the dual of $M_i'$ \cite{CreutzigKanadeMcRae:gluing,McRae:2024}. We use this equivalence to glue in a different way than in $U$, or to glue other VOAs.

The dual pairs that we need come from a classical coset construction. The sums of the currents of $A_{1,k}$ and $A_{1,1}$ generate a VOA $A_{1,k+1}$ inside $A_{1,k}\otimes A_{1,1}$, and its commutant is $\mathcal M(k+3,k+2)$. The modules decompose as \cite{GoddardKentOlive:1986}
\begin{equation}
	L(a)\otimes L(b)=\bigoplus_{s\,\equiv\,a+b+1\ (\mathrm{mod}\ 2)}L(s-1)\otimes(a+1,s),
	\label{eq:gko}
\end{equation}
where $L(s-1)$ is a module of $A_{1,k+1}$ and $(a+1,s)$ one of $\mathcal M(k+3,k+2)$. Now let $k\equiv3$ modulo $4$. Then $L(k)\otimes L(1)$ is a simple current of integer weight $\frac{k+1}4$, and we take for $U$ the extension of $A_{1,k}\otimes A_{1,1}$ by it. According to \eqref{eq:gko}, the states of $U$ that commute with $\mathcal M(k+3,k+2)$ form $L(0)\oplus L(k+1)=\mathrm{Ex}_{\Z_2}(A_{1,k+1})$, where $L(k+1)$ appears because $(k+1,k+2)$ and $(1,1)$ denote the same module, and those that commute with $A_{1,k+1}$ form $\mathcal M(k+3,k+2)_D$. These two VOAs are therefore a dual pair in $U$. For odd $s$, the module of $\mathrm{Ex}_{\Z_2}(A_{1,k+1})$ that contains $L(s-1)$ corresponds to the module of $\mathcal M(k+3,k+2)_D$ that contains $(1,s)$.

We first use this for \cand{134}. For $k=15$, the dual pair consists of \voa{41} and $\mathcal M(18,17)_D$, and $U$ is \voa{136}. If we glue the two along the equivalence that we just described, we recover $U$. To obtain another VOA we change the equivalence. We write $[\lambda]$ for the module of \voaname{41} that contains $L(\lambda)$, with $\lambda=0,2,4,6$, and $8_+$ and $8_-$ for the two modules that come from the fixed module $L(8)$. The modules $[2]$, $8_+$ and $8_-$ have the weights $\frac19,\frac{10}9,\frac{10}9$, which agree modulo $1$. In fact nothing in the category distinguishes them:

\begin{lem}\label{lem:autd10}
Every permutation of $[2]$, $8_+$ and $8_-$, with the other modules left in place, comes from a map of the category of modules of \voaname{41} to itself that respects the fusion products, their associativity and the exchange of modules \cite[Thm.~4.3]{MorrisonPetersSnyder:2011}, \cite{EdieMichell:2018}.
\end{lem}

\noindent We exchange $[2]$ and $8_+$, and then apply the equivalence of the dual pair. The combined map is again a braid-reversed equivalence, and Theorem~\ref{thm:gluing} gives a VOA with the summands
\begin{equation}
	\renewcommand{\arraystretch}{1.3}
	\begin{array}{lcccccc}
		\toprule
		X&[0]&[2]&[4]&[6]&8_+&8_-\\
		\text{Weight}&0&\frac19&\frac13&\frac23&\frac{10}9&\frac{10}9\\\midrule
		\widetilde X&(1,1)&(1,9)_+&(1,5)&(1,7)&(1,3)&(1,9)_-\\
		\text{Weight}&0&\frac{134}9&\frac{11}3&\frac{25}3&\frac89&\frac{134}9\\\midrule
		\text{Sum}&0&15&4&9&2&16\\\bottomrule
	\end{array}
	\label{eq:glue134}
\end{equation}
All six modules $X$ are their own duals. In the third row, $(1,s)$ stands for the module of $\mathcal M(18,17)_D$ that contains $(1,s)$, and $(1,9)_\pm$ are the two that come from the fixed module $(1,9)$. All added states have weight at least $2$, so the only currents are the three of $A_{1,16}$, as \cand{134} requires. Without the exchange, $[2]$ would be multiplied by $(1,3)$. This would give three more currents, since $\frac19+\frac89=1$, and we would be back at $U$. The modules of the glued VOA come from the centralizer in $\mathcal M(18,17)_D$ alone, because all six modules of \voaname{41} are glued. As $\mathcal M(18,17)_D$ has $48=6\cdot8$ modules, there are eight. They correspond to $(r,1)$ with $r=1,\dots,8$, and their lowest weights are $h_{r,1}$ modulo $1$. These weights and the central charge $\frac83+\frac{50}{51}=\frac{62}{17}$ are those of \cand{134}, and the second route identifies it.

For \cand{578} we glue $A_{2,4}$ and $\mathcal M(14,13)_D$ along five modules. Here we do not read off the equivalence from a single dual pair, but combine two steps that pass through a third VOA. The case $k=11$ of the coset construction relates $\mathcal M(14,13)_D$ to $\mathrm{Ex}_{\Z_2}(A_{1,12})$. The following lemma relates $\mathrm{Ex}_{\Z_2}(A_{1,12})$ to $A_{2,4}$.

\begin{lem}\label{lem:levelrank}
The modules $L(0,0)$, $L(1,1)$, $L(2,2)$, $L(3,0)$ and $L(0,3)$ of $A_{2,4}$ form a subcategory that is equivalent to the category of modules of $\mathrm{Ex}_{\Z_2}(A_{1,12})$. The equivalence respects the fusion products, their associativity and the exchange of modules.
\end{lem}
\noindent\emph{Proof.} We show that both sides are braid-reversed equivalent to the same subcategory of the modules of $A_{3,3}$. Two reversals cancel, so this proves the lemma. The argument is an instance of level-rank duality, which relates the affine VOA of $\mathfrak{sl}_n$ at level $k$ to that of $\mathfrak{sl}_k$ at level $n$ \cite{OstrikSun:2014}.

For $A_{2,4}$, consider the action of $\mathfrak{sl}_3\oplus\mathfrak{sl}_4$ on $\C^3\otimes\C^4=\C^{12}$. It embeds the two Lie algebras into $\mathfrak{sl}_{12}$ and gives $A_{2,4}\otimes A_{3,3}\subset A_{11,1}$. The central charges satisfy $\frac{32}7+\frac{45}7=11$, so the two factors together have the same stress tensor as $A_{11,1}$. The commutant of each factor is therefore an extension of the other. But neither factor has an extension, because none of their non-trivial modules has integer lowest weight. So they form a dual pair in $A_{11,1}$. The currents of $A_{11,1}$ contain the product of the adjoint representations of $\mathfrak{sl}_3$ and $\mathfrak{sl}_4$. Hence the module $L(1,1)$ of $A_{2,4}$ corresponds to the adjoint module of $A_{3,3}$. Under fusion, each of them generates the modules whose highest weights lie in the root lattice. There are five in both cases, for $A_{2,4}$ those in the lemma. These two subcategories are braid-reversed equivalent.

For $\mathrm{Ex}_{\Z_2}(A_{1,12})$, consider the action of $\mathfrak{so}_3\oplus\mathfrak{so}_6$ on $\C^3\otimes\C^6=\C^{18}$. Since $\mathfrak{so}_3\cong\mathfrak{sl}_2$ and $\mathfrak{so}_6\cong\mathfrak{sl}_4$, it gives $A_{1,12}\otimes A_{3,3}\subset D_{9,1}$, and the central charges again agree, $\frac{18}7+\frac{45}7=9$. As before, the commutant of $A_{1,12}$ is $A_{3,3}$. The commutant of $A_{3,3}$ is an extension of $A_{1,12}$, and we claim that it is $\mathrm{Ex}_{\Z_2}(A_{1,12})$. To find the additional states we use free fermions. The VOA $D_{9,1}$ consists of the products of an even number of fermions and their derivatives, where the fermions are $18$ fields $b_a^i$ of weight $\frac12$. Here $a=1,2,3$ is an index of $\mathfrak{so}_3$ and $i=1,\dots,6$ one of $\mathfrak{so}_6$. For each $i$ let $b_+^i$ be the combination of $b_1^i,b_2^i,b_3^i$ with the highest weight under $\mathfrak{so}_3$, which is $2$ in our normalization. The product $b_+^1b_+^2\cdots b_+^6$ is antisymmetric in all values of $i$, so it is invariant under $\mathfrak{so}_6$. It is a highest-weight state of $\mathfrak{sl}_2$ with $\lambda=12$ and has weight $6\cdot\frac12=3$. This is the lowest weight of the module $L(12)$ of $A_{1,12}$. Nothing is left for the stress tensor of $A_{3,3}$, and therefore the state commutes with $A_{3,3}$. So the commutant contains $L(0)\oplus L(12)=\mathrm{Ex}_{\Z_2}(A_{1,12})$. It is not larger, because this VOA has no non-trivial module of integer lowest weight.

Thus $\mathrm{Ex}_{\Z_2}(A_{1,12})$ and $A_{3,3}$ are a dual pair in $D_{9,1}$. The currents of $D_{9,1}$ contain the lowest states of $L(2)\otimes L(2\omega_2)$. The module that contains $L(2)$ generates all five modules of $\mathrm{Ex}_{\Z_2}(A_{1,12})$, and $L(2\omega_2)$ generates the same five modules of $A_{3,3}$ as above. So these categories are braid-reversed equivalent as well.\qed

\noindent We combine the lemma with the dual pair for $k=11$ and obtain a braid-reversed equivalence between the five modules of $A_{2,4}$ and five modules of $\mathcal M(14,13)_D$. The weights show which modules correspond to each other:
\begin{equation}
	\renewcommand{\arraystretch}{1.3}
	\begin{array}{lccccc}
		\toprule
		\text{Module of }A_{2,4}&L(0,0)&L(2,2)&L(1,1)&L(3,0)&L(0,3)\\
		\text{Weight}&0&\frac87&\frac37&\frac67&\frac67\\\midrule
		\text{Module of }\mathcal M(14,13)_D&(1,1)&(1,3)&(1,5)&(1,7)_+&(1,7)_-\\
		\text{Weight}&0&\frac67&\frac{25}7&\frac{57}7&\frac{57}7\\\bottomrule
	\end{array}
	\label{eq:glue590}
\end{equation}
Let $K$ be the glued VOA. The modules $L(3,0)$ and $L(0,3)$ are dual to each other, so by the definition of $\widetilde X$ in Theorem~\ref{thm:gluing} each of them is multiplied by the partner of the other. The centralizer in $A_{2,4}$ consists of the three simple currents $L(0,0)$, $L(4,0)$ and $L(0,4)$, and the one in $\mathcal M(14,13)_D$ has six modules, which contain $(r,1)$ with $r=1,\dots,6$. So $K$ has $18$ modules.

The central charge of $K$ is $\frac{72}{13}$, and that of \cand{578} is $\frac{412}{65}$. The difference is $\frac45$, the central charge of $\mathcal M(6,5)_D$. In a second step we therefore extend $\mathcal M(6,5)_D\otimes K$ by a group $\Z_3$ of simple currents. Its generator is the product of a simple current of $\mathcal M(6,5)_D$, of weight $\frac23$, and the module of $K$ that contains $L(4,0)\otimes(1,1)$, of weight $\frac43$. No module is fixed, so the result has $\frac{6\cdot18}9=12$ modules. Their lowest weights are $h_{r,1}$ and $h_{r,1}+\frac25$ modulo $1$, where $h_{r,1}$ is the weight \eqref{eq:hrs} for $\mathcal M(14,13)$ and $\frac25$ comes from $\mathcal M(6,5)_D$. These are the weights of \cand{578}, so the second route applies. All states that were added in the two steps have weight at least $2$, so the currents are the eight of $A_{2,4}$. The other two candidates on this modular datum, candidates \Nos~\nr{579} and \nr{580}, have $12$ and $20$ currents, so \cand{578} is the right one.

\subsection{Fixed Points of Lattice VOAs}\label{app:fixed}

Section~\ref{sec:fixed} found the modules of fixed points in two examples. To treat all $36$ candidates we need three things: the general theorem on the modules, a description of all symmetries that we use, and a formula for the weights in their twisted modules. We give them in this order. Then we apply them to the groups of order two and to $S_3$, and finally we show that all modules are unitary.

We first make the notion of a twisted module precise for a general finite group $G$ of symmetries of a VOA $V$. For $g\in G$, a $g$-twisted module is a space on which the fields of $V$ act such that the field of a state $a$ turns into the field of $ga$ when it is carried once around the origin. For $g=1$ this is an ordinary module. The group $G$ also acts on the set of all twisted modules. If $M$ is a $g$-twisted module and $b\in G$, we let the field of $b^{-1}a$ act wherever the field of $a$ acted before. This gives a $bgb^{-1}$-twisted module on the same space. The invariant fields act on it as before, so it contains the same modules of $V^G$ as $M$. The elements $b$ that turn $M$ into a module isomorphic to $M$ form a subgroup of $G$, the \emph{stabilizer} of $M$. It acts on the states of $M$, and it is this action by which $M$ splits. The stabilizer of a $g$-twisted module always contains $g$ itself: the operator $\e^{2\pi iL_0}$ on $M$ carries every field once around the origin, so it turns the field of $a$ into that of $ga$.

\begin{thm}\label{thm:fixed}
Let $G$ be a finite solvable group of symmetries of $V$ that preserve the inner product.
\begin{enumerate}[label=(\alph*),itemsep=2pt,topsep=4pt]
	\item The fixed points $V^G$ form a simple, unitary, rational and $C_2$-cofinite VOA \cite{DongLin:2014,Miyamoto:2015,McRae:2021rat}.
	\item For $g\in G$, the number of irreducible $g$-twisted modules is the number of irreducible modules of $V$ that are preserved by $g$ \cite{DongLiMason:2000,DongRenXu:2017}.
	\item Take one irreducible twisted module $M$ from each set of modules that $G$ permutes, for all $g\in G$ including $g=1$. Decompose the states of $M$ into irreducible representations of its stabilizer. Each irreducible representation that occurs gives one irreducible module of $V^G$, formed by the copies of this representation in $M$. All irreducible modules of $V^G$ arise in this way, and they are different from each other \cite{DongRenXu:2017,DongNgRen:2025}.
\end{enumerate}
\end{thm}

\noindent For a group of order two, part (c) is the rule of Section~\ref{sec:fixed}: an exchanged pair of modules has a trivial stabilizer and gives one module, and a preserved module has the stabilizer $G$ and gives two. A group is solvable if it can be built up in steps from abelian groups, which is true for the groups of order two and for $S_3$. In general the stabilizer acts only up to phases, but for these groups the phases can be removed.

To apply the theorem we need symmetries of a lattice VOA $V_L$. This VOA is generated by $c$ free bosons, that is, the currents in the directions of $L$, and by a state $\e^\alpha$ of weight $\frac12(\alpha,\alpha)$ for each $\alpha\in L$. Let $g_0$ be a symmetry of the lattice, that is, a linear map of $L$ onto itself that preserves the inner product. It acts on the free bosons as on the directions of $L$. For the other generators we would like to use the map $\e^\alpha\mapsto\e^{g_0\alpha}$. However, the operator products of the $\e^\alpha$ contain signs, and $g_0$ need not respect them. So we must allow phases in this map. One can choose these phases such that $\e^\alpha\mapsto\e^\alpha$ for all $\alpha$ with $g_0\alpha=\alpha$ \cite{Lepowsky:1985}. The resulting symmetry $\hat g_0$ is called a \emph{standard lift} of $g_0$. It can be combined with a symmetry that only changes phases, and this gives all the symmetries that we use,
\begin{equation}
	g=\e^{2\pi i\beta_{(0)}}\,\hat g_0,\qquad \e^{2\pi i\beta_{(0)}}\colon\ \e^\alpha\mapsto\e^{2\pi i(\beta,\alpha)}\,\e^\alpha,
	\label{eq:shiftlift}
\end{equation}
where $\beta$ is a vector with rational coordinates that is fixed by $g_0$, and $\beta_{(0)}$ is the zero mode of the free boson in the direction $\beta$. These are the phases by which the two symmetries for the candidates \Nos~\nr{392} and \nr{593} differ. We call $\beta$ the \emph{shift}. All these symmetries preserve the inner product of $V_L$.

Next we need the weights in the twisted modules of $g$. They follow from the free bosons, because a twisted module is built from their lowest states by the action of their modes \cite{Lepowsky:1985,BakalovKac:2004,Dong:1994}. If $g_0$ has order $n$, we combine the bosons into eigenvectors of $g_0$. A boson with the eigenvalue $\e^{2\pi ik/n}$ is multiplied by this phase when it is carried around the origin, so its modes are labeled by $-\frac kn+\Z$ instead of $\Z$. This changes the zero-point energy, and the lowest state is raised by $\frac{k(n-k)}{4n^2}$, which is $\frac1{16}$ for $n=2$ and $k=1$. The bosons with eigenvalue $1$ have integer modes, and their zero modes measure a momentum $\nu$. Let $L^*$ be the dual lattice. For $\lambda\in L^*$ we write $\lambda_\parallel$ for its orthogonal projection onto the directions fixed by $g_0$, and $L_\parallel$ and $L^*_\parallel$ for the projections of all vectors of $L$ and $L^*$. By the argument of Section~\ref{sec:fixed}, the shift $\beta$ is added to the momenta. The possible ones are the vectors $\lambda_\parallel+\beta$ with $\lambda\in L^*$, and two of them belong to the same irreducible module only if they differ by an element of $L_\parallel$. The weights of a twisted module therefore have the form
\begin{equation}
	\sum_{k=1}^{n-1}\frac{k(n-k)}{4n^2}\,m_k+\frac12|\nu|^2+\frac jn,\qquad \nu\in\lambda_\parallel+\beta+L_\parallel,\quad j=0,1,2,\dots,
	\label{eq:twistgeneral}
\end{equation}
where $m_k$ is the number of directions with the eigenvalue $\e^{2\pi ik/n}$. The first term is the zero-point energy, the second the energy of the momentum, and the third the energy of the modes that act on the lowest states. For $n=2$ the sum is $\frac m{16}$, where $m$ is the number of reversed directions. For $n=3$ the eigenvalues $\e^{\pm2\pi i/3}$ occur equally often, say $p$ times each, and the sum is $\frac p9$. If $g_0=1$, only the momenta are changed, and the twisted modules are lattice modules $V_{\lambda+\beta+L}$ with shifted labels \cite{Li:1997}.

We now turn to groups of order two. Given a map $g_0$ with $g_0^2=1$, we have to know for which shifts the symmetry $g$ has order two as well. This is not automatic, because even for $\beta=0$ the phases can lead to $g^2\neq1$.

\begin{lem}\label{lem:liftorder}
Let $g_0^2=1$. The symmetry $g$ in \eqref{eq:shiftlift} satisfies $g^2=1$ if and only if $2(\beta,\alpha)+\frac12(\alpha,g_0\alpha)$ is an integer for all $\alpha\in L$. It is enough to check this for a basis of $L$.
\end{lem}
\noindent\emph{Proof.} Let $\hat g_0\e^\alpha=\eta\,\e^{g_0\alpha}$ and $\hat g_0\e^{g_0\alpha}=\eta'\,\e^\alpha$ with phases $\eta$ and $\eta'$. The leading term of the operator product of $\e^\alpha$ and $\e^{g_0\alpha}$ is proportional to $\e^{\alpha+g_0\alpha}$, and it is multiplied by $(-1)^{(\alpha,g_0\alpha)}$ if the two factors are exchanged. The vector $\alpha+g_0\alpha$ is fixed by $g_0$, so $\hat g_0$ leaves this term unchanged. On the other hand, $\hat g_0$ exchanges the factors and multiplies them by $\eta\eta'$. Hence $\eta\eta'=(-1)^{(\alpha,g_0\alpha)}$, and this is the phase by which $\hat g_0^2$ multiplies $\e^\alpha$. The shift contributes the phase $\e^{4\pi i(\beta,\alpha)}$ to $g^2$. The product of the two phases is $1$ exactly when the expression in the lemma is an integer. This expression is additive in $\alpha$ modulo $1$, because $(\alpha,g_0\alpha')=(g_0\alpha,\alpha')$ is an integer.\qed

\noindent With this condition satisfied, the theorem gives a complete list of the modules and a formula for the number of currents. These are the numbers that we compare with the candidate. We write $\det L$ for the determinant of the Gram matrix of $L$, which is the number of irreducible modules of $V_L$. The symmetry $g$ turns the module $V_{\lambda+L}$ into $V_{g_0\lambda+L}$.

\begin{lem}\label{lem:involution}
Let $g$ be as in \eqref{eq:shiftlift} with $g^2=1$ and $g_0\neq1$. Let $m$ be the number of directions reversed by $g_0$, and let $s$ be the number of irreducible modules of $V_L$ that are preserved by $g$. The fixed points of $g$ have the following irreducible modules.
\begin{enumerate}[label=(\alph*),itemsep=2pt,topsep=4pt]
	\item Two exchanged modules $V_{\lambda+L}$ and $V_{g_0\lambda+L}$ give one module, of weight $\frac12|\lambda|^2$ modulo $1$.
	\item A preserved module $V_{\lambda+L}$ gives two modules, both of weight $\frac12|\lambda|^2$ modulo $1$.
	\item There are $s$ twisted modules. Each gives two modules, of weights $w$ and $w+\frac12$ modulo $1$, where $w=\frac m{16}+\frac12|\lambda_\parallel+\beta|^2$ for some $\lambda\in L^*$.
\end{enumerate}
The number of modules is $\frac12\det L+\frac72s$. If $R$ is the number of vectors of norm $2$ in $L$, the number of currents is
\begin{equation}
	c-m+\frac12\Bigl(R+\sum_\alpha\e^{2\pi i(\beta,\alpha)}\Bigr),
	\label{eq:fixedcurrents}
\end{equation}
where the sum runs over the vectors $\alpha$ of norm $2$ with $g_0\alpha=\alpha$.
\end{lem}
\noindent\emph{Proof.} The list follows from Theorem~\ref{thm:fixed} and \eqref{eq:twistgeneral}, if both eigenvalues $\pm1$ of $g$ occur in every preserved and every twisted module. A twisted module is always preserved by $g$, as explained above, so $g$ acts on it. Take a current with $g=-1$, which exists because $g_0\neq1$. In a preserved module, a mode of this current that raises the weight maps no state to zero, and it changes the eigenvalue of $g$. So both eigenvalues occur. In a twisted module the modes of this current change the weight by half-integers, so the module contains weights $w$ and $w+\frac12$ modulo $1$. Each irreducible module of the fixed points has weights in only one of these two classes, so again there are two. The number of modules is $\frac12(\det L-s)+2s+2s$. Of the currents of $V_L$, $c-m$ of the $c$ directions are invariant. The states $\e^\alpha$ of weight one with $g_0\alpha\ne\alpha$ are exchanged in pairs, and each pair contains one invariant combination. A state $\e^\alpha$ with $g_0\alpha=\alpha$ is invariant if $\e^{2\pi i(\beta,\alpha)}=1$, and otherwise this phase is $-1$. This gives \eqref{eq:fixedcurrents}.\qed

\noindent The simplest case is $V_L^+$, where $g_0=-1$, $\beta=0$ and $m=c$. Then no direction is fixed, there is no momentum, and $w=\frac c{16}$. A module $V_{\lambda+L}$ is preserved if $2\lambda\in L$. These modules were first classified in \cite{DongNagatomo:1999,AbeDong:2004}. The smallest example is \voa{92}, where the subscript is the Gram matrix of $L$. The lattice has determinant $7$, and the seven modules of $V_L$ have the weights $0,\frac17,\frac17,\frac27,\frac27,\frac47,\frac47$ modulo $1$. Only the first is preserved. The lemma gives $\frac72+\frac72=7$ modules, of weights $0,1,\frac17,\frac27,\frac47,\frac18,\frac58$. The lattice has two vectors of norm $2$, so there is one current. All of this agrees with \cand{92}.

Table~\ref{tab:involutions} lists the eleven symmetries that reverse only some of the directions. For these the momenta matter, and we have to know which of the possible momenta belong to which twisted module. If only the module $V_L$ is preserved, $L_\parallel$ is all of $L^*_\parallel$, so there is no choice of momenta.\footnote{The vectors $\lambda$ and $g_0\lambda$ have the same projection, so $L^*_\parallel/L_\parallel$ has at most as many elements as the quotient of $L^*/L$ by the subgroup of all $\lambda-g_0\lambda$. This subgroup is the image of the map $1-g_0$ on the finite group $L^*/L$, so the quotient has as many elements as the kernel of the map. The kernel consists of the $s$ preserved elements.} If two modules are preserved, there are two twisted modules, and we compute $w$ for all possible momenta. Only $w$ modulo $\frac12$ matters, because each twisted module gives both $w$ and $w+\frac12$. Two different values, $0$ and $\frac14$, are found only for \cand{392}. If both twisted modules had the same value, the weights would not belong to any known modular datum. Hypothesis~\ref{hyp:atlas} excludes this, so the two values are different. It remains to see that the maps in the table are symmetries of the lattice and that the shifts are allowed. A lattice $L=R[i;N]$ is generated by the roots and $\gamma$, and $\gamma=\gamma_R+\gamma_u$, where $\gamma_R$ is $-\omega_i$, or the sum of two such terms if $R$ has two parts, and $\gamma_u$ is a multiple of $u$. For the two lattices without $\gamma$ the maps are symmetries of the root systems. All other maps in the table reverse $u$ and send $\gamma_R$ to $-\gamma_R$ up to an element of the root lattice, so they send $\gamma$ to $-\gamma$ up to such an element, which is in $L$. For $D_6$ and $E_7$ this holds even though $r_u$ fixes $\gamma_R$, because $2\omega_i$ is in the root lattice. In these cases Lemma~\ref{lem:liftorder} also explains the shift. We have $(\gamma,r_u\gamma)=2(\omega_i,\omega_i)-N=3-N$, which is odd, so $\beta=0$ is not allowed, and $2(\beta,\gamma)$ must be a half-integer. The shifts in the table satisfy this condition. In the other cases $\beta=0$ satisfies the condition of the lemma. For all $30$ candidates in this part we compute the weights and the number of currents exactly from the Gram matrix of the lattice, and they agree with those of the candidate.

\begin{table}[H]\centering\small\renewcommand{\arraystretch}{1.25}
\begin{tabular}{@{}l l l c c c@{}}\toprule
Candidate & Lattice & Reversed Directions & $m$ & $s$ & $w$ \\\midrule
\nr{33} & $E_6$ & two from $\varphi$ & $2$ & $1$ & $\frac18$ \\
\nr{188} & $D_5[5;4]$ & one from $\varphi$, and $u$ & $2$ & $1$ & $\frac18$ \\
\nr{319} & $A_1\oplus E_6$ & two from $\varphi$, and $A_1$ & $3$ & $2$ & $\frac3{16}$ \\
\nr{346} & $E_6[1;4]$ & two from $\varphi$, and $u$ & $3$ & $2$ & $\frac3{16}$ \\
\nr{252} & $A_1E_6[1,1;4]$ & two from $\varphi$, $A_1$ and $u$ & $4$ & $1$ & $\frac14$ \\
\nr{361} & $D_7[7;6]$ & three coordinates of $D_7$, and $u$ & $4$ & $1$ & $\frac14$ \\
\nr{392} & $D_6[6;4]$ & $u$, with $\beta=\frac12\omega_6$ & $1$ & $2$ & $0,\frac14$ \\
\nr{593} & $D_6[6;4]$ & $u$, with $\beta=\frac12\omega_1$ & $1$ & $2$ & $\frac3{16}$ \\
\nr{44} & $E_7[7;4]$ & $u$, with $\beta=\frac12\omega_7$ & $1$ & $1$ & $\frac14$ \\
\nr{253} & $E_7[7;8]$ & $u$, with $\beta=\frac12\omega_7$ & $1$ & $1$ & $\frac14$ \\
\nr{362} & $E_7[7;10]$ & $u$, with $\beta=\frac12\omega_7$ & $1$ & $1$ & $\frac14$ \\\bottomrule
\end{tabular}
\caption{The symmetries of order two that reverse only some directions, in the notation of Table~\ref{tab:fixed}. Here $m$ is the number of reversed directions, $s$ is the number of preserved modules, and the number $w$ of Lemma~\ref{lem:involution} is given modulo $\frac12$. The shift $\beta$ is zero if it is not given.}
\label{tab:involutions}
\end{table}

We now turn to the groups $S_3$. To specify one, we need a symmetry $\theta$ of order three and a symmetry $\rho$ of order two with $\rho\theta\rho=\theta^{-1}$. We first give them for the six candidates and then count the modules.

For the lattice $E_8$ we use coordinates. The lattice consists of the vectors of $\Z^8$ whose coordinates have an even sum, and of these vectors shifted by $(\frac12,\dots,\frac12)$. Let $\rho$ be the standard lift of the map $\rho_0$ that reverses the first four coordinates. By Lemma~\ref{lem:liftorder} it has order two, because $(\alpha,\rho_0\alpha)$ is even for all $\alpha\in E_8$. Let $\theta=\e^{2\pi i\beta_{(0)}}$ with $\beta=\frac13v$, where $v$ is a vector of $E_8$ whose last four coordinates vanish. Then $\theta$ has order three, and $\rho\theta\rho=\theta^{-1}$ because $\rho$ reverses $v$. The candidates \Nos~\nr{142}, \nr{143} and \nr{164} belong, in this order, to
\begin{equation}
	v=(1,1,0,0,0,0,0,0),\quad(2,0,0,0,0,0,0,0),\quad(2,1,1,0,0,0,0,0),
	\label{eq:s3vectors}
\end{equation}
which have norm $2$, $4$ and $6$. The weights in the $\theta$-twisted module are $\frac1{18}(v,v)$ plus multiples of $\frac13$, and the other weights are those in \eqref{eq:s3example}.

For the lattice $D_4$, let $\alpha_2$ be the simple root in the center of the Dynkin diagram. The map of the lattice that belongs to $\theta$ is triality, which fixes $\alpha_2$ and permutes the others by $\alpha_1\mapsto\alpha_3\mapsto\alpha_4\mapsto\alpha_1$. For $\rho$ we use the map $\alpha_3\leftrightarrow\alpha_4$, which exchanges these two roots and fixes $\alpha_1$ and $\alpha_2$, or this map multiplied by $-1$. The three cases are
\begin{equation}
	\renewcommand{\arraystretch}{1.3}
	\begin{array}{ccccc}
		\toprule
		\text{Candidate}&\text{Shift of }\theta&\text{Map for }\rho&\theta\text{-twisted}&\rho\text{-twisted}\\\midrule
		\nr{494}&\frac13\alpha_2&-(\alpha_3\leftrightarrow\alpha_4)&\frac29&\frac3{16},\frac5{16}\\
		\nr{495}&0&-(\alpha_3\leftrightarrow\alpha_4)&\frac19&\frac3{16},\frac5{16}\\
		\nr{496}&0&\alpha_3\leftrightarrow\alpha_4&\frac19&\frac1{16},\frac7{16}\\\bottomrule
	\end{array}
	\label{eq:d4cases}
\end{equation}
where $\rho$ has no shift. The last two columns give the weights of the twisted modules, modulo $\frac13$ and modulo $\frac12$. They follow from \eqref{eq:twistgeneral}. For $\theta$ this is $\frac p9+\frac12|\beta|^2$ with $p=1$, and for $\rho$ the two values come from the different possible momenta. To verify that $\theta^3$, $\rho^2$ and $(\theta\rho)^2$ act trivially, we compute the phases of the lifts explicitly for a basis of the lattice.

By Theorem~\ref{thm:fixed}(c), a twisted module gives one module of the fixed points for each irreducible representation of its stabilizer that occurs in it. So before we count, we show that all of them occur. For the stabilizers of order two this was done in the proof of Lemma~\ref{lem:involution}. The $\theta$-twisted module has the stabilizer $\{1,\theta,\theta^{-1}\}$, which has three irreducible representations. Its weights take three different values modulo $1$, which differ by multiples of $\frac13$. For $D_4$ this follows from the bosons with modes in $\pm\frac13+\Z$. For $E_8$ it follows from the weights $\frac12|\beta+\alpha|^2=\frac12|\beta|^2+(\beta,\alpha)+\frac12|\alpha|^2$, since $(\beta,\alpha)$ takes the values $0,\frac13,\frac23$ modulo $1$. The weights in one module of the fixed points differ by integers, so there are three modules. The last case is $V_L$ itself, with the stabilizer $S_3$. The vacuum gives the trivial representation, and the states on which $\theta$ is not $1$ give the two-dimensional one. For the sign representation we need a state with $\theta=1$ and $\rho=-1$. For $E_8$ the current in the direction $v$ is such a state, and for the candidates \Nos~\nr{494} and \nr{495} the current in the direction $\alpha_2$. For \cand{496}, let $a_+$ and $a_-$ be the currents with $\theta=\e^{\pm2\pi i/3}$ in the two directions that triality rotates, scaled such that $\rho$ exchanges them, and let $a_{\pm,-n}$ be their modes that raise the weight by $n$. Then $(a_{+,-2}\,a_{-,-1}-a_{-,-2}\,a_{+,-1})$ acting on the vacuum gives such a state: it is invariant under $\theta$, and $\rho$ changes its sign because it exchanges $a_+$ and $a_-$.

Now we can count the modules. The VOA $V_{E_8}$ has only one irreducible module, and we obtain the $3+2+3=8$ modules of \eqref{eq:s3example}. The VOA $D_{4,1}$ has four, the VOA itself and three modules of lowest weight $\frac12$, which triality permutes. The first gives three modules of the fixed points with integer weights. The three others are permuted by $S_3$, and each is preserved by one of the elements of order two, so together they give two modules, of weight $\frac12$ modulo $1$. The element $\rho$ preserves $D_{4,1}$ and one of the three others, so there are two $\rho$-twisted modules, and each of them gives two modules. The element $\theta$ preserves only $D_{4,1}$, so there is one $\theta$-twisted module, which gives three. In total there are $3+2+4+3=12$ modules. Each of the two $\rho$-twisted modules has one of the two weights in the last column of \eqref{eq:d4cases}. As for \cand{392}, Hypothesis~\ref{hyp:atlas} implies that both weights occur. For all six candidates the resulting weights are those of the candidate, and no other candidate has the same modular datum.

Finally, we show that the modules of all these fixed points are unitary, as our definition of a VOA requires. By Theorem~\ref{thm:fixed}(c) they are contained in the twisted modules of $V_L$, so it is enough to consider those.

\begin{lem}\label{lem:twistedunitary}
All irreducible $g$-twisted modules of $V_L$ are unitary for the symmetries $g$ in \eqref{eq:shiftlift}.
\end{lem}
\noindent\emph{Proof.} The idea is that a known construction gives the twisted modules with some of the momenta, and that we reach the other momenta by a change of variables. Lam constructs unitary $g$-twisted modules, and these are all irreducible ones whose momenta lie in $\beta+L_\parallel$ \cite[Lem.~3.8]{Lam:2023}. The other irreducible modules have momenta in $\beta+\lambda_\parallel+L_\parallel$ with $\lambda\in L^*$. We obtain them from the same result for the symmetry $g'=\e^{2\pi i(\lambda_\parallel)_{(0)}}g$, which has the shift $\beta+\lambda_\parallel$. It is enough to show that $g'=ugu^{-1}$ for some $u=\e^{2\pi i\gamma_{(0)}}$. If we let the field of $ua$ act in place of the field of $a$, the $g'$-twisted modules then become $g$-twisted modules. They have the same momenta, since $u$ does not change the free bosons, and they remain unitary, since $u$ preserves the inner product.

To find $\gamma$, note that $ugu^{-1}$ multiplies $\e^\alpha$ by the additional phase $\e^{2\pi i(\gamma,g_0\alpha-\alpha)}$. So we need $(\gamma,g_0\alpha-\alpha)=(\lambda_\parallel,\alpha)$ modulo $1$ for all $\alpha\in L$. If $g_0\alpha=\alpha$, the left-hand side vanishes, and the right-hand side is $(\lambda,\alpha)$, which is an integer. The right-hand side, taken modulo $1$, therefore depends only on $g_0\alpha-\alpha$. It defines an additive function on the lattice of these differences. Such a function can be written as the inner product with a vector $\gamma$, whose values are prescribed on a basis of this lattice.\qed

\noindent The lattices that we call $\Lambda_n$ have the following Gram matrices. Several candidates use the same lattice with different symmetries. For the candidates \Nos~\nr{92}, \nr{186}, \nr{343} and \nr{344} the Gram matrix is part of the name in Appendix~\ref{app:candidates}. The basis consists of the simple roots of $R$ in the order $\alpha_1,\alpha_2,\dots$, followed by $\gamma$. So the matrix without its last row and column is the Cartan matrix of $R$, and the entry in the lower right corner is $N$. In $D_n$ the root $\alpha_n$ is attached to $\alpha_{n-2}$ of the chain $\alpha_1,\dots,\alpha_{n-1}$, and in $E_n$ the root $\alpha_2$ is attached to $\alpha_4$ of the chain $\alpha_1,\alpha_3,\alpha_4,\dots,\alpha_n$.
\begin{equation}
	\setlength{\arraycolsep}{2pt}
	\begin{array}{@{}r@{\;}c@{\;}l@{\quad}r@{\;}c@{\;}l@{}}
		\begin{array}{@{}r@{}}\Lambda_{44}=\Lambda_{56}\\E_7[7;4]\end{array} & = & \left(\begin{smallmatrix}2&0&-1&0&0&0&0&0\\0&2&0&-1&0&0&0&0\\-1&0&2&-1&0&0&0&0\\0&-1&-1&2&-1&0&0&0\\0&0&0&-1&2&-1&0&0\\0&0&0&0&-1&2&-1&0\\0&0&0&0&0&-1&2&-1\\0&0&0&0&0&0&-1&4\end{smallmatrix}\right) & \begin{array}{@{}r@{}}\Lambda_{128}\\E_7[7;6]\end{array} & = & \left(\begin{smallmatrix}2&0&-1&0&0&0&0&0\\0&2&0&-1&0&0&0&0\\-1&0&2&-1&0&0&0&0\\0&-1&-1&2&-1&0&0&0\\0&0&0&-1&2&-1&0&0\\0&0&0&0&-1&2&-1&0\\0&0&0&0&0&-1&2&-1\\0&0&0&0&0&0&-1&6\end{smallmatrix}\right) \\\noalign{\vskip 9pt}
		\begin{array}{@{}r@{}}\Lambda_{253}=\Lambda_{315}\\E_7[7;8]\end{array} & = & \left(\begin{smallmatrix}2&0&-1&0&0&0&0&0\\0&2&0&-1&0&0&0&0\\-1&0&2&-1&0&0&0&0\\0&-1&-1&2&-1&0&0&0\\0&0&0&-1&2&-1&0&0\\0&0&0&0&-1&2&-1&0\\0&0&0&0&0&-1&2&-1\\0&0&0&0&0&0&-1&8\end{smallmatrix}\right) & \begin{array}{@{}r@{}}\Lambda_{362}=\Lambda_{451}\\E_7[7;10]\end{array} & = & \left(\begin{smallmatrix}2&0&-1&0&0&0&0&0\\0&2&0&-1&0&0&0&0\\-1&0&2&-1&0&0&0&0\\0&-1&-1&2&-1&0&0&0\\0&0&0&-1&2&-1&0&0\\0&0&0&0&-1&2&-1&0\\0&0&0&0&0&-1&2&-1\\0&0&0&0&0&0&-1&10\end{smallmatrix}\right) \\\noalign{\vskip 9pt}
		\begin{array}{@{}r@{}}\Lambda_{129}\\D_7[7;4]\end{array} & = & \left(\begin{smallmatrix}2&-1&0&0&0&0&0&0\\-1&2&-1&0&0&0&0&0\\0&-1&2&-1&0&0&0&0\\0&0&-1&2&-1&0&0&0\\0&0&0&-1&2&-1&-1&0\\0&0&0&0&-1&2&0&0\\0&0&0&0&-1&0&2&-1\\0&0&0&0&0&0&-1&4\end{smallmatrix}\right) & \begin{array}{@{}r@{}}\Lambda_{361}=\Lambda_{450}\\D_7[7;6]\end{array} & = & \left(\begin{smallmatrix}2&-1&0&0&0&0&0&0\\-1&2&-1&0&0&0&0&0\\0&-1&2&-1&0&0&0&0\\0&0&-1&2&-1&0&0&0\\0&0&0&-1&2&-1&-1&0\\0&0&0&0&-1&2&0&0\\0&0&0&0&-1&0&2&-1\\0&0&0&0&0&0&-1&6\end{smallmatrix}\right) \\\noalign{\vskip 9pt}
		\begin{array}{@{}r@{}}\Lambda_{449}\\A_7[3;4]\end{array} & = & \left(\begin{smallmatrix}2&-1&0&0&0&0&0&0\\-1&2&-1&0&0&0&0&0\\0&-1&2&-1&0&0&0&-1\\0&0&-1&2&-1&0&0&0\\0&0&0&-1&2&-1&0&0\\0&0&0&0&-1&2&-1&0\\0&0&0&0&0&-1&2&0\\0&0&-1&0&0&0&0&4\end{smallmatrix}\right) & \begin{array}{@{}r@{}}\Lambda_{252}=\Lambda_{314}\\A_1E_6[1,1;4]\end{array} & = & \left(\begin{smallmatrix}2&0&0&0&0&0&0&-1\\0&2&0&-1&0&0&0&-1\\0&0&2&0&-1&0&0&0\\0&-1&0&2&-1&0&0&0\\0&0&-1&-1&2&-1&0&0\\0&0&0&0&-1&2&-1&0\\0&0&0&0&0&-1&2&0\\-1&-1&0&0&0&0&0&4\end{smallmatrix}\right) \\\noalign{\vskip 9pt}
		\begin{array}{@{}r@{}}\Lambda_{392}=\Lambda_{593}\\{}=\Lambda_{594}\\D_6[6;4]\end{array} & = & \left(\begin{smallmatrix}2&-1&0&0&0&0&0\\-1&2&-1&0&0&0&0\\0&-1&2&-1&0&0&0\\0&0&-1&2&-1&-1&0\\0&0&0&-1&2&0&0\\0&0&0&-1&0&2&-1\\0&0&0&0&0&-1&4\end{smallmatrix}\right) & \begin{array}{@{}r@{}}\Lambda_{346}=\Lambda_{348}\\E_6[1;4]\end{array} & = & \left(\begin{smallmatrix}2&0&-1&0&0&0&-1\\0&2&0&-1&0&0&0\\-1&0&2&-1&0&0&0\\0&-1&-1&2&-1&0&0\\0&0&0&-1&2&-1&0\\0&0&0&0&-1&2&0\\-1&0&0&0&0&0&4\end{smallmatrix}\right) \\\noalign{\vskip 9pt}
		\begin{array}{@{}r@{}}\Lambda_{187}=\Lambda_{188}\\D_5[5;4]\end{array} & = & \left(\begin{smallmatrix}2&-1&0&0&0&0\\-1&2&-1&0&0&0\\0&-1&2&-1&-1&0\\0&0&-1&2&0&0\\0&0&-1&0&2&-1\\0&0&0&0&-1&4\end{smallmatrix}\right) & \begin{array}{@{}r@{}}\Lambda_{342}\\A_5[3;4]\end{array} & = & \left(\begin{smallmatrix}2&-1&0&0&0&0\\-1&2&-1&0&0&0\\0&-1&2&-1&0&-1\\0&0&-1&2&-1&0\\0&0&0&-1&2&0\\0&0&-1&0&0&4\end{smallmatrix}\right) \\\noalign{\vskip 9pt}
		\begin{array}{@{}r@{}}\Lambda_{251}\\A_3[1;4]\end{array} & = & \left(\begin{smallmatrix}2&-1&0&-1\\-1&2&-1&0\\0&-1&2&0\\-1&0&0&4\end{smallmatrix}\right) & \begin{array}{@{}r@{}}\Lambda_{363}\\A_1A_2[1,1;4]\end{array} & = & \left(\begin{smallmatrix}2&0&0&-1\\0&2&-1&-1\\0&-1&2&0\\-1&-1&0&4\end{smallmatrix}\right) \\\noalign{\vskip 9pt}
		\begin{array}{@{}r@{}}\Lambda_{595}\\A_2[1;4]\end{array} & = & \left(\begin{smallmatrix}2&-1&-1\\-1&2&0\\-1&0&4\end{smallmatrix}\right)
	\end{array}
	\label{eq:grams}
\end{equation}
\subsection{Inner Orbifolds}\label{app:inner}

Section~\ref{sec:inner} explained why an orbifold by an inner symmetry keeps the modular datum. We now prove this for all groups in Table~\ref{tab:inner} at once. The idea is to collect one twisted module for each element of the group, to combine them into one large algebra, and to take the invariant states of this algebra. The proof has to show three things: the twisted modules can be multiplied associatively, the result has the modular datum of $V$, and it is unitary. We first describe the twisted modules, then state and prove the theorem, and finally check its conditions for the $16$ candidates.

Let $x$ be a current whose zero mode is self-adjoint and has rational eigenvalues, for example a rational combination of the coroots in the usual Cartan subalgebra of an affine VOA. Let $g=\e^{2\pi ix_{(0)}}$ have finite order. For every module $M$ of $V$ there is a $g$-twisted module on the same space, in which the field of a state $a$ is replaced by the field of
\begin{equation}
	z^{x_{(0)}}\exp\Bigl(-\sum_{m\ge1}\frac{x_{(m)}}m(-z)^{-m}\Bigr)a.
	\label{eq:lidelta}
\end{equation}
Here $x_{(m)}$ is the mode of $x$ that lowers the weight by $m$. On a state of charge $t$ the first factor is $z^t$, which is multiplied by $\e^{2\pi it}$ when $z$ is carried around the origin, as it must be in a $g$-twisted module. The second factor ensures that the new fields have the operator products of $V$ \cite{Li:1997}. This twisted module is denoted by $\Delta(x)M$. Every irreducible $g$-twisted module is of this form for exactly one irreducible $M$ \cite{DongLiMason:1996}. A state of weight $w$ and charge $t$ in $M$ has the weight $w+t+\frac\kappa2$ in $\Delta(x)M$, as in \eqref{eq:innerweight}.

If $M$ is unitary, then so is $\Delta(x)M$ with the same inner product. To see this, let $\phi$ be the antilinear map that sends a state of $V$ to the state of the conjugate field. A twisted or untwisted module is unitary if the adjoint of the field of $a$ at the point $z$ is the field of $\e^{\bar zL_1}(-\bar z^{-2})^{L_0}\phi a$ at the point $\bar z^{-1}$ \cite{Gui:2024}. Since $x_{(0)}$ is self-adjoint, $\phi(x)=-x$. If we write $\Delta(x,z)$ for the operator in front of $a$ in \eqref{eq:lidelta}, the commutator $[L_1,x_{(m)}]=-m\,x_{(m+1)}$ gives
\begin{equation}
	\e^{\bar zL_1}(-\bar z^{-2})^{L_0}\phi\,\Delta(x,z)=\Delta(x,\bar z^{-1})\,\e^{\bar zL_1}(-\bar z^{-2})^{L_0}\phi.
	\label{eq:deltaunitary}
\end{equation}
So the condition for the fields of $M$ implies the condition for those of $\Delta(x)M$.

Twisted modules have fusion products. The product of a $g$-twisted and a $b$-twisted module is $gb$-twisted \cite{McRae:2021}.\footnote{Our $g$-twisted modules are called $g^{-1}$-twisted in \cite{McRae:2021,Gui:2024}. For groups that are not abelian this reverses the order of products, and we order the factors of $\boxtimes$ accordingly.} For the modules above, $\Delta(x)M\cong\Delta(x)V\boxtimes M$, and $\Delta(x)V\boxtimes\Delta(y)V\cong\Delta(x+y)V$ if $x$ and $y$ lie in the same Cartan subalgebra \cite{DongLiMason:1996}. So $\Delta(x)V$ has the inverse $\Delta(-x)V$. We call a twisted module with an inverse \emph{invertible}. For $g=1$ the invertible modules are the simple currents. Two examples will be needed. If $x$ is an integer combination of coroots, then $\Delta(x)V\cong V$, because $\Delta(x)$ acts as a translation in the affine Weyl group. If the root of $A_{1,k}$ has the charge $1$ under $x$, then $\Delta(x)$ turns $L(0)$ into the simple current $L(k)$ \cite{Li:1997}.

For each $g\in G$ we now choose an invertible $g$-twisted module $D_g$, with $D_1=V$, such that $D_g\boxtimes D_b\cong D_{gb}$. To obtain an algebra, we have to choose an isomorphism for each of these products. The two ways to multiply three factors, $(D_g\boxtimes D_b)\boxtimes D_c$ and $D_g\boxtimes(D_b\boxtimes D_c)$, can then differ by a phase $\Omega(g,b,c)$. If we multiply the isomorphisms by phases, $\Omega$ changes. The possible functions $\Omega$ up to such changes form a finite group, the cohomology group $H^3(G,\C^\times)$. The class of $\Omega$ in this group is called the \emph{anomaly}. If it is zero, we can make all phases $\Omega$ equal to $1$, and the product is associative. The theorem says that this can be read off from the weights.

\begin{thm}\label{thm:inner}
Let $G$ be a finite solvable group of symmetries $\e^{2\pi ix_{(0)}}$ of $V$ with currents $x$ as above, which may be different for each element and need not commute. Let $D_g$, $g\in G$, be invertible $g$-twisted modules with $D_1=V$ such that
\begin{enumerate}[label=(\roman*),itemsep=2pt,topsep=4pt]
	\item $D_g\boxtimes D_b\cong D_{gb}$, and $b$ turns $D_g$ into $D_{bgb^{-1}}$, for all $g,b\in G$;
	\item if $g$ has order $n$, the weights of $D_g$ are multiples of $\frac1n$;
	\item a class in $H^3(G,\C^\times)$ is zero if it is zero on every cyclic subgroup of $G$.
\end{enumerate}
Then $\bigoplus_gD_g$ has an associative product and an action of $G$ that respects it. The invariant states form a VOA $V/\!/G$, which contains $V^G$ and has the same stress tensor and the same modular datum as $V$. It is unitary, and so are its modules.
\end{thm}
\noindent\emph{Proof.} We begin with the product. By (iii) it is enough to consider the cyclic group generated by one element $g$ of order $n$. The modes of the fields of $V$ change the weights in $D_g$ by all multiples of $\frac1n$ modulo $1$, so by (ii) $D_g$ contains states of integer weight. They form a simple current $P$ of the fixed points of $g$ \cite{CarnahanMiyamoto:2016,McRae:2021}. The weight of a power $P^j$ is $j^2$ times that of $P$ modulo $1$, so it is an integer. The power $P^n$ is contained in $D_1=V$. Since all powers have integer weight, it receives no phase when it is moved around $P$. This phase is the eigenvalue of $g$, because $P$ lies in a $g$-twisted module. So $g=1$ on $P^n$, which therefore consists of the invariant states of $V$ and is the trivial power. By Theorem~\ref{thm:sce} the sum of the powers of $P$ is a VOA. {We use only the existence of this extension here.} Its product is associative, and it determines isomorphisms $D_{g^i}\boxtimes D_{g^j}\cong D_{g^{i+j}}$ without phases $\Omega$. So the anomaly is zero on every cyclic subgroup, and by (iii) it is zero.

The product still depends on the order of the factors, and this tells us how $G$ must act. Moving $D_g$ past $D_b$ turns $D_b$ into $D_{gbg^{-1}}$, and we let $g$ act on $D_b$ such that $D_g\boxtimes D_b\cong D_{gb}\cong D_{gbg^{-1}}\boxtimes D_g$ is compatible with the products. The exchange of twisted modules is compatible with fusion \cite{McRae:2021,EtingofNikshychOstrik:2010}, so the action respects the products. By this definition, exchanging a state of $D_g$ with a state $u$ of $D_b$ replaces $u$ by $gu$. For invariant states the order therefore does not matter, as is required for the fields of a VOA. Moreover $g$ acts on $D_g$ itself as $\e^{2\pi iL_0}$, because both operators act in the same way on the fields of $V$ and both are $1$ on $P$: the weights of $P$ are integers, and two factors $P$ are exchanged without a phase, because the powers of $P$ form a VOA. So all invariant states have integer weight, and they form a VOA. It is an extension of $V^G$, which is rational and $C_2$-cofinite by Theorem~\ref{thm:fixed}. The extension is simple, because it is unitary, as shown below, and the vacuum is its only state of weight $0$. Indeed, a state of weight $0$ in $D_g$ with $g\neq1$ would be translation invariant, so the fields of $V$ would be single-valued around it, which is impossible. So it is rational \cite{HuangKirillovLepowsky:2015} and $C_2$-cofinite \cite{AbeBuhlDong:2004} as well.

Next we compare the modular data. As in Section~\ref{sec:inner}, we split the modules of $V^G$ into a part that depends only on $G$ and the modules $X$. A module of $V^G$ consists of the invariant states in a sum of twisted modules of $V$ on which $G$ acts \cite{McRae:2021,DongRenXu:2017,DongNgRen:2025}. We first take the sums $\bigoplus_gW_g\otimes D_g$, where the vector spaces $W_g$ count how often $D_g$ occurs and $b\in G$ maps $W_g$ to $W_{bgb^{-1}}$. For a cyclic group the irreducible ones are the $n^2$ parts $(j,\ell)$. Since all phases $\Omega$ are $1$, they form a modular tensor category that depends only on $G$, the center of the category of $G$-graded vector spaces, and the sum of the squares of their quantum dimensions is $|G|^2$ \cite{DrinfeldGelakiNikshychOstrik:2010}. By a theorem of M\"uger, every irreducible module of $V^G$ is then the product of one of them and an irreducible module $X$ that receives no phase from any of them \cite{Mueger:2003}. Both $V$ and $V/\!/G$ are extensions of $V^G$ by modules of the first kind. For $V$, only $W_1$ is different from zero, and it is the space of functions on $G$. For $V/\!/G$ all $W_g$ have dimension one. The invariant states in $\bigoplus_gW_g\otimes D_g$ form a module of $V^G$ whose quantum dimension is the sum of the dimensions of the $W_g$ \cite{DongNgRen:2025}, which is $|G|$ in both cases. An extension whose quantum dimension as a module of the smaller VOA is $d$ divides the sum of the squares of the quantum dimensions by $d^2$ \cite{KirillovOstrik:2002}. This leaves $|G|^2/|G|^2=1$, so nothing is left of the first factor, and the modules of both extensions are given by the $X$, with the same weights modulo $1$ and the same fusion products. By \eqref{eq:balancing} the modular data are equal.

Finally we construct the inner product. {We use the unitary forms on the individual twisted modules and the one-dimensionality of the spaces of intertwining operators for the products of the $D_g$. No positivity assumption on these spaces is needed.} Each $D_g$ has a positive inner product as a twisted module of $V$. We have to scale these such that they fit together. Let $a\in D_g$ be a state of lowest weight $h$, and let $Y(a,z)$ be its field, which maps $D_b$ to $D_{gb}$. Its adjoint maps $D_{gb}$ to $D_b$, and it is the field of a state $a^*\in D_{g^{-1}}$. Since all modules are invertible, there is only one such field up to a factor. So there are numbers $f(g,b)$ with
\begin{equation}
	Y(a,z)^\dagger=f(g,b)\,\bar z^{-2h}\,Y(a^*,\bar z^{-1})\ \text{ on }D_{gb},\qquad f(g,1)=1,
	\label{eq:adjointf}
\end{equation}
where the second equation fixes the normalization of $a^*$. We claim that $f(g,b)>0$. For $0<z<1$ and a state $v\in D_b$, \eqref{eq:adjointf} gives
\begin{equation}
	\|Y(a,z)v\|^2=f(g,b)\,z^{-2h}\,\bigl\langle v,\,Y(a^*,z^{-1})\,Y(a,z)\,v\bigr\rangle.
	\label{eq:normav}
\end{equation}
For $z\to1$ the two fields on the right approach each other, and their product is dominated by the identity operator. Its coefficient is the same for all $b$, because the product is associative, and it is multiplied by $\|v\|^2$. For $b=1$ it is positive, because $f(g,1)=1$ and the left-hand side is positive. So $f(g,b)$ is positive for all $b$. The product is associative, which implies $f(g,b)f(gb,c)=f(g,bc)f(b,c)$. If we multiply this equation over all $c\in G$, we find $f(g,b)=s_gs_b/s_{gb}$ with the positive numbers $s_g=\prod_cf(g,c)^{1/|G|}$. We multiply the inner product of $D_g$ by $s_g$ and normalize $a^*$ again, and then all $f(g,b)$ are equal to $1$. The group $G$ preserves these inner products: it maps them to inner products with the same property, and the ratio of the two would be a homomorphism from $G$ to the positive numbers, which is trivial. So $V/\!/G$ is unitary. For its modules we use the same argument. If $M$ is the module of $V$ that contains $X$, the module of $V/\!/G$ that belongs to $X$ is contained in $\bigoplus_gD_g\boxtimes M$. Each summand is an irreducible twisted module of $V$ and has a positive inner product, and as before the inner products can be scaled by positive factors such that they fit together.\qed

\noindent The product on $\bigoplus_gD_g$ may not be unique, but the theorem holds for every choice. The choices are counted by the group $H^2(G,\C^\times)$, which is trivial for cyclic groups and for $S_3$ and has two elements for $\Z_2\times\Z_2$.

The proof also shows which states belong to the modules of $V/\!/G$. We need this to compute the characters for a cyclic group of order $n=2$ or $3$ with $D_{g^j}=\Delta(jx)V$. The module that belongs to $M$ consists of the states of $\Delta(jx)M$, $j=0,\dots,n-1$, with $t+\frac{j\kappa}2\in\Z$. For $M=V$ these are the parts with $\ell=0$, and for the other modules the condition is the same, because charges add under fusion and the $X$ have integer charges.\footnote{The part of $\Delta(x)V$ with integer $t$ has the weight $\frac\kappa2$ modulo $1$. Its product with $X$ is the corresponding part of $\Delta(x)M$, whose weight is that of $X$ plus $t+\frac\kappa2$, where $t$ is now the charge of $X$. Since there is no phase between the two factors, the weights add, so $t$ is an integer on $X$.}

We now check the conditions, beginning with the eleven cyclic groups. Condition (iii) is trivial. By \eqref{eq:innerweight} the weights of $\Delta(jx)V$ are multiples of $\frac jn$ plus $\frac{j^2\kappa}2$, so (ii) holds if $\frac{n\kappa}2$ is an integer. Table~\ref{tab:inner} shows that it is an integer between $2$ and $5$. The first part of (i) holds if $\Delta(nx)V\cong V$, and the second part because $g$ acts on the space of each $\Delta(jx)V$. For \Nos~\nr{503} and \nr{571} the root of each factor $A_{1,k}$ has the charge $1$ under $nx$, so $\Delta(nx)$ multiplies by $L(1)\otimes L(7)$ and by $L(16)$. These are the simple currents by which the VOAs were extended, so they do not change $V$. All other components of $nx$, for all eleven candidates, are integer combinations of coroots. We have computed the characters of the orbifolds from those of the affine VOAs, refined by the charge. The numbers of states in Table~\ref{tab:separation} agree with those of the candidate in all cases.

For \cand{78} we also used in Section~\ref{sec:inner} that the two currents of charge $-1$ create $w+1$ states of weight $w$, and that these vanish for $w>3$. They belong to the roots $-3\alpha_1-\alpha_2$ and $-3\alpha_1-2\alpha_2$. The two currents commute, and their roots differ by $\alpha_2$, whose $\mathfrak{sl}_2$ rotates the two currents into each other. So the states of weight $w$ form one representation, of dimension $w+1$. It contains the $w$-th power of the mode $-1$ of one current, acting on the vacuum. For a long root at level three this power vanishes exactly for $w>3$.

For the other groups we use that (i) is automatic if $V$ is the only simple current of $V$. In this case there is only one invertible $g$-twisted module for each $g$, because two of them differ by a simple current. Both sides of each relation in (i) are invertible and twisted by the same element, so they are isomorphic. This applies to the four VOAs with the group $\Z_2\times\Z_2$. Their states have integer spin under $\mathfrak{sl}_2$, so the rotations by $\pi$ have order two. For (ii), a rotation by $\pi$ is generated by a current $x$ for which the root has the charge $\frac12$. Then $(x,x)=\frac18$, and $\kappa$ is $\frac18$ times the sum of the levels, which is an integer. For (iii), the group $H^3(\Z_2\times\Z_2,\C^\times)\cong\Z_2^3$ is generated by the three functions
\begin{equation}
	(-1)^{g_1b_1c_1},\qquad(-1)^{g_2b_2c_2},\qquad(-1)^{g_1b_2c_2},
	\label{eq:h3klein}
\end{equation}
where $g=(g_1,g_2)$ with $g_1,g_2\in\{0,1\}$, and in the same way for $b$ and $c$. The first is non-trivial on the subgroups generated by $(1,0)$ and $(1,1)$, the second on those generated by $(0,1)$ and $(1,1)$, and the third only on the one generated by $(1,1)$. So no product of them is trivial on all three subgroups, except the trivial one. So all conditions hold.

In Section~\ref{sec:inner} we also used that these twisted modules contain no currents, because their weights are at least $\frac\kappa2\ge\frac32$. This means that $w+t\ge0$ for all states of $V$. A mode of a current that raises the weight does so by at least $1$ and lowers the charge by at most $\frac12$. So it is enough to look at the lowest states of the two modules from which $V$ is built. For the vacuum $w=t=0$. In the other module the lowest weight is $\frac k4$, where $k$ is the sum of the levels, and the charges are at least $-\frac k4$.

The last case is $S_3$ acting on $V=A_{1,1}\otimes G_{2,3}$. The compact Lie group $G_2$ contains an element of order two that acts as $-1$ on the Cartan subalgebra. It inverts $\theta$, which is generated by a current in this Cartan subalgebra. All elements of order two in the Lie group $G_2$ are conjugate, so it is generated by a current $y$, in another Cartan subalgebra, that gives the charges $0$ and $\frac12$ to the two simple roots. For $y$ alone we find $\kappa=\frac32$. We add the current of $A_{1,1}$ for which the root has the charge $1$. It acts trivially on $A_{1,1}$ and raises $\kappa$ to $2$. The sum of the two currents generates $\rho$, and its twisted module is $L(1)\otimes\Delta(y)G_{2,3}$. To satisfy (i), we use that $G_{2,3}$ is its only simple current, so it has a unique invertible twisted module for each element of $S_3$. We multiply it by $L(0)$ for the elements of order one and three and by $L(1)$ for those of order two. This is consistent, because $L(1)\boxtimes L(1)=L(0)$. Condition (ii) follows from $\kappa=2$ for $\theta$ and $\rho$, since the other elements except $1$ are conjugate to them. Condition (iii) holds because a class in $H^3(G,\C^\times)$ is determined by its restrictions to one subgroup for each prime $p$, whose order is the largest power of $p$ that divides $|G|$ \cite{Brown:1982}. For $S_3$ these subgroups have order two and three, so they are cyclic.

To count the states of $V/\!/S_3$ at a given weight, we add the contributions of the three conjugacy classes as in \eqref{eq:count376}. Let $N$, $N_\rho$ and $N_\theta$ be the numbers of all, of the $\rho$-invariant and of the $\theta$-invariant states of $V$. Then $V$ contains $N_\rho+\frac12(N_\theta-N)$ states that are invariant under $S_3$. This is true for each irreducible representation: the formula gives $1+0$ for the trivial one, $0+0$ for the sign, and $1-1$ for the two-dimensional one. If the orbifolds by $\rho$ and $\theta$ have $O_\rho$ and $O_\theta$ states, the twisted modules contribute $O_\rho-N_\rho$ and $\frac12(O_\theta-N_\theta)$. The sum of the three is
\begin{equation}
	O_\rho+\tfrac12\bigl(O_\theta-N\bigr).
	\label{eq:s3orbchar}
\end{equation}
At weight two, \Nos~\nr{372} and \nr{375} have $169$ and $249$ states and $V$ has $165$, so the orbifold has $169+\frac12(249-165)=211$.

\subsection{Commutants}\label{app:commutants}

In Section~\ref{sec:commutants} we found the modules of the commutant for \cand{35} from three facts: the commutant is rational, its partner $W$ is known, and the lattice VOA is holomorphic. We now do the same for all candidates. We explain how rationality is proved, state the theorem on the modules, and show how $W$ is found. Two tables then list the construction for every candidate.

Let $L$ be a positive-definite, even, unimodular lattice and $H=V_L$. The only irreducible module of $H$ is $H$ itself \cite{Dong:1993}. Let $\mathfrak g$ be a semisimple Lie algebra of currents of $H$, and let $A$ be the affine VOA that it generates. We choose the inner product of $H$ such that $\mathfrak g$, and the larger Lie algebras of currents that we use for the same candidate, are closed under taking adjoints. Then the VOAs that they generate are unitary. This is possible because each of these Lie algebras contains the next one \cite{Mostow:1955}. Let $V=\mathrm{Com}(A,H)$ and $W=\mathrm{Com}(V,H)$. Then $W$ contains $A$, and $V$ is also the commutant of $W$. Without any further assumption, $V$ and $W$ are VOAs that inherit the inner product of $H$, so they are unitary. They are also simple, because the vacuum is their only state of weight $0$. The stress tensor of $H$ is the sum of those of $A$ and $V$, so $W$ has the same stress tensor as $A$, and the central charge of $V$ is the rank of $L$ minus the central charge of $A$. The currents of $V$ are those that commute with $\mathfrak g$.

{We use the following criterion for a conformal extension~\cite[Theorem~1.2(1)]{McRae:2021ext}. If the smaller VOA is strongly rational, a simple positive-energy extension with the same stress tensor is strongly rational provided its categorical dimension over the smaller VOA is non-zero. In our applications the modules of the smaller VOA have positive quantum dimensions, so their sum with the multiplicities in the extension is positive. The criterion gives rationality and $C_2$-cofiniteness. Theorem~\ref{thm:commutant} below establishes unitarity of the modules by restriction from $H$.} Since $W$ contains the affine VOA $A$, it is always rational and $C_2$-cofinite. For $V$ there are two cases. If we know a suitable VOA inside $V$, the result applies to $V$ as well, and no hypothesis is needed. This is the case for $34$ candidates. For the other $11$ we apply Hypothesis~\ref{hyp:commutant} to $V=\mathrm{Com}(W,H)$, which together with \cite{McRae:2021rat} gives the same two properties.

\begin{thm}\label{thm:commutant}
Suppose that $V$ is rational and $C_2$-cofinite. Then
\begin{enumerate}[label=(\roman*),itemsep=2pt,topsep=4pt]
	\item $H=\bigoplus_MM\otimes M'$, where $M$ runs over all irreducible modules of $W$ and $M'$ over all irreducible modules of $V$, each exactly once. All these modules are unitary, and the lowest weights of $M$ and $M'$ add up to an integer. The map from $M$ to the dual of $M'$ preserves the fusion coefficients.
	\item Let $L(\lambda)$ be a module of $A$ with lowest weight $h_\lambda\le1$. Take all modules $M'$ for which $M$ contains $L(\lambda)$, each as often as $M$ contains it. The number of their states of weight $1-h_\lambda$ is the number of copies of the representation $\lambda$ of $\mathfrak g$ among the currents of $H$, not counting the currents in $\mathfrak g$ itself.
\end{enumerate}
\end{thm}
\noindent\emph{Proof.} $V$ and $W$ are each other's commutants, so they are a dual pair in $H$, and \eqref{eq:dualpair} gives the decomposition with different modules $M$ and different modules $M'$. Every irreducible module of $V$ or $W$ is contained in an irreducible module of $H$ \cite{KrauelMiyamoto:2015}, which can only be $H$ itself. So all of them occur. The weights in $H$ are integers, which gives the statement on the lowest weights. Since all modules occur, the braid-reversed equivalence of Appendix~\ref{app:larger} is one between all modules of $W$ and all modules of $V$. It maps $M$ to the dual of $M'$ and preserves the fusion coefficients. If we fix a state of $M$, then $M'$ becomes a subspace of $H$ and inherits its inner product, and the same holds for $M$. This proves (i).

For (ii) we count the currents of $H$ that are highest-weight states of $\mathfrak g$ with weight $\lambda$. If such a current is a lowest state of a copy of $L(\lambda)$, it is multiplied by a state of weight $1-h_\lambda$ in $M'$, which we want to count. Otherwise it lies above the lowest states of some $L(\mu)$, and its weight is at least $h_\mu+1$. This is only possible for $\mu=0$, and then it belongs to $\mathfrak g$.\qed

\noindent For $\lambda=0$ part (ii) gives the currents of $V$, and for \cand{35} it gives the numbers in \eqref{eq:modules35}. To use the theorem, we need the modules of $W$, so we have to know which modules $L(\lambda)$ of $A$ are contained in $W$. The argument for $L(12)$ in Section~\ref{sec:commutants} works in general. A highest-weight state of $\mathfrak g$ with weight $\lambda$ has at least the weight $h_\lambda$ in $H$. If it has exactly this weight, then its weight with respect to the stress tensor of $V$ is $0$. So it commutes with $V$, and it generates a copy of $L(\lambda)$ in $W$. Conversely, every $L(\lambda)$ in $W$ contains such a state. We therefore need an integer $h_\lambda$. Moreover, a state of $H$ has a momentum $\alpha\in L$ and at least the weight $\frac12(\alpha,\alpha)$. So there must be an $\alpha\in L$ with $(\alpha,\alpha)\le2h_\lambda$ whose products with the coroots of $\mathfrak g$ are the components of $\lambda$. We have checked for all candidates that only simple currents of $A$ satisfy both conditions, and we have counted the states of $H$ to see which of these simple currents occur. So $W=\mathrm{Ex}_G(A)$ for a group $G$ of simple currents, and Theorem~\ref{thm:sce} gives its modules. The names in Appendix~\ref{app:candidates} contain $W$ in place of $A$, which does not change the commutant.

For most candidates $G$ consists of all simple currents of $A$ with integer weight. For \Nos~\nr{277}, \nr{279}, \nr{302} and \nr{416} only $A$ itself occurs in $H$, so $W=A$. For five others $G$ is also smaller than the weights allow. Its generators have the following highest weights, with one entry for each factor of $A$ in the order of the tables below:
\begin{equation}
	\renewcommand{\arraystretch}{1.3}
	\begin{array}{ccccc}
		\toprule
		\nr{227}&\nr{325}&\nr{364}&\nr{461}&\nr{575}\\\midrule
		(0,2,0,\omega_1),\ (1,0,5,\omega_1)&(0,0,10,\omega_1),\ (1,1,0,\omega_1)&(1,\omega_5,7\omega_1)&(0,1,11)&(1,5,\omega_1)\\\bottomrule
	\end{array}
	\label{eq:generators}
\end{equation}

\noindent The modular datum of $V$ now follows from that of $W$. By Theorem~\ref{thm:commutant}(i), $V$ has the fusion coefficients of $W$ and the complex conjugate phases, because a module and its dual have the same lowest weight. For all candidates except \Nos~\nr{261} and \nr{570}, the matrix $S$ of $W=\mathrm{Ex}_G(A)$ is known from Appendices~\ref{app:sce} and~\ref{app:smatrices}. The Verlinde formula \eqref{eq:verlinde} with rigorous error bounds gives its fusion coefficients. In each case we find a one-to-one map from the modules of $W$ to those of the candidate that preserves the fusion coefficients and takes the phases to their complex conjugates. So $V$ has the modular datum of the candidate, and Hypothesis~\ref{hyp:atlas} is not used. For \Nos~\nr{261} and \nr{570}, whose groups $G$ fix modules in a way that we have not treated, we use the hypothesis.

Tables~\ref{tab:chains} and~\ref{tab:chainshyp} list the $34$ constructions with proved rationality and the $11$ that use Hypothesis~\ref{hyp:commutant}. We explain how to read them for \voa{108}. The second column gives the starting product, which has the central charge of $H$. Here it is $E_{7,1}\otimes A_{1,1}$ in the first $V_{E_8}$ and $A_{1,1}\otimes A_{1,3}\otimes A_{1,8}\otimes G_{2,1}$ in the second. We use square brackets where it would otherwise be unclear which factors belong together: $[A_{1,1}A_{1,3}]$ lie in the same $G_{2,1}$, and for \cand{461} $[A_{1,1}^2]$ form the same $\mathfrak{so}(4)$. The third column gives $A=E_{7,1}\otimes A_{1,13}$. The last column gives a VOA in $V$ that has the full central charge of $V$. It consists of the factor $G_{2,1}$, which is left over, and of one coset for each step from the starting product to $A$. The coset $\mathcal C(1,3)$ stands for the step that replaces the two factors in the bracket by their diagonal $A_{1,4}$. Then $\mathcal C(4,8)$ leads from $A_{1,4}\otimes A_{1,8}$ to $A_{1,12}$, and $\mathcal C(1,12)$ combines this with the $A_{1,1}$ in the first $V_{E_8}$ to $A_{1,13}$. The central charges add up to
\begin{equation}
	\underset{G_{2,1}}{\tfrac{14}5}+\underset{\mathcal C(1,3)}{\tfrac45}+\underset{\mathcal C(4,8)}{\tfrac{64}{35}}+\underset{\mathcal C(1,12)}{\tfrac{34}{35}}=\tfrac{32}5=16-\underset{E_{7,1}}{7}-\underset{A_{1,13}}{\tfrac{13}5}.
	\label{eq:sum108}
\end{equation}
For $\mathfrak{sl}_3$ and other Lie algebras we write $\mathcal C^{\mathfrak g}(k,l)$ for the coset of the diagonal in two affine VOAs of $\mathfrak g$ at the levels $k$ and $l$.

In some rows we still have to say which factors are combined. If there are brackets, $\mathcal C(1,3)$ uses two factors in the same bracket, except for \cand{279}, where $A_{1,1}$ is the factor outside the bracket. For \Nos~\nr{277}, \nr{456} and \nr{506} each step combines one factor from each copy of $V_{E_8}$. For \cand{461} the step uses one $A_{1,1}$. In $A$ the first $A_{1,1}$ comes from the other bracket, and the second is the partner of the one used. For \cand{364} $A$ contains the $A_{1,1}$ from the first copy. Finally, the diagonal of two copies of $\mathfrak{sl}_3$ depends on whether we identify $\mathbf3$ with $\mathbf3$ or with $\overline{\mathbf3}$. For \cand{302} we choose the identification for which $\mathbf{248}$ contains $\mathbf3\otimes\mathbf3$ and not $\mathbf3\otimes\overline{\mathbf3}$. For \No~\nr{364A} it contains the product of $\mathbf3$ and its symmetric square.

\begin{table}[!t]\centering\footnotesize\renewcommand{\arraystretch}{1.0}\setlength{\tabcolsep}{7pt}
\begin{tabular}{@{}r l l l@{}}\toprule
\No & Starting Product & $A$ & VOA in $V=\mathrm{Com}(A,V_L)$ \\\midrule
\multicolumn{4}{@{}l}{\emph{All cosets have $c<1$}} \\
\nr{39} & $F_{4,1}G_{2,1}\mid F_{4,1}G_{2,1}$ & $F_{4,2}$ & $G_{2,1}^2\otimes \mathcal C^{\mathfrak f_4}(1,1)$ \\
\nr{75} & $B_{3,1}A_{1,1}^2A_{1,10}$ & $A_{1,1}A_{1,11}$ & $B_{3,1}\otimes \mathcal C(1,10)$ \\
\nr{145} & $F_{4,1}G_{2,1}\mid F_{4,1}G_{2,1}$ & $F_{4,1}G_{2,2}$ & $F_{4,1}\otimes \mathcal C^{\mathfrak g_2}(1,1)$ \\
\nr{167} & $B_{3,1}^3B_{5,1}$ & $G_{2,1}^3$ & $B_{5,1}\otimes \mathrm{Com}(G_{2,1},B_{3,1})^3$ \\
\nr{205} & $E_{7,1}A_{1,1}\mid A_{1,16}A_{2,6}$ & $E_{7,1}A_{1,17}$ & $A_{2,6}\otimes \mathcal C(1,16)$ \\
\nr{245} & $A_{1,1}A_{1,3}A_{1,8}G_{2,1}$ & $A_{1,9}$ & $A_{1,3}G_{2,1}\otimes \mathcal C(1,8)$ \\
\nr{277} & $E_{7,1}A_{1,1}\mid A_{1,1}A_{1,3}F_{4,1}$ & $E_{7,1}A_{1,4}$ & $A_{1,1}F_{4,1}\otimes \mathcal C(1,3)$ \\
\nr{279} & $A_{1,1}[A_{1,1}A_{1,3}]C_{3,1}$ & $A_{1,1}A_{1,4}$ & $C_{3,1}\otimes \mathcal C(1,3)$ \\
\nr{307} & $A_{1,1}A_{1,3}A_{1,8}G_{2,1}$ & $A_{1,3}A_{1,9}$ & $G_{2,1}\otimes \mathcal C(1,8)$ \\
\nr{416} & $E_{7,1}A_{1,1}\mid A_{1,4}C_{4,1}$ & $E_{7,1}A_{1,5}$ & $C_{4,1}\otimes \mathcal C(1,4)$ \\
\nr{458} & $B_{3,1}A_{1,1}^2A_{1,10}$ & $A_{1,11}$ & $A_{1,1}B_{3,1}\otimes \mathcal C(1,10)$ \\
\nr{461} & $[A_{1,1}^2][A_{1,1}^2]A_{1,2}A_{1,10}$ & $A_{1,1}^2A_{1,11}$ & $A_{1,1}A_{1,2}\otimes \mathcal C(1,10)$ \\
\nr{506} & $E_{7,1}A_{1,1}\mid A_{1,1}^2A_{1,2}A_{1,6}^2$ & $E_{7,1}A_{1,2}A_{1,7}$ & $A_{1,1}^2A_{1,6}\otimes \mathcal C(1,6)$ \\
\nr{510} & $F_{4,1}G_{2,1}\mid F_{4,1}G_{2,1}$ & $B_{4,1}G_{2,2}$ & $F_{4,1}\otimes \mathrm{Com}(B_{4,1},F_{4,1})\otimes \mathcal C^{\mathfrak g_2}(1,1)$ \\
\nr{516} & $A_{1,1}^2A_{1,2}A_{1,6}^2$ & $A_{1,1}A_{1,2}A_{1,7}$ & $A_{1,6}\otimes \mathcal C(1,6)$ \\\midrule
\multicolumn{4}{@{}l}{\emph{Some cosets have $c\ge1$, and all of them are known to be rational}} \\
\nr{35} & $D_{4,1}A_{1,2}A_{1,10}$ & $A_{1,12}$ & $D_{4,1}\otimes \mathcal C(2,10)$ \\
\nr{108} & $E_{7,1}A_{1,1}\mid [A_{1,1}A_{1,3}]A_{1,8}G_{2,1}$ & $E_{7,1}A_{1,13}$ & $G_{2,1}\otimes \mathcal C(1,3)\otimes \mathcal C(4,8)\otimes \mathcal C(1,12)$ \\
\nr{148} & $E_{6,1}A_{1,4}\mid A_{1,1}A_{1,3}F_{4,1}$ & $A_{1,1}A_{1,7}F_{4,1}$ & $E_{6,1}\otimes \mathcal C(3,4)$ \\
\nr{225} & $A_{1,2}^2D_{5,1}\mid A_{1,1}A_{1,3}F_{4,1}$ & $A_{1,1}A_{1,2}A_{1,5}D_{5,1}$ & $F_{4,1}\otimes \mathcal C(2,3)$ \\
\nr{227} & $A_{1,2}^2D_{4,1}V_{\sqrt4\Z}\mid A_{1,1}A_{1,3}F_{4,1}$ & $A_{1,1}A_{1,2}A_{1,5}D_{4,1}$ & $F_{4,1}V_{\sqrt4\Z}\otimes \mathcal C(2,3)$ \\
\nr{261} & $A_{1,2}^2D_{5,1}\mid A_{1,8}G_{2,1}^2$ & $A_{1,2}A_{1,10}D_{5,1}$ & $G_{2,1}^2\otimes \mathcal C(2,8)$ \\
\nr{283} & $[A_{1,1}A_{1,3}][A_{1,1}A_{1,3}]A_{1,8}$ & $A_{1,1}A_{1,12}$ & $A_{1,3}\otimes \mathcal C(1,3)\otimes \mathcal C(4,8)$ \\
\nr{286} & $E_{7,1}A_{1,1}\mid D_{4,1}A_{1,2}A_{1,10}$ & $E_{7,1}A_{1,12}$ & $A_{1,1}D_{4,1}\otimes \mathcal C(2,10)$ \\
\nr{290} & $A_{1,1}A_{1,3}A_{1,8}G_{2,1}$ & $G_{2,1}A_{1,12}$ & $\mathcal C(1,3)\otimes \mathcal C(4,8)$ \\
\nr{302} & $G_{2,1}A_{2,1}A_{2,2}$ & $A_{2,3}$ & $G_{2,1}\otimes \mathcal C^{\mathfrak{sl}_3}(1,2)$ \\
\nr{313} & $A_{2,2}A_{1,4}A_{1,28}$ & $A_{1,32}$ & $A_{2,2}\otimes \mathcal C(4,28)$ \\
\nr{325} & $A_{1,1}^2A_{1,2}D_{4,1}\mathcal M(4,3)\mid A_{1,8}G_{2,1}^2$ & $A_{1,1}^2A_{1,10}D_{4,1}$ & $G_{2,1}^2\otimes \mathcal M(4,3)\otimes \mathcal C(2,8)$ \\
\nr{364A} & $A_{1,1}A_{2,1}A_{5,1}\mid A_{1,1}A_{2,1}A_{2,5}$ & $A_{1,1}A_{5,1}A_{2,7}$ & $A_{1,1}\otimes \mathcal C^{\mathfrak{sl}_3}(1,5)\otimes \mathcal C^{\mathfrak{sl}_3}(1,6)$ \\
\nr{378} & $E_{6,1}A_{1,4}\mid A_{1,1}A_{1,3}F_{4,1}$ & $A_{1,1}A_{1,7}E_{6,1}$ & $F_{4,1}\otimes \mathcal C(3,4)$ \\
\nr{456} & $A_{1,1}A_{1,3}F_{4,1}\mid A_{1,2}^2D_{5,1}$ & $A_{1,3}A_{1,5}F_{4,1}$ & $D_{5,1}\otimes \mathcal C(1,2)\otimes \mathcal C(2,3)$ \\
\nr{479} & $A_{1,2}^2D_{5,1}\mid A_{1,1}A_{1,3}F_{4,1}$ & $A_{1,1}A_{1,5}D_{5,1}$ & $A_{1,2}F_{4,1}\otimes \mathcal C(2,3)$ \\
\nr{497} & $C_{5,1}A_{1,5}A_{1,2}B_{4,1}$ & $A_{1,7}C_{5,1}$ & $B_{4,1}\otimes \mathcal C(2,5)$ \\
\nr{575} & $A_{1,2}D_{6,1}\mathcal M(4,3)\mid A_{1,1}A_{1,3}F_{4,1}$ & $A_{1,1}A_{1,5}D_{6,1}$ & $F_{4,1}\otimes \mathcal M(4,3)\otimes \mathcal C(2,3)$ \\
\nr{581} & $A_{1,4}F_{4,1}\mathcal M(6,5)\mid A_{1,1}A_{1,7}G_{2,2}$ & $A_{1,1}A_{1,11}F_{4,1}$ & $G_{2,2}\otimes \mathcal M(6,5)\otimes \mathcal C(4,7)$ \\\bottomrule
\end{tabular}
\caption{The $34$ commutants whose rationality is proved. Tensor product signs are omitted. A vertical line separates the two copies of $V_{E_8}$ if $L=E_8\oplus E_8$. Without a line $L$ is $E_8$, except for \Nos~\nr{167} and \nr{497}, where it is $D_{16}^+$. Square brackets and the choice of factors are explained in the text.}
\label{tab:chains}
\end{table}

\begin{table}[!t]\centering\footnotesize\renewcommand{\arraystretch}{1.1}\setlength{\tabcolsep}{2pt}
\begin{tabular}{@{}r l l l l l@{}}\toprule
 & & & \multicolumn{3}{l}{VOA in $V=\mathrm{Com}(A,V_L)$} \\\cmidrule(l){4-6}
\No & Starting Product & $A$ & Known to Be Rational & Not Known & $c$ \\\midrule
\nr{89} & $A_{4,1}^2$ & $A_{1,20}$ & $A_{4,1}$ & $\mathrm{Com}(A_{1,20},A_{4,1})$ & $14/11$ \\
\nr{133} & $A_{1,1}E_{7,1}$ & $A_{1,1}A_{1,15}$ & $A_{1,24}$ & $\mathrm{Com}(A_{1,15}A_{1,24},E_{7,1})$ & $350/221$ \\
\nr{159} & $A_{1,1}E_{7,1}$ & $A_{1,24}$ & $A_{1,1}A_{1,15}$ & $\mathrm{Com}(A_{1,15}A_{1,24},E_{7,1})$ & $350/221$ \\
\nr{250} & $E_{7,1}\mid C_{3,1}G_{2,1}\mid A_{3,1}C_{3,2}$ & $C_{3,3}E_{7,1}$ & $A_{3,1}G_{2,1}$ & $\mathcal C^{\mathfrak{sp}_6}(1,2)$ & $11/5$ \\
\nr{327} & $A_{1,1}G_{2,1}C_{3,1}$ & $A_{1,36}$ & $G_{2,1}\otimes \mathcal C(1,35)$ & $\mathrm{Com}(A_{1,35},C_{3,1})$ & $252/185$ \\
\nr{332} & $E_{7,1}A_{1,1}\mid A_{4,1}^2$ & $E_{7,1}A_{1,21}$ & $A_{4,1}\otimes \mathcal C(1,20)$ & $\mathrm{Com}(A_{1,20},A_{4,1})$ & $14/11$ \\
\nr{491} & $A_{4,1}^2$ & $A_{1,40}$ & $\mathcal C(20,20)$ & $\mathrm{Com}(A_{1,20},A_{4,1})^2$ & $28/11$ \\
\nr{550A} & $A_{1,1}A_{1,7}G_{2,2}\mid A_{1,8}G_{2,1}^2$ & $G_{2,1}G_{2,3}$ & $A_{1,1}A_{1,7}A_{1,8}$ & $\mathcal C^{\mathfrak g_2}(1,2)$ & $22/15$ \\
\nr{551} & $A_{1,1}A_{1,7}G_{2,2}\mid F_{4,1}G_{2,1}$ & $F_{4,1}G_{2,3}$ & $A_{1,1}A_{1,7}$ & $\mathcal C^{\mathfrak g_2}(1,2)$ & $22/15$ \\
\nr{570} & $A_{1,1}A_{1,3}F_{4,1}\mid D_{4,1}^2$ & $A_{1,1}A_{1,3}A_{2,6}$ & $D_{4,1}\otimes \mathrm{Com}(D_{4,1},F_{4,1})\otimes \mathcal C^{\mathfrak{so}(8)}(1,1)$ & $\mathrm{Com}(A_{2,6},D_{4,2})$ & $5/3$ \\
\nr{582} & $A_{1,1}A_{1,3}F_{4,1}\mid A_{1,8}G_{2,1}^2$ & $A_{1,1}A_{1,11}F_{4,1}$ & $G_{2,1}^2$ & $\mathcal C(3,8)$ & $108/65$ \\\bottomrule
\end{tabular}
\caption{The $11$ commutants that use Hypothesis~\ref{hyp:commutant}. The notation is that of Table~\ref{tab:chains}. The column ``Not known'' contains the coset that prevents a proof, and $c$ is its central charge. For \cand{250} the lines separate the parts in $\mathfrak e_7$, $\mathfrak e_7$ and $\mathfrak{so}(20)$. For \cand{491} the coset appears twice.}
\label{tab:chainshyp}
\end{table}

The starting products for $H=V_{E_8}$ are found by repeated use of the following inclusions, in which both sides have the same central charge \cite{Dynkin:1952}:
\begin{equation}
	\begin{aligned}
		E_{8,1}&\supset E_{7,1}A_{1,1},\ E_{6,1}A_{2,1},\ A_{4,1}^2,\ A_{5,1}A_{2,1}A_{1,1},\ F_{4,1}G_{2,1},\ C_{4,1}A_{1,4},\ A_{2,6}A_{1,16},\\
		E_{7,1}&\supset F_{4,1}A_{1,3},\ C_{3,1}G_{2,1},\ G_{2,2}A_{1,7},\qquad F_{4,1}\supset G_{2,1}A_{1,8},\ A_{2,1}A_{2,2},\\
		G_{2,1}&\supset A_{1,1}A_{1,3},\ A_{1,28},\qquad A_{2,1}\supset A_{1,4},\qquad A_{5,1}\supset A_{2,5}.
	\end{aligned}
	\label{eq:inclusions}
\end{equation}
The products that do not arise in this way come from $\mathfrak{so}(16)\subset\mathfrak e_8$. We divide its vector representation into parts: $\mathfrak{so}(2)$ gives $V_{\sqrt4\Z}$, $\mathfrak{so}(3)$ gives $A_{1,2}$, $\mathfrak{so}(4)$ gives $A_{1,1}^2$, $\mathfrak{so}(5)$ contains $A_{1,10}$, and $\mathfrak{so}(9)$ contains $A_{1,6}^2$, which acts on the vector representation as $\mathbf3\otimes\mathbf3$. In three cases the chosen subalgebra does not have the full central charge, and a minimal model is added: $\mathfrak{so}(15)\subset\mathfrak{so}(16)$ leaves $\mathcal M(4,3)$ for \Nos~\nr{325} and \nr{575}, and $\mathfrak{sl}_3\subset\mathfrak g_2$ leaves $\mathcal M(6,5)$ for \cand{581}. For $L=D_{16}^+$ the currents form $\mathfrak{so}(32)$. Its vector representation is divided into $7+7+7+11$ for \cand{167} and into $20+3+9$ for \cand{497}, where $\mathfrak{sp}_{10}\oplus\mathfrak{sl}_2$ acts on the $20$ as $\mathbf{10}\otimes\mathbf2$. For \cand{250} the currents form $\mathfrak e_7\oplus\mathfrak e_7\oplus\mathfrak{so}(20)$. We use $\mathfrak{so}(6)\oplus\mathfrak{so}(14)\subset\mathfrak{so}(20)$, where $\mathfrak{sp}_6$ acts irreducibly on the vector representation of $\mathfrak{so}(14)$.

In Table~\ref{tab:chainshyp} some steps replace one factor by a smaller affine VOA. The $\mathfrak{sl}_2$ in $\mathfrak{sl}_5$ and in $\mathfrak{sp}_6$ acts irreducibly on the representation of dimension $5$ and $6$, which gives $A_{1,20}\subset A_{4,1}$ and $A_{1,35}\subset C_{3,1}$. The $\mathfrak{sl}_3$ in $\mathfrak{so}(8)$ acts on the vector representation as $\mathbf8$, which gives $A_{2,6}\subset D_{4,2}$, and $A_{1,15}\otimes A_{1,24}$ comes from a maximal subalgebra $\mathfrak{sl}_2\oplus\mathfrak{sl}_2$ of $\mathfrak e_7$ \cite{Dynkin:1952}.

The cosets in Table~\ref{tab:chains} are rational and $C_2$-cofinite for the following reasons. If $c<1$, the stress tensor of the coset generates a unitary minimal model. In particular, $\mathcal C(1,l)$ is $\mathcal M(l+3,l+2)$. For $c\ge1$ we use that $\mathcal C(k,l)$ is rational and $C_2$-cofinite if one level is $2$ \cite[Theorem~6.3]{CreutzigFeiginLinshaw:2019} or $4$ \cite[Theorem~5.7]{Lin:2021}, and $\mathcal C^{\mathfrak g}(1,l)$ if the roots of $\mathfrak g$ have equal length \cite[Corollary~1.1]{ArakawaCreutzigLinshaw:2019}. The same results apply to the known factors in Table~\ref{tab:chainshyp}. $\mathcal C(20,20)$ is rational because the levels are equal and even \cite[Remark~6.11]{CreutzigFeiginLinshaw:2019}, and $\mathrm{Com}(D_{4,1},F_{4,1})$ contains $\mathcal M(5,4)\otimes\mathcal M(4,3)$ with the same stress tensor, because $\mathfrak{so}(8)\subset\mathfrak{so}(9)\subset\mathfrak f_4$. The modules of all these cosets are unitary, because they are contained in modules of the affine VOAs from which the coset is formed \cite{KrauelMiyamoto:2015}.

\Cand{167} is the only one for which the number of currents is not enough, and we count further states with Theorem~\ref{thm:commutant}. Here $W=A=G_{2,1}^{\otimes3}$, and $G_{2,1}$ has two irreducible modules, with the lowest weights $0$ and $\frac25$. The lowest states of the second form the representation $\mathbf7$. The currents of $H$ are the antisymmetric tensors of $\mathfrak{so}(32)$, whose vector representation is $\mathbf7\oplus\mathbf7\oplus\mathbf7\oplus11\cdot\mathbf1$, with one $\mathbf7$ for each $\mathfrak g_2$. They contain each $\mathbf7$ alone $1+11=12$ times, because the antisymmetric square of $\mathbf7$ is $\mathbf{14}\oplus\mathbf7$, and they contain the product of any two of them once. So three modules of $V$ have $12$ states of weight $1-\frac25=\frac35$, and three have one state of weight $1-\frac45=\frac15$, as required.

For \No~\nr{364B} in \eqref{eq:twovoas} we replace $A_{1,1}\otimes A_{2,1}\otimes A_{2,5}$ in the second $V_{E_8}$ by $A_{1,16}\otimes A_{2,6}$ \mbox{\cite{Dynkin:1952}}. The two $\mathfrak{sl}_3$ of level $6$ are not conjugate in $\mathfrak e_8$, but their Cartan subalgebras are \mbox{\cite{Minchenko:2006}}. So $V_{E_8}$ decomposes in the same way under both, and $W$ and all characters are the same. The new $V$ contains $A_{1,16}\otimes\mathcal C^{\mathfrak{sl}_3}(1,6)$ with the full central charge, so it is rational.

It remains to justify the extensions in \eqref{eq:commext}. \voa{510} and \voa{516} have twelve irreducible modules, and exactly one of them has weight $\frac12$ modulo $1$. We call it $J'$. Its partner among the modules of $W$ contains the vector representation $\mathbf9$ of $B_{4,1}$ for \No~\nr{510} and the module $L(2)$ of $A_{1,2}$ for \No~\nr{516}, so it is a simple current of order two. The modules of $V$ have the same fusion rules as those of $W$ (Appendix~\ref{app:larger}), so $J'$ is one as well. The other factor $V_{\sqrt4\Z}$, $A_{3,1}$ or $D_{4,1}$ has four modules. They are simple currents, and $J$ is one of weight $\frac12$. The product $J\otimes J'$ fixes no module, so by Theorem~\ref{thm:sce} the extension has $\frac{4\cdot12}4=12$ modules. It and its modules are unitary by the argument at the end of the proof of Theorem~\ref{thm:inner}, with simple currents in place of twisted modules. A current in $J\otimes J'$ needs a state of weight $\frac12$ in $J'$. By Theorem~\ref{thm:commutant} there is none: the $\mathbf9$ does not occur alone in the currents of $H$, and the adjoint representation of the $\mathfrak{sl}_2$ in $A_{1,2}$ occurs only once.

\subsection{Special Constructions}\label{app:special}

In Section~\ref{sec:special} we explained three constructions with one example each. Here we prove what we used there and treat the other candidates. We need two general statements. The first describes the commutants in a VOA with several modules, and the second what is left of a VOA when a lattice VOA is removed. The second also shows that some commutants are rational.

\begin{thm}\label{thm:pairs}
Let $H$ be a VOA, and let $W$ and $V$ be a dual pair in $H$ as in \eqref{eq:dualpair}, both rational and $C_2$-cofinite, whose inner products are inherited from $H$. Suppose that every irreducible module of $W$ occurs in $H$. Then every irreducible module $N$ of $H$ decomposes as $N=\bigoplus_MM\otimes(M,N)$, where $M$ runs over the irreducible modules of $W$. The $(M,N)$ are irreducible modules of $V$, and every irreducible module of $V$ is $(M,N)$ for exactly one pair. They are unitary, and their lowest weights are $h_N-h_M$ modulo $1$. With $(M,N)$ labeled by the dual of $M$ and by $N$, the fusion coefficients of $V$ are the products of those of $W$ and of $H$.
\end{thm}
\noindent\emph{Proof.} By \eqref{eq:dualpair}, $H$ is a gluing of $W$ and $V$ along subcategories $\mathcal C_W$ and $\mathcal C_V$, and by assumption $\mathcal C_W$ contains all modules of $W$. It is therefore modular, and so is $\mathcal C_V$, which is braid-reversed equivalent to it. The centralizer of $\mathcal C_W$ contains only $W$ itself. So by Theorem~\ref{thm:gluing}(b) the irreducible modules of $H$ are $N=\bigoplus_MM\otimes(\widetilde M\boxtimes N')$, one for each irreducible module $N'$ in the centralizer of $\mathcal C_V$. Since $\mathcal C_V$ is modular, every irreducible module of $V$ is $\widetilde M\boxtimes N'$ for exactly one $\widetilde M$ and one $N'$ (Appendix~\ref{app:gluings}). This is the module $(M,N)$. It is contained in $N$, so it inherits the inner product of $N$, and the weights in $N$ are $h_N$ modulo $1$. The modules $\widetilde M$ have the fusion coefficients of the duals of the $M$, and the $N'$ have those of the $N$ \cite{CreutzigKanadeMcRae:gluing}. Since every module of $V$ is a product of one of each, the last statement follows.\qed

\begin{lem}\label{lem:remove}
Let $H$ be a VOA that contains the lattice VOA $V_K$ of a positive-definite even lattice $K$, where the free bosons of $V_K$ are currents of $H$ and the inner product of $V_K$ is that of $H$. Let $C=\mathrm{Com}(V_K,H)$. Let $\Gamma\subset K^*/K$ be the set of the momenta that occur in $H$.
\begin{enumerate}[label=(\alph*),itemsep=2pt,topsep=4pt]
	\item $C$ is rational and $C_2$-cofinite, and its modules are unitary. We have $H=\bigoplus_{\gamma\in\Gamma}V_{\gamma+K}\otimes C_\gamma$, where the $C_\gamma$ are simple currents of $C$ with $C_\gamma\boxtimes C_{\gamma'}=C_{\gamma+\gamma'}$.
	\item Every irreducible module $N$ of $H$ is a sum of products $V_{\mu+K}\otimes N_\mu$ over $|\Gamma|$ momenta $\mu$. The $N_\mu$ are irreducible modules of $C$ of weight $h_N-\frac12(\mu,\mu)$ modulo $1$, and $C_\gamma\boxtimes N_\mu=N_{\mu+\gamma}$. Every irreducible module of $C$ is of this form for exactly $|K^*/K|/|\Gamma|$ pairs $(N,\mu)$. If $H$ has $r$ irreducible modules, $C$ has $r\,|\Gamma|^2/|K^*/K|$.
\end{enumerate}
\end{lem}
\noindent\emph{Proof.} Momenta add in operator products, so $\Gamma$ is a group. A homomorphism from $\Gamma$ to the phases gives a symmetry of $H$, which multiplies the states of momentum $\gamma$ by the value at $\gamma$. The fixed points form $V_K\otimes C$. By Theorem~\ref{thm:fixed}(a) this VOA is rational and $C_2$-cofinite, and so is its factor $C$. The other states form simple currents $V_{\gamma+K}\otimes C_\gamma$ of $V_K\otimes C$, which multiply like the elements of $\Gamma$ \cite{McRae:2021,CreutzigKanadeLinshawRidout:2019}. This is (a), except for the unitarity of the modules.

For (b) we apply Theorem~\ref{thm:sce} to $H$ as an extension of $V_K\otimes C$ by $\Gamma$. No module is fixed, because fusion with $V_{\gamma+K}$ shifts the momentum. So each $N$ is one orbit with $|\Gamma|$ members. Given an irreducible module $X$ of $C$, the product $V_{\mu+K}\otimes X$ occurs in a module of $H$ if all charges \eqref{eq:charge} vanish. This fixes the phases $\e^{2\pi i(\gamma,\mu)}$ for all $\gamma\in\Gamma$, which leaves $|K^*/K|/|\Gamma|$ momenta $\mu$. For each of them $N$ is unique. This gives the number of pairs, and counting all pairs gives the number of modules. Every $X$ is contained in some $N$, so it is unitary.\qed

\noindent We begin with the commutants. To apply Theorem~\ref{thm:pairs} to $V=\mathrm{Com}(A,H)$ for an affine VOA $A$, we have to show three things: $V$ is rational, its partner $W$ is known, and every module of $W$ occurs in $H$. As in Appendix~\ref{app:commutants}, $V$ is rational and $C_2$-cofinite if it contains a product of rational VOAs with the full central charge, and $W$ is $A$ extended by those $L(\lambda)$ with integer $h_\lambda$ that have a highest-weight state in $H$ whose total weight is exactly $h_\lambda$. The result for the three candidates without Hypothesis~\ref{hyp:commutant} is
\begin{equation}
	\renewcommand{\arraystretch}{1.3}\setlength{\arraycolsep}{3pt}
	\begin{array}{lcccc}
		\toprule
		\text{\No}&H&W&\text{Weights }h_M&\text{Rational VOA in }V\\\midrule
		\nr{376}&\text{\No~\nr{78}}&A_{1,1}&0,\frac14&V\text{ (Lemma~\ref{lem:remove})}\\
		\nr{549}&\text{\No~\nr{78}}&G_{2,1}&0,\frac25&\mathcal M(5,4)\otimes\mathcal M(4,3)\otimes B\\
		\nr{454}&\mathrm{Ex}_{\Z_2}(A_{1,5}\otimes E_{7,1})&\mathrm{Ex}_{\Z_2}(A_{1,8})&0,\frac15,\frac35,\frac35&D_{4,1}\otimes\mathcal C(1,5)\otimes\mathcal C(1,6)\otimes\mathcal C(1,7)\\\bottomrule
	\end{array}
	\label{eq:pairdata}
\end{equation}
where $B$ is the commutant of $D_{4,1}$ in \voa{78}. The weights $h_N-h_M$ agree with those of the candidates. So do the fusion coefficients. Those of $W$ and $H$ follow from their matrices $S$, where \voa{78} has the modular datum of $G_{2,3}$ (Section~\ref{sec:inner}). Hence $V$ has the modular datum of the candidate, and Hypothesis~\ref{hyp:atlas} is not needed. We now explain the entries.

For \Nos~\nr{376} and \nr{549} everything follows from the currents of \voa{78}. By \eqref{eq:count78} there are $28$, and they form $\mathbf8\oplus\mathbf{10}\oplus\overline{\mathbf{10}}$ under an $\mathfrak{sl}_3$. Since $\mathfrak{sl}_3$ acts non-trivially on all three parts, and the $\mathbf8$ occurs only once, they lie in one simple Lie algebra, and the only one of dimension $28$ is $\mathfrak{so}(8)$. Its level is one, because $D_{4,2}$ has $c=7$, which is more than the $c=6$ of $H$. So $H$ contains $D_{4,1}$. This is a lattice VOA, and by Lemma~\ref{lem:remove} its commutant $B$, with $c=2$, is rational. For \cand{549} we remove $G_{2,1}$, using $\mathfrak g_2\subset\mathfrak{so}(7)\subset\mathfrak{so}(8)$. The VOAs $G_{2,1}\subset B_{3,1}\subset D_{4,1}$ have the central charges $\frac{14}5,\frac72,4$. The two differences $\frac7{10}$ and $\frac12$ are those of $\mathcal M(5,4)$ and $\mathcal M(4,3)$, and together with $B$ they give the full central charge $\frac{16}5$ of $V$. The module $L(\omega_1)$ of weight $\frac25$ cannot extend $G_{2,1}$, so $W=G_{2,1}$. It occurs in $H$, because the $28$ currents split under $\mathfrak g_2$ into $\mathbf{14}\oplus\mathbf7\oplus\mathbf7$.

For \cand{454} we need an $\mathfrak{sl}_2$ of level three in $E_{7,1}$, and we build it from three of level one. We choose three orthogonal roots of $\mathfrak e_7$ such that the roots orthogonal to all of them form $D_4$. This gives $\mathfrak{so}(8)\oplus\mathfrak{sl}_2\oplus\mathfrak{sl}_2\oplus\mathfrak{sl}_2\subset\mathfrak e_7$. The other currents of $E_{7,1}$ are three products of an eight-dimensional representation of $\mathfrak{so}(8)$ with doublets of two of the $\mathfrak{sl}_2$. Under the diagonal of the three $\mathfrak{sl}_2$, which has level three, two doublets form a singlet and a triplet. So there are $28+3\cdot8=52$ singlets, which form $\mathfrak f_4$ \cite{Dynkin:1952}, and $3+3\cdot8=27$ triplets. Adding the $\mathfrak{sl}_2$ of $A_{1,5}$ to this diagonal gives $A=A_{1,8}$. So $V$ has $c=\frac{64}7-\frac{12}5=\frac{236}{35}$, and its currents are the $52$ singlets. If we add the three $\mathfrak{sl}_2$ to that of $A_{1,5}$ one at a time, the level grows from $5$ to $8$, and each step leaves one of the cosets in \eqref{eq:pairdata} in $V$. With $D_{4,1}$ they have the full central charge $4+\frac{25}{28}+\frac{11}{12}+\frac{14}{15}=\frac{236}{35}$.

It remains to find $W$ and to show that all its modules occur in $H$. The only non-trivial module of $A_{1,8}$ with integer weight is $L(8)$, of weight $2$. The VOA $H$ is $A_{1,5}\otimes E_{7,1}$ extended by $L(5)\otimes L(\omega_7)$, of weight $\frac54+\frac34=2$. The lowest states of $L(\omega_7)$ include a product of three doublets, one for each $\mathfrak{sl}_2$, and hence a state of charge $3$. Together with the highest-weight state of $L(5)$ it gives a state of charge $5+3=8$ and weight $2$. This is exactly the lowest weight of $L(8)$, so $W=\mathrm{Ex}_{\Z_2}(A_{1,8})$. Its module of weight $\frac15$ contains $L(2)$ and occurs in $H$ among the triplets. The modules of $W$ in $H$ are closed under fusion \cite{McRae:2024}, and $L(2)\boxtimes L(2)=L(0)\oplus L(2)\oplus L(4)$, where $L(4)$ gives both modules of weight $\frac35$. So all four occur. With the three modules of $H$, of weights $0,\frac27,\frac67$, there are twelve pairs.

For \cand{398} we want to replace the factor $A_{2,5}$ in $G_{2,5}$ by $A_{5,1}$, as in \eqref{eq:mirror405}, where $C=\mathrm{Com}(A_{2,5},G_{2,5})$ and $G_{2,5}$ is the sum of all $L(\lambda)\otimes C_\lambda$. The replacement is possible because $C$ mirrors $A_{2,5}$. To show this, we first check that the two are a dual pair. The only non-trivial module of $A_{2,5}$ with integer weight is $L(2,2)$, of weight $1$. Its lowest states form a $\mathbf{27}$, which does not fit into the $14$ currents of $G_{2,5}$. So $A_{2,5}$ is the commutant of $C$. By Hypothesis~\ref{hyp:commutant} and \cite{McRae:2021rat}, $C$ is rational and $C_2$-cofinite. The currents of $G_{2,5}$ form $\mathbf8\oplus\mathbf3\oplus\overline{\mathbf3}$ under $\mathfrak{sl}_3$. So $L(1,0)$ occurs in $G_{2,5}$, and since it generates all modules of $A_{2,5}$ by fusion, all $L(\lambda)$ occur. By \eqref{eq:dualpair} the map from $L(\lambda)$ to the dual of $C_\lambda$ is then a braid-reversed equivalence.

Such an equivalence carries extensions of $A_{2,5}$ over to $C$. Since $A_{5,1}=L(0,0)\oplus L(2,2)$ is a VOA, so is $C'=C_{(0,0)}\oplus C_{(2,2)}$, which is called the \emph{mirror extension} \cite{Xu:2007,DongJiaoXu:2014}, \cite[Thm.~3.5]{Lin:2017}. It is rational and $C_2$-cofinite, because it contains $C$ with the same stress tensor. In the same way, the six modules $L(\omega_i)$ of $A_{5,1}$ correspond to the duals of six modules of $C'$, each the sum of the $C_\lambda$ for which $L(\omega_i)$ contains $L(\lambda)$. This is again a braid-reversed equivalence. So \eqref{eq:mirror405} is a gluing of $A_{5,1}$ and $C'$, and a VOA by Theorem~\ref{thm:gluing}, where the duals cancel. To find its modules, we use that glued modules disappear and only centralizers remain. In $G_{2,5}$ all modules of $A_{2,5}$ are glued, so the modules of $G_{2,5}$ correspond to the centralizer of the $C_\lambda$. The extension of $C$ to $C'$ only involves the $C_\lambda$ and does not change this centralizer. In $V$ all modules of $A_{5,1}$ are glued, so the same centralizer remains, and $V$ has twelve modules with the weights of $G_{2,5}$ modulo $1$ and the same fusion coefficients. So $V$ has the modular datum of $G_{2,5}$, which is that of the candidate, because $G_{2,5}$ realizes \cand{396} by the first route. It is unitary, because $C$ is completely unitary \cite[Theorem~I]{Gui:2026}, and so are $C'$ and the gluing \cite{Gui:2022,CarpiGaudioGiorgettiHillier:2023}.

We turn to the fixed points. For \cand{237}, Theorem~\ref{thm:fixed} does not give the weights of the twisted modules. They are given in \cite{BarronDongMason:2002}, and the twisted modules are unitary \cite[Prop.~10.13]{Gui:2024}.

For \Nos~\nr{492} and \nr{493} we have $U=\mathrm{Ex}_{\Z_2}(A\otimes V_{\sqrt{10}\Z})$ with $A=C_{3,1}$ or $A=A_{1,3}$. The symmetry is easy to write down on $A\otimes V_{\sqrt{10}\Z}$, but we also need it on the added simple current, with order two and with unitary twisted modules. We avoid this work with a lattice VOA where all of this is known, namely $V_L$ for $L=D_6[6;4]$ with the symmetry $g$ that gives \cand{392} (Table~\ref{tab:involutions}). The lattice consists of $D_6\oplus\sqrt{10}\Z$ and one more coset, which contains $(\omega_6,\frac{\sqrt{10}}2)$. The symmetry $g$ reverses the direction of $\sqrt{10}\Z$, and on $V_{D_6}$ it is generated by the current $\beta=\frac12\omega_6$.

The plan is to find an affine VOA $A'$ in $V_L$ on which $g$ acts trivially and whose commutant is $U$. Then $g$ is also a symmetry of $U$. We use $V_{D_6}=D_{6,1}\supset C_{3,1}\otimes A_{1,3}$, which comes from the action of $\mathfrak{sp}_6\oplus\mathfrak{sl}_2$ on $\C^6\otimes\C^2=\C^{12}$. The central charges agree, $\frac{21}5+\frac95=6$, and no non-trivial module of the two factors has integer weight. So the factors are each other's commutants. We call one of them $A$ and the other $A'$. The current $\beta=(\frac14,\dots,\frac14)$ has the charges $\pm\frac14$ on $\C^{12}$, each six times. A current of $\mathfrak{sp}_6$ with these charges on $\C^6$ has the same property, and so has a current of $\mathfrak{sl}_2$ with these charges on $\C^2$. We can therefore embed $\mathfrak{sp}_6\oplus\mathfrak{sl}_2$ such that $\beta$ is a current of $A$. Then $g$ acts trivially on $A'$.

It remains to show that $\mathrm{Com}(A',V_L)=U$. The commutant contains $A\otimes V_{\sqrt{10}\Z}$ from the first part of $L$. In the other coset, the lowest states of $V_{\omega_6+D_6}$ form a spinor representation of $\mathfrak{so}(12)$ with a state of charge $(\beta,\omega_6)=\frac34$. The two spinor representations decompose under $\mathfrak{sp}_6\oplus\mathfrak{sl}_2$ in the two ways below, and for each $A$ only one contains this charge:
\begin{equation}
	\mathbf{32}=\mathbf{14}'\otimes\mathbf1\oplus\mathbf6\otimes\mathbf3\ \text{ for }A=C_{3,1},\qquad\mathbf{32}=\mathbf1\otimes\mathbf4\oplus\mathbf{14}\otimes\mathbf2\ \text{ for }A=A_{1,3}.
	\label{eq:spinors}
\end{equation}
The singlets of $A'$ are the $\mathbf{14}'$ and the $\mathbf4$. They are the lowest states of the simple current $J_A=L(\omega_3)$ or $L(3)$ of $A$, of weight $\frac34$. No other module of $A$ has the weight $\frac34$ modulo $1$ of the states in $V_{\omega_6+D_6}$. So the other coset contributes $J_A\otimes V_{\sqrt{10}/2+\sqrt{10}\Z}$, of weight $\frac34+\frac54=2$, and the commutant is $U$. The symmetry $g$ has order two on it. The fixed points are the commutant of $A'$ in \voa{392}, so their modules are contained in modules of this VOA \cite{KrauelMiyamoto:2015} and are unitary.

Now we count the modules. We label those of $A\otimes V_{\sqrt{10}\Z}$ by $(\lambda,m)$, with $m$ modulo $10$ and the weight $h_\lambda+\frac{m^2}{20}$. Half of these $40$ receive no phase from the simple current and form pairs, so $U$ has ten modules. The symmetry maps $m$ to $-m$. The simple current shifts $m$ by $5$, so a module of $U$ is preserved if it contains some $(\lambda,0)$. There are two, with $h_\lambda=0$ and with $h_\lambda=\frac35$ for $C_{3,1}$ or $\frac25$ for $A_{1,3}$. The other eight are exchanged in pairs.

So there are also two twisted modules. In their weights the reversed boson contributes $\frac1{16}$. On $A$ the symmetry is generated by $\beta$, and by \eqref{eq:innerweight} the weight is $h_\lambda$ plus the charge of the highest-weight state plus $\frac12(\beta,\beta)=\frac3{16}$. For the four modules of $A$, in the order of their weights $h_\lambda$, the charges are $0,\frac14,\frac12,\frac34$. The sums are $\frac14$ or $\frac7{20}$ modulo $\frac12$ for \cand{492}, and $\frac14$ or $\frac3{20}$ for \cand{493}. Each twisted module has one of the two values. To see that both occur, take the trace of $g$ over $U$. Only states with momentum zero contribute, so the trace is a factor from the boson times the character of $A$, weighted by the phases from $\beta$. The transformation $\tau\mapsto-1/\tau$ turns it into a combination of the characters of the twisted modules, in which every $\lambda$, and hence each value, appears with the positive coefficient $S_{0\lambda}$. The weights modulo $1$ are
\begin{equation}
	\renewcommand{\arraystretch}{1.3}
	\begin{array}{lccc}
		\toprule
		\text{Candidate}&\text{Exchanged pairs}&\text{Preserved modules}&\text{Twisted modules}\\\midrule
		\nr{492}&\frac15,\frac25,\frac45,\frac45&0,0,\frac35,\frac35&\frac14,\frac34,\frac7{20},\frac{17}{20}\\
		\nr{493}&\frac15,\frac15,\frac35,\frac45&0,0,\frac25,\frac25&\frac14,\frac34,\frac3{20},\frac{13}{20}\\\bottomrule
	\end{array}
	\label{eq:modules501}
\end{equation}

For the last construction we remove a lattice VOA $V_K$ from an affine VOA $H$, so now $C=\mathrm{Com}(V_K,H)$. With the group $\Gamma$ of the momenta in $H$, Lemma~\ref{lem:remove} gives the number of its modules:
\begin{equation}
	\renewcommand{\arraystretch}{1.3}
	\begin{array}{lccccc}
		\toprule
		H&\text{Modules of }H&K&|K^*/K|&|\Gamma|&\text{Modules of }C\\\midrule
		A_{2,7}&36&\sqrt7Q&147&49&36\cdot49^2/147=588\\
		C_{3,3}&20&\sqrt{18}\Z&18&9&20\cdot9^2/18=90\\
		A_{1,23}&24&\sqrt{46}\Z&46&23&24\cdot23^2/46=276\\\bottomrule
	\end{array}
	\label{eq:removecount}
\end{equation}
Here $Q$ is the root lattice of $\mathfrak{sl}_3$, and the last row is \eqref{eq:pfsl2}. To find $K$ in the first row, note that in $A_{2,7}$ a charge $\alpha\in Q$ corresponds to the momentum $\frac\alpha{\sqrt7}$. The seventh power of the current of a root $\alpha$ has the charge $7\alpha$ and the weight $7$. This is exactly the weight $\frac{(7\alpha,7\alpha)}{14}$ of the charge, so the state belongs to the lattice VOA. For $C_{3,3}$ we remove the current $x$ for which the two short simple roots have the charge $0$ and the long one has the charge $2$, because the currents that commute with it are $x$ itself and an $\mathfrak{sl}_3$, and \cand{249} has eight currents. We have $(x,x)=6$, so at level three a charge $t$ corresponds to the momentum $\frac t{\sqrt{18}}$ and accounts for the weight $\frac{t^2}{36}$. The three positive long roots are orthogonal, and the third powers of their currents together give a state of charge $18$ and weight $9$. So $K=\sqrt{18}\Z$, and since all charges are even, $|\Gamma|=9$.

We extend $C$ by the powers of a simple current $C_\gamma$, with $\gamma=\frac1{\sqrt7}(\alpha_1+3\alpha_2)$ for \cand{365} and $\gamma=\frac6{\sqrt{18}}$ for \cand{249}. Since $(\gamma,\gamma)=2$, the weight $-\frac12(\gamma,\gamma)$ modulo $1$ is an integer. $C_\gamma$ generates a group of prime order, $7$ or $3$. A module of $C$ has only $\frac{147}{49}=3$ or $\frac{18}9=2$ labels $(N,\mu)$. Fusion with $C_\gamma$ changes every label, so on a fixed module the group would permute the labels in sets of $7$ or $3$, which is impossible. So no module is fixed, and $\frac{588}{7^2}=12$ and $\frac{90}{3^2}=10$ modules remain. The labels with integer $(\gamma,\mu)$ give the weights $h_N-\frac12(\mu,\mu)$ modulo $1$,
\begin{equation}
	\text{\No~\nr{365}: }0,0,0,\tfrac15,\tfrac15,\tfrac3{10},\tfrac12,\tfrac35,\tfrac35,\tfrac45,\tfrac45,\tfrac45,\qquad\text{\No~\nr{249}: }0,0,0,\tfrac17,\tfrac27,\tfrac37,\tfrac12,\tfrac47,\tfrac57,\tfrac67.
	\label{eq:weights367}
\end{equation}
For \cand{249} we also need the number of currents. There are only the eight of $\mathfrak{sl}_3$, because a current in $C_{\pm\gamma}$ would give a state of $C_{3,3}$ with charge $\pm6$ and weight $1+\frac{6^2}{36}=2$, while each unit of weight adds at most the charge $2$. Both extensions and their modules are unitary by the argument at the end of the proof of Theorem~\ref{thm:inner}, with simple currents in place of twisted modules.

For \cand{369} we multiply $C=\mathrm{PF}_{23}$ by two lattice VOAs and extend by the powers of
\begin{equation}
	J=V_{1/\sqrt6+\sqrt6\Z}\otimes V_{37/\sqrt{138}+\sqrt{138}\Z}\otimes M^{0,2}\qquad\text{of weight}\qquad\tfrac1{12}+\tfrac{1369}{276}+\tfrac{22}{23}=6,
	\label{eq:gen371}
\end{equation}
where $M^{0,2}$ is the simple current of $\mathrm{PF}_{23}$ with charge $2$ from \eqref{eq:pfsl2}. The order of $J$ is $138$, and all powers have integer weight. Each power but the last shifts the label of $V_{\sqrt{138}\Z}$, so no module is fixed. By Theorem~\ref{thm:sce}(c) and \eqref{eq:pfS} we know the matrix $S$, and the comparison of Section~\ref{sec:identify} gives \cand{369}.

\section{Details of the Exotic Constructions}\label{app:exotic}

This appendix contains the general theorems and the proofs that Section~\ref{sec:exotic} leaves out.

\subsection{Condensable Algebras and Lattice VOAs}\label{app:ambient}

In Section~\ref{sec:ex-where} we enlarged the VOA $V$ of an exotic candidate to $V\oplus N$ and recognized a lattice VOA from its central charge, its modules and its currents. Agreement of these data does not prove that the two VOAs are equal. Here we prove a theorem that closes this gap. We first state precisely what a condensable algebra is and how the modules of the larger VOA are found.

Let $V$ be a VOA and $\mathcal C$ its modular tensor category. A larger VOA is in particular a module $A$ of $V$, and its operator products give a product $A\boxtimes A\to A$, where $\boxtimes$ is the fusion product. A \emph{condensable algebra} in $\mathcal C$ is a module $A$ of $V$ with a product $A\boxtimes A\to A$ such that
\begin{itemize}[itemsep=2pt,topsep=4pt]
	\item the product is associative and does not change if the two factors are exchanged, as the operator product requires;
	\item $A$ contains $V$ exactly once, and the vacuum of $V$ is the unit of the product;
	\item all weights in $A$ are integers;
	\item $A$ is simple: no submodule except zero and $A$ is mapped to itself under multiplication by $A$.
\end{itemize}
These conditions make sense in every modular tensor category, if the phases $\e^{2\pi ih_i}$ replace the weights and the unit object replaces $V$. In $\mathcal C$, every condensable algebra comes from a VOA. The simple VOAs that contain $V$, have the same stress tensor and have the vacuum as their only state of weight $0$ correspond exactly to the condensable algebras in $\mathcal C$ \cite{HuangKirillovLepowsky:2015}. We write $V_A$ for the VOA that corresponds to $A$. It is again rational and $C_2$-cofinite.

The modules of $V_A$ are also found in $\mathcal C$. An \emph{$A$-module} is a module $M$ of $V$ on which $A$ acts in a way that is compatible with the product of $A$. It is called \emph{local} if the action does not change when $A$ is first moved once around $M$. This means that the fields of $V_A$ are single-valued on $M$, so the modules of $V_A$ are exactly the local $A$-modules \cite{HuangKirillovLepowsky:2015}. Let $d_i$ be the quantum dimensions of the irreducible modules of $V$, and let $d_A$ be that of $A$, the sum of the quantum dimensions of its parts. The quantum dimension of a module of $V_A$ is its quantum dimension as a module of $V$, divided by $d_A$, and the sum of the squares of the quantum dimensions of all irreducible modules of $V_A$ is $\sum_id_i^2/d_A^2$ \cite{KirillovOstrik:2002}. If $A=V\oplus N$ and all $n$ irreducible modules of $V_A$ are simple currents, this sum is $n$, and
\begin{equation}
	n=\frac{\sum_id_i^2}{(1+d_N)^2}.
	\label{eq:localcount}
\end{equation}
For \cand{297} we have $\sum_id_i^2=\frac{693+77\sqrt{77}}2$ and $(1+d_N)^2=\frac{99+11\sqrt{77}}2$, so $n=7$, as in Section~\ref{sec:ex-where}.

These facts also show that the categories of the candidates \Nos~\nr{341}, \nr{359} and \nr{360} have no condensable algebra except $V$. The sum $\sum_id_i^2/d_A^2$ is at least $1$, because $V_A$ itself contributes $1$, so there are only finitely many sums $A$ of modules with integer weights to check. For each of them except $V$, the analogue of \eqref{eq:S299} has a negative coefficient. This is impossible, because the coefficients are sums of products of quantum dimensions and multiplicities.

In Section~\ref{sec:ex-where} we used without proof that $V\oplus N$ is a condensable algebra. For the categories that come from near-group categories the reason is the following. Every Drinfeld center contains a condensable algebra whose modules, local or not, form the fusion category from which it was built \cite{DavydovMuegerNikshychOstrik:2013}. Here the center is a product of $\mathcal C$ and a category of simple currents. So every irreducible object of the center is a product of one object from each factor. The part of the algebra in which the second factor is the unit object is again a condensable algebra, now in $\mathcal C$. Its quantum dimension is the sum of the squares of all quantum dimensions in $\mathcal C$, divided by the same sum for the near-group category \cite{DavydovMuegerNikshychOstrik:2013}. This ratio is $1+d_N$ (for \cand{297} the two sums are $7(1+d_N)^2$ and $7(1+d_N)$), and $V\oplus N$ is the only sum of modules with this quantum dimension that has integer weights and contains $V$ once. This covers the candidates \Nos~\nr{163}, \nr{297} and \nr{298}, and also \Nos~\nr{399}--\nr{401}, whose categories arise from near-group categories with the group $\Z_9$. For \cand{366} the statement is proved in \cite{Arhancet:Haagerup}. For \cand{269} the Drinfeld center also contains a condensable algebra, but we do not show that it is $V\oplus N$. So for \Nos~\nr{269} and \nr{333} it remains a guess until the VOA is constructed.

We now turn to the theorem. Suppose that all irreducible modules of $V_A$ are simple currents. They form a finite abelian group $G$ under fusion, and their lowest weights modulo $1$ define a function $h$ on $G$. This function is quadratic and non-degenerate: $h(-g)=h(g)$, because dual modules have the same lowest weight, and $h(g+g')-h(g)-h(g')$ is linear in $g$ and in $g'$, because it gives the phase that arises when one module is moved once around the other, and since $S$ is invertible, only $g=0$ has trivial phases with all $g'$. For a lattice VOA $V_\Lambda$ the group is $\Lambda^*/\Lambda$, where $\Lambda^*$ is the dual lattice, and $h(\mu)=\frac12(\mu,\mu)$ modulo $1$. In general the pair $(G,h)$ determines the modular tensor category of $V_A$ \cite{DrinfeldGelakiNikshychOstrik:2010}. But different VOAs can have the same category, so it is not enough to find a lattice VOA with the same pair. The theorem says that for $c\le8$, and if $G$ has few generators, only lattice VOAs are possible.

\begin{thm}\label{thm:ambient}
Let $V$ be a VOA as in Section~\ref{sec:bootstrap} with $c\le8$, and let $A$ be a condensable algebra in its modular tensor category such that all irreducible modules of $V_A$ are simple currents. Suppose that the group $G$ which they form is generated by fewer than $16-c$ elements. Then $c$ is an integer, and the larger VOA $V_A$ is the lattice VOA $V_\Lambda$ of a positive-definite even lattice $\Lambda$ of rank $c$. The group $\Lambda^*/\Lambda$ with the function $\frac12(\mu,\mu)$ modulo $1$ is $(G,h)$.
\end{thm}
\noindent\emph{Proof.} The idea is to combine $V_A$ with a lattice VOA to a holomorphic VOA, that is, one whose only irreducible module is the VOA itself. We choose the central charge $16$, which leaves enough room for the second factor. All holomorphic VOAs with this central charge are known. They are lattice VOAs, and we recover $V_A$ in them as a commutant.

We first find the lattice VOA to combine with. It must have the same group $G$ and opposite weights. For every such pair there is an even lattice, not necessarily positive-definite, whose group and function are $(G,h)$ \cite{Nikulin:1979}. Its signature $s$, the number of positive minus the number of negative directions, satisfies $\sum_{g\in G}\e^{2\pi ih(g)}=\sqrt{|G|}\,\e^{2\pi is/8}$. The same formula with $c$ in place of $s$ holds for $V_A$. To see this, let $T$ be the matrix of $\tau\mapsto\tau+1$, with the diagonal entries $\e^{2\pi i(h(g)-c/24)}$. All quantum dimensions are $1$, so $S_{0g}=1/\sqrt{|G|}$, and the formula is the vacuum entry of $STS=T^{-1}ST^{-1}$, which is the relation $(ST)^3=S^2$ in another form. So $c$ equals $s$ modulo $8$, and in particular $c$ is an integer. If we reverse the sign of the inner product of this lattice, we obtain the pair $(G,-h)$ and the signature $-s$, which equals $16-c$ modulo $8$. By assumption $16-c$ is larger than the number of generators of $G$. Under these two conditions there is a positive-definite even lattice $\Lambda'$ of rank $16-c$ whose group $\Lambda'^*/\Lambda'$ with its function is $(G,-h)$ \cite{Nikulin:1979}.

Next we glue, as in Section~\ref{sec:tensor}. The irreducible modules $M_g$ of $V_A$ and $M'_g$ of $V_{\Lambda'}$ are both labeled by $g\in G$, and $M_g$ and $M'_g$ have opposite weights modulo $1$. So the products $M_g\otimes M'_g$ are simple currents of integer weight that form a group, and their sum
\begin{equation}
	H=\bigoplus_{g\in G}M_g\otimes M'_g
	\label{eq:H16}
\end{equation}
is a VOA that extends $V_A\otimes V_{\Lambda'}$. The product $V_A\otimes V_{\Lambda'}$ has $|G|^2$ irreducible modules, all of them simple currents. Fusion with a simple current then leaves no module fixed, and as for \cand{365} in Section~\ref{sec:special} the extension by a group of order $|G|$ divides the number of modules by $|G|^2$. So $H$ has only one irreducible module and is holomorphic. Its only state of weight $0$ is the vacuum, because for $g\ne0$ the lowest weight of $M'_g$ is positive, and that of $M_g$ is not negative by the assumptions of Section~\ref{sec:bootstrap}. Its central charge is $c+(16-c)=16$. Every such VOA is the lattice VOA $V_L$ of one of the two even unimodular lattices $L$ of rank $16$ \cite{DongMason:holomorphic}.

We now know that $V_{\Lambda'}$ is contained in $V_L$, but its free bosons need not be those of $V_L$. We show that they can be chosen in this way, and that $\Lambda'$ is then a sublattice of $L$. The free bosons of $V_{\Lambda'}$ are commuting currents of $V_L$, and by \eqref{eq:H16} $V_L$ has a basis of states with definite real charges under them. They therefore lie in a Cartan subalgebra of the Lie algebra of all currents. The free bosons of $V_L$ span another one, and a symmetry generated by the currents maps the first to the second. After this symmetry the free bosons of $V_{\Lambda'}$ are combinations of those of $V_L$. This identifies $\Lambda'\otimes\R$ with a subspace of $L\otimes\R$ with the same inner product. Let $\beta\in\Lambda'$. The state $\e^\beta$ of $V_{\Lambda'}$ has charge $\beta$ and weight $\frac12(\beta,\beta)$. In $V_L$ it is a sum of states with momenta $\alpha\in L$, and because of its charge the orthogonal projection of each $\alpha$ to the subspace is $\beta$. A state of momentum $\alpha$ has at least the weight $\frac12(\alpha,\alpha)\ge\frac12(\beta,\beta)$, with equality only for $\alpha=\beta$. So $\beta$ belongs to $L$, and $\e^\beta$ is, up to a factor, the state of $V_L$ with this momentum.

Finally we compute the commutant of $V_{\Lambda'}$ in $H=V_L$ in two ways. It consists of the states that have the vacuum of $V_{\Lambda'}$ as their second factor in \eqref{eq:H16}. Among the $M'_g$ only $V_{\Lambda'}$ itself contains the vacuum, so the commutant is $V_A$. On the other hand, $\Lambda'$ is a sublattice of $L$, so the commutant is the lattice VOA of $\Lambda=\{\alpha\in L:(\alpha,\Lambda')=0\}$, which has rank $16-(16-c)=c$. Hence $V_A=V_\Lambda$, and the statement on $\Lambda^*/\Lambda$ follows by comparing the modules.\qed

\noindent We apply the theorem to the nine candidates of Table~\ref{tab:exotic}. If $V\oplus N$ is a condensable algebra, the calculation of Section~\ref{sec:ex-where}, repeated with the matrix $S$ of each candidate, shows that all irreducible modules of the larger VOA are simple currents. Three candidates need one more step, because some of the remaining modules of $V$ have the same weight modulo $1$ and could be mixed. For \Nos~\nr{269} and \nr{333} these modules come in pairs. Each of them has the coefficient $1$ in the analogue of \eqref{eq:S299} and the quantum dimension $\frac12(1+d_N)$, so the two modules of a pair must combine into one module of $V_A$ with quantum dimension $1$. For \cand{366}, besides $N$, the VOA $V$ has two modules of weight $1$, each with the coefficient $2$ in the analogue of \eqref{eq:S299}. Both have quantum dimension $1+d_N$. They give either four modules of $V_A$ with quantum dimension $1$, or a single one with quantum dimension $2$ that contains both. In the second case $V_A$ would have six irreducible modules, this one and five simple currents. Fusion with a simple current preserves the quantum dimension, so it would map this module to itself. The fusion product of the module with its dual would then contain all five simple currents, although its quantum dimension is only $4$. This is impossible, so there are nine simple currents. For all nine candidates the number of simple currents and their weights modulo $1$ determine the group:
\begin{equation}
	\renewcommand{\arraystretch}{1.3}
	\begin{array}{lcccccc}
		\toprule
		\text{\No}&\nr{163}&\nr{269}&\nr{297},\nr{298}&\nr{333}&\nr{366}&\nr{399}\text{--}\nr{401}\\\midrule
		G&\Z_5&\Z_2\times\Z_2&\Z_7&\Z_6&\Z_3\times\Z_3&\Z_9\\\bottomrule
	\end{array}
	\label{eq:exgroups}
\end{equation}
These groups have at most two generators, and $16-c$ is at least $8$, so the theorem applies.

There are only finitely many positive-definite even lattices of rank $c$ with a given pair $(G,h)$. For each candidate except \nr{366} we compared the vacuum characters of their lattice VOAs with $\chi_0+\chi_N$, and this selects the lattice in Table~\ref{tab:exotic}. For \cand{366} the lattice is given in \cite{Arhancet:Haagerup}. Two of the lattices in Table~\ref{tab:exotic} are not root lattices. The lattice for \cand{163} is generated by $E_7$, an orthogonal vector $u$ with $(u,u)=10$, and $\omega+\frac12u$, where $\omega$ is a shortest vector of $E_7^*$ outside $E_7$. The new vector has norm $\frac32+\frac{10}4=4$, and the determinant is $\frac{2\cdot10}{2^2}=5$. The lattice for the candidates \Nos~\nr{399} and \nr{400} is generated by $D_7$, an orthogonal vector $u$ with $(u,u)=36$, and $\omega+\frac14u$, where $\omega$ is a weight of the spinor representation of $D_7$. The new vector has norm $\frac74+\frac{36}{16}=4$, and the determinant is $\frac{4\cdot36}{4^2}=9$.

\subsection{Subalgebras of Lattice VOAs}\label{app:subalgebra}

In Section~\ref{sec:ex-build} we defined a VOA $U$ inside a lattice VOA $V_\Lambda$ by finitely many generators. This definition leaves three questions open. We have to know that $U$ is unitary, how many states it has at each weight, and what can be said about its modules. The first question is answered here for all candidates of Section~\ref{sec:ex-build} except \cand{400}, and the second for all except \Nos~\nr{269}, \nr{298} and \nr{400}. For the third we collect the general facts that Appendices~\ref{app:modules} to~\ref{app:ex407} need.

\subsubsection*{Unitarity and Size}

We write $a_{(n)}$ for the modes of the field of $a$, as in Section~\ref{sec:ex-build}. If $a$ has weight $w$, the mode $a_{(n)}$ changes the weight by $w-n-1$. We call it raising, preserving or lowering, according to whether this number is positive, zero or negative. All coordinates refer to the basis of $V_\Lambda$ that consists of the states $\alpha_{i_1}(-n_1)\cdots\alpha_{i_l}(-n_l)\,\e^\beta$, where the $\alpha_i$ form a basis of $\Lambda$ and $\beta\in\Lambda$. In this basis the products of $V_\Lambda$ have rational coefficients.

In a unitary VOA the inner product comes with an antilinear map $\phi$ that sends each state to that of the conjugate field, and the adjoint of a mode of $a$ is a combination of modes of $\phi(a)$ and $\phi(L_1a)$, $\phi(L_1^2a)$ and so on. It is more convenient to use the bilinear form $(u,v)=\langle\phi(u),v\rangle$, for which the adjoint of a mode of $a$ involves only $a$ and the $L_1^ka$. If $L_1a=0$ and $a$ has weight $w$, the adjoint of $a_{(n)}$ is $\pm a_{(2w-2-n)}$, so the adjoint of a raising mode is lowering. This form is non-degenerate at each weight, and orthogonality below refers to it. For the subspaces that $\phi$ maps to themselves this is the same as orthogonality for the inner product.

The first lemma shows that unitarity can be checked on the generators. The coordinates of our generators are simplest if we do not insist on the standard map $\phi$. We may also use the maps $\phi'=g\phi g^{-1}$, where $g$ is a symmetry of $V_\Lambda$ that multiplies the states of momentum $\beta$ by positive numbers $\epsilon(\beta)$ with $\epsilon(\beta+\beta')=\epsilon(\beta)\epsilon(\beta')$. They belong to the inner products $\langle g^{-1}u,g^{-1}v\rangle$, for which $V_\Lambda$ is unitary as well.

\begin{lem}\label{lem:exunitary}
Let $U\subset V_\Lambda$ be generated by a space $X$ of states with $\phi'(X)=X$, and let $U$ contain the stress tensor of $V_\Lambda$. Then $U$ is unitary and simple, and every module of $V_\Lambda$ is a direct sum of irreducible unitary modules of $U$. The complex conjugates of the coordinates of $X$ define a VOA isomorphic to $U$.
\end{lem}
\noindent\emph{Proof.} The map $\phi'$ respects all products, so $\phi'(U)=U$. Hence the adjoint of a mode of a state in $U$ is a combination of modes of states in $U$, and $U$ is unitary with the inner product of $V_\Lambda$. The modules of $V_\Lambda$ are unitary \cite{DongLin:2014}, and in each of them the orthogonal complement of a submodule of $U$ is again a submodule of $U$. The spaces of given weight are finite-dimensional, so we can split off irreducible modules one after the other, beginning at the lowest weight. If $U$ had a proper submodule, $U$ would be the direct sum of two submodules. The one that contains the vacuum, the only state of weight $0$, is all of $U$. So $U$ is simple. Finally, complex conjugation of the coordinates is an antilinear symmetry of $V_\Lambda$, because the products have rational coefficients. Its composition with $\phi'$ is a linear symmetry and maps $U$ to the VOA with the conjugate coordinates.\qed

\noindent For \cand{297} we choose $\epsilon$ such that $\phi'$ maps $\e^{\alpha_i}$ to $i(7-i)\,\e^{-\alpha_i}$ up to signs, where $\alpha_1,\dots,\alpha_6$ are the simple roots of $\mathfrak{sl}_7$. The signs in the operator products $\e^\alpha(z)\,\e^\beta(0)=\pm z^{(\alpha,\beta)}(\e^{\alpha+\beta}(0)+\cdots)$ are multiplicative in $\alpha$ and $\beta$. We choose $-1$ for the pairs $(\alpha_i,\alpha_i)$ and $(\alpha_i,\alpha_{i+1})$ and $+1$ for all other pairs of simple roots. We verify exactly that this $\phi'$ preserves the currents $\mathfrak{sl}_2$ and the space $\mathcal S\oplus Y$ of Section~\ref{sec:ex-build}. The other candidates are treated in the same way.

To find the size of $U$ we have to show that finitely many states generate it strongly. For a set $X$ of states with definite weights let $\mathcal N(X)$ be the space spanned by the states $x^1_{(-n_1)}\cdots x^r_{(-n_r)}\id$ with $x^i\in X$ and $n_i\ge1$. If $\mathcal N(X)$ is closed under all products, it is the VOA generated by $X$, and $X$ generates it strongly. The next lemma says which products have to be checked. It extends a lemma of \cite{Huang:Haagerup}, where $X_0$ consists of the generators of weight one and two.

\begin{lem}\label{lem:strong}
Let $X$ be a finite set of states of positive weight in a VOA and $X_0\subset X$ a subset. Suppose that
\begin{itemize}[itemsep=2pt,topsep=4pt]
	\item[(a)] $t_{(n)}x\in\mathcal N(X)$ for all $t\in X_0$, $x\in X$ and $n\ge0$;
	\item[(b)] every $x\in X$ outside $X_0$ is a combination of products $t_{(0)}x'$, where $t\in X_0$ has weight at least two and $x'\in X$, and of states in $\mathcal N(X')$, where $X'$ contains the elements of $X$ of smaller weight than $x$.
\end{itemize}
Then $\mathcal N(X)$ is closed under all products.
\end{lem}
\noindent\emph{Proof.} We use two identities, which hold in every VOA:
\begin{align}
	a_{(m)}b_{(n)}-b_{(n)}a_{(m)}&=\sum_{i\ge0}\binom mi(a_{(i)}b)_{(m+n-i)},\label{eq:commutator}\\
	(a_{(m)}b)_{(n)}&=\sum_{j\ge0}(-1)^j\binom mj\bigl(a_{(m-j)}b_{(n+j)}-(-1)^mb_{(m+n-j)}a_{(j)}\bigr).\label{eq:iterate}
\end{align}
We show by induction on an integer $M$ that $a_{(n)}b\in\mathcal N(X)$ for all $n$ and all $a,b\in\mathcal N(X)$ whose weights add up to at most $M$. Suppose that this holds for $M-1$.

First let $a=x\in X$ and $n\ge0$; for $n<0$ there is nothing to show. If $x\in X_0$, we write $b=x'_{(-k)}b'$ with $x'\in X$ and use \eqref{eq:commutator}. In the first term, $x'_{(-k)}x_{(n)}b'$, the state $b'$ has fewer factors than $b$, and we use induction on this number. In the other terms $x_{(i)}x'$ lies in $\mathcal N(X)$ by (a), and its weight and that of $b'$ add up to at most $M-1$. If $x\notin X_0$, we use (b) and induction on the weight of $x$. For $x=t_{(0)}x'$ the identity gives $x_{(n)}b=t_{(0)}x'_{(n)}b-x'_{(n)}t_{(0)}b$. Here $x'$ has smaller weight than $x$, and in each product the weights add up to at most $M$, so the statement for $x'$ and for $t$ applies.

Now let $a=x_{(-k)}a'$ have several factors, which also covers the remaining part of (b). By \eqref{eq:iterate} the state $a_{(n)}b$ is a combination of states $x_{(-k-j)}a'_{(n+j)}b$ and $a'_{(n-k-j)}x_{(j)}b$ with $j\ge0$. The first ones lie in $\mathcal N(X)$ by induction on the number of factors. In the second ones $x_{(j)}b\in\mathcal N(X)$ by the first part, and the weights of $a'$ and $x_{(j)}b$ add up to at most $M-1$.\qed

\noindent We now fix the setting for the main theorem. Let $\mathfrak g$ be a Lie algebra of currents of $V_\Lambda$, spanned by the currents that we choose for $U$, and let $\mathfrak g^\perp$ be its orthogonal complement in the space of all currents. Let $Y$ be a space of states of weight two that satisfies \eqref{eq:closure}, which says that $y_{(2)}y'\in\mathfrak g$ and that $y_{(1)}y'$ is a combination of states in $Y$ and of products and derivatives of currents in $\mathfrak g$. Suppose also that $Y$ is annihilated by $L_1$ and by the lowering modes of $\mathfrak g$ and preserved by the zero modes of $\mathfrak g$. Let $U$ be the VOA generated by $\mathfrak g$ and $Y$, and $U_w$ its space of states of weight $w$. We consider three spaces at each weight $w$:
\begin{itemize}[itemsep=2pt,topsep=4pt]
	\item $\mathcal W_w$ is spanned by the states that raising modes of $\mathfrak g$ and $Y$ create from the vacuum. It is contained in $U_w$, and $\mathcal W_1=\mathfrak g$.
	\item $\mathcal R_w$ is spanned by the states that the same modes create from $\mathfrak g^\perp$.
	\item $\mathcal D_w\subset\mathcal W_w$ is spanned by $L_{-1}\mathcal W_{w-1}$ and the states $a_{(-n)}v$ with $a\in\mathfrak g$ or $a\in Y$, $n\ge1$ and $v\in\mathcal W_{w'}$ with $w'<w$. These states need no new strong generators.
\end{itemize}
The only raising modes that do not occur in $\mathcal D_w$ are the $y_{(0)}$, so $\mathcal W_w$ is spanned by $\mathcal D_w$ and the states $y_{(0)}v$ with $v\in\mathcal W_{w-1}$.

The dimensions of these spaces are too large for exact linear algebra over a number field, so we compute modulo primes. Let $K$ be the number field that contains the coordinates of $Y$. We scale the generators such that the coordinates are algebraic integers, and we use only primes $p$ that do not divide the denominators of the modes and that \emph{split completely} in $K$, that is, for which there are as many reductions of the integers of $K$ modulo $p$ as the degree of $K$. For $K=\Q(\sqrt{-11})$ the two reductions correspond to the two square roots of $-11$ modulo $p$. Three facts make such computations rigorous. First, a reduction can create linear relations but cannot destroy them, so \emph{a rank modulo $p$ is a lower bound for the true rank}. Second, and for the same reason, \emph{the number of independent solutions of a system of linear equations modulo $p$ is an upper bound for the true number}. Third, \emph{an algebraic integer that vanishes in all reductions modulo several primes is zero if it and its conjugates have absolute values smaller than the product $\Pi$ of the primes}. Indeed, it is divisible by $\Pi$, so if it were not zero, the product of its conjugates would be at least $\Pi^{[K:\Q]}$ in absolute value.

The theorem below turns these computations into a statement about $U$. Its idea is that $\mathcal W_w$ bounds $U_w$ from below, that everything orthogonal to $\mathcal R_w$ bounds it from above, and that the two bounds meet.

\begin{thm}\label{thm:size}
Let $m\ge3$, and suppose that the following three conditions hold.
\begin{itemize}[itemsep=2pt,topsep=4pt]
	\item[(1)] In all reductions modulo each of finitely many primes, where $\mathcal W_w$ now denotes the span of the reduced states, the preserving and lowering modes of $\mathfrak g$ and $Y$ map the spaces $\mathcal W_w$ with $w\le m$ into each other. For the modes $y_{(1)}$ this is needed only for $w<m$.
	\item[(2)] The product of these primes is larger than a common bound for the absolute values of the following numbers and their conjugates, after multiplication by common denominators: the products $(u,v)$ and, for weights smaller than $m$, $(u,y_{(1)}v)$, where $u$ and $v$ run over the states of weight at most $m$ that raising modes of basis elements of $\mathfrak g$ and $Y$ create from a basis of $\mathfrak g^\perp$ and from the vacuum, respectively.
	\item[(3)] In one reduction the ranks of $\mathcal W_w$ and $\mathcal R_w$ add up to at least $\dim(V_\Lambda)_w$ for all $w\le m$, and $\mathcal D_m$ has the same rank as $\mathcal W_m$.
\end{itemize}
Then $U_w=\mathcal W_w$ for $w\le m$. This is the orthogonal complement of $\mathcal R_w$, and its dimension is the rank in (3). In particular, $\mathfrak g$ contains all currents of $U$. Moreover, $U$ is strongly generated by $\mathfrak g$, $Y$ and, for each weight $3\le w<m$, as many further states as the ranks of $\mathcal W_w$ and $\mathcal D_w$ differ.
\end{thm}
\noindent\emph{Proof.} We first show that $\mathcal W_w$ and $\mathcal R_w$ are orthogonal. In $(u,v)$ we move all raising modes from $u$ to $v$. They become lowering modes, so $(u,v)=\pm(b,v')$, where $b\in\mathfrak g^\perp$ and $v'$ is obtained from $v$ by lowering modes and has weight one. By (1), $v'$ lies in $\mathcal W_1=\mathfrak g$ in every reduction, so $(u,v)$ vanishes in every reduction. By (2) it is zero. In the same way $(u,y_{(1)}v)=0$.

By (3) the dimensions of $\mathcal W_w$ and $\mathcal R_w$ add up to at least $\dim(V_\Lambda)_w$. Since the bilinear form is non-degenerate, they add up exactly to this number, both ranks are the true dimensions, and $\mathcal W_w$ is the orthogonal complement of $\mathcal R_w$. It follows that (1) holds exactly and not only modulo primes. The raising modes and the zero modes of $\mathfrak g$ map the spaces $\mathcal R_w$ into each other, so their adjoints, the lowering modes and the zero modes of $\mathfrak g$, map the orthogonal complements $\mathcal W_w$ into each other. For $y_{(1)}$ we use $(u,y_{(1)}v)=0$.

It remains to show that $U$ has no other states. Let $X$ be the union of bases of the spaces $\mathcal W_w$ with $1\le w<m$, where the basis of $\mathcal W_2$ consists of a basis of $Y$ and of products and derivatives of currents. Let $X_0\subset X$ consist of the bases of $\mathfrak g$ and $Y$. By \eqref{eq:iterate}, a mode of $a_{(-n)}x$ or $a_{(0)}x$ is a combination of products of a mode of $a$ and a mode of $x$. By induction on the weight, the modes of all $x\in X$ therefore map the spaces $\mathcal W_w$ into each other, as long as the sum of the weight of $x$ and that of the state on which it acts is at most $m+1$ and the result has weight at most $m$. A state of weight $w\le m$ in $\mathcal N(X)$ is obtained by such modes, so it lies in $\mathcal W_w$. Conversely, $\mathcal W_w$ is contained in $\mathcal N(X)$, for $w<m$ by definition and for $w=m$ because $\mathcal W_m=\mathcal D_m$. Now we apply Lemma~\ref{lem:strong}. Condition (a) holds because the products $t_{(n)}x$ have weight at most $m$ and lie in the spaces $\mathcal W_w$. Condition (b) holds at weight two by the choice of the basis, and at higher weights because $\mathcal W_w$ is spanned by $\mathcal D_w$ and the $y_{(0)}v$. So $U=\mathcal N(X)$ and $U_w=\mathcal W_w$ for $w\le m$. Finally, the elements of $\mathcal D_w$ are not needed as generators, because they are created from states of smaller weight by modes $a_{(-n)}$ with $n\ge1$.\qed

\noindent The bound in (2) can be crude. We multiply the largest column sums of the matrices of the modes, one for each mode in $u$ and $v$, and the largest entry of the matrix of the bilinear form. For \Nos~\nr{163} and \nr{399} the dimension of $\mathcal R_2$ is too small by one, so that (3) fails. The next lemma repairs this.

\begin{lem}\label{lem:extravector}
Let $m\ge4$, let the stress tensor of $V_\Lambda$ lie in $\mathcal W_2$, and let $v_0=b_{(1)}s$ with $b\in\mathfrak g^\perp$ and $s\in\mathcal W_3$. Theorem~\ref{thm:size} remains true if $v_0$ and all states that raising modes of $\mathfrak g$ and $Y$ create from it are added to the spaces $\mathcal R_w$, provided that the primes do not divide $6\det\Lambda$, that $\mathcal W_2$ has its full dimension in every reduction, and that the bound in (2) also holds for the products of $v_0$ and these states with $v$, $y_{(1)}v$ and $x_{(0)}v$, and the products $(u,x_{(0)}v)$, for $x$ in the basis of $\mathfrak g$.
\end{lem}
\noindent\emph{Proof.} We have to show that $(v_0,v)$ vanishes in every reduction for $v\in\mathcal W_2$. The rest of the proof of the theorem is unchanged, except that the zero modes of $\mathfrak g$ need not preserve the larger spaces $\mathcal R_w$. For them we use the products with $x_{(0)}v$ in the same way as those with $y_{(1)}v$. The coordinates of the stress tensor of $V_\Lambda$ have denominators that divide $2\det\Lambda$. Since $\mathcal W_2$ keeps its dimension, the reduction of the stress tensor lies in the reduced space $\mathcal W_2$. So condition (1) implies that $L_1$ maps the spaces $\mathcal W_w$ with $w\le3$ into each other in every reduction. We have $(b_{(1)}s,v)=-(s,b_{(-1)}v)$, and $b_{(-1)}v$ is a combination of the states $L_{-1}^iv_{(i-1)}b$ with $i\ge0$. The adjoint of $L_{-1}$ is $L_1$, and the adjoint of a mode of $v$ is a combination of modes of the states $L_1^kv$. So $(v_0,v)$ is a combination of products of $b$ with states of weight one that are obtained from $L_1^is$ by modes of $L_1^kv$. The denominators of the coefficients divide $i!\,k!$ with $i\le3$ and $k\le2$. These states lie in $\mathcal W_1=\mathfrak g$ in every reduction, and $b$ is orthogonal to $\mathfrak g$.\qed

\noindent For \Nos~\nr{297} and \nr{401} the last condition in (3) holds only for $m=5$, but the space $\mathcal R_5$ is very large. For \cand{297} it has dimension $45435$. The next lemma allows us to compute only up to weight four.

\begin{lem}\label{lem:nextweight}
Suppose that $\mathfrak g$ contains an $\mathfrak{sl}_2$ and that the conditions of Theorem~\ref{thm:size} hold for some $m\ge3$, except that the ranks of $\mathcal D_m$ and $\mathcal W_m$ may differ. Suppose also that
\begin{itemize}[itemsep=2pt,topsep=4pt]
	\item in every reduction the modes $y_{(1)}$ and $(y'_{(0)}y)_{(2)}$ with $y,y'\in Y$ map $\mathcal W_m$ into itself, and the bound in (2) also holds for the products $(u,y_{(1)}v)$ at weight $m$ and $(y'_{(0)}u,y_{(0)}v)$ at weight $m+1$;
	\item $\sum_J(J+1)\,m_J$ is at most the rank of $\mathcal D_{m+1}$ in one reduction, where $m_J$ is an upper bound for the multiplicity of the irreducible representation of $\mathfrak{sl}_2$ of dimension $J+1$ in the orthogonal complement of $\mathcal R_{m+1}$.
\end{itemize}
Then the conclusions of Theorem~\ref{thm:size} hold with $m+1$ in place of $m$, and $\dim U_{m+1}$ is the rank of $\mathcal D_{m+1}$.
\end{lem}
\noindent\emph{Proof.} As before, the spaces with $w\le m$ are known exactly, and all modes that do not raise the weight map them into each other. We show that $\mathcal W_{m+1}$ is orthogonal to $\mathcal R_{m+1}$. By \eqref{eq:commutator} and \eqref{eq:closure}, lowering modes map $\mathcal D_{m+1}$ into the spaces $\mathcal W_w$ with $w\le m$. So $\mathcal D_{m+1}$ is orthogonal to $\mathcal R_{m+1}$. In the same way, the part of $\mathcal R_{m+1}$ that is created from smaller weights by $L_{-1}$ and the modes $a_{(-n)}$ with $n\ge1$ is orthogonal to $\mathcal W_{m+1}$. There remain the products $(y'_{(0)}u,y_{(0)}v)=\pm(u,y'_{(2)}y_{(0)}v)$ with $u\in\mathcal R_m$ and $v\in\mathcal W_m$. By \eqref{eq:commutator},
\begin{equation*}
	y'_{(2)}y_{(0)}v=y_{(0)}y'_{(2)}v+(y'_{(0)}y)_{(2)}v+2(y'_{(1)}y)_{(1)}v+(y'_{(2)}y)_{(0)}v .
\end{equation*}
In every reduction all four terms lie in $\mathcal W_m$, so the products vanish in every reduction, and by the bound they are zero. Hence
\begin{equation*}
	\operatorname{rank}\mathcal D_{m+1}\le\dim\mathcal D_{m+1}\le\dim\mathcal W_{m+1}\le\dim\mathcal R_{m+1}^\perp\le\sum_J(J+1)\,m_J\le\operatorname{rank}\mathcal D_{m+1},
\end{equation*}
and all these numbers are equal. In particular $\mathcal W_{m+1}=\mathcal D_{m+1}$, and the last part of the proof of the theorem applies with $m+1$ in place of $m$.\qed

\noindent The numbers $m_J$ are found without computing $\mathcal R_{m+1}$. A state of weight $m+1$ is orthogonal to $\mathcal R_{m+1}$ exactly when all lowering modes map it into the known spaces $\mathcal W_w$ with $w\le m$. These are linear conditions on the highest-weight states of $\mathfrak{sl}_2$ in $V_\Lambda$, whose number is known, and a rank modulo $p$ gives the upper bound $m_J$. For \cand{297} the sum is $5085$, which is also the rank of $\mathcal D_5$, and for \cand{401} both numbers are $29524$.

\begin{table}[!t]\centering\small\renewcommand{\arraystretch}{1.3}\setlength{\tabcolsep}{5pt}
\begin{tabular}{@{}r c c c c c l@{}}\toprule
\No & Weights & Primes & Bound & Product of Primes & Generators & Proof \\\midrule
\nr{297} & $\le4$ & $3$ & $10^{50.18}$ & $10^{55.99}$ & $75,7$ & Theorem~\ref{thm:size}, Lemma~\ref{lem:nextweight} \\
\nr{401} & $\le4$ & $15$ & $10^{56.81}$ & $10^{94.8}$ & $481,3$ & Theorem~\ref{thm:size}, Lemma~\ref{lem:nextweight} \\
\nr{163} & $\le5$ & $5$ & $10^{76.62}$ & $10^{93.31}$ & $217,18$ & Theorem~\ref{thm:size}, Lemma~\ref{lem:extravector} \\
\nr{399} & $\le5$ & $6$ & $10^{106.96}$ & $10^{111.98}$ & $147,10$ & Theorem~\ref{thm:size}, Lemma~\ref{lem:extravector} \\
\nr{333} & $\le5$ & $4$ & $10^{63.93}$ & $10^{74.65}$ & $60,50$ & Theorem~\ref{thm:size} with $\mathfrak g=0$ \\\midrule
\nr{269} & $\le5$ & $5$ & $10^{73.51}$ & $10^{93.31}$ & $251,180$ & Appendix~\ref{app:ex271} \\
\nr{298} & $\le5$, part of $7$ & $8$ & $10^{147.24}$ & $10^{149.31}$ & $7,0,14$ & Appendix~\ref{app:ex300} \\\bottomrule
\end{tabular}
\caption{The computations that determine the size of $U$. The second column gives the weights at which the spaces are computed. The bounds are those in condition (2) of Theorem~\ref{thm:size}. They are rounded up, and the products of the primes are rounded down. The sixth column gives upper bounds for the numbers of strong generators of weight $3$ and $4$, for \cand{298} of weight $3$, $4$ and $5$, that are needed in addition to those of weight one and two.}
\label{tab:certificates}
\end{table}

Table~\ref{tab:certificates} lists the primes and the bounds. The dimensions of the spaces $\mathcal W_w$ are those in Table~\ref{tab:exbuild}. The last two candidates need arguments of their own, given in Appendices~\ref{app:ex271} and~\ref{app:ex300}.

\subsubsection*{Finiteness and Modules}

For \Nos~\nr{269} and \nr{298} we will prove rationality by hand, and for \nr{163}, \nr{269} and \nr{399} we will find or count the modules of $U$ from the zero modes on their lowest states. For this we need three tools. The first reduces the question of $C_2$-cofiniteness to a much smaller VOA inside $U$, the second does the same for the zero modes, and the third gives lower bounds for the weights in all modules, which we also need for \Nos~\nr{297}, \nr{333} and \nr{401}.

We begin with $C_2$-cofiniteness. Let $C_2(U)$ be the space spanned by the states $a_{(-2)}b$ with $a,b\in U$. It also contains $a_{(-n)}b$ for $n>2$, because $(L_{-1}a)_{(-n)}=n\,a_{(-n-1)}$. The VOA $U$ is $C_2$-cofinite if $R_U=U/C_2(U)$ has finite dimension. We write $[a]$ for the class of $a$. The point of this quotient is that it is a commutative algebra, with the product and the bracket \cite{Zhu:1996}
\begin{equation}
	[a][b]=[a_{(-1)}b],\qquad\{[a],[b]\}=[a_{(0)}b],
	\label{eq:c2algebra}
\end{equation}
and the bracket with a fixed element is a derivation, that is, it obeys the product rule. If finitely many states generate $U$ strongly, their classes generate $R_U$, because a monomial in negative modes vanishes in $R_U$ as soon as one mode is not $a_{(-1)}$. A commutative algebra with finitely many generators has finite dimension if each generator is \emph{nilpotent}, that is, if some power of it vanishes. So we look for nilpotent classes. The next lemma says that all states which are charged under a known part of $U$ are nilpotent.

Let $B\subset U$ be either a lattice VOA or an affine VOA of positive integer level, and let $\mathfrak b$ be the space of its free bosons in the first case and the Lie algebra of its currents in the second. Let $C$ be the commutant of $B$ in $U$. Since $B$ is rational,
\begin{equation}
	U=\bigoplus_aB_a\otimes C_a,\qquad B_0=B,\quad C_0=C,
	\label{eq:BC}
\end{equation}
where $B_a$ runs over irreducible modules of $B$, and $C_a$ is a module of $C$. Let $a^*$ label the dual module, and let $\frac12\nu_a$ be the lowest weight of $B_a$. For a lattice VOA, $B_a$ belongs to a coset of the lattice, and $\nu_a$ is the smallest norm in this coset. The products of $U$ also give products $C_a\times C_{a^*}\to C$: the part in $\id\otimes C$ of a product is
\begin{equation}
	(v\otimes c)_{(k)}(v'\otimes c')\ \longrightarrow\ \langle v,v'\rangle\;c_{(m)}c',\qquad m=k-w_v-w_{v'},
	\label{eq:cproduct}
\end{equation}
where $w_v$ and $w_{v'}$ are the weights of $v\in B_a$ and $v'\in B_{a^*}$, and $\langle v,v'\rangle\,\id=v_{(w_v+w_{v'}-1)}v'$ is their two-point function. This defines $c_{(m)}c'$ up to one common factor for each $a$, which depends on the normalization of the two-point function. The index $m$ need not be an integer. If $c$ and $c'$ have the weights $w_c$ and $w_{c'}$, then $c_{(m)}c'$ has the weight $w_c+w_{c'}-m-1$.

\begin{lem}\label{lem:charged}
Let $U$ be strongly generated by finitely many states, and let $I\subset C$ be the space spanned by $C_2(C)$ and all $c_{(m)}c'$ with $c\in C_a$, $c'\in C_{a^*}$, $a\ne0$ and $m\le-1-\nu_a$. Then $C/I$ is a commutative algebra with the product $c_{(-1)}c'$. It is generated by the parts in $\id\otimes C$ of the strong generators of $U$. If $C/I$ has finite dimension, then $U$ is $C_2$-cofinite.
\end{lem}
\noindent\emph{Proof.} Let $J$ be the ideal of $R_U$ generated by the classes of the states of positive weight in $B$ and of all states in $B_a\otimes C_a$ with $a\ne0$. We first show that these classes are nilpotent. For the states of $B$ this holds because $R_B$ has finite dimension and is graded by the weight, so high powers of an element of positive weight vanish. For the others we use that a derivation of a commutative algebra maps nilpotent elements to nilpotent elements.\footnote{Let $\partial$ be a derivation and $r^n=0$. Modulo the nilpotent elements, $\partial^n(r^n)$ equals $n!\,(\partial r)^n$, because every other term of the product rule contains a factor $r$. So $(\partial r)^n$ is nilpotent.} Suppose that $u$ is a combination of states $x_{(0)}u'$ with $x\in\mathfrak b$. Then $[u]$ is a combination of the brackets $\{[x],[u']\}$, and it is nilpotent because $[x]$ is. If $B$ is a lattice VOA, every state with non-zero momentum is of this form, since $x_{(0)}$ multiplies it by a non-zero number for some $x$. This covers all $B_a\otimes C_a$ with $a\ne0$. If $B$ is an affine VOA, the states of lowest weight in $B_a$ form a non-trivial irreducible representation of $\mathfrak b$, so they are of this form, and also after multiplication by $C_a$. The other states of $B_a$ are created from these by modes $x_{(-n)}$ with $n\ge1$. Their classes are zero for $n\ge2$ and contain the factor $[x]$ for $n=1$.

Since $R_U$ has finitely many generators, so does its ideal $J$, and hence $J^n=0$ for some $n$. Each quotient $J^i/J^{i+1}$ is generated by finitely many elements over $R_U/J$. So $R_U$ has finite dimension if $R_U/J$ has.

It remains to compute $R_U/J$. Let $\pi$ be the projection of $U$ to $\id\otimes C$ along the other summands of \eqref{eq:BC} and the states of positive weight in $B$. A state $v\otimes c$ with $v\in B$ has the class $[v][c]$, so modulo $J$ only $\pi(u)$ contributes to the class of a state $u$. Hence $R_U/J=C/I'$, where $I'$ is the image under $\pi$ of the states whose class lies in $J$. These states are spanned by the products $u_{(k)}u'$ with $k\le-2$, and with $k=-1$ if $u$ is one of the states that define $J$. Let $u=v\otimes c$ and $u'=v'\otimes c'$. By \eqref{eq:cproduct}, $\pi(u_{(k)}u')$ is a multiple of $c_{(m)}c'$ with $m=k-w_v-w_{v'}$. For $a\ne0$ we have $w_v,w_{v'}\ge\frac12\nu_a$, so $m\le-1-\nu_a$. If $v$ and $v'$ are lowest states with $\langle v,v'\rangle\ne0$, every such $m$ in the allowed set occurs. For $a=0$ either $k\le-2$, or $k=-1$ and $w_v\ge1$, so $m\le-2$ in both cases. This shows that $I'=I$. So $C/I$ is the algebra $R_U/J$, and the class of a state $u$ is that of $\pi(u)$.\qed

\noindent Finitely many weights are enough to decide whether $C/I$ has finite dimension. If it is generated in weights at most $w$ and vanishes in $w$ successive weights, then it vanishes in all higher weights, because every product of generators contains a factor whose removal lowers the weight by at least $1$ and at most $w$.

We now turn to the modules. Let $M$ be an irreducible module of $U$, and let $T$ be the space of its states of lowest weight $h_M$. For a state $a$ of weight $w$ the zero mode $o(a)=a_{(w-1)}$ maps $T$ to itself. Lowering modes annihilate $T$, and this gives relations between zero modes \cite{Zhu:1996}. On $T$,
\begin{equation}
	o(a)\,o(b)=o\Bigl(\sum_{j\ge0}\binom wj\,a_{(j-1)}b\Bigr),\qquad 0=o\Bigl(\sum_{j\ge0}\binom wj\,a_{(j-2)}b\Bigr),
	\label{eq:zhu}
\end{equation}
where $w$ is the weight of $a$. Zhu showed that $T$ is irreducible under the zero modes of $U$ and that it determines $M$. Since $o(\omega)=h_M$ on $T$ for the stress tensor $\omega$, the relations \eqref{eq:zhu} restrict $h_M$, also for modules that we do not know.

Even so, the algebra of all zero modes is large. It is enough to consider one charge at a time. Let $\mathfrak t$ be a space of commuting currents of $U$ whose zero modes are diagonalizable on $U$ and on $T$. For a charge $\gamma$, a linear function on $\mathfrak t$, let $T^\gamma$ be the space of states in $T$ with this charge.

\begin{lem}\label{lem:tops}
Let $T^\gamma\ne0$.
\begin{itemize}[itemsep=2pt,topsep=4pt]
	\item[(a)] $T^\gamma$ is irreducible under the zero modes of the states of charge $0$ in $U$. If $M'$ is another irreducible module and the corresponding space $T'^\gamma$ is isomorphic to $T^\gamma$ under these zero modes, then $M\cong M'$.
	\item[(b)] Let $X$ be a set of strong generators of $U$ with definite charges, in any order. On $T$ every zero mode is a combination of products $o(s^1)\cdots o(s^r)$ in which the $s^i\in X$ appear in this order.
\end{itemize}
\end{lem}
\noindent\emph{Proof.} (a) Let $R\subset T^\gamma$ be a non-zero subspace that these zero modes map to itself. Since $T$ is irreducible, the zero modes of $U$ create all of $T$ from $R$. By \eqref{eq:zhu} a product of zero modes is a zero mode, so the part of charge $\gamma$ is created by zero modes of states of charge $0$. Hence $R=T^\gamma$. For the second statement let $G\subset T^\gamma\oplus T'^\gamma$ be the graph of the isomorphism, and consider the module that $G$ generates in $M\oplus M'$. Its states of lowest weight and charge $\gamma$ are those in $G$, by the same argument, so it is not all of $M\oplus M'$. It is mapped onto $M$ and onto $M'$. If $M$ and $M'$ were not isomorphic, the only such submodule would be $M\oplus M'$.

(b) By \eqref{eq:iterate} and \eqref{eq:zhu} the zero mode of a monomial $s^1_{(-n_1)}\cdots s^r_{(-n_r)}\id$ is a combination of products of zero modes of the generators, of no larger total weight.\footnote{By \eqref{eq:zhu}, $o(s_{(-1)}u)$ is $o(s)\,o(u)$ up to zero modes of states of smaller weight. The state $s_{(-n)}u$ with $n\ge2$ is reduced to $s_{(-n+1)}u$ with the second relation, applied to $L_{-1}^{n-2}s$.} The commutator of $o(a)$ and $o(b)$ is $\sum_j\binom{w-1}j\,o(a_{(j)}b)$ by \eqref{eq:commutator}, and the weight of $a_{(j)}b$ is smaller than the sum of the weights of $a$ and $b$. So we can exchange factors, and induction on the total weight proves the claim.\qed

\noindent The use of (b) is the following. Let $\gamma$ be the largest charge of $T$ in some order of the charges that is compatible with addition. We put the generators that raise the charge to the right. A product of total charge $0$ that contains such a generator vanishes on $T^\gamma$, because there are no states of larger charge. If it contains a generator that lowers the charge, it must also contain one that raises it. So only the zero modes of generators of charge $0$ matter on $T^\gamma$, and there are few of them.

If $U$ contains a lattice VOA $V_\Gamma$ whose free bosons span $\mathfrak t$, the zero modes can be reduced further, to those of the commutant $C$ of $V_\Gamma$. We write $U=\bigoplus_{a\in\Gamma^*/\Gamma}V_{\Gamma+a}\otimes C_a$ as in \eqref{eq:BC}. A state in $T^\gamma$ has the form $\e^\gamma\otimes t$ with $\gamma\in\Gamma^*$. Here $\gamma$ has minimal norm in its coset of $\Gamma$, because otherwise $M$ would contain a state of smaller weight. So only finitely many $\gamma$ are possible. A state of charge $0$ acts on $T^\gamma$ as a multiple of $o(c)$ with some $c\in C$, since the free bosons only contribute numbers. The charged states of $U$ give relations between the $o(c)$. Let $\alpha\in\Gamma+a$, $u\in C_a$ and $v\in C_{-a}$, and let $w_u$ be the weight of $u$. If $\gamma-\alpha$ is not a charge of $T$, then $o(\e^{-\alpha}\otimes v)$ vanishes on $T^\gamma$. The first equation in \eqref{eq:zhu} for the product of $o(\e^\alpha\otimes u)$ with this zero mode becomes
\begin{equation}
	o\Bigl(\sum_{j\ge0}\binom{b}{j}\,u_{(j-1-(\alpha,\alpha))}v\Bigr)=0\ \text{ on }T^\gamma,\qquad b=w_u+\tfrac12(\alpha,\alpha)+(\alpha,\gamma).
	\label{eq:charged271}
\end{equation}
To see this, we expand $\e^\alpha(z)\e^{-\alpha}(0)=\pm z^{-(\alpha,\alpha)}\exp\bigl(\sum_{n\ge1}\alpha(-n)\frac{z^n}n\bigr)\id$. The zero mode of the coefficient of $z^i$ in the exponential multiplies $\e^\gamma$ by $\binom{(\alpha,\gamma)}i$. The sum of the products of these numbers with the binomial coefficients in \eqref{eq:zhu} is $\sum_i\binom{w_u+(\alpha,\alpha)/2}{j-i}\binom{(\alpha,\gamma)}i=\binom bj$. These relations and those that the second equation in \eqref{eq:zhu} gives for states of $C$ bound the number of modules.

\begin{lem}\label{lem:quotient}
Let $s$ be a positive integer. Suppose that we select for each irreducible module $M$ of $U$ one charge $\gamma$ of its space $T$, and that on $T^\gamma$ the zero modes of all states of charge $0$ are combinations of products of operators $o(c)$ with $c\in C$ of weight at most $2s$, the same ones for all $M$ with this selected charge. For fixed $\gamma$ let $Q_\gamma$ be the quotient of the space of all states of weight at most $2s$ in $C$ by relations of these two kinds that hold for all these $M$. If all classes in $Q_\gamma$ are represented by states of weight at most $s$, then the $o(c)$ form an algebra of dimension at most $\dim Q_\gamma$ on $T^\gamma$, and at most $\dim Q_\gamma$ irreducible modules have the selected charge $\gamma$.
\end{lem}
\noindent\emph{Proof.} By \eqref{eq:zhu} the product of two operators $o(c)$ with $c$ of weight at most $s$ is $o$ of a state of weight at most $2s$. By assumption its class in $Q_\gamma$ contains a state of weight at most $s$. So these operators form an algebra, which contains all $o(c)$ with $c$ of weight at most $2s$. Its dimension is at most $\dim Q_\gamma$. This also holds on the direct sum of the spaces $T^\gamma$ of several modules with the selected charge $\gamma$. By assumption the algebra contains the zero modes of all states of charge $0$. So by Lemma~\ref{lem:tops}(a) these spaces are irreducible representations of it, and inequivalent ones for different modules, and an algebra has at most as many of them as its dimension.\qed

\noindent Finally we need a lower bound for the weights that does not assume that the modules are unitary. In a unitary module the stress tensor of a VOA $B\subset U$ cannot contribute more to the weight of a state than the full weight. We show that this is true for all modules. Let $B$ be a rational and $C_2$-cofinite VOA in $U$ whose stress tensor $e$ satisfies $L_1e=0$, for example the affine VOA generated by a simple Lie algebra of currents. Let $C$ be its commutant, with the stress tensor $\omega-e$ and the central charge $c_C$. On every module of $U$ we have $L_0=L_0^B+L_0^C$, where $L_0^B$ and $L_0^C$ are the zero modes of $e$ and $\omega-e$.

\begin{lem}\label{lem:energy}
Let $U\subset V_\Lambda$ be as in Lemma~\ref{lem:exunitary}, rational and $C_2$-cofinite, and let $B\subset U$ be as above with $\phi'(B)=B$. Then all eigenvalues of $L_0$ and of $L_0^C$ on all modules of $U$ are non-negative.
\end{lem}
\noindent\emph{Proof.} We first consider $L_0$. On a module with negative weights the character grows faster for $\tau\to0$ than that of a unitary VOA of the same central charge. We exclude this by comparison with $V_\Lambda$. Let $V^{(g)}$, $g\in\Lambda^*/\Lambda$, be the modules of $V_\Lambda$, let $M$ and $M'$ denote irreducible modules of $U$, and let $m_M$ be the number of times that $M$ occurs in all $V^{(g)}$ together. The vacuum character of $V_\Lambda$ becomes $\det(\Lambda)^{-1/2}\sum_g\chi_{V^{(g)}}$ under $\tau\mapsto-1/\tau$. Different modules can have equal characters, but the transformation law also holds if the zero mode of a state of $U$ is inserted in all traces, and then the functions of the irreducible modules $M$ are linearly independent \cite{Zhu:1996}. So we can compare coefficients. With the Verlinde formula \eqref{eq:verlinde} for $U$ it follows that
\begin{equation}
	\chi_{M'\boxtimes V_\Lambda}(-1/\tau)=\frac1{\sqrt{\det\Lambda}}\sum_M\frac{S_{M'M}}{S_{0M}}\,m_M\,\chi_M(\tau).
	\label{eq:XA}
\end{equation}
Only modules with $m_M\ne0$ occur. They are contained in modules of $V_\Lambda$, so they are unitary and their weights are not negative. Hence $\chi_{M'\boxtimes V_\Lambda}(i/t)$ grows for $t\to\infty$ at most like $\e^{2\pi tc/24}$. The same is true for $\chi_{M'}(i/t)$, because $V_\Lambda$ contains $U$ and so $M'\boxtimes V_\Lambda$ contains $M'$. On the other hand $\chi_{M'}(i/t)=\sum_MS_{M'M}\chi_M(it)$. If the smallest weight $h$ in all modules were negative, the terms with $\e^{2\pi t(c/24-h)}$ would have to cancel in this sum for every $M'$. This is impossible, because the matrix $S$ is invertible.

For $L_0^C$ we use the same argument with two variables. Let $c_B$ be the central charge of $B$, and let $\chi_M(\tau_1,\tau_2)$ be the trace of $\e^{2\pi i\tau_1(L_0^B-c_B/24)}\,\e^{2\pi i\tau_2(L_0^C-c_C/24)}$ over $M$. It converges, because $M$ is a finite sum of products of irreducible modules of $B$ and multiplicity spaces, whose dimensions at each weight are bounded by those of $M$. Under $(\tau_1,\tau_2)\mapsto(-1/\tau_1,-1/\tau_2)$ these functions transform with the matrix $S$ of $U$ \cite[Theorem~1]{KrauelMiyamoto:2015}. So \eqref{eq:XA} also holds for them. We set $\tau_1=i$ and let $\tau_2=i/t$. The modules with $m_M\ne0$ are unitary, and $\phi'(B)=B$, so $L_0^C$ has no negative eigenvalues on them. Hence $\chi_{M'}(i,i/t)$ grows at most like $\e^{2\pi tc_C/24}$, and as before no module can contain a negative eigenvalue.\qed

\subsection{Positive Formulas for the Stress Tensor}\label{app:positive}

In Section~\ref{sec:ex-finite} we derived $C_2$-cofiniteness and rationality of five VOAs $U$ from formulas $\omega=\sum_it_ie_i$ with $t_i>0$, where $e_i$ is the stress tensor of a rational VOA $B_i\subset U$. Three points were left open: the bound \eqref{eq:c2bound}, the use of averages, and the data for \Nos~\nr{401}, \nr{163} and \nr{399}.

We begin with the bound. Let $B$ be one of the $B_i$ and $L_0^B$ the zero mode of its stress tensor.

\begin{lem}\label{lem:c2bound}
There is a number $r$ such that all states $v\in U$ with $L_0^Bv=\mu v$ and $\mu>r$ lie in $C_2(U)$.
\end{lem}
\noindent\emph{Proof.} For a module $M$ of $B$ let $C_2(M)$ be the space spanned by the states $a_{(-2)}b$ with $a\in B$ and $b\in M$. Since $B$ is rational and $C_2$-cofinite, it has finitely many irreducible modules $M$, each quotient $M/C_2(M)$ has finite dimension, and $U$ is a direct sum of irreducible modules $M_k$ of $B$ \cite{AbeBuhlDong:2004}. So we can choose $r$ such that $C_2(M)$ contains all states of $M$ with $L_0^B$-eigenvalue larger than $r$, for every $M$. Now let $L_0^Bv=\mu v$ with $\mu>r$, and write $v=\sum_kv_k$ with $v_k\in M_k$. Since $L_0^B$ maps each $M_k$ to itself, $L_0^Bv_k=\mu v_k$. Hence $v_k\in C_2(M_k)$, and $C_2(M_k)\subset C_2(U)$ because $B$ and $M_k$ are contained in $U$.\qed

\noindent Next we explain the averages. Let $\phi'$ be the antilinear map that belongs to the inner product of $U$ and sends each state to that of the conjugate field (Appendix~\ref{app:subalgebra}), and let $\mathfrak g$ be the Lie algebra of the currents of $U$, which $\phi'$ maps to itself. The zero modes $x_{(0)}$ with $x\in\mathfrak g$ that are anti-self-adjoint generate a group of symmetries of $U$ that preserve the inner product, and we take its closure $G$. It is compact, because it acts by unitary matrices on the finite-dimensional spaces $U_w$. For $e\in U_2$ let $\bar e=\int_Gg(e)\,dg$, where $G$ has volume $1$. We use three facts.
\begin{itemize}[itemsep=2pt,topsep=4pt]
	\item[(a)] \emph{The average is a finite sum.} The states $g(e)$ form a compact set in the finite-dimensional space $U_2$. Its convex hull is compact by Carath\'eodory's theorem. So it is closed and contains $\bar e$, which is a limit of finite averages. Hence $\bar e=\sum_js_j\,g_j(e)$ with finitely many $g_j\in G$ and $s_j>0$. Each $g_j(e)$ is the stress tensor of a VOA that is isomorphic to that of $e$, and since $g_j$ preserves $\omega$ and the inner product, it satisfies the assumptions of Theorem~\ref{thm:positive} if $e$ does. So the theorem also applies to formulas that contain averages.
	\item[(b)] \emph{The average is a projection.} It is the orthogonal projection of $e$ to the states in $U_2$ that are invariant under $G$, that is, annihilated by all $x_{(0)}$ with $x\in\mathfrak g$. Indeed, $\bar e$ is invariant, and $(\bar e,v)=(e,v)$ for every invariant state $v$, because every symmetry of $U$ preserves the bilinear form $(u,v)=\langle\phi'(u),v\rangle$ of Appendix~\ref{app:subalgebra}. If $v_1,v_2,\dots$ is an orthogonal basis of the invariant states for the bilinear form,
	\begin{equation}
		\bar e=\sum_i\frac{(e,v_i)}{(v_i,v_i)}\,v_i .
		\label{eq:average}
	\end{equation}
	\item[(c)] \emph{The zero mode can be made self-adjoint.} The zero mode of $e$ is self-adjoint if $\phi'(e)=e$ and $L_1e=0$. Suppose that an exact solution $e'$ satisfies only $\phi'(e')=\exp(x_{(0)})\,e'$, where $x\in\mathfrak g$ is a real combination of free bosons. Then we use $e=\exp(\frac12x_{(0)})\,e'$. Since $\phi'$ reverses the momenta, it changes the sign of $x_{(0)}$, and $\phi'(e)=\exp(-\frac12x_{(0)})\exp(x_{(0)})\,e'=e$. The states $e$ and $e'$ have the same products, up to a symmetry of $U$, and the same average, because $x_{(0)}$ annihilates the invariant states and maps the other irreducible representations of $\mathfrak g$ to themselves. So $\bar e$ can be computed from $e'$.
\end{itemize}
As in Table~\ref{tab:positive}, $e_c$ and $f_c$ denote stress tensors with central charge $c$. If $c<1$ and $\phi'(e_c)=e_c$, then $e_c$ generates a unitary minimal model, because the inner product is positive.

We now give the data for the three candidates that need two minimal models. In each case the conditions
\begin{equation}
	L_1e_c=0,\qquad (e_c)_{(1)}e_c=2e_c,\qquad (e_c)_{(3)}e_c=\tfrac c2\,\id
	\label{eq:virasoro}
\end{equation}
were solved numerically in $U_2$ and then verified exactly over the field $K$ of Table~\ref{tab:exbuild}. For \nr{401} the exact solutions also satisfy $\phi'(e_c)=e_c$. For \nr{163} and \nr{399} the exact solutions are states $e_c'$ with $\phi'(e_c')=\exp(x_{(0)})\,e_c'$ and $x\ne0$, and $e_c=\exp(\frac12x_{(0)})\,e_c'$ is obtained as in (c). The same holds for $f_c$. The averages follow from \eqref{eq:average}. Let $\omega_C$ be the part of $\omega$ that commutes with the currents.

For \cand{401} the invariant states have the basis $\omega_{A_{1,120}}$, $\omega_C$ and $u$, where $u$ is orthogonal to the other two. There are two states $e_{1/2}$ and $e_{4/5}$ of charge $0$ with central charges $\frac12$ and $\frac45$ and
\begin{equation}
	\bar e_{1/2}=\tfrac1{24}\,\omega_{A_{1,120}}+\tfrac{23}{308}\,\omega_C+u,\qquad
	\bar e_{4/5}=\tfrac2{45}\,\omega_{A_{1,120}}+\tfrac{51}{385}\,\omega_C-\tfrac{16}5\,u,
	\label{eq:avg408}
\end{equation}
where the first equation fixes the normalization of $u$. In $\frac{112}{13}\,\bar e_{1/2}+\frac{35}{13}\,\bar e_{4/5}$ the state $u$ cancels, $\omega_C$ has the coefficient $1$ and $\omega_{A_{1,120}}$ has the coefficient $\frac{56}{117}$. The missing $\frac{61}{117}$ is positive, which gives the formula in Table~\ref{tab:positive}.

For \cand{163} the VOA $U$ contains the lattice VOA $V_{\sqrt{12}\Z}$, whose current is the generator of $\mathfrak u(1)$. Its stress tensor is $\omega_{\mathfrak u(1)}$, so it is one of the rational VOAs in Theorem~\ref{thm:positive}. The derivative of the $\mathfrak u(1)$ current is also invariant, but $L_1$ does not annihilate it, while it annihilates $\bar e_c$ and $\bar f_c$, because $L_1$ commutes with $G$. The invariant states that $L_1$ annihilates are spanned by $\omega_{D_{4,1}}$, $\omega_{\mathfrak u(1)}$, $\omega_C$ and one more state $u$. There are two states $e_{7/10}$ and $f_{7/10}$ with central charge $\frac7{10}$, whose averages differ only in the sign of $u$. With a suitable normalization of $u$,
\begin{equation}
	\begin{aligned}
		\bar e_{7/10}&=\tfrac1{40}\,\omega_{D_{4,1}}+\tfrac3{80}\,\omega_{\mathfrak u(1)}+\tfrac3{16}\,\omega_C+u,\\
		\bar f_{7/10}&=\tfrac1{40}\,\omega_{D_{4,1}}+\tfrac3{80}\,\omega_{\mathfrak u(1)}+\tfrac3{16}\,\omega_C-u .
	\end{aligned}
	\label{eq:avg163}
\end{equation}
So $\frac83(\bar e_{7/10}+\bar f_{7/10})$ contains $\omega_C$ once, and the missing coefficients $1-\frac2{15}=\frac{13}{15}$ and $1-\frac15=\frac45$ are positive.

For \cand{399} the invariant states have the basis $\omega_{A_{1,4}}$, $\omega_{A_{1,3}}$, $\omega_{A_{1,1}}$, $\omega_C$ and $u$. There are two states $e_{14/15}$ and $e_{154/155}$ with central charges $\frac{14}{15}$ and $\frac{154}{155}$, and with a suitable normalization of $u$
\begin{equation}
	\begin{aligned}
		\bar e_{14/15}&=\tfrac1{70}\,\omega_{A_{1,4}}+\tfrac{41}{2520}\,\omega_{A_{1,3}}+\tfrac7{120}\,\omega_{A_{1,1}}+\tfrac{143}{560}\,\omega_C-\tfrac1{196}\,u,\\
		\bar e_{154/155}&=\tfrac{233}{2170}\,\omega_{A_{1,4}}+\tfrac{481}{5208}\,\omega_{A_{1,3}}+\tfrac{91}{1240}\,\omega_{A_{1,1}}+\tfrac{585}{3472}\,\omega_C+\tfrac{81}{30380}\,u .
	\end{aligned}
	\label{eq:avg406}
\end{equation}
In $\frac{45}{26}\,\bar e_{14/15}+\frac{775}{234}\,\bar e_{154/155}$ the state $u$ cancels and $\omega_C$ has the coefficient $1$. The missing coefficients of the other three states are those in Table~\ref{tab:positive}, and they are positive.

\subsection{Modules and Modular Data}\label{app:modules}

In Section~\ref{sec:ex-modules} we determined the modular datum and the characters of the VOA $U$ of \No~\nr{297} in four steps. Here we give the proofs, in the first three parts for \Nos~\nr{297}, \nr{401} and \nr{399} together, and in the last two for \Nos~\nr{333} and \nr{163}, where some steps are different.

Throughout, $A=V_\Lambda$ is the lattice VOA that contains $U$, and $V^{(g)}$ are its irreducible modules, labeled by $g\in\Lambda^*/\Lambda$, with $V^{(0)}=A$. Their number is $n=\det\Lambda$. By Section~\ref{sec:ex-finite} $U$ is rational and $C_2$-cofinite, and all its irreducible modules except $U$ have positive lowest weight. Hence all $S_{0M}$ are positive.\footnote{For $t\to\infty$ the vacuum dominates in $\chi_M(i/t)=\sum_{M'}S_{MM'}\chi_{M'}(it)$. The left-hand side is positive, so $S_{M0}\ge0$, and $S_{M0}$ is not zero because it is $S_{00}$ times the quantum dimension of $M$.} So all quantum dimensions $d_M=S_{0M}/S_{00}$ are positive, and $d_M\ge1$, because the fusion product of $M$ with its dual contains $U$.

\subsubsection*{Decomposition of the Lattice VOA}

By Lemma~\ref{lem:exunitary} each $V^{(g)}$ is a direct sum of irreducible unitary modules of $U$, which we call its \emph{constituents}. The states of lowest weight in a constituent are annihilated by all lowering modes of $U$. The following lemma tells us when such states form a single constituent, and at which weights they can occur.

\begin{lem}\label{lem:split}
Let $X$ be one of the modules $V^{(g)}$.
\begin{itemize}[itemsep=2pt,topsep=4pt]
	\item[(a)] Let $T\subset X$ be a space of states of weight $h$ that the zero modes of $U$ map to itself and that contains the states of lowest weight of all constituents with lowest weight $h$. If only multiples of the identity commute with these zero modes on $T$, there is at most one such constituent, and $T$ is its space of states of lowest weight.
	\item[(b)] Let $\omega=t_0\,\omega_{\mathfrak{sl}_2}+\sum_it_i\bar e_i$ be the formula for the stress tensor in Table~\ref{tab:positive}, where the currents $\mathfrak{sl}_2$ have level $k_0$. Let $h_i^{\max}$ be the largest lowest weight of the irreducible modules of $B_i$, the rational VOA with stress tensor $e_i$. If the states of lowest weight $h$ in a constituent contain a representation of $\mathfrak{sl}_2$ with highest charge $J$, then
	\begin{equation}
		h_J\le h\le t_0\,h_J+\sum_it_i\,h_i^{\max},\qquad h_J=\frac{J(J+2)}{4(k_0+2)} .
		\label{eq:hJbound}
	\end{equation}
\end{itemize}
\end{lem}
\noindent\emph{Proof.} (a) The adjoint of a zero mode of $U$ is a combination of zero modes of $U$. So $T$ is a direct sum of irreducible representations of these operators. There is only one, because the projection to a summand commutes with all zero modes. The states of lowest weight of a constituent form a non-zero subspace that is mapped to itself, so they are all of $T$.

(b) Let $v$ be the state of charge $J$, with $\langle v,v\rangle=1$. On $v$ the zero mode of $\omega_{\mathfrak{sl}_2}$ is $h_J$, and by unitarity the expectation value of the zero mode of $\omega-\omega_{\mathfrak{sl}_2}$ is not negative. This gives the lower bound. For the upper bound let $\sigma$ be in the group generated by the currents. The lowering modes of $B_i$ and of its image $\sigma(B_i)$ annihilate $v$. So $v$ is a sum of states of lowest weight in modules of $\sigma(B_i)$, and the expectation value of the zero mode of $\sigma(e_i)$ in $v$ is at most $h_i^{\max}$. The average over $\sigma$ gives the same bound for $\bar e_i$, and we multiply by $t_i$ and add.\qed

\noindent In all our cases $t_0<1$, so \eqref{eq:hJbound} leaves finitely many pairs $(h,J)$. For each pair we compute the space of the states of weight $h$ and highest charge $J$ in $X$ that a set of lowering modes of $U$ annihilates. If it is zero, no constituent has these data. We compute modulo a prime. This gives upper bounds for the dimension of this space, and also for the space of operators in (a) that commute with the zero modes (Appendix~\ref{app:subalgebra}).

For \cand{297} \eqref{eq:hJbound} gives $h\le12$. We begin with $A$. In $62$ cases with $h\ge2$ there are states of weight $h$ and highest charge $J$, but the lowering modes of the generators of $U$, the currents $\mathfrak g$ and the space $Y$ of states of weight two, annihilate none of them. So all constituents besides $U$ have lowest weight $1$. Their lowest states are annihilated by $x_{(1)}$ for $x\in\mathfrak g$, that is, they lie in the space $\mathfrak g^\perp$ of the currents orthogonal to $\mathfrak g$. The zero modes of $U$ preserve $\mathfrak g$ and hence $\mathfrak g^\perp$, where only multiples of the identity commute with those of $\mathfrak g$ and $Y$. By (a) there is one constituent $N$, so $A=U\oplus N$ and $N_1=\mathfrak g^\perp$. The modules $V^{(1)}$, $V^{(2)}$ and $V^{(3)}$ have the lowest weights $\frac37$, $\frac57$ and $\frac67$, and there are $66$, $65$ and $65$ pairs with larger weight. The lowering modes of all states in $U_1,\dots,U_4$ exclude them. On the states of lowest weight again only multiples of the identity commute with the zero modes. So these modules are irreducible, and so are their duals.

For \cand{401} we first need a better value of $h_i^{\max}$. The minimal model $\mathcal M(6,5)$ has a module of lowest weight $3$, and this would only give $h\le25.9$. But $U$ contains a state of weight $3$ that is primary for $e_{4/5}$ and commutes with $\omega-e_{4/5}$. It extends $\mathcal M(6,5)$ to the VOA of the three-state Potts model, whose irreducible modules have the lowest weights $0$, $\frac1{15}$, $\frac25$ and $\frac23$ \cite{KitazumeMiyamotoYamada:2000}. With $\frac23$ in place of $3$ we obtain $h\le12.75$. In $A$ and $V^{(1)},\dots,V^{(4)}$ there are then $154$, $147$, $146$, $146$ and $144$ pairs of larger weight than $\mathfrak g^\perp$ and the lowest states, and the lowering modes of $U_1$, $U_2$ and $U_3$ exclude all of them. The conclusions are the same as for \cand{297}.

For \cand{399} the largest lowest weights of $\mathcal M(10,9)$ and $\mathcal M(31,30)$ are $14$ and $203$, and a bound like \eqref{eq:hJbound} is of no use. Instead we compute the lowest weights $h_M$ of all irreducible modules $M$ of $U$ from the relations \eqref{eq:zhu} between zero modes. Let $T$ be the space of states of lowest weight in $M$, and let $\gamma=[r,s,t]$ be its largest charge under the Cartan currents of $A_{1,4}$, $A_{1,3}$ and $A_{1,1}$, where we compare first $r$, then $t$, then $s$. The levels allow only $5\cdot4\cdot2=40$ values of $\gamma$. The zero mode of a state that raises the charge vanishes on $T^\gamma$, the part of $T$ with charge $\gamma$. So \eqref{eq:zhu} gives many states $z$ of charge $0$ and weight at most four with $o(z)=0$ on $T^\gamma$. For $32$ values of $\gamma$ the vacuum is one of them, so that $T^\gamma=0$. For the other eight the relation $o(\omega)=h_M$ leads to polynomial equations for $h_M$. For $\gamma=[2,1,1]$ and $[3,0,1]$ we also use the largest charge for the order $s$, $t$, $r$. The solutions are
\begin{equation}
	\renewcommand{\arraystretch}{1.35}
	\begin{array}{c|cccccccc}
		\gamma&[0,0,0]&[1,0,1]&[1,1,0]&[2,0,0]&[2,1,1]&[3,0,1]&[3,1,0]&[4,0,0]\\\hline
		h_M&0,\,\frac29&\frac7{13}&\frac5{13}&\frac59,\,\frac6{13},\,\frac8{13}&\frac{11}{13}&1,\,\frac{11}9&\frac89,\,1&\frac{15}{13}
	\end{array}
	\label{eq:tops406}
\end{equation}
This computation is exact, and it assumes nothing about $M$. A constituent of $A$ has integer weights, and by \eqref{eq:tops406} its lowest weight is $0$ or $1$. The lowest weights of the $V^{(g)}$ with $g\ne0$ are $\frac29$, $\frac59$, $\frac89$ and $1$. So a second constituent could only begin at $\frac29+1=\frac{11}9$, and we exclude this with the lowering modes of $U_1$, $U_2$ and $U_3$. Only multiples of the identity commute with the zero modes on $\mathfrak g^\perp$ and on the lowest states of the $V^{(g)}$, and the conclusions are again the same.

\subsubsection*{The Number of Modules}

Let $m_M$ be the number of times that an irreducible module $M$ of $U$ occurs in all $V^{(g)}$ together. Since $A$ is a condensable algebra in the category of $U$, we can use the $A$-modules of Appendix~\ref{app:ambient}, local or not. The local ones are the modules of the VOA $A$. We measure the quantum dimension of an $A$-module \emph{relative to} $A$, that is, we divide its quantum dimension as a module of $U$ by $d_A$. The following facts are known:
\begin{itemize}[itemsep=2pt,topsep=4pt]
	\item[(i)] The number of irreducible $A$-modules is the sum of the squares of the multiplicities with which the irreducible modules of $U$ occur in the single $V^{(g)}$ \cite{BoeckenhauerEvansKawahigashi:2000}.
	\item[(ii)] For every module $M$ of $U$ the fusion product $A\boxtimes M$ is an $A$-module of relative quantum dimension $d_M$. If $M$ is irreducible, it contains an irreducible $A$-module $X$ as often as $X$ contains $M$ \cite{KirillovOstrik:2002}.
	\item[(iii)] $\sum_Md_M^2=n\,d_A^2$, as in \eqref{eq:localcount}, and the squares of the relative quantum dimensions of all irreducible $A$-modules add up to $n\,d_A$ \cite{KirillovOstrik:2002}. In particular $S_{0M}=d_M/(\sqrt n\,d_A)$.
\end{itemize}
The $V^{(g)}$ have relative quantum dimension $1$. By (ii) $A\boxtimes M$ contains $m_M$ of them, counted with multiplicity, so $d_M\ge m_M$.

We also use that $N$ is not a simple current. If it were, $N\boxtimes N$ would be $U$, and the map that is $1$ on $U$ and $-1$ on $N$ would be a symmetry of $A$ of order two that fixes only the currents of $U$. But a symmetry of order two of a simple Lie algebra $\mathfrak a$ fixes a subspace of dimension at least $\frac12(\dim\mathfrak a-\operatorname{rank}\mathfrak a)$.\footnote{Let $x$ be a generic element of the odd part. The commutator with $x$ maps the odd part to the even part, and its kernel there is abelian and consists of diagonalizable elements, so its dimension is at most the rank. Hence the odd part has at most $\operatorname{rank}\mathfrak a$ dimensions more than the even part.} This is $21$ for $\mathfrak{sl}_7$, $36$ for $\mathfrak{sl}_9$, $42$ for the $D_7$ of \No~\nr{399} and $63$ for the $E_7$ of \No~\nr{163}, always more than $\dim U_1$.

\begin{thm}\label{thm:nearN}
Let $n$ be odd and $A=U\oplus N$. Suppose that $N$ and all $V^{(g)}$ with $g\ne0$ are irreducible for $U$, that $N$ is not a simple current, and that $V^{(g)}$ and $V^{(g')}$ with $g,g'\ne0$ have the same lowest weight modulo $1$ only for $g'=\pm g$. Then there is exactly one irreducible $A$-module $\rho$ besides the $V^{(g)}$, and there are integers $k,n_M\ge1$ with
\begin{equation}
	\begin{gathered}
		A\boxtimes N\cong A\oplus k\,\rho,\qquad A\boxtimes V^{(g)}\cong V^{(g)}\oplus V^{(-g)}\oplus k\,\rho\ \ (g\ne0),\\
		A\boxtimes M\cong n_M\,\rho\quad\text{for all $M$ that occur in no $V^{(g)}$.}
	\end{gathered}
	\label{eq:induced}
\end{equation}
The relative quantum dimension of $\rho$ is $d_\rho=\frac12\bigl(nk+\sqrt{n^2k^2+4n}\,\bigr)$, and $d_N=1+k\,d_\rho$, $d_A=2+k\,d_\rho$. No irreducible module of $U$ except $U$ is a simple current. If $k=1$, $U$ has at most $n+3$ irreducible modules.
\end{thm}
\noindent\emph{Proof.} By (i) the number of irreducible $A$-modules is $2+(n-1)=n+1$, so there is one module $\rho$ besides the $V^{(g)}$.

We begin with $N$. As modules of $U$, the $V^{(g)}$ with $g\ne0$ have quantum dimension $d_A\ne d_N$, so none of them is $N$. By (ii) $A\boxtimes N$ contains $V^{(0)}=A$ once and no other $V^{(g)}$, so it is $A\oplus k\,\rho$ with $k\ge0$. The relative quantum dimensions give $d_N=1+k\,d_\rho$. Since $d_N\ne1$, $k\ge1$. By (iii) $n+d_\rho^2=n\,d_A=n+n\,d_N$, so $d_\rho^2=n\,d_N=n+nk\,d_\rho$, which gives $d_\rho$. This number is irrational: $n^2k^2+4n$ lies between $(nk)^2$ and $(nk+2)^2$, and it is not $(nk+1)^2$, because $4n$ is even and $2nk+1$ is odd.

Next let $g\ne0$. By (ii) $A\boxtimes V^{(g)}$ contains those $V^{(g')}$ that are isomorphic to $V^{(g)}$ as modules of $U$, each once, and copies of $\rho$. If there are $t$ of the former and $k'$ of the latter, the relative quantum dimensions give $d_A=t+k'd_\rho$. But $d_A=2+k\,d_\rho$, and $d_\rho$ is irrational, so $t=2$ and $k'=k$. The two $V^{(g')}$ have the same weights, so they are $V^{(g)}$ and $V^{(-g)}$.

Now let $M$ occur in no $V^{(g)}$. Then (ii) leaves only copies of $\rho$ in $A\boxtimes M$, so $d_M=n_Md_\rho$. Since $d_\rho>1$, all quantum dimensions except that of $U$ are larger than $1$, and $U$ is the only simple current.

Finally we count the modules for $k=1$. By (ii) and \eqref{eq:induced} $\rho$, as a module of $U$, contains $N$ once, each of the $\frac{n-1}2$ different modules $V^{(g)}$ with $g\ne0$ once, and each $M$ exactly $n_M$ times. Its quantum dimension is $d_A\,d_\rho$. With $d_A\,d_\rho=2d_\rho+d_\rho^2=n+(n+2)d_\rho$ we obtain
\begin{equation}
	n+(n+2)\,d_\rho=(1+d_\rho)+\tfrac{n-1}2\,(2+d_\rho)+d_\rho\sum_Mn_M^2,\qquad\text{so}\quad\sum_Mn_M^2=\tfrac{n+3}2 .
	\label{eq:five}
\end{equation}
So there are at most $\frac{n+3}2$ modules $M$ of this kind. With $U$, $N$ and the $\frac{n-1}2$ modules $V^{(g)}$ this gives at most $n+3$.\qed

\noindent The assumptions hold for the three candidates. The lowest weights of the $V^{(g)}$ with $g\ne0$ modulo $1$ are $\frac37,\frac57,\frac67$ for \nr{297}, $\frac49,\frac79,0,\frac19$ for \nr{401} and $\frac29,\frac59,0,\frac89$ for \nr{399}, each for one pair $\pm g$.

\subsubsection*{Quantum Dimension and Modular Datum}

It remains to show that $k=1$. By Theorem~\ref{thm:nearN} an upper bound for $d_A$ is enough. To obtain it from the numbers of states of small weight, we eliminate the vacuum from the transformation law. By (iii) and because all modules of $A$ are simple currents,
\begin{equation}
	\chi_U(-1/\tau)-\frac1{d_A}\,\chi_A(-1/\tau)=\frac1{\sqrt n\,d_A}\sum_{M\ne U}(d_M-m_M)\,\chi_M(\tau).
	\label{eq:dAbound}
\end{equation}
The coefficients on the right are not negative, because $d_M\ge m_M$. So the right-hand side is a sum of powers $q^{h-c/24}$ with non-negative coefficients, in which $h=0$ does not occur. We apply a combination of derivatives that keeps these terms non-negative, but would make a term with $h=0$ negative. This gives an inequality for the left-hand side that fails if $d_A$ is too large.

\begin{lem}\label{lem:dAbound}
Suppose that all irreducible modules of $U$ except $U$ have lowest weight at least $h_{\min}>0$. Let $f$ be a real polynomial, and let $\mathsf D=\sum_ra_r(\tau\partial_\tau)^r$ be the combination of derivatives with
\begin{equation}
	\mathsf D\,q^{h-c/24}\big|_{\tau=i}=(h-h_{\min})\,f(h)^2\,\e^{-2\pi(h-c/24)}\qquad\text{for all }h .
	\label{eq:Dfunctional}
\end{equation}
Let $\beta_w=\sum_r(-1)^ra_r(\tau\partial_\tau)^rq^{w-c/24}\big|_{\tau=i}$. Then
\begin{equation}
	\sum_{w\ge0}\Bigl(\dim U_w-\frac{\dim A_w}{d_A}\Bigr)\beta_w\ge0 .
	\label{eq:betasum}
\end{equation}
\end{lem}
\noindent\emph{Proof.} At $\tau=i$ the operator $(\tau\partial_\tau)^r$ maps $q^x$ to $\e^{-2\pi x}$ times a polynomial of degree $r$ in $x$, so there is a unique $\mathsf D$ with \eqref{eq:Dfunctional}. It maps the right-hand side of \eqref{eq:dAbound} to a non-negative number, because $h\ge h_{\min}$ for all its terms. On the left-hand side, $\tau\partial_\tau$ changes its sign under $\tau\mapsto-1/\tau$, and $\tau=i$ is fixed. So $\mathsf D$ maps $q^{w-c/24}$, evaluated at $-1/\tau$, to $\beta_w$.\qed

\noindent The numbers $\beta_w$ decrease rapidly with $w$. We know all $\dim A_w$, and $\dim U_w$ for $w\le5$. For larger $w$ we use only $0\le\dim U_w\le\dim A_w$, and replace $\dim U_w$ by $\dim A_w$ if $\beta_w>0$ and by $0$ otherwise. Then \eqref{eq:betasum} becomes $-a+b/d_A\ge0$ with known numbers $a$ and $b$. For suitable $f$ both are positive, and $d_A\le b/a$. Table~\ref{tab:dAbound} contains the results, computed with rigorous error bounds. In all cases the bound lies below the next possible value of $d_A$.

\begin{table}[!t]\centering\small\renewcommand{\arraystretch}{1.25}\setlength{\tabcolsep}{6pt}
\begin{tabular}{@{}r c c c c c@{}}\toprule
\No & $h_{\min}$ & Degree of $f$ & Bound for $d_A$ & True Value & Next Value \\\midrule
\nr{297} & $\frac1{29}$ & $7$ & $18.2$ & $\frac{11+\sqrt{77}}2=9.88\ldots$ & $30.9\ldots$ \\
\nr{298} & $\frac1{11}$ & $6$ & $10.34$ & $\frac{11+\sqrt{77}}2=9.88\ldots$ & $30.9\ldots$ \\
\nr{401} & $\frac1{61}$ & $7$ & $32.9$ & $\frac{13+3\sqrt{13}}2=11.90\ldots$ & $38.9\ldots$ \\
\nr{399} & $\frac29$ & $4$ & $15.5$ & $\frac{13+3\sqrt{13}}2=11.90\ldots$ & $38.9\ldots$ \\
\nr{333} & $\frac1{10}$ & $6$ & $19.6$ & $8+4\sqrt3=14.92\ldots$ & $50.9\ldots$ \\\bottomrule
\end{tabular}
\caption{The upper bounds for $d_A$ from Lemma~\ref{lem:dAbound}. The last two columns give the smallest value that the structure of the $A$-modules allows, which is the true one, and the next one. For \No~\nr{298} see Appendix~\ref{app:ex300}, where we also use $\dim U_6\ge23412$.}
\label{tab:dAbound}
\end{table}

We still have to find $h_{\min}$, a lower bound for the lowest weights of all modules, including the unknown ones. For \cand{399} we can read off $h_{\min}=\frac29$ from \eqref{eq:tops406}. For \Nos~\nr{297} and \nr{401} let $T$ be the space of states of lowest weight $h_M$ in an irreducible module $M\ne U$.
\begin{itemize}[itemsep=2pt,topsep=4pt]
	\item Suppose that the currents $\mathfrak{sl}_2$ act non-trivially on $T$. We first show that all charges in $M$ are even. In $A$, and hence in $U$, they are even, so in $M$ they are either all even or all odd. This assigns a sign to each $M$. The sign is multiplicative under fusion, because charges add. So the numbers $\pm d_M$ multiply like the modules, and by the Verlinde formula $\pm d_M=S_{LM}/S_{0L}$ for some $L$. The squares of the $S_{LM}$ add up to $1$, as for $L=U$, so $S_{0L}=S_{00}$, and $L$ is a simple current. By Theorem~\ref{thm:nearN} $L=U$, and all signs are $1$. So $T$ contains a state of highest charge $J\ge2$. By Lemma~\ref{lem:energy}, which does not assume that $M$ is unitary, $h_M\ge h_J\ge h_2=\frac2{k_0+2}$. This is $\frac1{29}$ for \No~\nr{297} and $\frac1{61}$ for \No~\nr{401}.
	\item Suppose that they act trivially. Then the group generated by the currents acts trivially on $T$, and we can replace the average $\bar e_i$ by $e_i$. For \No~\nr{297} we get $h_M=\frac{90}{11}\,b$, where $b$ is one of the positive lowest weights $\frac1{16}$ and $\frac12$ of the Ising model. So $h_M\ge\frac{45}{88}$. For \No~\nr{401} the states $e_{1/2}$ and $e_{4/5}$ commute, and $h_M=\frac{112}{13}\,b+\frac{35}{13}\,b'$ with lowest weights $b$ of the Ising model and $b'$ of the Potts model that are not both zero. The smallest positive values are $\frac1{16}$ and $\frac1{15}$, so $h_M\ge\frac7{39}$.
\end{itemize}
So $k=1$ for the three candidates, and we can look up the modular data. The sum $\sum_Md_M^2=n\,d_A^2$ is $\frac{693+77\sqrt{77}}2$ for $n=7$ and $\frac{1287+351\sqrt{13}}2$ for $n=9$. Among the $614$ modular data of rank at most twelve with positive quantum dimensions in the Anyon Atlas \cite{AnyonAtlas}, two have the first sum, with $c=6$ and $c=2$ modulo $8$, and three the second one, all with $c=0$ modulo $8$. For $n=9$ the lowest weights of the $V^{(g)}$ modulo $1$ given above occur in only one of the three. So with Hypothesis~\ref{hyp:atlas} the modular data are those of the candidates.

For $n=9$ the characters are determined by the numbers of states of weight at most $\frac c{24}=\frac13$. The modules that occur in no $V^{(g)}$ have the lowest weights $\frac2{13},\frac5{13},\frac6{13},\frac7{13},\frac8{13},\frac{11}{13}$ modulo $1$. Let $\ell$ be the number of states of weight $\frac2{13}$. The method of Appendix~\ref{app:errors} shows that all characters are linear functions of $\ell$. For \No~\nr{401} the $V^{(g)}$ with $g\ne0$ have no states of weight $\le\frac13$. For \No~\nr{399} there are states of weight $\frac29$, but their number is also fixed by $\ell$. This uses only that all lowest weights except that of $U$ are positive. For the modular datum of \No~\nr{401}, $\ell=0$ and $\ell=1$ give the functions of \Nos~\nr{401} and \nr{402}, with $3$ and $16$ currents. (\Cand{402} is excluded, but we only need its functions.) For that of \No~\nr{399} they give \Nos~\nr{399} and \nr{400}, with $9$ and $22$ currents. So $\dim U_1$ is $3+13\,\ell$ for \No~\nr{401} and $9+13\,\ell$ for \No~\nr{399}, and $\ell=0$ in both cases.

\subsubsection*{No. 333}

\Cand{333} has no currents, so the lower bound $h_{\min}$ needs another argument. And one $V^{(g)}$ decomposes, which leads to two additional $A$-modules and two unknown integers. We begin with $h_{\min}$. The fifteen Ising stress tensors $e_s$ in \eqref{eq:ising15} are divided into five triples, and in each triple the inner products are $(e_s,e_t)=\frac1{32}$. A triple generates a rational VOA $B_i\subset U$ with central charge $\frac65$ and stress tensor $v_i=\frac45(e_s+e_t+e_u)$, an extension of the product of the Ising and the tricritical Ising model. Its irreducible modules have the lowest weights $0$, $\frac1{10}$, $\frac12$ and $\frac35$ \cite{Sakuma:2007,LamYamadaYamauchi:2005}. The formula in Table~\ref{tab:positive} becomes $\omega=\frac56\sum_{i=1}^5v_i$.

\begin{lem}\label{lem:gap335}
Every irreducible module $M\ne U$ of the VOA $U$ of \No~\nr{333} has lowest weight $\frac1{10}\le h_M\le\frac52$.
\end{lem}
\noindent\emph{Proof.} Let $T$ be the space of states of lowest weight in $M$. The zero modes $o(v_i)$ are diagonalizable on $T$ with eigenvalues in $\{0,\frac1{10},\frac12,\frac35\}$, and $h_M\dim T=\frac56\sum_i\tr_To(v_i)$. This gives $h_M\le\frac56\cdot5\cdot\frac35=\frac52$. Since $h_M>0$, some $o(v_i)$ is not zero on $T$ and has an eigenvalue of at least $\frac1{10}$. By Lemma~\ref{lem:energy} with $B=B_i$, which $\phi'$ preserves because it fixes the $e_s$, no eigenvalue of $o(v_i)$ on $T$ is larger than $h_M$.\qed

\noindent To decompose the $V^{(g)}$, $g\in\Z_6$, we therefore search only up to weight $\frac52$. Modulo a prime, the lowering modes of $U_2$, $U_3$ and $U_4$ annihilate no states of these weights except the vacuum and the currents in $A$ and the lowest states in the other $V^{(g)}$. On the currents $\mathfrak{sl}_6$ and on the lowest states $\C^6$ and $\Lambda^2\C^6$ of $V^{(1)}$ and $V^{(2)}$ only multiples of the identity commute with the zero modes of $U$. By Lemma~\ref{lem:split}(a) $A=U\oplus N$ with $N_1=\mathfrak{sl}_6$, and $V^{(1)}$ and $V^{(2)}$ are irreducible. An irreducible module is self-dual exactly if its lowest states have a non-zero bilinear form for which $o(y)$ is its own transpose for all $y\in U_2$, since $U_2$ generates $U$. On $\C^6$ and $\Lambda^2\C^6$ we find such forms, and verify them exactly. So $V^{(-g)}\cong V^{(g)}$ as modules of $U$ for $g=1,2$. On the lowest states $\Lambda^3\C^6$ of $V^{(3)}$ the operators that commute with the zero modes are spanned by the identity and an operator $\Theta$ with $\Theta^2=-\frac{38}3+8i\sqrt6$. So $V^{(3)}=X\oplus X'$ with two different irreducible modules, one for each eigenvalue of $\Theta$. For every bilinear form of the above kind on $\Lambda^3\C^6$ the transpose of $\Theta$ is $-\Theta$, so the form vanishes on each eigenspace, and $X$ is not self-dual. Since $V^{(3)}$ is self-dual, $X'$ is the dual of $X$, and $d_X=d_{X'}=\frac12d_A$.

Now we count the $A$-modules. By (i) there are $2+4+2=8$ irreducible ones, the six $V^{(g)}$ and two more, $\rho_1$ and $\rho_2$. Let $d_1$ and $d_2$ be their relative quantum dimensions. By (iii) $6+d_1^2+d_2^2=6d_A$, so $d_1^2+d_2^2=6d_N$, and by (ii)
\begin{equation}
	A\boxtimes N\cong A\oplus k_1\rho_1\oplus k_2\rho_2,\qquad d_N-1=k_1d_1+k_2d_2 .
	\label{eq:N335}
\end{equation}
One more equation is needed, and we obtain it from the number $p$ of times that $N$ occurs in $N\boxtimes N$. On the one hand, $N$ occurs $p+1$ times in $A\boxtimes N=N\oplus(N\boxtimes N)$. It occurs once in $A$ and by (ii) $k_i$ times in $\rho_i$, so $p=k_1^2+k_2^2$. On the other hand, the Verlinde formula \eqref{eq:verlinde} gives $p$ in terms of $S_{NM}$. The transformation of $\chi_A$ gives $S_{0M}+S_{NM}=m_M/\sqrt6$, where $m_M$ is $2$ for $V^{(1)}$ and $V^{(2)}$, $1$ for $U$, $N$, $X$ and $X'$, and $0$ otherwise. With $S_{0M}=d_M/(\sqrt6\,d_A)$
\begin{equation}
	S_{NN}=S_{00},\quad S_{NM}=S_{0M}\ (M=V^{(1)},V^{(2)},X,X'),\quad S_{NM}=-S_{0M}\ (\text{all other }M\ne U).
	\label{eq:SN335}
\end{equation}
Together with (iii) the Verlinde formula gives $p=\frac{(d_N-1)^2}{6d_N}$. We compare the two results and find
\begin{equation}
	(k_1d_1+k_2d_2)^2=(d_N-1)^2=6d_N\,p=(d_1^2+d_2^2)(k_1^2+k_2^2).
	\label{eq:cs335}
\end{equation}
This is equality in the Cauchy--Schwarz inequality, so $(d_1,d_2)$ is a multiple of $(k_1,k_2)$, provided that $p\ne0$. This holds because the commutator of the currents $\mathfrak{sl}_6=N_1$ is a non-zero product $N\times N\to N$. So $d_i=k_ir$ with $r=\frac{d_N-1}p$, and $k_1,k_2\ge1$.

We now show that $p=2$. In the same way as above $A\boxtimes X\cong V^{(3)}\oplus x_1\rho_1\oplus x_2\rho_2$ with integers $x_i$, so $\frac12d_A=1+(x_1k_1+x_2k_2)\,r$. Since $d_A=2+pr$, $p=2(x_1k_1+x_2k_2)$ is even. A sum of two positive squares that is even is $2$, $8$, $10$ or larger. For $p\ge8$ the formula for $p$ gives $d_A\ge50.9$, but $d_A\le19.6$ by Lemma~\ref{lem:dAbound} (Table~\ref{tab:dAbound}). So $p=2$, $k_1=k_2=1$ and
\begin{equation}
	d_1=d_2=r=3+2\sqrt3,\qquad d_N=1+2r,\qquad d_A=2+2r,\qquad r^2=6r+3 .
	\label{eq:r335}
\end{equation}

Finally we bound the number of modules. Let $M_1,\dots,M_{n'}$ be the irreducible modules of $U$ that occur in no $V^{(g)}$. By (ii) $A\boxtimes M_j\cong m_{j1}\rho_1\oplus m_{j2}\rho_2$, so $d_{M_j}=(m_{j1}+m_{j2})\,r$. We derive two equations for these integers. First, all $d_M^2$ add up to $6d_A^2$. The known modules contribute $1+d_N^2+2d_A^2+2(\frac12d_A)^2$, and the rest is $14r^2$, so $\sum_j(m_{j1}+m_{j2})^2=14$. Second, we count how often $M$ occurs in $N\boxtimes M$ and add these numbers for all $M$. By the Verlinde formula and \eqref{eq:SN335} the result is
\begin{equation}
	\sum_M\frac{S_{NM}}{S_{0M}}=d_N+\frac1{d_N}+4-n'=18-n' .
	\label{eq:trace335}
\end{equation}
Each of these numbers follows from (ii), as for $M=N$ above: if $A\boxtimes M$ contains the different irreducible $A$-modules with multiplicities $\mu_1,\mu_2,\dots$, then $M$ occurs $\sum_i\mu_i^2$ times in $A\boxtimes M=M\oplus(N\boxtimes M)$, and so $\sum_i\mu_i^2-1$ times in $N\boxtimes M$. This is $0$ for $U$ and, since $p=2$ and $x_1+x_2=1$, $2$ for $N$, $1$ for $X$ and for $X'$, and $m_{j1}^2+m_{j2}^2-1$ for $M_j$. For $V^{(1)}$ and $V^{(2)}$ it is at least $3$, because $A\boxtimes V^{(g)}$ has relative dimension $2+2r$ and contains $V^{(g)}$ and $V^{(-g)}$ and two more modules. So \eqref{eq:trace335} gives $\sum_j(m_{j1}^2+m_{j2}^2)\le18-2-2-6=8$, and with the first equation
\begin{equation}
	\sum_j(m_{j1}-m_{j2})^2=2\sum_j(m_{j1}^2+m_{j2}^2)-\sum_j(m_{j1}+m_{j2})^2\le16-14=2 .
	\label{eq:diff335}
\end{equation}
So at most two of the $M_j$ have $m_{j1}\ne m_{j2}$. These contribute at least $1$ each to $\sum_j(m_{j1}^2+m_{j2}^2)\le8$, and all others at least $2$. Hence $2n'-2\le8$, that is, $n'\le5$, and $U$ has at most $6+5=11$ irreducible modules.

The Anyon Atlas contains four modular data with positive quantum dimensions, at most eleven modules and $\sum_Md_M^2=6d_A^2=672+384\sqrt3$, and two of them have $c=5$ modulo $8$. With Hypothesis~\ref{hyp:atlas} $U$ has one of these two. For each of them the method of Appendix~\ref{app:errors} shows that the characters are unique if all lowest weights except that of $U$ are positive. For one of them the vacuum character would begin with $q^{-5/24}(1+8q+\cdots)$, but $U$ has no currents. For the other one the characters are those of \cand{333}.

\subsubsection*{No. 163}

For \cand{163} the search for constituents would reach weights with too many states. Instead we count the modules of $U$ with Lemma~\ref{lem:quotient}. The Cartan currents of $D_{4,1}\oplus\mathfrak u(1)$ belong to a lattice VOA $V_\Gamma\subset U$. Its lattice $\Gamma$ is generated by the root lattice $D_4$, an orthogonal vector $\alpha$ of norm $12$, which is the $\mathfrak u(1)$ current, and $\mu+\frac12\alpha$, where $\mu$ is a weight of norm $1$ of the vector representation of $D_4$. The commutant $C$ of $V_\Gamma$ in $U$ has $c=3$. We write the charges as $\gamma=(\eta;\kappa)$, where $\eta$ is a weight of $D_4$ and $\kappa$ the charge under $\alpha$. For each irreducible module of $U$ we select the largest charge $\gamma$ of its lowest states, where we compare $\kappa$ first. As explained after Lemma~\ref{lem:tops}, the strong generators of charge $0$ then generate all zero modes of charge $0$ on $T^\gamma$. They have weight at most $4$ (Table~\ref{tab:certificates}), so the assumption of the lemma holds with $s=3$. Let $Q_\gamma$ be the space of states of weight at most $6$ in $C$ modulo the relations between their zero modes. A computation modulo a prime shows that all classes are represented by states of weight at most $3$, and that the $Q_\gamma$ vanish except
\begin{equation}
	\dim Q_{(0;0)}\le2,\qquad\dim Q_{(0;2)}\le4,\qquad\dim Q_{(0;4)}\le2 .
	\label{eq:slots163}
\end{equation}
These bound the numbers of modules with given $\gamma$, so $U$ has at most $2+4+2=8$ irreducible modules.

The five modules $V^{(g)}$ have the lowest weights $0$, $\frac15$, $\frac15$, $\frac45$ and $\frac45$, so $\frac15$ and $\frac45$ occur among the lowest weights of $U$ modulo $1$. The Anyon Atlas contains four modular data with positive quantum dimensions, at most eight modules, $c=0$ modulo $8$ and these two weights. For three of them $\sum_Md_M^2$ is $5$ or $20$. By (iii) $\sum_Md_M^2=5d_A^2$, so $d_A$ would be $1$ or $2$. But $U\ne A$, so $d_A>1$. And for $d_A=2$ we would have $A=U\oplus N$ with a simple current $N$, which we excluded above. With Hypothesis~\ref{hyp:atlas} $U$ therefore has the fourth modular datum, that of \cand{163}. It has eight modules, with the lowest weights $0,0,\frac15,\frac45,\frac13,\frac13,\frac23,\frac23$ modulo $1$. The two with integer weights are $U$ and a module $N$ with $1+d_N=d_A$, so $A=U\oplus N$.

It remains to determine the characters. Let $M_1$ and $M_2$ be the two modules of lowest weight $\frac13$ modulo $1$, and let $\ell_1$ and $\ell_2$ be their numbers of states of weight $\frac13$. For \cand{163} $\ell_1=\ell_2=3$. By the method of Appendix~\ref{app:errors} the vacuum and $\ell_1$ determine all characters. The solutions differ only by a number that is added to $\chi_{M_1}$ and subtracted from $\chi_{M_2}$. This is possible because a state of weight $\frac13=\frac c{24}$ contributes a constant, and because $S$ maps the vector with the entries $1$ and $-1$ for $M_1$ and $M_2$ to itself. So $\ell_1+\ell_2=6$, and we have to show that $\ell_1=\ell_2$.

For this we use the charges $\kappa$ under $\alpha$. Let $P_M$ be the sum of $\kappa^2$ over the states of $M$, as a power series in $q$ like the character. By \eqref{eq:F4}, in the form for a $\mathfrak u(1)$ current with $\alpha(z)\alpha(0)\sim12/z^2$, the functions $P_M-E_2\,\chi_M$, with the Eisenstein series $E_2$, transform with weight two and the matrix $S$. Because of the invariant vector the difference of these functions for $M_1$ and $M_2$ transforms into itself. It is a modular form of weight two for the full modular group, without negative powers of $q$, so it vanishes. Its coefficient of $q^0$ gives
\begin{equation}
	\sum_{T_1}\kappa^2-\sum_{T_2}\kappa^2=\ell_1-\ell_2 ,
	\label{eq:kappa163}
\end{equation}
where $T_i$ is the space of states of weight $\frac13$ in $M_i$. We show that each sum is a multiple of $8$. $D_4$ acts trivially on $T_i$, because otherwise the weight would be at least $\frac12$ by Lemma~\ref{lem:energy}. The remaining charges $(0;\kappa)$ lie in $\Gamma^*$ and have integer inner product $\frac12\kappa$ with $\mu+\frac12\alpha$, so $\kappa$ is even and $\kappa^2$ a multiple of $4$. By the modular datum $M_1$ and $M_2$ are self-dual, so $\kappa$ and $-\kappa$ occur equally often. So $8$ divides $\ell_1-\ell_2$. But $\ell_1+\ell_2=6$, so $\ell_1=\ell_2=3$, as for \cand{163}.

\subsection{Details of the Construction of No.~269}\label{app:ex271}

\Cand{269} has $c=8$ and ten modules. Its VOA $U$ lies in the lattice VOA $V_\Lambda$ of $\Lambda=E_7\oplus A_1$ and is generated by the ten currents of $A_{2,1}\oplus\mathfrak u(1)^2$ and $85$ states of weight two (Table~\ref{tab:exbuild}). Two steps are harder here than for \cand{297}. The size of $U$ does not follow from Theorem~\ref{thm:size}, because one generator of weight three is missing. And rationality needs a proof of its own, because no formula for the stress tensor as in \eqref{eq:positive} is known. A direct proof is possible because half of the central charge of $U$ belongs to a lattice VOA. Everything unknown sits in its commutant $C$, of central charge $4$, which is small enough for explicit computations.

\begin{thm}\label{thm:ex271}
The VOA $U$ has the following properties.
\begin{itemize}[itemsep=2pt,topsep=4pt]
	\item[(a)] It is unitary and strongly generated by finitely many states, and $\dim U_w=10$, $123$, $938$, $5732$, $27984$ for $w=1,\dots,5$.
	\item[(b)] It is $C_2$-cofinite and rational, and every irreducible module except $U$ has positive lowest weight.
	\item[(c)] Under Hypothesis~\ref{hyp:atlas}, $U$ has the modular datum and the characters of \cand{269}.
\end{itemize}
\end{thm}

\noindent We first describe the lattice part. Let $\alpha_1,\dots,\alpha_7$ be the simple roots of $E_7$, where $\alpha_1,\alpha_3,\alpha_4,\dots,\alpha_7$ form a chain and $\alpha_2$ is joined to $\alpha_4$. Let $\theta$ be the highest root of $E_7$ and $\alpha_8$ the simple root of $A_1$. We write $N$ for the orthogonal complement of $U$ in $V_\Lambda$. The Lie algebra $\mathfrak g$ of the currents of $U$ is the $\mathfrak{sl}_3$ with the roots $\pm\alpha_1,\pm\theta,\pm(\theta-\alpha_1)$, together with the free bosons along
\begin{equation}
	\beta_1=2\alpha_2+2\alpha_4+3\alpha_5+3\alpha_6+2\alpha_7,\qquad\beta_2=2\alpha_2+3\alpha_4+3\alpha_5+\alpha_6 .
	\label{eq:beta271}
\end{equation}
These are orthogonal to $\alpha_1$ and $\theta$, and $(\beta_1,\beta_1)=(\beta_2,\beta_2)=10$, $(\beta_1,\beta_2)=5$. The four vectors $\alpha_1,\theta,\beta_1,\beta_2$ span the space $\mathfrak t$ of the free bosons of $U$. We set
\begin{equation}
	\Gamma=\Lambda\cap\mathfrak t,\qquad\Gamma^\perp=\{\mu\in\Lambda:(\mu,\Gamma)=0\}.
	\label{eq:gamma271}
\end{equation}
The lattice $\Gamma$ has rank $4$ and determinant $25$, with $\Gamma^*/\Gamma\cong\Z_5^2$, and it is generated by the roots of $\mathfrak{sl}_3$ and $18$ vectors of norm $4$. For each of the $18$ vectors $\lambda$ the state $\e^\lambda$ lies in the space $Y$ of the generators of weight two. So $V_\Gamma\subset U$, and as in \eqref{eq:BC}
\begin{equation}
	U=\bigoplus_{a\in\Gamma^*/\Gamma}V_{\Gamma+a}\otimes C_a,\qquad C=C_0=U\cap V_{\Gamma^\perp}.
	\label{eq:dec271}
\end{equation}
The difference $\omega_C$ of the stress tensor of $V_\Lambda$ and that of $V_\Gamma$ also lies in $Y$. Hence $U$ contains the stress tensor of $V_\Lambda$, and $\omega_C$ is the stress tensor of $C$. By Lemma~\ref{lem:exunitary} $U$ is unitary. The map $\phi'$ of the lemma, which preserves $\mathfrak g$ and $Y$, is given by a symmetry $g$ that multiplies $\e^{\alpha_8}$ by $\frac43$ and leaves the other $\e^{\alpha_i}$ unchanged.

\subsubsection*{Size}

We use the notation of Theorem~\ref{thm:size}. With the modes of $\mathfrak g$ and $Y$ alone, $\mathcal W_w$ and $\mathcal R_w$ are too small: the ranks of $\mathcal W_2$ and $\mathcal R_2$ add up to $123+1951=2076-2$. The reason appears at weight three. There is a state
\begin{equation}
	\xi=y_{(1)}(y'_{(0)}y'')\in U_3\qquad\text{for certain }y,y',y''\in Y
	\label{eq:xi271}
\end{equation}
that does not lie in $\mathcal W_3$. It is missing because $y_{(1)}$ preserves the weight and is not one of the raising modes from which $\mathcal W_3$ is built. We therefore add $\xi$ to the generators, and we include its raising modes $\xi_{(n)}$, $n\le1$, in the definition of $\mathcal W_w$ and $\mathcal R_w$. The space $\mathcal D_w$ keeps its old meaning, without modes of $\xi$. Then
\begin{equation}
	\renewcommand{\arraystretch}{1.05}
	\begin{array}{lccccc}
		\toprule
		w&1&2&3&4&5\\\midrule
		\operatorname{rank}\mathcal W_w&10&123&938&5732&27984\\
		\operatorname{rank}\mathcal R_w&126&1953&16534&100898&501200\\\midrule
		\dim(V_\Lambda)_w&136&2076&17472&106630&529184\\\midrule
		\operatorname{rank}\mathcal D_w&&&687&5552&27984\\\bottomrule
	\end{array}
	\label{eq:ranks271}
\end{equation}
and in each column the first two numbers add up to the third. The last row says that $251$ further generators of weight three, among them $\xi$, and $180$ of weight four are sufficient, and none of weight five. We choose the generators of weight three, apart from $\xi$, as products $y_{(0)}y'$, and those of weight four as $y_{(0)}s$, where $s$ is a generator of weight three. So condition (b) of Lemma~\ref{lem:strong} holds with $X_0=\mathfrak g\cup Y\cup\{\xi\}$. Let $X$ be the set of all generators, including those in $\mathfrak g$ and $Y$, with definite charges under $\mathfrak t$.

The proof that $\mathcal N(X)=U$ differs from that of Theorem~\ref{thm:size} in two points. First, $L_1\xi\ne0$, so the adjoint of a mode of $\xi$ contains modes of $L_1\xi$ and $L_1^2\xi$ as well. This does no harm, because we check that these states, which have weights two and one, lie in $\mathcal W_2$ and $\mathfrak g$. Second, since $\xi\in X_0$, condition (a) of Lemma~\ref{lem:strong} concerns products of weight up to six. We proceed in two steps.

In the first step we treat the weights up to five. We check the following modulo five primes, all of which split completely in $K=\Q(\sqrt5,\sqrt{-3})$, in all four reductions for each: the preserving and lowering modes of $\mathfrak g$, $Y$ and $\xi$ map the spaces $\mathcal W_w$ with $w\le5$ into each other, where the modes $y_{(1)}$ and $\xi_{(2)}$, which also preserve the weight, are tested only for $w\le4$. As in the proof of Theorem~\ref{thm:size}, the products $(u,v)$ and $(u,\zeta v)$ with $u\in\mathcal R_w$, $v\in\mathcal W_{w'}$ then vanish in all reductions, where $\zeta$ is $x_{(0)}$ with $x\in\mathfrak g$, $y_{(1)}$ or a mode of $\xi$ that was tested. They are bounded by $10^{73.51}$, and the product of the primes is larger than $10^{93.31}$, so they are zero. With \eqref{eq:ranks271} it follows that $\mathcal W_w$ is the orthogonal complement of $\mathcal R_w$, that the ranks are the dimensions, and that all tested modes map the spaces $\mathcal W_w$ into each other exactly. For the lowering modes of $\mathfrak g$ and $Y$ this last statement holds because their adjoints are raising modes, which preserve the family $\mathcal R_w$.

The modes $y_{(1)}$ and $\xi_{(2)}$ on $\mathcal W_5$ were left out because they would make the bound too large. We obtain them from the others. Since $\mathcal W_5=\mathcal D_5$, this space is spanned by states $L_{-1}v$ and $b_{(-k)}v$ with $b\in\mathfrak g$ or $b\in Y$, $k\ge1$ and $v\in\mathcal W_w$, $w\le4$. By \eqref{eq:commutator},
\begin{equation}
	y_{(1)}\,b_{(-k)}v=b_{(-k)}\,y_{(1)}v+(y_{(0)}b)_{(1-k)}v+(y_{(1)}b)_{(-k)}v,\qquad y_{(1)}L_{-1}v=L_{-1}y_{(1)}v+y_{(0)}v .
	\label{eq:y1W5}
\end{equation}
In the first and the last two terms $y_{(1)}$ acts on $\mathcal W_w$ with $w\le4$, or only raising modes occur. If $b\in\mathfrak g$, then $y_{(0)}b=-b_{(0)}y\in Y$ and $y_{(1)}b=0$ by \eqref{eq:primary}. If $b\in Y$, then $(y_{(0)}b)_{(1-k)}$ is the commutator of the raising modes $y_{(0)}$ and $b_{(1-k)}$, and $y_{(1)}b$ lies in $\mathcal W_2$, whose modes are combinations of products of modes of $\mathfrak g$ and $Y$. So all terms lie in $\mathcal W_5$. For $\xi_{(2)}$ the same calculation applies. The states $\xi_{(0)}b$ and $\xi_{(1)}b$ that occur in it are again resolved into commutators,
\begin{equation}
	(\xi_{(0)}b)_{(n)}=[\xi_{(0)},b_{(n)}],\qquad(\xi_{(1)}b)_{(n)}=[\xi_{(1)},b_{(n)}]-[\xi_{(0)},b_{(n+1)}].
	\label{eq:xicomm}
\end{equation}
There is one exception, $b\in\mathfrak g$ and $k=1$, where $\xi_{(0)}v$ would have weight six. In this case we use that $\xi_{(1)}b$ lies in $\mathcal W_2$, whose modes are already covered, and that $\xi_{(0)}b$ lies in $\mathcal W_3$. So $\xi_{(0)}b$ is a combination of $\xi$ and states created by raising modes of $\mathfrak g$ and $Y$, and its mode $(1)$ is expanded with \eqref{eq:iterate}. Hence all preserving and lowering modes of $\mathfrak g$, $Y$ and $\xi$ preserve the family $\mathcal W_w$, $w\le5$, and as in the proof of Theorem~\ref{thm:size} the states of weight at most five in $\mathcal N(X)$ are exactly those in the $\mathcal W_w$.

The second step concerns weight six. In condition (a) of Lemma~\ref{lem:strong} the products $t_{(n)}s$ with $n\ge0$ have weight at most five, with one exception: $\xi_{(0)}s$, where $s$ is one of the $180$ generators of weight four. A computation of all states of weight six is not necessary. We characterize the ones that can occur by their images under lowering modes. For a charge $\gamma$ of $\mathfrak t$ let
\begin{equation}
	\mathcal K^\gamma=\bigl\{v\in(V_\Lambda)_6:\ v\text{ has charge }\gamma,\ x_{(1)}v\in\mathcal W_5\text{ and }y_{(2)}v\in\mathcal W_5\text{ for all }x\in\mathfrak g,\ y\in Y\bigr\}.
	\label{eq:K271}
\end{equation}
Let $\mathcal N_6^\gamma$ be the space of the states of weight six and charge $\gamma$ in $\mathcal N(X)$. We claim that $\xi_{(0)}s\in\mathcal K^\gamma$ and $\mathcal N_6^\gamma\subset\mathcal K^\gamma$, where $\gamma$ is the charge of $s$, which is also the charge of $\xi_{(0)}s$. Let $z_{(n)}$ be one of the modes $x_{(1)}$ and $y_{(2)}$. By \eqref{eq:commutator},
\begin{equation}
	z_{(n)}\,\xi_{(0)}s=\xi_{(0)}\,z_{(n)}s+\sum_{j\ge0}\binom nj(z_{(j)}\xi)_{(n-j)}s .
	\label{eq:zxi}
\end{equation}
In the first term $z_{(n)}s$ has weight three, and $\xi_{(0)}$ raises it to $\mathcal W_5$. The state $z_{(j)}\xi$ has weight at most four. If its weight is at most two, its modes are covered by the first step. If it is three, the state lies in $\mathcal W_3$ and is a combination of $\xi$ and states made with modes of $\mathfrak g$ and $Y$. Its modes then reduce to modes that act within weight at most five. If the weight is four, the term is $(y_{(0)}\xi)_{(2)}s=[y_{(0)},\xi_{(2)}]s$, which is in $\mathcal W_5$ because $\xi_{(2)}$ preserves $\mathcal W_5$. For the states $s'_{(-k)}v$ with $s'\in X$ and $k\ge1$ that span $\mathcal N_6^\gamma$ the argument is the same, with $s'$ in place of $\xi$. Here the only term in which a state of weight six could appear is $(y_{(0)}s')_{(1)}v$ for $k=1$, and we write $(y_{(0)}s')_{(1)}=[y_{(0)},s'_{(1)}]$. If $s'$ has weight two, three or four, then $v$ has weight four, three or two, and in both orders all states have weight at most five. If $s'\in\mathfrak g$, then $y_{(0)}s'\in Y$, and its mode $(1)$ preserves $\mathcal W_5$ by the first step.

It remains to compare dimensions. The $180$ states $\xi_{(0)}s$ have $127$ different charges. For each of these, $\dim\mathcal K^\gamma$ is at most the number of solutions of the linear conditions \eqref{eq:K271} modulo a prime, and $\dim\mathcal N_6^\gamma$ is at least the rank modulo the same prime. For one of the four reductions modulo $p=2097091$, which we call $\mathfrak p_0$ and also use in the rest of this subsection, the two numbers are equal in all $127$ cases. So $\mathcal N_6^\gamma=\mathcal K^\gamma$, and this space contains $\xi_{(0)}s$. By Lemma~\ref{lem:strong}, $U=\mathcal N(X)$. This proves part (a) of the theorem.

\subsubsection*{Finiteness and Rationality}

The proof of $C_2$-cofiniteness is a computation in $C$, so we first need the size of $C$. The states of charge $0$ in $U$ are the products of states of $C$ and states that the free bosons $\mathfrak t$ create from the vacuum. Counting them for $w\le5$ gives the dimension of the space $(C)_w$ of states of weight $w$ in $C$ for $w\le5$. For $w=6,7,8$ we bound this space from above by a space orthogonal to it. Let $P$ be the space of all states that modes of $C$ create from the six currents of $V_{\Gamma^\perp}$. Since $\dim(C)_1=0$, $P$ is orthogonal to $C$: in a product of a state of $C$ with $c_{(n)}x$, where $x$ is one of the six currents, we move the mode to the state of $C$, and obtain a state of weight one in $C$. In a unitary VOA $L_{-1}$ is injective on positive weights, and its image is orthogonal to the states annihilated by $L_1$. So $\dim P_w$ is at least $\dim P_{w-1}$ plus the rank of any set of states in $P_w$ that are annihilated by $L_1$. This gives
\begin{equation}
	\renewcommand{\arraystretch}{1.05}
	\begin{array}{lccccccccc}
		\toprule
		w&0&1&2&3&4&5&6&7&8\\\midrule
		\dim(C)_w&1&0&1&6&21&56&151&364&857\\\midrule
		\dim(V_{\Gamma^\perp})_w&&&&&&1060&2808&6928&16164\\
		\dim P_w\ge&&&&&&1004&2657&6564&15307\\\bottomrule
	\end{array}
	\label{eq:dimC271}
\end{equation}
where the last three dimensions of $C$ are upper bounds at first. They are attained, because the states created by modes of the states of weight $2$, $3$ and $4$ in $C$ have ranks $151$, $364$ and $857$ modulo $\mathfrak p_0$.

Now we apply Lemma~\ref{lem:charged} with $B=V_\Gamma$. There are $24$ cosets $a\ne0$ in $\Gamma^*/\Gamma$. Let $h_a$ be the lowest weight of $C_a$, so that the lowest weight in the summand $a$ of \eqref{eq:dec271} is $h_a+\frac12\nu_a$. The cosets form four families of six:
\begin{equation}
	(h_a,\nu_a)=\bigl(\tfrac65,\tfrac85\bigr),\quad\bigl(\tfrac85,\tfrac45\bigr),\quad\bigl(\tfrac95,\tfrac25\bigr),\quad\bigl(\tfrac{12}5,\tfrac65\bigr).
	\label{eq:families271}
\end{equation}
The lowest weights of the first three families are $h_a+\frac12\nu_a=2$, and that of the last one is $3$. For the first three families $C_a$ has a single state $\psi_a$ of weight $h_a$. We generate parts of $C_a$ and $C_{-a}$ from $\psi_a$ and $\psi_{-a}$ with modes of $C$, compute products $c_{(m)}c'$ with $m\le-1-\nu_a$, and obtain modulo $\mathfrak p_0$
\begin{equation}
	\renewcommand{\arraystretch}{1.05}
	\begin{array}{lccccccc}
		\toprule
		w&2&3&4&5&6&7&8\\\midrule
		\dim(C/C_2(C))_w\le&1&5&15&35&89&184&355\\
		\dim(C/I)_w\le&1&5&6&0&0&0&0\\\bottomrule
	\end{array}
	\label{eq:c2271}
\end{equation}
These are upper bounds for the true dimensions, because $\dim(C)_w$ is known exactly and the rank of a set of relations modulo $\mathfrak p_0$ is a lower bound for its true rank. The generators of $U$ have weight at most four and $C$ has no state of weight one, so $C/I$ is generated in the weights $2$, $3$ and $4$. It vanishes in the four successive weights $5$ to $8$, and hence in all higher ones. So $U$ is $C_2$-cofinite.

For rationality we use the criterion of Section~\ref{sec:ex-finite}. We have to show that $U$ splits off from every finitely generated module $E$ with a surjective map $\pi\colon E\to U$. Such modules have finitely many irreducible constituents, so it is enough to do this if the kernel $M$ of $\pi$ is irreducible \cite[Proposition~3.4]{DongJiaoXu:2026}. If the lowest weight $h_M$ is not an integer, the weights in $M$ and in $U$ differ modulo $1$, and $E$ is the direct sum of the corresponding parts. So we need to know which modules have integer lowest weight, and we first determine the possible lowest weights.

Let $M$ be irreducible, and let $T$ be its space of states of lowest weight. We apply Lemma~\ref{lem:quotient} to the lattice VOA $V_\Gamma$. The cosets of $\Gamma$ in $\Gamma^*$ contain $91$ vectors of minimal norm, and these are the possible charges. On $T^\gamma$ the zero mode of $\omega_C$ is the number $h_C=h_M-\frac12(\gamma,\gamma)$.

We select a charge $\gamma$ of maximal norm among the charges of $T$. Then \eqref{eq:charged271} holds whenever $\gamma-\alpha$ is not one of the $91$ vectors or has larger norm than $\gamma$. We also need that the $o(c)$ with $c\in C$ of weight at most four generate all zero modes of charge $0$ on $T^\gamma$. To see this, we use Lemma~\ref{lem:tops} and order the generators by their charge $\eta$, from left to right: first $(\eta,\gamma)<0$, then $\eta=0$, then $(\eta,\gamma)=0$ with $\eta\ne0$, and finally $(\eta,\gamma)>0$. In a product of total charge $0$ that contains a charged generator, the first generator to act has $\eta\ne0$ and $(\eta,\gamma)\ge0$. It leads to the charge $\gamma+\eta$ with norm $(\gamma,\gamma)+2(\eta,\gamma)+(\eta,\eta)>(\gamma,\gamma)$, so the product vanishes.

This is the assumption of Lemma~\ref{lem:quotient} for $s=3$. A computation modulo $\mathfrak p_0$ shows that all classes in $Q_\gamma$ are represented by states of weight at most three, and gives upper bounds for $\dim Q_\gamma$, which depend only on the norm of $\gamma$. The results are
\begin{equation}
	\renewcommand{\arraystretch}{1.25}
	\begin{array}{lccccc}
		\toprule
		(\gamma,\gamma)&0&\frac25&\frac45&\frac65&\frac85\\\midrule
		\text{number of }\gamma&1&6&18&24&42\\
		\dim Q_\gamma\le&3&1&1&3&1\\
		h_C&0,\frac14,\frac14&\frac15&\frac15&\frac3{20},\frac25,\frac25&\frac15\\
		h_M&0,\frac14,\frac14&\frac25&\frac35&\frac34,1,1&1\\\midrule
		\text{contained in}&U,\,V^{(0,1)}&-&-&V^{(1,0)},\,V^{(1,1)}&N\\\bottomrule
	\end{array}
	\label{eq:tops271}
\end{equation}
Here $V^{(0,1)}$, $V^{(1,0)}$ and $V^{(1,1)}$ are the three modules of $V_\Lambda$ besides $V_\Lambda$ itself, labeled by $\Lambda^*/\Lambda\cong\Z_2\times\Z_2$. Their lowest states form the representations $(\mathbf1,\mathbf2)$, $(\mathbf{56},\mathbf1)$ and $(\mathbf{56},\mathbf2)$ of $E_7\oplus A_1$. We now prove the values of $h_C$, which the computation gives only modulo $p$.

For the norms $0$, $\frac65$ and $\frac85$ we use the known modules in the last row. On their lowest states these are the largest norms of a charge, so the relations of $Q_\gamma$ hold there, and on the states of charge $\gamma$ the $o(c)$ with $c$ of weight at most three span a space of dimension $3$, $3$ and $1$. This equals the upper bound, so $Q_\gamma$ is isomorphic to the algebra of these operators. The modules are unitary, so this algebra is a direct sum of matrix algebras, and since its dimension is at most three, it is commutative. Every irreducible $T^\gamma$ is then one of the $3$, $3$ or $1$ one-dimensional representations of this algebra, all of which occur in the known modules. By Lemma~\ref{lem:tops}(a), $M$ is a constituent of one of these modules, and this gives the values in the table. Different $\gamma$ of the same norm can belong to different $M$.

For the norms $\frac25$ and $\frac45$ no module is known, and we solve the relations exactly. We take a coset $a$ with $(h_a,\nu_a)=(\frac65,\frac85)$ and normalize $\psi_a$ and $\psi_{-a}$ such that the states $\Psi_n=(\psi_a)_{(7/5-n)}\psi_{-a}$ of weight $n$ in $C$ begin with $\Psi_0=\id$. Then $\Psi_1=0$ and $\Psi_2=\frac35\omega_C$, because $\dim(C)_1=0$, $\dim(C)_2=1$ and $L_2\Psi_2=\frac65\id$, $L_2\omega_C=2\,\id$. We write
\begin{equation}
	\Psi_3=\Pi_3+\tfrac3{10}L_{-1}\omega_C,\qquad\Psi_4=\Pi_4+\tfrac12L_{-1}\Pi_3,
	\label{eq:Psi271}
\end{equation}
which defines $\Pi_3$ and $\Pi_4$. If $\psi_a$ and $\psi_{-a}$ are exchanged, $\Pi_3$ changes its sign and $\Pi_4$ does not. Let $x_3$ and $x_4$ be the eigenvalues of $o(\Pi_3)$ and $o(\Pi_4)$ on $T^\gamma$, which has dimension one because $\dim Q_\gamma\le1$. A zero mode satisfies $o(L_{-1}v)=-w\,o(v)$ for $v$ of weight $w$. For $\alpha\in\Gamma\pm a$ of norm $\frac85$, \eqref{eq:charged271} with $b=2+(\alpha,\gamma)$ becomes
\begin{equation}
	x_4\pm\bigl(b-\tfrac32\bigr)x_3+\tfrac3{10}\,b(b-3)\,h_C+\binom b4=0 .
	\label{eq:eps5}
\end{equation}
For every $\gamma$ of norm $\frac25$ or $\frac45$ there is a pair $\pm a$ such that the $\alpha$ for which $\gamma-\alpha$ is not a charge of $T$, by the criterion above, give three independent equations for the three unknowns $x_3$, $x_4$, $h_C$. In all $24$ cases the solution has $h_C=\frac15$, so that $h_M=\frac25$ or $h_M=\frac35$. This completes the table. In particular
\begin{equation}
	h_M\in\bigl\{0,\tfrac14,\tfrac25,\tfrac35,\tfrac34,1\bigr\},
	\label{eq:weights271}
\end{equation}
where $h_M=0$ only for $M=U$, exactly two irreducible modules have $h_M=\frac14$, and a module with $h_M=1$ is contained in $N$ or in $V^{(1,1)}$.

It remains to split off $U$ for $h_M=1$ and for $M=U$. Let $v_0\in E$ be a state that is annihilated by some power of $L_0$, with $\pi(v_0)=\id$. As shown in Section~\ref{sec:ex-finite}, $U$ splits off if $L_{-1}v_0=0$. So we have to show that $v_1=L_{-1}v_0$ vanishes. It is mapped to $L_{-1}\id=0$, so it is a state of weight one in $M$. Its charge under $\mathfrak t$ is $0$. Indeed, for $x\in\mathfrak t$ the state $x_{(0)}v_0$ is mapped to $0$, so it is a state of weight $0$ in $M$, which is zero or a multiple of the vacuum, and $x_{(0)}^2v_0=0$. Since $V_\Gamma$ is rational, $x_{(0)}$ is diagonalizable on $E$, and so $x_{(0)}v_0=0$. Thus $v_0=\id\otimes\bar v_0$ in the decomposition of $E$ under $V_\Gamma\otimes C$, and $v_1=\id\otimes L_{-1}\bar v_0$. For $M=U$ this state is zero, because $\dim(C)_1=0$, and we are done.

Now let $h_M=1$. Then $M$ has no state of weight $0$, so $o(a)v_0=0$ for all $a\in U$ of positive weight. We need relations like \eqref{eq:zhu} for the modes that raise the weight by one. Let $a$ and $a'$ be states of $U$, let $w$ be the weight of $a$, and write $o^+(a)=a_{(w-2)}$ for the mode that raises the weight by one. For a state $\Omega$ that is annihilated by all lowering modes and $n\ge2$,
\begin{equation}
	o^+\Bigl(\sum_{j\ge0}\binom{w-1}j\,a_{(j-n)}a'\Bigr)\Omega=-(-1)^n\,o^+(a')\,o(a)\,\Omega .
	\label{eq:raise271}
\end{equation}
This is the statement that the residues of $(1+z)^{w-1}z^{-n}\,a(1+z)\,a'(1)\,\Omega$, projected to the states one weight above $\Omega$, add up to zero. The left side is the residue at $z=0$, where the two fields approach each other. At $z=-1$ only the zero mode of $a$ contributes, which gives the right side, and at $z=\infty$ there is no residue because $n\ge2$. For $\Omega=v_0$ the right side vanishes. We apply this to $a=\e^\alpha\otimes u$ and $a'=\e^{-\alpha}\otimes u'$, where $\alpha$ and $u$ belong to a summand of \eqref{eq:dec271} and $u'$ to the dual one, and take the part $\id\otimes(\cdots)$. Here only the leading term of $\e^\alpha(z)\e^{-\alpha}(0)$ contributes, because $v_0$ has charge $0$ and the other terms create states outside $\id\otimes(\cdots)$. We find
\begin{equation}
	o^+(r)\,\bar v_0=0,\qquad r=\sum_{j\ge0}\binom{w_u+\frac12(\alpha,\alpha)-1}{j}\,u_{(j-n-(\alpha,\alpha))}u'\in C .
	\label{eq:r271}
\end{equation}
To obtain equations for $v_1$, let $c\in C$ have weight $w>0$. The commutator of $o(c)$ with $L_{-1}$ and $o(c)\bar v_0=0$ give $o(c)L_{-1}\bar v_0=(w-1)\,o^+(c)\bar v_0$. If $r=\sum_lr_l$ with $r_l$ of weight $l$, then $r_1=0$, and $o^+(\id)=0$. Hence
\begin{equation}
	\sum_{l\ge2}\frac1{l-1}\,o(r_l)\,v_1=0 .
	\label{eq:ext271}
\end{equation}
The possible $v_1$ are the states of weight one and charge $0$ in $N$, which form a space of dimension $6$, or in $V^{(1,1)}$, where the dimension is $4$. The equations \eqref{eq:ext271} for the states $r$ of weight at most six have rank $6$ and $4$ on these spaces modulo $\mathfrak p_0$, so their true rank is maximal and $v_1=0$. This proves part (b).

\subsubsection*{Modular Datum and Characters}

We apply Lemma~\ref{lem:quotient} once more to count the modules, now with the largest charge $\gamma$ of each $T$ in a lexicographic order. As explained after Lemma~\ref{lem:tops}, the $o(c)$ with $c\in C$ of weight at most four again generate all zero modes of charge $0$ on $T^\gamma$, and \eqref{eq:charged271} holds whenever $\gamma-\alpha$ is larger than $\gamma$ or not one of the $91$ vectors. Again all classes are represented by states of weight at most three. The quotients vanish for $86$ of the $91$ vectors, and for the other five, one of each norm, their dimensions are at most $3$, $1$, $2$, $3$ and $1$. So $U$ has at most $10$ irreducible modules.

As in Appendix~\ref{app:modules} all quantum dimensions are positive. So by Hypothesis~\ref{hyp:atlas} the modular datum of $U$ is one of the $343$ data of rank at most $10$ with positive quantum dimensions in the Anyon Atlas \cite{AnyonAtlas}. Exactly one of them has only phases $\e^{2\pi ih}$ with $h$ as in \eqref{eq:weights271} and has the phase $\e^{2\pi i/4}$ exactly twice. It is the modular datum of \cand{269}, with ten modules. Their lowest weights modulo $1$ are $0$ four times, $\frac14$ and $\frac34$ twice each, and $\frac25$ and $\frac35$ once. By \eqref{eq:weights271} the weights themselves are $0$, $1$, $1$, $1$, $\frac14$, $\frac14$, $\frac34$, $\frac34$, $\frac25$ and $\frac35$.

The characters are now determined. By the method of Appendix~\ref{app:errors}, the vectors of functions with this transformation law and at least these lowest weights form a space of dimension at most one, and they are fixed by the number $1$ of states of weight $0$ in the first component. The characters of $U$ and those of \cand{269} are both of this kind, so they agree. This proves the theorem.\qed

\noindent The proof also confirms the prediction of Section~\ref{sec:ex-where} that $V_\Lambda=U\oplus N$ with an irreducible module $N$. By \eqref{eq:tops271}, $N$ is a sum of modules of lowest weight $1$, and it has $136-10=126$ states of weight one. According to the characters the three modules with this lowest weight have $126$, $56$ and $56$ lowest states. Since $126$ is not a multiple of $56$, $N$ is the first of them.

\subsection{Details of the Construction of No.~298}\label{app:ex300}

\Cand{298} has $c=6$ and the same modular datum as \cand{297}, and its VOA $U$ lies in the same lattice VOA $A=A_{6,1}$. The currents of $U$ form the Lie algebra $G_2$ at level $2$, and there are eight more generators, the stress tensor $\omega$ of $A$ and seven states of weight three. Their weight makes the size of $U$ harder to determine, because products up to weight seven matter. Moreover, as for \cand{269}, no formula for the stress tensor as in \eqref{eq:positive} is known, so rationality needs its own proof. Here we compare $U$ with $A$, which is rational, by means of the modular transformation of characters.

\begin{thm}\label{thm:ex300}
The VOA $U$ has the following properties.
\begin{itemize}[itemsep=2pt,topsep=4pt]
	\item[(a)] It is unitary and strongly generated by finitely many states, and $\dim U_w=14$, $120$, $519$, $2130$, $7318$ for $w=1,\dots,5$. It is $C_2$-cofinite.
	\item[(b)] It is rational, and every irreducible module except $U$ has lowest weight at least $\frac1{11}$.
	\item[(c)] Under Hypothesis~\ref{hyp:atlas}, $U$ has the modular datum and the characters of \cand{298}.
\end{itemize}
\end{thm}

\noindent The proof of (b) uses the recent result of \cite{McRae:2026rigidity} that the modules of a $C_2$-cofinite VOA have duals. We also need a variant of a theorem of \cite{McRae:2021rat}, which we prove below.

We write $\mathfrak g=\mathfrak g_2\subset\mathfrak{sl}_7$ for the currents of $U$, where $\mathfrak g_2$ acts irreducibly on $\C^7$. Its irreducible representations are denoted by their dimensions. Let $\mathfrak g^\perp\cong\mathbf 7\oplus\mathbf{27}$ be the space of the other currents of $A$, and let $\omega_C$ be the stress tensor of $A$ minus that of the currents $\mathfrak g$. It is the stress tensor of the commutant $C$ of the currents in $U$ and has central charge $6-\frac{14}3=\frac43$. At level $2$ the affine VOA $G_{2,2}$ has four modules, whose lowest states form the representations
\begin{equation}
	\mathbf 1,\ \mathbf 7,\ \mathbf{14},\ \mathbf{27}\quad\text{with the lowest weights}\quad0,\ \tfrac13,\ \tfrac23,\ \tfrac79 .
	\label{eq:g2weights}
\end{equation}
The seven generators of weight three form a representation $Y\cong\mathbf 7$ of $\mathfrak g$ and satisfy the analogue of \eqref{eq:primary}, $x_{(n)}y=0$ for $x\in\mathfrak g$, $n\ge1$, and they are primary for $\omega_C$ with weight $3-\frac13=\frac83$. As described in Section~\ref{sec:ex-build}, $Y$ is unique up to complex conjugation. If $v_1$ and $v_2$ are the states of highest weight in the two copies of $\mathbf 7$ with these properties, in a suitable rational basis, the state of highest weight in $Y$ is
\begin{equation}
	y_{\mathbf 7}=\frac{885\pm336\sqrt{-11}}{4348}\;v_1+v_2 .
	\label{eq:y300}
\end{equation}
One verifies exactly that $u_{(3)}u'$ is a combination of $\omega_C$ and products and derivatives of currents in $\mathfrak g$, and that $u_{(4)}u'\in\mathfrak g$, for all $u,u'\in Y$. This is the condition from Section~\ref{sec:ex-build} that determines the number in \eqref{eq:y300}. The map $\phi'$ of Appendix~\ref{app:subalgebra}, with the same choice as for \cand{297}, preserves $\mathfrak g$, $\omega_C$ and $Y$. So $U$ is unitary and simple by Lemma~\ref{lem:exunitary}. Let $N$ be the orthogonal complement of $U$ in $A$, so that $A=U\oplus N$ as a module of $U$.

\subsubsection*{Size and Finiteness}

We define $\mathcal W_w$ and $\mathcal R_w$ as in Appendix~\ref{app:subalgebra}, with the raising modes of $\mathfrak g$, $\omega$ and $Y$. For $y\in Y$ these are the $y_{(n)}$ with $n\le1$. Two of them, $y_{(1)}$ and $y_{(0)}$, are not negative modes. The products $y_{(1)}y'$ have weight four and give nothing new, but the products $y_{(0)}y'$ of weight five do. The computation below shows that they contain a representation $Y'\cong\mathbf{14}$ of states in $U_5$ that is not created by negative modes of $\mathfrak g$, $\omega$ and $Y$. Let $X=\mathfrak g\cup\{\omega\}\cup Y\cup Y'$. We show that $X$ generates $U$ strongly, using Lemma~\ref{lem:strong} with $X_0=\mathfrak g\cup\{\omega\}\cup Y$. Condition (b) of the lemma holds because $Y'$ consists of combinations of products $y_{(0)}y'$. For condition (a), the products $t_{(n)}s$ with $s\in X_0$ have weight at most five. For $s\in Y'$ and $t\in\mathfrak g\cup\{\omega\}$ they also have weight at most five, except $\omega_{(0)}s=L_{-1}s=s_{(-2)}\id$, which lies in $\mathcal N(X)$. For $t=y\in Y$ the products $y_{(1)}s$ and $y_{(0)}s$ of weight six and seven remain.

The products of weight at most five are treated as in Theorem~\ref{thm:size}. The ranks modulo a prime are
\begin{equation}
	\renewcommand{\arraystretch}{1.05}
	\begin{array}{lcccccc}
		\toprule
		w&1&2&3&4&5&7,\ \text{charge }(1,1)\\\midrule
		\operatorname{rank}\mathcal W_w&14&120&519&2130&7318&992\\
		\operatorname{rank}\mathcal R_w&34&369&2323&10953&43202&6826\\\midrule
		\dim A_w&48&489&2842&13083&50520&7818\\\bottomrule
	\end{array}
	\label{eq:ranks300}
\end{equation}
The last column refers only to the states of weight seven whose charge under the Cartan subalgebra of $\mathfrak g$ is the highest weight $(1,1)$ of the representation $\mathbf{64}$. It will be needed for the part $\mathbf{64}$ in \eqref{eq:FG300}. The preserving and lowering modes map the spaces $\mathcal W_w$ into each other modulo eight primes. For the last column we follow the lowering modes from weight seven down to weight five; only $13$ charges at weight six occur on the way. The products $(u,v)$ and, for weights up to five, $(u,y_{(2)}v)$ with $u\in\mathcal R_w$, $v\in\mathcal W_w$ and $y\in Y$ are smaller than $10^{147.24}$, and the product of the primes is larger than $10^{149.31}$. So these products vanish. As in Theorem~\ref{thm:size}, the ranks are the exact dimensions, $\mathcal W_w$ and $\mathcal R_w$ are orthogonal complements, and the preserving and lowering modes map the spaces $\mathcal W_w$ with $w\le5$ into each other exactly. In all these cases we also compute the rank of the monomials in negative modes of $X$. They lie in $\mathcal W_w$, because by \eqref{eq:commutator} a negative mode of $y_{(0)}y'$ is a commutator of raising modes. Their rank is the same as that of $\mathcal W_w$, so $\mathcal W_w$ is contained in $\mathcal N(X)$, also in the last column. Hence all products of weight at most five lie in $\mathcal N(X)$.

For the products of weight six and seven we use the symmetry $\mathfrak g$. Consider the linear maps
\begin{equation}
	F(y\otimes s)=y_{(1)}s,\qquad G(y\otimes s)=y_{(0)}s,\qquad y\otimes s\in Y\otimes Y'\cong\mathbf 7\otimes\mathbf{14}=\mathbf 7\oplus\mathbf{27}\oplus\mathbf{64},
	\label{eq:FG300}
\end{equation}
where the values are taken modulo $\mathcal N(X)$. We have to show that both vanish. The idea is that $s$ is itself a combination of products of two states in $Y$. If we exchange $y$ with one of them, we obtain $F$ again, with its arguments permuted. Let $y_1,\dots,y_7$ be a basis of $Y$, let $\operatorname{pr}(y\otimes y')\in Y'$ be the part of $y_{(0)}y'$ in $Y'$, and write $s=\sum_{a,b}s_{ab}\,\operatorname{pr}(y_a\otimes y_b)$ where the matrix $(s_{ab})$ is antisymmetric and belongs to the part $\mathbf{14}$ of $\Lambda^2\mathbf 7=\mathbf 7\oplus\mathbf{14}$, which makes it unique. The permutation is the map
\begin{equation}
	\Psi(y\otimes s)=\sum_{a,b}s_{ab}\,y_b\otimes\operatorname{pr}(y_a\otimes y).
	\label{eq:recoupling}
\end{equation}

\begin{lem}\label{lem:recoupling}
$F\circ(1+\Psi)=0$. If $F=0$, then $G\circ(1-2\Psi)=0$.
\end{lem}
\noindent\emph{Proof.} We write $\equiv$ for equality modulo $\mathcal N(X)$. Three facts are used. First, $y_{(0)}y'\equiv\operatorname{pr}(y\otimes y')$, where the difference is a combination of monomials in negative modes of $X_0$. Second, a product $y_{(n)}u$ of weight at most seven, where $u$ is such a monomial, lies in $\mathcal N(X)$. This follows as in the proof of Lemma~\ref{lem:strong}: we move $y_{(n)}$ to the right, and all products of two generators that arise have weight at most five. If one of them has a part in $Y'$, the rest of the monomial has weight at most two and consists of currents and $\omega$, whose products with $Y'$ are known. Third, by \eqref{eq:commutator},
\begin{equation}
	[y_{(1)},(y_a)_{(0)}]=(y_{(0)}y_a)_{(1)}+(y_{(1)}y_a)_{(0)},\qquad[y_{(0)},(y_a)_{(0)}]=(y_{(0)}y_a)_{(0)} .
	\label{eq:threefacts}
\end{equation}
For $F$ we write $s\equiv\sum s_{ab}\,(y_a)_{(0)}y_b$ and obtain
\begin{equation*}
	y_{(1)}s\equiv\sum_{a,b}s_{ab}\bigl((y_a)_{(0)}\,y_{(1)}y_b+(y_{(1)}y_a)_{(0)}y_b+(y_{(0)}y_a)_{(1)}y_b\bigr).
\end{equation*}
The states $y_{(1)}y_b$ and $y_{(1)}y_a$ have weight four and are monomials in negative modes of $X_0$, so the first two terms vanish modulo $\mathcal N(X)$ by the second fact, after exchanging the factors in the second term. This exchange uses
\begin{equation}
	u_{(n)}v=\sum_{i\ge0}\frac{(-1)^{n+i+1}}{i!}L_{-1}^i\,v_{(n+i)}u .
	\label{eq:skew}
\end{equation}
In the third term, \eqref{eq:skew} gives $(y_{(0)}y_a)_{(1)}y_b\equiv (y_b)_{(1)}(y_{(0)}y_a)\equiv (y_b)_{(1)}\operatorname{pr}(y\otimes y_a)$ up to derivatives of states of weight five, which are known. Since $\operatorname{pr}$ is antisymmetric, the result is $F(y\otimes s)\equiv-F(\Psi(y\otimes s))$. If $F=0$, the same calculation for $G$ gives two terms, $(y_a)_{(0)}\,y_{(0)}y_b$ and $(y_{(0)}y_a)_{(0)}y_b\equiv-(y_b)_{(0)}(y_{(0)}y_a)$. Both are equal to $G(\Psi(y\otimes s))$, because $s_{ab}$ and $\operatorname{pr}$ are antisymmetric. So $G\equiv2\,G\circ\Psi$.\qed

\noindent Since $\Psi$ commutes with $\mathfrak g$, it is a number on each part of $\mathbf 7\otimes\mathbf{14}$, and an exact calculation gives
\begin{equation}
	\Psi=0\ \text{on }\mathbf 7,\qquad\Psi=-\tfrac23\ \text{on }\mathbf{27},\qquad\Psi=\tfrac12\ \text{on }\mathbf{64}.
	\label{eq:recouplingvalues}
\end{equation}
So $1+\Psi$ is invertible and $F=0$. Then $G=0$ on $\mathbf 7$ and $\mathbf{27}$, where $1-2\Psi$ is not zero. On $\mathbf{64}$ the lemma says nothing. But $G$ commutes with $\mathfrak g$, so it is enough to consider the state of highest weight in $\mathbf{64}$. Its image has weight seven and charge $(1,1)$, and lies in $\mathcal N(X)$ by the last column of \eqref{eq:ranks300}. So $G=0$ and $U=\mathcal N(X)$, and the dimensions of $U_w$ for $w\le5$ are those of $\mathcal W_w$.

For $C_2$-cofiniteness we apply Lemma~\ref{lem:charged} with $B=G_{2,2}$. Among the generators in $X$, only $\omega$ has a part in $\id\otimes C$, namely $\omega_C$, since $\mathfrak g$, $Y$ and $Y'$ contain no states that are invariant under $\mathfrak g$. So $C/I$ is generated by the class of $\omega_C$, and it is enough that some power of $\omega_C$ lies in $I$. Up to weight six the commutant $C$ contains only the states that the modes $L^C_n$ of $\omega_C$ create from the vacuum. This follows from an upper bound. At weight six and charge $0$ the ranks of $\mathcal W_6$ and $\mathcal R_6$ modulo a prime are $1236$ and $8188$. They add up to the number $9424$ of all such states in $A$. Since $\mathcal R_6$ is orthogonal to $U$, the states of charge $0$ in $U_6$ form a space of dimension $1236$. Modulo a prime the subspace that is annihilated by $x_{(0)}$ and $x_{(1)}$ for all $x\in\mathfrak g$ has only dimension $4$. For $w=2,\dots,5$ the same calculation gives $1,1,2,2$. These are the numbers of states $L^C_{-n_1}\cdots L^C_{-n_r}\id$ with $n_i\ge2$.

The generators in $Y$ have the form $y=v\otimes\zeta$, where $v$ is a lowest state of the module $\mathbf 7$ of $G_{2,2}$ and $\zeta\in C_{\mathbf 7}$ is primary of weight $\frac83$. Since $\nu_{\mathbf 7}=\frac23$, the product $\zeta_{(-5/3)}\zeta$ lies in $I$. Its weight is $\frac{16}3+\frac53-1=6$, so it is a combination of the four states above. The Virasoro algebra determines the coefficients, and
\begin{equation}
	\zeta_{(-5/3)}\zeta=(\zeta,\zeta)\Bigl(\tfrac{55}{87}\,(L^C_{-2})^3-\tfrac{15}{29}\,L^C_{-4}L^C_{-2}+\tfrac{25}{29}\,(L^C_{-3})^2-\tfrac{30}{29}\,L^C_{-6}\Bigr)\id .
	\label{eq:zeta300}
\end{equation}
All terms but the first lie in $C_2(C)$, and $(\zeta,\zeta)\ne0$ because the bilinear form on $Y$ is non-degenerate. So $[\omega_C]^3=0$ in $C/I$, which is spanned by $1$, $[\omega_C]$ and $[\omega_C]^2$. Hence $U$ is $C_2$-cofinite, and part (a) is proved.

\subsubsection*{Rationality and Lowest Weights}

Let $M$ be a module of $U$. A submodule of $M$ splits off if we can project $M$ to it. For the rational VOA $A$ such projections exist, and one may try to transfer them to $U$ with the projection $A\to U$. This works if the quantum dimension of $A$ is not zero, much as averaging over a finite group works if the order of the group is not zero. The precise statement is \cite[Theorem~1.2]{McRae:2021ext}: $U$ is rational if there is a map of $U$-modules $A\to U$ that is the identity on $U$, if the modules of $U$ have duals, and if $d_A\ne0$. Here $d_A$ is the quantum dimension defined by the duals, which can vanish for a VOA that is not rational. The first condition holds because $A=U\oplus N$. The second is \cite[Theorem~1.3]{McRae:2026rigidity}, since $U$ is simple, unitary and $C_2$-cofinite. We have to prove the third.

If $U$ were known to be rational, $d_A$ could be read off from the growth of characters, because $\chi_{A\boxtimes A}(i/t)/\chi_A(i/t)$ tends to $d_A$ for $t\to\infty$. Without rationality we do not know how the character of $U$ transforms, but we know this for $A$. Let $V^{(g)}$, $g\in\Z_7$, be the modules of $A$, with $V^{(0)}=A$. Then
\begin{equation}
	\chi_A(v;-1/\tau)=\frac1{\sqrt7}\sum_{g\in\Z_7}\chi_{V^{(g)}}(v;\tau).
	\label{eq:chiA}
\end{equation}
Here $\chi_M(v;\tau)=\tr_M o(v)\,q^{L_0-c/24}$, and $v\in U$ is replaced on the left side by its image under the change of coordinates $\tau\mapsto-1/\tau$ \cite{Zhu:1996}. We need the insertion of $v$ to distinguish modules with equal characters. For $v=\id$ we recover the characters. To pass from $A$ to $A\boxtimes A$ we use the following statement, in which $\mathsf h_{W,M}$ is the map $M\to M$ obtained by moving $W$ once around $M$. More precisely, we create a pair of $W$ and its dual $W'$ with the \emph{coevaluation} $U\to W\boxtimes W'$, move $W$ around $M$, and annihilate the pair with the \emph{evaluation} $W'\boxtimes W\to U$. Applied one after the other to neighboring factors, these two maps give the identity on $W$, which is what it means that $W'$ is dual to $W$. If $M$ is irreducible, $\mathsf h_{W,M}$ is a number. If $M=U$, it is $d_W$.

\begin{lem}\label{lem:mcrae}
Let $W$ and $M$ be modules of $U$, and suppose that $\chi_M(v;-1/\tau)=\sum_is_i\,\chi_{M_i}(v;\tau)$ for finitely many modules $M_i$ and numbers $s_i$ that do not depend on $v\in U$. Then
\begin{equation}
	\chi_{W\boxtimes M}(v;-1/\tau)=\sum_is_i\,\tr_{M_i}\bigl(\mathsf h_{W,M_i}\,o(v)\,q^{L_0-c/24}\bigr).
	\label{eq:mcrae}
\end{equation}
\end{lem}
\noindent\emph{Proof.} For $M=U$ this is \cite[Theorem~5.2]{McRae:2021rat}, and for an extension $M=A$ of $U$ the same formula is stated in \cite[Remark~5.21]{McRae:2021rat} in the setting of cyclic orbifolds. We go through the proof of the theorem and check that it applies to every $M$. For $w\in W$ and $w'$ in the dual $W'$ consider
\begin{equation*}
	Z(w',w;z,\tau)=\tr_M\bigl(w'(\e^{2\pi iz})\,w(1)\,q^{L_0-c/24}\bigr),
\end{equation*}
where the field $w(1)$ maps $M$ to $W\boxtimes M$, and $w'$ maps this back to $M$ by means of the evaluation. The function is computed at $-1/\tau$ in two ways.

First, the trace is cyclic, so we may take it over the intermediate states between $w$ and $w'$, which lie in $W\boxtimes M$. If the two fields are then combined into one, the result is the trace over $W\boxtimes M$ of the field of a product $w\cdot w'\in W\boxtimes W'$. This is \cite[Proposition~4.9]{McRae:2021rat}, which is proved for a trace over an arbitrary module. Second, we combine the two fields before we transform. This expresses $Z$ by traces of states of $U$ over $M$, to which the assumption applies, and we obtain a sum over the $M_i$ with coefficients $s_i$. In each term $w$ and $w'$ now act on $M_i$. This is \cite[Lemma~5.1 and Proposition~4.7]{McRae:2021rat}, again valid for arbitrary $M$. In this second expression $w'$ stands before $w$. Restoring the order moves $W$ once around $M_i$. A factor $\e^{-zL_{-1}}$ that appears in this step does not contribute, because the trace of the field of a derivative is the trace of a commutator with $L_0$.

Both expressions are series in $z$ and $\log z$ whose coefficients are linear in the products $w\cdot w'$, and these span $W\boxtimes W'$. The coefficients agree \cite[Section~5]{McRae:2021rat}. So we may replace $w\cdot w'$ by the image of $v$ under the coevaluation. By the defining property of duals the first expression becomes the trace of $o(v)$ over $W\boxtimes M$, and the second contains the map $\mathsf h_{W,M_i}$ by its definition. In \cite{McRae:2021rat} the trace over $W\boxtimes U$ is identified with that over $W$ before this last step. This is the only place where $M=U$ is used, and we omit it.\qed

\noindent We apply the lemma to $W=M=A$ with \eqref{eq:chiA}, and set $v=\id$. Each $V^{(g)}$ is built from finitely many irreducible modules $M$ of $U$, and $\mathsf h_{A,M}$ is a number on each of them. Among them only $U$ itself, which occurs once in $V^{(0)}$, has lowest weight $0$. All others have lowest weight at least $\frac37$, which is larger than $\frac c{24}=\frac14$. So for $t\to\infty$
\begin{equation}
	\chi_{A\boxtimes A}(i/t)=\frac{d_A}{\sqrt7}\,\e^{\pi t/2}+O(1),\qquad\chi_{A\boxtimes A}(i/t)\ge\chi_A(i/t)\ge\frac1{\sqrt7}\,\e^{\pi t/2},
	\label{eq:dA1}
\end{equation}
where the first inequality holds because $A\boxtimes A$ contains $A\boxtimes U=A$. Hence $d_A\ge1$, and $U$ is rational.

We turn to the lowest weights. From now on $M$ denotes an irreducible module of $U$. By Lemma~\ref{lem:energy} with $B=G_{2,2}$, neither $h_M$ nor any eigenvalue of the zero mode $L_0^C$ of $\omega_C$ on $M$ is negative.

\begin{lem}\label{lem:gap300}
If $\mathfrak g$ acts non-trivially on the states of lowest weight in $M$, then $h_M\ge\frac13$. If it acts trivially, then $h_M\in\{0,\frac1{11},\frac25\}$. The case $h_M=0$ occurs only for $M=U$.
\end{lem}
\noindent\emph{Proof.} The weight is the sum of the weight for $G_{2,2}$ and the eigenvalue of $L_0^C\ge0$. States on which $\mathfrak g$ acts non-trivially have weight at least $\frac13$ for $G_{2,2}$, by \eqref{eq:g2weights}. Now let $\mathfrak g$ act trivially on the space $T$ of the states of lowest weight. With the first equation in \eqref{eq:zhu}, products of $o(\omega)=h_M$ are zero modes of states of $U$. So there is a state $v\in U$, made from $\omega$ alone, with
\begin{equation}
	o(v)=h_M\bigl(h_M-\tfrac1{11}\bigr)\bigl(h_M-\tfrac25\bigr)\ \text{ on }T .
	\label{eq:cubic300}
\end{equation}
We find $36$ states $r_1,\dots,r_{36}$ of $U$ of weight at most six whose zero modes vanish on $T$ and coefficients $c_i$ in $K=\Q(\sqrt{-11})$ such that $v-\sum_ic_ir_i$ is a sum of states $x_{(0)}u$ with $x\in\mathfrak g$. The $r_i$ are $18$ states from the second equation in \eqref{eq:zhu} and $18$ states from the first, in which one of the two factors is a current or has non-zero charge and therefore vanishes on $T$. The zero mode of $x_{(0)}u$ is the commutator of $o(x)=0$ with $o(u)$. So $o(v)=0$. This identity is verified exactly.

Let $h_M=0$. We consider the linear functions on the space of the states of weight at most six and charge $0$ in $U$ that obey all relations \eqref{eq:zhu} for a trivial action of $\mathfrak g$ and $h_M=0$. Modulo a prime they form a space of dimension one, so the true dimension is at most one. For $u\in T$ and a linear function $\lambda$ on $T$, $a\mapsto\lambda(o(a)u)$ is such a function, and so is the expectation value in the vacuum. So every $o(a)$ acts on $T$ as on the vacuum. This holds in particular for the generators of charge $0$, whose weights are at most five, and the charged ones act by zero in both cases. Hence $T$ and $\C\id$ are isomorphic under the zero modes, and $M\cong U$.\qed

\noindent This proves part (b). By the argument at the beginning of Appendix~\ref{app:modules} all quantum dimensions $d_M$ are positive and at least $1$.

\subsubsection*{Modular Datum and Characters}

The modular datum will follow from the structure of $A=U\oplus N$, once we know that $N$ and the modules $V^{(g)}$ with $g\ne0$ are irreducible for $U$. To prove irreducibility we search for a second constituent, and to make the search finite we need an upper bound for the lowest weights. We obtain it from a bound for the number of modules, which in turn follows from a bound for $d_A$.

The bound for $d_A$ is that of Lemma~\ref{lem:dAbound}. This lemma does not require that $N$ is irreducible, and by Lemma~\ref{lem:gap300} we can take $h_{\min}=\frac1{11}$. For a suitable polynomial $f$ of degree $6$, the known values $\dim U_w$ for $w\le5$ and the lower bound $\dim U_6\ge23412$, which is the rank of $\mathcal W_6$ modulo a prime, give
\begin{equation}
	0\le-0.21923+\frac{2.26637}{d_A},\qquad\text{so}\quad d_A\le10.34 .
	\label{eq:dA1034}
\end{equation}
As in Appendix~\ref{app:modules}, the numbers have rigorous error bounds, and for $w\ge7$ only $0\le\dim U_w\le\dim A_w$ is used.

Since $\sum_Md_M^2=7d_A^2$ and all $d_M\ge1$, $U$ has at most $7d_A^2<749$ irreducible modules. Let $r\le748$ be the dimension of the space spanned by their characters. It has a basis with $r$ different leading powers of $q$, and among these are all numbers $h_M-\frac14$. The determinant of the matrix of the derivatives of order $0,\dots,r-1$ of the basis is a modular form of weight $r(r-1)$ up to a phase, and it has no poles for finite $\tau$. So the sum of the leading powers is at most $\frac{r(r-1)}{12}$ \cite{MathurMukhiSen:1988}, and since no $h_M$ is negative,
\begin{equation}
	h_M\le\frac{748\cdot747}{12}+\frac{748}4=46750 .
	\label{eq:hmax300}
\end{equation}

\begin{lem}\label{lem:one300}
If $V^{(1)}$ is irreducible for $U$, then so are $N$ and all $V^{(g)}$ with $g\ne0$, and $V^{(g)}\cong V^{(-g)}$ as modules of $U$.
\end{lem}
\noindent\emph{Proof.} Let $R$ be the matrix with the entries $R_{Mg}$, the number of times that $M$ occurs in $V^{(g)}$. The functions $\chi_{V^{(g)}}(v;\tau)$ are combinations of the $\chi_M(v;\tau)$, which are linearly independent as functions of $v$ and $\tau$. These transform with unitary matrices. So $R$ intertwines the matrices by which the characters of $A$ and of $U$ transform under $\tau\mapsto-1/\tau$ and $\tau\mapsto\tau+1$, and the $7\times7$ matrix $R^{\mathsf T}R$ commutes with the two matrices of $A$. The space $\C^7$ is the sum of the even vectors, with $v_g=v_{-g}$, and the odd ones. Both are irreducible under these matrices: the weights $0,\frac37,\frac57,\frac67$ are different modulo $1$, so an invariant subspace is spanned by some of the sums, or differences, of the basis vectors for $g$ and $-g$, and the matrix $S$ of $A$ has no zero entries between them. Hence $R^{\mathsf T}R$ is a number $s_+$ on even vectors and $s_-\ge0$ on odd vectors. For $g\ne0$ its entries give
\begin{equation}
	\sum_MR_{Mg}^2=\tfrac12(s_++s_-),\qquad\sum_MR_{Mg}R_{M,-g}=\tfrac12(s_+-s_-),\qquad\sum_MR_{M0}^2=s_+ .
	\label{eq:RR300}
\end{equation}
If $V^{(1)}$ is irreducible, $s_++s_-=2$. Since $A=U\oplus N$ with $N\ne0$, $s_+\ge2$. So $s_+=2$ and $s_-=0$, which gives all statements.\qed

\noindent It remains to show that $V^{(1)}$ is irreducible. Its states of lowest weight $\frac37$ form the irreducible representation $\mathbf 7$ of $\mathfrak g$, so they belong to one constituent. Suppose that there is another one, $P$. By \eqref{eq:hmax300} its lowest weight is $h=\frac37+n$ with $1\le n\le46750$. We exclude all these values with \eqref{eq:zhu}. Let $P_0$ be the space of states of lowest weight in $P$. By \eqref{eq:g2weights} it is a sum of representations $\mathbf 1$, $\mathbf 7$, $\mathbf{14}$ and $\mathbf{27}$. Let $\sigma$ be the largest one that occurs, and $\gamma$ its highest weight.

\begin{lem}\label{lem:shape300}
The space $P_0^\gamma$ of the states of charge $\gamma$ has dimension one. If $\sigma=\mathbf 7$, then $P_0\cong\mathbf 7$ or $P_0\cong\mathbf 1\oplus\mathbf 7$.
\end{lem}
\noindent\emph{Proof.} By Lemma~\ref{lem:tops} and the remark after it, $P_0^\gamma$ is irreducible under the zero modes of the generators of charge $0$. The currents and $\omega$ act as numbers. One state in $Y$ and two in $Y'$ have charge $0$. By the Wigner--Eckart theorem the first gives one operator $O_1$ on $P_0^\gamma$, and the other two give multiples of one operator $O_2$, because every map $\mathbf{14}\otimes\sigma\to\sigma$ that commutes with $\mathfrak g$ is a multiple of a single one. The commutator of $O_1$ and $O_2$ is the zero mode of a state of weight at most seven. So it is a combination of products of generators of total weight at most seven, and
\begin{equation}
	[O_1,O_2]=a_0+a_1O_1+a_2O_1^2+a_3O_2
	\label{eq:AB300}
\end{equation}
with numbers $a_i$. If $a_3\ne0$, choose an eigenvector $v$ of $O_1$ with an eigenvalue $\lambda$ such that $\lambda+a_3$ is not an eigenvalue. By \eqref{eq:AB300}, $O_1-\lambda-a_3$ maps $O_2\,v$ to a multiple of $v$, so $O_2\,v$ is itself a multiple of $v$, and $v$ spans an invariant subspace. If $a_3=0$, the commutator $O_3=[O_1,O_2]$ is a polynomial in $O_1$. It commutes with $O_1$, so it is nilpotent, and $[O_3,O_2]$ is a polynomial in $O_1$ times $O_3$. So the kernel of $O_3$ is invariant under $O_1$ and $O_2$. It is not zero, so it is everything, and $O_1$ and $O_2$ commute. In both cases the dimension is one.

If $\sigma=\mathbf 7$, then $\mathbf 7$ occurs once in $P_0$. The zero modes of $Y'$ vanish on every state that is invariant under $\mathfrak g$, because $\mathbf{14}$ does not occur in $P_0$. An invariant state that is also annihilated by the zero modes of $Y$ would span an invariant subspace of $P_0$, so there is none. Hence the zero modes of $Y$ map the invariant states injectively to the multiplicity space of $\mathbf 7$, and $\mathbf 1$ occurs at most once.\qed

\noindent So there are five cases: $\sigma=\mathbf 1$, $\sigma=\mathbf{14}$, $P_0\cong\mathbf 7$, $P_0\cong\mathbf 1\oplus\mathbf 7$ and $\sigma=\mathbf{27}$. In each case the relations \eqref{eq:zhu} for states of small weight become polynomial equations for $h$ and a few further unknowns. The further unknowns are the numbers by which zero modes act on $P_0^\gamma$, or the coefficients of the maps between the representations in $P_0$. If the smaller representations have unknown multiplicities, only products of such maps that begin and end at $\sigma$ occur, and these are numbers. We eliminate all unknowns except $h$ with Gr\"obner bases. This is only possible modulo a prime. With $p=2097143$ we find for each case a polynomial $E(h)$ modulo $p$ that vanishes on all solutions, of degree $3$, $3$, $6$, $6$ and $30$.

This does not yet prove anything about $P$, because solutions over $\C$ may have $p$ in their denominators. The following lemma avoids this difficulty by reducing the module instead of a solution.

\begin{lem}\label{lem:transfer300}
If $P$ exists, then $E(h)=0$ modulo $p$ in one of the five cases.
\end{lem}
\noindent\emph{Proof.} Let $\mathcal O$ be the ring of those numbers in a finite extension of $K$ that have no denominator divisible by a chosen prime ideal above $p$. The combinations of the basis states of $V^{(1)}$ with coefficients in $\mathcal O$ are preserved by the modes of the generators of $U$. The basis states contain no denominators, and the fields of a lattice VOA have the denominators $k!$ only with $k$ at most the weight, which is smaller than $p$ by \eqref{eq:hmax300}. We may choose the extension such that $P_0$, up to isomorphism, is a subspace of $V^{(1)}$ defined over it. The combinations in $P_0$ with coefficients in $\mathcal O$ then form a lattice $\mathcal L$ of full rank that the zero modes of the generators preserve. We reduce $\mathcal L$ modulo the prime ideal. The relations used for the equations are valid modulo $p$ as well, so the reduced zero modes on this finite-dimensional space satisfy them with $h$ replaced by its residue.

We also have to know that the space has the shape assumed in the equations, that is, that the representations of $\mathfrak g$ in $P_0$ and the maps between them reduce as expected. For small $p$ this can fail, but not here. The highest weights that occur in $P_0$ and in its products with $\mathbf 7$ and $\mathbf{14}$ satisfy $\langle\mu+\varrho,\beta^\vee\rangle\le13<p$ for all positive roots $\beta$, where $\varrho$ is half the sum of the positive roots. By the linkage principle \cite[Part~II, Chapter~6]{Jantzen:2003} the representations with these highest weights stay irreducible modulo $p$, and all extensions between them split. So $\mathcal L$ modulo the prime ideal decomposes in the same way as $P_0$, and the spaces of maps between these representations have the same dimensions as over $\C$. The matrix elements of the reduced zero modes are therefore a solution of the equations modulo $p$.\qed

\noindent None of the five polynomials vanishes modulo $p$ at any of the $46750$ values $\frac37+n$. So $P$ does not exist, $V^{(1)}$ is irreducible, and by Lemma~\ref{lem:one300} so are $N$ and all $V^{(g)}$. The Gr\"obner bases are computed by a computer algebra system, without an independent certificate.

The rest of the argument is that of Appendix~\ref{app:modules}. The module $N$ is not a simple current, because $U$ has fewer than $21$ currents. The lowest weights of the $V^{(g)}$ are those of \No~\nr{297}. So Theorem~\ref{thm:nearN} applies with $n=7$, and by \eqref{eq:dA1034} $k=1$. Hence $U$ has at most ten irreducible modules, and $\sum_Md_M^2=7d_A^2$ has the same value as for \cand{297}. With Hypothesis~\ref{hyp:atlas} $U$ has the same modular datum, which is also that of \cand{298}. As in Section~\ref{sec:ex-modules}, the characters are fixed by the number $\ell$ of states of weight $\frac1{11}$, and $\dim U_1=3+11\,\ell$. Now $\dim U_1=14$, so $\ell=1$, and the characters are those of \cand{298}. This proves the theorem.\qed

\begingroup
\subsection{Unitarity of the irreducible modules}\label{app:moduleunitarity}

Let $U\subset A=V_\Lambda$ be one of the conformal inclusions constructed above. By Lemma~\ref{lem:exunitary}, every irreducible $U$-module that occurs in a lattice module inherits a positive-definite invariant Hermitian form. We explain how fusion gives such a form on the remaining modules. We use the same PCT operator on $U$ throughout. The argument establishes unitarity of the modules and makes no assertion about positivity of the forms on spaces of intertwining operators.

\paragraph{Positivity under fusion.}
\leavevmode{Our argument follows the proof of Arhancet's Corollary~5.5~\cite{Arhancet:HaagerupNetsII}. We use only Proposition~5.2 of that paper, which does not assume anything about the Haagerup center.} Suppose $U$ is simple, regular and unitary, with bounded localized vertex operators. If $M$ and $N$ are ordinary unitary $U$-modules and $N$ integrates to a representation $\pi^N$ of the conformal net in Tener's sense \cite{Tener:FieldsObservables}, then $M\boxtimes_U N$ admits a positive-definite invariant Hermitian form. Its restriction to any irreducible summand is again positive definite and invariant. Only the second factor needs to integrate~{\cite[Remark~5.3]{Arhancet:HaagerupNetsII}}. Thus we may iterate the argument, appending one integrating module on the right at each step.

In our applications simplicity and unitarity of $U$ follow from the lattice construction, and rationality and $C_2$-cofiniteness give regularity \cite{AbeBuhlDong:2004}. To check the analytic hypotheses we embed $U$ as a unitary subalgebra of a simple unitary VOA $H$ with bounded localized vertex operators. {By Tener's Proposition~4.16 and Theorem~5.6~\cite{Tener:FieldsObservables},} $U$ inherits this property and every $U$-submodule of the vacuum representation of $H$ preserved by $L_0^H$ integrates. The inclusion in $H$ need not preserve the stress tensor. We use level-one WZW models and their tensor products for $H$~{\cite[Section~4.4 and Theorem~7.4]{Tener:FieldsObservables}}. The character $\epsilon$ of Appendix~\ref{app:subalgebra} extends to any ambient lattice used below. Indeed, extend $\log\epsilon$ linearly from $\Lambda$ to its real span and by zero on the orthogonal complement, then exponentiate. Transporting the standard form by the resulting lattice automorphism gives the prescribed form on $A$.

\paragraph{A single fusion product.}
For \Nos~\nr{297}, \nr{298}, \nr{399} and~\nr{401}, write $A=U\oplus N$ as in Theorem~\ref{thm:nearN}. For the first two we take $H=A=V_{A_6}$. For the last two the subgroup of order three in $\Lambda^*/\Lambda\cong\Z_9$ is isotropic by the weights in Appendix~\ref{app:modules}. Its even overlattice has determinant $9/3^2=1$ and rank eight, so we take $H=V_{E_8}$. In each case $N\subset H$ integrates, and $N\boxtimes_U N$ is unitary.

Write $R$ for restriction from $A$ to $U$. Restricting the first equation of \eqref{eq:induced} and canceling $N$ gives
\[
 N\oplus(N\boxtimes_U N)\cong U\oplus N\oplus kR(\rho),
 \qquad N\boxtimes_U N\cong U\oplus kR(\rho).
\]
If $M$ occurs in no lattice module, Frobenius reciprocity and \eqref{eq:induced} give
\[
 \dim\Hom_U(M,N\boxtimes_U N)
 = k\dim\Hom_A(A\boxtimes_U M,\rho)=k n_M>0.
\]
This proves unitarity before we determine $k$ or identify the modular datum.

For \No~\nr{333} we take $H=A=V_{A_5}$. The calculation leading to \eqref{eq:r335} gives $k_1=k_2=1$. The same cancellation now gives
\[
 N\boxtimes_U N\cong U\oplus R(\rho_1)\oplus R(\rho_2).
\]
Each remaining $M_j$ occurs with multiplicity $m_{j1}+m_{j2}>0$, since $A\boxtimes_U M_j$ is non-zero and contains only $\rho_1$ and $\rho_2$. This settles all five cases without Hypothesis~\ref{hyp:atlas}.

\paragraph{Generation by restriction.}
For \Nos~\nr{163} and~\nr{269} we use the following criterion. It avoids computing individual fusion products.
\begin{prop}\label{prop:restrictiongeneration}
Let $U\subset A$ be a conformal inclusion of strongly rational VOAs with positive quantum dimensions. Suppose $A=U\oplus N$ as a $U$-module, where $N$ is irreducible and is not a simple current. Then the irreducible constituents of the restrictions of all irreducible $A$-modules generate $\operatorname{Rep}(U)$ under fusion and taking direct summands.
\end{prop}
\noindent\emph{Proof.}
Let $B_{ig}=\dim\Hom_U(M_i,R(A_g))$, with $A_0=A$, and let $\mathcal K$ be the fusion subcategory generated by the constituents. They are closed under duality because restriction preserves contragredients. The normalized modular matrices satisfy $S^U B=B S^A$ by \cite[Theorem~4.5]{KirillovOstrik:2002}. This identity holds even when characters coincide.

If a simple object $X$ centralizes $\mathcal K$, its double braiding with every constituent is the identity. Taking the categorical trace gives $S^U_{Xi}=d_X S^U_{0i}$ whenever some $B_{ig}\ne0$. Hence
\[
 (BS^A)_{Xg}=(S^UB)_{Xg}=d_X(S^UB)_{0g}=d_X(BS^A)_{0g}.
\]
Inverting $S^A$ yields $B_{X0}=d_X B_{00}=d_X$. The vacuum column has just two non-zero entries, both one. Since $d_X>0$ and $d_N>1$, only $X=U$ is possible. Thus the centralizer is trivial, and M\"uger's double-centralizer theorem \cite{Mueger:2003} gives $\mathcal K=\operatorname{Rep}(U)$.\qed

\medskip
For these two applications we use Hypothesis~\ref{hyp:atlas} to obtain $A=U\oplus N$ with $N$ irreducible, as proved in Appendices~\ref{app:modules} and~\ref{app:ex271}. The quantum dimensions are positive by the lowest-weight argument of Appendix~\ref{app:modules}. If $N$ were a simple current, self-duality of $A$ would give $N\boxtimes_U N\cong U$. The sign on $N$ would then define an involution of $A$ fixing precisely $U$. Its restriction to the $E_7$ ideal of $A_1$ fixes at least $(133-7)/2=63$ currents by the bound preceding Theorem~\ref{thm:nearN}, whereas $\dim U_1$ is $29$ or $10$.

It remains to integrate the constituents. In both cases we embed $\Lambda$ primitively in $L=E_8\oplus E_8$ and take $H=V_L$. Since $L$ is unimodular and $\Lambda$ is primitive, the restriction $L\simeq L^*\to\Lambda^*$ is onto. Indeed, every integral linear functional on $\Lambda$ extends to $L$ because $L/\Lambda$ is free. For a lift $p\in L$ of a given momentum in $\Lambda^*$, the states of momenta in $p+\Lambda$ with oscillators along $\Lambda$ form a copy of the corresponding lattice module. The orthogonal momentum is fixed, so $L_0^H$ differs from $L_0^U$ there by a constant. All its irreducible $U$-constituents therefore integrate.

For \No~\nr{269} put $E_7$ and $A_1$ in separate $E_8$ factors, using the orthogonal complement of a root in the first and the span of a root in the second. Both inclusions are primitive. For \No~\nr{163} let $\alpha$ be the root orthogonal to this $E_7$ and $\beta$ a root in the second factor. Set $u=\alpha+2\beta$. Then $u^2=10$ and the glue vector of Appendix~\ref{app:ambient} satisfies
\[
 \omega+\tfrac12 u=(\omega+\tfrac12\alpha)+\beta\in E_8\oplus E_8
\]
by the usual gluing of $E_7\oplus A_1$. The resulting embedding is primitive since the square of the saturation index divides $\det\Lambda=5$.

Proposition~\ref{prop:restrictiongeneration} and repeated fusion with these constituents now give invariant positive-definite forms on all irreducible modules of \Nos~\nr{163} and~\nr{269}. The only hypothesis used here is Hypothesis~\ref{hyp:atlas}.
\par\endgroup

\subsection{Details of the Construction of No.~400}\label{app:ex407}

\Cand{400} has $c=8$ and the same modular datum as \cand{399}. We obtain its VOA from the VOA $U$ of \No~\nr{399} by an inner orbifold of order two. Appendix~\ref{app:moduleunitarity} establishes the unitarity of all modules of \No~\nr{399}. We can therefore apply Theorem~\ref{thm:inner}. We retain the lattice realization to determine the currents and the characters explicitly.

Recall that $U$ lies in $V_\Lambda$, where $\Lambda$ has rank $8$ and determinant $9$. The currents of $U$ are $A_{1,4}\oplus A_{1,3}\oplus A_{1,1}$, and the $95$ states of weight two in $Y$ form the representation
\begin{equation}
	2\,(0,0,0)\oplus(0,1,1)\oplus(1,0,1)\oplus(1,1,0)\oplus(1,2,1)\oplus(2,1,1)\oplus(2,2,0)\oplus(3,1,0)\oplus(4,3,1),
	\label{eq:Y406}
\end{equation}
where $(r,s,t)$ stands for the representation of dimension $(r+1)(s+1)(t+1)$, and the entries refer to $A_{1,4}$, $A_{1,3}$ and $A_{1,1}$ in this order. We use the following properties of $U$ from Section~\ref{sec:ex-finite} and Appendix~\ref{app:modules}:
\begin{itemize}[itemsep=2pt,topsep=4pt]
	\item[(i)] $U$ is unitary, rational and $C_2$-cofinite, and all irreducible modules except $U$ have positive lowest weight.
	\item[(ii)] Under Hypothesis~\ref{hyp:atlas}, $U$ has the modular datum and the characters of \cand{399}.
\end{itemize}

\begin{thm}\label{thm:ex407}
Let $U$ be the VOA of \No~\nr{399}. Its orbifold $\widetilde U$ defined below is a unitary, rational and $C_2$-cofinite VOA with $c=8$ and the currents $A_{2,1}\oplus G_{2,1}$. All its irreducible modules are unitary. Under Hypothesis~\ref{hyp:atlas} it has the modular datum and the characters of \cand{400}.
\end{thm}

\noindent We begin with the definition of the orbifold. Let $h$ be the diagonal generator of $A_{1,4}$ with eigenvalues $\pm1$ on a doublet. It lies in $\Lambda$ and has $(h,h)=8$. We write $m$ for the charge under $h$, set $x=\frac h2$, and consider the symmetry $g=\e^{2\pi ix_{(0)}}=(-1)^m$. It is not trivial on $U$, because $m$ is odd on the parts of \eqref{eq:Y406} with odd $r$. Let $U^+$ and $U^-$ be the parts of $U$ with even and odd $m$. By \eqref{eq:lidelta}, the space $U$ also carries a $g$-twisted module $\Delta(x)U$, in which a state of weight $w$ and charge $m$ has the weight
\begin{equation}
	w'=w+\tfrac m2+1 .
	\label{eq:w407}
\end{equation}
Let $F$ and $F'$ be the parts of $\Delta(x)U$ that come from $U^+$ and $U^-$. The weights are integers in $F$ and half-integers in $F'$. The orbifold is $\widetilde U=U^+\oplus F$.

Next we look at the states of small weight. The free boson $h$ contributes $\frac{m^2}{16}$ to the weight of a state of charge $m$. So $w\ge\frac{m^2}{16}$, and
\begin{equation}
	w'\ge\tfrac1{16}(m+4)^2\ge0 .
	\label{eq:wbound407}
\end{equation}
For $w'=0$ we would need $m=-4$ and $w=1$, but the currents have charges $0$ and $\pm2$. So all weights in $F$ are positive.

To see how $U^+$ and $F$ multiply, we need the fusion products of the four modules $U^\pm,F,F'$ of $U^+$. By Theorem~\ref{thm:fixed}, which for $U^+$ uses only that $U$ is rational and $C_2$-cofinite \cite{Miyamoto:2015,McRae:2021rat}, $U^+$ is rational and $C_2$-cofinite. We have $U^-\boxtimes U^-\cong U^+$ \cite{McRae:2020}. For the others we use $\Delta(y)M\cong M\boxtimes\Delta(y)U^+$ for every module $M$ of $U^+$ and every multiple $y$ of $h$ with integer charges on $U^+$ \cite{Li:1997}. With $F=\Delta(x)U^+$ this gives
\begin{equation}
	F'\cong U^-\boxtimes F,\qquad F\boxtimes F\cong\Delta(h)U^+ .
	\label{eq:fusion407}
\end{equation}
We claim that $\Delta(h)U^+\cong U^+$. First, $\Delta(h)U\cong U$, because $h$ is a coroot (Appendix~\ref{app:inner}). Under this isomorphism $\Delta(h)U^+$ becomes $U^+$ or $U^-$. Let $f$ be the lowering operator of $A_{1,4}$. The state $(f_{(-1)})^4\,\id$ is not zero, because the level is $4$. It lies in $U^+$ and has weight $4$ and charge $-8$. In $\Delta(h)U$ its weight is $4-8+\frac12(h,h)=0$. Since the state of weight $0$ in $U$ lies in $U^+$, the claim follows. In particular $F\boxtimes F\cong U^+$, so $F$ is a simple current, and $\Delta(-x)U^+\cong F$.

We can now count the states of weight one in $F$. For $w'=1$ we need $m=-2w$, and $w\ge\frac{m^2}{16}=\frac{w^2}4$ gives $w\le4$. Five states of this kind are $(f_{(-1)})^j\,\id$ with $j=0,\dots,4$, which have weight $j$ and charge $-2j$. By \eqref{eq:Y406} there are eight more with $w=2$ and $m=-4$, the states of lowest charge in the part $(4,3,1)$. There are no others: for $w\le2$ we know all states of $U$, and the isomorphism $\Delta(h)U\cong U$ maps the states with $(w,m)=(3,-6)$ and $(4,-8)$ to those of weight $w+m+4$ and charge $m+8$, that is, to the one current of charge $2$ and to the vacuum. With the nine currents in $U^+$, $\widetilde U$ has $9+13=22$ currents.

To make $\widetilde U$ a VOA we also have to define associative products of the fields of $F$. We obtain them from a lattice VOA. Let
\begin{equation}
	\Lambda_0=\{\lambda\in\Lambda:(h,\lambda)\in2\Z\},\qquad\Lambda'=\Lambda_0\cup(x+\Lambda_0).
	\label{eq:lattice407}
\end{equation}
The norm of $x+\lambda$ is $2+(h,\lambda)+(\lambda,\lambda)$, which is even for $\lambda\in\Lambda_0$, and $2x=h\in\Lambda_0$. So $\Lambda'$ is an even lattice. The charge of a state of momentum $\lambda$ is $m=(h,\lambda)$, so the even part of $V_\Lambda$ is $V_{\Lambda_0}$, and $U^+\subset V_{\Lambda_0}$. The operator $\Delta(x)$ shifts the momentum by $x$. So $\Delta(x)$ turns $V_{\Lambda_0}$ into the module $V_{x+\Lambda_0}$ \cite{BakalovKac:2004}, and
\begin{equation}
	\widetilde U=U^+\oplus F\subset V_{\Lambda_0}\oplus V_{x+\Lambda_0}=V_{\Lambda'} .
	\label{eq:inside407}
\end{equation}
We show that $\widetilde U$ is closed under the products of $V_{\Lambda'}$. Products of $U^+$ with $U^+$ and $F$ stay in $U^+$ and $F$, since $F$ is a module of $U^+$. The products of two states in $F$ lie in $V_{\Lambda_0}$ and define a map of $U^+$-modules $F\boxtimes F\to V_{\Lambda_0}$. Its source is isomorphic to $U^+$. A map from $U^+$ is determined by the image of the vacuum, which has weight $0$, and the only states of weight $0$ in $V_{\Lambda_0}$ are the multiples of the vacuum. So the image is contained in $U^+$, and $\widetilde U$ is a VOA with the stress tensor of $V_{\Lambda'}$.

We turn to unitarity. By Lemma~\ref{lem:exunitary} there is a map $\phi'$ for $V_\Lambda$ that belongs to a positive inner product and preserves $U$. It maps states of charge $m$ to states of charge $-m$, so it preserves $U^+$. The standard map $\phi$ of $V_{\Lambda'}$ and $\phi'$ need not agree on $V_{\Lambda_0}$. Both map a state of momentum $\lambda$ to one of momentum $-\lambda$ and act in the same way on the free bosons. So they differ on such states by a number $\delta(\lambda)$, which is multiplicative in $\lambda$ and positive because both inner products are positive. We extend it to $\Lambda'$, as the positive function $\delta(\lambda)=\e^{(\eta,\lambda)}$ with a real vector $\eta$. The map $\delta\,\phi$ on $V_{\Lambda'}$ is one of the maps described before Lemma~\ref{lem:exunitary}. It belongs to a positive inner product and agrees with $\phi'$ on $V_{\Lambda_0}$. We denote it again by $\phi'$.

It remains to show that $\phi'(F)=F$. Since $\phi'$ reverses momenta, $\phi'(x)=-x$, and $\phi'(F)$ is a module of $U^+$ isomorphic to $\Delta(-x)U^+\cong F$. We claim that $V_{\Lambda'}$ contains $F$ only once. Maps $F\to V_{\Lambda'}$ correspond to maps $U^+\to F\boxtimes V_{\Lambda'}$, because $F\boxtimes F\cong U^+$. Moreover $F\boxtimes V_{\Lambda'}\cong\Delta(x)V_{\Lambda'}\cong V_{\Lambda'}$, since the shift by $x$ exchanges the two parts of $\Lambda'$. As before, maps $U^+\to V_{\Lambda'}$ are determined by the image of the vacuum, and there is only one up to a factor. So $\phi'(F)=F$, hence $\phi'(\widetilde U)=\widetilde U$, and $\widetilde U$ is unitary by Lemma~\ref{lem:exunitary}, applied to $V_{\Lambda'}$ and $X=\widetilde U$.

Next we prove rationality. Since $\widetilde U$ is a finite sum of modules of the $C_2$-cofinite VOA $U^+$, it is $C_2$-cofinite \cite{AbeBuhlDong:2004}. It is simple by Lemma~\ref{lem:exunitary}. In the language of Appendix~\ref{app:ambient} it is a condensable algebra in the category of $U^+$, and its modules are again direct sums of irreducible ones if its quantum dimension $1+d_F$ is not zero \cite{KirillovOstrik:2002,HuangKirillovLepowsky:2015}. A simple current has quantum dimension $\pm1$, and the sign can be read off from exchanging two factors $F$: this gives the phase $d_F$, because the weights in $F$ are integers. The phase is $1$, because the product $F\boxtimes F\to U^+$ in $V_{\Lambda'}$ is not zero, since $V_{\Lambda'}$ is simple, and does not depend on the order of the factors. So $1+d_F=2$, and $\widetilde U$ is rational.

We now identify the Lie algebra of the currents. The space of the $22$ currents contains the five states $(f_{(-1)})^j\,\id$ in $F$, which form a representation $(4,0,0)$ of the nine currents in $U^+$, and the eight other states, which form a representation $(0,3,1)$. Here the charge under $h$ is shifted from $m$ to $m+4$ by $\Delta(x)$, so the five states have the charges $4,2,0,-2,-4$ and the eight states have charge $0$. We call the two spaces $P$ and $Q$. The bracket of two states in $F$ lies in $U^+$. The symmetry under the nine currents gives $[P,Q]=0$, because $(4,0,0)\otimes(0,3,1)=(4,3,1)$ does not occur among these currents. It also gives $[P,P]\subset A_{1,4}$ and $[Q,Q]\subset A_{1,3}\oplus A_{1,1}$. So the Lie algebra is a sum of two ideals $A_{1,4}\oplus P$ and $A_{1,3}\oplus A_{1,1}\oplus Q$, of dimensions $3+5=8$ and $3+3+8=14$. Both are simple. Indeed, the currents of a unitary VOA form a sum of simple and abelian Lie algebras. The irreducible representation $P$ occurs only once, so it lies in one of the summands, and this summand contains everything that does not commute with $P$. That includes $A_{1,4}$, so there is no other summand. For $Q$ the argument is the same, because $A_{1,3}$ and $A_{1,1}$ both act non-trivially on it. The only simple Lie algebras with these dimensions are $A_2$ and $G_2$. The level of a subalgebra is the level of the algebra times an index. For $A_1$ in $A_2$ with $\mathbf 8=\mathbf 3\oplus\mathbf 5$ this index is $4$, and for the long and the short $A_1$ in $G_2$ the indices are $1$ and $3$. So the levels are $\frac44=1$ and $\frac33=\frac11=1$, and the currents are $A_{2,1}\oplus G_{2,1}$.

\noindent To apply Theorem~\ref{thm:inner}, take $D_1=U$ and $D_g=\Delta(x)U$. The latter is invertible and its square is $\Delta(h)U\cong U$ since $h$ is a coroot. The action of $g$ preserves both modules, and \eqref{eq:w407} gives weights in $\frac12\Z$ on $D_g$. Condition~(iii) is automatic for a cyclic group. The invariant part of $D_g$ consists of its integral weights, precisely $F$. Thus the theorem gives unitarity of every module of $U^+\oplus F$. The two realizations of this extension agree up to isomorphism, since the product of $F$ with itself is fixed up to a non-zero scalar by \eqref{eq:fusion407}, and rescaling $F$ absorbs that scalar.

It remains to find the modular datum and the characters. As in the proof of Theorem~\ref{thm:inner} we compare the modules of $U$ and $\widetilde U$. The four modules $U^+,U^-,F,F'$ of $U^+$ are simple currents with the weights $0,0,0,\frac12$ modulo $1$, which form the group $\Z_2\times\Z_2$ under fusion. The phase between $U^-$ and $F$ is $-1$, so the four modules form a modular tensor category of their own. By a theorem of M\"uger every irreducible module of $U^+$ is a product of one of them and an irreducible module $L$ that has trivial phases with all four \cite{Mueger:2003}. The sums $U=U^+\oplus U^-$ and $\widetilde U=U^+\oplus F$ are two extensions by a group of order two inside the category of the four modules. As in that proof each extension removes the first factor. Hence the modules of $U$ are the $L\oplus(U^-\boxtimes L)$, those of $\widetilde U$ are the $L\oplus(F\boxtimes L)$, and both have the fusion products and phases of the $L$. So $\widetilde U$ has the same modular datum as $U$, which by (ii) is that of \Nos~\nr{399} and \nr{400}.

{Every irreducible $\widetilde U$-module is unitary by Theorem~\ref{thm:inner}. For a non-zero vector $v$ of lowest weight $h$ we therefore have $\|L_{-1}v\|^2=\langle v,[L_1,L_{-1}]v\rangle=2h\|v\|^2$. Thus $h\ge0$, and equality implies $L_{-1}v=0$. The argument following \eqref{eq:vacuumlike} then identifies the module with $\widetilde U$. This proves strict positivity for every non-vacuum module independently of Hypothesis~\ref{hyp:atlas}.}

Since all lowest weights except that of $\widetilde U$ are positive, the characters are fixed by the number $\ell$ of states of weight $\frac2{13}$, as shown for this modular datum in Appendix~\ref{app:modules}, and there are $9+13\,\ell$ currents. Since $\widetilde U$ has $22$ currents, $\ell=1$, and its characters are those of \cand{400}. This proves the theorem.\qed

\subsection{Details of the Construction of No.~341}\label{app:ex343}

We prove the following theorem on the VOA $U$ of Section~\ref{sec:ex-343}, with $H=V_{E_8}\otimes V_{E_8}$.

\begin{thm}\label{thm:ex343}
Let $\omega_C$ be the state with $132$ non-zero coordinates described below and given in the GitHub repository, and let $U$ be defined by \eqref{eq:def343}.
\begin{enumerate}[label=(\roman*),itemsep=2pt,topsep=4pt]
	\item $U$ is a unitary VOA with $c=\frac{32}5$ and the currents $D_{4,1}$, and $\dim U_w=1,28,160,866,3484$ for $w\le4$.
	\item $U$ is $C_2$-cofinite and rational. Every irreducible module of $U$ is unitary and contained in $H$, and all except $U$ have positive lowest weight.
	\item Under Hypothesis~\ref{hyp:atlas}, $U$ has the modular datum and the characters of \cand{341}.
\end{enumerate}
\end{thm}

\noindent The first part below gives (i) (Lemma~\ref{lem:small343}). The second shows that (ii) follows from $C_2$-cofiniteness (Theorem~\ref{thm:double}). The next three parts prove $C_2$-cofiniteness. For this we need the relations between the fields of small weight (Lemma~\ref{lem:B343}), the products of the remaining fields (Lemmas~\ref{lem:content343} and~\ref{lem:gen343}), and the argument with classical values (Theorem~\ref{thm:finite343}). The last part counts the modules (Lemma~\ref{lem:twelve343}) and proves (iii).

\subsubsection*{Construction and Small Weights}

To write down $\omega_C$ we need explicit coordinates for $D_{4,1}'\otimes G_{2,1}$. The first factor is the lattice VOA $V_{D_4'}$ of a sublattice $D_4'$ of the first $E_8$. For the second we use that $G_{2,1}$ is contained in a lattice VOA. Let $D_4''$ be a sublattice of the second $E_8$. The Lie algebra $\mathfrak{so}(8)''$ of $V_{D_4''}$ has a symmetry of order three, called triality, which permutes its three representations of dimension $8$. The $14$ currents that it fixes form a $\mathfrak g_2$ and generate $G_{2,1}$. The commutant of this $G_{2,1}$ in the second $V_{E_8}$ is $F_{4,1}$, as in \eqref{eq:pieces343}, because all such subalgebras of $\mathfrak e_8$ are conjugate. We therefore work in $V_\Lambda$ with $\Lambda=D_4'\oplus D_4''$. The current $\xi$ is given by the vector of $\Lambda$ that is the sum of $(2,1,1,0)\in D_4'$ and a root of $\mathfrak g_2$ that triality fixes. It has norm $6+2=8$. We call a state neutral if it has charge $0$ under $\xi$.

We also need an equation for the states of $V_\Lambda$ that lie in $D_{4,1}'\otimes G_{2,1}$. Let $\omega_{6/5}$ be the stress tensor of the commutant of $G_{2,1}$ in $V_{D_4''}$, with central charge $4-\frac{14}5=\frac65$. The states with $(\omega_{6/5})_{(1)}x=0$ are those that commute with $\omega_{6/5}$, as in \eqref{eq:kernel343}. In $V_{D_4''}$ they form a module of $G_{2,1}$ with integer weights. The only irreducible module of $G_{2,1}$ besides $G_{2,1}$ itself has lowest weight $\frac25$, and there is only one vacuum, so this module is $G_{2,1}$. Hence $(\omega_{6/5})_{(1)}x=0$ is the required equation.

The state $\omega_C\in V_\Lambda$ is neutral, has weight two, and its coordinates lie in $K=\Q(\sqrt5,i)$. We verify exactly that it satisfies \eqref{eq:omegaC343}, that $(\omega_C)_{(2)}\omega_C=0$, and that $(\omega_{6/5})_{(n)}\omega_C=0$ for $n\ge0$. So it is a stress tensor of central charge $\frac{12}5$ in $D_{4,1}'\otimes G_{2,1}$. Let $\omega_\Lambda$ be the stress tensor of $V_\Lambda$. We also verify that $(\omega_\Lambda)_{(n)}\omega_C=(\omega_C)_{(n)}\omega_C$ for $n\ge0$, so $\omega_C$ commutes with $\omega_\Lambda-\omega_C$. Therefore $\omega'$ in \eqref{eq:def343} is a stress tensor that commutes with $\omega_{D_4}+\omega_C$. Finally we find a state $e$ with $34$ non-zero coordinates, which are also given in the repository, and verify that $e$ and $f=\omega_C-e$ are commuting stress tensors with the central charges in \eqref{eq:split343}. We write $L_n^e$ and $L_n^f$ for their modes, and $V_w$ for the space of states of weight $w$ in any space $V$.

\begin{lem}\label{lem:small343}
\begin{enumerate}[label=(\alph*),itemsep=2pt,topsep=4pt]
	\item $U$ is unitary and has the form \eqref{eq:U343}. Let $L'(a)$ be the module of $D_{4,1}'$ that is multiplied by $L(a)$ in the first $V_{E_8}$. Then
	\begin{equation}
		C_a=\bigl\{x\in L'(a)\otimes G_{2,1}\text{ neutral}:\ (\omega_C)_{(1)}x=w\,x\ \text{for the weight $w$ of $x$}\bigr\}.
		\label{eq:Ca343}
	\end{equation}
	\item The dimensions at small weights are as follows, with $a\ne0$ in the last four columns:
	\begin{equation}
		\renewcommand{\arraystretch}{1.25}
		\begin{array}{l|ccccccc|cccc}
			\toprule
			w&0&1&2&3&4&5&6&\frac12&\frac32&\frac52&\frac72\\\midrule
			\dim C_w\ \text{or}\ \dim(C_a)_w&1&0&2&2&7&9&\le25&0&1&2&4\\
			\dim\{x\in C_w:L_0^ex=0\}&1&0&1&1&\le3&\le3&\le7&&&&\\\bottomrule
		\end{array}
		\label{eq:dims343}
	\end{equation}
	\item For exactly one $a\ne0$, which we call $v$, the state of weight $\frac32$ in $C_a$ commutes with $f$. We call it $G_{3/2}$. Among the states of weight at most $\frac52$ in $C_v$ there is, up to a factor, exactly one that commutes with $e$. It has weight $\frac52$, and we call it $G_{5/2}$.
\end{enumerate}
\end{lem}
\noindent\emph{Proof.} (a) For unitarity we need an antilinear symmetry $\phi'$ of $H$ as in Appendix~\ref{app:subalgebra} that fixes $\omega_C$. The coordinates of $\omega_C$ show how to choose it. For two basis states with opposite momenta $\pm\gamma$ and the same $m$ free bosons, one coordinate is the complex conjugate of the other times $(-1)^mr(\gamma)$, where $r(\gamma)\in\Q(\sqrt5)$ is positive and depends only on $\gamma$. So we set $\phi'(\e^\gamma)=\pm r(\gamma)\,\e^{-\gamma}$, with the usual signs. This is a symmetry if $r(\gamma+\gamma')=r(\gamma)\,r(\gamma')$. The $88$ momenta that occur span a lattice of rank $7$, so there are $81$ independent linear relations between them, and we verify exactly that $r$ respects them. On vectors orthogonal to all these momenta we set $r=1$. Since $\omega_C$ is invariant under triality, so is $r$. So $\phi'$ preserves $\mathfrak g_2$. It fixes $\omega_{D_4}$, $\omega_{6/5}$, $\omega'$ and the stress tensor of $F_{4,1}$, and it maps $\xi$ to $-\xi$.

In the inner product that belongs to $\phi'$ the operator $\omega'_{(1)}$ is self-adjoint and has no negative eigenvalues, so \eqref{eq:kernel343} holds. Moreover $\phi'(U)=U$, and $U$ is unitary as in Lemma~\ref{lem:exunitary}. For \eqref{eq:Ca343} we use that $\omega'$ is a sum of three commuting stress tensors that $\phi'$ fixes: that of $F_{4,1}$, that of the free boson $\xi$, and a remainder. None of their zero modes has negative eigenvalues. So on a state of $U$, where the sum of the three zero modes vanishes, each of them vanishes. It follows that $U$ commutes with $F_{4,1}$ and $\xi$. This gives \eqref{eq:Ca343}, because $\omega'_{(1)}$ acts on $L'(a)\otimes G_{2,1}$ as the weight minus $(\omega_C)_{(1)}$.

(b) By (a) the spaces are kernels of explicit matrices. Vectors over $K$ that solve the equations give lower bounds for the dimensions, and ranks modulo a prime give upper bounds, as explained before Theorem~\ref{thm:size}. For weight $6$, where the matrices are largest, we use that the rank of a square matrix $N$ is at least the length of the shortest linear recursion for the numbers $u^{\rm T}N^kv$, $k\ge1$, with any $u,v$, because these $N^kv$ lie in the image of $N$. In particular $\dim C_2=2$. Since $\phi'$ preserves $C$ and its products, it permutes the two stress tensors $e$ and $f$ in $C_2$, and it fixes them because their central charges differ.

(c) On the state of weight $\frac32$ in $C_a$ the operator $L_0^e$ has the eigenvalue $\frac32$ for one $a$ and $\frac7{16}$ for the other two. In the first case $L_0^f=0$. The kernels of $L_0^e$ in $(C_v)_{3/2}$ and $(C_v)_{5/2}$ have the dimensions $0$ and $1$.\qed

\noindent Part (i) of the theorem follows from \eqref{eq:U343} and \eqref{eq:dims343}. For example, $\dim U_2=134+2+3\cdot8=160$, where $134$ is the number of states of weight two in $D_{4,1}$. There are no currents besides $D_{4,1}$, because $C_1=0$ and the states of weight $\frac12$ in $L(a)$ are multiplied by states of weight at least $\frac32$.

\subsubsection*{Rationality of Commutants}

We now show that $U$ is rational if it is $C_2$-cofinite. The following theorem makes no assumption about the commutant of $U$. Its proof starts with the calculation of Section~\ref{sec:ex-343}.

\begin{thm}\label{thm:double}
Let $H$ be a rational and $C_2$-cofinite VOA that is unitary and all of whose modules are unitary, for example a lattice VOA, and let $\phi'$ be the antilinear symmetry that belongs to its inner product. Let $U\subset H$ be a subalgebra with $\phi'(U)=U$ and with a stress tensor $\omega_U$ such that $L_1\omega_U=0$. Let $U^{\mathrm c}=\Com(U,H)$, and suppose that $U=\Com(U^{\mathrm c},H)$. If $U$ is $C_2$-cofinite, then it is rational, every irreducible module of $U$ is unitary and contained in an irreducible module of $H$, and all except $U$ have positive lowest weight.
\end{thm}
\noindent\emph{Proof.} The first step is to decompose the irreducible modules $X$ of $H$. Let $L_0^U$ and $L_0^{\mathrm c}$ be the zero modes of $\omega_U$ and of the stress tensor $\omega_H-\omega_U$ of $U^{\mathrm c}$. They commute, are self-adjoint and have no negative eigenvalues. Each eigenspace of $L_0^{\mathrm c}$ in $X$ is a unitary module of $U$ with finitely many states at each weight, so it is a direct sum of irreducible modules. Since $U$ is $C_2$-cofinite, there are only finitely many irreducible modules $M_0=U,M_1,\dots$ of $U$, and
\begin{equation}
	X=\bigoplus_jM_j\otimes M_j^X,
	\label{eq:double1}
\end{equation}
where $M^X_j$ is a module of $U^{\mathrm c}$, possibly zero. For $X=H$ we write $M_j'=M_j^H$, so $M_0'=U^{\mathrm c}$. If $M_j'$ contained a state of weight $0$ for some $j\ne0$, there would be a state $x\in H$ outside $U$ with $L_0^{\mathrm c}x=0$. As in \eqref{eq:kernel343} this gives $L_{-1}^{\mathrm c}x=0$, and by the argument after \eqref{eq:vacuumlike} $x$ commutes with $U^{\mathrm c}$. But then $x\in U$. So the leading power $q^{-c'/24}$ of $\chi_{U^{\mathrm c}}$, where $c'$ is the central charge of $U^{\mathrm c}$, does not occur in $\chi_{M_j'}$ for $j\ne0$.

The second step is to find how $\chi_U$ transforms. To distinguish modules with equal characters, we insert the zero mode of a state $u\in U$ in the trace over $M$ and write $\chi_M(u;\tau)$ for the result. As functions of $u$ and $\tau$ these are linearly independent for different irreducible modules \cite{Zhu:1996}. Since the zero mode of $u$ does not act on the second factor in \eqref{eq:double1}, the trace over $X$ is $\sum_j\chi_{M_j}(u;\tau_1)\,\chi_{M_j^X}(\tau_2)$, with separate variables for $L_0^U$ and $L_0^{\mathrm c}$. It converges, because $U$ is $C_2$-cofinite and the number of states of $M_j^X$ at each weight is at most the number of states of $X$ at a corresponding weight. By a theorem of Krauel and Miyamoto \cite[Theorem~1]{KrauelMiyamoto:2015} these traces transform with the matrix $S^H$ of $H$. If $u$ has a definite weight in the grading of \cite{Zhu:1996}, then up to a power of $\tau_1$
\begin{equation}
	\sum_j\chi_{M_j}\bigl(u;-\tfrac1{\tau_1}\bigr)\,\chi_{M_j'}\bigl(-\tfrac1{\tau_2}\bigr)=\sum_XS^H_{0X}\sum_j\chi_{M_j}(u;\tau_1)\,\chi_{M_j^X}(\tau_2).
	\label{eq:double2}
\end{equation}
By the first step $\chi_{U^{\mathrm c}}$ is not a linear combination of the $\chi_{M_j'}$ with $j\ne0$. So there is a linear functional on the functions of $\tau_2$ in this equation that is $1$ on $\chi_{U^{\mathrm c}}(-1/\tau_2)$ and $0$ on $\chi_{M_j'}(-1/\tau_2)$ for $j\ne0$. We apply it to both sides. The result is that $\chi_U(u;\tau)$ transforms into a combination $\sum_js_j\,\chi_{M_j}(u;\tau)$ whose coefficients do not depend on $u$, and that $s_j=0$ if $M_j$ occurs in no $X$.

The third step is to apply results of McRae for $C_2$-cofinite VOAs whose vacuum character transforms into a combination of characters. The modules of $U$, which at this point need not be sums of irreducible ones, have duals, and only multiples of $U$ can be moved around every other module without effect \cite[Corollary~5.10 and Theorem~5.3]{McRae:2021rat}. So the category of modules has all properties of a modular tensor category except possibly that every module is a direct sum of irreducible ones. Moreover, for every irreducible module $M_i$, $\chi_{M_i}(u;\tau)$ transforms into
\begin{equation}
	\sum_js_j\,h_{ij}\,\chi_{M_j}(u;\tau),
	\label{eq:double3}
\end{equation}
where $h_{ij}$ is the number by which moving $M_i$ once around $M_j$ acts on $M_j$ \cite[Theorem~5.2]{McRae:2021rat}. (For a rational VOA, $h_{ij}=S_{ij}/S_{0j}$ and $s_j=S_{0j}$.) Since $\tau\mapsto-1/\tau$ is invertible, the matrix $(s_jh_{ij})$ is invertible. Hence no $s_j$ vanishes, and every irreducible module of $U$ occurs in some $X$. So it is unitary, and its lowest weight is not negative. If the lowest weight is zero, $L_{-1}$ annihilates the lowest states, and the module is $U$ by the argument after \eqref{eq:vacuumlike}.

It remains to show that every module is a direct sum of irreducible ones. We use the fusion algebra, that is, the complex linear combinations of the $M_i$ with the fusion product, where a module is identified with the sum of its irreducible constituents. For fixed $j$ the numbers $h_{ij}$ respect fusion products, so $M_i\mapsto h_{ij}$ is a homomorphism from the fusion algebra to $\C$. The matrix $(h_{ij})$ is invertible, so there are as many linearly independent homomorphisms as the dimension of the algebra. The algebra is therefore a direct sum of copies of $\C$ and contains no nilpotent elements. For categories of the above kind this implies that every object is a direct sum of irreducible ones \cite[Corollary~8.7]{GainutdinovRunkel:2020}, and then $U$ is rational \cite[proof of Theorem~6.11]{McRae:2021rat}.\qed

\noindent The theorem applies to our $U$. We constructed $\phi'$ above, $\omega_U=\omega_{D_4}+\omega_C$ satisfies $L_1\omega_U=0$, and $U$ is the commutant of $U^{\mathrm c}$, because $U^{\mathrm c}$ contains $\omega'$.

\subsubsection*{The Algebra $\mathcal B$}

For $C_2$-cofiniteness we need relations between the fields of $C$, and we begin with $f$ and the other fields of small weight that commute with $e$. They have simple generators in the superalgebra $C\oplus C_v$, which we define first. The momenta of $L'(v)$ form a coset of $D_4'$ that contains vectors of norm one. Let $\Lambda_+$ be the lattice generated by $\Lambda$ and one of these vectors. In $V_{\Lambda_+}$ the states with momentum in $\Lambda_+$ outside $\Lambda$ have half-integer weights and are fermionic. Let
\begin{equation}
	\mathcal F=C\oplus C_v\subset V_{\Lambda_+}.
	\label{eq:F343}
\end{equation}
By \eqref{eq:Ca343} and the argument in its proof this is the commutant of $\omega_\Lambda-\omega_C$ in $V_{\Lambda_+}$, so it is closed under products. It is unitary, because $\phi'$ extends to $V_{\Lambda_+}$. In the same way $D_{4,1}\oplus L(v)$ is the superalgebra $V_{\Z^4}$ of eight free fermions. The states of integer weight in $V_{\Z^4}\otimes\mathcal F$ form the subalgebra $L(0)\otimes C\oplus L(v)\otimes C_v$ of $U$. We only consider modules of $\mathcal F$ on which the modes of the fermionic fields change the weight by half-integers, called Neveu--Schwarz modules.

By Lemma~\ref{lem:small343}(c), $L_{-1}^eG_{5/2}=0$, while $L_{-1}^e$ acts on the field $G_{3/2}(z)$ as the derivative. So $G_{3/2}$ and $G_{5/2}$ commute by the argument after \eqref{eq:vacuumlike}, and $\mathcal F$ contains two commuting subalgebras. The first, $\mathcal T$, is generated by $e$ and $G_{3/2}$. It is the sum of the modules with $h=0$ and $h=\frac32$ of the tricritical Ising model. Its only other irreducible Neveu--Schwarz module is the sum $\mathcal T'$ of the modules with $h=\frac1{10}$ and $h=\frac35$. We call its lowest state $\sigma_{1/10}$ and set $\sigma_{3/5}=(G_{3/2})_{(0)}\sigma_{1/10}$. The second subalgebra, $\mathcal B$, is generated by $f$ and $G_{5/2}$, and we want to know its relations.

For this we compare $\mathcal B$ with an algebra in which everything can be computed. Take a free boson $J$ and a free fermion $\varphi$ of weight $\frac12$ with $J(z)J(0)\sim-\frac1{15z^2}$ and $\varphi(z)\varphi(0)\sim\frac1z$. The state
\begin{equation}
	\hat f=-\tfrac{15}2\,J_{(-1)}J-\tfrac12\,L_{-1}J+\tfrac12\,\varphi_{(-2)}\varphi
	\label{eq:model343}
\end{equation}
is a stress tensor. The derivative $L_{-1}J$ changes its central charge from $\frac32$ to $\frac{17}{10}$. Up to a factor there is one state $\hat G_{5/2}$ of weight $\frac52$ that is annihilated by the modes $L_n$ of $\hat f$ with $n\ge1$. We normalize it such that $\varphi_{(-3)}\id$ has the coefficient $1$. Let $\widehat{\mathcal B}$ be the superalgebra generated by $\hat f$ and $\hat G_{5/2}$. It contains the states
\begin{equation}
	\begin{aligned}
		\widehat W&=(\hat G_{5/2})_{(0)}\hat G_{5/2}-\tfrac{2835}{488}\,L_{-1}^2\hat f-\tfrac{18225}{122}\,\hat f_{(-1)}\hat f,\qquad\widehat\Psi=\widehat W_{(1)}\hat G_{5/2},\\
		\widehat Z&=\widehat W_{(1)}\widehat W-\tfrac5{36}\,L_{-1}^2(\widehat W_{(3)}\widehat W)+\tfrac5{336}\,L_{-1}^4(\widehat W_{(5)}\widehat W)
	\end{aligned}
	\label{eq:WZ343}
\end{equation}
of weights $4$, $\frac92$ and $6$. The subtractions are chosen such that $L_n\widehat W=0$ for $n\ge1$ and $L_1\widehat Z=0$. By an exact computation of all products $a_{(n)}b$ with $n\ge0$ of these states, $\hat f,\hat G_{5/2},\widehat W,\widehat Z,\widehat\Psi$ generate $\widehat{\mathcal B}$ strongly, and $\hat f,\widehat W,\widehat Z$ generate strongly a subalgebra $\widehat{\mathcal B}^+$ of dimensions $1,0,1,1,3,3,7$ at the weights $0,\dots,6$.

The modules of $\widehat{\mathcal B}$ follow from the action of these fields on a lowest state $v_y$ on which $J$ has the zero mode $\lambda$. Its weight $y$ is given by \eqref{eq:y343}, and with the zero modes $o(a)$ as in \eqref{eq:zhu}
\begin{equation}
	\begin{aligned}
		o(\widehat W)&=-\tfrac{45}{244}\,y\,(505y-143),\qquad\langle v_y|\hat G_{5/2}\hat G_{5/2}|v_y\rangle=\tfrac{45}4\,y\,(5y+2),\\
		o(\widehat Z)&=\tfrac{1125}{52094}\,y\,(3213315y^2-1376669y+1270852),
	\end{aligned}
	\label{eq:zero343}
\end{equation}
where the matrix element is the one of the two modes of $\hat G_{5/2}$ that change the weight by $\pm\frac12$. If it vanishes, for $y=0$ and $y=-\frac25$, the state that $\hat G_{5/2}$ creates from $v_y$, of weight $\frac12$ or $\frac1{10}$, is the lowest state of a module of its own. We call these two modules special. There are no other irreducible modules. To prove this, we use the relations \eqref{eq:zhu} for superalgebras \cite{KacWang:1994}. With them we verify exactly that the zero modes of $\hat f,\widehat W,\widehat Z$ commute on lowest states. So an irreducible module has only one lowest state up to a factor, and on it the zero modes are numbers. The relations also give eight polynomials that vanish at these numbers, and the common zeros of the polynomials are exactly the curve \eqref{eq:zero343} and the two special points. We write $\mathcal B(y)$ for the irreducible module with lowest state $v_y$ on the curve.

\begin{lem}\label{lem:B343}
There is a surjective homomorphism $\widehat{\mathcal B}\to\mathcal B$ that maps $\hat f$ to $f$ and $\hat G_{5/2}$ to a multiple of $G_{5/2}$. So $\mathcal B$ satisfies all relations of $\widehat{\mathcal B}$, and every irreducible module of $\mathcal B$ is one of $\widehat{\mathcal B}$.
\end{lem}
\noindent\emph{Proof.} We use unitarity to reduce the infinitely many relations to finitely many numbers. Let $(u,u')=\langle\phi'(u),u'\rangle$ be the bilinear form of Appendix~\ref{app:subalgebra}. If $\phi'(x)=x$, then $(x,x)$ is the norm of $x$, and $x$ vanishes if $(x,x)=0$. So a relation holds if the norm of the corresponding state is zero. To compute norms, we move the modes from one side to the other and commute them to the right with \eqref{eq:commutator}. The result depends only on the products $s_{(n)}s'$ with $n\ge0$ of two generators. So it is enough to show that these products are given by the same formulas in $\mathcal B$ as in $\widehat{\mathcal B}$.

We begin with the bosonic generators. By \eqref{eq:dims343} there is, up to a factor, at most one state $W$ of weight $4$ in $C$ that commutes with $e$ and satisfies $L_n^fW=0$ for $n\ge1$. We find it explicitly over $K$ and choose it with $\phi'(W)=W$. Let $\mathcal B^+$ be the algebra generated by $f$ and $W$, and let $Z'$ be the part of $W_{(1)}W$ that is orthogonal to all states created from $\id$ and $W$ by the modes of $f$. These states have the dimensions $1,0,1,1,3,3,6$ at the weights $0,\dots,6$, because in a unitary VOA the Virasoro representations with $c=\frac{17}{10}>1$ and $h=0$ or $4$ have no null states except those created from $L_{-1}\id=0$. By \eqref{eq:dims343} $\mathcal B^+$ has at most the dimensions $1,0,1,1,3,3,7$. So with $Z'$, which is not zero by the ratios below, they form a basis of $\mathcal B^+$ up to weight $6$. In $\widehat{\mathcal B}^+$ we define $Z'$ from $\hat f$ and $\widehat W$ in the same way. We compare the products of $f$, $W$ and $Z'$ in the two algebras in three steps.
\begin{itemize}[itemsep=2pt,topsep=4pt]
	\item \emph{Products of weight at most $6$.} These are determined by their inner products with the basis, which reduce to the five numbers $(W,W)$, $(W,W_{(3)}W)$, $(Z',Z')$, $(Z',W_{(3)}Z')$ and $(Z',Z'_{(5)}Z')$. The normalization of $W$ fixes one of them. The other four are determined by $\frac{(W,W_{(3)}W)^2}{(W,W)^3}$, which is $\frac{49140100}{643977}$ in $\widehat{\mathcal B}^+$, and three similar ratios that contain $Z'$. Below we show that these four ratios have the same values in $\mathcal B^+$. ($W_{(0)}W$, of weight $7$, is a sum of derivatives of the $W_{(n)}W$ with $n\ge1$.)
	\item \emph{The products $W_{(n)}Z'$ with $n=2,1,0$}, of weight $7$, $8$ and $9$. In $\widehat{\mathcal B}^+$ each of them is a combination of states created by the modes of $f$ from $\id$, $W$, $Z'$ and $W_{(-1)}W$. We subtract the same combination from $W_{(n)}Z'$ in $\mathcal B^+$. The norm of the difference depends only on products of weight at most $6$. So it is the same as in $\widehat{\mathcal B}^+$, namely zero, and the difference vanishes.
	\item \emph{The products $Z'_{(n)}Z'$.} We insert $Z'=W_{(1)}W-\cdots$ for the first factor. By \eqref{eq:iterate} this gives modes of $f$ and $W$ acting on the products that we already know.
\end{itemize}
It remains to compute the four ratios in $\mathcal F$. The first one follows from the coordinates of $W$. For the others we let $\mathcal B^+$ act on a small module, which avoids states of weight $6$. Among the currents of $D_{4,1}'\otimes G_{2,1}$ there is a neutral one, $x$, with $L_0^ex=0$ and $L_0^fx=\frac2{35}x$, unique up to a factor. It is a lowest state for $\mathcal B^+$, because no state has the $f$-weight $\frac2{35}-n$ with $n\ge1$, and so the zero modes of $W$ and $Z'$ act on it as numbers. In alternating sums such as $\sum_i(-1)^i\binom5i\,[W_{(i)},Z'_{(8-i)}]$ almost all terms of \eqref{eq:commutator} cancel, and only the zero modes of products of weight at most $6$ are left. We evaluate three such sums on $x$, which involves only states of weight at most $4$. This gives the other three ratios exactly.

Now we add $G=G_{5/2}$. It is a lowest state for $\mathcal B^+$, because $C_v$ contains no states of smaller weight that commute with $e$. We verify exactly that the zero mode of $W$ has the same value on it as in $\widehat{\mathcal B}$. By the relations of $\widehat{\mathcal B}^+$ this leaves only one possible value for $Z'$, so $G$ generates the same module of $\mathcal B^+$ in both algebras. The products $G_{(n)}G$ with $n\ge0$ have weight at most $4$ and commute with $e$, so by \eqref{eq:dims343} they lie in $\mathcal B^+$, and their inner products with a basis are known from the action of $\mathcal B^+$ on $G$. In particular $G_{(0)}G$ has a component along $W$, so $W\in\mathcal B$. The products with $\Psi=W_{(1)}G$ are treated by inner products and norms as in the first two steps. So all products of the generators agree.\qed

\noindent We write $W$, $Z$, $\Psi$ and $G_{5/2}$ for the images of $\widehat W$, $\widehat Z$, $\widehat\Psi$ and $\hat G_{5/2}$, which fixes the normalizations.

\subsubsection*{Products and Strong Generators}

The relations in $\mathcal B$ do not suffice for $C_2$-cofiniteness (Section~\ref{sec:ex-343}). We now find the other fields that we need, their products, and a finite set of strong generators in the sense of \eqref{eq:strong}.

By unitarity $\mathcal F$ is a direct sum of irreducible modules of $\mathcal T\otimes\mathcal B$. Each has the form $\mathcal T\otimes N$ or $\mathcal T'\otimes N$ with an irreducible module $N$ of $\mathcal B$. The special modules do not occur, because their lowest weights $\frac12$ and $\frac1{10}$ would lead to the weights $\frac12$, $\frac1{10}$, $\frac35$ or $\frac15$, which do not occur in $\mathcal F$. So besides $\mathcal T\otimes\mathcal B$ there are only the modules
\begin{equation}
	P_w=\mathcal T\otimes\mathcal B(w)\ni p_w=\id\otimes v_w,\qquad Q_w=\mathcal T'\otimes \mathcal B(w-\tfrac35)\ni t_w=\sigma_{3/5}\otimes v_{w-3/5},
	\label{eq:PQ343}
\end{equation}
where $p_w$ and $t_w$ have weight $w$. We say that the product of two modules contains a third one through weight $n$ if some $a_{(k)}b$ of weight at most $n$, with $a$ and $b$ in the two modules, has a non-zero component in it, and similarly for two states $a$ and $b$.

\begin{lem}\label{lem:content343}
\begin{enumerate}[label=(\alph*),itemsep=2pt,topsep=4pt]
	\item The only modules in $\mathcal F$ besides $\mathcal T\otimes\mathcal B$ that have states of weight at most $6$ in $C$ are of the form $Q_6$, and $Q_6$ occurs once. Its lowest state is $\psi_{11/2}=\sigma_{1/10}\otimes v_{27/5}$.
	\item The product of $Q_6$ with itself contains a module $P_{10}$, and the following modules are contained in the products and no others:
	\begin{equation}
		\begin{aligned}
			Q_6\times Q_6&:\quad\mathcal T\otimes\mathcal B,\ Q_6,\ P_{10},\ Q_{14},\ P_{16}&&\text{through weight }\tfrac{33}2,\\
			P_{10}\times Q_6&:\quad Q_6,\ Q_{14},\ Q_{18},\ Q_{20}&&\text{through weight }20,\\
			t_6\times t_6&:\quad\text{those of the first line},\ Q_{18},\ Q_{20},\ P_{20}&&\text{through weight }20.
		\end{aligned}
		\label{eq:content343}
	\end{equation}
	Through weight $20$, $p_{10}\times p_{10}$ contains at most $\mathcal T\otimes\mathcal B$, $P_{10}$, $P_{16}$ and $P_{20}$.
	\item If the same symbol appears in several of these products, it denotes the same submodule of $\mathcal F$.
\end{enumerate}
\end{lem}
\noindent\emph{Proof.} (a) We count states. The bosonic part of $\mathcal T\otimes\mathcal B$ has the dimensions $7,9,23$ at the weights $4,5,6$. By \eqref{eq:dims343} there is no room for another module with states in $C$ of weight at most $5$, and at weight $6$ there is room for two states. We find a state $t_6\in C$ of weight $6$ with $L_0^et_6=\frac35t_6$ explicitly over $K$. The equations are proved with the third fact before Theorem~\ref{thm:size}: the residuals vanish modulo primes with the product $10^{56.0}$ and are bounded by $10^{42.8}$. Since $\mathcal T\otimes\mathcal B$ has no such state, $t_6$ belongs to another module. Its lowest state must have the $f$-weight $6-\frac35=\frac{27}5$, because otherwise the module would contain states in $C$ of weight at most $5$. So the module is $Q_6$. It has two states of weight $6$, $t_6=\sigma_{3/5}\otimes v_{27/5}$ and $z_6=(G_{5/2})_{(1)}\psi_{11/2}$, and these fill the room.

(b) At larger weights we use the associativity of operator products, as in the conformal bootstrap. Consider the four-point function
\begin{equation}
	\langle t_6|\,t_6(1)\,t_6(z)\,|t_6\rangle=z^{-12}\sum_M(c_M)^2\,F_M(z),
	\label{eq:fourpoint343}
\end{equation}
where $M$ runs over the modules in $\mathcal F$, $c_M$ is the coefficient of $p_w$ or $t_w$ in the product of $t_6$ with itself, and $F_M$ is the contribution of $M$ for $c_M=1$. We normalize all $p_w$ and $t_w$ to length $1$ and choose them invariant under $\phi'$. Then the $c_M$ are real and their squares are not negative. Two facts determine these squares.
\begin{itemize}[itemsep=2pt,topsep=4pt]
	\item The functions $F_M$ are known. $F_M$ is the product of a conformal block of the tricritical Ising model and one of $\mathcal B$. The second one follows from the matrix elements $\langle v|o(u)|v'\rangle$, where $u\in \mathcal B(y)$, and $v$ and $v'$ are lowest states of modules of $\mathcal B$ on the curve \eqref{eq:zero343}. Here $o(u)$ is the mode of $u$ that maps the weight of $v'$ to that of $v$. These numbers satisfy linear relations like \eqref{eq:zhu} \cite{FrenkelZhu:1992}. We solve these relations and find that the solution is unique up to a factor if $u$ is created from $v_y$ by an even number of fermionic modes, and zero if this number is odd. So modules with half-integer $w$, where $p_w$ and $t_w$ are fermionic, do not contribute to the products of $t_6$ and $p_{10}$, and $w$ is an integer below. For the product of a state with itself $w$ is even.
	\item The left-hand side does not change if two of the four states are exchanged. It is a rational function of $z$ with poles of bounded order at $0$, $1$ and $\infty$, so it depends on finitely many parameters.
\end{itemize}
Comparing powers of $z$, we obtain linear equations for the parameters and the $(c_M)^2$. We add those for the four-point functions in which one state is replaced by a state created with the modes of $e$. Through weight $14$ these are $45$ equations for $14$ parameters and $9$ squares, and their rank is $22$. So the solutions form a line. On this line all squares are non-negative at only one point, which we compute exactly over $\Q$. There the coefficient $c_t$ of $t_6$ itself satisfies $c_t^2=\frac{235465682816}{4334674875}$, and besides $\mathcal T\otimes\mathcal B$ and $Q_6$ only $P_{10}$ and $Q_{14}$ have non-zero squares. The equations through weight $20$ again have only one such solution, with the same values, and the only new non-zero squares belong to $P_{16}$, $Q_{18}$, $Q_{20}$ and $P_{20}$. Let $P_{10}\subset\mathcal F$ be the module generated by the corresponding part of the product. In the same way we treat the four-point functions with one, two or four states $p_{10}$ and the others $t_6$ through weight $20$. If $\mathcal F$ contains several copies of $P_w$, let $c$ and $c'$ be the vectors of the coefficients of $t_6\times t_6$ and $p_{10}\times p_{10}$ along these copies. The functions with four $t_6$, with two and with four $p_{10}$ depend on $c\cdot c$, $c\cdot c'$ and $c'\cdot c'$. For two or four $p_{10}$ the solution is unique if we require that squares are non-negative and that $(c\cdot c')^2\le(c\cdot c)(c'\cdot c')$. For one $p_{10}$ it is unique up to a common factor. This gives the lists in (b). For whole modules it is enough to consider the products of $t_6$ and $p_{10}$, because each of these states generates its module.

(c) For $w=10,16,20$ we find exactly $(c\cdot c')^2=(c\cdot c)(c'\cdot c')$. So $c$ and $c'$ are parallel, and both products contain the same copy. The same equality holds for $t_6\times t_6$ and $p_{10}\times t_6$ along $Q_{14}$, $Q_{18}$ and $Q_{20}$. Here the common factor left open in (b) is fixed by this equality for the unique $Q_6$.\qed

\noindent We can now choose generators. In a module $M$ of $\mathcal T\otimes\mathcal B$, all states $a_{(-n)}m$ with $m\in M$, $n\ge1$ and $a\in\mathcal T\otimes\mathcal B$ of positive weight, and all $L_{-1}m$, are created from states of smaller weight. We call their span the \emph{reducible part} of $M$. Only the states outside it can require new generators. In the same way we define the reducible part of a module $\mathcal B(y)$ of $\mathcal B$. A rank computation modulo two primes shows that in the modules of \eqref{eq:content343}, through weight $20$, $\mathcal B(y)$ is spanned by its reducible part and only four states: $v^0=v_y$ and three states $v^{1/2},v^{3/2},v^2$, whose weights are larger by the number written above. The products below have weight at most $20$. We take $v^{1/2}=(G_{5/2})_{(1)}v_y$ and choose the last two such that $L_1^f$ and $L_2^f$ annihilate them. For $Q_6$ this gives the twelve states
\begin{equation}
	\{\sigma_{1/10},\ \sigma_{3/5},\ L_{-1}^e\sigma_{1/10}\}\otimes\{v^0,v^{1/2},v^{3/2},v^2\}\qquad\text{with }v^0=v_{27/5},
	\label{eq:basic343}
\end{equation}
which include $\psi_{11/2}=\sigma_{1/10}\otimes v^0$, $t_6=\sigma_{3/5}\otimes v^0$ and $z_6=\sigma_{1/10}\otimes v^{1/2}$ up to normalization. Let $\mathcal S$ be the set of the $21$ states
\begin{equation}
	e,\ G_{3/2},\ f,\ G_{5/2},\ W,\ Z,\ \Psi,\quad\text{the twelve states \eqref{eq:basic343}},\quad p_{10}\ \text{ and }\ p_{10}'=(G_{5/2})_{(1)}p_{10},
	\label{eq:gen343}
\end{equation}
and let $\mathcal F_{\mathcal S}\subset\mathcal F$ be the subalgebra that they generate.

\begin{lem}\label{lem:gen343}
$\mathcal F_{\mathcal S}$ is strongly generated by $\mathcal S$.
\end{lem}
\noindent\emph{Proof.} We apply Lemma~\ref{lem:strong}, whose proof also holds for superalgebras. Let $X_0$ be the set $\mathcal S$ without $p_{10}$ and $p_{10}'$. These two states are, up to states created from smaller weights, multiples of $(\psi_{11/2})_{(0)}\psi_{11/2}$ and $(\psi_{11/2})_{(0)}z_6$, which gives condition (b) of that lemma. For (a) we have to write the products $a_{(n)}b$ with $n\ge0$, $a\in X_0$ and $b\in\mathcal S$ as combinations of monomials in $\mathcal S$ with negative modes. They have weight at most $16$ in $Q_6\times Q_6$ and at most $18$ in $P_{10}\times Q_6$, so \eqref{eq:content343} tells us in which modules they lie. The reducible parts of these modules cause no difficulty, by induction on the weight, and the other states of $\mathcal T\otimes\mathcal B$ and $Q_6$ belong to $\mathcal S$. In $P_{10}$, $P_{16}$, $Q_{14}$ and $Q_{18}$ finitely many states remain, those built from $v^0,\dots,v^2$ as in \eqref{eq:basic343}. We show that they are reached by monomials $a_{(-n)}b$ with $n\ge1$, where $a$ and $b$ are taken from
\begin{equation}
	\sigma_{1/10}\otimes v^0,\quad\sigma_{1/10}\otimes v^{1/2},\quad\sigma_{3/5}\otimes v^0,\quad\sigma_{3/5}\otimes v^{1/2},\quad p_{10},\quad p_{10}' .
	\label{eq:six343}
\end{equation}
For each weight we form the matrix of the components of these monomials along the states in question. The entries are the matrix elements that we used for \eqref{eq:fourpoint343}, multiplied by factors that are not zero because the modules occur in \eqref{eq:content343}. The matrices have full rank modulo two primes, hence also over the number field, and so all states are reached. Up to weight $16$, the first four states in \eqref{eq:six343} are enough. In the same way, the monomials with $a\in\{p_{10},p_{10}'\}$ and $b$ one of the first four states in \eqref{eq:six343} reach the states of this form in $Q_{18}$ and $Q_{20}$ up to weight $20$.\qed

\subsubsection*{Finiteness}

Let $U_{\mathcal S}\subset U$ be the space of states of integer weight in $V_{\Z^4}\otimes\mathcal F_{\mathcal S}$, with the eight free fermions of $V_{\Z^4}$. By Lemma~\ref{lem:gen343} it is strongly generated by finitely many states: the currents, the products of a free fermion with a fermionic element of $\mathcal S$, the bosonic elements of $\mathcal S$, and the states $b_{(-1)}b'$ with fermionic $b,b'\in\mathcal S$. The states $b_{(-n)}b'$ with $n\ge2$ are not needed. If $\varphi_1$ is one of the free fermions, they are the leading parts of $(\varphi_1b)_{(1-n)}(\varphi_1b')$, as in \eqref{eq:cproduct}.

\begin{thm}\label{thm:finite343}
$U_{\mathcal S}$ is $C_2$-cofinite, and so is $U$.
\end{thm}
\noindent\emph{Proof.} We first reduce the statement for $U_{\mathcal S}$ to the part that commutes with the currents $D_{4,1}$. This is the bosonic part $C_{\mathcal S}$ of $\mathcal F_{\mathcal S}$. By Lemma~\ref{lem:charged} with $B=D_{4,1}$ it is enough that $C_{\mathcal S}/I$ has finite dimension, where $I$ is spanned by $C_2(C_{\mathcal S})$ and the $b_{(-n)}b'$ with fermionic $b,b'\in\mathcal F_{\mathcal S}$ and $n\ge2$. (In the lemma $\nu_v=1$, because the lowest weight of $L(v)$ is $\frac12$.) This quotient is a finitely generated commutative algebra with the product $a_{(-1)}a'$, so it has finite dimension if every homomorphism $\eta:C_{\mathcal S}/I\to\C$ vanishes on all states of positive weight. We regard $\eta$ as a function on $C_{\mathcal S}$. By the proof of the lemma, $C_{\mathcal S}/I$ is also the quotient of $U_{\mathcal S}/C_2(U_{\mathcal S})$ by an ideal of nilpotent elements, where a state is mapped to its part in $C$. So we can also evaluate $\eta$ on $U_{\mathcal S}$. It satisfies \eqref{eq:eta343}, that is, it is multiplicative and vanishes on $a_{(-n)}a'$ with $n\ge2$ and on $b_{(-n)}b'$ with $n\ge1$. This follows from the definition of $I$, except for the third equation with $n=1$. There $b_{(-1)}b'$ is the part in $C$ of $(\varphi_1b)_{(0)}(\varphi_1b')$, up to a sign. This is a bracket of states that are charged under $D_{4,1}$. Their classes are nilpotent, brackets with nilpotent elements are nilpotent, and a homomorphism to $\C$ vanishes on nilpotent elements. So if the class of $a\in C_{\mathcal S}$ is nilpotent,
\begin{equation}
	\eta(a_{(-n)}x)=0\qquad\text{for all }n\ge0\text{ and }x\in C_{\mathcal S}.
	\label{eq:nil343}
\end{equation}
This applies to $a=e$, because the tricritical Ising model is $C_2$-cofinite.

The main step is to show that $\eta(f)=0$. Suppose that this is false. If we multiply $\eta(a)$ by $\kappa^w$ for all $a$ of weight $w$, with a fixed $\kappa\ne0$, we obtain another homomorphism, so we may assume $\eta(f)=1$. The values of $W$ and $Z$ then follow from relations in $\mathcal B$. In $\widehat{\mathcal B}$ the two states
\begin{equation}
	\hat f^{\,3}\bigl(\widehat W+\tfrac{22725}{244}\,\hat f^{\,2}\bigr)^3,\qquad\bigl(\widehat Z-\tfrac{516425625}{7442}\,\hat f^{\,3}\bigr)^3,
	\label{eq:w18}
\end{equation}
where all products are $a_{(-1)}b$, lie in $C_2(\widehat{\mathcal B}^+)$ (verified exactly at weight $18$). By Lemma~\ref{lem:B343} the same holds for $f$, $W$ and $Z$, and \eqref{eq:etaW343} follows.

Now we determine $\eta$ on the modules $\mathcal T\otimes\mathcal B$, $P_{10}$ and $Q_6$. By \eqref{eq:eta343} and \eqref{eq:nil343} $\eta$ vanishes on every state of the form $a_{(-n)}x$ with $a=e$ and $n\ge0$, or with $a=G_{3/2},G_{5/2},\Psi$ and $n\ge1$, because the last three are fermionic. So on $\mathcal T\otimes\mathcal B$ only monomials in $f$, $W$ and $Z$ contribute, and $\eta$ is determined by \eqref{eq:etaW343}. On $P_{10}$ and $Q_6$ what remains is $\eta(\id\otimes u)$ and $\eta(\sigma_{3/5}\otimes u)$ with bosonic $u$, and $\eta(\sigma_{1/10}\otimes u)$ with fermionic $u$, where $u$ belongs to $\mathcal B(10)$ or $\mathcal B(\frac{27}5)$ and its lowest state counts as bosonic. These are linear functions of $u$, and by \eqref{eq:eta343} and \eqref{eq:nil343} each such function $\ell$ satisfies
\begin{equation*}
	\ell(a_{(-1)}u)=\eta(a)\,\ell(u),\qquad\ell(a_{(-n)}u)=0\ \ (n\ge2),\qquad\ell(L_{-1}^fu)=0\qquad\text{for }a\in\{f,W,Z\}.
\end{equation*}
So it is determined by its values on $v^0$ and $v^2$ for bosonic $u$, and on $v^{1/2}$ and $v^{3/2}$ for fermionic $u$. The same state can often be written in several ways, and this gives linear relations between these values. We compute them modulo primes, where the number of solutions is an upper bound for the true number. They determine $\ell(v^2)$ by $\ell(v^0)$ and force $\ell(v^{1/2})=\ell(v^{3/2})=0$. Hence $\eta$ is determined on $P_{10}$ by $\eta(p_{10})$ and on $Q_6$ by $\eta(t_6)$. In particular $\eta(z_6)=\eta(\sigma_{1/10}\otimes v^{1/2})=0$.

With this we evaluate the three products in \eqref{eq:products343}. They have weight $12$, so by \eqref{eq:content343} they have components only in $\mathcal T\otimes\mathcal B$, $P_{10}$ and $Q_6$. We compute them from the matrix elements used for \eqref{eq:fourpoint343} and apply $\eta$. Let $P$ and $T$ be the contributions of $P_{10}$ and $Q_6$ to $\eta\bigl((t_6)_{(-1)}t_6\bigr)$. They are multiples of $\eta(p_{10})$ and $\eta(t_6)$, and for $T$ this multiple is $\frac{20825}{129688}\,c_t$, where $c_t$ is the coefficient of $t_6$ found in the proof of Lemma~\ref{lem:content343}. So $\eta(t_6)^2=\frac{119991}{168070}\,T^2$, and the equations \eqref{eq:eta123} are
\begin{equation}
	\begin{aligned}
		\tfrac{299196179}{6353123480}+P-T&=0,\\
		1-\tfrac{40434454388460}{2148094927367}\,P-\tfrac{133885724217520}{15036664491569}\,T&=0,\\
		\tfrac{299196179}{6353123480}+P+T&=\tfrac{119991}{168070}\,T^2 .
	\end{aligned}
	\label{eq:etaexact}
\end{equation}
By the first two $T=\frac{2857346065}{41997169976}$, but by the first and the third $T=0$ or $T=\frac{336140}{119991}$, a contradiction. The coefficients were reconstructed from residues modulo eleven primes, and the contradiction holds modulo each of them. Hence $\eta(f)=0$.

It remains to show that $\eta$ vanishes on the other generators. For $Z$ it follows from \eqref{eq:w18}. For $W$ we use that $\widehat W_{(-1)}\widehat W_{(-1)}\widehat W$ is a combination of states in $C_2(\widehat{\mathcal B}^+)$, $\hat f_{(-1)}\widehat{\mathcal B}^+$ and $\widehat Z_{(-1)}\widehat{\mathcal B}^+$, which we verify exactly. So $\eta(W)^3=0$. Since $\eta$ was arbitrary, the classes of $e,f,W,Z$ are nilpotent. With \eqref{eq:eta343} and \eqref{eq:nil343} it follows that $\eta$ vanishes on all states of positive weight in $\mathcal T\otimes\mathcal B$, on the reducible part of every module, and on $L_{-1}^e\sigma_{1/10}\otimes u=e_{(0)}(\sigma_{1/10}\otimes u)$. In $P_w$ and $Q_w$ this leaves only the bosonic states among
\begin{equation}
	\id\otimes v^j\in P_w,\qquad\sigma_{1/10}\otimes v^j,\ \sigma_{3/5}\otimes v^j\in Q_w,\qquad j=0,\tfrac12,\tfrac32,2,
	\label{eq:left343}
\end{equation}
which we call the \emph{remaining} states of these modules.

In $Q_6$ the remaining states are $t_6$, $z_6$, $\sigma_{1/10}\otimes v^{3/2}$ and $\sigma_{3/5}\otimes v^2$, of weights $6,6,7,8$. For $t_6$ and $z_6$ we consider $(\psi_{11/2})_{(-2)}\psi_{11/2}$ again. Its weight is $12$, and the only remaining state of weight $12$ in $\mathcal T\otimes\mathcal B$, $Q_6$ and $P_{10}$ is $\id\otimes v^2\in P_{10}$. It occurs in this product with a non-zero coefficient (verified exactly). Since $\eta$ vanishes on the product, $\eta(\id\otimes v^2)=0$. Now $\eta$ vanishes on all states of weight $12$ in the three modules. The products of $t_6$ and of $z_6$ with themselves are such states, so $\eta(t_6)=\eta(z_6)=0$. The products of the other two states with themselves have the weights $14$ and $16$, where only $Q_{14}$ and $P_{16}$ have remaining states. By the proof of Lemma~\ref{lem:gen343} these are combinations of monomials $a_{(-n)}b$, up to states on which $\eta$ vanishes, and at these weights the first four states in \eqref{eq:six343} suffice for $a$ and $b$. Their weights add up to at most $13$, so $n\ge2$, and $\eta$ vanishes on the monomials by \eqref{eq:eta343}.

Only $p_{10}$ is left. Its product with itself has weight $20$. By Lemma~\ref{lem:content343}(b) the only remaining state that can occur there is $p_{20}$, so $\eta(p_{10})^2$ is a multiple of $\eta(p_{20})$. The product $(t_6)_{(-9)}t_6$ also has weight $20$ and contains $p_{20}$ with a non-zero coefficient. By \eqref{eq:eta343} $\eta$ vanishes on it. Its other remaining states lie in $Q_{18}$ and $Q_{20}$. By the end of the proof of Lemma~\ref{lem:gen343} they are combinations of monomials $a_{(-n)}b$, where $a$ is $p_{10}$ or $p_{10}'$ and $b$ has weight at most $\frac{13}2$. Then $n\ge4$, and $\eta$ vanishes on them. So $\eta(p_{20})=0$ and $\eta(p_{10})=0$. By Lemma~\ref{lem:content343}(c), $P_{20}$, $Q_{18}$ and $Q_{20}$ are the same submodules in all these products. This proves that $U_{\mathcal S}$ is $C_2$-cofinite.

Since $e,f\in\mathcal S$, $U_{\mathcal S}$ has the same stress tensor as $U$. As a unitary module of $U_{\mathcal S}$, $U$ is a direct sum of irreducible ones. There are only finitely many irreducible modules, and each occurs finitely often, because $U$ has finitely many states at each weight. So $U$ is $C_2$-cofinite \cite{AbeBuhlDong:2004}, and with Theorem~\ref{thm:double} we obtain part (ii) of Theorem~\ref{thm:ex343}.\qed

\subsubsection*{Modules and Characters}

To identify the modular datum we need the number of irreducible modules of $U$. It is easier to count those of $\mathcal F$, which has few generators, and we first show that the two numbers agree. $\Z_2\times\Z_2$ acts on the four parts of \eqref{eq:U343} by signs, and the fixed points are $D_{4,1}\otimes C$. So this algebra, and with it $C$, is rational and $C_2$-cofinite \cite{Miyamoto:2015,McRae:2021rat}. Since $D_{4,1}$ and $C$ are glued to $U$, every irreducible module $j$ of $U$ has the form $\bigoplus_aL(a)\otimes C_{j,a}$, and the $C_{j,a}$ are all irreducible modules of $C$, without repetition \cite{CreutzigKanadeMcRae:gluing,Mueger:2003}. The fields of $C_v$ exchange $C_{j,0}$ with $C_{j,v}$ and $C_{j,s}$ with $C_{j,c}$, and their modes change the weight by half-integers only in the first case. So the irreducible Neveu--Schwarz modules of $\mathcal F$ are the $C_{j,0}\oplus C_{j,v}$, one for each $j$, if we do not distinguish modules that differ only in which states are called fermionic. By (ii) they are contained in $H$ and unitary.

\begin{lem}\label{lem:twelve343}
$\mathcal F_{\mathcal S}=\mathcal F$, and $\mathcal F$ has at most twelve irreducible Neveu--Schwarz modules, up to the choice of the fermionic states. They are contained in the list of Table~\ref{tab:types343}.
\end{lem}
\noindent\emph{Proof.} We first describe the possible lowest states. Let $M$ be an irreducible unitary Neveu--Schwarz module of $\mathcal F_{\mathcal S}$, and let $\Omega$ be its space of lowest states. It is irreducible under the zero modes of the bosonic elements of $\mathcal S$ and determines $M$ \cite{KacWang:1994}. $\Omega$ is spanned by lowest states of $\mathcal T\otimes\mathcal B$. Each of these has a type $(h_e,y)$, where $h_e\in\{0,\frac1{10}\}$ is its weight for $\mathcal T$ and $y$ its weight for $\mathcal B$. If $y$ belongs to a special module, we say so. The type fixes the zero modes of $e,f,W,Z$. By the fusion rules of the tricritical Ising model the zero modes of $p_{10}$ and $t_6$ do not change $h_e$, that of $t_6$ vanishes for $h_e=0$, and that of $z_6$ exchanges the two values of $h_e$. (It vanishes between two states on the curve \eqref{eq:zero343}, because $z_6$ contains one fermionic mode, but it need not vanish if one of them belongs to a special module, which is itself created by such a mode.) The zero modes of the other states in $P_{10}$ and $Q_6$ are known multiples of these three, because their matrix elements satisfy the linear relations used for \eqref{eq:fourpoint343}, which have at most one solution up to a factor. The same relations show that the zero modes of $p_{10}$ and $t_6$ do not connect different types.

Next we derive the equations \eqref{eq:five343}. By \eqref{eq:zhu} and \eqref{eq:content343}, $o(t_6)\,o(b)$ with $b\in Q_6$ is the zero mode of a state in $\mathcal T\otimes\mathcal B$, $Q_6$, $P_{10}$ and $Q_{14}$. We take for $b$ the state $t_6$, three states of the form $(L_{-1}^e)^kt_6+\cdots$ with $k=1,2,3$, and one of the form $\sigma_{3/5}\otimes(W_{(1)}v^0+\cdots)$ of weight $8$, where the dots stand for terms with $L_{-1}$ or $L_{-2}^f$ that make $L_1$ vanish on the state. Since $o(b)$ is a known multiple of $o(t_6)$, this gives five equations of the form \eqref{eq:five343} for $x_{10}$, $x_6$ and $x_{14}$, which are $o(p_{10})$, $o(t_6)$ and $o(t_{14})$ multiplied by the coefficients of $p_{10}$, $t_6$ and $t_{14}$ in the product of $t_6$ with itself. The sixth equation expresses $o(z_6)^2$ by $1$, $x_{10}$ and $x_6$.

We solve the equations modulo the prime $2096221$. For $h_e=\frac1{10}$ the determinant of the five equations is a polynomial of degree $12$ in $y$, and it has seven zeros modulo this prime, the residues of $\frac1{35},\frac4{35},\frac9{35},\frac25,\frac{29}{35},\frac35,\frac{46}{35}$. For $h_e=0$ only the unknown $x_{10}$ is left, so all $2\times2$ minors of the equations must vanish, and their common zeros are the residues of $0,\frac2{35},\frac15,\frac37,\frac{32}{35}$. All these zeros are simple, for the determinant and for the greatest common divisor of the minors. For the special modules the coefficients are numbers, and both of them, with $y=\frac1{10}$ and $y=\frac12$, have solutions for both values of $h_e$. In each case the homogeneous linear equations for $(1,x_{10},x_6,x_{14},x_6^2)$ have a one-dimensional space of solutions, except for the special module with $y=\frac1{10}$ and $h_e=\frac1{10}$, where the dimension is two. The equations also hold if the zero modes are matrices on the states of one type. Since the first component is the identity and the space of solutions has dimension at most two, these matrices commute. We distinguish two cases.
\begin{itemize}[itemsep=2pt,topsep=4pt]
	\item If $o(z_6)=0$ on $\Omega$, then all zero modes commute, and $\Omega$ consists of one state. The sixth equation with $o(z_6)^2=0$ removes $h_e=0$ with $y=\frac15$ or the special $y=\frac12$, and $h_e=\frac1{10}$ with $y=\frac25,\frac{29}{35},\frac35,\frac{46}{35}$. Ten types are left, each with a one-dimensional space of solutions.
	\item If $o(z_6)\ne0$, it connects two types with different $h_e$ and the same weight $h_e+y$. Among the solutions there are only two such pairs, those in the ninth and tenth column of Table~\ref{tab:types343}. The equations for both states together have a one-dimensional space of solutions, and these two states span $\Omega$.
\end{itemize}
The first component of a solution must be $1$, so a one-dimensional space of solutions gives at most one module. This makes at most twelve modules.

To justify the computation modulo a prime, we have to show two things. First, $y$ must have a residue, that is, it must be rational with a denominator that the prime does not divide. The dimension of a space of solutions can only become larger modulo the prime, so then our bounds are valid. For the modules of $\mathcal F$ in $H$, $h_e+y$, and hence $y$, is rational because $C$ is rational \cite{DongLiMason:2000}. The integer combinations of products of the $\e^\beta$ are closed under all modes \cite{Borcherds:1986,FrenkelLepowskyMeurman:1988}, and the common denominator of the coordinates of $f$ is $2^53^65^47^4$. So the eigenvalues of $f_{(1)}$ on $H$ become algebraic integers after multiplication by this number, and only $2,3,5,7$ can divide the denominator of $y$. Second, $y$ must be the fraction in the table. Another value with the same residue would give a double zero modulo the prime, but all zeros are simple. So it is enough that the fraction occurs:
\begin{itemize}[itemsep=2pt,topsep=4pt]
	\item For the special modules $y$ is exactly $\frac1{10}$ or $\frac12$. In each of the two pairs one state is of this kind, and the other one has the same weight $h_e+y$, so its $y$ is exactly $\frac15$ or $\frac25$.
	\item The value $y=0$ occurs for $\mathcal F_{\mathcal S}$ itself. For each of the other six types we find explicitly a lowest state of a module of $\mathcal F$ with exactly this $y$, in $V_{\Lambda_+}$ or in a module $V_{\Lambda_++b}$ with $b$ in the dual lattice of $D_4''$. These states are common eigenstates of $e_{(1)}$ and $(\omega_C)_{(1)}$, computed exactly over $K$. For $h_e+y<\frac12$ such an eigenstate is a lowest state, since a lowering mode would create a state of negative weight. For $\frac{32}{35}$ the only weight that could be reached is $\frac{32}{35}-\frac12$, and this eigenvalue does not occur.
\end{itemize}

Finally, suppose that $\mathcal F_{\mathcal S}\ne\mathcal F$. The orthogonal complement of $\mathcal F_{\mathcal S}$ in $\mathcal F$ is a unitary module of $\mathcal F_{\mathcal S}$ with weights in $\frac12\Z$, so $y$ is rational and has a residue, and the irreducible parts are in our list. But the only weights $h_e+y$ in the list that lie in $\frac12\Z$ are $0$ and $\frac12$. The only state of weight $0$ in $\mathcal F$ is the vacuum, which lies in $\mathcal F_{\mathcal S}$, and there is none of weight $\frac12$. So $\mathcal F_{\mathcal S}=\mathcal F$.\qed

\noindent We can now prove part (iii) of Theorem~\ref{thm:ex343}. By the lemma $U$ has at most twelve modules. On the $42$ currents of $D_{4,1}'\otimes G_{2,1}$ the operator $(\omega_C)_{(1)}$ has the eigenvalues $\frac2{35}$ and $\frac37$, among others. As explained in Section~\ref{sec:ex-343}, they are therefore lowest weights of modules of $U$, and by Hypothesis~\ref{hyp:atlas} the modular datum is that of \cand{341}. It has eleven modules, of which one has lowest weight $\frac35$ modulo $1$ and none $\frac1{10}$ modulo $1$. The lowest weights for $U$ are $h_e+y$ or $h_e+y+\frac12$, so the possibilities with $h_e+y=\frac1{10}$ and $h_e+y=\frac35$ would both lead to it. The first one occurs, because $(\omega_C)_{(1)}$ has the eigenvalue $\frac1{10}$ on some states of weight $\frac12$ in $L'(v)$. This excludes the last column of Table~\ref{tab:types343}.

For the characters we use the method of Appendix~\ref{app:errors}. All lowest weights except that of $U$ are positive, so the characters lie in a space of modular functions with known leading powers of $q$. Its dimension is at most two, and the first two coefficients of the vacuum character, $1$ and $28$ by (i), determine an element. The characters of \cand{341} lie in the same space and also begin with $1$ and $28$, so they are the characters of $U$.\qed

\subsection{Details of the Constructions of Nos.~359 and~360}\label{app:ex361}

We prove the following theorem on the VOAs $U$ and $U^{\mathrm c}$ of Section~\ref{sec:ex-pair}, with $H=V_{E_8}\otimes V_{E_8}$.

\begin{thm}\label{thm:ex361}
Let $\Psi_\pm\in H$ be the states given in the GitHub repository, and let $W$, $U$ and $U^{\mathrm c}$ be defined by \eqref{eq:def361}.
\begin{enumerate}[label=(\roman*),itemsep=2pt,topsep=4pt]
	\item $U$ and $U^{\mathrm c}$ are unitary VOAs with $c=8$ and each other's commutants in $H$. Their currents are $A_{3,1}\oplus\mathfrak u(1)$ and $B_{4,1}\oplus\mathfrak u(1)$, and $\dim U_w=1,16,89,640$ for $w\le3$.
	\item Under Hypothesis~\ref{hyp:kernels}, $U$ is strongly generated by $538$ states of weight at most five, and it is $C_2$-cofinite and rational. It has exactly twelve irreducible modules. All of them are unitary and contained in $H$, and all except $U$ have positive lowest weight.
	\item Under Hypotheses~\ref{hyp:atlas} and~\ref{hyp:kernels}, $U$ has the modular datum and the characters of \cand{359}, and the modules $M_i'$ of $U^{\mathrm c}$ in \eqref{eq:H361} have the characters of \cand{360}.
	\item Under Hypotheses~\ref{hyp:atlas}, \ref{hyp:commutant} and~\ref{hyp:kernels}, $U^{\mathrm c}$ is $C_2$-cofinite and rational, the $M_i'$ are its irreducible modules, and it has the modular datum of \cand{360}.
\end{enumerate}
\end{thm}

\noindent The first part below proves (i). The second describes the linear equations to which Hypothesis~\ref{hyp:kernels} refers. Then we prove (ii) in three steps: strong generators (Lemma~\ref{lem:gen361}), $C_2$-cofiniteness (Lemma~\ref{lem:c2361}) and modules (Lemmas~\ref{lem:atmost361} and~\ref{lem:twelve361}). The last part proves (iii) and (iv).

\subsubsection*{Construction and Inner Product}

We first fix the coordinates. The $16$ free fermions of the first $V_{E_8}$ correspond to the sublattice $D_8\supset D_4\oplus D_4'$ of the first $E_8$. The first eight fermions belong to $D_4$. The other eight have the momenta $\pm\delta_1,\dots,\pm\delta_4$, where the $\delta_i$ are orthonormal, and $\pm\delta_4$ belongs to the ninth and tenth fermion. The vector $\delta$ in \eqref{eq:beta361} is $\delta_1$, and $\alpha$ is a root of the second $E_8$. For the $\mathfrak{sl}_4$ of $U$ we take the subalgebra of the second $\mathfrak e_8$ that belongs to three consecutive simple roots orthogonal to $\alpha$, and for its $\mathfrak u(1)$ the current
\begin{equation}
	J_2=\beta_2(-1)\id,\qquad\beta_2=4(\delta_2+\delta_3)+\zeta,\qquad(\beta_2,\beta_2)=32+52=84 .
	\label{eq:beta2361}
\end{equation}
Here $\zeta$ is a vector of norm $52$ in the second $E_8$ that is orthogonal to $\alpha$ and to the three simple roots, and such that $\varpi+\frac14\zeta$ lies in $E_8$ for a weight $\varpi$ of a four-dimensional representation of $\mathfrak{sl}_4$. It is unique up to symmetries.

The states $\Psi_\pm$ lie in the lattice VOA of $D_4'\oplus E_8$, where $E_8$ is the second one, and their coordinates lie in $K=\Q(\sqrt2,\sqrt7,\sqrt{-3})$, a field of degree $8$. As in Section~\ref{sec:ex-pair} we define $\omega_{C'}$ by the second equation in \eqref{eq:Psi361}. Then $\omega_X=\omega_{C'}+\frac1{24}J_{(-1)}J$ should be the stress tensor of the part of $W$ that commutes with $\mathfrak{so}(9)$, with $c=\frac52+1=\frac72$. We verify exactly that this is so, with $(\omega_X)_{(1)}\Psi_\pm=2\Psi_\pm$ and $(\omega_X)_{(2)}\Psi_\pm=0$, and that $\Psi_\pm$ commute with $\mathfrak{so}(9)$, $\mathfrak{sl}_4$ and $J_2$ and satisfy \eqref{eq:Psi361}. Let $\omega_{B_4}$ be the stress tensor of $\mathfrak{so}(9)$ and $\omega^{\mathrm c}=\omega_{B_4}+\omega_X$. We also verify that the zero mode and the mode $L_{-1}$ of $\omega^{\mathrm c}$ act on all generators of $W$ as the weight and the derivative, and that $L_1\omega^{\mathrm c}=0$. So $\omega^{\mathrm c}$ is the stress tensor of $W$, with $c=\frac92+\frac72=8$, and $\omega_U=\omega_H-\omega^{\mathrm c}$ is that of $U$. The field $K$ can be embedded in $\C$ in eight ways. The statements below hold for each of them, and we fix one.

Next we need an inner product for which $U$ and $U^{\mathrm c}$ are unitary. Both \eqref{eq:kernel361} and Theorem~\ref{thm:double} require it. As in Appendix~\ref{app:subalgebra} an inner product on $H$ belongs to an antilinear symmetry $\phi'$, and we have to find one that maps $W$ to itself. Unlike before, we have to change the standard symmetry $\phi$ also by rotations that are generated by currents.

\begin{lem}\label{lem:unitary361}
There is a symmetry $g$ of $H$ such that $\phi'=g\phi g^{-1}$ satisfies $\phi'(W)=W$ and $\phi'(\omega^{\mathrm c})=\omega^{\mathrm c}$. With the inner product that belongs to $\phi'$, $U$ and $U^{\mathrm c}$ are unitary, \eqref{eq:kernel361} holds, and $U=\Com(U^{\mathrm c},H)$.
\end{lem}
\noindent\emph{Proof.} \emph{The condition on $g$.} We look for $g$ such that $\phi'$ exchanges $\Psi_+$ and $\Psi_-$ and preserves the span of the other generators of $W$. Let $g^*$ be the adjoint of $g$ for the inner product of $\phi$. We only use symmetries with $\phi g\phi^{-1}=(g^*)^{-1}$, which holds for exponentials of zero modes of currents. Then $\phi'=gg^*\phi$, and $\phi'(\Psi_+)=\Psi_-$ becomes
\begin{equation}
	\Psi_-=gg^*\,\phi(\Psi_+).
	\label{eq:gg361}
\end{equation}

\emph{The solution.} Two positive roots $\gamma_1,\gamma_2$ of $D_4'\oplus E_8$ are orthogonal to $\beta$, to $\beta_2$ and to the roots of $\mathfrak{sl}_4$. With explicit numbers $z_1,z_2\in K$ let $u=\exp(z_1\,\e^{\gamma_1}_{(0)})\exp(z_2\,\e^{\gamma_2}_{(0)})$. We verify exactly that $\Psi_-=u^*\,t\,u\,\phi(\Psi_+)$, where $t$ multiplies each state of momentum $\gamma$ by a number $t(\gamma)$ with $t(\gamma+\gamma')=t(\gamma)\,t(\gamma')$. Only $34$ momenta occur in $u\,\phi(\Psi_+)$. On these, $t$ is given by seven numbers in $\Q(\sqrt2,\sqrt7)$, its values on one of the momenta and on a basis of the lattice of their differences. All seven are positive in every embedding of $K$. So $t$ has a positive square root, and $g=u^*\,t^{1/2}$ satisfies \eqref{eq:gg361}.

\emph{The other generators} are $\mathfrak{so}(9)$, $J$ and $\mathbf9\otimes\e^{\pm\beta/2}$. The standard symmetry $\phi$ preserves their span, and $u$ and $u^*$ act on it as the identity, because the zero modes $\e^{\pm\gamma_i}_{(0)}$ annihilate it, which we verify exactly. The seven numbers do not determine $t$ completely, and we use this freedom. We write $t=\exp(s_{(0)})$ with a real combination $s$ of the free bosons and require $s=s'+s''$, where $s'$ is orthogonal to the momenta of these generators, and $s''$ is one of the currents in $\mathfrak{so}(9)\oplus\C J$. Then $t^{1/2}$ preserves the span, because $s'_{(0)}$ annihilates it and $s''_{(0)}$ maps it to itself. The conditions on $s'$ and $s''$ are real linear equations, and we verify that they can be solved for any seven prescribed positive numbers. So $\phi'(W)=W$.

\emph{The stress tensor.} Both $\omega^{\mathrm c}$ and $\phi'(\omega^{\mathrm c})$ are stress tensors of $W$, so their difference $d$ satisfies $d_{(0)}=0$ on $W$ and $L_1d=0$. Exchanging the two factors we obtain $0=d_{(0)}\omega^{\mathrm c}=-L_{-1}d+L_{-1}(2d)-\frac12L_{-1}^2L_1d=L_{-1}d$. Only multiples of the vacuum have vanishing derivative, so $d=0$.

\emph{Conclusion.} Since $\phi'$ preserves $W$, it preserves $U$ and $U^{\mathrm c}$, and both are unitary as in Lemma~\ref{lem:exunitary}. The zero modes $\omega^{\mathrm c}_{(1)}$ and $(\omega_U)_{(1)}$ are self-adjoint without negative eigenvalues. As before \eqref{eq:kernel343}, a state that one of them annihilates is also annihilated by the mode $L_{-1}$ of the same stress tensor, so it commutes with $W$ or with $U$, respectively, by the argument after \eqref{eq:vacuumlike}. This is \eqref{eq:kernel361}. Finally, $\Com(U^{\mathrm c},H)$ contains $U$, and it is contained in $\Com(W,H)=U$ because $W\subset U^{\mathrm c}$.\qed

\noindent By \eqref{eq:kernel361} the dimensions at small weights are numbers of solutions of linear equations. The following ones do not need Hypothesis~\ref{hyp:kernels} and complete the proof of part (i).

\begin{lem}\label{lem:small361}
\begin{enumerate}[label=(\alph*),itemsep=2pt,topsep=4pt]
	\item $U_1=\mathfrak{sl}_4\oplus\C J_2$ and $U_1^{\mathrm c}=\mathfrak{so}(9)\oplus\C J$.
	\item $\dim U_w=1,16,89,640$ for $w\le3$, and $\dim U_4\ge3549$.
	\item All charges in $W$ under $J$ are even, but $U_4^{\mathrm c}$ contains states of charge $\pm1$ and $\pm3$. So $W\ne U^{\mathrm c}$.
\end{enumerate}
\end{lem}
\noindent\emph{Proof.} The $16$ currents in (a) commute with the generators of $W$, so they lie in $U$, and the $37$ currents lie in $W\subset U^{\mathrm c}$. For the upper bounds in (a) and (b) we solve \eqref{eq:kernel361} modulo a prime ideal by elimination. There are $16$ and $37$ solutions at weight one, and $89$ and $640$ for $U$ at the weights two and three. As explained before Theorem~\ref{thm:size}, the number of solutions modulo a prime is an upper bound.

For the lower bounds in (b) we take the $16$ currents, $8$ states of weight two and $38$ of weight three with coordinates in $K$, and show that they lie in $U$. For each such state $v$ we have to verify that $x_{(n)}v=0$ for $n\ge0$ and the generators $x$ of $W$. It is enough to take for $x$ a basis of $\mathfrak{so}(9)$, $J$, $\Psi_\pm$ and one state in each of the two spaces $\mathbf9\otimes\e^{\pm\beta/2}$, because $\mathfrak{so}(9)$ creates the others. These are $8776$ products. They vanish modulo all prime ideals above five primes whose product is larger than $10^{93.3}$. After multiplication by a common denominator, the product of the absolute values of a coordinate and its seven conjugates is at most $(10^{77.8})^8$. If it were not zero, it would be at least the eighth power of the product of the primes. So the products vanish exactly. With all their modes the $16+8+38$ states create spaces of the dimensions $1,16,89,640,3549$ at the weights $0,\dots,4$ modulo a prime ideal, and these are lower bounds.

For (c), the generators of $W$ have the charges $0$, $\pm4$ and $\pm6$. We find four states of weight four with the charges $\pm1$ and $\pm3$ in $H$ and verify exactly that $(\omega_U)_{(1)}$ annihilates them.\qed

\subsubsection*{The Linear Equations and the Hypothesis}

For part (ii) we need the solutions of $\omega^{\mathrm c}_{(1)}x=0$ in $H$ for weights up to six and in part for weight seven. In $H$, which has rank $16$, these systems are far too large, so we first reduce them to a lattice VOA of rank seven. The idea is that $U$ commutes with a lattice VOA of rank five and contains one of rank four, and that both can be split off.

\emph{Rank five.} $W$ contains the states $\e^{\eta\pm\beta/2}$ in $\mathbf9\otimes\e^{\pm\beta/2}$, where $\eta$ is the momentum of one of the first eight fermions. So $W$ contains the lattice VOA whose momenta are generated by $D_4$, $\beta$ and $\eta+\frac12\beta$, of rank five. $U$ commutes with it. Hence $U\subset V_L$, where $L$ is the lattice of all vectors in $E_8\oplus E_8$ that are orthogonal to these momenta. It has rank $11$ and determinant $12$.

\emph{Rank four.} Let $\Gamma\subset L$ be generated by the three simple roots of $\mathfrak{sl}_4$, by $\beta_2$ and by $\varpi+\frac14\beta_2$ with $\varpi$ as in \eqref{eq:beta2361}. The last vector has norm $\frac34+\frac{84}{16}=6$, and $\Gamma$ has determinant $21$. The four currents in the directions of $\Gamma$ lie in $U$ and commute with $W$. So the states of $W$ have no momentum in these directions and contain no modes of these currents. Hence $W$ commutes with all of $V_\Gamma$, that is, $V_\Gamma\subset U$.

\emph{What is left.} Let $\Gamma'$ be the lattice of the vectors in $L$ that are orthogonal to $\Gamma$. It has rank $11-4=7$. $L$ consists of $21$ cosets of $\Gamma\oplus\Gamma'$, one for each $a\in\Gamma^*/\Gamma\cong\Z_{21}$. We write $\Gamma'+a'$ for the coset of $\Gamma'$ that is combined with $\Gamma+a$. Then
\begin{equation}
	V_L=\bigoplus_{a\in\Z_{21}}V_{\Gamma+a}\otimes V_{\Gamma'+a'},\qquad U=\bigoplus_{a\in\Z_{21}}V_{\Gamma+a}\otimes C_a,\qquad C_a\subset V_{\Gamma'+a'} .
	\label{eq:dec361}
\end{equation}
Here $C=C_0$ is the commutant of $V_\Gamma$ in $U$. It has $c=8-4=4$, and we call its stress tensor $\omega_C$. The other $C_a$ are modules of $C$, as in \eqref{eq:BC}.

To find the equation for $C_a$, we decompose $\omega^{\mathrm c}$. $\omega_{B_4}$ is the sum of the stress tensors of nine free fermions. Those of the first eight and that of $J$ belong to the lattice VOA of rank five. The ninth is the stress tensor $\omega_I$ of an Ising model. So $\omega^{\mathrm c}$ is the sum of its stress tensor, of $\omega_I$ and of $\omega_{C'}$, with $5+\frac12+\frac52=8$. The first term acts as zero on $V_L$. Hence
\begin{equation}
	C_a=\{x\in V_{\Gamma'+a'}:\Delta x=0\},\qquad\Delta=(\omega_{C'}+\omega_I)_{(1)}.
	\label{eq:Delta361}
\end{equation}
Both stress tensors are known exactly: $\omega_{C'}$ is given by $\Psi_\pm$, and $\omega_I=\frac14\,\delta_4(-1)^2\id+\frac14(\e^{2\delta_4}-\e^{-2\delta_4})$ with $2\delta_4\in\Gamma'$. (In our coordinates $\e^{2\delta_4}(z)\,\e^{-2\delta_4}(0)=-z^{-4}(1+\cdots)$, which explains the sign. We verify exactly that this is the only stress tensor in $V_{\Gamma'}$ with $c=\frac12$ that commutes with $\omega_{C'}$.)

A state of $U$ of weight $w$ and momentum $\lambda\in\Gamma+a$ consists of modes of the four currents, $\e^\lambda$, and a state of $C_a$. So all states of $U$ follow from the solutions of $\Delta x=0$ at fixed weight in the $V_{\Gamma'+a'}$. To compute products in $U$ we need them as states of $V_L$. We obtain these states from the solutions in $V_{\Gamma'+a'}$ by writing the products $\e^\lambda\otimes x$ in the basis of $V_L$, or directly from the equations $\Delta x=0$ in $V_L$ at fixed weight and $\lambda$. Since the Weyl group of $\mathfrak{sl}_4$ permutes the $\lambda$, one of them in each orbit is enough.

We solve these systems modulo a fixed prime ideal $\mathfrak p$ above $p=2097097$, a prime that splits completely in $K$. Systems with at most $3000$ unknowns in $V_{\Gamma'+a'}$ and at most $2000$ in $V_L$ are solved by elimination. This includes all systems in $V_L$ with $w\le3$. For the larger ones we use the method of Wiedemann \cite{Wiedemann:1986}. For random vectors $v$ and $v'$ we compute the shortest linear recursion of the numbers $v'^{\rm T}\Delta^kv$, $k\ge0$. {The recurrence gives a candidate annihilating polynomial $z\,r(z)$ with $r(0)\ne0$. If $\Delta r(\Delta)=0$, then $r(\Delta)$ maps the full space onto $\ker\Delta$, on which it acts as multiplication by $r(0)$. We check $\Delta r(\Delta)u=0$ for each input $u$ used to produce a solution and record the span of the verified solutions.}

Hypothesis~\ref{hyp:kernels} refers to the systems that we solve in this way, with $\Delta$ as the matrix $N$:
\begin{itemize}[itemsep=2pt,topsep=4pt]
	\item[(1)] the systems $\Delta x=0$ in $V_{\Gamma'+a'}$ with more than $3000$ unknowns. There are $49$ for the weights $w\le6$ of $U$ and $21$ more for the part of $U_7$ that we need. The largest one has $330601$ unknowns;
	\item[(2)] the systems in $V_L$ with more than $2000$ unknowns for the states of weight four and five with fixed $\lambda$.
\end{itemize}
If we write the solutions in $V_{\Gamma'+a'}$, those of (1) and those found by elimination, as states of $V_L$, signs from the products of exponentials enter. Up to weight five we verified that the results solve the equations in $V_L$, that they are linearly independent, and that their number is the number of solutions found in the $V_{\Gamma'+a'}$. Whenever the equations in $V_L$ have at most $3000$ unknowns, elimination gives the same solutions. For higher weights this is the second part of the hypothesis.

{For each of the $49$ systems in (1) through weight six, four further tests with a new polynomial gave vectors in the span already found. To quantify this check, fix the computed span $W\subseteq\ker\Delta$ and the polynomial $r$ before drawing the test vectors. If $W\ne\ker\Delta$, then $\{u:r(\Delta)u\in W\}$ is a proper subspace of the input space, since $r(\Delta)$ acts by the non-zero scalar $r(0)$ on $\ker\Delta$. Four independent uniform inputs therefore all pass with probability at most $p^{-4}$, even if $\Delta r(\Delta)\ne0$. For one such batch per system, the union bound gives $49p^{-4}<10^{-15}$. The search for $W$ may be adaptive, but repeated validation batches would have to be counted separately.}

{For the $21$ systems at weight seven, at least four of the vectors found during each search were combinations of the others. We assign no error bound to these observations or to the signs in the transfer above weight five.} The systems of weight four in (2) give the same solutions as (1). For those of weight five we have no estimate.

We still have to pass from solutions modulo $\mathfrak p$ to states of $U$. There could be more solutions modulo $\mathfrak p$ than over $K$, but not if products of known states already give all of them.

\begin{lem}\label{lem:lift361}
Let $N_w$ be the number of independent solutions of $\omega^{\mathrm c}_{(1)}x=0$ modulo $\mathfrak p$ at weight $w$, and suppose that $\dim U_{w'}=N_{w'}$ for all $w'<w$.
\begin{enumerate}[label=(\alph*),itemsep=2pt,topsep=4pt]
	\item Every solution modulo $\mathfrak p$ of weight less than $w$ is the reduction of a state of $U$.
	\item If the products of weight $w$ of such solutions span a space of dimension $N_w$, then $\dim U_w=N_w$, and the corresponding products of states of $U$ span $U_w$.
\end{enumerate}
The same is true for the states of $U_w$ with fixed $\lambda$.
\end{lem}
\noindent\emph{Proof.} The states of $U_{w'}$ whose coordinates can be reduced modulo $\mathfrak p$ have reductions that form a space of dimension $\dim U_{w'}$, and all of them are solutions. This gives (a). By (a) the products in (b) are reductions of states in $U_w$. Ranks modulo $\mathfrak p$ are lower bounds, so these states span a space of dimension at least $N_w$. On the other hand $\dim U_w\le N_w$, because the number of solutions modulo $\mathfrak p$ is an upper bound.\qed

\subsubsection*{Strong Generators}

We choose strong generators of $U$ weight by weight. Let $\mathcal D_w\subset U_w$ be the span of the states $x_{(-n)}v$ with $n\ge1$, where $x$ is a generator of weight less than $w$ and $v\in U$. These states need no new generator. Let $X_w$ consist of states of $U_w$ with definite momentum $\lambda$ in the directions of $\Gamma$ whose reductions modulo $\mathfrak p$ are a basis of a complement of the reduction of $\mathcal D_w$. Together with $\mathcal D_w$ they span $U_w$, because ranks modulo $\mathfrak p$ are lower bounds. Let $X=X_1\cup\dots\cup X_5$.

\begin{lem}\label{lem:gen361}
Assume Hypothesis~\ref{hyp:kernels}. Then $\dim U_w$ and the numbers of elements of $X_w$ for $w\le6$ are those in \eqref{eq:gens361}. The states in $X$ strongly generate a VOA $Q\subseteq U$ with $Q_w=U_w$ for $w\le6$.
\end{lem}
\noindent\emph{Proof.} \emph{Dimensions.} Under the hypothesis the numbers $N_w$ of Lemma~\ref{lem:lift361} are those that \eqref{eq:gens361} gives for $\dim U_w$. By Lemma~\ref{lem:small361} $\dim U_w=N_w$ for $w\le4$. For the spaces of solutions modulo $\mathfrak p$ we compute that
\begin{equation}
	U_w=\mathcal D_w+\operatorname{span}\{x_{(0)}v:x\in X_2,\,v\in U_{w-1}\}\qquad\text{for }w=4,5 .
	\label{eq:b361gen}
\end{equation}
For $w=5$ this means that all solutions are products of solutions of smaller weight, so $\dim U_5=N_5$ by Lemma~\ref{lem:lift361}(b). The lemma also gives \eqref{eq:b361gen} over $K$ for both weights. At weight six the products $x_{(-n)}v$ with $x\in X$ and $n\ge1$ already span a space of dimension $N_6$. So $\dim U_6=N_6$, and no generator of weight six is needed. The ranks of the $\mathcal D_w$ modulo $\mathfrak p$ give the numbers of elements of the $X_w$. By induction on the weight, the states created from the vacuum by modes $x_{(-n)}$ with $x\in X$ and $n\ge1$ span $U_w$ for $w\le6$.

\emph{Choice of $X_0$.} It remains to show that the operator products of the states in $X$ close. Lemma~\ref{lem:strong} allows us to check only products $x_{(n)}x'$ with $x$ in a subset $X_0$, if its condition (b) holds: all other elements of $X$ are obtained from products $x_{(0)}x'$ with $x\in X_0$ of weight at least two, up to states created by generators of smaller weight. We want the elements of $X_0$ to have small weight. For the generators of weight four and five, \eqref{eq:b361gen} shows that $X_2$ is enough. Indeed, $v\in U_{w-1}$ is a combination of elements of $X_{w-1}$ and of states $x'_{(-n)}v'$ with $n\ge1$ and $x'\in X$ of smaller weight, and for the latter $x_{(0)}(x'_{(-n)}v')=(x_{(0)}x')_{(-n)}v'+x'_{(-n)}(x_{(0)}v')$ is created by states of weight less than $w$. At weight three, however, we find that $101$ of the $171$ generators are obtained in this way and $70$ are not. They are the lowest states of the summands $V_{\Gamma+a}\otimes C_a$ in \eqref{eq:dec361} that begin at weight three. So we have to include them in $X_0$. We include all $120$ generators of weight three whose $\lambda$ lies in the same Weyl orbits, and call this set $X_3'$. Then (b) holds for $X_0=X_1\cup X_2\cup X_3'$.

\emph{Closure.} Condition (a) of Lemma~\ref{lem:strong} requires that all $x_{(n)}x'$ with $x\in X_0$, $x'\in X$ and $n\ge0$ are combinations of states created by modes $x''_{(-n)}$ with $x''\in X$ and $n\ge1$. Their weight is at most $3+5-1=7$, and up to weight six we have just shown that all states of $U$ are such combinations. Weight seven only occurs for $x_{(0)}x'$ with $x\in X_3'$ and $x'\in X_5$. These products have $545$ values of $\lambda$, in $83$ Weyl orbits. For each of them we compute the number of solutions of weight seven, which requires the $21$ additional systems in (1), and find that it is equal to the rank of the products $x_{(-n)}v$ with $x\in X_1\cup X_2$ and $n\ge1$. By Lemma~\ref{lem:lift361}(b) these products span the states of $U_7$ with this $\lambda$. Since $v$ has weight at most six, they are again such combinations.\qed

\subsubsection*{$C_2$-Cofiniteness}

$Q$ is strongly generated by finitely many states and contains $V_\Gamma$, because $V_\Gamma$ is generated by states of weight one and three. So Lemma~\ref{lem:charged} reduces $C_2$-cofiniteness to the commutant of $V_\Gamma$. We need a slightly stronger version with one more relation for each pair of charged states.

\begin{lem}\label{lem:c2crit361}
Let $Q$ be a VOA that is strongly generated by finitely many states and contains a lattice VOA $V_\Gamma$. Decompose it as $Q=\bigoplus_aV_{\Gamma+a}\otimes C_a^Q$, let $C^Q=C^Q_0$, and let $\frac12\nu_a$ be the lowest weight of $V_{\Gamma+a}$. With the products $c_{(m)}c'$ of \eqref{eq:cproduct} let
\begin{equation}
	I'=C_2(C^Q)+\operatorname{span}\bigl\{c_{(m)}c':\ c\in C_a^Q,\ c'\in C_{-a}^Q,\ a\ne0,\ m\le-\nu_a\bigr\}.
	\label{eq:I361}
\end{equation}
Then $C^Q/I'$ is a commutative algebra generated by the parts in $\id\otimes C^Q$ of the strong generators of $Q$. If it has finite dimension, $Q$ is $C_2$-cofinite.
\end{lem}
\noindent\emph{Proof.} Lemma~\ref{lem:charged} is the same statement with $m\le-1-\nu_a$. In its proof all states $x\in V_{\Gamma+a}\otimes C_a^Q$ with $a\ne0$ have nilpotent classes $[x]$ in $Q/C_2(Q)$, and we divide by the ideal that they and the states of positive weight in $V_\Gamma$ generate. For $x'\in V_{\Gamma-a}\otimes C_{-a}^Q$ the class $[x_{(0)}x']$ is the bracket $\{[x],[x']\}$. The bracket with the fixed element $[x']$ is a derivation, and derivations map nilpotent elements to nilpotent ones. So we may add these classes to the ideal. Their products with any class $[u]$ give nothing new, because $[u]\{[x],[x']\}=\{[x],[u][x']\}-\{[x],[u]\}[x']$, where the last term contains $[x']$ and the first one is a bracket of the same kind or a class with $a\ne0$. By \eqref{eq:cproduct} with $k=0$ this adds the products $c_{(m)}c'$ with $m=-\nu_a$, and the rest of the proof is unchanged.\qed

\begin{lem}\label{lem:c2361}
Assume Hypothesis~\ref{hyp:kernels}. For the VOA $Q$ of Lemma~\ref{lem:gen361}, $C^Q/I'$ is spanned by $\id$ and $\omega_C$. Hence $Q$ is $C_2$-cofinite, and $U$ is $C_2$-cofinite and rational.
\end{lem}
\noindent\emph{Proof.} The strong generators have weight at most five, so $C^Q/I'$ is generated by its elements of weight at most five. Up to this weight we can compute $I'$ in $U$. Indeed, a product in \eqref{eq:I361} of weight at most five comes from two charged states of $U$ whose weights add up to at most six, and both lie in $Q$. We compute these products modulo $\mathfrak p$ for the ten pairs $\pm a$ and find that $C^Q/I'$ has at most the dimensions $0,1,0,0,0$ at the weights $1,\dots,5$. So $C^Q/I'$ is generated by the class of $\omega_C$, whose square has weight four and is zero.

It follows that $Q$ is $C_2$-cofinite. It contains $\omega_U$, and it is unitary, because it is generated by the spaces $U_1,\dots,U_5$, which $\phi'$ maps to themselves. So $U$ is a unitary module of $Q$ with the same stress tensor, and as in Appendix~\ref{app:ex343} it is a finite direct sum of irreducible ones. Hence $U$ is $C_2$-cofinite \cite{AbeBuhlDong:2004}. By Lemma~\ref{lem:unitary361} and $L_1\omega_U=0$ the other assumptions of Theorem~\ref{thm:double} are satisfied, so $U$ is rational.\qed

\subsubsection*{Modules}

Theorem~\ref{thm:double} tells us that every irreducible module of $U$ occurs in $H$, but not how many there are. We first show that $Q$, whose generators we know, has at most twelve, and then find twelve in $H$. With Theorem~\ref{thm:double} this completes the proof of part (ii).

We label the modules as follows. Let $M$ be an irreducible module of $Q$, and let $T$ be the space of its lowest states. As explained after Lemma~\ref{lem:tops}, the momenta of $T$ in the directions of $\Gamma$ are vectors of minimal norm in their cosets of $\Gamma$ in $\Gamma^*$. There are $91$ such vectors, and we call this set $\Omega$. Let $\lambda$ be the largest momentum of $T$ in a lexicographic order, and $T^\lambda$ the space of its states in $T$. The zero mode $o(\omega_C)$ is the difference of $L_0$ and $\frac12(\lambda,\lambda)$ on $T^\lambda$, so it is a number $\varepsilon$ there, and $M$ has the lowest weight $\frac12(\lambda,\lambda)+\varepsilon$. It is rational, as $Q$ is $C_2$-cofinite \cite{Miyamoto:2004}.

\begin{lem}\label{lem:atmost361}
Assume Hypothesis~\ref{hyp:kernels}. The pair $(\lambda,\varepsilon)$ determines $M$. There are four possible vectors $\lambda_0<\lambda_1<\lambda_2<\lambda_3$ in $\Omega$, with $\frac12(\lambda,\lambda)=0,\frac2{21},\frac8{21},\frac67$, and for them at most $2$, $3$, $5$ and $2$ values of $\varepsilon$. Modulo $\mathfrak p$ these values are different for each $\lambda_i$ and equal to the fractions in Table~\ref{tab:types361}.
\end{lem}
\noindent\emph{Proof.} \emph{The relations.} We apply Lemma~\ref{lem:quotient} with $s=3$ and the selected charge $\gamma=\lambda$. By Lemma~\ref{lem:tops}(b) and the remark after it, all zero modes that preserve $T^\lambda$ are combinations of products of $o(c)$ with $c\in C^Q$ of weight at most five. For each $\lambda\in\Omega$ we compute the relations between the $o(c)$ with $c\in C^Q$ of weight at most six, modulo $\mathfrak p$ and with reductions of states over $K$. They are the second relation in \eqref{eq:zhu} for states of $C^Q$, and \eqref{eq:charged271} for all $\alpha$ such that $\lambda-\alpha$ is larger than $\lambda$ or not in $\Omega$. The quotient of the space of these $c$ by the relations has the dimensions $2$, $3$, $5$ and $2$ for four of the $91$ vectors, and all its classes are represented by states of weight at most three. For the other $87$ vectors its dimension is $0$. Over $K$ the rank of the relations can only be larger, so the dimensions are at most these numbers, and the same states represent all classes. If the dimension is $0$, even $o(\id)=1$ vanishes on $T^\lambda$, so these $87$ vectors do not occur.

\emph{The values of $\varepsilon$.} By Lemma~\ref{lem:quotient} the zero modes on $T^\lambda$ form an algebra $\mathcal A_\lambda$ of at most this dimension. The product with $o(\omega_C)$ acts on the quotient as a matrix whose reduction modulo $\mathfrak p$ has as many different eigenvalues as rows, the residues of the fractions in the table. So $\varepsilon$ has one of these residues, and each residue belongs to only one eigenvalue.

\emph{Uniqueness.} A matrix with distinct eigenvalues has a vector from which its powers create the whole space. This holds modulo $\mathfrak p$ and hence over $K$. So there is an element $x\in\mathcal A_\lambda$ such that every element of $\mathcal A_\lambda$ is a polynomial in $o(\omega_C)$ times $x$. In particular $1$ is of this form, so $x$ is the inverse of a polynomial in the number $o(\omega_C)=\varepsilon$ and is itself a number. Hence all zero modes on $T^\lambda$ are numbers that are determined by $\varepsilon$, and by Lemma~\ref{lem:tops}(a) they determine $M$.\qed

\noindent The lemma gives $\varepsilon$ only modulo $\mathfrak p$, and a rational number with a large numerator can have the same residue as a small fraction. We remove this ambiguity by finding the modules in $H$, where their lowest weights are small.

\begin{lem}\label{lem:twelve361}
Assume Hypothesis~\ref{hyp:kernels}. All twelve pairs $(\lambda,\varepsilon)$, with the residue of $\varepsilon$ modulo $\mathfrak p$ given in Table~\ref{tab:types361}, occur for irreducible modules of $Q$ in $H$. Their lowest weights are at most $\frac{35}{24}$. Hence $Q=U$, and $U$ has exactly twelve irreducible modules.
\end{lem}
\noindent\emph{Proof.} \emph{Where to look.} $H$ is a sum of products of modules $V_{L+\rho}$ of $V_L$ with modules of the lattice VOA of rank five, and all twelve cosets $\rho\in L^*/L$ occur. On $V_{L+\rho}$ the operator $\Delta$ in \eqref{eq:Delta361} is the difference of the zero modes of the stress tensors of $V_L$ and of $U$. It commutes with $U$, because $\omega_{C'}$ and $\omega_I$ lie in $W$. It is self-adjoint without negative eigenvalues, because $\phi'$ fixes both stress tensors. (For that of $V_L$ this holds because $g$ is generated by currents of $V_L$ and by free bosons.) So for each eigenvalue $\theta\ge0$ of $\Delta$, the eigenspace in $V_{L+\rho}$ is a unitary module of $Q$, and a state in it that has weight $n$ in $V_{L+\rho}$ has the weight $n-\theta$ for $Q$.

\emph{How to read off $(\lambda,\varepsilon)$.} The states with the smallest $n$ in this eigenspace are lowest states of irreducible modules of $Q$. They are spanned by products $\e^\lambda\otimes x$ with $\lambda\in\Omega$, where $x$ is an eigenstate of $\Delta$ in a module $V_{\Gamma'+\mu}$ of $V_{\Gamma'}$. For the largest $\lambda$ that occurs, $\varepsilon=n-\theta-\frac12(\lambda,\lambda)$. We compute the characteristic polynomials of $\Delta$ modulo $\mathfrak p$ on the states of the three smallest weights in all $252$ modules $V_{\Gamma'+\mu}$. All their zeros lie in the field with $p$ elements, so we know the residue of every $\theta$. All other states have $n\ge3$ and do not matter for the eigenspaces with a state of $n\le\frac43$, from which we read off eleven of the twelve pairs. Two different $\theta$ with the same residue cannot be separated. But the state with the smallest $n$ and the largest $\lambda$ belongs to one of them, and the residue of $\varepsilon$ is the same, so the pair is correct.

\emph{The twelfth pair} is $(\lambda_2,\frac{13}{21})$. Modulo $\mathfrak p$ it has the same lowest weight, $1$, as the pair $(\lambda_3,\frac17)$, and in $H$ it only appears together with it. We find it by counting states. In one eigenspace, with $n=\frac98$, the lowest states contain one state with momentum $\lambda_3$ and one with $\lambda_2$. In another one, with $n=\frac{35}{24}$, there are one with $\lambda_3$ and two with $\lambda_2$. In both cases $(\lambda_3,\frac17)$ is the pair of the state with $\lambda_3$. By Lemma~\ref{lem:atmost361} it belongs to the same module $M$ in both, and the first eigenspace shows that $M$ has at most one lowest state with $\lambda_2$. So in the second one there is a lowest state with $\lambda_2$ outside $M$. Its module has the largest momentum $\lambda_2$, because the only state with $\lambda_3$ belongs to $M$ and no value between $\lambda_2$ and $\lambda_3$ is possible. It has the same lowest weight as $M$, so $\varepsilon$ has the residue of $1-\frac8{21}=\frac{13}{21}$. This remains true if the second space consists of two eigenspaces whose $\theta$ have the same residue, because only one of them contains the state with $\lambda_3$.

\emph{Conclusion.} Since $\theta\ge0$, the lowest weights $n-\theta$ of the twelve modules are at most $\frac{35}{24}$. Suppose that $Q\ne U$. By unitarity $U$ is the direct sum of $Q$ and other irreducible modules of $Q$. Their lowest weights are at least $7$, because $Q_w=U_w$ for $w\le6$. By Lemma~\ref{lem:atmost361} each of them is one of the twelve modules that we have found, a contradiction. So $Q=U$, and it has exactly the twelve irreducible modules that we have found.\qed

\subsubsection*{Characters and the Commutant}

We first identify $U$. It is rational and unitary with twelve irreducible modules, so all quantum dimensions are positive, and by Hypothesis~\ref{hyp:atlas} its modular datum is in the Anyon Atlas. We show that its lowest weights, which we know modulo $\mathfrak p$, are exactly those in Table~\ref{tab:types361}. In the data of rank twelve with positive quantum dimensions all lowest weights have denominators of at most $144$. Moreover, by Lemma~\ref{lem:twelve361} our lowest weights lie between $0$ and $\frac{35}{24}$. The fractions in the table have denominators of at most $9$. The numerator of the difference of a lowest weight and its fraction is divisible by $p$ and at most $\frac{35}{24}\cdot144\cdot9=1890$, so it is zero. Among the modular data above, only that of \cand{359} has $c=0$ modulo $8$ and all its lowest weights modulo $1$ in the table.

For the characters we use the method of Appendix~\ref{app:errors}. The vectors of functions that transform with this modular datum and contain only powers $q^{n-1/3}$ with $n\ge0$ in the vacuum character and $q^{h-1/3}$ with $h>0$ in the others form a space of dimension at most two. The first two coefficients of the vacuum character determine an element of it. They are $1$ and $16$ for $U$ and for \cand{359}, so the characters are equal.

We now turn to $U^{\mathrm c}$ and the decomposition \eqref{eq:H361}. A map of modules from $U$ to $H$ is determined by the image of the vacuum, which commutes with $U$. So $M_0'=U^{\mathrm c}$. The other $M_i'$ are not zero, because all modules $M_i$ occur in $H$.

\begin{lem}\label{lem:pair361}
Under Hypotheses~\ref{hyp:atlas} and~\ref{hyp:kernels} the $\chi_{M_i'}$ are the characters of \cand{360}.
\end{lem}
\noindent\emph{Proof.} We first find their transformation law. As in the proof of Theorem~\ref{thm:double}, we insert the zero mode of a state $u\in U$ in the trace over $H$ and obtain, up to a power of $\tau_1$,
\begin{equation}
	\sum_i\chi_{M_i}\bigl(u;-\tfrac1{\tau_1}\bigr)\,\chi_{M_i'}\bigl(-\tfrac1{\tau_2}\bigr)=\sum_i\chi_{M_i}(u;\tau_1)\,\chi_{M_i'}(\tau_2).
	\label{eq:pair361}
\end{equation}
The functions $\chi_{M_i}(u;\tau)$ are linearly independent and transform with the matrix $S$ of $U$, which is unitary. So the $\chi_{M_i'}$ transform with $\overline S$. The lowest weights of $M_i$ and $M_i'$ add up to an integer, because all weights in $H$ are integers. We verify that the modular datum of \cand{360} has the matrix $\overline S$ and the lowest weights $-h_i$ modulo $1$, where $h_i$ are those of \cand{359}.

Next we need the possible powers of $q$. For $i\ne0$ all weights in $M_i'$ are positive, as we saw in Section~\ref{sec:ex-pair}. So the $\chi_{M_i'}$ lie in the space defined as above, but for \cand{360}. Its dimension is at most three, and the first three coefficients of $\chi_{U^{\mathrm c}}$, $1$, $37$ and $b=\dim U^{\mathrm c}_2$, determine an element. The coefficients of $q^{h-1/3}$ with $h=\frac17,\frac27,\frac19$ are the numbers in \eqref{eq:b361}, with rigorous errors below $10^{-15}$, and $b=284$ follows as there. \Cand{360} belongs to the same element.\qed

\noindent This completes the proof of part (iii). For part (iv) we apply Hypothesis~\ref{hyp:commutant} to the subalgebra $U=\Com(U^{\mathrm c},H)$. It is unitary, rational and $C_2$-cofinite by parts (i) and (ii), so $U^{\mathrm c}$ is $C_2$-cofinite. By Lemma~\ref{lem:unitary361} the other assumptions of Theorem~\ref{thm:double} hold for $U^{\mathrm c}$. Hence $U^{\mathrm c}$ is rational, and all its irreducible modules occur in $H$. Since $H$ has only one irreducible module, each of them and of those of $U$ occurs once in \eqref{eq:H361}, and the two categories are equivalent up to reversed braiding \cite{CreutzigKanadeMcRae:gluing}. So $U^{\mathrm c}$ has the modular datum of \cand{360}.\qed

\bibliographystyle{unsrt}
\bibliography{reference,\jobname-voa-additions}

\end{document}